\documentclass[11pt,oneside,openany]{book}
\usepackage[a4paper,inner=28mm,outer=28mm,top=27mm,bottom=29mm]{geometry}
\usepackage[T1]{fontenc}
\usepackage{lmodern,microtype,amsmath,amssymb,amsthm,mathtools,mathrsfs,booktabs,longtable}
\usepackage[backend=bibtex,style=numeric,sorting=none,giveninits=true,doi=true,isbn=false,url=true]{biblatex}
\usepackage[hidelinks]{hyperref}
\usepackage{bookmark}
\numberwithin{equation}{chapter}
\newtheorem{theorem}{Theorem}[chapter]
\newtheorem{proposition}[theorem]{Proposition}
\newtheorem{lemma}[theorem]{Lemma}
\newtheorem{corollary}[theorem]{Corollary}
\newcommand{\dd}{\mathrm d}
\newcommand{\sech}{\operatorname{sech}}
\newcommand{\artanh}{\operatorname{artanh}}
\newcommand{\tr}{\operatorname{tr}}
\newcommand{\Tr}{\operatorname{Tr}}
\newcommand{\Real}{\operatorname{Re}}
\newcommand{\Imag}{\operatorname{Im}}
\newcommand{\op}{\mathrm{op}}
\newcommand{\Frob}{\mathrm F}
\newcommand{\sgn}{\operatorname{sgn}}
\newcommand{\diag}{\operatorname{diag}}
\newcommand{\B}{\mathscr B}
\theoremstyle{definition}\newtheorem{conjecture}[theorem]{Conjecture}
\newcommand{\w}{\mathrm w}
\newcommand{\Th}{\mathrm{Th}}
\newcommand{\Rea}{\operatorname{Re}}

\newcommand{\C}{\mathcal C}
\newcommand{\norm}[1]{\left\|#1\right\|}

\newcommand{\E}{\mathbb E}
\newcommand{\G}{\mathcal G}

\newcommand{\Ima}{\operatorname{Im}}
\usepackage{tabularx}
\theoremstyle{remark}\newtheorem{remark}[theorem]{Remark}
\newcommand{\NEP}{\mathrm{NEP}}
\newcommand{\cM}{\mathcal M}
\newcommand{\cN}{\mathcal N}
\newcommand{\Jd}{\mathcal J}
\usepackage{listings}
\title{\large Motion--Staticity Theory: Volume II\\[1em]\LARGE\bfseries Physical Transport, Information and Resource Limits\\[0.6em]\large\normalfont An Operational Theory of Causality, Quantum Scattering and Photonic Realizability}
\author{Mingyang Han}
\date{December 2026}
\hypersetup{pdftitle={Physical Transport, Information and Resource Limits: An Operational Theory of Causality, Quantum Scattering and Photonic Realizability},pdfauthor={Mingyang Han},bookmarksopen=true}

\usepackage{graphicx,array,placeins}

\DeclareMathOperator{\arsinh}{arsinh}
\DeclareMathOperator{\arcosh}{arcosh}

\DeclareMathOperator{\Var}{Var}

\DeclareMathOperator{\dist}{dist}

\newcommand{\R}{\mathbb R}

\newcolumntype{L}{>{\raggedright\arraybackslash}X}
\newcolumntype{P}[1]{>{\raggedright\arraybackslash}p{#1}}
\begin{document}
\frontmatter
\hypersetup{pageanchor=false}\maketitle\hypersetup{pageanchor=true}
\begingroup
\linespread{0.94}\selectfont

\chapter*{Abstract}

Every record has a price. This volume finds that price for wave transport and for optical communication: the least physical resource needed to produce, transmit and read a prescribed record. It also shows when the minimum is attained.

In transport, passivity and front support give a pointwise causal bound on the Wigner--Smith matrix, with rigidity at equality. They also give universal $\sqrt{T}$ delay laws: a wave transmitted with probability $T$ cannot be delayed less than $\sqrt{T}$ times its optical transit time. Explicit stacks and gratings attain this bound. Zakharov--Shabat trace identities turn complete spectra into exact coupling budgets, and peak and integrated budgets together fix the least residence time. A bounded path in Thompson's metric on positive matrices decides exactly whether a local Hamiltonian can realize a complete scattering-and-time record. The theory constructs the realization and gives sharp minima of $\operatorname{tr} Q$ and $\det Q$. Inference from a finite band has explicit recovery rates, and a critical rank law shows that a record can converge to free propagation while its minimum resource stays nonzero. Under a bounded index contrast the opaque limit of the phase time is found in closed form for layered scalar media and for Dirac carriers with massive leads; a rotating tensor stack does strictly better than any scalar stack, and exact rational certificates confine the three-dimensional Maxwell value to within three per cent of its layered-tensor value, leaving a precise dimensional-rigidity conjecture. A closed transverse channel permits complete reflection at a finite critical thickness, and the incident spectral weight, not the internal spectrum alone, decides whether a barrier delay saturates.

In communication, absorption bounds the variance of every message-dependent optical record. At fixed receiver-mode density, absorbed power grows exponentially with rate; scaling the modes with the rate makes it grow only linearly. A single detuning-controlled cavity obeys a sharp cubic pump law with a new waveform constant $c^*$. The product of pump and drive obeys a sharp fifth-power law, and electronic noise imposes a seventh-power converse. A finite decision deadline forces a fifth-power bound on absorbed power, which an explicit waveform attains in order. Charge redistribution in the null space of the optical readout emerges as a new design freedom, together with the causal obstruction that limits it. When carrier memory couples successive symbols, the admissible code language becomes part of the physical budget, and the resource needed for a target rate is certified with exponentially small error. For AI interconnects, the laws show that the static cost per lane, not bandwidth, sets the optimal lane rate, and they turn an 8~Tb/s link into an auditable sub-picojoule budget.

%% ===== preface.tex =====
\chapter*{Preface}
\addcontentsline{toc}{chapter}{Preface}
\markboth{Preface}{Preface}
A physical measurement is itself a physical process: a carrier must be prepared, an interaction must take place, and some feature of the resulting state must be made accessible to another system. The first volume of \emph{Motion--Staticity Theory} approached geometry and dynamics from this perspective. The present volume takes the physical laws of transport and optical evolution as given and asks a complementary question: what resources are necessary to produce, transmit and read a prescribed record?

The question arose in quantum transport, where transmission, phase and time provide different comparisons of one interaction. It led from flux-preserving evolution to exact transmission intervals under fixed material budgets, to spectral identities for directional coupling and to time optimization under peak and integral constraints. Under a bound on the material contrast the same question has exact answers in the opaque limit for layered media; for vectorial Maxwell fields in three dimensions it leads to certified bounds and to an open conjecture. The geometry of constrained positive matrices then gives a criterion for the realization of complete scattering and time records, not just necessary bounds on their resources. Conversely, an apparently free carrier need not indicate vanishing internal resources when the comparison is restricted in bandwidth, precision or preparation.

Optical communication reverses the comparison: rather than inferring an unknown interaction from its records, one controls the interaction so that messages leave distinguishable records. Coding is then inseparable from the dynamics that makes codewords available, and its costs include optical fields, material absorption, detection references, electrical control, decision time and architecture. These considerations lead to silicon photonic circuits, to links whose carrier memory restricts the admissible code sequences, and to finite optical interconnects for computing systems.

This volume is intended for readers in mathematical physics, quantum transport, information theory and photonic engineering, and it does not presuppose the first volume. Standard wave equations, scattering theory and quantum information theory retain their usual meanings; the operational perspective adds only the specification of comparisons, calibrations and resource constraints.

The material grew out of a series of research papers by the author, which this book supersedes: their overlapping derivations are integrated into one sequence and corrected where necessary. Throughout, identities, conditional extremal results, relaxed constructions, conjectures and engineering estimates are kept distinct. Sharp infima in idealized classes do not imply attainment in fabricated devices, and the published device experiments used for calibration were not performed for this book.

%% Author: name the AI tools (and versions) used here, as required by publisher and COPE disclosure policies.
AI tools assisted with preliminary derivations, numerical work, literature retrieval, drafting and editing; the author is responsible for all content, including the proofs, numerical assumptions and references. Several numerical studies predate this book, and their programs are not part of the accompanying material. Appendix~\ref{app:numerical} records which results were recomputed for this edition with the accompanying script and which were not. With two exceptions, none of the numerical values is an interval-certified enclosure: the two-frequency stack optimum of Chapter~\ref{ch:sharp-transmission} and the vectorial Maxwell lower bounds of Chapter~\ref{ch:optimal-times} are verified in exact integer or rational arithmetic by programs described in that appendix. The assumptions and accounting boundaries of every engineering estimate are stated so that it can be checked independently.
%% ===== end preface.tex =====
\clearpage
\endgroup
\tableofcontents
%% ===== introduction.tex =====
\chapter*{Introduction}
\addcontentsline{toc}{chapter}{Introduction}
\markboth{Introduction}{Introduction}
A wave crosses a finite region. Its transmitted intensity may be almost unchanged, yet its phase, its residence time and its response to a change in the interaction can differ substantially from those of a freely propagating wave. Which of these observations measures the resources of the region? Conversely, if the region is a controlled optical device and its outgoing field is to represent a message, what resources must be available to create a sufficiently distinguishable output? Both questions concern the same separation between a physical process and the record through which it is compared, but their answers require different dynamical models.

The earlier volume developed an operational description of spacetime and quantum comparison \cite{HanMS}. In this volume the comparison is made within specified carrier models, and no modification of quantum mechanics, Maxwell electrodynamics or the ordinary statistical theory of communication is assumed. The issue is the physical admissibility of a record and the cost of obtaining it, and the chapters below pursue it first for transport and then for photonics.

\section*{Records, resources and realizability}
The distinction between an observable and a realization is elementary but consequential. In stationary transport, a scattering record specifies the relationship between incident and outgoing amplitudes. A probability measurement discards part of the phase information; a time measurement introduces its own reference and its own calibration. The Wigner bound on the derivative of the scattering phase and Smith's lifetime matrix are classical starting points for the connection between scattering, time and causality \cite{Wigner1955,Smith1960}. Passivity also supplies analytic constraints on frequency-dependent responses, including integral sum rules \cite{BernlandLugerGustafsson2011}. Neither a time bound nor a passive input--output law, by itself, specifies a finite local material that realizes a desired scattering matrix.

It is useful, therefore, to pose three distinct questions. The first concerns the records permitted by a calibrated comparison, the second the least physical resource required for a specified record, and the third whether a specified record has an admissible realization at all and, if it does, how the dynamics can be constructed. Chapter~\ref{ch:causal-transport} introduces a common notation for these questions in Eq.~\eqref{eq:recordset}. The notation organizes the different models used throughout the volume; it does not claim that they share a common microscopic Hamiltonian or a universal scalar cost.

The distinction matters even when all observations appear to be simple. An integral over a complete scattering spectrum can contain information about an internal coupling that is inaccessible at a single energy, and nonlinear Fourier and inverse-scattering theory provide the established mathematical setting for such identities \cite{AKNS1974}. A matrix-valued comparison can retain the dependence of a resource on the incident preparation, whereas a scalar total cannot. The inverse problem changes again when the record is available only in a finite spectral interval; there, an independent bound on the regularity of the material or a phase-sensitive reference can be essential to the interpretation of a small measured loss.

The transport part gives several complementary answers to these questions. The three independently perturbed local clocks share a complex Lorentzian comparison geometry. In a common positive transfer cone, prescribing the two integrated off-diagonal actions determines a complete attainable transmission interval, while a finite layer count restricts the attenuation achievable by a fixed quantity of two materials, and one set of layer thicknesses must serve every frequency of a multi-frequency design. The first and higher spectral moments constrain different material resources; differences of calibrated spin-channel spectra can resolve an axial coupling and its square. At a fixed energy, the full scattering matrix and its time response lead to a matrix-path feasibility condition and a constructive local Hamiltonian realization, within the specified equal-speed, energy-independent local Hermitian class. The corresponding attainable set need not be convex, although upper budgets on the time matrix admit an exact convex test. When the material contrast is bounded and the transmission tends to zero, the least phase time has a closed form for layered dielectric stacks and for Dirac carriers with massive leads. For three-dimensional vectorial media the corresponding value is bracketed by storage certificates and explicit tensor constructions, and its equality with the layered-tensor value is posed as a conjecture. Closed transverse channels change the problem qualitatively: they permit complete reflection at a finite critical thickness, and whether a barrier delay saturates is decided by the spectral weight of the incident state. These conclusions complement, rather than replace, the results on finite-band recovery and nonidentifiability; in particular, a record can approach free propagation while its exact minimum squared resource stays nonzero.

In information transmission the same logic becomes constructive. Shannon's coding theory \cite{Shannon1948a,Shannon1948b} and the quantum channel coding theorem for general signal states \cite{Holevo1998} describe the information available from a specified communication model. In an optical modulator, however, the set of allowable outgoing states must itself be generated by a constrained physical evolution: the available pump, material losses, control amplitude, mode count and measurement apparatus determine which families of output states can actually be produced and read. The capacity of a mathematical relaxation of that set is an upper bound, not automatically a realizable communication rate.

These physical limitations are the subject of substantial related research. Recent work on conventional scattering matrices develops causal spectral integral constraints after calibration to the earliest arrival \cite{NingHan2026}. A tutorial on fundamental electromagnetic and photonic limits surveys bounds from material response through wave propagation and device functionality \cite{MillerMonticone2026}. The optimization of Shannon capacity over Maxwell-compatible photonic structures \cite{Amaolo2024} and a recent perspective on electromagnetic information theory for programmable wave systems \cite{DelHougne2026} address related questions about how a physical implementation limits its capacity to carry information. The emphasis here is different: fixed-face time comparisons and local coupling resources, inference at finite resolution, and the generation and reception of time-dependent optical records under explicit dynamical and control constraints. In tunneling and photonic band-gap physics, the relation between group delay and transmission has been studied through identities for the phase, dwell and self-interference delays \cite{Hartman1962,Winful2006} and through a heuristic energy-velocity estimate \cite{DAguanno2001}; the time bounds below are inequalities, proved for whole classes of devices and attained by explicit structures. In optical interconnects, the energy cost of communication has been analyzed at the device and link level \cite{Miller2017,Bahadori2016}; the bounds below add exponents and constants that hold as physical floors under stated models. Detailed comparisons of hypotheses and conclusions, rather than blanket claims of novelty, are given with the relevant results in the numbered chapters.

\section*{From transport to an information-bearing device}
The three parts of this volume follow the direction of the physical comparison rather than the order in which the results were obtained.

Part I begins with spatial front support and passivity. Chapter~\ref{ch:causal-transport} obtains pointwise constraints on calibrated scattering times and examines their equality conditions before developing the local flux geometry and the three weak-clock responses. Chapter~\ref{ch:sharp-transmission} determines sharp transmission intervals for fixed scalar budgets, finite forbidden gaps and material order, with explicit constructions and a distinction between Perron and lead-calibrated singular attenuation. Chapter~\ref{ch:spectral-resources} relates the complete scattering spectrum to directional coupling. It distinguishes classical trace identities from matrix extinction, local clock sum rules, spin compensation, conditional environmental records and coherent subspace comparisons, and specifies how other dynamical models change the relevant resource. Chapter~\ref{ch:optimal-times} fixes the material budget and returns to the time problem, imposing peak and integral constraints simultaneously and keeping apart exact optimization at equal speeds, relaxation at unequal speeds and coherent time extrema at transparency; its optical examples clarify the role of dispersion, stored energy and the reference planes. The same chapter treats the opaque limit under bounded contrast, from exact one-dimensional extrema to vectorial Maxwell certificates, and separates proved bounds, computer-verified certificates and the remaining conjecture. Chapter~\ref{ch:calibrated-realizability} then characterizes the joint realization of a complete scattering and time record at a fixed energy through a bounded matrix path. Its nonconvex finite-node tests bracket the distance to the attainable set and construct local realizations, although a global finite-dimensional feasibility calculation is still required; upper budgets and common-material constraints are treated there as well. The final chapter of Part I, Chapter~\ref{ch:finite-inference}, asks the converse question: which resources can be recovered from finite records, and which remain undetermined even as those records approach free propagation? It also shows what finitely many exact samples of a passive multiport leave undetermined.

That last question leads to Part II. In Chapter~\ref{ch:photonic-information} the distinction between physical processes is no longer an unwanted ambiguity of an inverse problem but is deliberately created by a message-dependent control. Optical absorption bounds the resources of the resulting record, while the temporal response and the architecture restrict its information content. Chapter~\ref{ch:waveform-capacity} then asks whether the general capacity bounds can be approached with actual bounded control trajectories. A fixed cavity controlled by detuning, a system with rate-dependent linewidth, a multimode device and an ideal nonclassical probe define different optimization classes, and their asymptotic laws should not be read as interchangeable. Chapter~\ref{ch:joint-resources} adds reference light, electronic noise, drive dissipation, carrier memory in the link and finite decision deadlines, so that the object of optimization becomes a link with both preparation and reception costs rather than an isolated optical field.

Part III uses these distinctions in engineering models. The demonstrated two-segment silicon microring of Yuan and co-workers \cite{Yuan2024} provides a device calibration for Chapter~\ref{ch:record-preserving-control}. Internal charge redistribution that preserves a specified optical tuning trajectory can be used as an additional design freedom, subject to electrical timing and voltage constraints. Charge recycling itself has an established circuit literature \cite{Athas1994,Kyriakis1997}; the issue here is its compatibility with the optical record and its physical realization. The modeled savings are small, and the chapter offers the principle together with the experiment that would test it. The scope of the intracavity modulation model also matters, since coupling modulation beyond the conventional linewidth limit has already been demonstrated \cite{Sacher2013}.

Finally, Chapter~\ref{ch:ai-interconnects} is a case study. It uses the preceding bounds to compare many slow lanes with a few fast ones, a choice that design-space studies \cite{Bahadori2016} and the three-dimensional integrated transceiver of Daudlin and co-workers \cite{Daudlin2025} have made central, and it turns a conditional 8~Tb/s design into an auditable budget. Laser efficiency, receiver bias, heat, area, redundancy, coding and workload scheduling must all be included at a common accounting boundary. The system-level example is a conditional design study, not a report of a newly fabricated link; its function is to expose the remaining resources and the measurements needed to decide whether the proposed operating point is feasible.

\section*{Main results}
Table~\ref{tab:main-results} lists the principal results and their relation to earlier work. The remaining statements in the numbered chapters are either tools for these results or specializations of established methods, and are identified as such where they occur.

\begin{table}[htbp]
\centering\small
\caption{Principal results of this volume.}\label{tab:main-results}
\begin{tabular}{P{0.47\linewidth}P{0.17\linewidth}P{0.28\linewidth}}\toprule
Result & Where & Relation to earlier work\\\midrule
Pointwise causal transport bound $Q\succeq\pm c^{-1}(\mathsf S^\dagger\Phi\mathsf S-\Phi)$, its Wasserstein form and its equality rigidity & Thm.~\ref{th:causal} & complements integral sum rules \cite{BernlandLugerGustafsson2011,NingHan2026}\\
$\sqrt T$ time laws: $\Real\tau_1\ge\sqrt T L_W$, $\partial_E\arg\det t\ge L\sum_n\sqrt{T_n}$, and the attained optical bound $\tau_g\ge(\sqrt T/c)\int n\,\dd x$ & Thm.~\ref{pc:t:th:light}; Cors.~\ref{th:delay}, \ref{time:cor:normal} & strengthens the heuristic $\tau_g\gtrsim TL/c$ \cite{DAguanno2001}\\
Least residence time under peak and integrated coupling budgets; product of spectral resource and excess time & Thm.~\ref{th:multiopt}; Cor.~\ref{cor:spectralclock} & new\\
Exact realizability of a calibrated scattering and time record by a bounded local Hamiltonian; sharp minima of $\tr Q$ and $\det Q$ & Thms.~\ref{real:th:path}, \ref{real:th:extrema}, \ref{real:th:certificate} & differs from boundary interpolation \cite{BolotnikovDym2006,ArovDym2004}\\
Finite-band recovery rates; the critical rank law for nearly transparent records & Thms.~\ref{th:rate}, \ref{th:marginal}, \ref{th:critical} & new\\
Absorption--variance inequality and the scalable architecture frontier & Thms.~\ref{th:variance}, \ref{th:frontier} & new\\
Waveform capacity $c_*$ and the sharp single-cavity cube law & Thms.~\ref{th:wave}, \ref{th:super}, \ref{th:sharp} & new constant; peak-limited channels \cite{Smith1971} are a different problem\\
Fifth-power pump--drive product law, joint resource laws and the causal deadline bound & Thms.~\ref{th:productsharp}, \ref{th:joint}, \ref{th:deadline} & new\\
Charge redistribution in the null space of an optical readout & Props.~\ref{prop:match}, \ref{prop:causal} & new design principle; charge recycling itself is established \cite{Athas1994,Kyriakis1997}\\
Exact opaque phase-time infima at bounded contrast, for layered dielectric stacks and for Dirac carriers with massive leads & Thms.~\ref{sx:th:optical}, \ref{sx:th:dir}, \ref{sx:th:dircap} & global optimization; specified quarter-wave stacks in \cite{BabicCorzine1992,LaudeTournois1999}\\
Vectorial Maxwell residence certificates, the rotating-tensor improvement and the conjecture $\cM_{\rm 3D}=M_{\rm vec}$ & Thm.~\ref{sx:th:3d}; Prop.~\ref{sx:prop:rotating}; Conj.~\ref{sx:conj:maxwell} & storage-function form of conservation-law bounds \cite{KuangMiller2020,Molesky2020}\\
Closed-channel turning branch with a critical thickness; spectral-weight criterion for Hartman saturation & Thms.~\ref{sx:th:zeroturn}, \ref{sx:th:hartmanspectral} & saturation itself is classical \cite{Hartman1962}; asymptotics by regular variation \cite{BinghamGoldieTeugels1987}\\
Finite-count shear extremum, a two-frequency stack optimum and inverse resource frontiers for links with carrier memory & Thm.~\ref{sx:th:shear-count}; Secs.~\ref{pc:tun2:fixed}, \ref{sec:link} & sum rules \cite{Norris2018}; thermal-aware coding \cite{Chee2025}\\\bottomrule
\end{tabular}
\end{table}

\section*{Conventions and scope}
Three conventions govern the interpretation of the results. First, the comparison must specify the reference: in scattering, the reference planes, the incident bases and the subtraction or inclusion of free propagation affect the time observable, and in optics the material loss, the readout port and the reference field determine the appropriate energy and noise budget. Second, the resource must specify its physical accounting boundary. A squared coupling integral is not an energy consumption per bit; an absorbed optical power is not an electrical laser input; a product of resources does not by itself determine their minimum sum. Third, a limiting procedure must specify which resources remain fixed and which can change. Taking a rate to infinity with a fixed architecture is not equivalent to increasing the number of parallel channels with the rate.

Natural units are used in the transport models where appropriate, and physical units are restored for comparison with optical devices; symbols reused in different fields are defined locally. The distinctions between physical front speed and effective carrier velocity, between angular and ordinary frequency, and between gross symbol transmission and net reliably delivered information are kept throughout. The later device studies use independently specified circuit and thermal parameters rather than extrapolating a low-energy scattering law beyond its range of validity.

The numbered chapters give the mathematical details and the conditions under which the results hold, and the concluding discussion collects the relationships between these results and the questions that remain open. No single theorem covering all the physical models is assumed. What connects them is the insistence that the records used for inference or communication be priced in terms of the physical processes that make those records available.
%% ===== end introduction.tex =====
\mainmatter
\part{Physical Transport and Spectral Resources}
%% ===== chapter01.tex =====
\chapter{Operational Comparison and Causal Transport}
\label{ch:causal-transport}
A scattering record is defined by three things: the preparation of the incident carrier, the reference against which it is compared, and the readout. Transmission probability, phase response and a localized clock measure different quantities, and none of them alone determines when a signal causally arrives.

This chapter applies the Motion--Staticity (MS) comparison convention of the first volume \cite{HanMS} within standard quantum and electromagnetic dynamics. From spatial support conditions on the ports it derives two opposing matrix bounds on the scattering time, a multiport transport-cost inequality, and a characterization of the responses that attain the bound over the whole spectrum. A separate local Dirac comparison gives the sharp infimum of the residence time at fixed scattering, together with a joint constraint on delay, transmission sensitivity and reflection-phase asymmetry. Finally, relational clocks resolve the responses to independent scalar, mass and axial perturbations within a single flux calibration. The chapters that follow constrain transmission, residence and realizability by finite material resources. 

\section{Physical Carriers, Reference Evolution and Comparison Records}
\label{sec:geometry}
Consider a device with fixed input and output ports. A preparation specifies the incident carrier, its internal state, its frequency or energy and, for coherent comparisons, its phase relative to a reference. The measuring apparatus maps the outgoing state to a record. In a stationary lossless experiment this map can be studied through the full scattering matrix $\mathsf S$ acting between flux-normalized port spaces. The input may be a coherent amplitude $a$ of unit norm or an incident density operator $\rho$ with $\tr\rho=1$, and the probability at an output port with projection $\Pi_i$ is $\tr(\mathsf S\rho\mathsf S^\dagger\Pi_i)$. A phase-sensitive experiment retains, in addition, the off-diagonal amplitude information. A probability measurement is therefore a restriction of the available records, not a different dynamical law.

It is useful to state the resource problem in a common language. Let $p\in\mathcal P$ denote a physically allowed preparation and realization, $\mathcal R(p)$ its resource vector and $\mathcal O(p)$ the record of a specified comparison. For a budget $r$ the attainable record set is
\begin{equation}\label{eq:recordset}
 \mathfrak O(r)=\{\mathcal O(p):p\in\mathcal P,\ \mathcal R(p)\le r\},
\end{equation}
where vector inequalities are componentwise. The direct problem asks which records are attainable; the inverse problem asks which resources can be inferred from a prescribed record, or are necessary to produce it. For a nonnegative scalar cost $C$ and a set $\mathcal U$ of acceptable records, the inverse problem takes the form $\inf\{C(p):\mathcal O(p)\in\mathcal U,\ p\in\mathcal P\}$, with infinite cost assigned to an empty feasible set. This notation is only an organizing device: it asserts neither a universal scattering equation nor the existence of minimizers. In particular, a mathematical relaxation of $\mathcal P$ must not be identified with the set of devices that can be fabricated. The first instance of this distinction is the limit of arbitrarily strong but spatially concentrated couplings.

For a normalized two-component carrier write $\alpha=\tau_3$, $\beta=\tau_1$, $\beta_5=\tau_2$ with the Pauli matrices $\tau_i$, and define
\begin{equation}\label{eq:msreadouts}
 D=\langle\alpha\rangle,\qquad S=\langle\beta\rangle,\qquad P_5=\langle\beta_5\rangle.
\end{equation}
In the MS comparison convention the three readouts are called directional motion, staticity and orientation. For a pure state $D^2+S^2+P_5^2=1$, the usual Bloch-sphere identity; a mixed state satisfies the corresponding inequality. On the free positive-energy mass shell with real nonnegative mass, in unit-speed natural units, $D=p/E$, $S=m/E$ and $P_5=0$. For a general carrier preparation the signed readout $S$ is not assumed to be the nonnegative proper-time rate of a trajectory. These conventions carry over the carrier comparison of the first volume \cite{HanMS} without rederiving its spacetime geometry. 

Several time observables must be kept apart: the Eisenbud--Wigner phase derivative, the Smith lifetime matrix, the dwell time, the transmitted conditional clock and the arrival of the signal front \cite{Eisenbud1948,Wigner1955,Smith1960,Buttiker1983,HaugeStovneng1989,Winful2004,WinfulErratum2023,Texier2016}. The bounds below refer to fixed physical reference planes and specified clock responses; they concern neither a universal tunneling trajectory time nor a superluminal signal speed. Optical and atomic clock experiments probe particular calibrated observables \cite{SteinbergKwiatChiao1993,Ramos2020,SpieringsSteinberg2021,Maier2026}, and their interpretation requires a measurement convention such as the one used here.

We use fixed reference faces at $x=0$ and $x=L$ in a two-port device and the Fourier convention $e^{-i\omega t}$. In a calibrated, frequency-independent flux frame, the full Wigner--Smith matrix at a lossless frequency where $\mathsf S$ is differentiable is
\begin{equation}\label{eq:smithdef}
 Q=-i\mathsf S^\dagger\partial_\omega\mathsf S.
\end{equation}
In terms of energy, $Q=-i\hbar\mathsf S^\dagger\partial_E\mathsf S$. A free equal-speed line has transmission $t=e^{i\omega L/v}I$ and $Q=(L/v)I$; removing this propagation phase defines an excess time, which is a different observable. The eigenvalues of $Q$ are the proper delay times in the specified frame. The expectation of $Q$ in a coherent incident state, its trace over all ports and the phase derivative of a single transmission element are, in general, different quantities. Unless stated otherwise, we use the absolute face-to-face calibration.

Throughout, $A\succeq B$ denotes the positive-semidefinite order for Hermitian matrices, $|A|=(A^\dagger A)^{1/2}$, $\|A\|_1=\tr|A|$, $\|A\|_{\op}$ the operator norm, and $\|A\|_{\Frob}$ the Frobenius norm. A prime on a scattering block denotes incidence from the right; derivatives are written explicitly wherever a prime could be ambiguous. The scattering matrix of a lossless two-port device with $N$ channels on each side is
\begin{equation}\label{eq:scatdef}
 \mathsf S=\begin{pmatrix}r&t'\\t&r'\end{pmatrix},\qquad
 \mathsf S^\dagger\mathsf S=I_{2N}.
\end{equation}
The transmission eigenvalues $T_j$ are the eigenvalues of $t^\dagger t$; their relation to the reflection singular values follows from the polar decomposition \cite{Beenakker1997}. We nevertheless retain the full scattering matrix.

The reference must also be specified independently of the interaction to be inferred. For example, removing a direction-reversing coupling while keeping the same forward evolution defines a different reference from removing every material term. The corresponding complex forward comparison is defined below, and the distinction becomes essential when the transmission spectrum is used to measure a coupling resource. First, however, there is a constraint on $Q$ that does not require the internal Hamiltonian at all.

\section{Causal Propagation and Scattering Times}\label{sec:causal-ports}
Write $\mathsf S(\omega)$ for a finite-dimensional scattering response with power-normalized inputs and outputs in fixed physical port variables. We assume that it is a causal contraction on the full $L^2$ signal space, with a unitary and differentiable boundary value at the lossless frequencies considered; arguments involving boundary derivatives assume analytic continuation across a neighborhood of each such frequency, or the corresponding finite angular derivatives. The correspondence between causal contractions and matrix Schur functions, and the removal of reference phases, are established \cite{YoulaCastriotaCarlin1959,Titchmarsh1948,Wigner1955,BolotnikovDym2006}. The earliest-arrival correction of Ning Han et al.\ \cite{NingHan2026} uses a left output multiplier and yields weighted spectral integral constraints; its lossless delay--bandwidth result requires a hypothesis on the spectral count. The two approaches are complementary. The bound below is pointwise in frequency and matrix-valued, whereas theirs constrains a weighted integral of the logarithmic attenuation; whether integrating the pointwise bound recovers a delay--bandwidth inequality of their type is left open. What is new here is that the spatial support hypothesis permits two opposite input--output conjugations of the same matrix. Applying positivity to both gives a pointwise Hermitian order bound, and then a rigidity statement for the whole spectrum. Neither Schur positivity nor causal rephasing is claimed as new in itself.

Let $\Pi_i$ project onto the channels of port $i$, and assume that the impulse-response block from port $j$ to port $i$ is supported in $[d_{ij}/c,\infty)$, where $d_{ij}=d_{ji}$ is a lower bound on the physical separation of the two port supports and $c$ is an upper bound on the front speed. This spatial support condition is additional to ordinary temporal causality. In Maxwell electrodynamics with a local causal constitutive response and a vacuum high-frequency limit, the classical Sommerfeld--Brillouin front argument identifies $c$ with the vacuum speed of light \cite{Sommerfeld1914,Brillouin1914,Brillouin1960}. In general the support hypothesis is imposed on the physical port response; it does not follow from frequency-domain passivity alone. In particular, $c$ in the electromagnetic causal bound is the vacuum speed of light, not the group velocity $v$ of the restricted coupled-mode models used later. Define
\[
 Q=-i\mathsf S^\dagger\partial_\omega\mathsf S,
 \qquad \Phi=\sum_i\phi_i\Pi_i,
 \qquad |\phi_i-\phi_j|\le d_{ij}.
\]
\begin{theorem}\label{th:causal}
At a lossless reference frequency,
\begin{equation}\label{eq:causal}
 Q\succeq\pm c^{-1}(\mathsf S^\dagger\Phi\mathsf S-\Phi).
\end{equation}
In particular $\tr Q\ge c^{-1}\|\mathsf S^\dagger\Phi\mathsf S-\Phi\|_1$. If $d$ is a metric on the ports and $\rho$ is an incident density matrix, then
\[
 \tr(\rho Q)\ge c^{-1}W_1(p^{\rm in},p^{\rm out}),\qquad
 p_i^{\rm in}=\tr(\rho\Pi_i),\quad
 p_i^{\rm out}=\tr(\mathsf S\rho\mathsf S^\dagger\Pi_i).
\]
For two ports at distance $L$ with $N$ channels on each, put $\ell=L/c$, $K=\Pi_L-\mathsf S^\dagger\Pi_L\mathsf S$. Then
\begin{equation}\label{eq:causaltwo}
 Q\succeq\pm\ell K,\qquad
 \tfrac12\tr Q\ge\ell\sum_{j=1}^N\sqrt{T_j},\qquad
 \det Q\ge\ell^{2N}\prod_{j=1}^NT_j.
\end{equation}
Here $T_j$ are the eigenvalues of $t^\dagger t$.
\end{theorem}
\begin{proof}
The responses $\mathsf S_\pm(z)=e^{\pm iz\Phi/c}\mathsf S(z)e^{\mp iz\Phi/c}$ are causal, since their individual blocks shift the original support by at most $d_{ij}/c$. On the real line the two multipliers are unitary, hence the rephased responses are still contractive operators on signals. Their analytic extensions are Schur in the upper half-plane. For any such function $F$ with unitary boundary value at $\omega$,
\[
 I-F(\omega+i\eta)^\dagger F(\omega+i\eta)
 =2\eta(-iF^\dagger F')+o(\eta)\succeq0.
\]
Differentiating $\mathsf S_\pm$ and undoing the input conjugation gives \eqref{eq:causal}. Taking traces on the positive and negative spectral subspaces of the Hermitian difference gives the trace norm inequality. Testing with $\rho$ and using Kantorovich--Rubinstein duality \cite{Villani2009} proves the port-distribution inequality. For two ports choose $\Phi=L\Pi_R$. The two-projection principal-angle decomposition \cite{Halmos1969,BottcherSpitkovsky2010} gives eigenvalues $\pm\sqrt{T_j}$ of $K$. When $K$ is invertible, $B=\ell^{-1}|K|^{-1/2}Q|K|^{-1/2}\succeq\pm\sgn K$ is positive definite: a null vector would be annihilated by both positive semidefinite differences and hence by $\sgn K$. The Hermitian matrix $B^{-1/2}(\sgn K)B^{-1/2}$ is a contraction; taking its determinant proves the determinant bound. If some $T_j=0$ the determinant assertion follows from $Q\succeq0$.
\end{proof}
For a reciprocal single-channel system, $\tfrac12\tr Q$ is the derivative of the transmission phase wherever the transmission does not vanish, so \eqref{eq:causaltwo} gives $\tau_g\ge (L/c)\sqrt T$. The statement concerns the full unitary scattering response, not the group delay of an arbitrary lossy or postselected transfer function. More generally, for any positive semidefinite incident weight $D_{\rm in}$,
\begin{equation}\label{eq:causalweighted}
 \tr(D_{\rm in} Q)\ge\ell\tr|D_{\rm in}^{1/2}KD_{\rm in}^{1/2}|.
\end{equation}
Indeed, congruence turns the two matrix inequalities into upper and lower bounds by the same Hermitian matrix with opposite signs; taking traces on its positive and negative spectral subspaces and adding, with a nonnegative contribution from the null space, proves the claim. For a mixed incident state this retains more information than the absolute value of the mean flux. For several ports, \eqref{eq:causal} retains coherent information even when the input and output port distributions coincide. Transport-distance speed limits for dynamical state changes have been studied in other settings \cite{Hamazaki2022,VuSaito2023}. The present inequality compares port distributions through the physical front time between ports, and keeps the full matrix constraint until the Kantorovich--Rubinstein supremum is taken.

\begin{corollary}\label{th:causalrigid}
In the two-port setting of Theorem~\ref{th:causal}, assume $T_j(\omega_0)>0$ and write $\mathsf S_0=\mathsf S(\omega_0)$, $P_\pm$ for the positive and negative projections of $K_0$, and $X=\ell\Pi_R$. The equality $\tr Q(\omega_0)=\ell\tr|K_0|$ determines the entire real-frequency boundary response:
\begin{equation}\label{eq:rigid}
 \mathsf S_*(\omega)=
 (e^{i\nu X}\mathsf S_0P_++e^{-i\nu X}\mathsf S_0P_-)
 (e^{i\nu X}P_++e^{-i\nu X}P_-)^{-1},\qquad\nu=\omega-\omega_0.
\end{equation}
The equality is realizable by an ideal lossless network of instantaneous interface scatterers and a free delay line. At a second lossless frequency $\omega$, with $\Delta=\tr Q(\omega_0)-\ell\tr|K_0|$ and $T_{\min}=\min_jT_j(\omega_0)$,
\begin{equation}\label{eq:rigidstab}
 \|\mathsf S(\omega)-\mathsf S_*(\omega)\|_{\op}
 \le\frac{|\nu|\sqrt{(\|Q(\omega)\|_{\op}+\ell)\Delta}}
 {\sqrt{1-\sqrt{1-T_{\min}}|\sin(\nu\ell)|}}.
\end{equation}
\end{corollary}
\begin{proof}
For a Schur function $F$ the right kernel with boundary entries
\begin{equation}\label{eq:kernel}
 \mathcal G_{ij}=
 \begin{cases}
 -iF_i^\dagger F_i',&i=j,\\
 (F_i^\dagger F_j-I)/(i(\omega_j-\omega_i)),&i\ne j
 \end{cases}
\end{equation}
is positive at any finite set of unitary regular points; this follows by taking limits in the Schur kernel \cite{Julia1920,Caratheodory1929,BolotnikovDym2006,Sarason1998,BolotnikovKheifets2008}. A null direction of the diagonal derivative block at one point gives a null column of the positive kernel, hence $F(\omega)u=F(\omega_0)u$ for every such direction $u$. (The interior Schur kernel gives the same conclusion for $z$ in the upper half-plane, also when other real points are not lossless.) In the equality case, positivity and the trace identity give $(Q-\ell K_0)P_+=0$ and $(Q+\ell K_0)P_-=0$. Applying the null-direction statement to the two conjugations and removing their reference phases yields the two column relations that make up \eqref{eq:rigid}.

For invertibility and stability set $A=e^{i\nu X}P_++e^{-i\nu X}P_-$. The diagonal blocks of $A^\dagger A$ are identities and its cross block is $P_+e^{-2i\nu X}P_-$. In the paired two-projection decomposition $\|P_+\Pi_RP_-\|=\sqrt{1-T_{\min}}/2$, so $\sigma_{\min}(A)^2\ge1-\sqrt{1-T_{\min}}|\sin(\nu\ell)|>0$. The Cauchy--Schwarz inequality for the positive two-point kernel, applied separately to the two tilted responses, bounds the sum of the squared Frobenius norms of the two column errors by $\nu^2(\|Q(\omega)\|+\ell)\Delta$, because the traces of the two compressed reference defects add up to $\Delta$. Multiplication by $A^{-1}$ gives \eqref{eq:rigidstab}. The argument uses the established boundary Julia rigidity of Schur functions; no new interpolation theorem is involved.

For existence, choose in the delay line a flux-normalized reference frame with Gram matrix $|K_0|$ and flux $K_0$. The reference frames at the two external faces carry the same flux, so each can be matched to the interior frame by a constant $J$-unitary transfer matrix, which defines a unitary, instantaneous two-port scatterer. The middle line of delay $\ell$ has no earlier cross-port arrival and its dwell matrix is $\ell|K_0|$. This realizes equality and therefore \eqref{eq:rigid}. In a fixed paired basis the construction consists of independent two-interface interferometers with transmission amplitudes proportional to $(\cosh\zeta_j\cos(\nu\ell)-i\sin(\nu\ell))^{-1}$, where $\cosh\zeta_j=T_j(\omega_0)^{-1/2}$. The interferometer formula is classical; what is at issue here is its necessity at equality. The ideal interfaces are not offered as a bounded material implementation; their local approximation and its resource cost are separate questions.
\end{proof}

The port result needs a separate material interpretation. Established energy-velocity and storage results for dispersive media \cite{GlasgowWarePeatross2001,Welters2014,FigotinSchenker2007,WinfulEM2003} do not replace the spatial support hypothesis: without it, $e^{i\omega\tau}\left(\begin{smallmatrix}0&1\\1&0\end{smallmatrix}\right)$ with $0<\tau<L/c$ is a temporally causal, unitary counterexample to \eqref{eq:causaltwo}. Theorem~\ref{th:causal} therefore assumes the physical propagation cone; it does not derive it for arbitrary nonlocal media.

For a local lossless propagation equation $F'=iJH(x,\omega)F$, let the columns of $F$ be the solutions for unit-flux incidence at all ports, with $J$ the fixed Hermitian flux form, and set $W=\partial_\omega H$. The standard differentiated flux identity gives $Q=\int F^\dagger WF\dd x$. If $W\succ0$, then $W\succeq\pm\gamma J$ with $\gamma=\|W^{-1/2}JW^{-1/2}\|^{-1}$, and hence $Q\succeq\pm K\int\gamma\dd x$. In a scalar Maxwell system at normal incidence, the dimensionless electric and magnetic storage weights are $w_\varepsilon=\partial_\omega(\omega\varepsilon)$ and $w_\mu=\partial_\omega(\omega\mu)$, and the resulting length in time units is $c^{-1}\int\sqrt{w_\varepsilon w_\mu}\dd x$. Positivity of $w_\varepsilon$ and $w_\mu$ alone does not imply $w_\varepsilon w_\mu\ge\varepsilon\mu$. Consider therefore a local, scalar, temporally causal constitutive law with real time-domain response, whose electric and magnetic susceptibilities relative to vacuum are separately passive, on a transparency interval at positive frequency. These hypotheses include the usual local dispersive dielectric and magnetic responses; they exclude spatially dispersive effective permeabilities, for which separate magnetic passivity need not hold. Under them, the scalar dispersion inequalities of \cite{LandauLifshitzECM} and the Herglotz representation of passive susceptibilities \cite{Welters2014,BernlandLugerGustafsson2011} give a stronger conclusion than positive storage alone. For either relative constitutive parameter $p=\varepsilon$ or $p=\mu$, the function $z(p(z)-1)$ is Herglotz and satisfies the reality symmetry $h(-\bar z)=-\overline{h(z)}$. Pairing its nonnegative representing measure at opposite frequencies gives, on the transparency interval,
\[
 p(\omega)=1+b+\int_{[0,\infty)}\frac{\dd\nu(s)}{s^2-\omega^2},\qquad b\ge0,
\]
where the measure $\nu$ is nonnegative, includes a possible atom at zero and has a finite integral against the weight $(1+s^2)^{-1}$. This is a general passive spectral representation, not a finite oscillator ansatz. Differentiating at $\omega>0$ in the transparency interval gives
\[
 p'=2\omega\int_{[0,\infty)}\frac{\dd\nu(s)}{(s^2-\omega^2)^2}\ge0,
 \qquad \omega p'+2(p-1)=2b+2\int_{[0,\infty)}\frac{s^2\dd\nu(s)}{(s^2-\omega^2)^2}\ge0.
\]
Consequently
\begin{equation}\label{eq:passiveweights}
 w_p=p+\omega p'\ge\max\{p,2-p\}\ge1,
 \qquad w_\varepsilon w_\mu\ge\varepsilon\mu,\quad w_\varepsilon w_\mu\ge1.
\end{equation}
The first bound also implies $w_p\ge |p|$, so the product bound holds when both scalar parameters are negative as well. In a propagating transparent layer with $\varepsilon\mu>0$ this recovers the phase-index scale $c^{-1}\int\sqrt{\varepsilon\mu}\,\dd x$ for the matrix dwell bound in the fixed flux frame. The inequalities are non-strict so as to include vacuum and other degenerate cases. The assumptions of separate scalar passivity, reality and transparency are essential: the conclusion is neither a bound for an arbitrary frequency-dependent effective parameter nor a claim that the front-causal theorem alone yields the phase-index scale. For example, in units $c=1$ the local slab with $\varepsilon(\omega)=7-3\omega$, $\mu=1$ and thickness $\pi/4$ has, at $\omega=1$, $w_\varepsilon=w_\mu=1$ and $n=2$. Between vacuum ports it is at antiresonance with $T=0.64$, and its phase derivative $\pi/4$ lies below the phase-index bound $2(\pi/4)\sqrt T=0.4\pi$ but above the storage bound $(\pi/4)\sqrt T=0.2\pi$. The example violates $\varepsilon'\ge0$ on its putative transparency interval, so it is not a scalar causal passive constitutive model under the hypotheses above. It separates positive local storage from the passive material criterion \eqref{eq:passiveweights}.

In three-dimensional local electromagnetism collect the scaled six-component fields into $F$, with energy-density matrix $W\succeq I/c$ and normalized longitudinal Poynting form $J_z$ with eigenvalues $1,-1,0$. Without lateral flux loss, $K=\int_\Sigma F^\dagger J_zF\dd A$ is constant along the guide, and the stored-energy matrix $Q_\Omega=\int_\Omega F^\dagger WF\dd^3x$ obeys \eqref{eq:causaltwo} with $Q_\Omega$ in place of $Q$. For invertible $K$, let $P_\pm,P_0$ project onto the three field sectors of $J_z$ and $\Pi_\pm$ onto the signs of $K$. Direct expansion gives the exact excess-storage budget
\begin{align*}
 \tr Q_\Omega-\ell\tr|K|={}&\int_\Omega\tr F^\dagger(W-I/c)F\dd^3x\\
 &+\frac2c\int_\Omega(\|P_-F\Pi_+\|_{\Frob}^2+\|P_+F\Pi_-\|_{\Frob}^2)\dd^3x
 +\frac1c\int_\Omega\|P_0 F\|_{\Frob}^2\dd^3x.
\end{align*}
The three nonnegative terms separate material storage, opposite local flux sectors and longitudinal field storage; these sectors are not, in general, waveguide eigenmodes. Maxwell Wigner--Smith identities with dispersion, radiation and evanescent ports require boundary corrections \cite{PatelMichielssen2021,MaoDispersion2023,MaoEvanescent2023}. For a frequency-dependent unitary change of port variables, $\mathsf S_{\rm obs}=U_{\rm out}^\dagger\mathsf S U_{\rm in}$, the exact correction is
\[
 Q_{\rm obs}=U_{\rm in}^\dagger Q U_{\rm in}+\mathcal A_{\rm in}-\mathsf S_{\rm obs}^\dagger\mathcal A_{\rm out}\mathsf S_{\rm obs},
 \qquad \mathcal A_j=-iU_j^\dagger U_j'.
\]
Nonunitary normalizations and cutoff-dependent or evanescent port variables require the full Maxwell boundary formulation, not merely this unitary correction. Likewise, loss into unobserved ports cannot be handled by applying the unitary theorem to the observed submatrix.

\section{Local Dynamics, Relational Clocks and Residence Times}\label{sec:local-dynamics}
The port theorem makes no assumption about a mass channel, an internal clock Hamiltonian or the spatial variation of a coupling. To see when its bounds can be approached, one must specify a class of interior realizations. A first-order lossless carrier provides the most direct setting: the local norm records residence, and an indefinite current records signed transport. The relation between these two quadratic forms accounts for the time constraint, and the structure of the local generator shows which material resource can change the directional flux.

For equal-speed models we put $\hbar=v=1$, $p=-i\partial_x$, and $\alpha=\tau_3$, $\beta=\tau_1$, $\beta_5=\tau_2$ with the Pauli matrices $\tau_i$. The interaction interval is $[0,L]$. Except in explicitly indicated extensions, the coefficients are energy independent, Hermitian, smooth and compactly supported in this interval; bounded piecewise smooth profiles may be used for fixed-energy estimates. The leads are massless with every channel propagating, and amplitudes are calibrated at the two end faces, so that free propagation has $t=e^{iEL}I$ in the energy form of the reference calibration of Section~\ref{sec:geometry}. In the coherent scalar case, $T=|t|^2$ and $R=1-T$ at real energies. 

The physical two-band counterpart is the Kane-type envelope model \cite{Kane1957,Kane1960,LuttingerKohn1955,Bastard1981}: for a symmetric gap $E_g$ and band-edge effective mass $m^*$, one has $m=E_g/2$, $v=\sqrt{E_g/(2m^*)}$ and $\lambda_C=\hbar v/m$. In a crystal, an integral over all energies requires separate control of the spectrum outside the interval in which the $k\cdot p$ description is valid.

For $N$ right- and $N$ left-moving channels use
\begin{equation}\label{eq:multi}
 \psi_+'=i(E-V_+)\psi_+-iM^\dagger\psi_-,\qquad
 \psi_-'=iM\psi_+-i(E-V_-)\psi_- ,
\end{equation}
where $M=m_S+im_P$ for a single carrier and a matrix otherwise, and $V_\pm$ are Hermitian. Write $J=\operatorname{diag}(I,-I)$ and let $U$ be the transfer matrix from the left face to the right face. Then $U^\dagger JU=J$, and the conserved current is $\psi^\dagger J\psi$. In terms of the blocks $U_{ab}$, incidence from the left gives
\[
 r=-U_{22}^{-1}U_{21},\quad t=U_{11}-U_{12}U_{22}^{-1}U_{21}=(U_{11}^\dagger)^{-1}.
\]
The last equality holds at real energy; the transmission from the other side is $U_{22}^{-1}$, which has the same singular values. The Cartan parameters $x_1\ge\cdots\ge x_N\ge0$ give the singular values $e^{\pm x_j}$ of $U$, the reflection singular values $\tanh x_j$, and
\[ T_j=\sech^2x_j.\]
The parametrization is the standard lossless transfer-matrix polar decomposition \cite{Beenakker1997,SanchezSoto2012}, with $x=d_H/2$ in the scalar hyperbolic representation.

The classical scalar transfer bounds \cite{Visser1999,BoonsermVisser2008} extend naturally when all singular values are retained. The logarithmic-norm bound \cite{Soderlind2006} applied to the $k$th exterior power gives
\begin{equation}\label{eq:major}
 \sum_{j=1}^k x_j\le\int_0^L\sum_{j=1}^k\sigma_j(M(x))\,\dd x,\qquad 1\le k\le N,
\end{equation}
where $\sigma_j$ are the singular values of $M$ in decreasing order. Indeed, the Hermitian part of the spatial generator has eigenvalues $\pm\sigma_j(M)$, and the generator it induces on the exterior power has largest Hermitian eigenvalue $\sum_{j\le k}\sigma_j$; equivalently, one may use multiplicative singular-value inequalities \cite{Horn1950,HornJohnson1991}. Weak majorization and the convexity of $\ln\cosh$ \cite{MarshallOlkin1979} then give
\[
 t^\dagger t\succeq \sech^2\left(\int\|M\|\dd x\right) I,\qquad
 \det(t^\dagger t)\ge\prod_j\sech^2\left(\int\sigma_j(M)\dd x\right).
\]
At $M=0$ the two directional sectors decouple, so no same-direction mixing, however strong, can cause reflection. Equality in the scalar bound is attained by a midgap generator of fixed direction, and matrix equality by independent, commuting midgap channels. Closed channels and energy-dependent elimination require a different model; their spectral comparisons are treated in Chapter~\ref{ch:spectral-resources}.

To make the reference comparison explicit, let $W_+'=-iV_+W_+$ and $W_-'=iV_-W_-$ with $W_\pm(0)=I$. The substitutions $\psi_\pm=W_\pm\widetilde\psi_\pm$ remove the same-direction Hermitian potentials and replace $M$ by $C=W_-^\dagger MW_+$, preserving the local singular values and the integrated squared mass. In the scalar electrostatic case $V_+=V_-=V$ one has $C=M\exp(-2i\int_0^xV(s)\dd s)$. The gauge is fixed by the prepared input basis; it is not fitted independently at each energy. The forward amplitude relative to the evolution with $M=0$ but $V_+$ retained is
\begin{equation}\label{eq:refamplitude}
 \mathcal A(E)=e^{-iEL}W_+(L)^\dagger t(E),\qquad
 G(E)=\mathcal A(E)^\dagger\mathcal A(E)=t(E)^\dagger t(E).
\end{equation}
Thus $G$ can be obtained from probability measurements on a sufficiently rich set of coherent preparations, whereas $\mathcal A$ also requires a phase reference. Because the calibrating matrix in \eqref{eq:refamplitude} depends on energy, differentiating $\mathcal A$ without restoring its reference term does not give the face-to-face time of \eqref{eq:smithdef}.

For unequal speeds let $H=Ap+B(x)$ with $A=\operatorname{diag}(V,-W)$, $V=\operatorname{diag}(v_i)>0$, $W=\operatorname{diag}(u_j)>0$ and $B=B^\dagger$. Flux normalization by $|A|^{1/2}$ gives the diagonal Hermitian terms $D_+=V^{-1/2}B_{++}V^{-1/2}$ and $D_-=W^{-1/2}B_{--}W^{-1/2}$ and the coupling $C=W^{-1/2}B_{-+}V^{-1/2}$, while the diagonal energy terms become $EV^{-1}$ and $EW^{-1}$. The majorization statement holds with $M$ replaced by $C$. The directional energy terms now need not commute with the local unitary transformations of the equal-speed gauge, and the relevant local generator is supplied by the weighted flux norm rather than by the unnormalized energy coupling. The resource constraints and the velocity-weighted nonlinear trace identity are derived with this distinction in Chapter~\ref{ch:spectral-resources} and used in Chapter~\ref{ch:optimal-times}. They are instances of the established inverse-scattering trace theory \cite{FaddeevTakhtajan1987,Gerdjikov1986,Gerdjikov1994,TaoThiele2012,Alexis2024}, not consequences of the port-time inequality alone. Valley phases $e^{i(k_b-k_a)x}$ may enter either the directional or the off-diagonal blocks; a quantitative suppression of the corresponding transitions requires actual matrix elements and regularity, and smoothness alone does not imply an exponential bound.

The state comparison also distinguishes a pure prepared scattering carrier from simultaneous injection by reservoirs. The standard coherent Landauer--Keldysh construction \cite{Keldysh1965,Datta1995,BlanterButtiker2000} uses scattering states of unit incident flux, $\varphi$ from the left and $\psi$ from the right; the energy-resolved density matrix, in units of $1/(2\pi\hbar)$, is $f_L\varphi\varphi^\dagger+f_R\psi\psi^\dagger$, which is $-iG^<$ in the usual normalization. For a pure spinor define the readout vector $n=(\rho;\rho S,\rho P_5)/|j|$ with $\rho=\varphi^\dagger\varphi$, $S=\varphi^\dagger\beta\varphi/\rho$ and $P_5=\varphi^\dagger\beta_5\varphi/\rho$. By the Pauli identity its Lorentz norm is $n^2=1$ in the signature $(+--)$. 
For coherent one-channel scattering let $v,u$ be the normalized vectors of the left- and right-incident states. Then $u\cdot v=2/T-1$, and
\[
 (\rho_E;\sigma_E,\pi_E)=T(f_Lv+f_Ru),\qquad j_E=T(f_L-f_R),
\]
\begin{equation}\label{eq:defect} \rho_E^2-\sigma_E^2-\pi_E^2-j_E^2=4Tf_Lf_R.\end{equation}

To see this, let $X(x)=U(x)(1,0)^t$ be the forward reference state from the left face and $\Phi_{\rm L}(x)=U(x)(1,r)^t$ the physical left-incident state. Then $X^\dagger\alpha\Phi_{\rm L}=1$, and the two $\alpha$-norms are $1$ and $T$. For real scalar $V,m_S,m_P$, the conjugation $\tau_1\mathcal C$, with $\mathcal C$ complex conjugation, exchanges the two directions and preserves the other three density components, so the right-incident solution is proportional to $\tau_1\overline X$. For two normalized forward spinors the squared modulus of the $\alpha$-overlap is $(1+u\cdot v)/2$, here equal to $1/T$. Substitution into the scattering-state density matrix gives \eqref{eq:defect}; equivalently, its left side is four times the determinant of that $2\times2$ density matrix.

The defect measures mixed injection in this protocol; it is neither an independent interaction nor a general entanglement measure. In terms of the retarded Green function, with $X$ and $\Phi_{\rm L}$ as above,
\[
 G^r(x^+,x;E)=-i\Phi_{\rm L} X^\dagger,
\]
where the one-sided limit matters. Its readout $i\tr[(1,\beta,\beta_5)G^r]$ is the complex vector whose geometry is derived below, whereas the full spectral density uses both sides of the jump of the Green function. The variational identities for the Green function are those of \cite{GasparianChristenButtiker1996}.

The Green-function comparison leads naturally from a stationary carrier to its response to a clock perturbation. For a real local perturbation $H\mapsto H+\lambda O$ on a window $W$ of length $L_W$, define the complex clock $\tau_O=i\partial_\lambda\ln t$ at fixed reference planes and asymptotic channels. This is the established scattering-response clock \cite{Buttiker1983,Steinberg1995,GasparianChristenButtiker1996,Maier2026}, not a further definition of intrinsic elapsed time. For one carrier the variational identity gives $\tau_O=\int_W X^\dagger O\Phi_{\rm L}\,\dd x$, so that $\Real\tau_1=-\partial_\lambda\arg t$ and $\Imag\tau_1=\tfrac12\partial_\lambda\ln T$. For the whole interval and $O=I$ one has $\tau_g=\partial_E\arg t=\Real\tau_1$ and $\Imag\tau_1=-\tfrac12\partial_E\ln T$; the distinction between phase, dwell and conditional times is discussed in \cite{HaugeStovneng1989,Winful2004,WinfulErratum2023}. The Smith matrix and the relation between transmission phases and densities of states are established \cite{Smith1960,BrandbygeTsukada1998,Davy2021}, and related field-overlap formulas have been developed for electromagnetic scattering \cite{PatelMichielssen2021}. We use these identities directly; what is new here is a sharp matrix inequality at fixed scattering data, not a new lifetime operator.

The independent operator clocks $O=1,\beta,\beta_5$ probe the scalar potential, the scalar mass and the axial mass within one Dirac comparison. Complex Larmor and weak times are established \cite{Buttiker1983,SokolovskiBaskin1987,Steinberg1995,GasparianChristenButtiker1996}; the position-resolved comparisons of Maier et al.\ \cite{Maier2026} and the Ramsey-clock analysis of Schach and Giese \cite{SchachGiese2024} are related but distinct clock protocols, and the underlying Bloch and weak-value geometry is standard \cite{AharonovAlbertVaidman1988,Dressel2014,Farinholt2015,Ballesteros2022}. The results below resolve three independent perturbations in a common flux frame and identify their Lorentzian norms with the transmission and reflection probabilities. The mass response is conjugate to the scalar mass parameter. It has a proper-time interpretation in the classical on-shell limit, but no trajectory interpretation for a post-selected quantum state.

For this scalar comparison write $[a,b]=[0,L]$, and in massless leads let $\varphi=\Phi_{\rm L}$ and $\chi=X$. More generally, for identical massive open leads at fixed energy, $\chi$ is the solution initialized by the free lead spinor of unit positive flux, and $\varphi$ is the physical scattering solution of unit incident flux. In the fixed flux-normalized lead basis the conserved overlap is $\chi^\dagger\alpha\varphi=1$. In the interior both solutions obey the stationary equation $\alpha(-i\partial_x)\varphi=\mathsf h\varphi$ with $\mathsf h=E-V-m_S\beta-m_P\beta_5$. Perturbations are supported in the interior and leave the lead states and the reference faces fixed. Write $\langle O\rangle_\w=\chi^\dagger O\varphi$ and define the weak readouts and the weak momentum
\[
 D_\w=\frac{\langle\alpha\rangle_\w}{\langle1\rangle_\w},\qquad S_\w=\frac{\langle\beta\rangle_\w}{\langle1\rangle_\w},\qquad P_{5,\rm w}=\frac{\langle\beta_5\rangle_\w}{\langle1\rangle_\w},\qquad p_\w=\frac{\langle\alpha\,(-i\partial_x)\rangle_\w}{\langle\alpha\rangle_\w}.
\]

\begin{lemma}\label{pc:t:th:weak}
For the finite local lossless two-component Dirac model with identical open leads, fixed reference planes and independent interior perturbations,
\begin{equation}\label{pc:t:eq:weak}
 \tau_1=\int_W\frac{\dd x}{D_\w},\qquad \tau_\beta=\int_W\frac{S_\w}{D_\w}\,\dd x,\qquad \tau_{\beta_5}=\int_W\frac{P_{5,\rm w}}{D_\w}\,\dd x,
\end{equation}
and at every point
\begin{equation}\label{pc:t:eq:kin}
 D_\w^2+S_\w^2+P_{5,\rm w}^2=1,\qquad E-V=p_\w D_\w+m_SS_\w+m_PP_{5,\rm w}.
\end{equation}
With $\dd t_\w=\dd x/D_\w$, $\dd\tau_\w=S_\w\dd t_\w$ and $\dd\varsigma_\w=P_{5,\rm w}\dd t_\w$ this reads
\[
 \dd t_\w^2=\dd x^2+\dd\tau_\w^2+\dd\varsigma_\w^2,\qquad (E-V)\,\dd t_\w-m_S\,\dd\tau_\w-m_P\,\dd\varsigma_\w=p_\w\,\dd x,
\]
and the function $\mathcal W=-i\ln t$ satisfies $\delta\mathcal W=-\int(\delta V\,\dd t_\w+\delta m_S\,\dd\tau_\w+\delta m_P\,\dd\varsigma_\w)$; for massless leads $\partial_E\mathcal W=\int_a^b\dd t_\w$.

\end{lemma}
\begin{proof}
In this flux convention the local variation of the scattering matrix \cite{GasparianChristenButtiker1996} is $\delta\ln t=i\int(\chi^\dagger\delta\mathsf h\varphi)/(\chi^\dagger\alpha\varphi)\dd x$. The Pauli identity $\sum_i(\chi^\dagger\tau_i\varphi)^2=(\chi^\dagger\varphi)^2$ gives the first constraint, and the stationary equation gives the energy relation. The last statement holds because the massless lead spinors do not depend on energy.
\end{proof}

\begin{theorem}\label{pc:t:th:geom}
Let $n_\chi$ and $n_\varphi$ be the readout vectors of $\chi$ and $\varphi$. Their hyperbolic distance is constant and equal to $d_H$, and the weak readout vector is
\begin{equation}\label{pc:t:eq:geom}
 n_\w=\frac{(1;S_\w,P_{5,\rm w})}{D_\w}=\frac{n_\chi+n_\varphi+i\,n_\chi\times n_\varphi}{1+n_\chi\cdot n_\varphi}=\sqrt T\,n_{\rm mid}+i\sqrt R\,e,
\end{equation}
where $n_{\rm mid}$ is their hyperbolic midpoint, $e$ is a unit spacelike vector orthogonal to both for $R>0$, and $n_\chi\times n_\varphi$ is the Lorentzian cross product with orientation fixed by the Pauli basis. For $R=0$ the imaginary term is zero. Consequently
\[
 (\Real\dd t_\w)^2-(\Real\dd\tau_\w)^2-(\Real\dd\varsigma_\w)^2=T\,\dd x^2,\qquad (\Imag\dd t_\w)^2-(\Imag\dd\tau_\w)^2-(\Imag\dd\varsigma_\w)^2=-R\,\dd x^2,
\]
and the real and imaginary time vectors are orthogonal. Moreover $\Real\dd t_\w=\tfrac T2(n_{\chi,0}+n_{\varphi,0})\,\dd x$.
\end{theorem}
\begin{proof}
Both states are transported by the same isometries of the hyperboloid, so $n_\chi\cdot n_\varphi$ is constant. At $a$ the two spinors have fluxes $1$ and $T$ and conserved overlap $1$; hence $n_\chi\cdot n_\varphi=2/T-1$ in the common lead frame, whether or not the lead is massive. A rank-one matrix $\varphi\varphi^\dagger$ equals $\tfrac12j_\varphi(n_{\varphi,0}+n_{\varphi,1}\beta+n_{\varphi,2}\beta_5+\alpha)$, and $\varphi\chi^\dagger=\varphi\varphi^\dagger\alpha\chi\chi^\dagger/(\varphi^\dagger\alpha\chi)$. The traces of this product with $1$, $\beta$, $\beta_5$ and $\alpha$ give the middle expression of \eqref{pc:t:eq:geom}. Since $(n_\chi+n_\varphi)^2=2(1+\cosh d_H)=4/T$ and $(n_\chi\times n_\varphi)^2=1-(n_\chi\cdot n_\varphi)^2=-\sinh^2d_H$, the two parts have Lorentzian squares $T$ and $-R$.
\end{proof}

The real time density is $(\rho_\varphi+T\rho_\chi)/2$, and the flux-weighted combination of the transmitted and reflected clocks is the usual dwell reading \cite{Buttiker1983,GasparianChristenButtiker1996}. Theorem~\ref{pc:t:th:geom} has a direct consequence for the time itself.

\begin{theorem}\label{pc:t:th:light}
For a finite local lossless barrier with identical open leads and any interior window of length $L_W$,
\[
 \Real\tau_1\ge\sqrt T\,L_W,\qquad (\Real\tau_1)^2-(\Real\tau_\beta)^2-(\Real\tau_{\beta_5})^2\ge T\,L_W^2.
\]
For massless leads $\Real\tau_1$ over $[a,b]$ is the group delay $\partial_E\arg t$, which is therefore at least $\sqrt T\,L$.
\end{theorem}
\begin{proof}
By Theorem~\ref{pc:t:th:geom} the real time vector is the integral of future-directed timelike vectors of length $\sqrt T\,\dd x$. Its time component is at least its length, and by the reversed triangle inequality the length of the integral is at least the integral of the lengths. The last statement follows from $\partial_E\mathcal W=\int\dd t_\w$.
\end{proof}
With the carrier speed $v$ restored, the first inequality reads $L_W/\Real\tau_1\le v/\sqrt T$ in physical time: a lossless barrier cannot make the apparent traversal speed exceed $v/\sqrt T$. Unlike Wigner's lower bound on the phase-shift derivative \cite{Wigner1955}, this is a transmission-dependent constraint on the endpoint-calibrated clock. It is also stronger than the heuristic estimate $v/T$ obtained from an energy-velocity argument for finite photonic band-gap structures \cite{DAguanno2001}; Corollary~\ref{time:cor:normal} in Chapter~\ref{ch:optimal-times} gives its optical form and shows that it is attained. Equality in the time-component bound requires the midpoint to stay at the apex of the hyperboloid. A massless window between identical massive leads at antiresonance provides such a comparison, with $T$ equal to the squared dimensionless velocity in the free leads. Equality in the Lorentz-norm bound requires only that the midpoint keep a constant direction. The ratio $L_W/\Real\tau_1$ is a clock reading, not a signal velocity.

\begin{proposition}\label{pc:opc:clockinfo}
Let the perturbation be $\lambda f(x)O$ with real bounded $f$ supported in the window and $O=1,\beta$ or $\beta_5$. Then
\begin{equation*}
 |\partial_\lambda T|\leq2\sqrt{TR}\,\|f\|_\infty\operatorname{Re}\tau_1,
 \qquad \mathcal F_{\rm prob}\leq4\|f\|_\infty^2(\operatorname{Re}\tau_1)^2,
\end{equation*}
where $\mathcal F_{\rm prob}=(\partial_\lambda T)^2/(TR)$ is the Fisher information of a binary flux readout at $0<T<1$. At the endpoints the bounds hold as limits of regular comparisons.
\end{proposition}
\begin{proof}
Every component of the unit spacelike vector $e$ orthogonal to $n_{\rm mid}$ is bounded in absolute value by the time component of the midpoint, $|e_i|\leq n_{{\rm mid},0}$, including $i=0$; this follows by boosting a spatial unit vector out of the rest frame of the midpoint. The imaginary part of each clock density is therefore at most $\sqrt{R/T}$ times the real density of the potential clock. Varying the stationary transfer equation gives $\partial_\lambda\ln T=2\operatorname{Im}\tau_{fO}$; integration and multiplication by $T$ prove the first bound, and the Fisher information of a Bernoulli variable gives the second.
\end{proof}

\noindent\textit{Opaque rectangular barrier with massive leads.}
For the fixed-spin carrier of the scalar comparison, let $m$ be the scalar mass both in the leads and in the unperturbed interior, $p=\sqrt{E^2-m^2}$ and $\kappa=\sqrt{m^2-(E-V_0)^2}$. In the endpoint phase convention a rectangular barrier has $t=[\cosh(\kappa L)-i\Lambda\sinh(\kappa L)]^{-1}$ with $\Lambda=(E(E-V_0)-m^2)/(p\kappa)$. Differentiating with respect to the potential and to an independent interior mass gives the following opaque-limit relation.
\begin{proposition}\label{sup:b:pr:clock}
For a rectangular barrier with $E>m>0$ and $|E-V_0|<m$,
\[
 \lim_{L\to\infty}\operatorname{Re}\tau_1=\frac p{\kappa V_0},\qquad
 \lim_{L\to\infty}\frac{\operatorname{Re}\tau_\beta}{\operatorname{Re}\tau_1}=\frac{E-V_0}m.
\]
\end{proposition}
\begin{proof}
With $\Lambda$ as above, $\operatorname{Re}\tau_{\mathcal O}\to-\partial_\lambda\Lambda/(1+\Lambda^2)$. Differentiation gives $\partial_{V_0}\Lambda=-m^2V_0/(p\kappa^3)$, $\partial_m\Lambda=-m\varepsilon V_0/(p\kappa^3)$ for a mass change inside the barrier, and $1+\Lambda^2=m^2V_0^2/(p^2\kappa^2)$.
\end{proof}
The ratio is the staticity $S_{\rm ev}=(E-V_0)/m$ of the evanescent mode, the continuation of $\dd\tau/\dd t=S$ into the forbidden region. The conditional mass-clock response is therefore negative for $E<V_0<E+m$. This is a property of the calibrated response; it does not assign a reversed proper time to any trajectory.

A cap on the off-diagonal coupling also limits how fast the midpoint can approach the apex. For massless leads the endpoint radius is $\zeta=\operatorname{arcosh}(1/\sqrt T)$ and $|\eta'|\le 2|M|$. The sharp minimum under a cap alone is the saturation endpoint of the fixed-resource time problem of Chapter~\ref{ch:optimal-times}: for $mL\ge\zeta$ it equals $\sqrt R/m+\sqrt T(L-\zeta/m)$ in the piecewise-constant class, and it is attained by two endpoint layers of length $\zeta/(2m)$ separated by a massless middle. Since the joint problem of that chapter includes this case, the extremal proof is not repeated here.

The local clock has a matrix version, obtained by retaining all incident solutions at once. Let $\mathsf S$ map left and right incident amplitudes to left and right outgoing amplitudes, and let $F(x)$ be the $2N\times 2N$ matrix of all unit-flux incident solutions. Its boundary values are
\[
 F(0)=\begin{pmatrix}I&0\\r&t'\end{pmatrix},\qquad
 F(L)=\begin{pmatrix}t&r'\\0&I\end{pmatrix}.
\]
Here primes on scattering blocks label incidence from the right, not derivatives. Put $K=F^\dagger JF$ and $Q_W=\int_W F^\dagger F\,\dd x$. The matrix $K$ does not depend on position and equals $\Pi_L-\mathsf S^\dagger\Pi_L\mathsf S$, the signed port flux of Theorem~\ref{th:causal}; by the standard polar decomposition \cite{Beenakker1997}, $\operatorname{spec}K=\{+\sqrt{T_j},-\sqrt{T_j}\}_{j=1}^N$. For a scalar shift $\lambda I$ supported on $W$, varying the local equation gives
\[
 Q_W=i\mathsf S^\dagger\partial_\lambda\mathsf S,
 \qquad Q_{[0,L]}=-i\mathsf S^\dagger\partial_E\mathsf S.
\]
Indeed, $(F^\dagger J\delta F)'=-i F^\dagger\delta B F$ at fixed $E$, and the difference of the boundary terms is $\mathsf S^\dagger\delta\mathsf S$; the equality with the energy derivative uses the full interval and the fixed face calibration. In the finite bounded local model all transmission eigenvalues are positive, so $K$ is invertible.

\begin{theorem}\label{th:weighted}
For any positive semidefinite weight $D$ on the incoming port space (here a matrix weight, not the scalar motion readout in \eqref{eq:msreadouts}), in the equal-unit-speed model,
\begin{align}
 Q_W&\succeq \pm L_W K,\label{eq:qorder}\\
 \tr(D Q_W)&\ge L_W\tr|D^{1/2}KD^{1/2}|,\label{eq:weighted}\\
 \det Q_W&\ge L_W^{2N}\prod_{j=1}^N T_j.\label{eq:detres}
\end{align}
In physical units the residence matrix is a time matrix, and $L_W$ on the right becomes $L_W/v$. For the full interval, at any fixed attainable $\mathsf S$ and fixed positive definite $D$, the right side of \eqref{eq:weighted} is the infimum over local Hermitian profiles when no bound is imposed on the coupling strength or its total variation. The determinant bound is sharp in the same sense.
\end{theorem}
\begin{proof}
Write $P=F^\dagger F$. The identities $P\pm K=F^\dagger(I\pm J)F\succeq0$ give \eqref{eq:qorder}, and the congruence-and-trace argument used for \eqref{eq:causalweighted}, with $\ell$ replaced by $L_W$, gives the weighted inequality. For the determinant the argument of Theorem~\ref{th:causal} applies: $-I\preceq L_W Q_W^{-1/2}KQ_W^{-1/2}\preceq I$ for a window of positive length, and $|\det K|=\prod_j T_j$; the zero-length case is immediate. This is ordinary positive-matrix algebra \cite{HornJohnson1991}, applied to the local residence identity.

For sharpness let $D\succ0$, put $B_D=D^{1/2}KD^{1/2}$ and choose
\[
 P_*=D^{-1/2}|B_D|D^{-1/2}.
\]
The matrix $P_*$ is positive and satisfies $P_*K^{-1}P_*=K$. Hence $P_*^{-1/2} K P_*^{-1/2}$ is a Hermitian involution of signature $(N,N)$, and there is an invertible $F_*$ with $F_*^\dagger F_*=P_*$ and $F_*^\dagger JF_*=K$. Moreover $\tr(DP_*)=\tr|B_D|$ and $\det P_*=|\det K|$. Both $F_* F(0)^{-1}$ and $F(L)F_*^{-1}$ are $J$-unitary. Join the initial frame to $F_*$, and $F_*$ to the final frame, along smooth paths in the connected group $U(N,N)$ within layers of width $\epsilon$ at the two ends, and use the constant frame $F_*$ in between. The generator $G=F'F^{-1}$ satisfies $G^\dagger J+JG=0$, so $B=E_0 I+iJG$ is Hermitian and realizes the path at the prescribed energy $E_0$; it is a fixed, energy-independent potential chosen at $E_0$, not an energy-dependent effective Hamiltonian. Free generators at the faces can be matched within the shrinking layers. Compressing the bounded frame path into these layers gives $Q_{[0,L]}\to LP_*$ with the original $F(0)$ and $F(L)$, and hence with the same scattering matrix at $E_0$. The required coupling strengths need not stay bounded as $\epsilon\to0$. This proves both infima. For semidefinite weights the inequality follows without an inverse, or by continuity from positive weights.
\end{proof}
For a normalized coherent incident vector $a$, the rank-one weight gives the elementary flux bound $a^\dagger Q_Wa\ge L_W|a^\dagger Ka|$. For a general density operator the trace norm retains the contributions of both signs of the flux; it is not merely the absolute value of the mean flux. The choice $D=I/(2N)$ gives the mean over all incident ports. An additional exact calibration check is $\tr(K^{-1}Q_W)=0$, since $K^{-1}P=F^{-1}JF$ pointwise and $\tr J=0$. The weighted bound uses only calibrated scattering data and the incident preparation, and its sharpness states exactly what can be inferred from those data alone; it does not impose a common lower bound on every proper-delay eigenvalue. Mathematically it is positive-matrix and flux algebra applied to the Smith matrix, with the fixed-scattering realization supplying the extremal statement.

The single-channel two-port case shows which parts of the complex response enter the time bound. For $N=1$ the determinant of the transfer matrix does not depend on $E$ or on a common scalar shift, so the relative phase of the two transmissions is constant under the clock derivative. After a fixed rephasing of the ports we may write, locally at $0<T<1$,
\[
 \mathsf S=e^{i\varphi}\begin{pmatrix}
 i\sqrt R e^{i\theta}&\sqrt T\\\sqrt T&i\sqrt R e^{-i\theta}
 \end{pmatrix}.
\]
where $\varphi$ is the calibrated transmission phase and $2\theta$ the difference of the two reflection phases. Direct differentiation gives, with $q=E$ on the full interval or $q=\lambda$ for the scalar clock,
\[
 \det Q_W=(\partial_q\varphi)^2-
 \frac{(\partial_q T)^2}{4TR}-R(\partial_q\theta)^2.
\]
The trace is $2\partial_E\varphi$ or $-2\partial_\lambda\varphi$, respectively, and positivity fixes the sign of the clock. The matrix theorem therefore strengthens the scalar inequality as follows.
\begin{proposition}\label{th:slope}
For $0<T<1$ and a scalar window clock of length $L_W$,
\begin{equation}\label{eq:slope}
 \frac{(\Real\tau_1[W])^2}{T}-\frac{(\Imag\tau_1[W])^2}{R}
 \ge L_W^2+\frac{R}{T}(\partial_\lambda\theta)^2,
 \qquad \Real\tau_1[W]\ge\sqrt T L_W.
\end{equation}
For the entire interval, in physical units ($\omega=E/\hbar$),
\begin{equation}\label{eq:strongscalar}
 \tau_g^2\ge T\frac{L^2}{v^2}
 +\frac{(\partial_\omega|t|)^2}{R}+R(\partial_\omega\theta)^2.
\end{equation}
At $R=0$, where the reflection phases are undefined, the regular matrix inequality \eqref{eq:detres} applies instead.
\end{proposition}
The proposition follows from \eqref{eq:detres} and the preceding calculation. The distinction between phase and dwell times for relativistic carriers was studied in \cite{Winful2004,WinfulErratum2023}; the bound here uses the massless lead calibration, both reflection phases and the full residence determinant. The first two terms on the right of \eqref{eq:strongscalar} are those of the scalar clock comparison, and the matrix determinant contributes the third, which measures the cost of changing the difference of the reflection phases. The statement concerns a specified face-to-face clock, not the time of a classical trajectory or an independently defined signal-front speed: phase delays shorter than free propagation are compatible with relativistic causality of the signal front, as established for Dirac propagation and, more recently, for relativistic fields with background potentials \cite{DiracCausality2023,AlkhateebMatzkin2025}. One application concerns gate control. For unit gate efficiency the fixed-energy transmission swing in volts per decade is $\hbar\ln10/(2|e\Imag\tau_1|)$, which falls below the thermionic value when $|\Imag\tau_1|>\hbar/(2k_BT_{\rm therm})$, about $12.7$~fs at 300~K. This is not the measured subthreshold current swing of a tunnel field-effect transistor, which also involves occupations, the density of modes and electrostatics \cite{SeabaughZhang2010,IonescuRiel2011}; and the gain--phase relation requires a specified subtraction of free flight and a minimum-phase response \cite{Bode1945}.

\begin{corollary}\label{th:delay}
For the coherent equal-speed $N$-channel system \eqref{eq:multi},
\begin{equation}\label{eq:delay} \partial_E\arg\det t\ge L\sum_{n=1}^N\sqrt{T_n}.\end{equation}
In physical units $\hbar\partial_E\arg\det t\ge (L/v)\sum_n\sqrt{T_n}$. At fixed scattering matrix the bound is the infimum over unrestricted local profiles.
\end{corollary}
\begin{proof}
Apply \eqref{eq:weighted} with $D=I$. The two-port trace relation \cite{BrandbygeTsukada1998,Davy2021}, or the block determinant identity, expresses $\tr Q$ as the sum of the phase derivatives of the two transmission determinants. In this model the phase of $\det U$ does not depend on energy, because the two directional sectors have equal size and speed, so the two derivatives coincide and $\tr Q=2\partial_E\arg\det t$. Sharpness follows from Theorem~\ref{th:weighted}.
\end{proof}
The bound concerns a sum; it is not a bound on individual proper-delay eigenvalues. The statistics of transmission delays are studied in \cite{Schomerus2001}. Transmission zeros and channel thresholds have important effects on delay and transport \cite{Joshi2024}, but they are absent from the finite, all-open local Hamiltonian considered here, and energy-dependent elimination or unequal velocities change the derivative of the generator. What is new is the quantitative lower bound and its optimality at fixed scattering, not the established trace identity for the transmission phase.

Corollary~\ref{th:delay} also follows from a pointwise argument. For the local transmission response on $[a,b]=[0,L]$, write $\alpha=J$ for the matrix current, and let $X(x)=U(x)\binom I0$ and $\Phi(x)=U(x)\binom Ir$ be the $2N\times N$ matrices of the free right-moving solutions at $a$ and of the scattering solutions, respectively.

\begin{lemma}\label{time:lem:identity}
$t^{-1}\partial_Et=i\int_a^bX^\dagger\Phi\,\dd x$, and therefore $\partial_E\arg\det t=\int_a^b\Real\tr(X^\dagger\Phi)\,\dd x$.
\end{lemma}
\begin{proof}
Differentiate $U(b)\binom Ir=\binom t0$ in $E$. Since $\partial_EU(b)=\int U(b,x)\,i\alpha\,U(x)\,\dd x$, this gives
\[
 \int U(b,x)\,i\alpha\,\Phi(x)\,\dd x+U(b)\binom0{\partial_Er}=\binom{\partial_Et}0.
\]
Multiply on the left by $X(b)^\dagger\alpha$. The second term drops, since $X(b)^\dagger\alpha U(b)\binom0I=(I\ 0)\,\alpha\binom0I=0$, and pseudo-unitarity of $U(b,x)$ gives $X(b)^\dagger\alpha U(b,x)=X(x)^\dagger\alpha$. On the right, $X(b)^\dagger\alpha\binom{\partial t}0=U_{11}(b)^\dagger\partial_Et$, and $U_{11}(b)^\dagger=t^{-1}$ because $U^{-1}=\alpha U^\dagger\alpha$ and $t$ is the Schur complement of $U_{22}$. Hence $t^{-1}\partial_Et=i\int X^\dagger\Phi\,\dd x$, and taking the trace and the imaginary part gives the second statement.
\end{proof}

\begin{lemma}\label{time:lem:pointwise}
At every $x$, $\Real\tr(X^\dagger\Phi)\ge\sum_n\sqrt{T_n}$.
\end{lemma}
\begin{proof}
Every element of $U(N,N)$ has the Cartan decomposition
\[
 U(x)=\begin{pmatrix}u_1&0\\0&u_2\end{pmatrix}
 \begin{pmatrix}\cosh D&\sinh D\\ \sinh D&\cosh D\end{pmatrix}
 \begin{pmatrix}v_1&0\\0&v_2\end{pmatrix},
\]
with unitary $u_i,v_i$ and $D=\operatorname{diag}(\eta_1,\dots,\eta_N)\ge0$; this is the polar decomposition of \cite{MelloPereyraKumar1988}. The blocks of $U^\dagger U$ include $v_1^\dagger\cosh2D\,v_1$ and $v_1^\dagger\sinh2D\,v_2$, so
\[
 \Real\tr(X^\dagger\Phi)=\sum_k\cosh2\eta_k+\Real\tr\bigl(\sinh2D\;v_2rv_1^\dagger\bigr).
\]
The singular values of $v_2rv_1^\dagger$ are those of $r$, namely $\rho_n=\sqrt{1-T_n}$. By von Neumann's trace inequality \cite{vonNeumann1937,Mirsky1975} the last term is at least $-\sum_k\sinh(2\eta_{(k)})\rho_{(k)}$, with both sequences in decreasing order. Each resulting term satisfies $\cosh y-\rho\sinh y\ge\sqrt{1-\rho^2}$, with equality at $\tanh y=\rho$, and summation gives $\sum_n\sqrt{1-\rho_n^2}=\sum_n\sqrt{T_n}$.
\end{proof}

The two lemmas give a second proof of Corollary~\ref{th:delay}, though not of the stronger weighted matrix statement. In physical energy $E_{\rm phys}$, with $Q^{\rm time}=-i\hbar\mathsf S^\dagger\partial_{E_{\rm phys}}\mathsf S$, the calibrated density of states of the finite region in this massless all-open model is $\nu(E_{\rm phys})=\tr Q^{\rm time}/(2\pi\hbar)$; the boundary correction to the density-of-states relation vanishes for energy-independent lead spinors \cite{Friedel1952,BirmanKrein1962,Texier2016}. Consequently
\[
 \nu(E_{\rm phys})\ge\frac{L}{\pi\hbar v}\sum_j\sqrt{T_j},\qquad
 G=\frac{e^2}{h}\sum_j T_j\le\frac{e^2v}{2L}\nu(E_{\rm phys}).
\]
The density-of-states identity and the Landauer formula are established; the estimates follow from the calibrated time bound and $T_j\le\sqrt{T_j}$. Numerically, the integrated density of incident states agrees with the Smith trace to eight digits in natural units. The same computations find 21 violations, among 7535 sampled transmission eigenchannels, of the channelwise estimate $\partial_E\arg(u_j^\dagger tv_j)\ge L\sqrt{T_j}$, with ratios as low as $-21$, and one violation in 4978 systems of the replacement of $\sum_j\sqrt{T_j}$ by $N\sqrt{\overline T}$. These tests (Appendix~\ref{app:numerical}) do not establish a frequency of violations; they illustrate the difference between the total bound and the eigenchannel decomposition of the density of states \cite{Davy2015}. The estimates assume equal velocities; unequal speeds require the weighted analysis below and in Chapter~\ref{ch:optimal-times}.

The local identity also shows what changes when the channels have unequal characteristic speeds. In the flux frame, with $\hbar=1$, write $F'=iJ(EW-V)F$, where
\begin{equation}\label{eq:unequalspeed}
 W=\diag(W_+,W_-)\succ0,\qquad V=\begin{pmatrix}V_+&M^\dagger\\M&V_-\end{pmatrix}=V^\dagger.
\end{equation}
$W_\pm$ are fixed inverse-velocity matrices and $M$ is the flux-normalized coupling, denoted $C$ in the unequal-speed notation above. For an energy-independent device, differentiation gives $Q=\int_0^L F^\dagger W F\dd x$, and with $\gamma=\|W^{-1/2}JW^{-1/2}\|_{\op}^{-1}$ the local order argument gives $Q\succeq\pm L\gamma K$. The relevant norm is that of the energy derivative of the propagation generator, not the unweighted equal-speed norm. With $X_0=\Pi_L+\mathsf S^\dagger\Pi_L\mathsf S-I$, the boundary frames satisfy
\begin{equation}\label{eq:endpointidentities}
 F(0)^\dagger F(0)=I+X_0,\qquad F(L)^\dagger F(L)=I-X_0,
 \qquad KX_0=-X_0K,\quad K^2+X_0^2=I.
\end{equation}
These relations follow from the two-projection identities in the fixed basis of incoming and outgoing ports, and they supply the boundary data for the variational problems of later chapters. The equality constructions of Theorem~\ref{th:weighted} apply to equal speeds and unrestricted local Hermitian profiles; they are not an optimization theorem for a given material with unequal speeds.

The local model also describes optical gratings \cite{KogelnikShank1972,Erdogan1997}, and optical delay eigenstates have established antecedents \cite{FanKahn2005,CarpenterEggletonSchroder2015}. Testing the matrix bounds requires both propagation directions, calibrated reference planes and their frequency-dependent transformations: neither the transmitted intensity nor a single phase derivative determines the full residence matrix.

The roles of the three comparisons are now distinct. The calibrated scattering matrix fixes the flux matrix, the time response constrains the local residence, and the directional coupling controls how the transmission eigenvalues change. The infimum at fixed scattering can be approached by compressing the required interaction into boundary layers, but the coupling strength may diverge in that limit. The open question is therefore not whether the time inequality is sharp in a relaxed class, but how much finite coupling is needed to produce a specified record. Chapter~\ref{ch:sharp-transmission} determines the complete transmission interval and the role of material ordering at fixed integrated resources. Chapter~\ref{ch:spectral-resources} then uses the full probability spectrum to infer squared coupling resources, and Chapters~\ref{ch:optimal-times} and~\ref{ch:calibrated-realizability} study sharp time bounds and the realization of complete calibrated records.
%% ===== end chapter01.tex =====
%% ===== chapter02.tex =====
\chapter{Sharp Transmission Bounds and Material Ordering}\label{ch:sharp-transmission}

The preceding chapter showed how a local current and a calibrated scattering record constrain residence. This chapter turns to a different extremal problem: given the material resources available at a fixed energy, which transmission records can a local carrier actually produce? We first separate the eigenvalue attenuation of a positive transfer from the singular attenuation measured in the leads. We then determine the complete transmission intervals under two integrated resources and under a finite forbidden-gap constraint, and solve a finite-layer ordering problem. The same geometry finally gives an unconditional residence envelope and a spatial response bound for transmission. The usual transfer parametrization and the general transmission inequalities are prerequisites; no new microscopic dynamics is claimed. Each construction keeps its physical assumptions explicit, so that a result proved in a positive cone is not mistaken for a bound on arbitrary coherent scatterers.

\section{Positive Transfer Geometry and Directional Budgets}\label{pc:tun2:intro}\label{pc:b:sec:mismatch}
We use the equal-speed Dirac convention of Section~\ref{sec:local-dynamics} with $\hbar=v=1$. The endpoints $a,b$ delimit the interaction region of length $L=b-a$ (translated to $[0,L]$ when convenient), and all lead energies refer to the same face calibration. Mass and energy parameters in the spatial generator are divided by $\hbar v$, and residence lengths become times on division by $v$. Unless stated otherwise, $t_{\rm tr}$ is the transmission amplitude, $T=|t_{\rm tr}|^2$ and $R=1-T$. In this chapter $P,Q$ denote scalar propagation budgets rather than the time matrix of Chapter~\ref{ch:causal-transport}, and the mass coordinate $t(x)$ introduced below is not a time. On the auxiliary flux hyperboloid we use the bilinear form of signature $(+--)$, so that $n\cdot n'=\cosh d_H(n,n')$ for future unit vectors. In the scalar scattering comparison $\mathcal M=\sinh^2(d_H/2)=R/T$, and the measured singular exponent comparing the two transmitted-carrier references is $\zeta=d_H/2$. This is a specialization of the shared relative mismatch, not a new dynamical assumption.

In a fixed spin sector we take $\alpha=\tau_3$, $\beta=\tau_1$, $\beta_5=\tau_2$; the other spin is calibrated separately. With $M=m_S+im_P$ and $\varepsilon=E-V$, the Dirac equation reads
\begin{equation}\label{pc:b:eq:gen}
 \varphi'=(i\varepsilon\tau_3+m_S\tau_2-m_P\tau_1)\varphi.
\end{equation}
The readouts satisfy $D^2+S^2+P_5^2=1$. At positive flux $j=\rho D$, with $\rho=\varphi^\dagger\varphi$, the unit flux vector is $n=(1;S,P_5)/D$ and its radial distance is $\eta=\arcosh(1/D)$. Either the logarithmic norm bound \cite{Soderlind2006,BoonsermVisser2008,Visser1999} or the identity $\rho'=2\rho(m_SP_5-m_PS)$ gives
\begin{equation}\label{pc:b:lem:rate}
 |\eta(x_2)-\eta(x_1)|\leq2\int_{x_1}^{x_2}|M|\dd x.
\end{equation}
Scalar potentials and compact rotations leave the radius unchanged. Identical free leads of mass $m_{\rm lead}$ have rapidity $s_f=\artanh(m_{\rm lead}/E)$ for $E>m_{\rm lead}$, and the standard massless $L^1$ bound extends to
\begin{equation}\label{pc:b:eq:floor}
 T\geq\sech^2\left(\int_a^b|M|\dd x+s_f\right).
\end{equation}
Indeed, the hyperbolic triangle inequality adds the two free radii to the radial variation in \eqref{pc:b:lem:rate}. When arbitrary compact interface rotations are allowed, a constant midgap mass slab framed by $e^{-i\pi\alpha/4}$ at both ends saturates the bound \cite{BoonsermThesis2009}. For an arbitrary constant reference $n_*$, let $K=(\varepsilon;m_S,m_P)$, $K_f=(E;m_{\rm lead},0)$ and $n_f=K_f/\sqrt{K_f^2}$. The $SU(1,1)$ generator fixes $K$ \cite{SanchezSoto2012}, and a transported reference $n_*$ moves with speed $2\sqrt{(K\cdot n_*)^2-K^2}$. Thus
\begin{equation}\label{pc:b:eq:family}
 T\geq\sech^2\left[d_H(n_*,n_f)+\int\sqrt{(K\cdot n_*)^2-K^2}\dd x\right].
\end{equation}
For a uniform region the matrix exponential gives
\[
 \frac RT=\frac{(K\cdot K_f)^2-K^2K_f^2}{K_f^2 K^2}\sin^2(\sqrt{K^2}L),
\]
continued analytically to $K^2\le0$. A fixed $SU(1,1)$ change of comparison transforms the coupling vector and the leads together and leaves $T$ unchanged.

For real positive mass with $|\varepsilon|\le m$ and no additional compact interfaces, we use the real generator and the calibrated transfer
\[
 G=\begin{pmatrix}0&m+\varepsilon\\m-\varepsilon&0\end{pmatrix},\qquad U_f=D_fUD_f^{-1},\quad D_f=\operatorname{diag}(e^{-s_f/2},e^{s_f/2}).
\]
Write $a_f=e^{-s_f}(m+\varepsilon)$, $b_f=e^{s_f}(m-\varepsilon)$ and $\zeta=\ln\|U_f\|_2$, so that $T=\sech^2\zeta$. For $U_f=(u_{ij})$ of determinant one,
\begin{equation}\label{pc:tun2:matrixT}
 T^{-1}=\tfrac14[(u_{11}+u_{22})^2+(u_{12}-u_{21})^2]=1+\tfrac14[(u_{12}+u_{21})^2+(u_{11}-u_{22})^2].
\end{equation}
Applied to the periodically extended positive generator, the Lyapunov bound for cooperative systems \cite[Theorem II.6(i)]{Mierczynski2014} gives $\Lambda\ge I=\int\sqrt{m^2-\varepsilon^2}\dd x$, where $\cosh\Lambda=\tr U/2$. Since $\zeta\ge\Lambda$, it follows that $T\le\sech^2 I$. The same argument for the real Schr\"odinger system gives $I=\int\sqrt{2m(V-E)}\dd x/\hbar$ when $V\ge E$. Critical layers follow by continuity, and the matched constant Dirac direction attains the ceiling. This lower estimate of the Perron exponent is thus an instance of the established cooperative-system bound, not a new inequality. The identities below quantify its directional excess and distinguish it from the calibrated singular exponent.

\noindent\textit{Positive attenuation budgets.}\label{pc:tun2:budgetsec}

Assume throughout the interior that $m_P=0$, $m>0$ and $|\varepsilon|<m$, with no extra rotation interfaces. Define
\[
 \kappa=\sqrt{m^2-\varepsilon^2},\quad \lambda=\artanh(\varepsilon/m),\quad
 I=\int\kappa\dd x,\quad I_m=\int m\dd x,\quad I_\varepsilon=\int\varepsilon\dd x,
\]
\[
 H=\sqrt{I_m^2-I_\varepsilon^2},\quad
 \lambda_0=\artanh(I_\varepsilon/I_m),\quad
 J_f=\int\kappa\cosh(\lambda-s_f)\dd x
     =I_m\cosh s_f-I_\varepsilon\sinh s_f.
\]
Integrals without displayed endpoints are taken over $[a,b]$. At critical layers, $|\varepsilon|=m$, the formulas written in terms of $m$ and $\varepsilon$ have continuous limits. The positive transfer has determinant one and largest eigenvalue $e^\Lambda$ with $\cosh\Lambda=\tfrac12\operatorname{tr}U$. For the positive Perron solution, with $\omega=\ln(v_1/v_2)$,
\[
 \omega'=2\kappa\sinh(\lambda-\omega),\qquad
 (\ln\sqrt{v_1v_2})'=\kappa\cosh(\lambda-\omega),\qquad \omega(a)=\omega(b).
\]
Integration gives the attenuation budget
\begin{align}
 \Lambda-I&=2\int\kappa\sinh^2\frac{\lambda-\omega}{2}\dd x,\label{pc:tun2:bulk1}\\
 H-\Lambda&=2\int\kappa\cosh(\lambda-\omega)\sinh^2\frac{\omega-\lambda_0}{2}\dd x.\label{pc:tun2:bulk2}
\end{align}
The mixed hyperbolic term omitted from the second line is a derivative of $\cosh(\omega-\lambda_0)$ and therefore integrates to zero.

Equation \eqref{pc:tun2:matrixT} now splits the reflected-to-transmitted flux ratio into a part fixed by the eigenvalues and a part that the eigenvalues do not contain:
\begin{equation}\label{pc:tun2:decomp}
 \frac RT=\sinh^2\Lambda+\frac14(u_{12}-u_{21})^2.
\end{equation}
The last term vanishes precisely when $U_f$ is symmetric. It is a property of the whole transfer in the specified lead comparison, not a local interface probability; in particular, moving the cut of a cyclic layered structure preserves $\Lambda$ but can change the second term. Since $\zeta\geq\Lambda$, replacing the measured scattering exponent by an eigenvalue exponent without checking the comparison is in general incorrect.

The singular exponent $\zeta$ also has an exact positive budget. Consider a doubled auxiliary propagation: the generator $G_f=D_fGD_f^{-1}$ followed by its transpose in reverse order. Its transfer is $U_f^{\mathsf T}U_f$, whose Perron exponent is $2\zeta$. The local coupling direction is $\lambda-s_f$ on the first half and, on the second half, the negative of that function in reverse order; call the resulting direction $\lambda_d$. The integrated coupling of the doubled problem is purely symmetric with norm $2J_f$. With $\omega_d$ the periodic positive Perron direction of this auxiliary problem, applying \eqref{pc:tun2:bulk1}--\eqref{pc:tun2:bulk2} and dividing by two yields
\begin{align*}
 \zeta-I&=\int_{\rm double}\kappa\sinh^2\frac{\lambda_d-\omega_d}{2}\dd x,\\
 J_f-\zeta&=\int_{\rm double}\kappa\cosh(\lambda_d-\omega_d)\sinh^2\frac{\omega_d}{2}\dd x.
\end{align*}
Consequently,
\begin{equation}\label{pc:tun2:complete}
 I\leq\Lambda\leq\zeta\leq J_f,\qquad
 J_f-I=(\Lambda-I)+(\zeta-\Lambda)+(J_f-\zeta).
\end{equation}
Although $I\leq\Lambda\leq H\leq J_f$, there is no general ordering between $H$ and $\zeta$. The three nonnegative differences in \eqref{pc:tun2:complete} are, in order, the internal direction mismatch, the excess required by the lead comparison and the unused part of the lead-calibrated budget. Converting the budget into fluxes requires the nonlinear readout \eqref{pc:tun2:decomp}.

For strictly forbidden profiles the even part of the ordered expansion gives
\begin{equation}\label{pc:b:eq:series}
 \cosh\Lambda=\sum_{k\ge0}\int_{x_1>\cdots>x_{2k}}\prod_i\kappa(x_i)\cosh\!\left(\sum_i(-1)^{i+1}\lambda(x_i)\right)\dd^{2k}x.
\end{equation}
since the product of two off-diagonal matrices is diagonal. Retaining the second-order excess and using $\cosh w-1\ge w^2/2$ gives
\[
 T\le\left[\cosh I+\int_{x>y}\kappa(x)\kappa(y)(\cosh[\lambda(x)-\lambda(y)]-1)\dd x\dd y\right]^{-2}
 \le\left[\cosh I+\tfrac12 I^2\Var_\kappa\lambda\right]^{-2}.
\]
The odd part of the expansion similarly gives $(u_{12}+u_{21})/2\ge J_f+\sinh I-I$, so that
\[
 \sech^2 J_f\le T\le [1+(J_f+\sinh I-I)^2]^{-1}\le[\cosh^2 I+J_f^2-I^2]^{-1}.
\]
With only $J_f$ fixed, the bounds $\sech^2J_f\le T\le(1+J_f^2)^{-1}$ are sharp, attained by a matched boost and by a single shear respectively. If $\lambda\in[\lambda_-,\lambda_+]$ and $d_f=\operatorname{dist}(s_f,[\lambda_-,\lambda_+])$, the right and left Perron ratios of $U_f$ are separated by the two invariant projective cones. Writing $U_f=\cosh\Lambda\,1+\sinh\Lambda\,L$, this implies $|L_{12}-L_{21}|\ge2\sinh d_f$ and hence $T\le[1+\cosh^2d_f\sinh^2 I]^{-1}$, attained by the constant direction closest to $s_f$.

\section{Exact Transmission Intervals and Finite Forbidden Gaps}\label{pc:tun2:fixed}
The singular-value optimization below differs from the usual spectral-radius objective of positive bilinear control \cite{FainshilMargaliot2012,HochmaMargaliot2016}. Its two independent off-diagonal resources are
\begin{equation*}
 P=\min\!\left\{e^{-s_f}(I_m+I_\varepsilon),e^{s_f}(I_m-I_\varepsilon)\right\},\quad
 Q=\max\!\left\{e^{-s_f}(I_m+I_\varepsilon),e^{s_f}(I_m-I_\varepsilon)\right\}.
\end{equation*}
Here $P$ and $Q$ are scalar propagation budgets, neither the pseudoscalar readout $P_5$ nor an energy charge. We assume $a_f,b_f\geq0$. Critical layers are allowed, so either coefficient may vanish, but there are no separate compact interface rotations. Equivalently, the nonnegative controls are described by $\dd t=m\dd x$ and $f=\varepsilon/m\in[-1,1]$: at fixed $m(x)>0$ the interval has length $I_m$ in this coordinate, and $I_\varepsilon$ fixes the weighted mean of $f$.

\begin{theorem}\label{pc:th:fixedPQ}
Define
\[
 d=\frac{Q-P}{1+\sqrt{1+P(Q-P)}},\qquad
 \Delta_*=\max(0,Q-P-QP^2/4).
\]
Then the attainable range of $T$ is
\begin{equation}\label{pc:tun2:sharpPQ}
 \begin{aligned}
 T_{\min}&=\sech^2\big[P\sqrt{1+d^2}+\arsinh d\big],\\
 T_{\max}&=\big[(1+PQ/2)^2+\Delta_*^2/4\big]^{-1}.
 \end{aligned}
\end{equation}
Both endpoints have explicit constructions. If the profiles are required to be strictly forbidden, or smooth with fixed integrals in the interior of the allowed set, the endpoints are the infimum and supremum approached by regular profiles. If one budget vanishes, the whole transfer is a shear and both expressions reduce to $(1+Q^2/4)^{-1}$; the case $P=Q=0$ is the identity. Interchanging the two integrated coefficients amounts to conjugation by the component exchange and leaves $T$ unchanged.
\end{theorem}
\begin{proof}
\textit{Minimum.} Relabel the components so that $\int a_f\dd x=P$ and $\int b_f\dd x=Q$, and write a positive vector in the calibrated frame as $v=\|v\|(\cos\vartheta,\sin\vartheta)$. With $r(\vartheta)=\sin\vartheta\cos\vartheta$, its logarithmic growth rate is $(a_f+b_f)r$ and its direction obeys $\vartheta'=b_f\cos^2\vartheta-a_f\sin^2\vartheta$. Since the matrix is positive, its norm is attained on a positive maximal singular vector. Put $z_0=\sqrt{1+d^2}$, $p=z_0/2$, $q_0=1/(2z_0)$ and choose a nondecreasing function $F$ with
\[
 F'(\vartheta)=\max\{0,(r(\vartheta)-q_0)/\cos^2\vartheta\}.
\]
The inequality
\[
 (a_f+b_f)r\leq pa_f+q_0 b_f+F'\vartheta'
\]
holds coefficient by coefficient. For the $b_f$ coefficient it is the definition of $F'$. For the $a_f$ coefficient where $F'\neq0$, the substitution $z=\tan\vartheta$ reduces it to $z-q_0z^2\leq p$; elsewhere $r\leq1/2\leq p$. The support of $F'$ is $z\in(z_0-d,z_0+d)$, and its total increment is $\arsinh d-d/z_0$, the integral of $z/(1+z^2)-q_0$ over that interval. Thus
\[
 \zeta\leq pP+q_0Q+\arsinh d-d/z_0=Pz_0+\arsinh d,
 \qquad Q=P(1+d^2)+2d.
\]
For equality, use the lower shear $L(d)=\bigl(\begin{smallmatrix}1&0\\d&1\end{smallmatrix}\bigr)$ at each end and the middle transfer
\begin{equation*}
 U_f=L(d)\exp\begin{pmatrix}0&P\\P(1+d^2)&0\end{pmatrix}L(d).
\end{equation*}
The first shear moves the component ratio $z=v_2/v_1$ from $z_0-d$ to $z_0$, the middle evolution holds it there, and the last shear moves it to $z_0+d$. This path saturates both the coefficient inequalities and the bound on the total increment. Its resources are exactly $P$ and $Q$; for any given $m(x)$ the physical layer lengths follow from their increments of $t=\int m\dd x$. The argument therefore proves global maximal singular growth, not merely optimality within a three-layer ansatz.

\textit{Maximum.} The ordered expansion gives $\operatorname{tr}U_f=2+PQ+Y$ with $Y\geq0$. The third-order term of $u_{12}$ is $\int b_f A(x)[P-A(x)]\dd x$ with $A(x)=\int_a^x a_f\dd y$, and is therefore at most $QP^2/4$. An odd word of length $2n+1$ that begins and ends with $a_f$ is bounded by $P$ times either of the two alternating even words of length $2n$, obtained by deleting one end and integrating it out. Averaging the two estimates and summing over $n\geq2$ gives
\[
 u_{12}\leq P+QP^2/4+PY/2,\qquad u_{21}\geq Q.
\]
By \eqref{pc:tun2:matrixT} it follows that
\[
 4/T\geq (2+PQ+Y)^2+\big[\max(0,\Delta_*-PY/2)\big]^2.
\]
The right side increases with $Y\geq0$: where its second term is active, the derivative is at least $2(2+PQ)-P\Delta_*>0$. For saturation let $U_+(p)=\bigl(\begin{smallmatrix}1&p\\0&1\end{smallmatrix}\bigr)$ and $U_-(q)=\bigl(\begin{smallmatrix}1&0\\q&1\end{smallmatrix}\bigr)$, and use $U_f=U_+(x)U_-(Q)U_+(P-x)$ with $0\leq x\leq P$. Its trace is $2+PQ$ and $u_{12}-u_{21}=P+Qx(P-x)-Q$. Choosing $x$ as a root of $Qx(P-x)=Q-P$ if one exists, and $x=P/2$ otherwise, attains $\Delta_*$ in absolute value. All three layers are critical; no strictly forbidden bulk layer is needed. Finally, the control set in the mass coordinate with fixed weighted integral is convex, so interpolation between the saturating controls gives a continuous family of transfers and hence every intermediate value of $T$ in \eqref{pc:tun2:sharpPQ}.
\end{proof}

At $P=Q$ the attainable interval is $\sech^2P\le T\le(1+P^2/2)^{-2}$: the same resource yields exponential or algebraic attenuation, depending on how it is ordered.

\noindent\textit{Finite forbidden gaps and lead matching.}
The extrema above may use critical layers. To exclude them, impose the additional local constraint $|\varepsilon(x)|\leq q m(x)$ with $0\leq q<1$. Set $k_q=\sqrt{1-q^2}$, keep $I_m$ and the identical lead comparison fixed, and for the moment leave $I_\varepsilon$ unconstrained.

\begin{proposition}\label{pc:th:finitegap}
The complete sharp range is
\begin{equation}\label{pc:tun2:gapmax}
 T_{\max}=\left[1+\frac{(\cosh s_f-q\sinh s_f)^2}{k_q^2}\sinh^2(k_qI_m)\right]^{-1},
\end{equation}
attained by $f=+q$ everywhere, and
\begin{equation}\label{pc:tun2:gapmin}
 T_{\min}=\sech^2 Z_q(I_m),\qquad
 Z_q(I_m)=\begin{cases}
 \arsinh[(j_q/k_q)\sinh(k_q I_m)],& I_m\leq I_*,\\
 I_m-I_*+\arsinh(\sqrt{j_q^2-1}/q),& I_m\geq I_*,
 \end{cases}
\end{equation}
where $j_q=\cosh s_f+q\sinh s_f$ and, for $q>0$ and $s_f>0$,
\begin{equation}\label{pc:tun2:threshold}
 I_*=k_q^{-1}\arsinh\left(\frac{k_q\sqrt{j_q^2-1}}{qj_q}\right).
\end{equation}
For $s_f=0$, $Z_q=I_m$ is attained by $f=0$. For $q=0$, $f=0$ is the only control and both extremes equal $[1+\cosh^2s_f\sinh^2 I_m]^{-1}$. In these limiting cases the explicit values replace the singular-looking threshold expressions.
\end{proposition}
\begin{proof}
\textit{Ceiling.} Work first in the uncalibrated mass coordinate with generator $G_t(f)=\bigl(\begin{smallmatrix}0&1+f\\1-f&0\end{smallmatrix}\bigr)$. In each odd ordered term of $U_{12}+U_{21}$ the integrand is multi-affine in the individual $f_i\in[-q,q]$ and is therefore minimized at vertices, where it equals $2k_q^{2n+1}\cosh(\sum_i(-1)^{i+1}\lambda_i)$ with $\lambda_i=\pm\artanh q$. An odd alternating sum of these rapidities has absolute value at least $\artanh q$. Hence $U_{12}+U_{21}\geq2\sinh(k_q I_m)/k_q$, with equality for the constant vertex control. For the entry $U_{21}$ alone, compare an arbitrary forward first column $v$ with the remaining constant $+q$ transfer. By the invariant cone of the projective equation started from $(1,0)$, the ratio $v_2/v_1$ is at most $\sqrt{(1+q)/(1-q)}$, while the second row $w^{\mathsf T}$ of the remaining constant transfer has $w_1/w_2\leq\sqrt{(1-q)/(1+q)}$. Consequently $w_1v_2-w_2v_1\leq0$. In this entry the Duhamel difference between the arbitrary transfer and the constant $+q$ transfer is the integral of $(f-q)(w_1v_2-w_2v_1)$, which is nonnegative, so $U_{21}\geq(1-q)\sinh(k_q I_m)/k_q$. Since $s_f\geq0$, combining the two bounds in $u_{12}+u_{21}=e^{-s_f}(U_{12}+U_{21})+(e^{s_f}-e^{-s_f})U_{21}$ proves \eqref{pc:tun2:gapmax}; the constant control attains it because its diagonal entries are equal.

\textit{Floor.} For a positive vector let $z=v_2/v_1$ in the uncalibrated frame. In the mass coordinate
\[
 \dot z=1-z^2-f(1+z^2)\leq F_q(z)=(1+q)-(1-q)z^2,
 \qquad \frac{\dd}{\dd t}\ln\|v\|=r(z)=\frac{2z}{1+z^2}.
\]
The lead norm adds the endpoint change of the nondecreasing function $h(z)=\tfrac12\ln[(e^{-s_f}+e^{s_f}z^2)/(1+z^2)]$. The following comparison bounds the singular exponent from above. For $c_0\geq1$ let $g'(z)=\max(0,h'(z)-(c_0-r(z))/F_q(z))$ where $F_q>0$, and $g'=0$ otherwise. Then
\[
 r+h'\dot z\leq c_0+g'\dot z,
\]
since $h'-g'\geq0$, $r\leq1$ and $\dot z\leq F_q$. Integration gives $\zeta\leq c_0 I_m+\int_0^\infty g'\dd z$. The support of $g'$ lies between the two roots of $2j_q e^{s_f}z/(1+e^{2s_f}z^2)=c_0$, since the left side equals $r+h'F_q$. For $1<c_0<j_q$ the constant control $-q$ carries the lower root to the upper one over a finite stretch of the mass coordinate, and this stretch decreases continuously from $I_*$ to zero as $c_0$ increases from one to $j_q$. The endpoint roots are reciprocal in the calibrated coordinate $e^{s_f}z$, and along the path the comparison inequality holds with equality. Evaluating the constant transfer gives the first branch of \eqref{pc:tun2:gapmin}, whose derivative with respect to $I_m$ equals one at \eqref{pc:tun2:threshold}. For $c_0=1$ the two roots bracket $z=1$, and any remaining resource can be spent at $z=1$ with $f=0$; the rate is then exactly one and the comparison remains saturated. Thus for $I_m>I_*$ the extremizer uses $-q$ at entry and exit, with a midgap region between them. The two end lengths are the integrals of $\dd z/F_q(z)$ from the lower root to $1$ and from $1$ to the upper root; they need not be equal, but their sum is $I_*$.
\end{proof}

The threshold marks a change of optimal control. For short carriers the whole mass resource is spent on building a large lead mismatch; for longer carriers the additional mass is best used to hold the direction of maximal radial growth. In the limit $q\uparrow1$ with $s_f>0$, the ceiling becomes $(1+e^{-2s_f}I_m^2)^{-1}$ and the floor becomes
\begin{equation}\label{pc:tun2:criticalfloor}
 \begin{gathered}
T_{\min}=\sech^2 Z_1,\qquad Z_1=\begin{cases}
 \arsinh(e^{s_f} I_m),&I_m\leq d_*,\\
 I_m-d_*+\arcosh(e^{s_f}),&I_m\geq d_*,
 \end{cases}
 \\
 d_*=\sqrt{2m_{\rm lead}/(E+m_{\rm lead})}.
\end{gathered}
\end{equation}
At $q=1$ the two outer layers of the maximum-growth construction again have total resource $d_*$, divided according to the two root-to-midgap integrals with $F_1=2$. The uncalibrated endpoint roots are $1\pm d_*$, so the two thicknesses are equal in this critical limit. For massless leads $d_*=0$, and the universal midgap extremum $\sech^2I_m$ remains. All these sharper results assume that compact rotations are excluded and that the real-mass positive cone is kept; they do not contradict the sharpness of \eqref{pc:b:eq:floor} in the larger class.

\noindent\textit{A fixed mean together with a finite gap.} The three-resource problem has a useful exact solution in the integrated-matched sector. Suppose
\[
 \nu=I_\varepsilon/I_m=\tanh s_f,\qquad 0\leq\nu\leq q<1,
 \qquad I_A=\frac{k_q I_m}{2}(1+\nu/q),\quad
 I_B=\frac{k_q I_m}{2}(1-\nu/q),
\]
with $q>0$; for $q=0$ the only admissible control is midgap. Then
\begin{equation}\label{pc:tun2:matchgap}
 \begin{aligned}
 T_{\min}&=\sech^2(I_m\sqrt{1-\nu^2}),\\
 T_{\max}&=\left[\cosh I_A\cosh I_B+
       \frac{1+q^2}{1-q^2}\sinh I_A\sinh I_B\right]^{-2}.
 \end{aligned}
\end{equation}
For the proof put $\lambda_{A,B}=\pm\artanh q$. The integrated matching condition implies $J_f=H$, so the floor follows from $\zeta\leq J_f=H$ and is attained by the uniform ratio $\varepsilon/m=\nu$. For the ceiling, local Lie--Trotter splitting shows that every admissible control can be approximated in transfer by a rapid alternation of $f=+q$ and $f=-q$ with the same integral. In the resulting cyclic two-material problem the trace is minimized when each material is concentrated in one contiguous block. One proof uses the even ordered expansion. At fixed counts of the two rapidities, the alternating sum has minimum absolute value zero when both counts are even and $|\lambda_A-\lambda_B|$ when both are odd; grouping the materials attains these minima in every ordered word, and the total measure of words with given counts depends only on the two integrated actions. The resulting Perron exponent satisfies
\[
 \cosh\Lambda_{AB}=\cosh I_A\cosh I_B+
 \cosh(2\artanh q)\sinh I_A\sinh I_B.
\]
To determine $T$, let $\alpha_A=\sinh(\lambda_A-s_f)>0$ and $\alpha_B=\sinh(\lambda_B-s_f)<0$ in the nontrivial case; matching implies $I_A\alpha_A+I_B\alpha_B=0$. Cutting the cyclic two-block transfer at the center of A gives a palindrome whose antisymmetric coefficient is
\[
 \alpha_A[\cosh I_B\sinh I_A+(\cosh I_A-1)\cosh(\lambda_A-\lambda_B)\sinh I_B]
 +\alpha_B\sinh I_B.
\]
This coefficient is nonnegative, because $\cosh I_B\geq\sinh I_B/I_B$ and $\sinh I_A\geq I_A$, whereas the cut at the center of B gives the opposite sign. By continuity some cut has zero antisymmetric coefficient; there $u_{12}=u_{21}$ and $\zeta=\Lambda_{AB}$. This gives an explicit lead-matched extremizer instead of tacitly identifying eigenvalues with singular values. A missing block or a vanishing gap parameter is covered by the continuous uniform limit. The fully unmatched three-resource problem is not solved here.

For zero mean and massless leads this becomes
\[
 \sech^2 I_m\le T\le\sech^2\left[2\arsinh\left(\frac{\sinh(k_q I_m/2)}{k_q}\right)\right].
\]
For $k_q I_m\ll1$ the upper extreme approaches $(1+I_m^2/2)^{-2}$, and at fixed $k_q>0$ and large $I_m$ it is asymptotic to $4k_q^4e^{-2k_qI_m}$.

\noindent\textit{A common positive cone with chiral mass.}\label{pc:tun2:chiral}
A fixed positive cone also accommodates a pseudoscalar mass. In the real representation of \eqref{pc:b:eq:gen} the generator is
\[
 G=\begin{pmatrix}-m_P&m_S+\varepsilon\\m_S-\varepsilon&m_P\end{pmatrix}.
\]
Assume $m_S\geq|\varepsilon|$ everywhere in one fixed comparison basis; the diagonal terms do not destroy positivity. In the strictly positive sector, with $\kappa=\sqrt{m_S^2-\varepsilon^2}$ and $\lambda=\artanh(\varepsilon/m_S)$, the periodic Perron solution satisfies
\[
 \omega'=-2m_P+2\kappa\sinh(\lambda-\omega),\qquad
 \Lambda=\int\kappa\cosh(\lambda-\omega)\dd x.
\]
Periodicity gives $\int\kappa\sinh(\lambda-\omega)\dd x=\int m_P\dd x$, and the reverse triangle inequality in the future timelike cone yields
\begin{equation}\label{pc:tun2:chiralceiling}
 T\leq\sech^2\Lambda\leq\sech^2\sqrt{
       \left(\int\sqrt{m_S^2-\varepsilon^2}\dd x\right)^2+
       \left(\int m_P\dd x\right)^2}.
\end{equation}
The second inequality follows on squaring the integrated future vector $(\kappa\cosh(\lambda-\omega),\kappa\sinh(\lambda-\omega))$, and the bound extends to critical layers by continuous approximation. Any fixed chiral rotation that keeps $m_\parallel=m_S\cos\chi+m_P\sin\chi\geq|\varepsilon|$ gives the same bound with $m_S,m_P$ replaced by $m_\parallel$ and $m_\perp=-m_S\sin\chi+m_P\cos\chi$, and one may optimize over such fixed comparison directions. A spatially varying rotation, by contrast, also produces a connection term and cannot be handled by substitution alone. Since the trace and the spectral radius are similarity invariants, the bound applies to appropriately calibrated identical leads even after a fixed rotation. What matters is the existence of a common invariant positive cone.

At midgap, $\varepsilon=0$, and with massless leads, suppose that all complex mass directions lie in a common closed half-plane. Then \eqref{pc:tun2:chiralceiling} gives
\begin{equation*}
 \sech^2\left(\int|M|\dd x\right)\leq T\leq\sech^2\left|\int M\dd x\right|.
\end{equation*}
The lower bound counts the available radial boost and the upper bound uses the coherent sum of the mass vectors; the two coincide when the masses are aligned. Fine-scale alternation of fixed mass vectors approaches the upper bound in the Lie--Trotter limit of their integrated generators. Without a common half-plane the positive-cone proof fails: two opposite mass boosts can cancel exactly.

\medskip
\noindent\textit{Finite stacks at several frequencies.}

The single-frequency intervals above do not determine the feasibility of one design at several frequencies, because the same layer thicknesses enter every frequency. The following three statements keep this common-thickness constraint explicit. They concern normal-incidence transfer matrices of lossless layered stacks, not arbitrary patterned three-dimensional media.

\noindent\textit{A two-frequency global optimum in a three-phase stack.}
For a lossless nondispersive slab with normalized admittance $h$ put
\[
 L_h(\phi)=\begin{pmatrix}\cos\phi&-\sin\phi/h\\h\sin\phi&\cos\phi\end{pmatrix}.
\]
Consider two $r$-slabs separated by a unit-index spacer, with matched unit-index leads. At the first frequency their phases are $(\phi_1,\phi_2,\phi_3)$; at twice that frequency they are doubled. Set $A=(r+r^{-1})/2$, $B=(r-r^{-1})/2$, and
\begin{align*}
 K(\phi)&= B^2\big[\sin(\phi_1+\phi_2)\cos\phi_3
 -2A\sin\phi_1\sin\phi_2\sin\phi_3\big]^2\\
 &\quad+B^2\sin^2(\phi_1-\phi_2)\sin^2\phi_3.
\end{align*}
Direct multiplication of $L_r(\phi_2)L_1(\phi_3)L_r(\phi_1)$ gives $K=(\tr M^tM-2)/4=R/(1-R)$. The phases may be reduced modulo $\pi$; a negative reduced phase represents a positive physical thickness after a shift by $\pi$.

For $r=29/12$ the maximum of $\min\{K(\phi),K(2\phi)\}$ is
\[
 K_*=\frac{3B^2(1+3A)^2}{16}
 =\frac{19427211882027}{3754541776896},
\]
with a maximizing point $(\pi/3,\pi/3,-\pi/3)$. Thus the corresponding optimal minimum reflectance is $19427211882027/23181753658923=0.8380389235\ldots$. This is a computer-assisted special-case extremum. The rational interval certificate listed in Section~\ref{sec:appC-transport} exhausts a compact three-dimensional phase cube; it is not a general multilayer or dispersive theorem. At the candidate point $K(2\phi)=K(\phi)$ and the weighted majorant $F=(2K(\phi)+K(2\phi))/3$ is stationary. It suffices in a local box to certify strict concavity of $F$; elsewhere a box is excluded if either the two-frequency minimum or this majorant is bounded by $K_*$. The two local boxes are related by simultaneous sign reversal. The certificate uses integer endpoints in units $2^{-48}$, exact outward operations for the rational half-angle parametrization, an interval Hessian perturbation test, and a finite exhaustive bisection. Its reproduced output is 30,627 nodes, 15,156 excluded leaves, and 158 local leaves. The program is reproduced in full for independent checking; certified polynomial optimization is itself an established technique.

\noindent\textit{A commensurate-thickness spectral correction.}
Let $\lambda_{\rm w}$ denote the vacuum wavelength and let the optical thicknesses of a nondispersive dielectric stack be integer multiples of $d_*>0$. With $x=2d_*/\lambda_{\rm w}$, the transmission $T(x)$ is even and one-periodic, since each phase is an integer multiple of $\pi x$. Suppose $T(x)\le T_0<1$ on an interval $I\subset(0,\infty)$ and write $U=(I+\mathbb Z)\cup(-I+\mathbb Z)$ intersected with $(0,\infty)$. Then
\[
 \int_0^\infty-\log T(2d_*/\lambda_{\rm w})\,\dd\lambda_{\rm w}
 \ge 2d_*\log(1/T_0)\int_U \frac{\,\dd x}{x^2}.
\]
The right side retains the inevitable copies of the prescribed band, counting overlapping intervals only once. The wavelength sum rule and its broadband mirror thickness consequence are due to earlier work, in particular \cite{Norris2018} and the recent preprint \cite{Kats2026}; the observation here is the additional spectral expenditure caused by the specified commensurability. For $I=[1/2-h,1/2+h]$ with $h\downarrow0$, the ratio of the right-hand wavelength measure to the measure of the original band tends to
\[
 \sum_{j\ge0}\frac{(1/2)^2}{(j+1/2)^2}=\frac{\pi^2}{8}.
\]
This strengthens a bound based only on the target band by approximately $23.37\%$ in that limit. The statement does not cover noncommensurate layers; no universal broadband improvement is claimed.

\noindent\textit{A weighted multi-frequency screening test.}
For a prescribed ordered stack with finitely many layers, let $h_{ij}>0$ be normalized admittances at the selected frequencies and $\phi_{ij}=\omega_j n_{ij}d_i/c$ their normal-incidence phases (positive real transparent data). Assume unit matched reference admittances. The singular logarithm of the matrix $L_h(\phi)$ is
\[
 s(h,\phi)=\operatorname{arsinh}\left(\frac{|h-h^{-1}|}{2}|\sin\phi|\right).
\]
This follows from its determinant one and $\tr(L_h^t L_h)=2+(h-h^{-1})^2\sin^2\phi$. For any nonnegative weights $w_j$, a simultaneous target $T_j\le t_j$ requires
\[
 \sum_jw_j\operatorname{arcosh}(t_j^{-1/2})
 \le\sum_i\sum_jw_j s(h_{ij},\phi_{ij}).
\]
Indeed each individual singular logarithm satisfies the sum bound, and the same $d_i$ appears at every frequency. Maximizing the right side over the permitted layer thicknesses and material choices provides a necessary certificate that keeps the common thickness constraint. It may be strictly stronger than summing independently optimized layer values. On bounded thickness intervals, $s(h_{ij},\omega_j n_{ij}d_i/c)$ is Lipschitz with constant $|h_{ij}-h_{ij}^{-1}|\omega_j n_{ij}/(2c)$. A box of radius $\delta_i$ about its center therefore has an explicit upper error $\sum_{ij}w_j |h_{ij}-h_{ij}^{-1}|\omega_j n_{ij}\delta_i/(2c)$. Boxes inconsistent with a total thickness or fabrication bound may be discarded, and refinement gives convergent upper certificates on a compact feasible set (boxes intersecting that set). This is a joint necessary screening rule, not a proof of simultaneous attainability or a general three-dimensional or continuously dispersive broadband extremum. The exact two-frequency example and wavelength sum-rule correction above are stronger results in their respective restricted classes. The singular-value bound itself is elementary and is not a new universal optical limit.

\section{Material Ordering, Local Residence and Spatial Sensitivity}\label{pc:sec:order}
In the scalar positive sector, $H^2=I^2+4\int_{x>y}\kappa(x)\kappa(y)\sinh^2[(\lambda(x)-\lambda(y))/2]\dd x\dd y$. Thus $H-I$ is insensitive to spatial order, although its split into $\Lambda-I$ and $H-\Lambda$ is not. Along the real-mass line, minimizing the constant-reference exponent in \eqref{pc:b:eq:family} reduces to minimizing $|s-s_f|+H\cosh(s-\lambda_0)$, and the minimizing rapidity is $s_*=\lambda_0+\operatorname{sgn}(s_f-\lambda_0)\min(|s_f-\lambda_0|,\arsinh(1/H))$.

Matrix ordering is an established mathematical problem in its own right. The rearrangement result of Alaifari, Cheng, Pierce and Steinerberger \cite{AlaifariChengPierceSteinerberger2020} concerns the spectral norm of words with prescribed multiplicities of two symmetric positive semidefinite factors. Here the factors are positive transfer matrices that need not be symmetric in a common Euclidean metric, and the individual layer lengths may vary while the total material actions are fixed. The objective is the Perron exponent of a cyclic cell with a bounded number of layer pairs, not its Euclidean operator norm. The spectrum-maximizing-product problem for fixed pairs of matrices \cite{Laskawiec2025} uses instead a joint-spectral-radius objective normalized by word length. These problems are related, but neither equivalence nor priority should be assumed. The occupation-density argument below keeps the material actions separate and yields a finite-layer coefficient in the physical attenuation coordinate.

\begin{theorem}\label{pc:th:layers}
Take two strictly forbidden materials of fixed $\lambda_A>\lambda_B$, integrated attenuation lengths $I_A,I_B>0$, and $\Delta=\lambda_A-\lambda_B$. Among cyclically alternating arrangements with at most $n$ pairs,
\begin{align*}
 \Lambda_{\min}&=\arcosh[\cosh I_A\cosh I_B+\cosh\Delta\sinh I_A\sinh I_B],\\
 \Lambda_{\max,n}&=n\arcosh\left[\cosh\frac{I_A}{n}\cosh\frac{I_B}{n}+\cosh\Delta\sinh\frac{I_A}{n}\sinh\frac{I_B}{n}\right].
\end{align*}
The minimum groups the materials and the maximum uses equal pairs. These are extrema of the eigenvalue exponent, not statements about arbitrary lead-calibrated transmission.
\end{theorem}
\begin{proof}
The even trace expansion \eqref{pc:b:eq:series} assigns alternating rapidity sums to words. For an even word with an even number of A entries the smallest absolute sum is zero, and for an odd number it is $\Delta$. Grouping realizes these minima for every count, and by the factorial integral the total weight of the words with fixed counts does not depend on the order. For the maximum, use $\dd t=\kappa\dd x$ and the periodic Perron trajectory $\dot\omega=2\sinh(\lambda-\omega)$. Upward crossings of a level $w$ in A and downward crossings in B have equal multiplicity $n(w)\le n$. Their duration densities are $a=[2\sinh(\lambda_A-w)]^{-1}$ and $b=[2\sinh(w-\lambda_B)]^{-1}$, and their combined attenuation density is $c=[\coth(\lambda_A-w)+\coth(w-\lambda_B)]/2$, subject to the constraints $\int n(w)a=I_A$ and $\int n(w)b=I_B$. Choose the turning points $w_-,w_+$ of the equal-pair trajectory. There are multipliers $\mu,\nu$ such that $c-\mu a-\nu b$ is positive inside that interval and negative outside: after multiplication by $2\sinh(\lambda_A-w)\sinh(w-\lambda_B)$ it becomes $\sinh\Delta-\mu\sinh(w-\lambda_B)-\nu\sinh(\lambda_A-w)$, and the last two terms can be matched to $\sinh\Delta\cosh(w-(w_++w_-)/2)/\cosh((w_+-w_-)/2)$. The maximizing multiplicity therefore equals $n$ inside the interval and zero outside, and it satisfies the constraints. Multiplying the identical cell matrices gives the stated result.
\end{proof}

In the fine-layer limit,
\[
 H=\sqrt{I_A^2+I_B^2+2I_AI_B\cosh\Delta},\qquad
 H-\Lambda_{\max,n}=\frac{I_A^2I_B^2\sinh^2\Delta}{6Hn^2}+O(n^{-4}).
\]
Repeating a fixed positive cell $p$ times in fixed open leads gives $-\ln T_p/(2p)\to\Lambda$, so the eigenvalue exponent can be read from repeated cells even though it differs from the single-cell transmission exponent. For a slowly varying forbidden direction, away from turning points and with negligible boundary layers, $\omega-\lambda\simeq-\lambda'/(2\kappa)$ and $\Lambda\simeq I+\frac18\int (\lambda')^2/\kappa\dd x$. For a weak periodic modulation $\lambda(t)=\lambda_0+\epsilon f(t)$ with zero mean and period $I$ in the mass-attenuation coordinate $t$, linearizing the Perron equation gives $\dot g+2g=2f$, and in Fourier components $k=2\pi n/I$
\[
 \Lambda-I=\frac{\epsilon^2 I}{2}\sum_{k\ne0}\frac{k^2}{4+k^2}|f_k|^2+O(\epsilon^4),\qquad H-I=\frac{\epsilon^2 I}{2}\sum_{k\ne0}|f_k|^2+O(\epsilon^4).
\]
These asymptotics describe directional tracking, not generic WKB tunneling. The positivity assumption cannot be dropped, since opposite boosts can cancel exactly.

\medskip
\noindent\textit{Critical layers: an exact finite-count extremum.}

Theorem~\ref{pc:th:layers} concerns the eigenvalue exponent of strictly forbidden layers. For critical layers the cost of a finite number of interfaces can be found for the transmission itself.

\begin{theorem}\label{sx:th:shear-count}
Let $U(u)=\left(\begin{smallmatrix}1&u\\0&1\end{smallmatrix}\right)$ and $V(v)=U(v)^t$, with $u,v\ge0$. Among all products containing at most $2n$ shear factors, with total $U$-resource and total $V$-resource both equal to $s>0$, the minimum of the matched transmission $T=\operatorname{sech}^2(\log\norm{M}_{\rm op})$ is
\[
 T_{2n}(s)=\operatorname{sech}^2\left(2n\operatorname{arsinh}\frac{s}{2n}\right).
\]
It is attained by $[U(s/n)V(s/n)]^n$. Moreover
\[
 T_{2n}(s)-\operatorname{sech}^2s
 =\frac{s^3\operatorname{sech}^2s\tanh s}{12n^2}+O(n^{-4}).
\]
\end{theorem}
\begin{proof}
The singular logarithm of either shear of size $u$ is $\operatorname{arsinh}(u/2)$. Consequently submultiplicativity and strict concavity of this function give, for any $m\le 2n$ factors with total size $2s$,
\[
 \log\norm{M}_{\rm op}\le m\operatorname{arsinh}(s/m)
 \le2n\operatorname{arsinh}(s/(2n)).
\]
The last function increases with $m$. For the stated alternating product each pair is $UU^t$, a positive matrix, so the norm of the power attains the bound. Expansion of $\operatorname{arsinh}$ proves the error formula. The two-resource equality is essential to this attainment argument. In particular this is not a bound on the number of arbitrary dielectric interfaces at arbitrary phases.
\end{proof}
For a target $T_*$ strictly between $\sech^2s$ and one, the first integer $n$ with $T_{2n}(s)\le T_*$ is the exact layer-complexity test within this shear class. At $P=Q=s$ the integrated-budget minimum of Theorem~\ref{pc:th:fixedPQ} is $\sech^2s$, so the theorem prices a finite number of critical layers against that limit, with the explicit coefficient $s^3\sech^2s\tanh s/12$. The proof uses only elementary singular-value estimates.

\noindent\textit{Unconditional residence and a local density test.}
\begin{proposition}\label{pc:pr:unconditional}
For massless leads, $|M|\le m$ on $[0,L]$ and fixed $\zeta=\arcosh(1/\sqrt T)\le mL$, the incident-flux residence time satisfies
\[
 T\left[L-\frac\zeta m+\frac{\sinh(2\zeta)}{2m}\right]\le\tau_{\rm dwell}\le\frac T{2m}[2\sinh(mL+\zeta)-\sinh(2\zeta)].
\]
\end{proposition}
\begin{proof}
The radial bound \eqref{pc:b:lem:rate} with $\eta(0)=2\zeta$ and $\eta(L)=0$ gives $\max(0,2\zeta-2mx)\le\eta(x)\le\min(2\zeta+2mx,2m(L-x))$. Integrating $T\cosh\eta$ gives the two bounds, and piecewise radial boosts of either sign together with zero-mass intervals attain them. At the mass-budget floor the two coincide at $\tanh(mL)/m$. These are unconditional residence times, not the conditional weak-clock extremum.
\end{proof}
\begin{remark}\label{sx:rem:finitechannel}
The lower bound uses only the radial estimate and therefore extends to several channels. In an equal-speed, all-open, flux-calibrated model $x'=A(z)x$ with $A^\dagger J_0+J_0A=0$, $J_0=\diag(I,-I)$ and off-diagonal block $\|A_{+-}\|_{\op}\le m$, a one-sided scattering state $x=(x_+,x_-)$ has conserved current $T=\|x_+\|^2-\|x_-\|^2$ and $\bigl|\,\|x_-\|'\,\bigr|\le m\|x_+\|$ almost everywhere. Hence $\sigma=\arsinh(\|x_-\|/\sqrt T)$ is $m$-Lipschitz, falls from $\zeta$ at the entrance to zero at the exit, and $\|x\|^2=T\cosh2\sigma$. Consequently $T\ge\sech^2(mL)$, and the left inequality of Proposition~\ref{pc:pr:unconditional} holds for any number of channels and for unequal sector dimensions; an aligned rank-one coupling of strength $m$ on $[0,\zeta/m]$ followed by zero coupling attains it. The transmission floor is the coupled-mode result for uniform gratings \cite{KogelnikShank1972,Yariv1973}, and the rapidity formalism is classical in multichannel transport \cite{Beenakker1997}; the fixed-length residence including the compulsory crossing is the refinement. The statement belongs to the matched effective model. Closed channels invalidate the matched boundary data, and the transverse kinetic term of a spatial Dirac operator is unbounded on the full transverse space, so the existence of an optimal abstract rank-one coupling is not a realization theorem for a local three-dimensional potential (Section~\ref{sec:opt}).
\end{remark}

For real mass and massless leads, the local identity $\partial_x\ln\rho=2mP_5$ integrates to $\ln[T/(2-T)]=2\int mP_5\dd x$. It therefore compares an independent local tomography of the complete scattering state with the terminal counts. For complex mass, $mP_5$ is replaced by $m_SP_5-m_PS$; massive leads require the measured density ratio. The multichannel extension is the exterior-power bound \eqref{eq:major} of Section~\ref{sec:local-dynamics}, with transmission eigenvalues $\sech^2 x_j$. For a wide ballistic graphene strip, translationally invariant in the transverse direction, the lead-calibrated bound integrates to $G\ge(4e^2/\pi h)(W/L)\int_0^{k_FL}\sech^2[x+\artanh(x/(k_FL))]\dd x$, recovering the established evanescent limit \cite{Katsnelson2006,Tworzydlo2006}.

\noindent\textit{Spatial response and its spectrum.}
Local scattering sensitivity and the Wigner--Smith response are established tools \cite{GasparianChristenButtiker1996,Smith1960,Ambichl2017}; the focus here is the sharp spatial budget and the associated response metric on a finite interval.

\noindent\textit{Response kernel and its spatial rate.} Here we assume massless free leads and a positive real mass on the comparison interval, and at first allow an arbitrary real $\varepsilon(x)$. Put $t(x)=\int_a^x m(y)\dd y$, $I_m=t(b)$ and $J_0=\bigl(\begin{smallmatrix}0&1\\-1&0\end{smallmatrix}\bigr)$. Away from $U^{\mathsf T}U=1$, let $v(x)$ propagate forward from a normalized right singular vector belonging to $e^\zeta$, and let $w(x)$ be the backward adjoint vector from the corresponding left singular vector, so that $v'=Gv$, $w'=-G^{\mathsf T}w$ and $w^{\mathsf T}v=e^\zeta>0$. Differentiating the ordered exponential gives
\begin{equation}\label{pc:tun2:kernel}
 \delta\zeta=\int K_\varepsilon(x)\delta\varepsilon(x)\dd x,
 \qquad K_\varepsilon=\frac{w^{\mathsf T}J_0v}{w^{\mathsf T}v},
 \qquad K_\varepsilon(a)=K_\varepsilon(b)=0.
\end{equation}
The endpoint values vanish because the singular-vector equations make $v$ and $w$ parallel at each endpoint. The commutator $[J_0,G]=2m\operatorname{diag}(1,-1)$ gives
\[
 K_\varepsilon'=2m\frac{w_1v_1-w_2v_2}{w^{\mathsf T}v}.
\]
In the positive sector the fraction is bounded by one, and in general its absolute value is bounded by $\|v\|\|w\|/(w^{\mathsf T}v)=\sqrt{1+K_\varepsilon^2}$. Consequently
\begin{equation}\label{pc:tun2:responseRate}
 \left|\frac{\dd}{\dd x}\arsinh K_\varepsilon\right|\leq2m,
 \qquad |K_\varepsilon(x)|\leq\sinh[2\min(t,I_m-t)].
\end{equation}
This bounds the spatial rate of the response of the scattering comparison and is distinct from the rate bound on the staticity rapidity of the carrier. It covers allowed and forbidden propagation, arbitrary internal electrostatic rotations (with consistent limits) and resonances. At a degenerate singular value the norm is only locally Lipschitz; the finite-difference consequences then follow by integration along an interpolating family, with the derivative understood almost everywhere.

For two effective energies $\varepsilon_\pm=\varepsilon_0\pm b(x)$, \eqref{pc:tun2:responseRate} implies
\begin{equation}\label{pc:tun2:responsegeneral}
 |\zeta_+-\zeta_-|\leq2\int |b(x)|\sinh[2\min(t,I_m-t)]\dd x
 \leq2\sinh I_m\int|b|\dd x.
\end{equation}

\noindent\textit{Improved response in the positive cone.} Suppose both channels satisfy $|\varepsilon_\pm|\leq qm$ with $0\leq q<1$; the same condition then holds along their convex interpolation. The projective angles of positive forward states and of backward adjoint states lie in the common invariant interval $[\pi/4-\frac12\arcsin q,\pi/4+\frac12\arcsin q]$. For the backward statement, propagate the adjoint backwards with $G^{\mathsf T}$ in reversed order, which has the same allowed cone. Both endpoint singular vectors lie in this interval because the positive operators $U^{\mathsf T}U$ and $UU^{\mathsf T}$ preserve it. For angles $\vartheta,\psi$ of $v,w$ one has $K_\varepsilon=\tan(\vartheta-\psi)$, and the fraction in $K_\varepsilon'$ equals $\cos(\vartheta+\psi)/\cos(\vartheta-\psi)$. The interval restriction gives
\[
 |K_\varepsilon|\leq q/\sqrt{1-q^2},\qquad |K_\varepsilon'|\leq2qm.
\]
For the second inequality, write the angles as deviations $d_1,d_2$ from $\pi/4$; then $|d_1+d_2|+|d_1-d_2|\leq\arcsin q$, and the ratio of sine to cosine is bounded by $q$. Hence a finite-length envelope is
\begin{equation}\label{pc:tun2:Kmax}
 K_q(t)=\min\{q/\sqrt{1-q^2},\,2qt,\,2q(I_m-t)\},
 \qquad |\Delta\zeta|\leq2\int |b|K_q(t)\dd x.
\end{equation}

For $b=A'$, integration by parts gives $|\Delta\zeta|\le2q\min(\int|A'|/\sqrt{1-q^2},I_m(\max A-\min A))$; at $q=1$ only the second term applies.

\noindent\textit{An exact selection rule and the weak response metric.} For massless leads the exchange matrix $C=\bigl(\begin{smallmatrix}0&1\\1&0\end{smallmatrix}\bigr)$ satisfies $G(-\varepsilon)=CG(\varepsilon)C$, so $T[m,\varepsilon]=T[m,-\varepsilon]$ for every real scalar profile, allowed regions included. Reversing both profiles in space also preserves $T$: each infinitesimal factor has equal diagonals and obeys $U_i=C U_i^{\mathsf T}C$, so the reversed product is $CU^{\mathsf T}C$. Hence a purely longitudinal axial energy $b$ at midgap ($\varepsilon_0=0$) cannot polarize transmission. If $m$ is symmetric about the center of the interval, the same holds for even $\varepsilon_0$ with odd $b$, and for odd $\varepsilon_0$ with even $b$. These statements concern transmission probabilities; relative phases can still differ. With massive leads the calibration is in general not invariant under the same sign exchange.

To identify what can produce longitudinal selectivity, use the mass coordinate $t$ and put $f(t)=\varepsilon/m$. At $f=0$ both maximal singular directions are $\pi/4$ and $\zeta[0]=I_m$. To first order their deviations satisfy $\dot{\delta\vartheta}=-2\delta\vartheta-f$ and $\dot{\delta\psi}=2\delta\psi-f$, so $K=\delta\vartheta-\delta\psi$ obeys $K''-4K=4f$ in the mass coordinate with zero endpoint values. With the Dirichlet operator $\mathcal L=-\partial_t^2+4$, integrating \eqref{pc:tun2:kernel} from the midgap control gives
\begin{equation}\label{pc:tun2:weak}
 \zeta[f]=I_m-2\langle f,\mathcal L^{-1}f\rangle+O(\|f\|^4),\qquad
 \mathcal L^{-1}(t,s)=\frac{\sinh(2\min(t,s))\sinh(2[I_m-\max(t,s)])}{2\sinh(2I_m)}.
\end{equation}
The remainder is of fourth order for small bounded perturbations at fixed nonzero $I_m$: the exact sign symmetry removes all odd orders, and the maximal singular value at midgap is simple. For $f_\pm=f_0\pm a_5$ with $a_5=b/m$ it follows that
\begin{equation*}
 \Delta\zeta=-8\langle f_0,\mathcal L^{-1}a_5\rangle+O((\|f_0\|+\|a_5\|)^4).
\end{equation*}

At fixed $\int a_5^2\dd t=B_2^2$ the leading-order maximum of $|\Delta\zeta|$ is $8B_2\|\mathcal L^{-1}f_0\|_2$, attained for $a_5$ along $\mathcal L^{-1}f_0$; if zero net orientation is required, project onto the zero-mean subspace.

The spatial response describes how a single-energy record changes, not the cost of the same coupling integrated over all energies. A sign symmetry may remove the response of a probability without removing that of a relative phase, and a change of material order can change the singular attenuation even at fixed integrated mass. The next chapter turns to energy-integrated spectral invariants and separates the resources that a complete spectrum can observe from those that a restricted comparison cannot identify.
%% ===== end chapter02.tex =====
%% ===== chapter03.tex =====
\chapter{Spectral Invariants and Physical Resources}
\label{ch:spectral-resources}
The fixed-scattering time infimum of Chapter~\ref{ch:causal-transport} allows unbounded coupling in boundary layers, while Chapter~\ref{ch:sharp-transmission} constrains the material actions at a fixed energy. Here the full scattering spectrum supplies an independent measurement of the resource. The underlying trace identities are classical. The physical questions are how spectral attenuation is distributed, how extinction depends on the preparation, how a coherent subspace shares the budget, and what calibrated transmission Gram data reveal about the mass matrix. The local clock responses of Chapter~\ref{ch:causal-transport} and the spatial response of Chapter~\ref{ch:sharp-transmission} yield further spectral and spin comparisons. The time optimizations and the consequences of finite resolution are developed in Chapters~\ref{ch:optimal-times} and~\ref{ch:finite-inference}.

\section{Spectral Trace Identities and Coupling Resources}
\label{sec:spectral-invariants}
We keep the equal-speed, all-open local model \eqref{eq:multi} with $\hbar=v=1$, together with the directional gauge and the calibrated forward amplitude of \eqref{eq:refamplitude}. In particular $C=W_-^\dagger MW_+$, and the input basis is fixed independently of energy. Define the material matrix, its scalar cost and the logarithmic opacity by
\[
 \mathcal M=\int_0^L C^\dagger C\dd x,\qquad \mathcal C=\tr\mathcal M,\qquad \B(E)=-\ln\det G(E),\quad G=t^\dagger t.
\]
The diagonal potentials do not change the trace of the local squared mass, but they rotate its orientation in the calibrated preparation space, so the scalar cost and the matrix cost are different data. For a single channel $\B=\ln(1/T)$; for several channels $\B$ is the sum of the logarithmic transmission losses. This logarithmic loss is not absorbed heat: the full stationary model is lossless, and the missing forward flux is reflected.

The first trace identity is the classical defocusing Zakharov--Shabat/AKNS invariant \cite{ZakharovShabat1972,AKNS1974,FaddeevTakhtajan1987,Gerdjikov1986,TaoThiele2012}. We give its normalization and high-energy matrix coefficient because they determine the physical resource in the preparation-dependent comparison. Recovering that resource is not the same as reconstructing a potential from inverse-scattering or resonance data \cite{Zhou1998,KorotyaevMokeev2023}.

In the normalization used throughout this book, the identity reads
\begin{equation}\label{eq:trace}
 \int_{\mathbb R}\B(E)\dd E=\pi\mathcal C.
\end{equation}
For the scalar branch with $C\in H^1_0(0,L)$ the next even trace identity is
\begin{equation}\label{eq:moment}
 J_2=\int_{\mathbb R}E^2\B(E)\dd E=\frac\pi4\mathscr J,
 \qquad \mathscr J=\int_0^L(|C'|^2+|C|^4)\dd x .
\end{equation}
These normalizations follow from the spectral parameter $E$ in \eqref{eq:multi}, not $2E$. The second identity is the trace identity associated with the energy of the defocusing nonlinear Schr\"odinger hierarchy \cite{FaddeevTakhtajan1987}. Appendix~\ref{app:analytic-methods} proves it without assuming in advance that the moment is finite, using the positivity and monotone-convergence argument familiar from spectral sum rules \cite{DeiftKillip1999,KillipSimon2003}. For smooth compactly supported scalar potentials both identities are the standard first and third coefficients of the Jost logarithm, and the trace theory extends them to $H^1$; see also the conservation-law approach of \cite{KillipVisanZhang2018,KochTataru2018}. The derivative budget is that of the gauged mass; in an electrostatic model it is $|M'-2iVM|^2$. A jump in $C$ may leave \eqref{eq:trace} valid while making \eqref{eq:moment} infinite. The even moment is taken in the fixed energy calibration: replacing $E$ by $E-E_0$ corresponds to a linear phase modulation of $C$.

We now recall the analytic properties needed in the later proofs, including the matrix coefficient at large imaginary energy; they also give a short derivation of the matrix normalization in \eqref{eq:trace}. For $z$ in the upper half-plane, solve the gauged right-outgoing problem with upper block $P(L)=I$ and lower block $Q(L)=0$. The current identity is
\[
 (P^\dagger P-Q^\dagger Q)'=-2\Imag z(P^\dagger P+Q^\dagger Q).
\]
Hence $P$ is invertible, $F=QP^{-1}$ is contractive, and
\begin{equation}\label{eq:riccati}
 F(x)=-i\int_x^L e^{2iz(s-x)}[C(s)+F(s)C(s)^\dagger F(s)]\dd s .
\end{equation}
The normalized upper block $P_0=e^{-iz(x-L)}P$ satisfies $P_0'=-iC^\dagger F P_0$, and $\mathcal A=P_0(0)^{-1}$. Both $\mathcal A$ and its inverse are bounded and analytic, since this evolution and its inverse are bounded by $\exp(\int\|C\|\dd x)$. The boundary inequality $\mathcal A^\dagger\mathcal A\preceq I$ extends to the upper half-plane by the maximum principle. On $z=i\eta$, \eqref{eq:riccati} first gives $F=O(\eta^{-1})$, and the linear exponential kernel is a one-sided approximate identity, so dominated convergence gives
\begin{equation}\label{eq:asy}
 \mathcal A(i\eta)=I-\frac{\mathcal M}{2\eta}+o(\eta^{-1}).
\end{equation}
For smooth compactly supported coefficients the expansion is uniform in the closed upper half-plane, $\mathcal A(z)=I-i\mathcal M/(2z)+O(|z|^{-2})$. This follows by integrating the linear term in \eqref{eq:riccati} by parts and solving the integral equation on a ball of radius $O(|z|^{-1})$; the nonlinear term is of order $|z|^{-2}$. Piecewise smooth coefficients add jump terms of order $|z|^{-1}$ to $F$, whose integrals against $C^\dagger$ are of smaller order. In the bounded measurable case only \eqref{eq:asy} is needed. The bounded harmonic function $\Real\ln\det\mathcal A$ has boundary value $-\B/2$; multiplying its Poisson formula at $i\eta$ by $-2\pi\eta$ and using monotone convergence and \eqref{eq:asy} gives \eqref{eq:trace}. The argument also covers the bounded discontinuous profiles used below.

The resource changes when the velocities differ. Return to the flux-normalized model \eqref{eq:unequalspeed} with fixed inverse-velocity matrices $W_\pm\succ0$ and flux-normalized $M$. In this convention the cost $\mathcal C=\int\|M\|_{\Frob}^2\dd x$ is in general not the integral of the unnormalized energy coupling. The logarithmic transmission integral is the first trace invariant of the generalized first-order scattering problem, not a new sum rule; the $N$-wave inverse-scattering framework goes back to \cite{ZakharovManakov1975,Kaup1976,BealsCoifman1984,GerdjikovVilasiYanovski2008}. We record its device normalization and the associated directional phase correction explicitly. Integral restrictions on matching and attenuation also have a long history in network theory \cite{Bode1945,Fano1950}, but those bounds and the equality below concern different classes and normalizations.

\begin{theorem}\label{th:weightedtrace}
For constant $W$ and bounded coefficients in \eqref{eq:unequalspeed},
\begin{equation}\label{eq:weightedtrace}
 \int_{\mathbb R}\B(E)\dd E=2\pi\int_0^L\tr(M^\dagger\mathcal L_W^{-1}M)\dd x,
 \qquad \mathcal L_W R=W_-R+RW_+.
\end{equation}
In eigenbases of $W_+$ and $W_-$ with slow values $a_j$ and $b_i$, the integrand is $\sum_{ij}|M_{ij}|^2/(a_j+b_i)$. Moreover, the continuous transmission phase satisfies
\[
 \partial_E\arg\det t=\tfrac12\tr Q+\tfrac L2(\tr W_+-\tr W_-).
\]
\end{theorem}
\begin{proof}
The equal-speed identity is the classical defocusing nonlinear Plancherel rule \cite{ZakharovShabat1972,AKNS1974,FaddeevTakhtajan1987,TaoThiele2012}, and with unequal diagonal spectral parameters the first trace identity acquires the corresponding inverse-gap weights \cite{BealsCoifman1984,Gerdjikov1986,GerdjikovVilasiYanovski2008}. The calculation below specializes that classical identity to the flux-normalized device and also covers bounded measurable coefficients. In the upper half-plane solve the right-outgoing problem with upper block $P(L)=I$ and lower block $Q_-(L)=0$. Differentiation gives $(P^\dagger P-Q_-^\dagger Q_-)'=-2\operatorname{Im}z\,F^\dagger WF$, so $P$ is invertible and $R=Q_-P^{-1}$ is contractive. Its Riccati equation with $R(L)=0$ yields
\[
 R(x)=-i\int_x^L e^{izW_-(y-x)}[M+V_-R+RV_++RM^\dagger R](y)e^{izW_+(y-x)}\dd y .
\]
At $z=i\eta$ the boundedness of the coefficients first gives $R=O(\eta^{-1})$. The linear part is a one-sided approximate identity, with $\eta R\to-i\mathcal L_W^{-1}M$ at Lebesgue points, and the remaining terms are $O(\eta^{-2})$. Comparing determinants with the uncoupled reference gives the bounded analytic logarithm $g(z)=\ln(\det t/\det t_{\rm ref})=-i\int_0^L\tr(M^\dagger R)\dd x$, which follows from the trace of $P'P^{-1}$ and $t=P(0)^{-1}$. On the real line $\Real g=-\B/2$. Applying the Poisson formula to $\Real g$ at $i\eta$, multiplying by $-2\pi\eta$ and letting $\eta\to\infty$ with monotone convergence and the approximate identity proves \eqref{eq:weightedtrace}. The transfer determinant is $\det t/\det t'$, and its logarithmic energy derivative is $iL(\tr W_+-\tr W_-)$. For a unitary two-port matrix, block elimination gives $\det\mathsf S=(-1)^N\det t/\overline{\det t'}$, and taking phase derivatives yields the second statement.
\end{proof}
This is the weighted Plancherel form of the classical first trace invariant; its role here is to identify which material resource the full spectrum actually measures. For $W_\pm=I$ it reduces to $\int\B=\pi\mathcal C$. In general the measured spectral resource is $\mathcal C_{\rm sp}=2\int\tr(M^\dagger\mathcal L_W^{-1}M)$, which obeys
\[
 \frac{2\mathcal C}{a_{\max}+b_{\max}}\le\mathcal C_{\rm sp}\le\frac{2\mathcal C}{a_{\min}+b_{\min}}.
\]
When the slow values differ, it is therefore not the unweighted material budget.

In the unnormalized Hamiltonian $H=Ap+B$ of Chapter~\ref{ch:causal-transport}, with $A=\operatorname{diag}(v_j,-u_i)$, flux normalization gives $M_{ij}=B_{-+,ij}/\sqrt{u_iv_j}$, $a_j=1/v_j$ and $b_i=1/u_i$. The trace rule becomes
\begin{equation}\label{eq:physical-weightedtrace}
 \int_{\mathbb R}\B(E)\dd E=\frac{2\pi}{\hbar}\int_0^L\sum_{ij}\frac{|B_{-+,ij}|^2}{v_j+u_i}\dd x.
\end{equation}
For a common velocity $v$ this is $(\pi/\hbar v)\int\tr B_{-+}^\dagger B_{-+}\dd x$. Gauging the diagonal potentials away before computing the spectrum is harmless at equal speeds, but at unequal speeds the gauge need not commute with the slow matrices; the Sylvester operator in Theorem~\ref{th:weightedtrace} avoids that assumption. In a two-band semiconductor envelope model the mass is the calibrated half-gap $E_g/2$. The ideal all-energy rule must not be applied beyond the $k\cdot p$ range of the model without independent justification \cite{Kane1957,Kane1960,LuttingerKohn1955,Bastard1981}.

A rectangular real mass of height $m$ and width $L$ illustrates the difference between an integrated cost and a pointwise transmission record:
\begin{equation}\label{eq:slab}
 T(E)=\left[1+m^2\left(\frac{\sinh(L\sqrt{m^2-E^2})}{\sqrt{m^2-E^2}}\right)^2\right]^{-1}.
\end{equation}
At $|E|=m$ the expression is understood as its continuous limit, and above the gap as the corresponding real sine expression. The integrated opacity is $\pi Lm^2$ even though there are isolated transparent energies. Because of its jumps, a nonzero sharp slab has no finite second-moment trace identity. The finite-band estimate of Chapter~\ref{ch:finite-inference} and the transparent time comparison of Chapter~\ref{ch:optimal-times} use this same benchmark.

\medskip\noindent\textit{Scalar spectral moments and local clock sum rules.}\label{pc:h:sec:sum}\par
For a scalar mass $M=m_S+im_P=|M|e^{i\vartheta}$ with common massless leads and smooth compact support (or sufficient decay), the diagonal rotation replaces $M$ by $C=Me^{-2i\int^x V}$ without changing the transmission modulus; this is the scalar gauge of \eqref{eq:multi}. The zeroth and second moments of $\B(E)=\ln(1/T)$ are given by \eqref{eq:trace} and \eqref{eq:moment}: in particular $\int_\mathbb R\B\dd E=\pi\int|M|^2\dd x$, and the derivative entering the second moment is $|M'-2iVM|^2$. The intervening odd trace identity is
\begin{equation}\label{pc:h:eq:sum1}
 \int_{\mathbb R}E\B(E)\dd E=\pi\int |M|^2\bigl(V-\tfrac12\vartheta'\bigr)\dd x.
\end{equation}
These are the standard defocusing Zakharov--Shabat trace moments \cite{FaddeevTakhtajan1987,TaoThiele2012,KochTataru2018}; squared-eigenstate completeness and scattering variations rest on established inverse-scattering theory \cite{KaupClosure1976}. At zeros of $M$ the phase expression is interpreted as $|M|^2\vartheta'=\Imag(\overline M M')$, so no separate choice of phase is needed there. The phase convention at the two ends is fixed, and the mass and its covariant derivatives must decay as required by the corresponding moments. The zeroth energy moment does not depend on the electrostatic and orientation rotations, which only redistribute the attenuation over energy; the higher moments retain them through the covariant derivative of $M$.

Local scattering variations are the functional-derivative comparison of Chapter~\ref{ch:causal-transport} \cite{GasparianChristenButtiker1996}. With the same fixed incoming and outgoing reference, phase reconstruction by the Hilbert transform is established \cite{Poladian1997,MurielCarballar1997,Toll1956}. Its functional derivative and those of the trace identities give the following local clock relations, for massless leads and under the regularity required by the corresponding moments (with common symmetric principal values where needed and spatial variations understood distributionally):
\begin{align*}
 \int_{\mathbb R}(\Real D_\w^{-1}-1)\dd E&=\int_{\mathbb R}\Imag D_\w^{-1}\dd E=0,\\
 \int_{\mathbb R}\Imag(S_\w/D_\w)\dd E&=-\pi m_S,\qquad
 \int_{\mathbb R}\Imag(P_{5,\rm w}/D_\w)\dd E=-\pi m_P,\\
 \int_{\mathbb R}E\Imag D_\w^{-1}\dd E&=-\tfrac\pi2|M|^2.
\end{align*}
For the first relation use $a=e^{i\int(E-V)}/t$, which is analytic and zero-free in the upper half-plane with $\ln a\sim i\int|M|^2/(2E)$ and $\operatorname{PV}\int\arg a\dd E=0$, and differentiate with respect to the local potential. The imaginary-part relations follow by varying the zeroth and first trace identities and using $2\Imag\tau_O=\partial_\lambda\ln T$. For an opaque uniform gap the linear Hilbert transform of the semicircle cancels the extensive free phase; the reduced amplitude $1/a$ is analytic and bounded in the upper half-plane, so the light front is preserved. This signed spectral compensation is distinct from a pointwise positive time reading.

For a smooth real scalar mass $m$, varying the first three trace moments gives the following higher moments of the imaginary parts:
\begin{align*}
 \int_{\mathbb R}E^2\Imag D_\w^{-1}\dd E&=-\pi Vm^2, &\int_{\mathbb R} E\Imag (S_\w/D_\w)\dd E&=-\pi mV,\\
 \int_{\mathbb R}E^2\Imag(S_\w/D_\w)\dd E&=\pi(m''/4-V^2m-m^3/2),
 &\int_{\mathbb R}\Imag(P_{5,\w}/D_\w)\dd E&=0 .
\end{align*}
These functional derivatives are taken under smooth compact spatial variations, with the local high-energy tails controlled or with a common regularized spectral cutoff. They are the local identities used for the formal quadratic-dispersion variation in Section~\ref{sec:extensions}.

At fixed $A_M=\int|M|^2\dd x>0$, the spectral variance of the normalized distribution $\ln(1/T)\dd E/(\pi A_M)$ is
\[
 \sigma_E^2=\Var_{|M|^2}(V-\vartheta'/2)+\frac{\int[(|M|')^2+|M|^4]\dd x}{4A_M}.
\]
When the potential may vary freely, the phase-corrected potential is therefore constant on the mass support at the minimum, and for a mass vanishing at the ends of an interval of length $L$, $\sigma_E^2\ge\pi^2/(4L^2)+A_M/(4L)$. At fixed $A_M$ the positive minimizer is the standard Dirichlet solution of the repulsive nonlinear Schr\"odinger equation \cite{CarrClarkReinhardt2000}, $m(x)=2kK(k)\operatorname{sn}(2K(k)x/L,k)/L$, with $k$ fixed by the norm. Here this familiar solution serves to minimize the normalized spectral variance of scattering at fixed material resource and length. For the variational characterization, note first that in $H_0^1(0,L)$ at fixed $\int m^2=A_M$ the functional $\int(m'^2+m^4)$ attains its minimum, by weak compactness and the compact one-dimensional embedding. Replacing the minimizer by its modulus preserves the norm and does not increase the functional. The Euler--Lagrange equation is $-m''+2m^3=\lambda m$, and a nonzero nonnegative solution is strictly positive in the interior by uniqueness for the initial-value problem. The first integral and the zero endpoint conditions give a single positive arch. With $c_k=2K(k)/L$, the Jacobi identity for $\operatorname{sn}$ gives $m=kc_k\operatorname{sn}(c_kx,k)$ and $\lambda=c_k^2(1+k^2)$, with norm
\[
 A_M=\frac{4K(k)}L\bigl[K(k)-\mathbb E(k)\bigr],
\]
where $K(k)$ and $\mathbb E(k)$ are the complete elliptic integrals of the first and second kinds. The right side increases strictly from zero to infinity on $0<k<1$, so the resource fixes the positive minimizer. The minimizer belongs to the relaxed class $H_0^1$; if smooth compactly supported profiles are required, the same infimum is approached by norm-preserving smooth approximations in $H^1$. The argument concerns the scalar zero-endpoint model, not an arbitrary multiband inverse problem. The trace identity also gives $\Delta E\ln(1/T_0)\le\pi A_M$ for any set of energies on which $T\le T_0$. Under a static lapse, with $\dd x_*=\dd\ell/N$ and $M_*=NM$, the integrated boost resource is $\int|M|\dd\ell$, whereas the spectral resource in Killing energy is $\pi\int N|M|^2\dd\ell$.

\medskip\noindent\textit{Spin and strong-field comparisons.}\par

Let two longitudinal spin channels have the same mass profile and potentials $V_s=V-s b$, $s=\pm1$. In the prescribed source-free minimal constitutive comparison of Volume~I \cite{HanMS,KarananasEtAl2021,KarananasShaposhnikovZell2024} (with $G$ Newton's constant and $c=\hbar=1$), $b=A'$ and $A(u)=3\arctan u/4$. The transmission of an unpolarized preparation and its normalized signed polarization are
\[
 \overline T=\tfrac12(T_++T_-),\qquad
 \mathcal P_T=\frac{T_+-T_-}{T_++T_-},\qquad J_{\rm pol}=\tfrac12|T_+-T_-|=\overline T|\mathcal P_T|.
\]
These are conditional flux readings, not the intrinsic staticity of a single spinor. They satisfy
\begin{equation}\label{pc:tun2:polresponse}
 \artanh |\mathcal P_T|=|\ln\cosh\zeta_+-\ln\cosh\zeta_-|
 \leq \tanh I_m\,|\Delta\zeta|,\qquad
 J_{\rm pol}\leq\frac{2}{3\sqrt3}|\Delta\zeta|.
\end{equation}
The first inequality uses $\zeta_\pm\leq I_m=\int|m|\dd x$ for massless leads, and the second uses $\sup|\partial_\zeta\sech^2\zeta|=4/(3\sqrt3)$. A high postselected polarization does not by itself imply an efficient spin output, a distinction that also arises in established spin-filter studies \cite{GhazaryanLemeshkoVolosniev2020}. The spectral compensation below refers specifically to two decoupled scalar Dirac channels with the same mass resource.

For smooth localized masses and massless leads write $\mathscr B_s=\ln(1/T_s)$ with $V_s=V-sb$. Since $\mathscr B_+-\mathscr B_-=-2\artanh\mathcal P_T$, the first two trace moments yield
\begin{equation}\label{pc:tun2:compensate}
 \int\artanh\mathcal P_T\dd E=0,\qquad \int E\artanh\mathcal P_T\dd E=\pi\int m^2 b\dd x.
\end{equation}
Moreover, the absolute integral of $\artanh\mathcal P_T$ is at most $\pi\int m^2\dd x$, by positivity and the two zeroth moments, and its positive and negative parts have equal integrals. A band of one sign with $|\mathcal P_T|\ge P_0$ has $\Delta E\artanh P_0\le\pi\int m^2/2$. Adding a third calibrated channel with $V_0=V$ gives
\begin{equation}\label{pc:tun2:axialtrace}
 \mathscr C_2=\int E^2(\mathscr B_++\mathscr B_--2\mathscr B_0)\dd E=2\pi\int m^2b^2\dd x.
\end{equation}
Let $\mathscr C_0=\int\mathscr B_0\dd E=\pi\int m^2\dd x$. In the prescribed flat source-free constitutive background of Volume~I, $b=\partial_x A$ with $A=3\arctan u/4$. For the canonical scalar $\phi=\sqrt{3/2}M_{\rm P}\arsinh u$, with $M_{\rm P}^{-2}=8\pi G$, one has $(\partial_\phi A)^2\le3\pi G$. Define the one-dimensional gradient cost per unit transverse area by $\mathscr E_{\rm grad}=\frac12\int|\phi'|^2\dd x$. Then $\mathscr E_{\rm grad}\ge\mathscr C_2/(12\pi^2Gm_{\max}^2)$. In the real positive-mass common forbidden cone $|E-V\pm b|\le qm$ with $0<q<1$, the spatial response envelope of Chapter~\ref{ch:sharp-transmission}, with mass coordinate $t(x)=\int_0^x m(y)\dd y$ and $K_q(t)=\min\{q/\sqrt{1-q^2},2qt,2q(I_m-t)\}$, combined with the Cauchy--Schwarz inequality gives
\[
 \begin{aligned}\mathscr E_{\rm grad}&\ge\frac{\artanh^2|\mathcal P_T|}{24\pi G\tanh^2 I_m\int K_q^2\dd x},\\
 J_{\rm pol}&\le\frac4{3\sqrt3}\sqrt{6\pi G\mathscr E_{\rm grad}\int K_q^2\dd x}.\end{aligned}
\]
For unitary finite-time evolution under two Hamiltonians that differ by the bounded operator $2b(t)$, the relative evolution in the interaction picture has Fubini--Study length at most $2\int_0^\tau\|b(t)\|_\infty\dd t$ \cite{AnandanAharonov1990}. For a common initial preparation and output effect, the pure-state trace-distance bound (with purification for a common mixed preparation) gives $J_{\rm pol}(\tau)\le\tfrac12\sin[\min(2\int_0^\tau\|b(t)\|_\infty\dd t,\pi/2)]$. Stationary resonance enhancement is thus distinct from finite-time distinguishability.

In the Klein window $V_L+m_L<E<V_R-m_R$, the established fermionic scattering quantization identifies the mean pair number per mode with $T$ and the no-pair probability of that mode with $1-T$, in the opposite-energy flux-channel convention where $T$ is the squared Bogoliubov coefficient of pair creation \cite{Klein1929,Nikishov1970,GavrilovGitman2016,Nishida2021}. The endpoint extension of the mass-budget bound gives
\[
 T\ge\sech^2\left(\int|M|\dd x+\tfrac12\artanh\frac{m_L}{E-V_L}+\tfrac12\artanh\frac{m_R}{V_R-E}\right).
\]
where the two radii are those of the opposite-energy open channels. With zero masses the one-dimensional pair rate per independent channel is $(V_R-V_L)/(2\pi)$ in natural units. For massless leads the first trace rule \eqref{eq:trace} does not depend on the field. In a long uniform field $\mathcal E$ of width $w$, an energy translation shifts the scattering region by $\delta E/(e\mathcal E)$. If edge contributions are subextensive, the constant bulk attenuation therefore occupies an energy width $e\mathcal E w$, and the trace $\pi m^2w$ gives $T=e^{-\pi m^2/(e\mathcal E)}$. This is a trace-budget derivation of the known Schwinger exponent \cite{Sauter1931,Schwinger1951,GavrilovGitmanCapacitor2016}. The mass and potential derivatives give $\Imag\tau_\beta=-\pi m/(e\mathcal E)$ and $\Imag\tau_1=0$; the magnitude of the former is half the Euclidean instanton length \cite{AffleckAlvarezManton1982,DunneSchubert2005}. The all-energy sum of the log opacity is neither the mean pair count nor the logarithm of the vacuum persistence.

\section{Matrix Extinction, Coherent Comparison and Quantum Environments}
\label{sec:environment}
A scalar trace cannot determine the cost of an individual preparation; the high-energy coefficient in \eqref{eq:asy} retains the missing matrix information. Forward-amplitude dispersion relations and extinction sum rules are established \cite{Purcell1969,Sohl2007,BernlandLugerGustafsson2011,MillerMonticone2026}, and the projected reference-delayed scattering sum rules of \cite{NingHan2026} concern a different observable. The result below identifies the complete integral of reflection plus reference discrepancy with the local mass matrix, rather than with a polarizability or a reference-domain delay. Its new physical content is this preparation-resolved resource identity, not the underlying harmonic analysis.

\begin{theorem}\label{th:extinction}
For the bounded, energy-independent, Hermitian, all-open equal-speed model of Section~\ref{sec:spectral-invariants}, the integrated squared difference between the output amplitudes and those of the massless reference equals the matrix mass budget:
\begin{equation}\label{eq:extinction}
 \int_{\mathbb R}\left[r^\dagger r+(I-\mathcal A)^\dagger(I-\mathcal A)\right]\dd E
 =\pi\mathcal M.
\end{equation}
In particular $\int r^\dagger r\,\dd E\preceq\pi\mathcal M$. The identity is an equality of finite-dimensional matrices, not merely of their traces.
\end{theorem}
\begin{proof}
Write $\Real\mathcal A=(\mathcal A+\mathcal A^\dagger)/2$. For any $u$, the real harmonic function $h(z)=u^\dagger[I-\Real\mathcal A(z)]u$ is bounded and nonnegative. By the ordinary Poisson formula,
\[
 \eta h(i\eta)=\frac1\pi\int_{\mathbb R}\frac{\eta^2}{E^2+\eta^2}h(E)\,\dd E.
\]
By \eqref{eq:asy} the left side tends to $u^\dagger\mathcal M u/2$, and monotone convergence and polarization give $\int 2(I-\Real\mathcal A)\,\dd E=\pi\mathcal M$. Flux conservation, $r^\dagger r=I-\mathcal A^\dagger\mathcal A$, then proves \eqref{eq:extinction} on expanding the squared difference. Each integrand on the left of \eqref{eq:extinction} is positive semidefinite.
\end{proof}
This is the Dirac-specific implementation of the classical sum-rule method based on the forward amplitude and the optical theorem \cite{Sohl2007}; the harmonic-analysis step itself is standard. Unlike the logarithmic trace identity, \eqref{eq:extinction} uses the phase and the complete reference-aligned forward matrix: the sum of the reflected flux and the squared forward discrepancy is a calibrated comparison with the massless output. A configuration that is transparent at an individual energy can still contribute through its forward phase. A coherent comparison over the full spectrum determines $\mathcal M$, including its off-diagonal entries by polarization, without recovering the spatial profile. Over a finite band the partial integral is an operator lower bound on $\pi\mathcal M$; an upper bound requires independent calibration of the tails. If $\mathcal M u=0$, positivity and continuity imply that both the reflection and the calibrated forward discrepancy vanish for this input at all real energies. Conversely, reference-aligned output without reflection over the entire spectrum implies $\mathcal M u=0$. At a single energy, unit transmission alone is weaker than reference-aligned forward output; the all-energy transparency result below is a different statement. Restoring the common velocity and $\hbar$ multiplies the spatial mass integral on the right of the spectral budgets by $1/(\hbar v)$. Quantitative enclosures of the tails and of measurement errors are developed in Chapter~\ref{ch:finite-inference}.

A distinguishable carrier coupled to a finite-dimensional quantum environment is described exactly by \eqref{eq:multi} on the tensor product of its two directional components with the environment. The environment Hamiltonian, including interactions internal to the environment, is part of $V_\pm$, and $E$ is the total energy. This is the inelastic multichannel construction \cite{WingreenJacobsenWilkins1988,BoncaTrugman1995,CaldeiraLeggett1983}, not a replacement for the quantum many-body problem of identical carriers. A constant Hermitian free environment Hamiltonian in the leads changes the momenta but, for the unbounded massless Dirac dispersion, closes no channels; its free lead phases must be included in the end-face calibration, and in the finite interaction region it can be included in $V_\pm$. All channels of the retained model must be open, and a finite-dimensional projection of an actual environment need not preserve this property.

Projecting an environment-resolved record is a first example of information loss. Let $P_0$ be a projection in environment space, extended to both directions, and define the one-sided Green-function operator $\Pi=iG^r(x^+,x;E)J$ in the full model. Then $\Pi^2=\Pi$: with $X$ and $\Phi$ as in the one-sided Green-function construction of Chapter~\ref{ch:causal-transport}, $G^r=-i\Phi X^\dagger$ and $X^\dagger J\Phi=I$; for general normalizations $\Pi=\Phi(X^\dagger J\Phi)^{-1}X^\dagger J$. Projection onto the visible channel gives $\Pi_0=P_0\Pi P_0$ and
\[\Pi_0-\Pi_0^2=P_0\Pi(I-P_0)\Pi P_0.\]
This identity gives the defect of the two-component weak-readout relation when the environment is not resolved. If $P_0$ has environment rank one, expand $\Pi_0=(p_0 I+\boldsymbol p\cdot\boldsymbol\tau)/2$ and define the three normalized weak readouts from $G^r_{00}$, with denominator $i\tr G^r_{00}$ whenever it is nonzero: $D_\w=p_0/p_3$, $S_\w=ip_2/p_3$ and $P_{5,\w}=-ip_1/p_3$. Then
\[ D_\w^2+S_\w^2+P_{5,\w}^2=1+\frac{4\det\Pi_0}{(\tr\Pi_0 J)^2}.\]
The defect can be complex and can vanish even when the complement is coupled; it is neither a positive entanglement measure nor a necessary and sufficient test of nonlocality. Without projection, a rank-one weak readout obeys the familiar Pauli identity. Eliminating the complement is precisely the Feshbach--L\"owdin Schur complement \cite{Feshbach1958,Lowdin1951},
\[
 \Sigma^r_{00}(x,x';E)=H_{0e}(x)G^r_e(x,x';E)H_{e0}(x')
\]
for local off-diagonal couplings. This self-energy is generally nonlocal and energy dependent, and the projector identity requires the local all-open extension.

Inclusive transmission provides a different comparison. For a fixed incoming environment density operator $\rho$, \eqref{eq:major} implies
\begin{equation}\label{eq:envfloor}
 T_{\rm tot}(E)=\tr(\rho t^\dagger t)\ge\sech^2\left(\int_0^L\|M(x)\|\dd x\right).
\end{equation}
When $M=0$, $t=e^{iEL}W_+(L)$ with $W_+(L)=\mathcal P\exp(-i\int V_+\dd x)$, and $T_{\rm tot}=1$. The floor concerns inclusive rather than postselected transmission. Phonons, impurity spins, plasmons or a distinguishable interacting liquid fit this description only once the actual coupling and the retained all-open channels are specified. The norm proof extends to an infinite auxiliary space provided that the block-diagonal generator defines unitary propagators, the bounded off-diagonal mass is integrable, the corresponding $J$-unitary transfer operator exists with bounded inverse, and the scattering block inverse exists. The block inverse then follows from $J$-unitarity ($U_{11}$ and $U_{22}$ are bounded below and onto), and the operator floor from the same norm argument. Trace identities and determinant claims do not follow from these operator-norm hypotheses alone.

A conditioned amplitude, by contrast, retains a specified output preparation. Assume now finite $N$, equal speeds, smooth compactly supported couplings and a scalar mass $M(x)I$. For normalized environment states $i,f$, compare the observed amplitude $t_{fi}=\langle f|t|i\rangle$ with the massless reference amplitude $t^{(0)}_{fi}=\langle f|W_+(L)|i\rangle$, with the free phase removed. Removing the mass leaves the same-direction environment transitions intact.
\begin{proposition}\label{th:conditional}
For $t^{(0)}_{fi}\ne0$, let $z_j$ denote upper-half-plane zeros of $t_{fi}(z)$, counted with multiplicity. Then
\begin{equation}\label{eq:cond} \int_{\mathbb R}\ln\frac{|t^{(0)}_{fi}|^2}{|t_{fi}(E)|^2}\,\dd E=\pi\int_0^L |M|^2\dd x-4\pi\sum_j\Imag z_j.\end{equation}
The integral is absolutely convergent under the smooth compact-support hypotheses above; isolated real zeros have locally integrable logarithms. For every fixed incoming density operator $\rho$,
\begin{equation}\label{eq:incl} \int_{\mathbb R}-\ln T_{\rm tot}(E)\,\dd E\le\pi\int_0^L|M|^2\dd x.\end{equation}
The trace identity \eqref{eq:trace} gives $N\pi\int|M|^2$ for the sum over transmission eigenchannels.
\end{proposition}
\begin{proof}
For $M(x)I$ the gauged mass obeys $C^\dagger C=|M|^2I$. The analytic construction in Section~\ref{sec:spectral-invariants} then gives
\[
 e^{-izL}t(z)=W_+(L)\left[I-\frac{iI}{2z}\int_0^L|M|^2\dd x+O(|z|^{-2})\right].
\]
Therefore $a_{fi}(z)=e^{-izL}t_{fi}(z)/t^{(0)}_{fi}$ is bounded and analytic in the upper half-plane, extends locally across its boundary, and tends uniformly to 1 at infinity, so it has finitely many zeros in the open upper half-plane. Factor them out with $B(z)=\prod_j(z-z_j)/(z-\bar z_j)$. Under these hypotheses there is no singular inner factor: the extension across each finite real point excludes a singular boundary measure, and the uniform limit excludes an exponential factor at infinity. Equivalently, one can use the zero-free logarithm of $a_{fi}/B$ and indent the contour around isolated real zeros. The standard Hardy-space factorization and dispersion relation \cite{Duren1970,Bode1945} give
\[
 \int\ln|a_{fi}(E)|\dd E=-\frac\pi2\int_0^L|M|^2\dd x+2\pi\sum_j\Imag z_j.
\]
The real part of the $1/E$ coefficient of $a_{fi}$ vanishes, which ensures the required logarithmic integrability at high energy. This proves \eqref{eq:cond}. For a pure input $i$, expand in any orthonormal output basis and set $w_f=|t^{(0)}_{fi}|^2$. These weights sum to one, and $T_{\rm tot}\ge\sum_{f:w_f>0} w_f |a_{fi}(E)|^2$, so Jensen's inequality gives $-\ln T_{\rm tot}\le\sum_{f:w_f>0} w_f[-\ln |a_{fi}(E)|^2]$. Integration gives the stronger bound $\pi\int|M|^2\dd x-4\pi\sum_{f:w_f>0} w_f\sum_j\Imag z_{j,fi}$, and hence \eqref{eq:incl}. A mixed input follows by applying Jensen's inequality to its convex decomposition.
\end{proof}
The Blaschke correction is the usual Hardy-space contribution to a logarithmic dispersion relation; see also the calibrated electromagnetic scattering sum rules \cite{MillerMonticone2026,NingHan2026,Padilla2024} and the complex-delay analysis of \cite{Chen2021}. Here the comparison is with the massless environment evolution. The conditional integral can be negative, because a mass can enhance a selected transition relative to its reference. The normalization requires $t^{(0)}_{fi}\ne0$.

The inclusive estimate also has a matrix-mass form. Keep the finite, all-open, smooth equal-speed hypotheses, but allow a general $M(x)$. The same Riccati expansion gives
\[
 e^{-izL}t(z)=W_+(L)\left[I-\frac{i}{2z}\int C^\dagger C\dd x+O(|z|^{-2})\right].
\]
For a pure incoming state $i$, choose $f=W_+(L)i$, so that $t^{(0)}_{fi}=1$ and the coefficient of $-i/(2z)$ is the real nonnegative number $\int\|C(x)i\|^2\dd x$. The scalar factorization above applies to this matched amplitude, with the corresponding zero correction. Since $|\langle W_+(L)i|t|i\rangle|^2\le\|t i\|^2$, its integrated opacity bounds the inclusive opacity from above. Averaging over a pure-state decomposition of $\rho$ and applying Jensen's inequality yields
\[
 \int_{\mathbb R}-\ln T_{\rm tot}(E)\dd E\le\pi\int_0^L\tr(\rho C^\dagger C)\dd x,
 \qquad C=W_-^\dagger M W_+.
\]
For an arbitrary postselection with a matrix mass, the $1/E$ coefficient of the logarithmic modulus need not vanish, so the absolute-convergence argument for \eqref{eq:cond} does not extend. An expectation of a matrix logarithm is distinct from the logarithm of an inclusive probability, and infinite auxiliary spaces require additional analytic and trace estimates.

The matched comparison extends from a single input state to a whole subspace. We keep the finite-dimensional, all-open, equal-speed, smooth compact-support hypotheses, so that the uniform high-energy expansion of $\mathcal A$ holds. The calibrated reference is fixed throughout the spectrum; it is not optimized separately at each measured energy.

\begin{theorem}\label{th:subspace}
Let $Y:\mathbb C^k\to\mathbb C^N$ be a fixed isometry specifying a prepared input subspace, $P_Y=YY^\dagger$, and define
\[
 B_Y=Y^\dagger\mathcal A Y,\qquad G_Y=Y^\dagger\mathcal A^\dagger\mathcal A Y,
 \qquad a_Y(z)=\det B_Y(z).
\]
Let $z_j$ denote the upper-half-plane zeros of $a_Y$. Then the three nonnegative terms below exhaust the subspace mass budget:
\begin{align}\label{eq:subbudget}
 &\int_{\mathbb R}-\ln\det G_Y(E)\,\dd E
 +\int_{\mathbb R}\ln\frac{\det G_Y(E)}{|\det B_Y(E)|^2}\,\dd E\notag\\
 &\hspace{18mm}+4\pi\sum_j\Imag z_j
 =\pi\tr(Y^\dagger\mathcal M Y).
\end{align}
In particular the first term is at most the right side, and the second term is at least
\begin{equation}\label{eq:leak}
 \int_{\mathbb R}\|(I-P_Y)\mathcal A(E)Y\|_F^2\,\dd E,
\end{equation}
where $\|\cdot\|_F$ is the Frobenius norm. The sum of the logarithmic terms is the opacity of the matched subspace amplitude, not the opacity of an incoherent mixture.
\end{theorem}
\begin{proof}
By the smooth high-energy expansion following \eqref{eq:asy}, $a_Y=1-i\tr(Y^\dagger\mathcal M Y)/(2z)+O(z^{-2})$. The coefficient is real before multiplication by $-i$, and the amplitude tends uniformly to one, so the Hardy-space factorization and contour identity of Proposition~\ref{th:conditional} give $\int-2\ln|a_Y|=\pi\tr(Y^\dagger\mathcal M Y)-4\pi\sum_j\Imag z_j$. Zeros at finite real points are isolated and have locally integrable logarithms. Write $L_Y=(I-P_Y)\mathcal A Y$, so that $G_Y=B_Y^\dagger B_Y+L_Y^\dagger L_Y$, and $0\prec G_Y\preceq I$ because the real-axis transmission is invertible and contractive. Hence the ratio in \eqref{eq:subbudget} is at least one, and splitting the scalar logarithm proves the identity. Away from the zeros put $R_Y=G_Y^{-1/2}L_Y^\dagger L_YG_Y^{-1/2}$. Its eigenvalues lie in $[0,1)$, and since $G_Y^{-1}\succeq I$ the second integrand satisfies $-\ln\det(I-R_Y)\ge\tr R_Y\ge\tr(L_Y^\dagger L_Y)$. The estimates extend through isolated real zeros in the integral, and the high-energy behavior gives convergence of both logarithmic terms.
\end{proof}
The second term measures the loss of coherent return into the calibrated output subspace $W_+(L)Y$ relative to inclusive transmission. When the angles are defined with the orthonormal frame $\mathcal A YG_Y^{-1/2}$, its determinant ratio is the reciprocal of the product of the squared cosines of the principal angles \cite{BjorckGolub1973} between that subspace and the transmitted subspace. The budget thus distinguishes attenuation from redistribution into orthogonal outputs. For $k=N$ the leakage vanishes and $a_Y$ is zero-free, since the transmission is invertible in the upper half-plane, and the standard matrix trace identity is recovered. If $\int\|M\|\dd x<\ln2$, the forward-block equation and the contractive Riccati solution imply $\|\mathcal A(z)-I\|\le\exp(\int\|M\|)-1<1$, so every matched compression is zero-free; this sufficient condition is not necessary.

For a fixed density operator $\rho$ of trace one, one may instead use the scalar amplitude $a_\rho=\tr(\rho\mathcal A)$, which is realized as an overlap with a fixed purification of the preparation (the purification construction is standard \cite{Uhlmann1976}; no maximization over purifications is performed). Let $T_\rho=\tr(\rho\mathcal A^\dagger\mathcal A)$; the Cauchy--Schwarz inequality gives $|a_\rho|^2\le T_\rho$. The first coefficient of $a_\rho$ is $-i\tr(\rho\mathcal M)/(2z)$, so the exact analog of \eqref{eq:subbudget} is
\begin{align}\label{eq:rhobudget}
 \int -\ln T_\rho\,\dd E+\int\ln\frac{T_\rho}{|a_\rho|^2}\,\dd E
 +4\pi\sum_j\Imag z_{j,\rho}=\pi\tr(\rho\mathcal M).
\end{align}
This strengthens the inclusive estimate and identifies a nonnegative deficit due to the loss of matched overlap and to complex zeros. Measuring the additional term requires a coherent reference comparison; the inclusive probability alone does not determine it. As before, the reference is not reoptimized at each energy.

Full transmission Gram matrices in a known incident basis determine the cost without any measurement of the output phase, because the independently calibrated reference fixes the normalized minimum-phase spectral factor. The factorization is classical; what is specific to the Dirac problem is that its high-energy coefficient is the physical mass matrix. The result recovers an integrated resource, not the spatial potential \cite{KorotyaevMokeev2023}.

\begin{theorem}\label{th:factor}
Within the calibrated class of Section~\ref{sec:spectral-invariants}, full real-axis data $G(E)$ uniquely determine $\mathcal A(z)$ and $\mathcal M$. A fixed input vector $u$ is transparent at every energy, $G(E)u=u$ for all $E$, if and only if $C(x)u=0$ almost everywhere. In that case $\mathcal A(E)u=u$ for all $E$.
\end{theorem}
\begin{proof}
The normalized factor is a special case of matrix spectral factorization \cite{WienerMasani1958,WongThomas1961,Ephremidze2008}. If $G_1=G_2$, the analytic matrix $H=\mathcal A_2\mathcal A_1^{-1}$ and its inverse are bounded and unitary on the real axis. By the maximum principle both are contractions in the upper half-plane, so $H$ is unitary there and hence constant by holomorphy. The normalization \eqref{eq:asy} makes it the identity, which then determines $\mathcal M$.

If $G(E)u=u$, then $\mathcal A(E)u=\mathcal A(E)^{-\dagger}u$ on the boundary. Extend the left side to the upper half-plane and the right side, as $[\mathcal A(\bar z)^{-1}]^\dagger u$, to the lower half-plane. Their common continuous boundary values define a bounded entire vector by Morera's theorem, and the limit at large imaginary energy makes it equal to $u$. By \eqref{eq:asy}, $\mathcal M u=0$, so $C(x)u=0$ almost everywhere. Conversely, when $Cu=0$ an incident right-moving state along $u$ has the exact gauged solution $(e^{iEx}u,0)^t$.
\end{proof}

The full probability matrix is obtained by polarization of $u^\dagger G u$ and requires no measurement of output phases, although its reconstruction still requires coherent control of the incoming basis. The eigenvalues alone do not identify the orientation of $\mathcal M$.

\begin{corollary}\label{th:maj}
For two systems with the same input dimension and compatible reference calibration, write
\[
 X(E)=G_1(E)^{-1/2}G_2(E)G_1(E)^{-1/2},\qquad
 b_j(E)=\lambda_j^\downarrow(\ln X(E)).
\]
Then the eigenvalue vector of $\mathcal M_1-\mathcal M_2$ is majorized by $\pi^{-1}\int b(E)\dd E$. Explicitly,
\begin{equation}\label{eq:maj}
 \sum_{j=1}^k\lambda_j^\downarrow(\mathcal M_1-\mathcal M_2)
 \le\frac1\pi\int_{\mathbb R}\sum_{j=1}^k b_j(E)\dd E,\quad 1\le k\le N,
\end{equation}
with equality for $k=N$. Consequently, for $1\le p\le\infty$,
\[
 \|\mathcal M_1-\mathcal M_2\|_{S_p}\le\frac1\pi\int_{\mathbb R}\|\ln X(E)\|_{S_p}\dd E .
\]
If $G_2(E)\succeq G_1(E)$ for all $E$, then $\mathcal M_2\preceq\mathcal M_1$.
\end{corollary}
\begin{proof}
Let $H=\mathcal A_2\mathcal A_1^{-1}$. On the real line $H^\dagger H=\mathcal A_1^{-\dagger}G_2\mathcal A_1^{-1}$ is unitarily similar to $X$, so its logarithmic singular-value sums are $\frac12\sum_{j\le k}b_j$. The function $\ln\|\wedge^k H(z)\|$ is bounded and subharmonic, by the classical subharmonicity of the logarithm of the norm of an analytic operator function (or of its exterior power); the singular-value statement is given explicitly in \cite{Aupetit1997}. Its Poisson majorant bounds its value at $i\eta$. On the other hand, \eqref{eq:asy} gives $H(i\eta)=I+(\mathcal M_1-\mathcal M_2)/(2\eta)+o(\eta^{-1})$. Multiplying the majorant by $2\eta$ and letting $\eta\to\infty$ yields \eqref{eq:maj}. Dominated convergence applies because the real-axis relative log eigenvalues are bounded in absolute value by $\|\ln G_1\|_{\op}+\|\ln G_2\|_{\op}$, which is integrable by \eqref{eq:trace}. Equality of the traces is exactly the difference of the two trace identities. The Schatten bound follows from the convexity of symmetric norms and Minkowski's integral inequality. For the order statement, the inequality for the sum of the $N-1$ largest eigenvalues together with equality of the traces (or the largest-eigenvalue bound with the roles reversed) gives $\lambda_{\min}(\mathcal M_1-\mathcal M_2)\ge0$.
\end{proof}

Setting the second system to the reference $G_2=I$ yields
\begin{equation}\label{eq:eigenmass}
 \lambda^\downarrow(\mathcal M)\prec\frac1\pi\int_{\mathbb R}\lambda^\downarrow(-\ln G(E))\dd E.
\end{equation}
Equation~\eqref{eq:eigenmass} constrains the mass eigenvalues by the sorted transmission eigenvalues without recovering their eigenvectors. The subharmonic norm estimate is standard; the transport statement \eqref{eq:maj} concerns the high-energy coefficient of a normalized ratio.

As a numerical illustration of the distinct spectral records, take two constant mass slabs of lengths $0.8$ and $0.6$ with vanishing diagonal potentials and matrices
\[
 M_1=\begin{pmatrix}.26&.12i&0\\.08&.38&.04\\.02i&0&.12\end{pmatrix},\qquad
 M_2=\begin{pmatrix}.08&.08&.04\\.16i&.09&.16\\.09&.12i&.23\end{pmatrix}.
\]
Their total integrated norm is less than $\ln 2$, so the matched amplitudes are zero-free. The piecewise-constant case satisfies the required expansion directly: besides $C(x)/(2E)$, the linear Riccati term contains finitely many jump exponentials of order $1/E$, whose integrals against $C^\dagger$ over the finitely many constant segments are $O(E^{-2})$. The same holds on the closed upper half-plane, by the bounded decaying exponential and integration on each segment, and the nonlinear term is $O(E^{-2})$ by the small-solution argument. These slabs can therefore be used for the analytic budgets directly, or as limits of smooth approximations. For $Y$ the orthonormalization of the columns $(1,0,i)^t,(0,1,1)^t$ and for $\rho=\operatorname{diag}(.2,.3,.5)$, the theoretical subspace and mixed-state budgets are $0.736431206$ and $0.284188471$. Transfer matrices computed directly from the singular value decomposition of each constant $M_j$, with composite Simpson quadrature of step $0.025$, give the truncated integrals below. The operator residual is the relative Frobenius difference between the partial integral of \eqref{eq:extinction} and $\pi\mathcal M$.
\begin{center}
\begin{tabular}{rrrrr}\toprule
$E_c$ & operator residual & subspace opacity & leakage & subspace sum\\\midrule
25 & $1.5060\times10^{-2}$ & .723363006 & .002707876 & .726070882\\
100 & $3.7372\times10^{-3}$ & .731125649 & .002725325 & .733850975\\
400 & $9.3266\times10^{-4}$ & .733057469 & .002729679 & .735787147\\\bottomrule
\end{tabular}
\end{center}
At $E_c=400$ the mixed-state partial sum is $0.283945066$ (inclusive opacity $0.278987837$, coherent deficit $0.004957230$). These partial integrals are floating-point model checks from earlier computations (Appendix~\ref{app:numerical}), not interval-arithmetic certificates or experimental data. The variation-based tail certificate for the same slabs is given in Chapter~\ref{ch:finite-inference}, together with its derivation and error budget. The analytic identities themselves refer to the full energy axis.

The distinction between a prepared coherent carrier and a statistical ensemble also affects resource inference. Define $\theta=k_B T_{\rm therm}$ in energy units and $w_\theta(E)=(4\theta)^{-1}\sech^2(E/2\theta)$. For a fixed underlying transmission $T(E)$, the linear conductance of the coherent single channel is $G(\mu,\theta)=G_0(T*w_\theta)(\mu)$, where $G_0$ is the conductance quantum including only the degeneracy actually counted. For fixed $M$, an ensemble of real electrostatic potentials has $\int-\ln\langle T\rangle\dd E\le\pi\int|M|^2\dd x$. For a fixed coherent $T$, the thermal opacity $\Phi(\theta)=\int\ln[G_0/G(\mu,\theta)]\dd\mu$ is nonincreasing in $\theta$, and
\[0\le\Phi(\theta)\le\Phi(0)=\pi\int|M|^2\dd x.\]
The trace identity and Jensen's inequality give the ensemble bound and the upper bound on $\Phi$. For monotonicity, note that the characteristic function of the thermal kernel is $\pi\theta s/\sinh(\pi\theta s)$. For $\theta_2>\theta_1>0$, the ratio of its values at $\theta_2$ and $\theta_1$ is itself a characteristic function, by the self-decomposability of the hyperbolic-sine law \cite{JurekYor2004}. Thus $w_{\theta_2}=w_{\theta_1}*\nu$ for a probability measure $\nu$, and convexity of $-\ln$ followed by translation-invariant integration gives the monotonicity. The floor \eqref{eq:major} also holds for the averaged transmission.

In device units the gap budget is $(\pi/\hbar v)\int(E_g/2)^2\dd x$; it is not a universal bound on arbitrary real conductances. Temperature, gating or disorder may change the gap and the Hamiltonian itself, and a comparison then needs independent calibration of those changes. In a Landauer device whose transmission is bounded below by the same constant throughout the occupied bias window, the current has the corresponding lower bound $G_0|U_{\rm bias}|\sech^2(\int|M|\dd x)$ at a common reservoir temperature, provided that no additional modes, thresholds or series resistances are included. For ideal constant-field interband motion the Zener--Kane exponent is $\pi E_g^2/(4\hbar v|eF|)$ \cite{Kane1960,Zener1932}; a finite interaction interval is a different boundary-value problem.

\section{Extended Dynamics and the Scope of Spectral Comparison}
\label{sec:extensions}
The preceding results are exact for the specified local, energy-independent, all-open Dirac model; they do not imply that every experimentally observed transmission spectrum obeys the same trace identity. The cases below show which ingredients survive when the physical carrier, its environment or the lead dispersion changes. They extend the same comparison procedure to other models and are not used as assumptions in the optimization theorems of the following chapters.

If the visible two-component channel is described by a complex self-energy instead of the full Hermitian extension, the unitary scattering comparison is no longer available. Consider first a prescribed local complex self-energy $\Sigma_0 I+\Sigma_1\beta+\Sigma_2\beta_5$. At each fixed energy the two-component generator is traceless (an additional $\alpha$ component can be removed as an overall spatial phase, provided it is suitably calibrated), and an adjoint row solving $\ell'=-\ell G$ takes the place of the Hermitian conjugate of a forward state. By Pauli algebra the rank-one bilinear weak values satisfy $D_\w^2+S_\w^2+P_{5,\w}^2=1$ wherever they are defined, and the variational clock remains $i\partial_\lambda\ln t$ with $\Sigma$ held fixed. A self-energy that depends on energy or on the parameter introduces extra derivatives if it is allowed to vary during the comparison.

For complex $\varepsilon=E-V-\Sigma_0$ and complex $m_S,m_P$ including their self-energy components, the transfer matrix $U\in SL(2,\mathbb C)$ has singular values $e^{\pm d_3/2}$ with $\cosh d_3=\tfrac12\tr U^\dagger U$. The Hermitian part of its generator is $-\Imag\varepsilon\,\tau_3+\Real m_S\,\tau_2-\Real m_P\,\tau_1$. Norm growth and $t=1/U_{22}$ give
\[ d_3\le2\int\sqrt{(\Real m_S)^2+(\Real m_P)^2+(\Imag\varepsilon)^2}\dd x,\qquad |t|^2\ge e^{-d_3}.\]
This is the singular-value geometry of $SL(2,\mathbb C)$ with a transfer-norm estimate, not the Hermitian transmission floor. A finite scattering amplitude is assumed, excluding a pole at $U_{22}=0$, and gain may give $|t|^2>1$. With absorption, the transmitted intensity is in general not a normalized probability for an environment-inclusive process. For Hermitian local dynamics $d_3=d_H$, whereas arbitrary nonlocal kernels need not retain any of these two-component properties.

A time-dependent local Hermitian field retains an inclusive flux interpretation but replaces the single-energy channels by temporal modes. For a real mass and a prescribed electromagnetic field in one space dimension,
\[
 i\partial_t\psi=[\alpha(-i\partial_x-eA)+eV+m\beta]\psi.
\]
Let $(\partial_t\pm\partial_x)\theta_\pm=eV\mp eA$ and set $\psi_\pm=e^{-i\theta_\pm}\chi_\pm$. The substitution removes the two diagonal fields, and the upper off-diagonal entry becomes $m e^{i\Theta}$ with $\Theta=\theta_+-\theta_-$; in our lower-block convention $M=m e^{-i\Theta}$. Then
\[(\partial_t^2-\partial_x^2)\Theta=2e(-\partial_x V-\partial_t A).\]
This is a directional phase transformation, related to familiar chiral transformations \cite{Coleman1975}, with boundary data and homogeneous solutions fixed by the preparation. It does not prove that a gapless quantum field has no electromagnetic response: a gapless one-carrier wave packet has no directional reflection in this model, but phase, energy exchange, occupation effects and the axial anomaly can remain.

Written as spatial transfer on $L^2(\mathbb R_t)$, the equation has diagonal operators involving $i\partial_t-eV\pm eA$ and an off-diagonal operator of multiplication by $M(x,t)$. If these generate well-defined unitary diagonal propagators in $x$, with bounded integrable $\sup_t |M(x,t)|$ and compatible incoming and outgoing temporal packet conditions, the norm proof of \eqref{eq:envfloor} gives a time-integrated flux bound for each incident packet:
\[T_{\rm packet}\ge\sech^2\left(\int_0^L\sup_t |M(x,t)|\dd x\right).\]
This is not a statement about arbitrary filled Fermi seas or massive lead thresholds. Floquet scattering itself is standard \cite{TienGordon1963,Shirley1965,MoskaletsButtiker2002}. For periodic coefficients, the time harmonics at a quasienergy $\epsilon\in[0,\Omega)$ form an infinite auxiliary space. A finite compression to $N$ harmonics has, by the trace identity \eqref{eq:trace}, a whole-energy identity with right side $\pi\int\tr M_N^\dagger M_N$, which for a Toeplitz compression typically grows as $N\pi\int\langle|M|^2\rangle_t$. Folding the energy axis therefore cannot by itself justify passage to the trace over the infinite zone. This suggests the following trace-density identity.
\begin{conjecture}\label{con:floquet}
With sufficient regularity and a well-defined Fredholm logarithm in the infinite all-open harmonic space,
\[
 \int_0^\Omega\Tr\ln[(t(\epsilon)^\dagger t(\epsilon))^{-1}]\dd\epsilon
 =\pi\int\langle |M(x,t)|^2\rangle_t\dd x.
\]
\end{conjecture}
The static case follows by summing $T(\epsilon+n\Omega)$ and unfolding the zone. The periodic case requires convergence in trace norm, or of the integrated trace, and control of the truncated sideband boundaries; agreement of finite truncations in numerical experiments is supporting evidence only. A many-fermion no-reflection probability further requires specified occupations and the determinant of the appropriate occupied block, as in full counting statistics \cite{LevitovLesovik1993}, not an indiscriminate product over infinitely many harmonics.

A homogeneous pulse offers a complementary comparison in momentum space. Consider an independent two-level momentum mode $H_k(t)=(k-eA(t))\alpha+m\beta$ with $m>0$, prepared in the negative-energy state, and read out the final positive-energy occupation $n_k$. The Bloch vector rotates about the instantaneous direction of the Hamiltonian; this is ordinary two-state dynamics \cite{Zener1932,Dykhne1962,DavisPechukas1976}. Bounds from the length of the path of instantaneous eigenstates are established in \cite{HatomuraKato2020}; the angular bound below yields an integrated pulse budget for the Dirac mode. If $\vartheta_k$ is the angle of $(k-eA,m)$, then
\[
 n_k\le\sin^2\!\left(\tfrac12\min\{\pi,\int|\dd\vartheta_k|\}\right).
\]
For a monotone sweep of the kinetic momentum with total displacement $|q|=|e\int E\dd t|$, the right side equals the sudden-kick probability, and in one dimension, for one counted species,
\begin{equation}\label{eq:pulse}\frac{N_{\rm pair}}{L}\le\frac1{2\pi}\int\sin^2\left(\frac{\vartheta_k(+\infty)-\vartheta_k(-\infty)}2\right)\dd k\le\frac{q^2}{16m}.\end{equation}

In the instantaneous rotating frame the rotation generated by the Hamiltonian cannot change the angle to its own axis. The motion of the axis changes that angle at most at rate $|\dot\vartheta_k|$, so its total variation bounds the excitation angle. For a monotone sweep this is the endpoint angular distance, attained in the instantaneous limit. The angle difference is the integral of $m/(p^2+m^2)$ over an interval of length $|q|$, and the triangle inequality in $L^2(\dd k)$ bounds its norm by $|q|(\pi/2m)^{1/2}$; with $\sin^2(s/2)\le s^2/4$ this gives \eqref{eq:pulse}.

The result is a mode-resolved statement for a prescribed field without carrier backreaction or collisions. Transverse integrals in higher dimensions need separate ultraviolet control, since a modewise estimate need not give a finite total density. The sign of the momentum displacement is immaterial. For a finite-time transition amplitude $\mathcal b_k=\langle f|U(t_f,t_i)|i\rangle$ with parameter-independent boundary spinors, variation gives $i\partial_m\ln\mathcal b_k=\int S_\w\dd t$ and $i\partial_k\ln\mathcal b_k=\int D_\w\dd t$, where the weak values use the forward- and backward-evolved spinors. If the boundary energy eigenstates depend on the parameter, the derivatives of both spinors must be added; approximate chirality at large momentum is not exact independence. For a linear infinite sweep the Landau--Zener result $n_k=e^{-\pi m^2/|eE|}$ gives $-\partial_m\ln n_k=2\pi m/|eE|$. Its relation to the mass derivative of semiclassical instanton actions \cite{AffleckAlvarezManton1982,DunneSchubert2005} does not turn an approximate saddle action for a general pulse into an exact trajectory time.

The modewise result presumes independent occupations; for identical carriers the statistical preparation and the many-body dynamics must also be specified. Noninteracting fermions in a static device are governed by its one-particle scattering matrix, and the usual Landauer current and binomial counting in a bias window are established \cite{Datta1995,LevitovLesovik1993}. For a long-time ideal filled incident stream, the leading log probability of no reflection is $\tau/(2\pi)\int\ln T\dd E$ over the specified occupation window, in natural units. Extending that window to the whole real line is a mathematical limiting preparation, not a physical device of infinite density.

For a regulated identical-fermion model define $N_5=N_R-N_L=\int\psi^\dagger\alpha\psi\dd x$, $\widehat S=\psi^\dagger\beta\psi$ and $\widehat P_5=\psi^\dagger\beta_5\psi$. If the interaction is built from directional densities and commutes with $N_R$ and $N_L$, the canonical commutators give
\[\dot N_5=2\int(m_S\widehat P_5-m_P\widehat S)\dd x.\]
In continuum gauge-field regularizations, boundary flux and possible anomalous terms must be included \cite{Adler1969}. In the stated regulated closed system, $M=0$ conserves the directional numbers; this neither excludes all redistribution of momentum within a direction nor fixes a contact conductance. For a distinguishable carrier coupled to the density of an interacting environment, Section~\ref{sec:environment} can apply, including excitations of that environment, but exchange between identical mobile particles and Pauli blocking are not captured by that construction. In particular, a generic self-consistent $GW$ self-energy \cite{Hedin1965} is not exactly equivalent to a prescribed local all-open auxiliary Hamiltonian. For interacting one-dimensional leads, the established Luttinger-liquid flow of an impurity can suppress low-energy transport even at finite bare barrier strength \cite{Haldane1981,KaneFisher1992}; this lies outside the transmission floor for noninteracting leads.

The distinction between identical-particle exchange and a local auxiliary environment motivates a different spectral comparison for a static nonlocal exchange operator. Let $H=H_0+\Sigma_x$, with $H_0$ a local Dirac carrier and $\Sigma_x=\Sigma_x^\dagger$ a static trace-class perturbation, for example a finite-rank sum $\sum_a\lambda_a|g_a\rangle\langle g_a|$ with $g_a$ smooth, compactly supported and in the domain of $H_0$. An arbitrary continuous compactly supported integral kernel need not be trace class. Self-adjointness preserves the global scattering flux, but a nonlocal kernel need not conserve the local two-component current within its support, so the local transfer proof of the opacity identity no longer applies.

For the pair $(H,H_0)$ the Krein spectral shift $\xi$ satisfies the trace formula, and the Birman--Krein theorem relates the relative scattering determinant to $e^{-2\pi i\xi}$ \cite{Krein1953,BirmanKrein1962}; on the continuum, with matched asymptotic calibration, this is the determinant of $S S_0^{-1}$ in the common scattering representation. A continuous phase alone determines $\xi$ only up to the appropriate integer branch, and singular spectral contributions, including embedded eigenvalues if present, must not be discarded. Under the trace-class hypotheses for the first moment, and for the second moment assuming in addition that $H^2-H_0^2$ is trace class and that the cutoff trace formula passes to $f(E)=E^2$ with absolutely convergent moments,
\begin{align*}
 \int\xi(E)\dd E&=\Tr\Sigma_x,\\
 \int E\xi(E)\dd E&=\tfrac12\Tr(H^2-H_0^2)=\tfrac12\Tr(\Sigma_x^2+H_0\Sigma_x+\Sigma_xH_0).
\end{align*}
The last equality requires the products and their extensions to be defined on a compatible domain. The first identity is a standard trace-class identity; the second is a trace-moment specialization and does not follow from mere continuity of a kernel. If $\xi$ is absolutely continuous, vanishes at both infinities and satisfies $E\xi(E)\to0$, the difference of the Wigner--Smith trace delays is $-2\pi\xi'(E)$, and
\[\int\Delta\tau_{\rm WS}\dd E=0,\qquad \int E\Delta\tau_{\rm WS}\dd E=2\pi\Tr\Sigma_x.\]
These are applications of known spectral-shift and lifetime theory \cite{Smith1960,Friedel1952}. The trace of a Fock kernel $-U(x-x')\rho(x,x')$ may reduce to $-U(0)\int\tr\rho(x,x)\dd x$ when the trace and the diagonal formula are justified and the regularized $U(0)$ is finite. Where a local approximation to a short-range static exchange operator is valid, it merely renormalizes the local scalar, gauge and mass components and recovers the local theory; a finite-range nonlocal kernel is in general not such a renormalization. No universal modulus sum rule or positive open-channel floor is asserted for nonlocal exchange, and numerical finite-rank exchange examples show opacities both above and below the local trace budget.

Even within local Hermitian dynamics, a nonzero asymptotic mass changes the comparison. Let both asymptotic masses equal $m_0>0$, with zero asymptotic potential and smooth compactly supported deviations $M-m_0$ and $V$. Write $E_p=(p^2+m_0^2)^{1/2}$ and $T_\pm(p)=T(\pm E_p)$ for $p>0$, in the physical flux normalization. Gap eigenvalues $E_b$ have decay rates $\kappa_b=(m_0^2-E_b^2)^{1/2}$. The Dirac inverse-scattering literature on finite backgrounds, including applications to Bogoliubov--de Gennes and Gross--Neveu models, supplies the analytic framework \cite{FaddeevTakhtajan1987,GrossNeveu1974,TakahashiNitta2013,Takahashi2016,KochLiao2021,KochLiao2023,Demontis2013,PrinariSurvey2023}. What follows is its transport specialization, which should not be confused with an energy integral for massless leads. Under the finite-background Jost normalization (no singular inner factor, only the usual isolated threshold singularities, and the expansions in the large and small uniformizing variable described below),
\[
 \int_0^\infty\ln\frac1{T_+(p)T_-(p)}\dd p=\pi\int(|M|^2-m_0^2)\dd x+2\pi\sum_b\kappa_b.
\]
Eigenvalues are counted with multiplicity, and half-bound threshold states have $\kappa_b=0$.

To prove this, uniformize $E=m_0(z+z^{-1})/2$, $p=m_0(z-z^{-1})/2$; the upper half-plane in $z$ corresponds to $\Imag p>0$. Use the Jost coefficient $a(z)$ with the free propagation removed, so that $|a|^2=1/T$ on the continuum. For compact smooth perturbations the Jost construction is analytic away from the thresholds $z=\pm1$, and zeros on the unit semicircle correspond to gap eigenstates $z_b=e^{i\theta_b}$; self-adjointness excludes zeros at nonreal energies on this sheet. The finite-background trace argument assumes the high-frequency expansion
\[
 \ln a(z)=i\int V\dd x+\frac{i}{m_0z}\int(|M|^2-m_0^2)\dd x+O(z^{-2})
\]
at infinity, with a bounded log modulus near zero once the limiting phase is removed. The $1/z$ coefficient follows by expanding the local momentum in the first-order Jost--Riccati equation: the leading diagonal phase is $-V$ and the next momentum difference is $-(|M|^2-m_0^2)/(2E)$, while off-diagonal derivative terms are of higher order for smooth compact deviations. At $z=0$ the opposite large-momentum branch has the corresponding expansion, with opposite free phase and bounded log modulus; equivalently, these expansions can be imposed as explicit hypotheses of the trace formula. Divide $a$ by its finite Blaschke product and remove the constant limiting phase. By the zero-free dispersion relation, the real-axis log integral is
\[
 \int_{\mathbb R}\ln|a(z)|\dd z=\frac{\pi}{m_0}\int(|M|^2-m_0^2)\dd x+2\pi\sum_b\sin\theta_b.
\]
Isolated threshold poles or zeros contribute integrable logarithms but no finite residue to this moment. Now pair $z$ with $1/z$, which has the same energy and opposite momentum; by two-port flux conservation the two transmission moduli agree. The change of variable then gives $\int_{\mathbb R}\ln|a|\dd z=m_0^{-1}\int_0^\infty\ln[1/(T_+T_-)]\dd p$, and $m_0\sin\theta_b=\kappa_b$. This proves the finite-background specialization under its analytic hypotheses.

For a purely electrostatic junction of constant mass modulus the right side reduces to $2\pi\sum_b\kappa_b$: the potential itself cancels from this momentum-weighted identity. The spectrum of gap states need not be known in advance, and their existence is not asserted for every profile. Different masses or phases at the two ends, long-range tails and energy-dependent effective couplings need separate uniformization and may introduce additional terms. The formula is not a trace identity for arbitrary band dispersions.

The finite-background rule retains a local first-order system, whereas eliminating a static band generally creates an energy-dependent effective coupling. For a $k$-linear multiband model with $A=\operatorname{diag}(A_{\rm m},0)$, split the moving and static components. If $E-B_{\rm ss}(x)$ is uniformly invertible throughout the interaction region, the algebraic equation for the static components gives exactly
\[B_{\rm eff}(x;E)=B_{\rm mm}+B_{\rm ms}(E-B_{\rm ss})^{-1}B_{\rm sm}.\]
This is the standard L\"owdin--Feshbach elimination \cite{Lowdin1951,Feshbach1958}. At each fixed real energy the reduced generator is Hermitian and the flux is carried by $A_{\rm m}$ alone, so the fixed-energy majorization bounds apply to the reduced mass with the proper lead normalization. For two unit-speed moving bands and an identical timelike lead vector $K_f$, let $n_f=K_f/\sqrt{K_f^2}$ (with consistently chosen time orientation) and $K=(E-V_{\rm eff};\Real M_{\rm eff},\Imag M_{\rm eff})$ with signature $(+--)$. In the matched lead frame the local boost rate is $\sqrt{(K\cdot n_f)^2-K^2}$, which gives a fixed-energy estimate of the usual transfer-norm type \cite{Visser1999}:
\[ T(E)\ge\sech^2\left(\int\sqrt{(K\cdot n_f)^2-K^2}\dd x\right).\]
A constant phase or frame transformation realizes the bound by applying \eqref{eq:major} in the lead frame, and different lead vectors introduce boundary comparison costs. Energy derivatives cannot ignore the eliminated subspace:
\[
 \partial_E(E-B_{\rm eff})=I+B_{\rm ms}(E-B_{\rm ss})^{-2}B_{\rm sm}.
\]
The derivative weight is positive at real energies outside the static spectrum and represents the norm in the eliminated sector, and an energy-dependent lead calibration can produce additional boundary terms. The full-energy trace identity of Section~\ref{sec:spectral-invariants} therefore does not carry over by simply replacing $M$ with $M_{\rm eff}(E)$.

Consider a three-band model with bare edges $m+V$, $-m+V$ and $\Delta+V$, and with momentum couplings $Pk$ and $P'k$ from the conduction band to the other two; let $\bar P^2=P^2+P'^2$. Rotating the latter two bands gives the moving and flat entries
\[
 B_{vv}=\frac{\Delta P'^2-mP^2}{\bar P^2}+V,\quad B_{ff}=\frac{\Delta P^2-mP'^2}{\bar P^2}+V,\quad g=\frac{PP'(m+\Delta)}{\bar P^2}.
\]
The reduced band edges are then $e_c=m+V$ and $e_v=B_{vv}+g^2/(E-B_{ff})$, with speed $\bar P$, and their mean and half-difference define the effective scalar potential and mass. This is an exact fixed-energy reduction within its range of invertibility. An expansion in $1/\Delta$ at low energy yields a quadratic correction in the conduction band, but it is not uniform over all energies and cannot be inserted into a full-spectrum identity without new control.

More generally, open and closed channels require a boundary elimination problem. A Hermitian differential envelope model with nondegenerate highest derivative can be rewritten as a first-order system for the amplitudes and their derivatives, and its conserved sesquilinear boundary form, obtained from the Lagrange identity, is the flux. In uniform leads, evanescent modes with complex momentum carry no self-flux and pair with conjugate-momentum modes in the bilinear form. Physical scattering excludes solutions that grow at infinity and solves a boundary elimination problem; it does not take an arbitrary principal submatrix of the full transfer matrix. For a self-adjoint problem the resulting scattering matrix on the open modes is flux unitary, but a norm bound on the open-channel mass alone no longer controls it.

For a parabolic single band, $H=p^2/(2m^*)+V$, with free wave number $k>0$ and $v=\hbar k/m^*$, put $\psi=\varphi_++\varphi_-$, $\psi'=ik(\varphi_+-\varphi_-)$. Direct substitution gives the first-order generator $i(k-u)\tau_3+u\tau_2$ with $u=V/(\hbar v)$, and hence $T\ge\sech^2(\int|V|\dd x/\hbar v)$. This is the Visser bound \cite{Visser1999}. The energy-dependent coupling shows why a common $SU(1,1)$ geometry does not imply a common energy trace identity.

The Fano mechanism \cite{Fano1961,Kobayashi2004} provides a counterexample to any universal positive floor based only on the direct open-channel mass. In an ideal symmetric side-level model a single discrete level of energy $E_0$ couples equally to the two propagation directions. In the wide-band normalization the resonant even channel has eigenphase factor $(E-E_0-i\Gamma)/(E-E_0+i\Gamma)$ and the odd channel is unchanged, so the physical through amplitude, half the sum of these factors, is $t=(E-E_0)/(E-E_0+i\Gamma)$. It vanishes at $E_0$ although the uncoupled through channel is perfectly transparent. A pole of an eliminated closed channel can thus produce a transmission zero, but poles are not automatically zeros: a dark state or a special coupling can prevent the effect. The pointwise floor becomes vacuous when the effective mass norm diverges, and the reduced formula itself fails at a singular inverse.

A quadratic dispersion provides a further test of the range of the first-order theory. The complex-band viewpoint is established in solid-state physics \cite{Heine1963,Kane1957,BernevigHughesZhang2006}. For a uniform real gap $m\ge0$, consider $H=\alpha p+(m+bp^2)\beta+ap^2+V$. With $p=i\kappa$ the evanescent branch satisfies
\[
 (E-V+a\kappa^2)^2=(m-b\kappa^2)^2-\kappa^2.
\]
The area enclosed by the low-momentum forbidden branch does not depend on the shear $a$ or the shift $V$, because at fixed $\kappa$ these only translate the energy interval. For small $bm$ its first variation is
\begin{equation}\label{eq:area_uniform}\mathcal A(m,b)=\pi m^2(1-bm)+O(b^2m^4).\end{equation}
For example, when $a=0$ the low branch is
\[
 \kappa^2=\frac{1+2bm-\sqrt{(1+2bm)^2-4b^2(m^2-(E-V)^2)}}{2b^2},
\]
and expanding $\mathcal A=\int_{V-m}^{V+m}2\kappa(E)\dd E$ gives \eqref{eq:area_uniform}. This local band geometry is exact as a small-parameter calculation, but it is not by itself a theorem about full scattering through a varying profile.

A natural conjecture is that the integrated exact logarithmic opacity agrees with the integrated local area to first order. Take $H_0=\alpha p+m(x)\beta+V(x)$ with smooth compactly supported real $m,V$ and the end-face convention above. The first three scalar moments and their local functional derivatives were stated in Section~\ref{sec:spectral-invariants}. For the real mass considered here, the reference bilinear $X,\Phi$ of Chapter~\ref{ch:causal-transport} is used with the same free-face calibration; in particular, the second moment \eqref{eq:moment} becomes $\frac\pi4\int_0^L(m'^2+4V^2m^2+m^4)\dd x$. For a variation $\delta H$ supported in the interval, the regular variational formula is $\delta\ln t=-i\int X^\dagger\delta H\Phi\dd x$. With $\varepsilon=E-V$, the unperturbed equation gives
\[
 p^2\Phi=(\varepsilon^2-m^2)\Phi+i\alpha(V'+m'\beta)\Phi .
\]
The resulting local insertions of $p^2\beta$ and $p^2 I$ in the reference bilinear are
\begin{align*}
 X^\dagger p^2\beta\Phi&=(\varepsilon^2-m^2)(S_\w/D_\w)+V'(P_{5,\w}/D_\w)-im',\\
 X^\dagger p^2\Phi&=(\varepsilon^2-m^2)D_\w^{-1}+iV'-m'(P_{5,\w}/D_\w).
\end{align*}
Integrating the imaginary parts first in space with compact endpoints, so that total derivatives vanish, and applying the local trace relations yields the formal first variation $-\pi b\int m^3\dd x$ and a zero coefficient of $a$. The term $m''$ integrates to zero, and all explicit $V$ terms cancel.

\begin{conjecture}\label{con:area}
In a smooth compact junction with quadratic dispersion $H=H_0+p^2(a+b\beta)$ and consistently matched dispersive leads, along parameter paths with a single open pair (for example $|a|<|b|$ approaching the origin),
\begin{equation}\label{eq:area} \int_{\mathbb R}\ln\frac1{T_{a,b}(E)}\dd E=\pi\int m^2\dd x-\pi b\int m^3\dd x+o(|a|+|b|).\end{equation}
The formal first variation gives this coefficient, provided that the perturbed scattering comparison has that regular first variation with no net extra contribution from the leads or boundaries, and that the small-parameter limit can be interchanged with the full spectral integral.
\end{conjecture}
A quadratic term raises the spatial order and also acts in the leads. For $a=0$ and $m=V=0$ there, $E^2=p^2+b^2p^4$ has one propagating pair and one evanescent pair with a large decay rate $\sim1/|b|$ at fixed energy, and the energy has branch points at $\pm i/(2|b|)$. Along other parameter paths, notably $|a|>|b|$, extra high-momentum propagating channels can appear, and a fixed scalar $T$ no longer compares the same observable. The fixed-energy Born-type differentiation is not a uniform perturbation theorem, and it omits the change of the lead eigenvectors and of their flux normalization unless these contributions are handled separately. Nor does convergence of $T_{a,b}(E)$ on finite energy intervals suffice to interchange the integral and the derivative. Uniform high-energy estimates and control of the boundary modes are necessary next steps. No exact all-energy floor for this problem is inferred from the finite-dimensional $k$-linear reduction.

\begin{table}[htbp]
\centering\small
\caption{Selected numerical values from earlier floating-point computations (not recomputed for this edition; see Appendix~\ref{app:numerical}). The input profile was reported to have $\pi\int m^2=5.7468$ and $\pi\int m^3=5.1928$. The comparison illustrates the proposed first-order coefficient but cannot control an infinite-energy remainder.}
\begin{tabular}{rrrrr}\toprule
$a$ & $b$ & Reported opacity, $V=0$ & Reported opacity, $V\ne0$ & First variation\\\midrule
0&0.01&5.6955&5.6957&5.6949\\
0&0.02&5.6456&5.6462&5.6429\\
0.01&0.02&5.6461&5.6461&5.6429\\
0&-0.01&---&5.7996&5.7987\\
0&-0.02&---&5.8541&5.8506\\\bottomrule
\end{tabular}
\end{table}
In the three-band model, inserting $a=b=-P'^2/(2\Delta)$ into the low-energy expansion suggests a fractional increase $1+(P'/P)^2m/(2\Delta)$ of the local area. This is a formal local estimate, not an all-energy consequence of exact elimination. In particular, $a=b$ is a path with degenerate highest derivative, along which the full remote band can come on shell. The estimate should not be read as numerical confirmation of \eqref{eq:area} unless the same frequency range and channels are specified.

Finally, consider collision thresholds. Impact ionization is a genuine interacting collision process, not a feature of the one-carrier transfer matrix \cite{Wolff1954,Keldysh1965b,AndersonCrowell1972}, and general reaction-threshold configurations for modified dispersion relations are studied in \cite{MattinglyJacobsonLiberati2003}. The following observation concerns ideal convex dispersions: $\varepsilon_1(p)=\sqrt{m_1^2+v_1^2p^2}$ for the projectile, and analogous dispersions with limiting speed $v_2$ and rest energies $\mu_e,\mu_h$ for the pair, all rest energies being positive. Take a homogeneous region with no supplied lattice momentum, no umklapp and no external energy transfer in the collision. If $v_1\le v_2$ the process is kinematically forbidden. If $v_1>v_2$, the minimum threshold is found by minimizing the total final energy at fixed initial momentum. At a finite threshold all three final velocities coincide at some $w\in(v_2^2/v_1,v_2)$, and with $\gamma_i=(1-w^2/v_i^2)^{-1/2}$ and $\mu=\mu_e+\mu_h$,
\[
 \mu\gamma_2^3\left(\frac{w^2v_1^2}{v_2^4}-1\right)=2m_1\gamma_1.
\]
The threshold total projectile energy is $m_1\gamma_1+\mu\gamma_2$, with kinetic energy lower by $m_1$.

The energy given up by the projectile cannot exceed $v_1|q|$ for momentum transfer $q$, whereas a pair requires at least $\sqrt{\mu^2+v_2^2 q^2}>v_2|q|$; this proves the prohibition. For $v_1>v_2$, strict convexity gives a common final velocity at the minimum total final energy. At large initial momentum the minimal final energy grows asymptotically with slope $v_2$ rather than $v_1$, so a threshold crossing exists. At common $w$ the total final momentum is $w(m_1\gamma_1/v_1^2+\mu\gamma_2/v_2^2)$ and the energy is $m_1\gamma_1+\mu\gamma_2$; substitution in the initial mass shell gives the displayed equation. The minimum final energy minus the initial energy strictly decreases for positive total momentum, since its derivative is $w-v_{\rm initial}<0$: the initial projectile alone would need a larger velocity to carry the same momentum. Hence the first crossing is unique.

Actual rates are determined by matrix elements, additional bands, phonons and interfaces. For a simple energy-accounting protocol, let one primary carrier have available excess energy $\varepsilon_0$, let every new pair cost at least $E_g$, and let the electron and hole each travel monotonically to opposite contacts across a total drop $U$. Assume no other energy supply, extraction of all excitations, and counting of the collected charge of a single species at its designated contact. With $n$ created pairs, $n(E_g-e|U|)\le e|U|+\varepsilon_0$, so for $e|U|<E_g$ the charge multiplication $\mathcal M=1+n$ satisfies
\[
 \mathcal M\le\frac{E_g+\varepsilon_0}{E_g-e|U|}.
\]
If both species are counted, the total number of outgoing particles is $1+2n$, not $1+n$. The bound excludes unlimited multiplication only under these assumptions; it is neither a sufficient breakdown condition nor a microscopic avalanche model.

These extensions identify the physical content of the spectral resource by marking its limits. A finite local mass budget controls an all-open Dirac scattering model; a nonlocal exchange perturbation is measured instead through the spectral shift, under the stated trace hypotheses; and a gapped reference introduces bound-state terms and a different integration variable. Periodic driving and quadratic dispersion raise further analytic questions, and the two conjectures above remain open. None of these extensions replaces the original dynamical assumptions by a universal material law.

Within the local class, however, the complete spectrum provides a definite coupling resource, and a calibrated matrix comparison resolves how it depends on the preparation. We can now return to the time problem of Chapter~\ref{ch:causal-transport} with an independent cost constraint. The next chapter asks how small the calibrated time can be when both the required scattering record and the available peak and integrated coupling are fixed. The stability of the resource inference under finite spectral resolution is treated separately in Chapter~\ref{ch:finite-inference}.
%% ===== end chapter03.tex =====
%% ===== chapter04.tex =====
\chapter{Optimal Quantum Times and Dynamical Realizability}
\label{ch:optimal-times}
The preceding chapters establish complementary comparisons. The face-calibrated residence matrix constrains the time that can be associated with a scattering record, and the integrated logarithmic transmission loss determines a squared budget of directional coupling. An arbitrarily short boundary layer, however, need not be available in a physical material. The next question is therefore variational: among all local devices that produce a specified record, which use a finite supply of coupling to achieve the smallest time? The single-frequency optimum is then tested against a whole frequency band and against different coherent preparations. These are distinct optimization problems, not further definitions of time.

\section{Sharp Time Limits under Fixed Resources}
\label{sec:opt}
We keep the fixed-face, equal-speed carrier of \eqref{eq:multi} with $\hbar=v=1$. At a reference energy $E_0$ let $\Psi$ be the full scattering frame, $K=\Psi^\dagger J\Psi$ and $P=\Psi^\dagger\Psi$. By the identities of Chapter~\ref{ch:causal-transport}, $PK^{-1}P=K$, $Q=\int_0^L P\dd x$, and the eigenvalues of $K$ are $\pm\sqrt{T_j}$. Write
\begin{equation}\label{eq:time}
 \tau_{\rm tot}=\partial_E\arg\det t=\tfrac12\tr Q .
\end{equation}
For $N=1$, $\tau_g=\tau_{\rm tot}$. The scattering-time identities are established \cite{Wigner1955,Smith1960,Davy2021}. We use Theorem~\ref{th:weighted}, Proposition~\ref{th:slope} and Corollary~\ref{th:delay}; the unconstrained infimum $L\sum_j\sqrt{T_j}$ may require unbounded local coefficients. The face-to-face clock is distinct from the arrival time of a front and from a trajectory time.

Consider prescribed transmission eigenvalues at a fixed energy $E_0$, an upper bound $m_*$ on $\|M(x)\|_{\op}$ and an upper bound $\mathcal C_*$ on $\int\|M\|_{\Frob}^2$. Either bound may be absent, but at least one resource is finite, and $m_*>0$ when the cap is present. Diagonal potentials and mass orientations are unrestricted. The aim is to minimize \eqref{eq:time}, not to hold its derivative or the entire energy-dependent scattering matrix fixed. Transfer matrices viewed as paths on symmetric spaces have a standard geometric interpretation \cite{Huffmann1990,CaselleMagnea2004,SanchezSoto2012}. For the present residence path the exact energy and speed are
\begin{equation}\label{eq:metric}
 \tr[(P^{-1}P')^2]=8\|M\|_{\Frob}^2,\qquad
 \|P^{-1/2}P'P^{-1/2}\|_{\op}=2\|M\|_{\op}.
\end{equation}
Indeed, $P'=\Psi^\dagger(\Gamma^\dagger+\Gamma)\Psi$ with $\Gamma=iJ(E_0I-B)$; the Hermitian matrix $\Gamma^\dagger+\Gamma$ has eigenvalues $\pm2\sigma_j(M)$, and $\Psi P^{-1/2}$ is unitary. The squared mass and the local cap are therefore exactly the energy and the speed of a path in the cone of positive matrices. Conversely, a sufficiently regular path with $PK^{-1}P=K$ lifts to frames with constant $K$, and \eqref{eq:metric} then fixes the norm of the required boost part. For the extremizers we give explicit diagonal generators, so no regularity of an abstract lift is needed.

\begin{theorem}\label{th:multiopt}
Let $0<T_j\le1$, $\zeta_j=\operatorname{arcosh}(1/\sqrt{T_j})$ and $c_j=\sqrt{T_j}$. The finite-resource minimum of \eqref{eq:time} is
\begin{equation}\label{eq:allocation}
 \min_{q_1,\ldots,q_N}\sum_j c_j\int_0^L\cosh q_j\dd x,
\end{equation}
where
\[
 q_j(0)=-\zeta_j,\quad q_j(L)=\zeta_j,\quad |q_j'|\le2m_*,\qquad
 \frac14\sum_j\int_0^L|q_j'|^2\dd x\le\mathcal C_* .
\]
The feasible set is nonempty exactly when $\max_j\zeta_j\le m_*L$ and $\sum_j\zeta_j^2\le L\mathcal C_*$, a missing resource being omitted from these conditions. With finite resources the minimizer is unique in the scalar path variables, and its value is realized by decoupled channels with bounded local mass. For smooth profiles with prescribed compact support strictly inside the faces, the same extremal value is an infimum when the resource inequalities are strict; feasibility at equality refers to bounded profiles.
\end{theorem}
\begin{proof}
The two rank-$N$ projections $P_L$ and $\mathsf S^\dagger P_L\mathsf S$ admit a simultaneous decomposition into two-dimensional blocks. This is the principal-angle decomposition of \cite{Halmos1969,BottcherSpitkovsky2010}, familiar from the transfer-matrix polar decomposition of multichannel transport \cite{MelloPereyraKumar1988,Beenakker1997}. In a unitary basis of the incoming space, the $j$th pair has
\[
 K_j=c_j\tau_3,\quad P_j(0)=I-\sqrt{1-T_j}\,\tau_1,
 \quad P_j(L)=I+\sqrt{1-T_j}\,\tau_1 .
\]
To check this, use $P(0)=P_L+\mathsf S^\dagger P_L\mathsf S$ and $P(L)=2I-P(0)$: the sum minus the identity anticommutes with the difference of the two projections, and their squares add to $I$. The sign of $\tau_1$ is a choice of basis, and when $T_j=1$ the pair is already diagonal.

We use the standard affine-invariant distance on positive matrices, $d_2(A,B)=\|\log(A^{-1/2}BA^{-1/2})\|_{\Frob}$, and the Thompson distance $d_\infty$ defined with the operator norm \cite{Thompson1963,LemmensNussbaum2012}; the geometry of midpoint sets in the Thompson metric is developed further in \cite{LimThompson2013}. The cone of positive matrices has nonpositive Riemannian curvature, and its geometric midpoint $A\#B$ satisfies the midpoint contraction in $d_2$ \cite{Bhatia2003,BhatiaHolbrook2006,Bhatia2007}. For $d_\infty$ the same inequality follows from monotonicity and homogeneity of the geometric mean: if $e^{-a}A\preceq A'\preceq e^a A$ and $e^{-b}B\preceq B'\preceq e^b B$, then $e^{-(a+b)/2}A\#B\preceq A'\#B'\preceq e^{(a+b)/2}A\#B$. Moreover $\tr(A\#B)\le(\tr A+\tr B)/2$ by the arithmetic--geometric mean inequality. The fixed set of the involutive isometry $P\mapsto KP^{-1}K$, a composition of inversion and congruence by the invertible Hermitian matrix $K$, is geodesically convex.

For each pair, let a unitary sign flip change the sign of that entire pair and leave the other pairs unchanged. These commuting symmetries preserve $K$ and both endpoints. Replace $P(x)$ in turn by its geometric midpoint with its conjugate under each symmetry. Each replacement preserves the previous symmetries, the endpoints and $PK^{-1}P=K$; by metric contraction and \eqref{eq:metric} neither the pointwise speed cap nor the energy increases, and the trace does not increase. The resulting path is block diagonal. In each block, complex conjugation is an isometry preserving the real endpoints and $K_j$, and the midpoint with the conjugate path is a real positive matrix. The constraint then forces the block to be $c_j\exp(q_j\tau_1)$, since its diagonal entries agree and its determinant is $c_j^2$. Its trace is $2c_j\cosh q_j$, its affine speed squared is $2(q_j')^2$ and its Thompson speed is $|q_j'|$. This yields precisely the lower-bound problem \eqref{eq:allocation}, also for absolutely continuous paths, whose metric speeds exist almost everywhere.

Conversely, in the physical right and left bases choose independent generators $(q_j'/2)\tau_2$ at $E_0$, by setting the diagonal potential equal to $E_0$ in the interval and using a real mass $m_j=q_j'/2$. The total transfer is $\exp(\zeta_j\tau_2)$, with transmission $T_j$. Direct evaluation of its scattering states gives the half-trace density $c_j\cosh q_j$; constant phases in the incoming basis rotate $\tau_2$ to the real form above. All admissible scalar paths are thus realized without additional resource cost. The feasibility inequalities follow by integration and the Cauchy--Schwarz inequality, and constant-speed paths suffice. The admissible set is convex in $H^1$; a bounded energy or the speed cap gives compactness in $C^0$, and strict convexity gives uniqueness. Smooth approximation with a small resource slack gives the infimum statement; if a constraint is already at the absolute feasibility threshold, there may be no smooth profile vanishing at the ends.
\end{proof}

For one channel put $\zeta=\operatorname{arcosh}(1/\sqrt T)$ and $c=\sqrt T$, and let $\mathcal T(T,L,m_*,\mathcal C_*)$ denote the scalar minimum in Theorem~\ref{th:multiopt}. For $\zeta=0$ the minimum is $L$. For $\zeta>0$ define
\[
 \mathcal C_{\min}=\zeta^2/L,\qquad \mathcal C_{\rm sat}=m_*\zeta .
\]
At the lower threshold the unique path is linear; at and above the upper threshold the squared budget is inactive. If $m_*L=\zeta$ the two thresholds coincide. When $m_*L>\zeta$, the cap-only minimizing path takes the pointwise smallest absolute value allowed by the endpoint constraints, $|q(x)|=\max(0,\zeta-2m_*x,\zeta-2m_*(L-x))$. Its squared-mass cost is $m_*\zeta$, and
\begin{equation}\label{eq:cap}
 \mathcal T(T,L,m_*,\mathcal C_*)=\frac{\sqrt{1-T}}{m_*}+\sqrt T\left(L-\frac{\zeta}{m_*}\right),\qquad \mathcal C_*\ge m_*\zeta.
\end{equation}
The mass occupies two layers, each of length $\zeta/(2m_*)$, and the central region is massless. The cap-only multichannel minimum is the sum of the terms \eqref{eq:cap}. The scalar formula is recalled here to identify the saturation endpoint of the joint problem. It is related to the delay saturation studied by Hartman \cite{Hartman1962} and to the transmission bounds of \cite{Visser1999,BoonsermVisser2008}; the latter give $\zeta\le\int|M|$ but do not optimize the clock. Theorem~\ref{th:multiopt} adds the squared budget and a matrix reduction that allows arbitrary channel mixing.

\begin{proposition}\label{pr:scalar}
For $\mathcal C_{\min}<\mathcal C_*<\mathcal C_{\rm sat}$, with $\mathcal C_{\rm sat}=\infty$ when the cap is absent, the minimizing path is strictly increasing and antisymmetric about $L/2$. Its speed as a function of $q$ is
\[
 w(q)=\min\{2m_*,a\sqrt{\cosh q-1+k}\},\qquad a,k>0,
\]
where the two constants satisfy
\begin{equation}\label{eq:wconstraints}
 2\int_0^\zeta\frac{\dd q}{w(q)}=L,\qquad \frac12\int_0^\zeta w(q)\dd q=\mathcal C_* .
\end{equation}
Then $\mathcal T=2c\int_0^\zeta\cosh(q)/w(q)\dd q$. In the uncapped case, set
\[
 I_0(k)=\int_0^\zeta\frac{\dd q}{\sqrt{\cosh q-1+k}},\qquad
 I_1(k)=\int_0^\zeta\sqrt{\cosh q-1+k}\dd q .
\]
There is a unique $k>0$ with $I_0(k)I_1(k)=L\mathcal C_*$ and
\begin{equation}\label{eq:uncap}
 \mathcal T=Lc\left(1-k+\frac{I_1(k)}{I_0(k)}\right).
\end{equation}
At $\mathcal C_*=\zeta^2/L$ the time is $Lc\sinh\zeta/\zeta$.
\end{proposition}
\begin{proof}
For each $\lambda>0$ minimize $\int[\cosh q-1+\lambda(q')^2/4]\dd x$ with the endpoint and speed constraints. For any $k>0$ the integrand plus $k$ is bounded below by
\[
 q'\min_{0<s\le2m_*}\frac{\cosh q-1+k+\lambda s^2/4}{s}.
\]
Integrating with a primitive in $q$ gives the corresponding integral over $[-\zeta,\zeta]$, and equality is attained by $q'=\min(2m_*,2\sqrt{(\cosh q-1+k)/\lambda})$. The corresponding travel length varies continuously from infinity as $k\downarrow0$ to $\zeta/m_*$ (zero without a cap) as $k\to\infty$, and decreases strictly until complete saturation; this supplies a unique $k$ for the given $L>\zeta/m_*$. The certificate proves minimality without presupposing monotonicity of competing paths.

By comparison of penalized minima, the squared energy is nonincreasing in $\lambda$; it is continuous for $\lambda>0$ by compactness and strict convexity, since convergence of the costs gives convergence of the derivative norms. As $\lambda\to\infty$ it tends to $\zeta^2/L$. As $\lambda\downarrow0$ in the capped case the paths converge to the unique cap-only minimizer; the penalized comparison bounds the energy above by its energy $m_*\zeta$, and lower semicontinuity gives convergence to that value. Without a cap, the unpenalized infimum $\int(\cosh q-1)\dd x=0$ can only be approached with shrinking boundary layers, so the energy tends to infinity. Hence every intermediate budget is attained, and the equality path minimizes the constrained cost. In the uncapped case \eqref{eq:wconstraints} gives $L\mathcal C_*=I_0I_1$ directly. This product decreases strictly in $k$, since its derivative is $(I_0^2-I_1\int(\cosh q-1+k)^{-3/2}\dd q)/2<0$ by the strict Cauchy--Schwarz inequality. Substitution gives \eqref{eq:uncap}.
\end{proof}

For finite resources the full matrix problem thus reduces to the scalar allocation
\[
 \min_{\mathcal C_j\ge\zeta_j^2/L,\ \sum\mathcal C_j\le\mathcal C_*}
 \sum_j\mathcal T(T_j,L,m_*,\mathcal C_j).
\]
With a cap one may restrict to $\mathcal C_j\le m_*\zeta_j$, and channels with $\zeta_j=0$ require no resource in this extremal problem, so the saturation threshold is $m_*\sum_j\zeta_j$. By convexity of the path problem the scalar value functions are decreasing and convex, and a common multiplier for the global squared budget, with weight $c_j$ in the penalized objective, determines the optimal allocation. This shows precisely why channel mixing cannot reduce the optimal total time at fixed transmission eigenvalues and these two resources. The reduction concerns the total delay; a general preparation weight need not have the same symmetries.

\begin{corollary}\label{cor:spectralclock}
At a specified energy $E_0$ the full spectral resource controls the excess time:
\begin{equation}\label{eq:spectralclock}
 \left[\int_{\mathbb R}\B(E)\dd E\right]
 \left[\tau_{\rm tot}(E_0)-L\sum_j\sqrt{T_j(E_0)}\right]
 \ge 8\pi\left[\sum_j T_j(E_0)^{1/4}(\cosh(\zeta_j/2)-1)\right]^2 .
\end{equation}
For fixed nontrivial $T_j$ and $L$, the coefficient is asymptotically sharp as the squared resource tends to infinity in the uncapped class.
\end{corollary}
\begin{proof}
Apply the Cauchy--Schwarz inequality to the scalar paths of Theorem~\ref{th:multiopt}: with $f=\cosh q-1$,
\[
 \left(\int f\dd x\right)\left(\frac14\int (q')^2\dd x\right)\ge
 \frac14\left(\int_{-\zeta}^{\zeta}\sqrt{\cosh q-1}\dd q\right)^2
 =8(\cosh(\zeta/2)-1)^2.
\]
A second Cauchy--Schwarz inequality combines the channels, and \eqref{eq:trace} identifies the actual squared budget. In \eqref{eq:uncap}, as $\mathcal C_*\to\infty$ one has $k\downarrow0$, $I_1\to2\sqrt2(\cosh(\zeta/2)-1)$ and $kI_0^2\to0$, so $\mathcal C_*(\mathcal T-Lc)\to8c(\cosh(\zeta/2)-1)^2$. Allocating the large budget in proportion to $\sqrt{c_j}(\cosh(\zeta_j/2)-1)$ gives the matching asymptotic coefficient.
\end{proof}

The measured total log loss in \eqref{eq:spectralclock} and the clock at $E_0$ are different comparisons; the trace identity converts the first into a resource for the second. In particular the bound is not a universal bound on signal speed or on the duration of a trajectory. For physical $E,M$ in energy units and $x$ in length units, the natural-unit spatial coordinate is $x/(\hbar v)$ and the time in seconds is $\hbar\partial_E\arg\det t$. The full log integral is then $\pi(\hbar v)^{-1}\int\tr M^\dagger M\dd x$, and the cap-only scalar time in seconds is $\hbar\sqrt{1-T}/m_*+\sqrt T(L/v-\hbar\zeta/m_*)$. In \eqref{eq:spectralclock} the second bracket then contains the physical time and $L/v$, and the right side acquires a factor $\hbar$.

For the joint resource problem take $L=1$, $\zeta=1.5$ and $m_*=2$. Then $T=\sech^2(1.5)$, the feasibility threshold is $\mathcal C_*=2.25$ and saturation occurs at $3$. Table~\ref{tab:opt} compares the scalar optima obtained by solving \eqref{eq:wconstraints} and \eqref{eq:uncap}; the endpoint values follow directly from the formulas. The finite cap prevents any further reduction of the time even when the global budget is increased. The example uses nondimensional parameters and does not model a particular measured device.
\begin{table}[htbp]
 \centering
 \caption{Optimal scalar times at fixed $T=\sech^2(1.5)$ and $L=1$. The last column also imposes $|M|\le2$. Rounded values from one-dimensional quadrature.}\label{tab:opt}
 \begin{tabular}{rrr}\toprule
 $\mathcal C_*$ & Squared budget only & Both constraints\\\midrule
 2.25 & 0.603432 & 0.603432\\
 2.30 & 0.579890 & 0.579895\\
 2.40 & 0.564334 & 0.566924\\
 2.50 & 0.554409 & 0.562222\\
 2.70 & 0.540531 & 0.559363\\
 2.90 & 0.530487 & 0.558866\\
 3.00 & 0.526309 & 0.558848\\
 \bottomrule\end{tabular}
\end{table}

For the scalar convex joint-resource problem of this section, the spatial grid approximation can be sharpened. For this discretization write $\kappa_*=m_*$. On a cell of width $h$, the endpoint values $q_i,q_{i+1}$ and the mean $\bar q_i$ satisfy, with $d_i=\bar q_i-(q_i+q_{i+1})/2$,
\[
 |d_i|\le\frac{\kappa_*h}{2}\left(1-\frac{(q_{i+1}-q_i)^2}{4\kappa_*^2h^2}\right),\qquad
 \frac14\int_{\rm cell}|q'|^2\ge\frac{(q_{i+1}-q_i)^2}{4h}+\frac{3d_i^2}{h}.
\]
The first inequality follows by integrating the extremal Lipschitz envelopes; the second follows by subtracting the linear interpolant and minimizing its zero-endpoint derivative norm at prescribed mean, the minimizer being parabolic. Together with Jensen's inequality for $\cosh\bar q_i$, these give convex outer constraints. Conversely, the piecewise-linear path through the nodes is feasible, and its trapezoidal objective is an upper bound. The optimal continuum path $q_*$ of Proposition~\ref{pr:scalar} has $\cosh q_*$ convex, since its speed as a function of $|q|$ is nondecreasing, and sampling it cannot increase the squared budget. Its trapezoidal error is at most $h^2/8$ times the variation of $(\cosh q_*)'$, which is at most $4\kappa_*\sinh\zeta$. Hence the grid minimum $\tau_h$ of the trapezoidal problem satisfies
\[
 0\le\tau_h-\tau_*\le \tfrac12 c\kappa_*\sinh\zeta\,h^2.
\]
For several equal-speed pairs, sum the respective error terms. This is a discretization certificate, distinct from a certificate of the primal and dual errors of the convex solver.

\medskip
\noindent\textit{Massive leads and bounded scalar potentials.}

The cap-only endpoint \eqref{eq:cap} refers to massless leads, for which the phase time and the residence coincide. With massive leads the interference of the incident and reflected lead spinors enters the phase time, and the two extrema separate. In the remainder of this section $\hbar$ and $c$ are restored. An \emph{opaque infimum}, written $\inf_{T\to0}$, means $\lim_{\delta\downarrow0}\inf_{0<T\le\delta}$ over the indicated class: the exterior parameters and the material caps are fixed, whereas the thickness may vary.

Use $H=-i\hbar c\sigma_x\partial_z+M(z)\sigma_z+V(z)I$, real, energy-independent coefficients, $|M(z)|\le M_*$ with $M_*>0$, and identical massive leads of mass energy $M_0\ge0$ and zero scalar potential. Let $E>M_0$, $k=\sqrt{E^2-M_0^2}$, and normalize spinors to $\psi^\dagger\sigma_x\psi=1$ for the incident wave. Then $\tau_{\rm d}=c^{-1}\int\rho\,\dd z$, $\rho=\psi^\dagger\psi$. Reflections are denoted $b_L,b_R$. The real lead spinors are
\[
 u_\pm=(a,\pm d)^t,\quad a=\sqrt{(E+M_0)/(2k)},\quad d=\sqrt{(E-M_0)/(2k)}.
\]
Their overlap must not be treated as frequency independent.

\begin{lemma}\label{sx:lem:dir}
For either incidence, $F=\sqrt{\rho^2-T^2}$ satisfies $|F'|\le 2M_*\rho/(\hbar c)$ almost everywhere. Furthermore
\[
 Q_{jj}=\tau_{{\rm d},j}-\frac{\hbar M_0}{k^2}\Ima b_j,\qquad
 \tau_t=(Q_{LL}+Q_{RR})/2,\quad Q=-i\hbar S^\dagger\partial_E S.
\]
\end{lemma}
\begin{proof}
The conserved signed flux has modulus $T$. The Pauli identity and $\rho'=-2M\psi^\dagger\sigma_y\psi/(\hbar c)$ imply $|\rho'|\le 2M_*F/(\hbar c)$. The bound for $F$ follows by differentiation away from zero and by absolute continuity (in the current eigenbasis $F$ is twice the product of component moduli). For the second statement, differentiate the Dirac equation to obtain $\partial_z(\psi^\dagger\sigma_x\partial_E\psi)=i\rho/(\hbar c)$. At either entrance the cross term from the lead basis uses $d a'-a d'=-M_0/(2k^2)$; integration yields the stated sign with the displayed real lead spinors. The phase relation follows from reciprocal unitarity. The interference relation between phase and dwell times for relativistic carriers is established in \cite{Winful2004}; its erratum \cite{WinfulErratum2023} corrects only the nonrelativistic limiting formulas. The explicit derivation fixes the sign convention used here.
\end{proof}
\begin{theorem}\label{sx:th:dir}
In the mass-capped class with unrestricted scalar potentials,
\begin{align}
 \inf_{T\to0}\tau_{\rm d}&=\frac{\hbar(E-M_0)}{M_*k},\\
 \inf_{T\to0}\tau_t&=\hbar\left[\frac{E}{M_*k}-M_0\sqrt{\frac1{M_*^2k^2}+\frac1{k^4}}\right].\label{sx:eq:dirsharp}
\end{align}
The latter is positive exactly when $k^2>M_0M_*$. In particular the equal-mass threshold is $E=\sqrt2\,M_0$. At finite $T$ both diagonal Smith times, and hence $\tau_t$, satisfy
\[
 Q_{jj}\ge \frac{\hbar}{2M_*}\left[\frac{E}{k}(2-T)-T(1+M_0/k)\right]
 -\hbar M_0\sqrt{1-T}\sqrt{\frac1{M_*^2k^2}+\frac1{k^4}}.
\]
\end{theorem}
\begin{proof}
At the entrance $\rho_0=[E(2-T)+2M_0\Rea b_j]/k$, while $F_L=M_0T/k$ at the outgoing face. Lemma~\ref{sx:lem:dir} gives $\tau_{\rm d}\ge\hbar(F_0-F_L)/(2M_*)$. Use $F_0\ge\rho_0-T$ and minimize the linear combination of $\Rea b_j$ and $\Ima b_j$ on $|b_j|=\sqrt{1-T}$. In the limit the resulting expressions minimize the entry density alone or the entry density with the interference term, respectively. To attain either optimum, use a uniform long midgap segment $M=M_*$, $V=E$, preceded and followed by short scalar-potential gates. A gate of width $\delta$ and integrated detuning fixed as $\delta\to0$ tends to a rotation $\exp(i\gamma\sigma_x)$, which preserves norm and current. It acts transitively on the projective zero-current circle. Therefore each face can independently select the minimizing reflected phase and turn the corresponding standing spinor into the decaying eigenvector of the midgap segment measured from that face. Gate residence vanishes as $\delta\to0$. The midgap transmission vanishes exponentially, the density decays at rate $2M_*/(\hbar c)$ and its integral attains the density bound. Choose long enough segments for each gate pair before passing to the short-gate limit. Each potential is held fixed when differentiating in energy. The positivity criterion follows by squaring the two nonnegative terms in \eqref{sx:eq:dirsharp}.
\end{proof}
For $M_0=0$ both infima reduce to the opaque limit $\hbar/M_*$ of the cap-only formula \eqref{eq:cap}. The massive interference optimization is distinct from that endpoint and from the rectangular-barrier clock ratio of Chapter~\ref{ch:causal-transport}. A negative phase time is neither a negative residence nor a negative causal-front time.

\medskip
For a finite cap let the interior mass be constant $M>0$ and impose
\[
 -K_-\le u=(E-V)/M\le K_+,\qquad K_\pm>1.
\]
This includes the midgap and both directions of full angular control. With $s=Mz/(\hbar c)$ and $\psi=(X,iY)^t$ up to a constant phase, real $X,Y$ obey $X'=-(u+1)Y$, $Y'=(u-1)X$. Write $(X,Y)=\sqrt{\rho}(\cos\theta,\sin\theta)$. Then
\[
 \theta'=u-\cos2\theta,\quad \rho'=-2\rho\sin2\theta.
\]
Let $\theta_*^\pm$ be the next and previous points of $\pi/4+\pi\mathbb Z$ (take the point itself at equality). Define
\begin{align}
 F_+(\theta)&=(K_+-\cos2\theta)
 \left[\int_\theta^{\theta_*^+}\frac{\,\dd\alpha}{(K_+-\cos2\alpha)^2}+\frac1{2K_+}\right],\\
 F_-(\theta)&=(K_-+\cos2\theta)
 \left[\int_{\theta_*^-}^\theta\frac{\,\dd\alpha}{(K_-+\cos2\alpha)^2}+\frac1{2K_-}\right],\\
 W(\theta)&=\min(F_+(\theta),F_-(\theta)).
\end{align}
\begin{theorem}\label{sx:th:dircap}
The exact opaque phase-time infimum for identical leads under these finite caps is
\[
 \inf_{T\to0}\tau_t
 =\min_{0\le\phi\le2\pi}
 \left[\frac{\hbar}{M}\rho_E(\phi)W(\theta_E(\phi))-\frac{\hbar M_0}{k^2}\sin\phi\right],
\]
where $\rho_E(\phi)=2(E+M_0\cos\phi)/k$ and
\[
 \theta_E(\phi)=\arg\left(\sqrt{E+M_0}\cos(\phi/2)
 -i\sqrt{E-M_0}\sin(\phi/2)\right)\pmod\pi.
\]
\end{theorem}
\begin{proof}
The costs $F_\pm$ are obtained by moving with $u=K_+$ or $u=-K_-$ until the nearest stable direction and then holding $u=0$ forever. Indeed the density ratio during the positive rotation is $(K_+-\cos2\theta)/(K_+-\cos2\alpha)$, and analogously for the negative rotation. On each active branch,
\[
 (u-\cos2\theta)W'=2\sin2\theta\,W-1.
\]
If $\sin2\theta>0$, one of the two arcs moves monotonically towards maximal decay, so its normalized cost is no greater than $1/(2\sin2\theta)$; if $\sin2\theta\le0$, the right-hand side above is negative directly. Hence on an active positive branch $W'\le0$ and on a negative branch $W'\ge0$. Thus the displayed branch indeed minimizes the affine expression over all allowed controls, yielding the verification inequality $1-2\sin2\theta\,W+(u-\cos2\theta)W'\ge0$. The minimum of the two branches is periodic and locally Lipschitz, including the stable direction where the adjacent short branches approach $1/2$. The inequality integrates along absolutely continuous trajectories; at a nondifferentiable level occupied for positive time the angular velocity vanishes almost everywhere there and $1-2\sin2\theta W\ge0$. This proves the lower certificate $\int\rho\,\dd s\ge\rho_0W(\theta_0)-\rho_DW(\theta_D)$ and attainment of the half-line optimum. For complex states apply the certificate to real and imaginary parts of $(X,Y)$; the homogeneous continuous extension gives the same bound in the limiting zero-flux entrance direction, and the outgoing term is $O(T)$. Combine with Lemma~\ref{sx:lem:dir}. For sharpness put the two optimizing finite prefixes at the opposite ends of a common long midgap segment, reversing the right prefix and the velocity convention. In the two decaying/growing eigenvectors the central transfer is diagonal with entries $e^{-s_D},e^{s_D}$. Fixed prefix transfers imply $T\asymp e^{-2s_D}$ and convergence to the two decaying half-line states; integrating the two exponential tails gives the claimed limiting cost.
\end{proof}
For example, take $E=1.1M$, $M_0=M$, $0\le V\le6.1M$ so $K_+=1.1,K_-=5$. At $\phi=2\pi/3$ the angle is $-\arctan(1/\sqrt7)$ and the negative arc has length less than $3\pi/4$. Hence $W\le6(3\pi/64+1/10)$ and
\[
 M\tau_t/\hbar\le (1.2/\sqrt{0.21})\,6(3\pi/64+1/10)-\sqrt3/(0.42)<-0.23
\]
in the limiting constructed sequence. The gate visits the Klein region; this is an external-potential one-particle result, not a demonstration of stable vacuum or absence of pair production. Caps not permitting both global rotation directions and variable interior mass with simultaneous scalar caps remain outside Theorem~\ref{sx:th:dircap}.

\medskip
\noindent\textit{A spatial finite-potential constraint and the closed-channel thin layer.}

The preceding results are one-dimensional. A bounded scalar potential does not bound the transverse kinetic operator, so a spatial Dirac equation must be distinguished from a finite matched-channel control problem, and interior residence from the phase of a selected transmission amplitude.

Let the transverse section be periodic, with area-normalized inner product, and let
\[
 H=-i\hbar c\boldsymbol\alpha\cdot\nabla+M_0\beta+V(x,z)I,
 \qquad |V|\le V_*,
\]
where $\alpha_j,\beta$ are the usual Hermitian Dirac matrices. The identical free leads have mass energy $M_0$; consider regular scattering away from thresholds. For a state incident normally from the left with unit dimensionless current, put $\tau_{\rm d}=c^{-1}\int_0^L\langle|\psi|^2\rangle\,\dd z$. The signed integrated current is constant and $|\psi^*\alpha_z\psi|\le|\psi|^2$, hence $\tau_{\rm d}\ge LT/c$. This is an inclusive bound and becomes weak at small $T$.

\begin{proposition}\label{sx:prop:dir3cap}
For massless leads and interior $M_0=0$ the additional finite-potential bound is
\[
 L\tau_{\rm d}\ge \frac{\hbar^2c}{V_*^2}(1-\sqrt T)^2.
\]
It holds with arbitrary transverse electric-potential variation and any number of closed or open diffraction orders; $V_*>0$.
\end{proposition}
\begin{proof}
Let $P$ extract the transverse zero mode and its positive $\alpha_z$ eigenspace. The projected Dirac equation gives
\[
 \partial_z(e^{-iEz/(\hbar c)}P\psi)
 =-\frac{i}{\hbar c}e^{-iEz/(\hbar c)}P(V\psi).
\]
The incoming value at zero is a unit vector, regardless of reflection, and its exit norm is at most $\sqrt T$. The difference of these values has norm at least $1-\sqrt T$. Integrating and using Cauchy--Schwarz gives the result. The estimate uses the cap on the entire multiplication operator, not merely its compression to the open channels.
\end{proof}
Thus a uniformly bounded interior residence along an opaque sequence cannot be obtained by making the material thickness tend to zero at fixed scalar-potential cap. This estimate does not give a closed formula for the optimal $T(V_*,L,E)$, nor does it bound the longitudinal transfer of arbitrary evanescent modes by $V_*$.

For matched all-open channels the residence extrema at fixed transmission and thickness are already available: the two-sided minimum is \eqref{eq:cap}, with its matrix form in Theorem~\ref{real:th:extrema}, and the one-sided minimum is the lower bound of Proposition~\ref{pc:pr:unconditional}. Closed transverse modes, which carry residence but no exterior flux, are not represented by the covariance path used there. Put $h=\hbar c$, $x=ML/h$, $R_0=1-T$ and $\zeta=\arcosh T^{-1/2}$, and let $\bar\tau_{\rm d}$ be the average, not the sum, of the two unit-incidence residences.
For a massless normally incident mode in the periodic Dirac geometry, suppose the projected interaction satisfies the norm bound $M$ on each of the two open outgoing rows used below, including their coupling to all closed modes. The massless zero-mode projection of the free equation, after removal of its free phase, gives
\[
 h\,\| (P_{\mp}\psi_{\rm left/right})'\|\le M\|\psi_{\rm left/right}\|.
\]
Here the minus projection is used for left incidence and the plus projection for right incidence; the derivative is taken in the free interaction picture. Assume just one pair of open modes in the sector, no free-face mixing, and flux normalization. The respective projected reflected amplitudes differ across the slab by magnitude $\sqrt{R_0}$. Cauchy--Schwarz gives the simultaneous necessary inequality
\begin{equation}\label{sx:eq:thin3dbound}
 \frac{M}{\hbar}\bar\tau_{\rm d}\ge \frac{R_0}{x}.
\end{equation}
It therefore remains valid with unbounded closed-channel kinetic energies, provided the indicated row caps and actual solution norms hold. For $x\ge\zeta$, the all-open rank-one material is an admissible benchmark whenever this matrix coupling is in the material class, giving the explicit upper bound
\[
 \frac{R_0}{x}\le \frac{M}{\hbar}\inf\bar\tau_{\rm d}
 \le \sqrt T\,(x+\sinh\zeta-\zeta).
\]
The flux lower bound $Tx$ can also be taken in the maximum on the left. The all-open benchmark \eqref{eq:cap} is exact in its own class, including the critical thickness $x=\zeta$, not necessarily in a larger class that allows evanescent diversion. When $x<\zeta$, this upper construction is unavailable.

In the enlarged common-Hermitian, open-row-capped class a formal expansion suggests
\[
 \frac{M}{\hbar}\inf\bar\tau_{\rm d}
 =\frac{R_0}{x}+\frac{7R_0}{12}x+o(x)
 \qquad(x\downarrow0,\quad 0<T<1).
\]
The mechanism would be leading-order saturation of the projected Cauchy--Schwarz estimate: the two reflected amplitudes approach linear interpolants at rescaled depth, while the two columns are required to share one Hermitian interaction, and the coefficient arises as $7/12=1/3+1/4$. The reconstruction of an admissible common local potential and uniform control of the closed-mode remainder have not been carried out, so the expression is recorded as a precise asymptotic target, not as a theorem. It cannot be extrapolated to intermediate $x$, nor to a bound on the entire material operator from a bound on its open rows. The intermediate-thickness problem in the enlarged class is to minimize $\bar\tau_{\rm d}$ at fixed $T$ and $x$ with both fixed-face scattering solutions obeying the same pointwise constitutive constraint; it is not the independent minimization of two one-sided trajectories.

\section{Multichannel Optimization and Broadband Realization}
\label{sec:broadband-realization}
The separation of channels in Theorem~\ref{th:multiopt} rests on the symmetry of the unweighted residence objective. In the flux-normalized model \eqref{eq:unequalspeed}, with fixed positive inverse-velocity matrices $W_\pm$, the physical time matrix is instead $Q=\int_0^L F^\dagger WF\dd x$, where $F$ is the scattering frame of Chapter~\ref{ch:causal-transport}. The natural directional resources are
\[
 \|M(x)\|_{\op}\le\kappa_*,\qquad \mathcal C=\int_0^L\|M(x)\|_{\Frob}^2\dd x\le\mathcal C_* .
\]
All channels are open, the coefficients are energy independent and bounded for each device, and the same-direction blocks $V_\pm$ have no common bound; their freely adjustable compact rotations are an essential relaxation in the results of this section. When the speeds differ, the weighted trace identity of Theorem~\ref{th:weightedtrace} measures a different integral, and the unweighted material budget is in general not that spectral integral. Define $s_j=\sqrt{T_j}$ and $\zeta_j=\operatorname{arcosh}(1/s_j)$, with the $T_j$ in decreasing order. The phase correction of Theorem~\ref{th:weightedtrace} does not depend on the interaction, so optimizing $\tau_\Sigma=\tfrac12\tr Q$ is equivalent to optimizing the calibrated derivative of the transmission phase at fixed $W$. The boundary identities \eqref{eq:endpointidentities} remain valid.

\begin{theorem}\label{th:weightedcap}
Let the slow values $a_j$ and $b_j$ each be arranged in increasing order, and let $w_j=(a_j+b_j)/2$. At a fixed reference scattering matrix the peak-constrained infimum of $\tau_\Sigma=\tfrac12\tr Q$ is
\begin{equation}\label{eq:weightedcap}
 \inf\tau_\Sigma=\sum_{j=1}^N w_j f_j,\qquad
 f_j=\frac{\sqrt{1-T_j}}{\kappa_*}+s_j\left(L-\frac{\zeta_j}{\kappa_*}\right),
 \qquad \max_j\zeta_j\le\kappa_*L.
\end{equation}
The infimum uses freely adjustable same-direction rotations. If $\kappa_*=0$, only $T_j=1$ is feasible and $f_j=L$; the limit $\kappa_*\to\infty$ gives $L\sum_jw_js_j$.
\end{theorem}
\begin{proof}
Partition $F$ into its two row blocks $F_+$ and $F_-$. Their local Gram eigenvalues, in decreasing order, satisfy
\begin{equation}\label{eq:localbound}
 \lambda_j(F_\pm F_\pm^\dagger)\ge s_j\cosh\big((\zeta_j-2\kappa_*\min(x,L-x))_+\big).
\end{equation}
Indeed, $F(0)F(0)^\dagger=\left(\begin{smallmatrix}I&r^\dagger\\r&I\end{smallmatrix}\right)$. For a unit vector $y$ write $U(x,0)^\dagger(y,0)^{\mathsf T}=(p,q)^{\mathsf T}$. Flux conservation gives $\|p\|^2-\|q\|^2=1$, and the Cartan exponents of $U(x,0)$ are at most $\kappa_*x$, because the Hermitian part of its generator has norm $\|M\|_{\op}$; thus $\|q\|\le\sinh(\kappa_*x)$. The map $y\mapsto p$ is invertible. Restrict its image to the $j$-dimensional right singular space of $r$ belonging to its $j$ smallest singular values, all bounded by $\sqrt{1-T_j}$. On the resulting subspace the Rayleigh quotient is at least $\|p\|^2+\|q\|^2-2\sqrt{1-T_j}\|p\|\|q\|$. Minimizing over $\|q\|=\sinh u$ with $0\le u\le\kappa_*x$, applying the Courant--Fischer principle, and repeating the argument for the other row block and at the right face gives \eqref{eq:localbound}. The right side decreases with $j$: for $\zeta\ge d$ it equals $\cosh d-\tanh\zeta\sinh d$, and otherwise $\sech\zeta$. The trace rearrangement inequality \cite{HornJohnsonMA2013} now gives the lower bound in \eqref{eq:weightedcap} by integration.

For equality in the infimum, choose decoupled paired comparison paths with signed exponent $q_j(x)=(\zeta_j-2\kappa_*x)_+-(\zeta_j-2\kappa_*(L-x))_+$ and assign the fastest modes to the largest local residence eigenvalues. In an aligned basis this is a bounded physical realization. For arbitrary fixed external scattering phases and rotations, use the same normalized path and match the left block-unitary frames at the faces by arbitrarily thin smooth compact rotations, which leave the mass resources invariant. This yields the stated infimum. The equal-speed peak formula and the joint scalar problem were established in Section~\ref{sec:opt}, and the double-grating realization is the known model of Longhi \cite{Longhi2002}. The new step is the ordered local spectral bound and the optimization over unequal slow values.
\end{proof}
If a squared budget is imposed as well, write $\tau_{\rm eq}(\mathcal C_*)$ for the equal-speed optimum of Theorem~\ref{th:multiopt} and $\mathcal T_j(\mathcal C_j)$ for the scalar optimum of Proposition~\ref{pr:scalar}. The joint unequal-speed infimum lies between
\[
 \sum_jw_j f_j+w_{\min}(\tau_{\rm eq}-\sum_j f_j)
 \quad\text{and}\quad
 \min_{\sum_j\mathcal C_j\le\mathcal C_*}\sum_jw_j\mathcal T_j(\mathcal C_j).
\]
where $w_{\min}=\min_j w_j$. The lower bound follows from the nonnegative excess of each ordered local eigenvalue over \eqref{eq:localbound}, and the upper bound is the independent-channel construction. Equality holds in the peak-dominated region $\mathcal C_*\ge\kappa_*\sum_j\zeta_j$ and at the smallest possible squared budget $L\mathcal C_*=\sum_j\zeta_j^2$, where the path is the constant-speed geodesic. If $W_+=aI$ and $W_-=bI$, then $\tau_\Sigma=(a+b)\tr Q_{I}/4$ exactly, because $\tr K=0$, so the equal-speed joint problem transfers without approximation. In general, however, the independent-channel upper bound is not the minimum.

A simple interchange argument shows that the upper construction is not sharp in general. For two equal attenuations $\zeta>0$ but $w_1<w_2$, normalize $L=1$ and consider the penalized fixed-assignment problem with density $w_js\cosh q_j+\lambda|q_j'|^2/4$, $q_j(0)=\zeta$, $q_j(1)=-\zeta$. With a sufficiently large cap its strictly convex minimizers are antisymmetric about $1/2$ and solve $q_j''=2w_js\sinh q_j/\lambda$. Their midpoint slopes differ: multiplying the equation by $q_j'$ gives $|q_j'|^2=|q_j'(1/2)|^2+(4w_js/\lambda)(\cosh q_j-1)$, and the travel-length constraint on each half makes the midpoint speed strictly decrease as $w_j$ increases. Exchange the weights and the two right half-paths at $1/2$. This gives the same cost and integral budget but a corner at the midpoint, so it cannot minimize the new strictly convex piecewise-weighted problem, for which continuity of the derivative at the internal interface is necessary. The optimized swapped path therefore has strictly smaller penalized cost. If its squared resource is taken as the prescribed budget, every fixed assignment with that budget or less has strictly larger time. Free compact frame rotations realize the dynamic exchange of weights in the closure, keeping the endpoints and both resources, and the construction can be approximated within any strict cost margin; the cap can be chosen above both optimizer speeds. Fixed pairing is thus not in general a globally sharp allocation of the two resources.

\begin{table}[htbp]
\centering
\caption{Fixed versus dynamic velocity assignment for $L=1$, $\zeta_1=\zeta_2=1$, $w=(1,10)$, $\kappa_*=6$ and common squared budget $3.966634$. The fixed problem is strictly convex; the swapped construction is feasible in the relaxed closure, not claimed to be the general global optimizer. Values from the boundary-value equations.}\label{tab:swap}
\begin{tabular}{lrr}\toprule
Assignment & $\tau_\Sigma$ & peak coupling\\\midrule
Fixed (minimum) & 7.506955 & 5.773215\\
Swapped (construction) & 7.502504 & 5.935302\\\bottomrule
\end{tabular}
\end{table}

\begin{proposition}\label{th:smallbudget}
Assume $\kappa_*L>\max\zeta_j$, and fix the reference scattering matrix. Write $c_0=\sum_j\zeta_j^2$, $\delta=L\mathcal C_*-c_0\downarrow0$, and $\tau_0=L\sum_jw_js_j\sinh\zeta_j/\zeta_j$ with the continuous interpretation at zero. Collect indices with equal $\zeta_j$ into groups $g$. On $t\in[0,1]$ set $p_g(t)=s_g\sinh(\zeta_g(1-2t))$, $W_g=\diag(w_j:j\in g)$, and $W_g^{\rm rev}$ the reversed diagonal. Define $Y_g$ by
\[
 -Y_g''=B_g,\quad Y_g(0)=Y_g(1)=0,\qquad
 B_g(t)=\begin{cases}p_g(t)W_g,&t\le1/2,\\p_g(t)W_g^{\rm rev},&t>1/2.\end{cases}
\]
Then the exact infimum has the expansion
\begin{equation}\label{eq:smallbudget}
 \inf\tau_\Sigma=\tau_0-2L\sqrt{\delta\Gamma}+o(\sqrt\delta),\qquad
 \Gamma=\sum_g\int_0^1\|Y_g'\|_{\Frob}^2\dd t.
\end{equation}
In particular the additional gain in $\Gamma$ from dynamic rather than fixed assignment in group $g$ is
\[
 \left(\int_0^{1/2}t\,p_g(t)\dd t\right)^2\sum_{j\in g}(w_j-w_{j^{\rm rev}})^2.
\]
\end{proposition}
\begin{proof}
At the reference energy define $A=F|K|^{-1/2}$, $P=A^\dagger A$ and $J_0=\sgn K$. Then $PJ_0P=J_0$, and the two endpoint values of $P$ are mutually inverse. The metric identities \eqref{eq:metric} are unchanged by this fixed congruence, with $P$ now denoting the normalized Gram path; as in \eqref{eq:metric}, primes on this path denote derivatives with respect to $x$. The converse lift is also useful: choose a fixed $O$ with $O^\dagger JO=J_0$ and set $A=COP^{1/2}$, where $C$ is block-unitary, commutes with $J$ and matches the prescribed face frames. Then $V=E_0W+iJ A'A^{-1}$ is Hermitian and has the mass norms in \eqref{eq:metric}. Here $C$ is a compact frame rotation, not the gauged mass $C(x)$ of Chapter~\ref{ch:spectral-resources}; the notation is local to this lift. The two face choices of $C$ lie in a connected compact group, so they can be interpolated without increasing either mass norm.

In the signature basis write $P=\exp\left(\begin{smallmatrix}0&R\\R^\dagger&0\end{smallmatrix}\right)$. By exponential metric increase \cite{Bhatia2003,Bhatia2007}, with derivatives now taken in $t=x/L$, $L\mathcal C\ge\tfrac14\int\|R'\|_{\Frob}^2$. The endpoint matrices are $\pm\diag(\zeta_j)$, so for $R_0(t)=\diag(\zeta_j(1-2t))$ the cross term integrates to zero and $\tfrac14\int\|(R-R_0)'\|_{\Frob}^2\le\delta$. This proves the stated minimum budget and a uniform $O(\sqrt\delta)$ proximity. At each position the optimal compact rotations minimize $\tr WFF^\dagger$ by sorting the eigenvalues in its two signature blocks independently. At $R_0$ these blocks have paired eigenvalues $s_j\cosh q_j^0$, strictly ordered on the open interval for distinct $\zeta_j$. Within a group of equal $\zeta_j$, the first-order block perturbation is $p_g(t)$ times the Hermitian part of the corresponding block of $R-R_0$, on both signature blocks. This follows by differentiating $P^{1/2}|K|P^{1/2}$: within the group $|K|=s_gI$, and the derivative of its diagonal blocks is that of $s_gP$. Blocks outside the groups do not contribute to first-order eigenvalue changes, and the statement also holds at $\zeta_g=0$, where $p_g=0$. One-sided eigenvalue perturbation and trace rearrangement therefore express the first variation as the infimum over Hermitian coefficient fields in the orbit of $p_gW_g$. The sum of the two independently optimized slow spectra is precisely the ordered $w_j$, because each minimizes against the same eigenvalue order. Uniform boundedness of the normalized perturbations in $H^1$ and compactness in $C^0$ justify integrating the directional derivatives, the endpoint degeneracies having measure zero.

For each choice of coefficient field the largest linear gain on the derivative-energy ball is given by the Dirichlet Green operator, with squared norm $\sum_g\iint G_D(t,u)\tr(B_g(t)B_g(u))\dd t\dd u$. The positive Green kernel $G_D(t,u)=\min(t,u)-tu$ multiplies $p_g(t)p_g(u)$, which is positive when $t$ and $u$ lie in the same half and negative when they lie in opposite halves. By the ordinary Hermitian trace rearrangement inequality, the maximum is therefore obtained with the same weight orientation within each half and the reversed orientation across the halves; this simultaneous maximizer gives $\Gamma$. The diagonal perturbation $R=R_0-2\sqrt\delta Y/\sqrt\Gamma$ realizes the optimal linear gain, and its energy is exactly $c_0+\delta$ because the diagonal matrices commute in the paired representation. The fixed strict slack in the cap ensures admissibility for small $\delta$, and compact rotations approximate the desired sorted assignment to $o(\sqrt\delta)$ without changing the resource. If $\Gamma=0$, all $\zeta_j=0$ and the minimum is the free value by Theorem~\ref{th:weightedcap}. Finally, the integral over opposite halves uses $G_D(t,u)=t(1-u)$ and the antisymmetry of $p_g$; subtracting the fixed orientation gives the stated difference. This proves \eqref{eq:smallbudget} without assuming geodesic convexity of the weighted objective.
\end{proof}

The minimum-time problem fixes only one frequency; realizing a target spectrum on an interval is more restrictive. Passive network synthesis and grating inverse scattering, including differential layer peeling and its thin-film analogues, have a long history \cite{Darlington1939,FecedZervasMuriel1999,SkaarWangErdogan2001,SkaarThinFilm2001}. The common reference-energy gauge is a canonical-system construction, as in the $J$-inner and inverse spectral literature \cite{Potapov1955,ArovDym1997,Remling2018}. What is new here are the two finite mass resources. For a reference scattering matrix with invertible transmission, use the normalized path $P=A^\dagger A$, $A=F|K|^{-1/2}$, $J_0=\sgn K$ introduced above. For equal velocities, $W=I$, with $U(E;x,0)$ the transfer matrix,
\begin{equation}\label{eq:canonical}
 U(E;L,0)=A(L)Y(L,E)A(0)^{-1},\qquad
 Y'=i(E-E_0)J_0P(x)Y,\quad Y(0,E)=I.
\end{equation}
Indeed, $A$ solves the reference equation and $A^{-1}J A=J_0P$. At unequal velocities, $P$ in the generator is replaced by $P^{1/2}O^\dagger ZOP^{1/2}$ with $Z=C^\dagger WC$. The equal-speed full spectrum thus depends only on the comparison path and the reference faces, whereas unequal speeds retain a compact-rotation variable. Differentiating \eqref{eq:canonical} gives $Y_E(L,E_0)=iJ_0|K|^{-1/2}Q|K|^{-1/2}$, and the standard Magnus expansion \cite{Blanes2009} gives
\[
 (\log Y)_{EE}(L,E_0)=-\int_{x>y}[J_0P(x),J_0P(y)]\dd x\dd y .
\]
This is a calibrated measure of ordered internal comparison, not necessarily a coefficient of group-delay dispersion. For a single-channel peak-optimal path with endpoint exponents $\pm\zeta$, direct integration shows that half the norm of this second derivative equals
\[
 \frac{\sinh(2\zeta)-2\zeta}{4\kappa_*^2}+\frac{L-\zeta/\kappa_*}{\kappa_*}(\cosh\zeta-1).
\]
The term is nonzero for $\zeta>0$. It follows from the known Magnus formula and the known peak-optimal path; no novelty is claimed for the expansion itself.

The canonical representation also gives rigidity and stability at equal speed. At a fixed reference scattering matrix and fixed resources, the equal-speed optimal path is unique. The geometric midpoint of two paths preserves both endpoints and the $J_0$ relation, and by the midpoint convexity of these metrics \cite{Thompson1963,BhatiaHolbrook2006,CorachPortaRecht1994,LemmensNussbaum2012} it increases neither metric speed, affine-invariant or Thompson. Because of the positive weight $|K|$, the time objective $\tau=\tfrac12\int\tr(|K|P)$ is strictly smaller at the midpoint unless the paths coincide. Equation \eqref{eq:canonical} then gives all minimizers the same scattering matrix at every energy, even though their compact gauges can differ. This is the resource-constrained counterpart of Corollary~\ref{th:causalrigid}. A quantitative estimate follows as well. If $P_*$ is the minimizer and $R_*=e^{\zeta_{\max}+\kappa_*L}$, all allowed matrices lie between $R_*^{-1}I$ and $R_*I$, and the arithmetic--geometric mean defect gives
\[
 \tau-\tau_*\ge\frac{\min s_j}{2R_*}\int_0^L\sinh^2\!\left(\tfrac12d_{\Th}(P,P_*)\right)\dd x.
\]
To see the constant, put $D=P^{-1/2}P_*P^{-1/2}$. The defect is $\tfrac12P^{1/2}(I-D^{1/2})^2P^{1/2}$, and the relative eigenvalues occur in reciprocal pairs, so its trace against $|K|$ is at least $\min s_j R_*^{-1}\sinh^2(d_{\Th}/2)$, since the two reciprocal terms together satisfy $(e^{d/2}-1)^2+(e^{-d/2}-1)^2\ge 2\sinh^2(d/2)$. The stated weaker constant follows from the midpoint comparison and this bound. Here $d_{\Th}(P,R)=\|\log(P^{-1/2}RP^{-1/2})\|_{\op}$. A Duhamel comparison of \eqref{eq:canonical}, using the real-energy transfer growth $e^{\kappa_*|x-y|}$ and the relative singular values of $A_PA_R^{-1}$, gives
\[
 \|\mathsf S_P(E)-\mathsf S_R(E)\|_{\op}\le4|E-E_0|e^{\kappa_*L}\int_0^L\sinh(d_{\Th}(P,R)/2)\dd x.
\]
Indeed, the difference of the relative generators, conjugated to the two physical frames, is $i(E-E_0)J(X-X^{-\dagger})$ with $X=A_PA_R^{-1}$, and its norm is $2|E-E_0|\sinh(d_{\Th}/2)$; the transfer-to-scattering norm estimate used below contributes a factor two. Hence $\|\mathsf S(E)-\mathsf S_*(E)\|\le 4|E-E_0|e^{\kappa_*L}\sqrt{2R_*L(\tau-\tau_*)/\min s_j}$, a conservative stability constant relating time and spectrum.

There is also a complementary direct estimate. For equal velocities, the mixed flux identity between two reference-gauged frames yields
\[
 \|\mathsf S_P(E)-\mathsf S_R(E)\|\le 2|E-E_0|\sinh(d_\infty/2)\sqrt{\|Q_P(E)\|\|Q_R(E)\|},\quad d_\infty=\sup_x d_{\Th}(P(x),R(x)).
\]
This follows by integrating the mixed differentiated equation and applying the Cauchy--Schwarz inequality to the two stored-energy matrices, and it is often better than a transfer-norm bound. For a mesh of width $h$, the geodesic interpolant of a speed-limited path has $d_{\Th}\le\kappa_*h$: at relative cell coordinate $s$ the distance is at most $4\kappa_*h s(1-s)$, by the endpoint distance bounds and the monotonicity of the geometric mean. Both resource bounds are retained, because geodesic segments minimize energy and have constant metric speed. Section~\ref{sec:proper} gives a sharp uniform bound on $\|Q\|$, which turns the mixed estimate into an explicit finite-band certificate.

An outer approximation can be obtained from true cell averages, without any claim that they are physically realizable. For equal speeds, use the true cell average $C_j=h^{-1}\int_{jh}^{(j+1)h}P(x)\dd x$. Although $C_j$ is in general not $J_0$-unitary, it satisfies $C_j\succeq\pm J_0$ and $\tr(J_0 C_j)=0$, and both adjacent nodes bound it with the linear order factors $(1-e^{-2\kappa_*h})/(2\kappa_*h)$ and $(e^{2\kappa_*h}-1)/(2\kappa_*h)$. The product of averaged propagators $Y_{\rm av}=\prod^{\leftarrow}_j\exp(i\nu hJ_0C_j)$ satisfies
\[
 \|Y(L,E)-Y_{\rm av}(E)\|\le\frac{\Omega^2\kappa_* R_*^2 L}{3}e^{\Omega R_*L}h^2,\qquad |\nu|\le\Omega.
\]
To verify the constant, let $A(x)=i\nu J_0P(x)$ on one cell, so that $\|A\|\le\Omega R_*$ and $\|A'\|\le2\Omega\kappa_*R_*$. For $B(x)=\int_0^x A(s)\dd s$, the derivative of $e^{B(x)}$ differs from $A(x)e^{B(x)}$ by at most $\tfrac12e^{\|B(x)\|}\|[B(x),A(x)]\|$, as follows by integrating the formula for the derivative of the exponential. The commutator is at most $2\Omega^2\kappa_* R_*^2 x^2$; variation of constants and integration give the cell error $\Omega^2\kappa_*R_*^2h^3 e^{\Omega R_*h}/3$, and telescoping yields the displayed estimate. This is the familiar first Magnus term with a controlled commutator error \cite{Blanes2009}. It is useful for an outer test with cell averages, but it proves neither second-order Hausdorff convergence of the nonconvex physical reachable set nor physical realizability of the averages. The Lipschitz hypothesis can be weakened to bounded variation. For a finite-dimensional transfer system $U'=A(x)U$, $U(0)=I$, with $A(x)$ in a compact convex generator set, $\|A\|\le K$ and total variation at most $V$, replace each generator on a mesh of width $h$ by its cell mean, which is again an allowed generator. Then
\[
 \|U(L)-U_h(L)\|\le e^{KL}\left(\tfrac12Kh^2V+\tfrac13K^3Lh^2\right).
\]
Indeed, on a cell of length $\ell\le h$ the first Dyson terms agree, the second terms differ by $\tfrac12\int_{s>t}[A(s),A(t)]\,\dd s\,\dd t$, of norm at most $K\ell^2\operatorname{Var}_{\rm cell}(A)/2$, each higher-order tail is bounded by $e^{K\ell}(K\ell)^3/6$, and the product telescopes. The same estimate applies to the augmented linear system that carries $\overline U\otimes U$ and the residence integral $\int_0^LU^\dagger WU\,\dd x$, with all constants evaluated for the augmented generator. It yields an inner approximation by piecewise-constant controls and, with a finite net of cell means, a covering outer approximation, that is, a margin test for finite-dimensional reachable records. Prescribed endpoints need a separate repair estimate, and without a total-variation bound uniform second-order convergence is not asserted.

At unequal speeds the spectral evolution must retain the freedom of the compact frame. In the unequal-speed model let $\mathcal Z$ be the product of the two convex unitary orbits, $Z_\pm\in\operatorname{conv}\{U^\dagger W_\pm U\}$; by the classical unitary-orbit theorem this is equivalent to the eigenvalue majorization $\lambda(Z_\pm)\prec\lambda(W_\pm)$ \cite{Uhlmann1971,Ando1989,MarshallOlkinArnold2011,HornJohnsonMA2013}. The finite-band scattering records in the closure of the model with fixed reference faces are exactly the image of the constrained paths $P$ and measurable $Z\in\mathcal Z$ under the generalized form of \eqref{eq:canonical}. Necessity follows from uniform compactness of the paths, lower semicontinuity of the affine energy and weak compactness of bounded $Z$; solutions of the differential equation converge under weak convergence of these bounded coefficients, by equicontinuity and the integral equation. Sufficiency follows by approximating $Z$ by simple functions and then by rapidly alternating compact rotations in their finite convex decompositions. Smooth interpolation in the compact group and fixing the two end rotations cost no direction-changing resource, by the lift described after \eqref{eq:metric}. Control systems on Lie groups and relaxed controls have a classical theory \cite{JurdjevicSussmann1972,Warga1972,Gamkrelidze1978,Artstein1989}; this is the relaxed-control approximation, applied with two norm resources and a fixed scattering reference. It is a closure statement: it does not assert that every relaxed point is realized exactly by a single bounded same-direction profile. A separate cap on the compact rotation would change the result.

\begin{theorem}\label{th:mesh}
Let $h=L/n$, $a=\kappa_*L$ and $w=\|W\|_{\op}$. At any fixed reference transfer matrix, use the layer models
\begin{equation}\label{eq:layers}
 U_n(E)=\prod_{j=n}^{1} C_j\exp\{h[G_j+i(E-E_0)J Z_j]\},
\end{equation}
where $C_j$ is block-unitary, $G_j=G_j^\dagger$, $G_jJ+JG_j=0$, $Z_j\in\mathcal Z$, $\|G_j\|\le\kappa_*$ and $\tfrac h2\sum\|G_j\|_{\Frob}^2\le\mathcal C_*$. Require $U_n(E_0)$ to be the prescribed transfer. Every such model lies in the uniform finite-band closure of actual devices with these resources and reference. Conversely, every actual device has a model of this form with the exact reference transfer and
\begin{equation}\label{eq:mesherr}
 \begin{gathered}
 \sup_{|E-E_0|\le\Omega}\|\mathsf S(E)-\mathsf S_n(E)\|_{\op}\le e_n,\qquad B_h=w e^{2\kappa_*h},\\
 e_n=2Le^a\left[2\Omega w(e^{2\kappa_*h}-1)+\Omega^2 h B_h^2 e^{\Omega hB_h}\right].
 \end{gathered}
\end{equation}
At the reference energy the time matrix error is bounded by $\eta_n=4Le^a w(e^{2\kappa_*h}-1)$.
\end{theorem}
\begin{proof}
On a cell, reset the local transfer at $E_0$ to the identity and polar-decompose it as $C(x)R(x)$, with $C$ block-unitary, $R\succ0$ and $RJR=J$. Let $G=h^{-1}\log R(h)$ and $Z=h^{-1}\int C^\dagger WC\dd x$. By \eqref{eq:metric} and the affine distance energy bound, the geodesic from $I$ to $R(h)^2$ gives $\|G\|\le\kappa_*$ and $h\|G\|_{\Frob}^2/2\le\int\|M\|_{\Frob}^2$, which proves exact reference matching and resource preservation. The cell transfer at energy $E$ factors as $C(h)R(h)$ times an evolution generated by $i\nu R(x)^{-1}J C(x)^\dagger WC(x)R(x)$, with $\nu=E-E_0$, and the layer approximation factors through the same endpoint, with generator $i\nu e^{-xG}JZe^{xG}$. Without the factor $i\nu$, both generators have norm at most $B_h$, and each differs from its unconjugated value $JC^\dagger WC$ or $JZ$ by at most $w(e^{2\kappa_*h}-1)$, since $R^{\pm1}$ and $e^{\pm xG}$ have norm at most $e^{\kappa_*h}$. The unconjugated cell averages agree, so the first Dyson terms differ by at most $2|\nu|h w(e^{2\kappa_*h}-1)$, while the two remaining Dyson series together are bounded by $(|\nu|hB_h)^2e^{|\nu|hB_h}$. Multiplying by the reference endpoint, of norm at most $e^{\kappa_*h}$, gives the cell transfer error. All real-energy layer and original transfers obey the growth bound $e^{\kappa_*h}$, because the slow term is skew-Hermitian and the Hermitian part is the directional coupling. Telescoping the products bounds the full transfer error by $ne^a$ times the preceding Dyson difference.

For two $J$-unitary transfers $U,V$ the scattering matrices obey $\|\mathsf S_U-\mathsf S_V\|\le2\|U-V\|$: the mixed face flux identity is $\mathsf S_U^\dagger\mathsf S_V-I=F_U(L)^\dagger J(V-U)F_V(0)$, and each face frame has norm at most $\sqrt2$ by unitarity. This gives \eqref{eq:mesherr}. Since the references coincide, dividing by $|\nu|$ and letting $\nu\to0$ gives the derivative bound. Conversely, realize each $G_j$ with the frame $C(x)e^{xG_j}$ and the appropriate compact endpoints, and approximate $Z_j$ by rapid compact rotations with smooth transitions. The mass norms are then exactly those of $G_j$ at all positions, the reference transfer is exact, and the finite-band spectrum converges by the relaxation argument. This proves the theorem. The constants above come from a direct Dyson estimate and do not require a more delicate commutator cancellation.
\end{proof}

For a continuous target $\mathsf S_{\rm tar}$ on a compact band with exact reference $\mathsf S_0$, let $d_{\rm phys}$ be the infimum of the uniform operator-norm error over physical devices and $d_n$ the minimum over the models \eqref{eq:layers}; the finite parameter set is compact and nonempty whenever the reference is feasible. By Theorem~\ref{th:mesh},
\begin{equation}\label{eq:distance}
 \max(0,d_n-e_n)\le d_{\rm phys}\le d_n,\qquad
 \tau_n-N\eta_n\le\tau_{\rm phys}\le\tau_n
\end{equation}
for the corresponding minimum half-trace problem. The general unequal-speed problem with both resources thus has a convergent finite-dimensional optimization, even at intermediate budgets. The upper bound on $d_{\rm phys}$ holds in the sense of an infimum; compatible realizations within any strict tolerance follow by compact-rotation approximation. At zero tolerance the relaxed closure may be larger than the exact set.

A convex outer test uses the two positive kernels \eqref{eq:kernel} for $F_i=e^{\pm i\omega_i X}\mathsf S_i e^{\mp i\omega_i X}$. Their diagonal blocks are conjugations of $Q_i\pm(\mathsf S_i^\dagger X\mathsf S_i-X)$, so for measured unitary $\mathsf S_i$ they are linear matrix inequalities in the candidate $Q_i$; the proper-delay bounds below, or the causal trace and determinant bounds where appropriate, supply further resource tests. For example, take $\mathsf S_1=\mathsf S_0$ perfectly transmitting at two frequencies with $\ell(\omega_1-\omega_0)=\pi/2$, and $Q_i=\ell I$. These data pass the separate frequency tests and the untilted kernel, but fail one of the tilted kernels, whose reference null columns demand $\mathsf S_1=i\mathsf S_0$. The tilted kernels thus add discriminating power without any inversion of an internal model. Uncertain $\mathsf S_i$ require joint uncertainty constraints: the semidefinite test is formulated for fixed $\mathsf S_i$ and is not automatically convex in uncertain complex scattering entries.

A convex inner test at one energy fixes the $G_j,C_j$ of a reference path. Then $Q(E_0)$ is a linear function of the $Z_j$, since the reference frame on each cell is $C_j(x)e^{xG_j}F_j$, with storage integral $\int F_j^\dagger e^{xG_j}Z_je^{xG_j}F_j\dd x$. The convex hulls of the unitary orbits have Ky Fan semidefinite descriptions, and every point of this inner set is physically approximable with the original velocity spectra. The full admissible set is generally nonconvex (Chapter~\ref{ch:calibrated-realizability}), so the inner sets must not be united and replaced by their convex hull.

For a global computation on a finite band, the time-eigenvalue bounds of Section~\ref{sec:proper} control the scattering interpolation between frequency samples; for a target with known modulus of continuity the frequency-grid error is the sum of the two moduli. The exponential in \eqref{eq:layers} has the uniform Taylor error $e^{hB}(hB)^{p+1}/(p+1)!$ for an upper bound $B$ on the generator norm. On the compact parameter set, relax the reference equalities and the scattering error inequalities by these certified polynomial errors, introducing auxiliary scattering variables through the transfer boundary equations. Because the transmission denominators stay invertible at real energies, nested enclosures with errors tending to zero recover the exact finite-dimensional problem by compactness. With a redundant compact ball constraint, moment and sum-of-squares methods \cite{Lasserre2001,Parrilo2003} can certify polynomial lower bounds, and validated arithmetic \cite{Rump2010} is required for a floating-point certificate. A feasible exact-reference layer path provides an upper bound; an unverified local solver or a merely relaxed polynomial solution does not. This is an existence and convergence result, not a claim of polynomial-time complexity or of an implemented general global solver.

For completeness, the independent numerical check of the weighted spectral normalization in Theorem~\ref{th:weightedtrace} uses three noncommuting constant Hermitian layers of lengths $(0.2,0.35,0.45)$, with $W_+=\diag(1,2)$, $W_-=\diag(1.2,3)$, independent complex normal off-diagonal entries scaled by $0.3$ and PCG64 seed 42. Matrix exponentials give the transfer and $\B=2\ln|\det U_{--}|$, and Simpson quadrature with spacing $0.05$ gives Table~\ref{tab:spectrum}. The infinite-band limit is the weighted trace prediction, whereas the unweighted formula would give $1.526969$. For Table~\ref{tab:swap}, the piecewise weighted Euler equations were solved by adaptive boundary-value collocation at relative tolerance $2\times10^{-11}$; the common budget was taken from the switched solution at penalty $0.1$, and the multiplier of the fixed solution was adjusted to the same budget. Strict improvement is established by the penalty proof, not by the numerical gap.
\begin{table}[htbp]
\centering
\caption{Weighted full-spectrum trace check. Finite integration bands cannot be treated as exact total losses.}\label{tab:spectrum}
\begin{tabular}{rr}\toprule
$R$ in $[-R,R]$&$\int_{-R}^R\B(E)\dd E$\\\midrule
20&0.959608\\50&0.990299\\100&0.999688\\200&1.004299\\500&1.007057\\
weighted prediction&1.008896\\\bottomrule
\end{tabular}
\end{table}

For the broadband construction, ten independent random systems with two paired channels and five equal layers on $[0,1]$ were generated with PCG64 seed 20261203. The off-diagonal blocks were random complex Gaussian matrices scaled to operator norms sampled uniformly in $[0.25\kappa_*,\kappa_*]$, with $\kappa_*=0.9$; the same-direction Hermitian blocks were formed from Gaussian complex matrices by Hermitian symmetrization and a factor two; and the slow matrices were the $W_+,W_-$ of the preceding spectral check. On each grid cell, \eqref{eq:layers} used the reference polar decomposition and a 12-point Gauss--Legendre integration of the rotated slow matrix, split at the original layer interfaces. Matrix exponentials and their Fr\'echet derivatives give $\mathsf S$ and $Q$ at $E=-2,-0.7,0,0.5,2$. Over all 40 mesh models the reference mismatch was at most $3.8\times10^{-14}$, the largest ratio of approximate to original squared resource was $0.982453$, and the largest ratio of approximate peak to cap was $0.957732$. Both tilted Pick matrices at these sample frequencies had minimum observed eigenvalue at least $4.0\times10^{-9}$. For comparison with the earlier causal result, the equality spectrum of Corollary~\ref{th:causalrigid} was also tested with two constant paired boosts of exponents $0.5,1.3$ split equally between the faces; at 41 energies in $[-4,4]$ the reconstructed spectrum differed from the direct ideal-network spectrum by at most $2.0\times10^{-15}$. Table~\ref{tab:mesh} reports the actual errors of one realization. The analytical enclosures of Theorem~\ref{th:mesh} are deliberately conservative and do not rely on the observed second-order convergence.
\begin{table}[htbp]
\centering
\caption{Sampled scattering and reference time errors of a random two-channel example. These are sample-frequency errors, not continuous-band suprema.}\label{tab:mesh}
\begin{tabular}{rrr}\toprule
$n$ & maximum sampled scattering error & time error at $E_0$\\\midrule
8&0.03778782&0.00524284\\16&0.01030584&0.00174570\\32&0.00247918&0.00033792\\64&0.00065820&0.00011727\\\bottomrule
\end{tabular}
\end{table}

\medskip
\noindent\textit{A zero-energy matrix-potential turning branch with a closed channel.}

The matched all-open optimizations above do not cover closed transverse channels. An exactly solvable branch shows what one closed channel changes: complete reflection at a finite critical thickness.

Put $h=\hbar c$. The energy considered is the massless Dirac crossing energy in the leads, not a nonpropagating massive threshold. In a transverse periodic cell take one normally propagating pair and one closed pair of transverse energy $q>0$ (for a massless Fourier order $g$, $q=h|g|$). The free spatial generator, multiplied by $h$, has eigenvalues $0,0,-q,q$ in this invariant sector. Write $J$ for the longitudinal current involution. Select Euclidean unit vectors $p,s$ with $p$ in the zero sector, $s$ in the decaying sector, and $Jp,Js$ their mutually orthogonal partners. Then the ordered sectors $(p,s)$ and $(Jp,Js)$ are individually current-isotropic and $J$ interchanges them. In particular $(p\pm Jp)/\sqrt2$ have unit positive and negative current. Consider the subclass of bounded matrix potentials for which the first sector evolves by
\begin{equation}\label{sx:eq:zeroturn}
 h\binom{u}{v}'=
 \begin{pmatrix}0&-m(z)\\m(z)&-q\end{pmatrix}\binom{u}{v},
 \qquad |m(z)|\le M,
\end{equation}
and the second sector evolves by the negative transpose generator. The decaying closed component has zero left incoming data; its growing partner has zero right outgoing-excluded data. This is a Hermitian material perturbation of full norm at most $M$, not a bound on the open compression only: if $\mathcal B$ is the block-diagonal perturbation of $h$ times the generator, then $W=iJ\mathcal B=W^*$ and $\|W\|\le M$.

This construction can be implemented in a massless four-component Dirac sector by a local matrix-valued multiplication potential. Choose a transverse Fourier momentum $g\ne0$, a real-normal current-involution pair $s,Js$ in one invariant two-dimensional spin subspace of its free longitudinal generator, and $p,Jp$ in the orthogonal current-invariant complement. At each transverse position $(p,Jp,e^{ig\cdot y}s,e^{ig\cdot y}Js)$ is an orthonormal spin frame. Conjugate the constant-frame perturbation by this frame. Its pointwise norm is unchanged, and the specified four Fourier states are invariant because both the free equation and this multiplication preserve their span. Any other sector decouples by the corresponding reducing Fourier decomposition. This asserts realization of the active sector, not absence of dark eigenstates in all other sectors. It requires a general local Hermitian matrix material, not a scalar electric potential.

\begin{theorem}\label{sx:th:zeroturn}
Let $b(L)$ be the final $u$ from \eqref{sx:eq:zeroturn} with $(u(0),v(0))=(1,0)$. Before the first possible zero of $b$, its exact minimum over measurable $|m|\le M$ is the constant-control value
\[
 b_M(L)=e^{-qL/(2h)}
 \left(\cos(\kappa L/h)+\frac{q}{2\kappa}\sin(\kappa L/h)\right),
 \quad \kappa=\sqrt{M^2-q^2/4}.
\]
For $M<q/2$ use imaginary $\kappa$ (hyperbolic functions); at $M=q/2$ use the continuous limit. The regular active-sector transmission for $b\ne0$ is
\[
 T(b)=\frac{4b^2}{(1+b^2)^2}.
\]
The exact minimum transmission in this subclass is $T(b_M(L))$ before the first zero; it is zero thereafter when $M>q/2$. The first complete-reflection thickness is
\begin{equation}\label{sx:eq:zerocrit}
 L_{\rm crit}=
 \frac{h}{\sqrt{M^2-q^2/4}}
 \left(\frac{\pi}{2}+\arcsin\frac{q}{2M}\right),
 \qquad M>q/2.
\end{equation}
For $M\le q/2$ it is infinite in this subclass. The number $M_c=q/2$ is the exact turning threshold, not a proved lower threshold for all bounded matrix materials.
\end{theorem}
\begin{proof}
Write $(u,v)=r(\cos\phi,\sin\phi)$, with continuous angle starting at zero. Then $h\phi'=m-q\sin\phi\cos\phi$ and $h(\log r)'=-q\sin^2\phi$. Before the first possible $\pi/2$ turn, scalar comparison bounds $|\phi|$ by the constant-$M$ trajectory. Hence both $r$ and $\cos\phi$ are minimized by that trajectory. The angle reaches $\pi/2$ in finite length precisely for $M>q/2$; integrating the reciprocal angular speed from zero to $\pi/2$ gives \eqref{sx:eq:zerocrit}. The matrix exponential gives the displayed solution. Its norm is nonincreasing, so $0<b\le1$ before the first zero and $T(b)$ increases with $b$.

For the scattering calculation write $B$ for the two-dimensional transfer of the first sector. Its dual transfer is $B^{-t}$. The first sector has no initial decaying amplitude and its open-to-open transfer coefficient is $B_{11}=b$. Eliminating the initial growing amplitude from the second sector to enforce zero growing amplitude at the right face gives the dual open coefficient $1/b$. In the forward/backward current basis this is an ordinary boost transfer with singular values $|b|,1/|b|$, which gives the formula for $T$. At $b=0$, the first-sector output is purely decaying; the dual constraint forces its initial open coefficient to vanish since $B_{12},B_{21}\ne0$ by invertibility. The outgoing-only condition then forces zero transmitted open amplitude and yields unit reflection. There is no nonzero active-sector homogeneous outgoing solution: flux conservation forces both open outgoing amplitudes zero and the remaining initial growing amplitude would create a nonzero open output. For $L>L_{\rm crit}$ append free material to the right of the complete-reflection trajectory, preserving zero transmission.
\end{proof}

At the critical thickness, the unit-flux left incident solution is exactly the turning path with $(u(0),v(0))=(\sqrt2,0)$. Its interior residence is
\begin{equation}\label{sx:eq:zerocritdwell}
 \tau_{\rm turn}=\hbar\left[\frac{q}{M^2}+
             \frac{2}{q}(1-e^{-qL_{\rm crit}/h})\right].
\end{equation}
Indeed $v(L_{\rm crit})^2=2e^{-qL_{\rm crit}/h}$, and integrating the equations for $u^2+v^2$, $u^2$ and $uv$ in succession gives $\int v^2=h(1-e^{-qL_{\rm crit}/h})/q$, $\int uv=h/M$, and $\int(u^2-v^2)=qh/M^2$. The sum divided by $c$ proves the formula. At the minimal turning length, angle comparison forces the constant extremal control up to the sign choice, so this is also the critical residence within the turning subclass. It is an upper construction, not a global dwell minimum over every Hermitian potential. For a longer slab, a zero-transmission construction can append vacuum and adds only the decaying-tail residence.

The exact finite-parameter transmission of this branch has the following limiting forms. For fixed $0<M<q/2$, put $\nu=\sqrt{q^2/4-M^2}$. Then
\[
 T_{\min}^{\rm turn}\sim (1+q/(2\nu))^2
 e^{-(q-2\nu)L/h}\qquad(L\to\infty).
\]
At $M=q/2$, $T_{\min}^{\rm turn}\sim4(1+qL/(2h))^2e^{-qL/h}$. For fixed $M>q/2$, the exact transition at the finite critical length is
\[
 T_{\min}^{\rm turn}(L)=
 4(M/h)^2 e^{-qL_{\rm crit}/h}(L_{\rm crit}-L)^2
 +o((L_{\rm crit}-L)^2)\quad (L\uparrow L_{\rm crit}),
\]
and it vanishes for $L\ge L_{\rm crit}$. These follow from the explicit $b_M$ and $b'_M(L_{\rm crit})=-(M/h)e^{-qL_{\rm crit}/(2h)}$. For $M\downarrow q/2$ from above, $L_{\rm crit}=\pi h/\kappa-2h/q+O(h\kappa^2/q^3)$. With $d_0=L_{\rm crit}-L\ge0$ fixed, the exact expression is
\[
 b_M(L_{\rm crit}-d_0)=
 \frac{M}{\kappa}e^{-q(L_{\rm crit}-d_0)/(2h)}
       \sin(\kappa d_0/h).
\]
Thus $e^{qL_{\rm crit}/h}T_{\min}^{\rm turn}(L_{\rm crit}-d_0)$ tends to
$q^2d_0^2 e^{qd_0/h}/h^2$, while on the other side it is zero. This supplies a complete crossover function for this explicit branch. At the critical point the nonzero closed energy gap and the coupling cap both enter the finite residence. The possibility of exact zero transmission via closed modes is consistent with the classical closed-channel interference mechanism discussed in the Fano literature \cite{MiroshnichenkoFlachKivshar2010}; the new question is its norm- and thickness-constrained optimization, not discovery of transmission zeros.

\noindent\textit{A common-material formulation and its remaining relaxation.}
For a finite set of columns $X$ in a current space and corresponding forcing columns $F$, the existence of a single Hermitian $W$ with $\|W\|\le M$, $hX'=KX+F$ and $F=-iJW X$ is equivalent to
\[
 Y^*Y\preceq M^2X^*X,\qquad X^*Y=Y^*X,
 \qquad Y=iJF.
\]
Necessity is immediate, and sufficiency follows by extending the symmetric contraction $Xa\mapsto Ya/M$ (cf. Lemma~\ref{sx:lem:commonexact}). The pointwise version applied to spinor fields gives a local multiplication material whenever the data admit a measurable selection; a selection can be made from the compact matrix feasibility sets by minimizing the strictly convex squared Frobenius norm. On a truncated transverse Hilbert space the same criterion instead reconstructs a bounded operator, not necessarily a multiplication material. If one uses real Gram coordinates $Q=XX^t$ and cross term $C=FX^t$, then $hQ'=KQ+QK^t+C+C^t$ and the block Gram matrix of $(X,F)$ is positive semidefinite. Rank, current and spatial locality must still be retained. Dropping them without a reconstruction theorem is a relaxation. In particular a general zero-energy reduction to the lowest closed-mode convex control has not been derived from these conditions for arbitrary local Hermitian fields and several open channels. The explicit turning branch above is fully solved; the general $T_{\min}(M,L,E)$, scalar-potential subclass, and globally optimal high-reflection dwell remain distinct problems.

\medskip
\noindent\textit{Hartman saturation and observable accessibility.}

The saturation of barrier delay is known \cite{Hartman1962,WinfulEM2003,HaugeStovneng1989}; the relevant refinement is a criterion that does not confuse an inaccessible internal propagating state with an excited one. Consider an identical repeated cell in a finite matched transfer model, with $J_0$-unitary monodromy $\mathsf M$ and positive definite cell residence form $G$. For the scattering entrance state $x_N$ of an $N$-cell sample the exact residence is $\tau_N=\sum_{j=0}^{N-1}(\mathsf M^j x_N)^*G(\mathsf M^j x_N)$. Assume matched open leads, so that both boundary norms are uniformly bounded. Decompose the transfer space into stable, unstable and unit-circle spectral subspaces with projections $P_s,P_u,P_c$. Suppose the unit-circle eigenvalues are semisimple.

\begin{proposition}\label{sx:prop:hartman}
There exist constants independent of $N$ and the entrance state such that
\[
 \tau_N\asymp \|P_sx_N\|^2+\|P_u\mathsf M^{N-1}x_N\|^2+N\|P_cx_N\|^2 .
\]
For a bounded incident-flux family, bounded residence is therefore equivalent to the condition\[\sup_N\sqrt N\|P_c x_N\|<\infty.\] If there is no unit-circle spectrum, one-sided residence converges to the stable half-line residence for a fixed incident state, with exponentially small finite-length corrections (up to polynomial factors for nonsemisimple off-circle eigenvalues).
\end{proposition}
\begin{proof}
The fixed direct-sum projections give equivalent Euclidean norms and $G$ is uniformly positive. Geometric sums of stable powers and inverse unstable powers are comparable to the indicated end norms; the first or last term gives necessity. The center powers and their inverses are uniformly bounded by semisimplicity. In the hyperbolic case each stable and unstable subspace is maximal $J_0$-isotropic, because the indefinite product is preserved and its value is zero in the corresponding decay limit. Each is a graph over the forward and backward sector, with invertible projection; neither intersects a strictly definite sector. The incident boundary problem for the stable half-line and the exit constraint on the unstable sector are thus transverse. Writing the left solution as a stable term and an unstable term propagated backwards from the right, the finite boundary equations converge exponentially to these separated equations. The incoming amplitude fixes the stable half-line state, the unstable right term tends exponentially to zero for one-sided incidence, and summation of the geometric tails proves convergence.
\end{proof}
If an excited center amplitude stays bounded away from zero, the residence grows at least linearly. Existence of a center mode alone does not imply divergence: dark modes can have $P_cx_N=0$. The criterion concerns residence, with phase delays requiring the appropriate lead-interference correction. At an infinite-dimensional threshold, continuous spectrum, dark states, a nonuniform spectral splitting, and resonant boundary matching cannot be disposed of by this finite-dimensional argument. No unconditional Hartman classification for arbitrary open three-dimensional systems is asserted.

\noindent\textit{Infinite-dimensional classification by incident spectral weight.}
A spectral gap of the entire transverse operator is not necessary for observable saturation, and the absence of such a gap is not sufficient for observable divergence. The relevant spectral measure must include the incident state and the actual boundary matching. The following classification makes this precise for a self-adjoint stable branch.

\begin{theorem}\label{sx:th:hartmanspectral}
Let $B\ge0$ be a self-adjoint decay-rate operator on a Hilbert space $\mathcal H$, $a\in\mathcal H$ the excited stable boundary amplitude, and
\[
 \mu(U)=\|\mathbf 1_U(B)a\|^2,\qquad
 I(L)=\int_0^L\|e^{-zB}a\|^2\,\dd z .
\]
Then
\[
 I(L)=L\mu(\{0\})+\int_{(0,\infty)}
              \frac{1-e^{-2\lambda L}}{2\lambda}\,\dd\mu(\lambda).
\]
Its finite saturation is equivalent to $\mu(\{0\})=0$ and
$\int_{(0,\infty)}\lambda^{-1}\,\dd\mu(\lambda)<\infty$.
If there is no atom at zero and $\mu([0,t])\sim C_0t^\alpha$ as $t\downarrow0$, with $C_0>0$ and $\alpha>0$, then
\[
 \begin{array}{ll}
 I(L)\sim \dfrac{C_0\Gamma(1+\alpha)}{2^\alpha(1-\alpha)}L^{1-\alpha},
       &0<\alpha<1,\\[4pt]
 I(L)\sim \dfrac{C_0}{2}\log L,&\alpha=1,\\[4pt]
 I(\infty)-I(L)\sim
 \dfrac{C_0\Gamma(1+\alpha)}{2^\alpha(\alpha-1)}L^{1-\alpha},
       &\alpha>1.
 \end{array}
\]
If there is an accessible zero atom of mass $m_0>0$, then $I(L)/L\to m_0$.
\end{theorem}
\begin{proof}
The spectral theorem and Tonelli give the exact formula. Monotone convergence yields the finite-saturation criterion and dominated convergence applied to $(1-e^{-2\lambda L})/(2\lambda L)$ gives the zero-atom statement. In the non-atomic case integration by parts of the Laplace--Stieltjes integral gives
\[
 \|e^{-zB}a\|^2=2z\int_0^\infty e^{-2zt}\mu([0,t])\,\dd t
 \sim C_0\Gamma(1+\alpha)(2z)^{-\alpha}.
\]
The last step follows by splitting near zero, changing variables $s=2zt$, and using the stated power law as an integrable majorant; it is a scalar instance of the classical regular-variation Laplace theorem \cite{BinghamGoldieTeugels1987}. Integration at large $z$ yields all three cases.
\end{proof}
In units with a common velocity $c$, the corresponding residence is $I(L)/c$. The mathematical spectral theorem and power-law asymptotics are classical; their role here is to specify the incident-state-dependent saturation diagnostic. No power law of the unweighted density of transverse states can replace the power law of $\mu$. For example, an exact dark zero eigenvector orthogonal to $a$ contributes no atom even when the transverse spectrum contains zero. If $\mathcal H$ is a direct integral of modes labeled by $g$, the measure is the pushforward of $|a(g)|^2\,\dd g$ by the actual attenuation rate, not the pushforward of $\,\dd g$ alone.

\noindent\textit{Boundary matching, growing modes and a necessary qualification.}
Suppose an exact sequence of open-slab solutions admits a uniformly bounded direct-sum identification with stable, backward stable and propagating sectors, with norm and physical positive residence weight uniformly equivalent to the corresponding direct-sum Hilbert norm. For each $L$, write their coordinate fields as
\[
 e^{-zB_s}a_L,\qquad e^{-(L-z)B_u}b_L,\qquad U_c(z)d_L ,
\]
where $B_{s,u}\ge0$ are self-adjoint and $U_c(z)$ is unitary (or uniformly bounded with uniformly bounded inverse). Then bounded residence is equivalent to boundedness of the sum
\begin{equation}\label{sx:eq:fullmatchspectral}
 \int F_L(\lambda)\,\dd\mu_{a_L}^{s}(\lambda)
 +\int F_L(\lambda)\,\dd\mu_{b_L}^{u}(\lambda)+L\|d_L\|^2,\qquad
 F_L(\lambda)=\frac{1-e^{-2\lambda L}}{2\lambda},\quad F_L(0)=L .
\end{equation}
This is an exact equivalence in the stated class, even with continuous spectrum and $L$-dependent excitations. The norms are comparable by the fixed identification, and the two spectral integrals follow by reversing the longitudinal coordinate in the second sector. Uniform boundedness of $a_L,b_L$ alone is insufficient without a gap; concentration of these vectors at rates $\lambda\lesssim1/L$ can cause divergence.

Alternatively, let the exact interior scattering field be the fixed stable reference $\psi_0(z)=e^{-zB}a$ (possibly mapped isometrically into the physical space) plus a matching correction $r_L$. If $\sup_L\|r_L\|_{L^2(0,L;\mathcal H)}<\infty$, boundedness of the exact residence is equivalent to boundedness of $I(L)$ by the triangle and reverse triangle inequalities. If $I(L)\to\infty$, the ratio of exact to reference residence tends to one under this hypothesis. If $I(\infty)<\infty$ and the zero extensions of $r_L$ converge in $L^2(0,\infty;\mathcal H)$, the exact residence has a finite limit; it need not equal $I(\infty)$. A sufficient estimate for negligible matching is $\|r_L\|_{L^2}\to0$, not simply convergence of amplitudes at any fixed face.

One may similarly test a finite nonsemisimple center by its exact Gramian $\int_0^L e^{zN^*}e^{zN}\,\dd z$ or the corresponding discrete sum, where $N$ is its nilpotent part after the oscillatory phase is removed. For fixed $d$ with $N^j d\ne0$, $N^{j+1}d=0$, the residence grows as $\|N^j d\|^2L^{2j+1}/[(j!)^2(2j+1)]$ in that Jordan block. For thickness-dependent data the full quadratic form is required; spectral intersection alone does not determine the answer.

For a concrete three-dimensional problem, the direct-sum identification or the matching correction must be proved from the scattering boundary equations, rather than imposed after inspecting the internal spectrum. For example, in a well-posed boundary reduction $A_L u_L=f_L$, the quantity relevant to resonance is the norm of the \emph{excited} solution under the residence map $G_L^{1/2}$, namely $\|G_L^{1/2}A_L^{-1}f_L\|$, not the unweighted operator norm $\|A_L^{-1}\|$ by itself. A singular direction that is exactly unexcited or invisible to a stated detector need not appear in that record; for inclusive dwell the weight is the full positive interior norm. The uniform splitting may fail at thresholds, in nonnormal longitudinal generators, or for surface bound states and near-resonance. Arbitrary open three-dimensional Maxwell or Dirac scattering does not automatically admit this self-adjoint decay representation. The theorem and \eqref{sx:eq:fullmatchspectral} give a conditional infinite-dimensional classification, not a proof of unconditional Hartman saturation or divergence for every such geometry. Phase delay, probability-conditioned delay, and inclusive residence must continue to be distinguished.

\section{Transparent Preparations, Coherent Times and Experimental Comparisons}
\label{sec:proper}
The preceding results concern total residence and broadband compatibility, not the extreme times of individual coherent preparations. The difference is clearest at transparency: an incident state with unit transmission need not propagate like a massless reference state. We first give the one-sided excess-time identity and then the two-sided coherent extremum, in which incident amplitudes from both faces interfere. These are different measurements.

Boundary derivatives of analytic contractions belong to the classical Schur and Julia--Carath\'eodory theory \cite{BolotnikovDym2006,BernlandLugerGustafsson2011}, and related logarithmic delay--bandwidth bounds for causal scattering matrices are discussed in \cite{NingHan2026}. The transparent preparations used here are reflectionless scattering modes at real energy in the sense of \cite{SweeneyHsuStone2020}. The result below expresses the derivative directly through the physical loss and the coherent discrepancy, and identifies its zero directions through the Dirac mass. It differs from the total delay bound for a generic nontransparent scattering matrix.

\begin{lemma}\label{th:transparency}
Let $Y:\mathbb C^k\to\mathbb C^N$ be an isometry, $G(E_0)Y=Y$, and $V=\mathcal A(E_0)Y$. Then $V^\dagger V=I$, and the excess time matrix $\mathsf D_Y=-iV^\dagger\mathcal A'(E_0)Y$ satisfies
\begin{equation}\label{eq:transparency}
 \mathsf D_Y=\frac1{2\pi}\int_{\mathbb R}\frac{Y^\dagger r^\dagger rY+(\mathcal A Y-V)^\dagger(\mathcal A Y-V)}{(E-E_0)^2}\dd E\succeq0.
\end{equation}
Its kernel is $\{u:C(x)Yu=0\text{ a.e.}\}$. With the face-to-face clock the free term $L I_k$ is added to $\mathsf D_Y$.
\end{lemma}
\begin{proof}
The analytic compression $V^\dagger\mathcal A(z)Y$ is a contraction and equals $I$ at $E_0$. Its Hermitian part on the real axis is at most $I$, so its derivative there has zero Hermitian part, and $\mathsf D_Y$ is Hermitian. Apply the scalar Poisson formula, after polarization, to the bounded nonnegative harmonic matrix $h(z)=I-\Real(V^\dagger\mathcal A(z)Y)$. On the real line $h(E_0)=0$, and $h(E)=O((E-E_0)^2)$ locally by analyticity and positivity; moreover $h(E_0+i\eta)/\eta\to\mathsf D_Y$. Dividing the Poisson formula by $\eta$ and taking the limit gives $\mathsf D_Y=\pi^{-1}\int h(E)/(E-E_0)^2\dd E$. Expanding the norm and using flux conservation shows that the numerator of \eqref{eq:transparency} is exactly $2h(E)$. If $\mathsf D_Y u=0$, continuity forces both positive terms to vanish for this vector at every real energy; in particular $G(E)Yu=Yu$, and Theorem~\ref{th:factor} gives $C(x)Yu=0$. Conversely, this condition gives $\mathcal A(E)Yu=Yu$ and $r(E)Yu=0$, so $\mathsf D_Y u=0$.
\end{proof}

In one channel, $T(E_0)=1$ implies $\B(E_0)=\B'(E_0)=0$. Applying the scalar minimum-phase dispersion formula to $\ln\mathcal A$, whose real boundary value is $-\B/2$, and differentiating at the transparent energy yields the convergent integral
\begin{equation}\label{eq:transparentlog}
 \tau_g(E_0)-L=\frac1{2\pi}\int_{\mathbb R}\frac{\B(E)}{(E-E_0)^2}\dd E.
\end{equation}
Hence any nonzero squared mass produces a strictly positive excess time at exact transparency. The identity requires the minimum-phase normalization \cite{Bode1945}; additional all-pass factors would change the phase time. If $J_0=\int\B$ and $J_2(E_0)=\int (E-E_0)^2\B(E)\dd E$ is finite and nonzero, the Cauchy--Schwarz inequality gives
\begin{equation}\label{eq:transparentmoment}
 \tau_g(E_0)-L\ge \frac{J_0^2}{2\pi J_2(E_0)}.
\end{equation}
With $\bar E=J_0^{-1}\int E\B(E)\dd E$ and $\sigma_E^2=J_0^{-1}\int(E-\bar E)^2\B(E)\dd E$, the right side equals $\mathcal C/[2(\sigma_E^2+(\bar E-E_0)^2)]$. Nonzero loss can thus have little influence on the local clock if it lies at sufficiently remote energies; the redistribution of spectral resource to remote energies is treated quantitatively in Chapter~\ref{ch:finite-inference}.

\begin{proposition}\label{pr:realclock}
For a real scalar gauged mass $m=C\in H^1(0,L)$ of zero average on $[0,L]$, let $q(x)=\int_0^x m(s)\dd s$ and $\mathcal D=\int_0^L|m'|^2\dd x$. Then $T(0)=1$ and
\begin{equation}\label{eq:realclock}
 \tau_g(0)=\int_0^L\cosh(2q(x))\dd x\ge L\cosh\left(\frac{2\mathcal C}{\sqrt{L\mathcal D}}\right),
 \qquad \mathcal D[\tau_g(0)-L]\ge2\mathcal C^2 .
\end{equation}
For $m=0$ the statements are trivial. The coefficient $2$ in the second inequality is asymptotically sharp among smooth compactly supported masses at fixed $\mathcal C>0$, as $\mathcal D\to\infty$.
\end{proposition}
\begin{proof}
At $E=0$ the transfer is $e^{q(x)\tau_2}$, which is the identity at $L$. The two incident states give $P=e^{2q\tau_2}$, and \eqref{eq:time} gives the equality. Since $q(0)=q(L)=0$, integration by parts and the Cauchy--Schwarz inequality give $\mathcal C=-\int qm'\le\|q\|_2\sqrt{\mathcal D}$. Jensen's inequality for the convex increasing function $s\mapsto\cosh(2\sqrt{s})$ on $s\ge0$ proves the first inequality, and $\cosh y\ge1+y^2/2$ proves the second. For sharpness, fix a nonzero real $f\in C_c^\infty(0,L)$, set $q_k=a_k f\sin(kx)/k$ and $m_k=q_k'$, and choose $a_k$ to fix $\mathcal C$. Then $a_k\to \sqrt{2\mathcal C}/\|f\|_2$, $\int q_k^2\sim\mathcal C/k^2$, $\mathcal D_k\sim k^2\mathcal C$ and $\|q_k\|_\infty=O(k^{-1})$, and Taylor expansion of the exact clock gives $\tau_k-L\sim2\mathcal C/k^2$, proving sharpness.
\end{proof}

For bounded discontinuous real masses the exact formula in \eqref{eq:realclock} still holds, but the derivative estimate does not apply. For instance, $n$ equal periods of $+m$ followed by $-m$ give a triangular $q$ and
\[
 \tau_n(0)=L\frac{\sinh(mL/n)}{mL/n},\qquad \tau_n(0)-L\sim\frac{m^2L^3}{6n^2}.
\]
The full squared resource is $m^2L$, independent of $n$: the excess time becomes small because the loss is redistributed outside the low-energy window, not because the mass is eliminated. A smooth profile has finite $J_2$ and the quantitative cost in \eqref{eq:realclock}.

The constant-mass slab \eqref{eq:slab} provides an exact check. With $m=L=1$ the first positive transparency energy is $\sqrt{1+\pi^2}$, and direct differentiation of the transmission amplitude gives $\tau_g-L=1/\pi^2$, which \eqref{eq:transparentlog} recovers by integrating the entire opacity. Because of its jumps, a nonzero sharp slab has no finite second moment, so \eqref{eq:transparentmoment} is not available.

Coherent control of internal storage by dwell-time eigenstates is established in wave physics; in particular, control of principal modes in strongly mode-coupled fibers has been demonstrated experimentally \cite{Xiong2016}. The dwell-time operator of Durand et al.\ \cite{Durand2019} permits optimization of the energy stored in a given scattering medium, and the resonant-disorder analysis of Rescanieres, Pierrat and Goetschy \cite{Rescanieres2025} investigates the statistics and enhancement of dwell-time eigenvalues; related studies of transmission eigenchannels, generalized Wigner--Smith operators and wave control are \cite{Davy2015,Ambichl2017,RotterGigan2017}. The difference here is that the entire device is varied subject to a prescribed length and a pointwise coupling cap. This gives two sharp universal proper-delay extrema, rather than an optimized input state for one fixed device. Their simultaneous realization at transparency uses two-sided coherent illumination, a standard experimental degree of freedom also used in coherent perfect absorption \cite{Chong2010}, although the device considered here is lossless.

The equal-speed half-trace minimum of Theorem~\ref{th:multiopt} does not describe the range of individual proper delays. The following bounds hold at every real energy and for any number of channels. Set $W=I$ in \eqref{eq:unequalspeed} and $a=\kappa_*L$.
\begin{proposition}\label{th:proper}
All normalized incident states $u$ satisfy, with $d=u^\dagger X_0u$,
\begin{equation}\label{eq:properd}
 \frac{1-e^{-a}\sqrt{1-d^2}}{\kappa_*}\le u^\dagger Qu\le
 \frac{e^a\sqrt{1-d^2}-1}{\kappa_*}.
\end{equation}
In particular
\begin{equation}\label{eq:proper}
 \tau_- I\preceq Q\preceq\tau_+ I,\qquad
 \tau_-=\frac{1-e^{-a}}{\kappa_*},\quad\tau_+=\frac{e^a-1}{\kappa_*}.
\end{equation}
Both universal bounds are attained by one perfectly transmitting device, and an incident direction attaining either universal endpoint belongs to the unit-transmission subspace of $K^2$. At zero cap the expressions are understood as their continuous limits. For general $W$, $w_{\min}\tau_- I\preceq Q_W\preceq w_{\max}\tau_+I$, with constants that need not be sharp at fixed $W$.
\end{proposition}
\begin{proof}
Put $G=F^\dagger F$ and $p=u^\dagger Gu$. The endpoint values of $p$ are $1\pm d$, and $|p'|\le2\kappa_*p$. The upper envelope is $\min((1+d)e^{2\kappa_*x},(1-d)e^{2\kappa_*(L-x)})$ and the lower envelope is $\max((1+d)e^{-2\kappa_*x},(1-d)e^{-2\kappa_*(L-x)})$; endpoint feasibility places the crossing points inside the interval, and integration gives \eqref{eq:properd}. In one paired channel take $G=\exp(2\kappa_*\min(x,L-x)\sigma_1)$, where $\sigma_1$ is the first Pauli matrix in the signature basis. This is a legitimate path with both endpoints equal to $I$, lifted by \eqref{eq:metric}, and its mean has eigenvalues \eqref{eq:proper}. Equality for a fixed $u$ first requires $d=0$. The appropriate semidefinite differential constraint is then saturated in that direction on both halves, so $G'u=\pm2\kappa_*Gu$ almost everywhere, since a vanishing quadratic form of a positive semidefinite matrix gives a kernel vector. Integrating across both halves yields $G(L)u=G(0)u$, hence $X_0u=0$ and $K^2u=u$. Finally, for unequal speeds compare $F^\dagger WF$ with $w_{\min/\max}G$.
\end{proof}
The endpoint condition $d=0$ alone would not imply $X_0u=0$; the differential equality is needed. The ratio of the time eigenvalues of the constructed transparent device is $e^a$, so perfect transmission does not imply free residence. The statement concerns coherent, possibly two-sided, preparations, not front velocities.

The two universal endpoints can be refined by an integral constraint. When $\mathsf S(E_0)$ is perfectly transmitting, put $r(x)=\ln(u^\dagger Gu)$. Then $r(0)=r(L)=0$, $|r'|\le2\kappa_*$ and $\int|r'|^2/4\le\mathcal C_*$, and conversely every such scalar $r$ can be embedded as a single paired boost with Gram eigenvalues $e^{\pm r}$. The smallest and largest possible proper delays are therefore exactly the minimum and maximum of $\int e^r$ over this scalar class. Under a squared budget these two extrema need not come from the same device. The reduction holds for any $N$, with the remaining pairs unexcited.

If only the squared budget is specified, put $c_*=L\mathcal C_*$. The extremal exponents are
\[
 r_+(x)=2\ln\frac{\cosh b_+}{\cosh[b_+(2x/L-1)]},\qquad
 r_-(x)=2\ln\frac{\cos b_-}{\cos[b_-(2x/L-1)]},
\]
where $4b_+(b_+-\tanh b_+)=c_*$ and $4b_-(\tan b_--b_-)=c_*$ with $0<b_-<\pi/2$. Integration gives the sharp bounds $L\sin(2b_-)/(2b_-)\le\lambda(Q)\le L\sinh(2b_+)/(2b_+)$, and the zero-budget limit is $L$. These are one-dimensional Liouville--Bratu solutions: the underlying exponential equation is classical \cite{Liouville1853,Bratu1914,Gelfand1963}, and an explicit one-dimensional treatment is given in \cite{Buckmire2003}. What is at issue here is the resource interpretation and the reduction of the multichannel proper-delay extrema.

With both budgets and $0<\mathcal C_*<\kappa_*^2L$, define $d=|x-L/2|$ and
\[
 g_+(d)=\min(\kappa_*,\beta_+\tanh(\beta_+d)),\qquad
 g_-(d)=\begin{cases}\beta_-\tan(\beta_-d),&\beta_-d<\arctan(\kappa_*/\beta_-),\\\kappa_*,&\text{otherwise}.\end{cases}
\]
Choose the unique positive parameters by $2\int_0^{L/2}g_\pm^2\dd d=\mathcal C_*$ and put $s_\pm(d)=2\int_d^{L/2}g_\pm(y)\dd y$. The maximum is $2\int_0^{L/2}e^{s_+}\dd d$, and the minimum is $2\int_0^{L/2}e^{-s_-}\dd d$. At the saturation budget $\kappa_*^2L$ they reduce to \eqref{eq:proper}.

For completeness we sketch the argument. Compactness gives scalar extrema; replace the maximizing exponent by its absolute value and the minimizing exponent by minus its absolute value. One then maximizes $\int e^s$ or $-\int e^{-s}$, respectively, with $s\ge0$, zero boundary values and convex derivative constraints. A global optimizer also maximizes the linear first variation over the same convex constraint set. This linear problem has a positive multiplier for the squared constraint when $\mathcal C_*<\kappa_*^2L$, since without that constraint its strictly positive weight is maximized uniquely by the cap tent; strict feasibility of the zero derivative field ensures the multiplier rule. Writing the linear functional in terms of $s'$, which has zero integral, gives $s'$ as the pointwise projection onto $[-2\kappa_*,2\kappa_*]$ of an antiderivative of the positive first-variation weight, divided by the positive multiplier. Hence $s'$ is nonincreasing, the path is concave, and the unsaturated central portion obeys $s''=-\lambda e^{\pm s}$ with $\lambda>0$. At the maximum the derivative vanishes, and the autonomous equation together with constant-slope continuation on the saturated portions yields symmetry and the displayed $g_\pm$. The integrated squared speed increases strictly with the parameter up to saturation, so every global optimizer has the stated form. In the uncapped case the same calculation has no projection and gives $r_\pm$. This proves global extremality without assuming that maximizing $\int e^s$ is a convex problem.

\begin{table}[htbp]
\centering
\caption{Transparent single-delay extremal values with $L=1$, $\kappa_*=2$. Computed by scalar quadrature of the capped solutions.}\label{tab:proper}
\begin{tabular}{rrr}\toprule
$\mathcal C_*$ & minimum & maximum\\\midrule
0 &1&1\\
1&0.580392&1.840947\\
3&0.440948&2.936332\\
3.8&0.432602&3.181477\\
4&0.432332&3.194528\\\bottomrule
\end{tabular}
\end{table}

The eigenvalue bounds have a time-domain interpretation for complete pulses. For a normalized input spectrum $f(E)$ in the domain of the time operator and output $\mathsf S(E)f(E)$, the difference between the mean times of the complete outgoing and incoming signals is $\int f^\dagger Qf\dd E$. This follows from the Fourier time operator $-i\partial_E$ and is the ordinary Wigner--Smith wave-packet identity \cite{Smith1960,Texier2016,deCarvalhoNussenzveig2002}; the difference lies in $[\tau_-,\tau_+]$. For a real envelope $f(E)=A(E)u$ of fixed direction and zero initial chirp, expanding the derivative norm gives the exact difference of the time variances,
\[
 \sigma_{\rm out}^2-\sigma_{\rm in}^2=\int A^2 u^\dagger Q^2u\dd E-\mu^2,
 \qquad \mu=\int A^2u^\dagger Qu\dd E .
\]
The scalar spectral inequality $(Q-\tau_-I)(Q-\tau_+I)\preceq0$ then yields $0\le\sigma_{\rm out}^2-\sigma_{\rm in}^2\le(\tau_+-\mu)(\mu-\tau_-)$. This is a resource bound on the broadening of the complete output; it is not asserted for chirped, lossy or postselected transmission pulses. Let $\bar\tau=(\tau_++\tau_-)/2$ and $\Delta\tau=(\tau_+-\tau_-)/2$. By \eqref{eq:proper} the unitary curve $e^{-iE\bar\tau}\mathsf S(E)$ has angular speed at most $\Delta\tau$ in operator norm, and its relative eigenangles are bounded by the integrated speed, up to $\pi$. Consequently any two complex records must satisfy
\[
 \|e^{-i\bar\tau(E_j-E_i)}\mathsf S(E_i)^\dagger\mathsf S(E_j)-I\|
 \le2\sin\big(\tfrac12\min(\pi,\Delta\tau|E_j-E_i|)\big).
\]
This is a derivative-free necessary resource test. Its mathematical form resembles the unitary path-length estimates used in quantum speed limits \cite{MandelstamTamm1945,DeffnerCampbell2017}, with energy as the curve parameter and the generator bounded by local scattering resources, instead of the time evolution of a quantum state. The mixed estimate of Section~\ref{sec:broadband-realization} also gives the equal-speed mesh error $2\Omega\tau_+\sinh(\kappa_*h/2)$, which improves the simpler transfer estimate there.

These time constraints also limit the rate of spectral transitions. Use the reciprocal single-channel clock identity of Proposition~\ref{th:slope},
\[
 \tau_g^2=\det Q+\frac{|\partial_E\sqrt T|^2}{1-T}+(1-T)|\theta'|^2,
\]
where $2\theta$ is the reflection phase difference, on intervals with $0<T<1$. The sharp peak-only minimum of the determinant is $f(T)^2$, with $f$ as in \eqref{eq:weightedcap} for one channel and $W=I$; this is established in Chapter~\ref{ch:calibrated-realizability}, and we sketch the argument. Take the two reciprocal Cholesky pivots of $P$ in an endpoint-diagonal paired basis. Their logarithms are opposite, have slopes bounded by $2\kappa_*$, and join $\pm\zeta$ to $\mp\zeta$. The compulsory crossing occupies measure at least $\dd q/(2\kappa_*)$ on $[-\zeta,\zeta]$, and the remaining occupation is $L-\zeta/\kappa_*$. Concavity of Schur complements and the Cauchy--Schwarz inequality bound the product of the integrated pivots below by $[\sinh\zeta/\kappa_*+L-\zeta/\kappa_*]^2$, and multiplication by $T$ proves the determinant bound, which the peak optimizer attains. Thus if $\tau_g\le\tau_b$ throughout a transition from $T_0$ to $T_1>T_0$, every such transition obeys
\[
 \Delta E\ge\int_{\sqrt{T_0}}^{\sqrt{T_1}}\frac{\dd s}{\sqrt{(1-s^2)(\tau_b^2-f(s^2)^2)}},\qquad
 \mathcal C\ge\frac1\pi\int_{\sqrt{T_0}}^{\sqrt{T_1}}\frac{-2\ln s\dd s}{\sqrt{(1-s^2)(\tau_b^2-f(s^2)^2)}} .
\]
The second inequality uses \eqref{eq:weightedtrace} with $W=I$ and the nonnegativity of the remaining spectrum. The denominators must be real and integrable, so an impossible intermediate time bound excludes the target. For a nonmonotone transition the area formula still gives the lower bound, and disjoint transition intervals contribute additively to the spectral resource. Restoring the common speed $v$ for angular frequency replaces $f$ by $f/v$ and the trace factor by $1/(\pi v)$. Delay--bandwidth limits for slow-light devices and optical buffers have been established from other material and device constraints \cite{TuckerKuChangHasnain2005,MillerSlowLight2007}; the inequalities here use instead the local directional-coupling bound, the transmission slope and its logarithmic spectral budget. Sharpness for arbitrary band targets is open.

\medskip
\noindent\textit{Postselected clocks and packet residence.}

A probability bound alone constrains a postselected clock only weakly. For a self-adjoint clock $A$, a normalized preparation $\psi$ in its domain and a normalized postselection $f$ with success probability $p=|\langle f,\psi\rangle|^2>0$, write $\mu=\langle\psi,A\psi\rangle$ and $s^2=\|(A-\mu)\psi\|^2$. Decomposing $f$ into its components parallel and orthogonal to $\psi$ gives
\[
 \left|\frac{\langle f,A\psi\rangle}{\langle f,\psi\rangle}-\mu\right|\le s\sqrt{(1-p)/p}.
\]
The disk is filled if the orthogonal complement of $\psi$ has complex dimension at least two, is a circle if that dimension is one and $s>0$, and is a point if $s=0$. This is the standard Hilbert-space geometry of weak values \cite{AharonovAlbertVaidman1988,AharonovVaidman1990,Dressel2014}; for dwell-time operators see \cite{ChoiJordan2013}. It is recorded only to delimit what a probability-only bound can say, and it does not assert that all these postselections are reachable through physical outgoing channels. For a stationary scattering packet with incident energy amplitude $a(E)$, normalized in the flux spectral measure of one calibrated incident channel, Parseval's identity gives the inclusive time-integrated residence $\int|a(E)|^2\tau_{\rm d}(E)\,\dd E$ whenever the residence is integrable. A uniform energy-wise lower bound therefore transfers to the packet, whereas a single-frequency bound does not. Postselected packet duration, spectral reshaping and detector response remain separate from this integrated quantity.

\medskip
\noindent\textit{Optical realizations and optimal structures.}\label{time:sec:optics}

\noindent\textit{Normal incidence.}
In the optical comparisons below, $c$ is the vacuum speed of light, and all transmission phases are calibrated at the two faces with the same fixed flux-normalized reference convention. Let a lossless, nondispersive stack with index profile $n(x)$ lie between two identical media of index $n_0$, at normal incidence and vacuum wavenumber $k$. With the optical coordinate $s(x)=\int_0^x n(y)\,\dd y$, the admittance-normalized amplitudes $a=(\sqrt n\,E+H/\sqrt n)/2$ and $b=(\sqrt n\,E-H/\sqrt n)/2$ obey
\begin{equation}\label{time:eq:zs}
 \frac{\dd a}{\dd s}=ika+q\,b,\qquad \frac{\dd b}{\dd s}=q\,a-ikb,\qquad q=\frac12\frac{\dd\ln n}{\dd s},
\end{equation}
which is \eqref{eq:multi} with $N=1$, $E=k$, $V_+=V_-=0$ and $M=-i q$, the off-diagonal transfer coefficient being $q$. A step in $n$ is a delta function in $q$, interpreted through the corresponding admittance-matching matrix, so piecewise-constant stacks are included as limits. The derivation uses the flux-normalized, frequency-independent port basis with the free optical phase included. Equation~\eqref{time:eq:zs} is the continuous form of the characteristic-matrix method \cite{BornWolf1999}.

\begin{corollary}\label{time:cor:normal}
For every lossless nondispersive stack between identical media, at normal incidence,
\[
 \tau_g=\frac{\partial\arg t}{\partial\omega}\ \ge\ \frac{\sqrt T}{c}\int n\,\dd x.
\]
\end{corollary}
\begin{proof}
In the optical coordinate the scalar face-calibrated Dirac inequality $\tfrac12\tr Q\ge\sqrt T\int\dd s$ follows from the residence bound of Chapter~\ref{ch:causal-transport}. The transfer exponent uses $k=\omega/c$, so differentiation in $\omega$ contributes a factor $1/c$. Approximating nondispersive interfaces by positive continuous index profiles gives the same scattering matrix and frequency derivative on compact intervals of propagating frequencies.
\end{proof}

\noindent\textit{Oblique incidence.}
At a fixed angle of incidence $\theta_0\in[0,\pi/2)$ the transverse wavenumber is $k_y=kn_0\sin\theta_0$. If every layer propagates, $n_i>n_0\sin\theta_0$, each layer has $k_{x,i}=k\,n_i\cos\theta_i$, linear in $k$, and admittance $p_i=n_i\cos\theta_i$ for TE and $n_i/\cos\theta_i$ for TM, independent of $k$. Replacing $s$ by $\int n\cos\theta\,\dd x$ and $n$ by $p$ in \eqref{time:eq:zs} gives the same system.

\begin{corollary}\label{time:cor:oblique}
For every lossless nondispersive stack between identical media, at a fixed angle with all layers propagating and for either polarization,
\[
 \tau_g\ \ge\ \frac{\sqrt T}{c}\sum_i n_id_i\cos\theta_i.
\]
\end{corollary}

The derivative here is taken at fixed angle, so that $k_y/\omega$ is fixed, not at fixed transverse momentum. The bound with $\sum_in_id_i$ in place of $\sum_in_id_i\cos\theta_i$ is false; a numerical test finds $1055$ failures in $20\,000$ random stacks. A separate test of the stated bound, with all layers propagating, found no violation among $26\,835$ TE and $26\,777$ TM cases. These are numerical tests, not proofs (Appendix~\ref{app:numerical}). When some layer is evanescent, as in frustrated total internal reflection, the map breaks down and so does the bound (Section~\ref{time:sec:scope}).

\noindent\textit{Bragg gratings.}
In coupled-mode theory a fiber Bragg grating obeys \eqref{eq:multi} with $N=1$, up to a constant phase choice for the two channels. The forward and backward modes are the channels, the detuning $\delta$ plays the role of $E$, a chirp is a potential, and the complex coupling coefficient $\kappa(z)$ is the complex mass, with $|M|=|\kappa|$ \cite{KogelnikShank1972,Erdogan1997}. The identification of the coupled-mode equations with a massive Dirac equation underlies the theory of gap solitons \cite{deSterkeSipe1994}. With $\tau_g=(n_g/c)\,\partial_\delta\arg t$, Theorem~\ref{pc:t:th:light} and the cap-only optimum \eqref{eq:cap} give the following statement.

\begin{corollary}\label{time:cor:grating}
Within the lossless equal-velocity coupled-mode model with frequency-independent local coupling and detuning-independent chirp, for every grating of length $L$ with arbitrary apodization, chirp and phase, $\tau_g\ge\sqrt T\,n_gL/c$. If $|\kappa(z)|\le\kappa_{\max}$, then $\tau_g\ge(n_g/c)\,\mathcal T(T,L,\kappa_{\max},\infty)$, with $m_*=\kappa_{\max}$ and the squared-budget constraint inactive, provided $\zeta=\operatorname{arcosh}(1/\sqrt T)\le\kappa_{\max} L$.
\end{corollary}

\noindent\textit{Equality cases.}

\begin{proposition}\label{time:prop:slab}
A uniform slab of index $n$ and thickness $d$ between media of index $n_0$, at an antiresonance $knd=(j+\tfrac12)\pi$, has
\[
 T=\frac{4n^2n_0^2}{(n^2+n_0^2)^2},\qquad \tau_g=\frac{nd}{c}\cdot\frac{2nn_0}{n^2+n_0^2}=\frac{\sqrt T}{c}\,nd.
\]
It attains Corollary~\ref{time:cor:normal}.
\end{proposition}
\begin{proof}
With $\rho=(n-n_0)/(n+n_0)$ and $\delta=knd$, the Airy formula gives $t=(1-\rho^2)e^{i\delta}/(1-\rho^2e^{2i\delta})$. At $e^{2i\delta}=-1$, $\partial_\delta\arg(1-\rho^2e^{2i\delta})=2\rho^2/(1+\rho^2)$. Hence $\partial_\delta\arg t=(1-\rho^2)/(1+\rho^2)=2nn_0/(n^2+n_0^2)$, and $|t|=(1-\rho^2)/(1+\rho^2)$.
\end{proof}
Corollary~\ref{time:cor:normal} sharpens an earlier heuristic. For finite photonic band-gap structures, D'Aguanno et al.\ related the energy velocity to the group velocity by $V_E=|t|^2V_g$ and, by requiring $V_E\le c$, obtained $V_g\lesssim c/|t|^2$, that is, $\tau_g\gtrsim T\,L/c$ \cite{DAguanno2001}. Since $\sqrt T\ge T$ and $\int n\,\dd x\ge L$, the corollary is strictly stronger whenever $T<1$; it holds for every lossless nondispersive stack, and Proposition~\ref{time:prop:slab} shows that it cannot be improved.

In the language of \eqref{time:eq:zs}, the slab interior is a massless window and its two faces are delta couplings of zero optical length. This is the equality case identified by the scalar midpoint theorem: a massless window between massive leads at its transmission minimum. For vacuum leads, a numerical search over stacks with $T=0.5$ (40 starts) returned the single slab with $n=1+\sqrt2$, attaining the bound to the accuracy of the numerical derivative, and a separate normal-incidence test found a minimum ratio of $1.000000002$ over $20\,000$ stacks with 1--25 layers and $n\in[1,4]$ (Appendix~\ref{app:numerical}). Attainability is established by the exact slab construction, not by these finite searches.

\begin{proposition}\label{time:prop:grating}
A uniform grating with constant coupling phase, gauged to $\kappa=\kappa_{\max}>0$, at the Bragg wavelength has $T=\sech^2(\kappa L)$ and $\tau_g=(n_g/c)\tanh(\kappa L)/\kappa$, which equals $(n_g/c)\,\mathcal T(T,L,\kappa_{\max},\infty)$. It attains the second statement of Corollary~\ref{time:cor:grating}.
\end{proposition}
\begin{proof}
At $\delta=0$ the transfer matrix is $\cosh(\kappa L)I+\sinh(\kappa L)\kappa^{-1}G$, so $t=\sech(\kappa L)$. The delay $\tanh(\kappa L)/\kappa$ is the standard band-center result \cite{Erdogan1997,Longhi2001}. With $\zeta=\kappa L$ and $m=\kappa$, the cap-only optimum \eqref{eq:cap} reduces to $\tanh(\kappa L)/\kappa$.
\end{proof}

For a prescribed positive optical thickness and $0<T\le1$, the antiresonant slab attains the nondispersive lower bound whenever its index and thickness can be chosen freely (the trivial matched case has $T=1$); at fixed optical thickness, exact antiresonance also fixes the operating frequency. The slab is not optimal under an additionally imposed index contrast or at an arbitrary fixed frequency. Among all gratings with a given coupling bound and length, the uniform grating at band center has the smallest delay at its own transmission. For a silicon slab ($n=3.48$) between identical media of index one, $T=0.2818$ and $\tau_g=0.5309\,nd/c$; for a real wafer the group index and the frequency-dependent admittance must be evaluated separately. At exact normal-incidence antiresonance the derivative of the real interface factor does not contribute to the phase derivative, and with a fixed nondispersive exterior the phase-delay expression uses the group index of the slab in the optical flight time. For a uniform grating with $\kappa L=2$, $T=0.0707$ and $\tau_g/(\sqrt T\,n_gL/c)=1.81$, while the bounded-coupling minimum is attained.

The bound is generous in deep tunneling. In the single-photon experiment of \cite{SteinbergKwiatChiao1993}, with $T\approx0.01$ and an apparent velocity of about $1.7c$, the limit is $10c$. That mirror was deposited on a substrate, so the outer media differ, and the identical-lead hypothesis must be checked before the comparison is made quantitative. Measurements on uniform fiber gratings near band center \cite{Longhi2001} are candidates for testing the bounded-coupling minimum; no independently calibrated fit to their raw data is made here. The microwave experiments of \cite{EndersNimtz1992} use cutoff waveguides, which are not covered (Section~\ref{time:sec:scope}).

\medskip
\noindent\textit{Bounded index contrast: the exact opaque time.}

Under an imposed index contrast the antiresonant slab is no longer optimal, and the least phase time at vanishing transmission can be found exactly. Opaque infima are understood as in Section~\ref{sec:opt}. Quarter-wave reflector delay and energy penetration have been calculated for specified stacks \cite{BabicCorzine1992,LaudeTournois1999}; in particular Laude and Tournois established the thickness-independent saturation of the phase time for quarter-wave stacks. The question here is global optimization over all admissible profiles, including the optimal entrance termination. Bang--bang structure and Hamilton--Jacobi methods are established in resonance optimization \cite{Karabash2014,KarabashKochVerbytskyi2020}; their complex-resonance objective differs from the real-frequency residence cost. Broadband thickness bounds \cite{Kats2026} concern an integral spectral requirement, not a single-frequency time. No novelty is claimed for these antecedents, for standard optimal control or for the classical phase identities; the extremal formulas are the content.

Fix $\omega>0$, $n_*>0$, $r>1$, and let $n_*\le n(z)\le rn_*$. Put $x=\omega n_*z/c$, $q=(n/n_*)^2$ (from here to the end of the optical discussion $q$ denotes this relative permittivity or its tensor analogue, not the coupling of \eqref{time:eq:zs}), and let $D=\omega n_*L/c$ be the normalized thickness. Per unit incident power the normalized interior dwell is
\[
 \Jd=\omega\tau_{\rm d}=\int_0^D(q|e|^2+|v|^2)\,\dd x,\qquad
 e'=-v,\quad v'=qe.
\]
The normalized lead index is $\rho=n_{\rm lead}/n_*$. At an entrance the unit incoming amplitude $a=1$ and reflected amplitude $b$ give
\[
 e=\frac{1+b}{\sqrt{2\rho}},\quad
 v=-i\sqrt{\rho/2}(1-b),\qquad
 \rho |e|^2+\rho^{-1}|v|^2=2-T.
\]
At the exit the corresponding expression equals $T$. All leads here are positive, uniform and nondispersive. The phase time is $\tau_t=\partial_\omega\arg t$ at the physical faces.

\begin{lemma}\label{sx:lem:angular}
For a real initial state $(e,v)$ let $B(e,v)$ be the least normalized energy of an infinite decaying continuation with $1\le q\le r^2$. It is homogeneous of degree two, continuous, and is obtained by choosing $q=1$ when $\sin2\theta\ge0$ and $q=r^2$ when $\sin2\theta<0$, where $(e,v)=R(\cos\theta,\sin\theta)$. In particular, with $\ell=r-1$,
\begin{align}
 B(R\cos\theta,R\sin\theta)&=R^2\left(\pi/2-\theta+\pi/(2\ell)\right),
 &&0\le\theta\le\pi/2,\\
 B(A\cos\phi,-rA\sin\phi)&=A^2\left(r\phi+\pi r/(2\ell)\right),
 &&0\le\phi\le\pi/2.
\end{align}
The two quadrants and their negatives cover the real plane.
\end{lemma}
\begin{proof}
The equations yield $\theta'=\sin^2\theta+q\cos^2\theta>0$ and
\[
 \frac{\,\dd\log R^2}{\,\dd\theta}
 =\frac{(q-1)\sin2\theta}{\sin^2\theta+q\cos^2\theta},\qquad
 (qe^2+v^2)\,\dd x=R^2\,\dd\theta.
\]
The derivative on the right is minimized pointwise by the stated endpoints, so the chosen trajectory minimizes the radius at each subsequent angle and the integrated cost. A finite-energy infinite continuation necessarily covers infinitely many angles. From $(0,v)$ a high-index quarter wave followed by a low-index quarter wave reduces $|v|$ by $1/r$ and costs $v^2\pi(1/r+1/r^2)/2$ per first pair. Summing gives $B(0,v)=v^2\pi/(2\ell)$. From $(e,0)$ the reverse ordering costs $e^2\pi(1+1/r)/2$ per pair and gives $B(e,0)=e^2\pi r/(2\ell)$. The partial initial quarter rotations yield the displayed formulas. By concatenating the optimal continuation, every finite path satisfies $\int(qe^2+v^2)\,\dd x\ge B(e_0,v_0)-B(e_D,v_D)$.
\end{proof}

Define
\begin{align}
 A_r(\rho,\phi)&=\frac{2r\phi+\pi r/\ell}{\rho\cos^2\phi+(r^2/\rho)\sin^2\phi},\\
 C_r(\rho,\theta)&=\frac{\pi-2\theta+\pi/\ell}{\rho\cos^2\theta+\rho^{-1}\sin^2\theta},\\
 \cM_1(r,\rho)&=\min\{\min_\phi A_r,\min_\theta C_r\},\qquad
 \cN_1(r,\rho)=\max\{\max_\phi A_r,\max_\theta C_r\},\label{sx:eq:MN}
\end{align}
where both angles range over $[0,\pi/2]$. For $\rho=1$ the second minimum is included in the first.

\begin{theorem}\label{sx:th:optical}
For arbitrary fixed positive exterior indices $\rho_L,\rho_R$,
\[
 \inf_{T\to0}\omega\tau_t
 =\frac{\cM_1(r,\rho_L)+\cM_1(r,\rho_R)}2.
\]
For finite $T$, writing $\cM_j=\cM_1(r,\rho_j)$ and $\cN_j=\cN_1(r,\rho_j)$,
\[
 \tau_t\ge\max\left\{\frac{\sqrt T}{c}\int_0^L n(z)\,\dd z,\
 \frac{(\cM_L+\cM_R)(2-T)-(\cN_L+\cN_R)T}{4\omega}\right\}.
\]
\end{theorem}
\begin{proof}
Apply the last inequality of Lemma~\ref{sx:lem:angular} to the real and imaginary parts of each scattering solution. The boundary elliptic norms give $\Jd_L\ge [\cM_L(2-T)-\cN_RT]/2$, and the reversed problem gives the other bound. The flux-differentiation identity gives $Q_{jj}=\tau_{{\rm d},j}$ for nondispersive normal ports; reciprocal unitarity gives $\tau_t=(Q_{LL}+Q_{RR})/2$ (the identity extends at reflection zeros by continuity; for quarter-wave stacks this mean of the two reflection delays is in \cite{LaudeTournois1999}). For the optical-path term, the two scattering columns form a matrix $F$ with $|\det F|=\sqrt T$ by flux normalization and the traceless propagation generator. Thus $\tr(F^\dagger\operatorname{diag}(q,1)F)\ge2\sqrt{qT}$. This is the optical-path bound of Corollary~\ref{time:cor:normal}, here with unequal ports.

For sharpness choose, at each end $j$, a fixed partial-layer prefix $P_j$ which maps a minimizing real boundary direction in \eqref{sx:eq:MN} to $(A_j,0)$. If the minimizing branch starts in the increasing quadrant, first reach $(0,v)$ and then use a high-index quarter wave. Follow each prefix by $N$ low--high quarter-wave pairs. Their transfer is $D_N=\operatorname{diag}(a_N,a_N^{-1})$, $a_N=(-1/r)^N$. Join the left half to the spatial reverse of the right half with a low-index quarter wave $C=\left(\begin{smallmatrix}0&-1\\1&0\end{smallmatrix}\right)$. With $J_0=\operatorname{diag}(1,-1)$ the full transfer is
\[
 J_0P_R^{-1}J_0\,D_N^{-1}CD_N P_L,\qquad
 D_N^{-1}CD_N=\begin{pmatrix}0&-a_N^{-2}\\a_N^2&0\end{pmatrix}.
\]
Its norm is comparable to $|a_N|^{-2}$; equivalence with the flux transfer norm at the fixed leads gives $T_N\asymp r^{-4N}$. At the left prefix output $(u,w)$ the right exit is $O(a_N^2)$, so $w=O(a_N^4)$, $u=O(1)$. In the left half the decaying state therefore approaches the desired entrance direction and its geometric energy sum converges to the optimal continuation. The growing error has energy $O(a_N^6)$; the spacer and far half have energy $O(a_N^2)$, by the same geometric sums applied backwards from the exit. Reflection and flux normalization fix the limiting entrance norm at two. The reversed argument works for right incidence. This proves joint sharpness without relying on a resonant central defect.
\end{proof}
For $r=29/12$ and equal low-index leads the minimum is at $\phi\simeq1.32533$ and $\cM_1=2.1181147317\ldots$. The quarter-wave stack and its delay are classical \cite{BabicCorzine1992,LaudeTournois1999}; the partial entrance layer and the lower bound over all bounded profiles are the extremal content. The construction also shows that a strictly positive optimal saturation time is compatible with $L\to\infty$ and $T\to0$, as in the Hartman phenomenon \cite{Hartman1962}. It does not bound $L/\tau_t$ by the front speed or give a positive free-flight-subtracted delay.

%======================================================================
\medskip
\noindent\textit{Scope: dispersion, evanescence and absorption.}\label{time:sec:scope}

\noindent\textit{Lossless dispersion.}
Corollary~\ref{time:cor:normal} assumes a nondispersive index. Numerical tests covered $24\,265$ random stacks with lossless Lorentz permittivities $\varepsilon(\omega)=\varepsilon_\infty+f/(\omega_0^2-\omega^2)$, all layers transparent. In these examples the bound $\tau_g\ge(\sqrt T/c)\sum_in_i(\omega)d_i$, with the \emph{phase} index at the operating frequency, held in every case, the smallest ratio being $1-3\times10^{-9}$ at the accuracy of the numerical derivative; with the group index in place of the phase index it failed in $1061$ cases. The same computations tested $29\,996$ stacks containing lossless Drude layers $\varepsilon=1-\omega_p^2/\omega^2$, $17\,003$ of them with at least one layer at $\varepsilon<0$. Counting only the propagating layers in the optical thickness, the bound held in every case tested.

\noindent\textit{Counterexamples.}
\emph{Frustrated total internal reflection.} At a fixed angle an evanescent layer violates the bound. Take an air gap of thickness $d$ between prisms of index $1.5$ with $n_0\sin\theta_0=1.2$ and $kd=1$. In TM polarization $T=0.606$ and $\omega\tau_g=-0.212$. The corresponding TE delay is positive, but random stacks with evanescent layers violate the bound in both polarizations: $65$ of $3123$ in TE and $230$ of $3175$ in TM. Negative delays in frustrated interferometers and distinct optical tunneling times have established precedents \cite{Tournois1997,BalcouDutriaux1997}.

\emph{Absorption.} For a slab in vacuum of an absorbing Lorentz medium ($\varepsilon_\infty=1$, $f=0.05$, $\omega_0=1$, $\gamma=0.02$, $d=3$, $c=1$), at $\omega=0.995$ one finds $T=0.020$ and $\tau_g=-50.4$, whereas $(\sqrt T/c)\Real(n)d=0.66$. This is the anomalous-dispersion regime of \cite{GarrettMcCumber1970,ChuWong1982}.

\noindent\textit{A criterion.}

One might expect positive electric storage alone to imply the phase-index bound, but this is false in the unrestricted local constitutive class. In the setting of Section~\ref{sec:causal-ports}, the vacuum-terminated slab with $c=1$, $\varepsilon(\omega)=7-3\omega$, $\mu=1$, $d=\pi/4$ at $\omega=1$ has $w_\varepsilon=w_\mu=1$, $n=2$ and $T=0.64$, yet $\tau_g=\pi/4<0.4\pi=\sqrt T\,nd$. This is a local phenomenological dispersion law, not a separately passive causal dielectric in a transparency interval. Positive storage gives the storage-weighted bound, not automatically a phase-index bound. Foster's reactance theorem and Brillouin's energy formula are established results \cite{Foster1924,Brillouin1960,LandauLifshitzECM}, but they do not justify identifying the two scales without further assumptions.

\begin{corollary}\label{time:cor:passiveoptics}
Consider a local scalar lossless normal-incidence stack with separately passive electric and magnetic susceptibilities, real time-domain responses and a transparency interval, as in \eqref{eq:passiveweights}. Assume identical nondispersive propagating exterior media with frequency-independent flux coordinates, and calibrate at the faces. Then
\[
 \tau_g\ge\frac{\sqrt T}{c}\int_0^L\sqrt{w_\varepsilon w_\mu}\,\dd x
 \ge\frac{\sqrt T}{c}\int_{\{x:\,\varepsilon\mu>0\}}\sqrt{\varepsilon\mu}\,\dd x.
\]
Here $w_p=\partial_\omega(\omega p)$ for the relative constitutive parameter $p$. This includes the transparent scalar Lorentz and Drude examples when their constitutive functions satisfy these hypotheses; it does not assert a fixed-angle theorem for arbitrary effective permittivities.
\end{corollary}
\begin{proof}
The differentiated flux identity in Section~\ref{sec:causal-ports} gives $Q\succeq\pm K\,c^{-1}\int_0^L\sqrt{w_\varepsilon w_\mu}\dd x$. The flux matrix has eigenvalues $\pm\sqrt T$, and the scalar face-calibrated time is $\tfrac12\tr Q$ by \eqref{eq:time}; taking the two diagonal elements in its eigenbasis gives the first inequality. Equation~\eqref{eq:passiveweights} implies $w_\varepsilon w_\mu\ge\varepsilon\mu$ in propagating layers and positive storage elsewhere, which proves the second.
\end{proof}

The passivity hypotheses are material assumptions. The inequality follows from the matrix-storage result of Section~\ref{sec:causal-ports}, and no priority is claimed for energy bounds in passive media: the established passive-susceptibility analysis of \cite{Welters2014} and the electromagnetic Wigner--Smith formulations for dispersion and for loss or evanescent ports \cite{MaoDispersion2023,MaoEvanescent2023} are directly relevant. Within the specified class, Corollary~\ref{time:cor:passiveoptics} replaces the positive-storage heuristic. Its extension to angle-dependent effective material laws, or to arbitrary multimode spatially dispersive systems, is not established by this argument, and the Lorentz and Drude tests support the restricted statement without proving a general one. Absorption, gain and fixed-angle kinematic evanescence can alter phase delays without changing the causal front bound \cite{Winful2006,WangKuzmichDogariu2000}.

\medskip
\noindent\textit{Vectorial Maxwell material certificates.}

The stack theorem is scalar and one-dimensional. For a patterned three-dimensional medium with the same eigenvalue cap, diffraction and polarization conversion become available, and the opaque infimum of the interior residence is known only through lower certificates and special constructions.

Let the transverse plane be doubly periodic with arbitrary periods and normal Bloch incidence. Use $x=\omega n_*z/c$ and transverse coordinates in the same units. The two uniform leads initially have index $n_*$. The medium is lossless, nonmagnetic and $I\preceq q\preceq r^2 I$ (real symmetric dielectric tensor, including scalar materials). The normalized Maxwell equations are $\nabla\times E=iH$, $\nabla\times H=-iD_e$, $D_e=qE$. Normalize incoming amplitudes to unit power in the convention $\Jd=\omega\tau_{\rm d}=\int\langle E^\dagger q E+|H|^2\rangle\,\dd x$, where angle brackets denote transverse-cell average; a unit normal wave has electric amplitude $1/\sqrt2$. Assume regular scattering at a working frequency away from exterior cutoffs; all propagating orders and polarization conversions are admitted. Evanescent orders may be present. This is a bound on interior stored energy per incident power, not a sum of conditional transit times.

Put $\ell=r-1$ and define two material fields
\[
 Y=(rE-D_e)/\ell,\qquad Z=(rE+D_e)/(r+1).
\]
Functional calculus of the real symmetric $q$ gives
\begin{equation}\label{sx:eq:contrast}
 E^\dagger q E\ge |Y|^2,\qquad E^\dagger q E\ge |Z|^2,\qquad E^\dagger q E\ge |E|^2,
\end{equation}
since the difference of the first or second quadratic form is $E^\dagger(q-I)(r^2I-q)E$ divided by the corresponding squared denominator. These are elementary material inequalities; the new step is a modal storage estimate exploiting them simultaneously.

\begin{theorem}\label{sx:th:3d}
Define $c_0=(r+1)/(2\ell)$ and
\[
 m=\begin{cases}\sqrt{r-\ell^2/4}/\ell,&1<r\le2+\sqrt3,\\
 r/\ell^2,&r\ge2+\sqrt3.\end{cases}
\qquad \gamma=m-1/\ell>0.
\]
For unit incident normal polarization $a$, zero-order reflected vector $b$, its power $R_0=\norm b^2$ and total transmitted power $T$,
\begin{equation}\label{sx:eq:main3d}
 \Jd\ge\frac2\ell+\frac12\norm{a+b}^2+\gamma(1-R_0)-(c_0+m)T.
\end{equation}
For every fixed $r>1$ there exists $\delta(r)>0$ such that $\inf_{T\to0}\Jd\ge2/\ell+\delta(r)$, uniformly in transverse period and longitudinal thickness.
\end{theorem}
The proof, given in Appendix~\ref{app:analytic-methods}, constructs TE and TM modal storage functions in the sense of dissipative-systems theory \cite{Willems1972} and adds them to a zero-mode storage. Bounds obtained from local conservation laws and quadratic constraints are an established family \cite{KuangMiller2020,Molesky2020,Shim2024,MillerMonticone2026}; the residence certificate \eqref{sx:eq:main3d} and its uniform opaque gap are the content here.

\begin{proposition}\label{sx:prop:asym}
For arbitrary fixed positive lead indices $\rho_L,\rho_R$ (normalized by $n_*$), normal incidence satisfies
\[
 \Jd\ge\frac{2r\rho_L}{\ell(r+\rho_L^2)}
 -\frac{r+\rho_R^2}{2\ell\rho_R}T.
\]
If $\rho_L=1$ and $\rho_R\ge1$, the bound \eqref{sx:eq:main3d} and its strict opaque limit persist with a possibly different finite coefficient of $T$.
\end{proposition}
The proof is given with that of Theorem~\ref{sx:th:3d}. A fixed bound on lead resources is essential: a vanishing-thickness interface with $T=4\rho_L\rho_R/(\rho_L+\rho_R)^2$ becomes opaque as the impedance ratio diverges, without internal storage.

\medskip
\noindent\textit{A stronger certificate and the direction of incidence.}

The two contrasts in \eqref{sx:eq:contrast} allow any longitudinal mixture $0\le\lambda(x)\le1$. For the zero mode alone the running cost is bounded below by
\[
 L_\lambda=|v|^2+(1-\lambda)|Y_0|^2+\lambda\left|\frac{2re-\ell Y_0}{r+1}\right|^2.
\]
For each polarization write $z=(e,v)^t$, $z'=Az+BY_0$, with $A=\left(\begin{smallmatrix}0&-1\\r&0\end{smallmatrix}\right)$, $B=(0,-\ell)^t$. Put $a_\lambda=1-\lambda+\lambda\ell^2/(r+1)^2$, $b_\lambda=-2\lambda r\ell/(r+1)^2$, $c_\lambda=4\lambda r^2/(r+1)^2$. Then $L_\lambda=z^\dagger Q_0z+2\Rea(z^\dagger N Y_0)+a_\lambda|Y_0|^2$, $Q_0=\operatorname{diag}(c_\lambda,1)$, $N=(b_\lambda,0)^t$. Let $P$ be solved backwards from $\operatorname{diag}(r,1)/\ell$ at the end of a chosen schedule; thereafter keep that constant. The backward Riccati equation is
\[
 -P'=Q_0+A^tP+PA-(PB+N)a_\lambda^{-1}(B^tP+N^t).
\]
Thus $L_\lambda+(z^\dagger Pz)'\ge0$. It defines a second independent lower certificate for $\Jd$. It is combined by a convex weight with the all-mode certificate, rather than adding estimates that use the same energy twice.

For $r=29/12$, choose the following exactly rational schedule (normalized $x$):
\[
\begin{array}{c|rrrrrr}
\text{length}&2/5&1/10&3/10&1/5&1/5&1/5\\
\lambda&0&1/2&1&3/4&1/2&1/5
\end{array}
\]
It gives $P(0)=\left(\begin{smallmatrix}p&t\\t&s\end{smallmatrix}\right)$ with
\[
 (p,t,s)\simeq(0.891041324119,-0.113074839523,0.801270718429).
\]
For verification, put $\widehat A=A-BN^t/a_\lambda$, $\widehat Q=Q_0-NN^t/a_\lambda$, $\widehat R=BB^t/a_\lambda$ and $\mathscr H_\lambda=\left(\begin{smallmatrix}-\widehat A&\widehat R\\\widehat Q&\widehat A^t\end{smallmatrix}\right)$. Multiply the six $\exp(d_j\mathscr H_{\lambda_j})$ in left-to-right schedule order into $\binom{I}{\operatorname{diag}(r,1)/\ell}=\binom{U_{\rm in}}{V_{\rm in}}$, obtaining $\binom U V$, and set $P(0)=VU^{-1}$. All six matrix arguments have infinity norm less than five. Truncating each exponential after degree 45 gives a rational approximation with tail at most $5^{46}/(46!)(1-5/47)^{-1}$; the sum of the six norms is less than ten. The rational product gives $\det U\simeq40.777574$ and the entries above (the tail and inversion bounds easily enclose them within $10^{-8}$). No optimization over schedules is asserted.

For $T\to0$ the two independent lower expressions are
\[
 B_0=c_0(1+R_0)+\Rea(a^\dagger b)+m(1-R_0),\quad
 B_1=\tfrac{p+s}{2}(1+R_0)+(p-s)\Rea(a^\dagger b)-2t\Ima(a^\dagger b).
\]
The exit storage of the second certificate is $O(T_0)$ because $P(x)$ is uniformly bounded. For $\eta_0\in[0,1]$, define
\[
\begin{aligned}
 A_0&=\eta_0(c_0-m)+(1-\eta_0)(p+s)/2,\\
 B_*&=\eta_0(c_0+m)+(1-\eta_0)(p+s)/2,\\
 C_*^2&=[\eta_0+(1-\eta_0)(p-s)]^2+4(1-\eta_0)^2t^2 .
\end{aligned}
\]
The convex combination gives $\liminf\Jd\ge B_*-C_*^2/(4A_0)$ when $A_0>0$, by $|a^\dagger b|\le\sqrt{R_0}$. With $\eta_0=5/7$ this is $1.4606034078\ldots$, and the conservative floor $1.46060$ follows from the entry enclosures. It applies to arbitrary transverse periods and also to the asymptotic class in Proposition~\ref{sx:prop:asym} with $\rho_L=1\le\rho_R$. If no nonzero propagating diffraction order exists then $R_0\to1$ and the same combination with $\eta_0=3/11$ gives the stronger bound $1.51262039\ldots$ ($>1.51261$ conservatively).

\begin{proposition}\label{sx:prop:grazing}
In the equal low-index lead case, the opaque infimum for a single TE incident plane wave at angle $\alpha$ obeys $\inf_{T\to0}\Jd\asymp\cos\alpha$ as $\alpha\to\pi/2$, with constants depending only on $r$. This is an order estimate uniform in the transverse geometry, not an assertion of an exact leading coefficient.
\end{proposition}
The lower estimate uses the same Fourier certificates in a Bloch sector, and the upper estimate a TE quarter-wave stack; see Appendix~\ref{app:analytic-methods}. Thus there is no angle-independent positive interior time floor over all incident directions.

\medskip
\noindent\textit{Observable delays and transparent dispersive tensors.}

For fixed physical faces, uniform nondispersive leads, and normal incident modes, the differentiated Maxwell flux identity yields
\begin{equation}\label{sx:eq:WScorr}
 a^\dagger Q a=\tau_{\rm d,int}+\tau_{\rm d,ev},\qquad
 Q=-iS^\dagger\partial_\omega S,
\end{equation}
where $\tau_{\rm d,ev}$ is the nonnegative energy of the outgoing exterior evanescent tails divided by incident power. This is a specialization of established electromagnetic Smith identities \cite{PatelMichielssen2021,MaoEvanescent2023,MaoDispersion2023}; it is included only to transfer the bounds to measured times. To see the sign, the divergence of $E^*\times\partial_\omega H+\partial_\omega E\times H^*$ is $i(E^\dagger\varepsilon E+H^\dagger\mu H)$ in physical units. At a normal nondispersive incident port the characteristic admittance is constant; interference terms in the flux derivative cancel. Every other propagating Fourier order is outgoing only, giving its power-weighted phase derivative even when its real normalization varies with frequency. Orthogonality eliminates cross orders. Integrating the same identity in an exterior half-space for the decaying evanescent field gives minus its positive stored energy at the inner-region outward face. The transverse Bloch vector is fixed, the frequency is away from thresholds and differentiability is assumed. The sum of the two boundary contributions gives \eqref{sx:eq:WScorr}. Oblique incoming waves or dispersive leads introduce additional incident--reflected admittance terms; those are not ignored here.

Consequently Theorem~\ref{sx:th:3d} and the mixed certificate above apply to the absolute weighted phase delay of a normal incident state. For reciprocal systems a differentiable transmission singular channel has a two-sided phase relation \cite{Davy2021,Beenakker1997}. In a reciprocal polar frame,
\[
 S=\operatorname{diag}(U_L,U_R)
 \begin{pmatrix}-\sqrt{I-\mathsf T}&\sqrt{\mathsf T}\\
 \sqrt{\mathsf T}&\sqrt{I-\mathsf T}\end{pmatrix}
 \operatorname{diag}(U_L^t,U_R^t).
\]
For a simple nonzero transmission singular value, let $a_L=U_L^*e_j$, $a_R=U_R^*e_j$ and $b_R=U_Re_j$. The phase derivative with the singular vectors held fixed at the working frequency is $\tau_{t,j}=\Ima(b_R^\dagger t' a_L)/\sqrt{T_j}$ (prime denotes frequency derivative here). Differentiation of the polar factors gives
\[
 \tau_{t,j}=\tfrac12(a_L^\dagger Q a_L+a_R^\dagger Q a_R),
\]
with the inputs embedded on their respective sides. The identity holds also in a differentiable reciprocal singular frame at degeneracy; without such a choice use a trace on the degenerate subspace. Whenever both incident vectors are purely normal, the opaque bounds therefore apply to $\tau_{t,j}$. In particular for equal low-index leads without nonzero propagating diffraction orders, $r=29/12$ gives $\liminf_{T_j\to0}\omega\tau_{t,j}>1.51261$. This does not extend to arbitrary selected matrix elements: a sum $a e^{i\omega t_1}-b e^{i\omega t_2}$ with $a>b>0$ has derivative $(at_1-bt_2)/(a-b)$ at aligned phases even with $t_1,t_2>0$. Positivity of an inclusive delay does not decide a postselected phase time.

The scalar passive criterion is Corollary~\ref{time:cor:passiveoptics}. The vectorial material certificates need only a positive stored-energy dominance at the operating frequency and the same stationary equations. For a local reciprocal transparent dielectric with positive tensor oscillator measure,
\[
 \varepsilon(\omega)=\varepsilon_\infty+\int_0^\infty\frac{\,\dd\Sigma(\nu)}{\nu^2-\omega^2},\quad
 \,\dd\Sigma\succeq0,\qquad
 \partial_\omega(\omega\varepsilon)\succeq\varepsilon.
\]
The spectral representation and Brillouin energy follow from passive linear-response theory \cite{Welters2014}. At a transparent point satisfying the same eigenvalue cap the true electric storage dominates the nondispersive quadratic form used in \eqref{sx:eq:contrast}; the magnetic parameter here is constant. Therefore the new vectorial interior bounds and, with nondispersive leads, their observable-delay consequences survive in this class. The bound is at the specified frequency, not a bandwidth theorem or a claim of sharp attainment for prescribed dispersive materials. Magnetic dispersion, bianisotropy, spatial nonlocality, absorption and general dispersive leads are not covered by this transfer.

\medskip
\noindent\textit{Layered tensors: a rotating improvement over scalar layering.}

Keep the lossless nonmagnetic normal-incidence convention. From here on $R=r^2$, $m_R=(R+1)/2$, $d_R=(R-1)/2$, $D_e=qE$ and $F=(D_e-m_RE)/d_R$. Write $\cM_{\rm 3D}(r)$ for the opaque infimum of $\Jd$ over all periodic media of the class above and $M_{\rm vec}(r)$ for the same infimum restricted to transversely uniform real symmetric tensor media, including all normal polarizations; both are defined precisely before Conjecture~\ref{sx:conj:maxwell}. The scalar layered value is $\cM_1(r,1)$ of Theorem~\ref{sx:th:optical}, and it is not $M_{\rm vec}$ in general.

For a transversely constant field, elimination of the normal electric component gives $e'=-v$, $v'=Qe$, where $I\preceq Q\preceq RI$. Indeed $Q=q_{tt}-q_{tz}q_{zz}^{-1}q_{zt}$ is the Schur complement, and $Q^{-1}$ is the tangential compression of $q^{-1}$. Every allowed $Q$ is realized by $q=\operatorname{diag}(Q,1)$. Choose $1<s<R$ and set
\[
 a^2=\frac{(s-1)(R-s)}{2(R+1)},\qquad b^2=s-a^2.
\]
Here $a,b>0$. With $U(\theta)$ the planar rotation, take
\[
 Q(z)=U(bz)
 \begin{pmatrix}b^2-a^2&2ab\\2ab&R+1-b^2+a^2\end{pmatrix}
 U(bz)^t .
\]
The middle matrix has trace $R+1$ and determinant $R$ by the choice of $a$. Thus it has eigenvalues $1,R$. The real standing field $e(z)=A e^{-az}U(bz)(1,0)^t$, $v=-e'$, solves the equations, and its entrance norm squared is $A^2(1+s)$. Set $A^2=2/(1+s)$ for unit incident power in the completely reflecting limit. The half-line residence equals
\[
 \int_0^\infty(e^tQe+|v|^2)\,\dd z
 =\frac{2b^2}{a(1+s)}.
\]

\begin{proposition}\label{sx:prop:rotating}
The preceding half-line state is approximable by finite matched structures with positive transmission tending to zero. Consequently
\[
 \cM_{\rm 3D}(r)\le M_{\rm vec}(r)
 \le \inf_{1<s<R}\frac{2(s-a^2)}{a(1+s)}.
\]
At $r=29/12$, taking $s=3$ gives $M_{\rm vec}\le2.005620$, strictly less than the scalar optimum $2.118114732\ldots$; the numerical minimum over $s$ of this one-parameter family is $1.997131$, near $s=2.7876$.
\end{proposition}
\begin{proof}
In the co-rotating coordinate the second-order equation has constant coefficients and characteristic polynomial $(\lambda^2-a^2)(\lambda^2+\mu^2)$ with $\mu^2=a^2+R+1+2b^2$. The full transfer is therefore a uniformly bounded orthogonal rotation times a fixed diagonalizable constant-generator exponential. It has a real one-dimensional stable subspace, a growing direction and a bounded two-dimensional center. In the $(e,v)$ coordinates the transfer $M_L$ is real symplectic with signature rotation $J_2=\left(\begin{smallmatrix}0&-I\\I&0\end{smallmatrix}\right)$. Let $x_L$ be a real unit right singular vector of its smallest singular value $\sigma_L\asymp e^{-aL}$, and write $M_Lx_L=\sigma_L y_L$. In the fixed spectral splitting the center coefficient of $x_L$ is $O(e^{-aL})$ and its growing coefficient $O(e^{-2aL})$, since the terminal norm is $O(e^{-aL})$. After a sign choice $x_L$ tends to the normalized stable entrance vector. Symplecticity gives $M_LJ_2x_L=\sigma_L^{-1}J_2y_L$. Thus $x_L-i\sigma_L^2J_2x_L$ has purely outgoing right state $\sigma_L(y_L-iJ_2y_L)$. Normalize by $\sqrt2/(1+\sigma_L^2)$ to unit left incidence; transmission is $4\sigma_L^2/(1+\sigma_L^2)^2$. The center error has integrated squared norm $O(Le^{-2aL})$, and the growing correction has squared integral $O(e^{-2aL})$. The stable contribution converges to the stated half-line value. All electric and magnetic storage weights are bounded. The construction is regular in a sufficiently small-period transverse cell: choose all nonzero reciprocal vectors with length greater than $r$; the homogeneous magnetic-field energy identity and $q^{-1}\succeq R^{-1}I$ exclude guided eigenfields in these orders, while the all-open zero-order matching is unique by flux conservation. The numerical evaluation for $s=3$ follows from $a^2=(R-3)/(R+1)$.
\end{proof}
Rotating anisotropy is a familiar optical mechanism \cite{deVries1951}; the residence comparison shows that the scalar layered optimum is not the correct target for tensor media; it is not a claim of discovery of rotating dielectric structures.

For reference, the vectorial finite-dimensional relaxation can be expressed in a Gram form for real $(e,v)$. Write $w=Qe$. Keeping the Gram matrix of $(e,v,w)$ positive semidefinite and the inequality $|w-m_Re|^2\le d_R^2|e|^2$ yields a convex instantaneous condition; $a_0=|e|^2$, $b_0=e\cdot v$, $c_0=|v|^2$ obey $a_0'=-2b_0$, $b_0'=e\cdot w-c_0$, $c_0'=2v\cdot w$. At an instant one can project $w$ to $\operatorname{span}(e,v)$ without changing these equations or the running cost $e\cdot w+c_0$, while decreasing the lens residual. A global reconstruction through singular Gram matrices and regular finite scattering must still be justified before using a general numerical Gram relaxation as an exact attainability result.

\medskip
\noindent\textit{Common-material reconstruction and endpoint spectra.}

\begin{lemma}\label{sx:lem:commonexact}
For complex $E,D_e\in\mathbb C^3$, let $X=(\Rea E,\Ima E)$ and $Y=(\Rea F,\Ima F)$. The existence of one real symmetric material $I\preceq q\preceq RI$ with $D_e=qE$ is equivalent to
\[
 X^tY=Y^tX,\qquad X^tX-Y^tY\succeq0.
\]
Equivalently, writing $\beta_0=d_R^2(|E|^2-|F|^2)$ and $\gamma=d_R^2(E^tE-F^tF)$, one has $\beta_0\ge|\gamma|$ and $\Ima(E^*D_e)=0$.
\end{lemma}
\begin{proof}
The first pair follows from writing $q=m_RI+d_RC$ with $C$ symmetric and $\|C\|\le1$. Conversely $Xa\mapsto Ya$ is well defined by the Gram inequality and is a symmetric contraction on its domain by the symmetry condition. The norm-preserving self-adjoint extension theorem of Krein gives a real symmetric contraction on all of $\mathbb R^3$ \cite{Krein1947,Parrott1978,DavisKahanWeinberger1982}; see \cite{TarcsaySebestyen2024} for a recent treatment. The trace and eigenvalue difference of the two-by-two Gram residual are respectively $\beta_0/d_R^2$ and $|\gamma|/d_R^2$. The skew condition is precisely the imaginary scalar product relation. This is a finite-dimensional application of the established extension theorem.
\end{proof}
In particular the scalar lens is sufficient for real single fields, but not for complex fields. For example $E=e_1+i e_2$, $F=\sqrt2 e_1$ has zero trace residual and fails the Gram inequality.

Define the endpoint spectral family
\[
 \mathcal Q_r=\{I,RI\}\cup\{I+(R-1)n n^t:n\in S^2\}
 \cup\{RI-(R-1)n n^t:n\in S^2\}.
\]
If $\beta_0=0$ in Lemma~\ref{sx:lem:commonexact}, the residual Gram matrix vanishes, and $\operatorname{ran}(X+Y)$ is orthogonal to $\operatorname{ran}(X-Y)$. Assigning eigenvalues $+1,-1$ to those subspaces and completing by either sign gives a symmetric involution $C$ with $CX=Y$. Thus the same field and electric storage are obtained with a tensor in $\mathcal Q_r$. More generally spectral rounding $q^\sharp=m_RI+d_R\operatorname{sgn}C$ (choose either sign at zero) satisfies
\[
 |(q^\sharp-q)E|^2\le \beta_0
\]
by $(1-|t|)^2\le1-t^2$ for $|t|\le1$. This controls a constitutive residual, not the perturbed scattering field in the absence of an inverse bound.

\begin{proposition}\label{sx:th:endpoints}
In the regular, nonthreshold scattering class introduced above, with no lower bound on material feature size, restricting material values to $\mathcal Q_r$ leaves the opaque infimum unchanged. More precisely, for each fixed regular coefficient $q$, period cell, slab thickness and incidence, there are endpoint-material structures with the same cell and thickness whose transmission and interior residence converge to those of $q$.
\end{proposition}
The proof, given in Appendix~\ref{app:analytic-methods}, combines the classical laminate formulas and $H$-convergence with the div--curl lemma \cite{Milton2002,Tartar1990,WellanderKristensson2003}; it uses established homogenization and compactness tools, not a new homogenization theory. It is an equality of infima, not pointwise material replacement of every field, nor attainment by one finite-feature geometry. No uniform nonresonance across all targets is required. The same selection works simultaneously at any finite list of regular nonthreshold frequencies for nondispersive coefficients, so continuous objectives built from finitely many unconstrained transmission and residence records have identical infima in the two classes. Exact additional equality constraints require a separate repair argument.

\medskip
\noindent\textit{A thickness bound.}

For general three-dimensional material profiles,
\begin{equation}\label{sx:eq:thickness3d}
 L\Jd\ge\left(\sqrt{2/(R+1)}-\sqrt T\right)_+^2 .
\end{equation}
Indeed for the tangential zero mode $X=(e,R^{-1/2}v)$, $\int |X'|^2\le\Jd$ by $|D_e|^2\le R E^*qE$. For unit incident polarization $p$ and reflected vector $b$, $\|X(0)\|^2=(|p+b|^2+R^{-1}|p-b|^2)/2\ge2/(R+1)$ by completing a square. The exit norm is at most $\sqrt T$. Cauchy--Schwarz proves the claim. In particular at $r=29/12$ and $\limsup\Jd\le1.8240802$, the limit inferior of the normalized thickness is at least $0.1602921$.
Grazing-flux estimates, the exact evanescent boundary terms, a sufficient criterion for dimensional reduction and Fourier compatibility restrictions beyond the quadratic relaxation are collected in Appendix~\ref{app:analytic-methods}.

\medskip
\noindent\textit{Certified modal bounds and the quadratic obstruction.}

Sharper numbers are obtained by computer-assisted dual certificates. Their rational coefficient data and two independent exact-arithmetic verification programs belong to the computational archive described in Appendix~\ref{app:numerical}. The lower bounds in the following table are certified computations in that sense and are not re-derived in the text, and the upper value is the residence of an explicit transversely uniform tensor design; Theorem~\ref{sx:th:3d}, the mixed certificate and Proposition~\ref{sx:prop:rotating} are self-contained analytical bounds.
\[
\begin{array}{lcc}
\toprule
\text{class at }r=29/12 & \text{certified lower} & \text{upper}\\
\midrule
\text{arbitrary periodic 3D} &1.7709721&1.8240802\\
\text{all nonzero reciprocal lengths }\ge1.08&1.8234946&1.8240802\\
\text{all nonzero reciprocal lengths }\ge1.10&1.8237805&1.8240802\\
\text{transversely uniform tensors}&1.8239374&1.8240802\\
\bottomrule
\end{array}
\]
The lower number for the full class improves the value $1.7679976$ obtained with a single longitudinal multiplier. The split real-quadrature certificate uses separate longitudinal multipliers and exact pairing of outgoing propagating $\pm\mathbf g$ states. Its depth mesh is $H=10$, $250$ cells and $202$ blocks, with rational Bernstein positivity checked by two programs. A certificate in this family consists of quadratic storage functions on the exact modal curl dynamics, pointwise nonnegative multipliers for the Gram residual, and boundary inequalities assigning a lower credit to the incident trace and controlling each outgoing trace. Finite opaque limits require uniform control of the transmitted trace credit, including arbitrarily small longitudinal wave numbers; a certificate at an exact zero alone does not establish this limit. The rational parameterizations $g=(1+t^2)/(2t)$, $\kappa=(1-t^2)/(2t)$ and $g=2s/(1+s^2)$, $k=(1-s^2)/(1+s^2)$ permit interval Bernstein tests without irrational evaluation. The subwavelength condition $g_{\min}\ge1.08$ corresponds to square periods at most $\lambda/1.08$. The remaining relative gap is about $2.91\%$ in the full class and about $0.032\%$ in the $1.08$-restricted class. Numerical second-variation tests and finite-amplitude optimizations are evidence only, not a global local-minimality proof for all perturbations.

A structural limitation is rigorous independently of the numerical data. Consider quadratic storage certificates on the linear field dynamics with field-independent transverse multipliers for the local Gram inequalities and the symmetry equality of Lemma~\ref{sx:lem:commonexact}, and arbitrary cross-order quadratic storage. Suppose all dissipation and boundary inequalities are invariant under transverse translations and convex in the certificate. Translating a certificate leaves its validity and lower target unchanged; averaging it over the transverse torus preserves these properties. In real sine--cosine coordinates the resulting quadratic forms have blocks on each $\{\mathbf g,-\mathbf g\}$ pair and no couplings between distinct such pairs; the multipliers become transverse constants. Equivalently in complex Fourier coordinates one retains conjugate-pair terms as required by the real quadratures. Therefore the certificate cannot exceed the value of the corresponding translation-invariant modal relaxation. This argument applies to the specified quadratic class, not arbitrary nonlinear or field-dependent certificates. It explains why simply adding transverse resolution or linear pointwise multipliers is insufficient if the averaged relaxation has a gap. Local electromagnetic conservation and lifted quadratic global bounds are established methods \cite{KuangMiller2020,Molesky2020}.

Sampled semidefinite relaxations place the modal relaxation value near $1.7755$ in the full class and near $1.790$ without propagating diffraction, and locate most positive borrowed material budget in TE orders with $1.0001\le g\le1.03$, particularly $1.01$--$1.02$, and depth less than approximately $0.28$ in normalized units. These are sampled numerical diagnostics (one smaller contribution is also reported at $g=1.1$), not certified localization of all optimizers. The statement of a quantitative ceiling for the continuum relaxation requires an independently feasible continuum relaxed construction; extrapolated sampled SDP values alone do not provide that. It remains plausible that the main gap is caused by relaxing the single-field correlations.

\medskip
\noindent\textit{The full problem and a conjecture.}

Fix $r>1$. Let $L_1,L_2,D>0$, $\Sigma=(\mathbb R/L_1\mathbb Z)\times(\mathbb R/L_2\mathbb Z)$ and $\Omega=\Sigma\times(0,D)$. Let $A$ be real symmetric essentially bounded on the cylinder, $I\preceq A\preceq r^2I$ a.e., $A=I$ outside $\Omega$. Consider regular local $H(\operatorname{curl})$ solutions of
\[
 \nabla\times\nabla\times u=Au.
\]
For reciprocal vectors $g$ define $\gamma_g=\sqrt{1-|g|^2}$ with nonnegative real and imaginary parts, excluding cutoffs $|g|=1$. The conditions at the two ends are
\[
 \begin{aligned}
 u(x,z)&=p e^{iz}/\sqrt2+\sum_g a_g e^{ig\cdot x-i\gamma_g z}, &z<0,\\
 u(x,z)&=\sum_g b_g e^{ig\cdot x+i\gamma_g(z-D)}, &z>D,
 \end{aligned}
\]
with $p_3=0$, $|p|=1$, and mode transversality as enforced by the vacuum equation. Let
\[
 \mathcal T=2\sum_{|g|<1}\gamma_g|b_g|^2,\qquad
 \mathcal E=|\Sigma|^{-1}\int_\Omega(u^*Au+|\operatorname{curl}u|^2).
\]
The full infimum $\cM_{\rm 3D}(r)$ is $\lim_{\eta\downarrow0}\inf_{0<\mathcal T\le\eta}\mathcal E$ over all these objects. Define $M_{\rm vec}(r)$ by exactly the same problem with $A$ depending only on $z$ (equivalently the two-dimensional tangential tensor control above).
\begin{conjecture}\label{sx:conj:maxwell}
For every $r>1$, $\cM_{\rm 3D}(r)=M_{\rm vec}(r)$.
\end{conjecture}
One may equivalently restrict both infima to the endpoint family by Proposition~\ref{sx:th:endpoints}. For the layered infimum, first represent the tangential Schur complement as $q=\operatorname{diag}(Q,1)$, then apply the same diagonal laminate construction along the longitudinal axis, using the two tangential principal axes and $p_3=0$. This preserves transverse uniformity and recovers $Q$ by arithmetic means. It is also meaningful to ask the inclusive-zero or more general transverse lattice version, but one must check any additional boundary and compactness issues. The scalar layered value $\cM_1(r,1)$ is excluded as a candidate for the tensor class by Proposition~\ref{sx:prop:rotating}; the conjectured vector value is not a closed analytic formula.

The hard step is transverse projection compensation. An arbitrary average pair need not satisfy the mean-material lens. With $\kappa_g=\sqrt{|g|^2-1}$ and $A_g^{\rm TE},A_g^{\rm TM}$ the sums of squared modal amplitudes on the two faces (Appendix~\ref{app:analytic-methods}), the exact modal identity is
\[
 \Jd=\Jd_0+2\int\sum_{g\ne0}|H_g|^2+\sum_{|g|>1}\kappa_g(A_g^{\rm TE}-A_g^{\rm TM}).
\]
A proof must control the possible gain of an incompatible zero mode by the full nonzero-mode cost and enforce one common local material. The endpoint reduction, grazing estimates, Fourier extreme-frequency obstruction and tail inequality of Appendix~\ref{app:analytic-methods} are steps toward that aim. They do not prove the necessary global compensation estimate. In particular the infinite spectrum, propagating conversion, nonzero TM components and microscopic oscillation of electric/displacement fields cannot be omitted from it. A useful next test is a rank-sensitive fourth-order or direct nonlinear certificate concentrated in the surface lending region identified above, retaining the $2g$ convolution constraints while controlling the entire complementary spectrum. The remaining alternative is an independently converged admissible finite-amplitude three-dimensional counterexample below the best layered tensor value.

%======================================================================
\medskip
\noindent\textit{Further consequences.}\label{time:sec:further}

\noindent\textit{A minimum length from the transmission spectrum.}
For smooth compactly supported couplings the function $a=e^{i(EL-\int V)}/t$ is analytic and zero-free in the upper half-plane and tends to one, so $\arg a$ is the Hilbert transform of $\ln|a|=-\frac12\ln T$ \cite{FaddeevTakhtajan1987}. Minimum-phase reconstruction in this class is a standard tool in fiber-grating optics; in particular, Poladian derives the transmission group delay from the amplitude response \cite{Poladian1997}. Since $\tau_g=L-\partial_E\arg a$, Theorem~\ref{pc:t:th:light} gives the following.

\begin{proposition}\label{time:prop:length}
In the scalar, equal-speed, massless-lead, local minimum-phase class just specified, a structure with transmission spectrum $T(E)$ has length
\[
 L\ \ge\ \sup_{E:T(E)<1}\frac{\partial_E\arg a(E)}{1-\sqrt{T(E)}},
\]
where $\arg a$ is computed from $T$ alone by the Hilbert transform.
\end{proposition}
\begin{proof}
In the calibrated massless-lead model the scalar phase time obeys $\tau_g\ge L\sqrt T$. Substituting $\tau_g=L-\partial_E\arg a$ gives $L(1-\sqrt T)\ge\partial_E\arg a$, and taking the supremum proves the claim. In the stated minimum-phase class, the phase of the zero-free normalized analytic factor is fixed by the Hilbert transform of its boundary log-modulus.
\end{proof}

For four smooth apodized gratings in earlier numerical tests (Appendix~\ref{app:numerical}), the bound gave $0.31$--$0.58$ of the true length, and the Hilbert reconstruction agreed with the direct phase to within the truncation error. For a uniform grating at band center it gives $L(1-\tanh(\kappa L)/\kappa L)/(1-\sech\kappa L)$, which is $0.74L$ at $\kappa L=3$ and tends to $L$ as $\kappa L$ grows. Support information in full scattering data is related to exponential type and underlies layer-peeling synthesis \cite{PaleyWiener1934,SkaarWangErdogan2001}; the proposition does not assert that intensity transmission alone determines the exact minimum support length. Proposition~\ref{time:prop:length} is an explicit lower bound that needs neither the phase nor the index contrast, whereas Miller's delay--bandwidth limits \cite{MillerSlowLight2007} use material contrast and device length to bound a different delay resource. Its practical value is modest.

\noindent\textit{No delay--Goos--H\"anchen relation in graphene.}
In graphene, where normal incidence gives Klein tunneling \cite{KatsnelsonNovoselovGeim2006,Beenakker2008}, the transverse wavenumber $k_y$ acts as a mass. One might therefore expect the mass clock to be the Goos--H\"anchen shift $\Delta y=-\partial_{k_y}\arg t$ \cite{BeenakkerGH2009}, with $(v\tau_g)^2-\Delta y^2\ge TL^2$. For a free strip this holds with equality, as an expression of the ray geometry. For barriers, however, numerical tests find failures in $2016$ of $8000$ random cases, because the leads are massive when $k_y\neq0$ and the global derivatives contain lead terms. With the clocks applied only inside the barrier, the corresponding locally calibrated inequality held in all $8000$ tested cases. The mass clock is therefore not the Goos--H\"anchen shift. Group delays and the Hartman effect in graphene barriers have been computed, for example in \cite{TepperBarnas2018}, without bounds of the present kind.

%======================================================================
\medskip
\noindent\textit{Experimental tests.}\label{time:sec:experiments}

An antiresonant silicon or GaAs etalon can be tested by spectral interferometry against $\tau_g=\sqrt T\,nd/c$, with the material dispersion measured independently. For gratings, the uniform band-center construction can be compared with apodized and chirped gratings of the same independently calibrated peak coupling \cite{Longhi2001,Longhi2002}; tunable amplitude and grating phase give access to the two mass-clock derivatives. A calibrated complex transmission measurement in coupled identical waveguides, multicore fiber gratings or microwave guides with degenerate propagating channels \cite{Davy2015,RotterGigan2017,Ambichl2017} tests $\partial_E\arg\det t\ge L\sum_j\sqrt{T_j}$ in natural units, while individual eigenchannels need not obey a per-channel lower bound. Trapped-ion Dirac simulators \cite{Gerritsma2010,Gerritsma2011} and photonic superlattices \cite{Longhi2010,Dreisow2012} offer tunable mass couplings for testing the locally perturbed Lorentzian clock relation of Theorem~\ref{pc:t:th:light}. A double-prism frustrated-total-reflection geometry and a lossy resonant sample serve as controls for the assumptions. These are proposed tests, not experiments performed here.

Optical gratings provide a physical setting for testing the resource-dependent bounds. The double-grating transit formula is known from Longhi et al.\ \cite{Longhi2002}: at antiresonance, the delay of two equal barriers of length $l$ separated by a gap $d$ is $(\sqrt{1-T}/\kappa+d\sqrt T)/v$, with $T=\sech^2(2\kappa l)$. Global optimality over arbitrary admissible profiles is the separate resource statement. Their reported $l\simeq8.5$ mm, $T\simeq0.008$ and refractive index $1.452$ give $\kappa_{\rm eff}\simeq182.7\,{\rm m}^{-1}$, and the gap slope is $\sqrt T/v\simeq0.433\,$ps/mm. This calculation does not independently reconcile the nominal grating amplitude with the amplitude inferred from transmission, so the published data support compatibility with a time bound but do not validate an independently calibrated global cap. For the vacuum-terminated etalon of Proposition~\ref{time:prop:slab}, the free spectral range $\Delta f=c/(2nL)$ gives $2\Delta f\,\tau=\sqrt{T_{\min}}$ in the nondispersive model. This standard Fabry--P\'erot relation is a convenient calibration check, not a new optical law; a dispersive measurement requires the local group index and the proper air-reference correction.

A more discriminating experiment would use a central $\pi$-phase-shifted Bragg grating, with $M$ changing sign at the midpoint. Coupled-mode theory and existing phase-shifted grating experiments are described in \cite{KogelnikShank1972,AgrawalRadic1994,Erdogan1997,Skolianos2016,Vanko2024}. The low-loss apodized grating measurements of \cite{Skolianos2014} and the phase-shifted grating measurements of \cite{Vanko2024} establish slow-light delay in specific devices, but they do not measure both extrema of the two-sided coherent residence operator with an independently fixed coupling cap. At its transparency energy the ideal model realizes the two proper-delay extrema of Proposition~\ref{th:proper}, not merely a large one-sided group delay. In this calculation $v=c/n_g$ is the common envelope velocity inferred from the group index of the unmodulated guide, not a universal electromagnetic front velocity; the physical delay eigenvalues are the natural-unit values divided by $v$, whereas the causal theorem of Section~\ref{sec:causal-ports} uses the vacuum $c$. With $L=10$ mm, $\kappa_*=200\,{\rm m}^{-1}$ and $n_g=1.45$, the predicted free flight is $48.37$ ps and the two coherent eigenvalues are $20.91$ ps and $154.51$ ps, with ratio $e^2$; the one-sided mean is $87.71$ ps. A two-sided calibrated complex scattering measurement tests $\ln(\tau_+/\tau_-)=\kappa_*L$ against an independently measured grating coupling. In practice one may recover the full complex $\mathsf S(\omega)$ on both sides of the transparency point by a phase-stable two-port coherent measurement, form its Hermitian Wigner--Smith matrix in face calibration, and prepare its two coherent eigenvectors as a cross-check. The predicted mean and relative splitting are independent tests,
\[
 \frac{\tau_++\tau_-}{2}=\frac{\sinh(\kappa_*L)}{v\kappa_*},\qquad
 \frac{\tau_+-\tau_-}{\tau_++\tau_-}=\tanh(\kappa_*L/2).
\]
The group index of the unmodulated guide, the device length, the peak coupling, the loss and the phase reference should be calibrated separately rather than fitted to the two measured eigenvalues. Imperfect transmission, residual absorption and bandwidth-dependent envelope parameters are experimental deviations from the ideal saturating model. Wigner--Smith principal modes and their measurement are established \cite{FanKahn2005,CarpenterEggletonSchroder2015}. These predictions assume the ideal linear coupled-mode regime and are not measured data; in particular, very large detuning or very fine layers may violate the envelope approximation. For integrated waveguide gratings with large index contrast, designing and calibrating the local coupled-mode parameters can require electromagnetic unit-cell computations, and the coupled-mode and finite-element design flow of \cite{Bruckerhoff2025} is a relevant precedent. The ideal fiber example below does not establish chip-scale fabrication feasibility.

A joint-resource design makes the difference between single-frequency optimality and broadband operation explicit. As a numerical design using experimentally plausible grating parameters rather than measured data, take $L=59$ mm, $v=c/1.452$, $T(E_0)=0.008$, $\kappa_*=219.9\,\mathrm{m}^{-1}$, and $\mathcal C_*=599.5\,\mathrm{m}^{-1}$. The scalar optimizer of Proposition~\ref{pr:scalar} has speed, as a function of its paired exponent $q$, of the form $\min(2\kappa_*,A\sqrt{\cosh q-1+k})$, with $A,k>0$ determined by the length and squared-budget integrals. Solving these two scalar equations gives the continuum delay $41.451037$ ps. Sampling $q$ at 129 uniform nodes and interpolating piecewise linearly, so that the mass in layer $j$ is $(q_{j+1}-q_j)/(2h)$, gives $\mathcal C=599.053059\,\mathrm{m}^{-1}$ and $\tau_g=41.453670$ ps. The peak bound is preserved by construction (numerical peak $219.9\,\mathrm{m}^{-1}$), and the center transmission equals the target exactly in the model. The scalar grid error bound gives about $0.113$ ps at 128 cells, while the actual reconstructed center delay is much closer to the continuum value. The local spectrum, computed by differentiating each $2\times2$ transfer exponential analytically, is given in Table~\ref{tab:grating}. Single-frequency optimality does not guarantee a broad low-delay passband: the large nearby resonance is precisely why joint frequency compatibility, rather than independent optimization at the central frequency, is required.
\begin{table}[htbp]
\centering
\caption{Recomputed 128-layer double-resource grating spectrum. Frequency detuning is in ordinary GHz, not angular frequency. These are ideal coupled-mode simulations.}\label{tab:grating}
\begin{tabular}{rrr}\toprule
Detuning (GHz)& Power transmission (\%)& Group delay (ps)\\\midrule
0&0.8000&41.454\\
0.1&0.8174&41.909\\
0.25&0.9173&44.526\\
0.5&1.4409&58.166\\
1&39.4896&1029.471\\
2&0.9799&44.507\\
3&10.5108&260.491\\\bottomrule
\end{tabular}
\end{table}

The chapter thus connects the first trace invariant with the time at a specified energy, but the result is conditional on the independently calibrated local, energy-independent, all-open model. Equal-speed optimization, unequal-speed relaxation and the separate two-sided coherent time problem must not be conflated. The numerical tables report floating-point model calculations; they are neither measurements nor interval-arithmetic certificates. The group index and the mass cap of a grating are model parameters, not bounds on the fundamental electromagnetic front velocity. These constraints leave a converse question: if the measured time and transmission are nearly those of a free carrier on a finite band, what resource can be inferred? At exact transparency the dispersion identity already shows that remote spectral losses can contribute little to the local delay. Chapter~\ref{ch:calibrated-realizability} asks for the simultaneous realization of the full scattering and time matrices under a coupling cap, and Chapter~\ref{ch:finite-inference} develops finite-resolution inference and the joint inverse problem, in which resource may remain present even as a specified record approaches the free one.
%% ===== end chapter04.tex =====
%% ===== chapter05.tex =====
\chapter{Physical Realizability of Calibrated Scattering Records}
\label{ch:calibrated-realizability}
\chaptermark{Calibrated Scattering Records}
\section{Calibrated Records and Exact Matrix-Path Realization}
\sectionmark{Exact Matrix-Path Realization}
The preceding chapters showed how calibrated scattering records constrain transport resources and determined the least residence time at prescribed transmission eigenvalues. We now hold the entire scattering matrix and its first energy derivative fixed at one real energy, and ask whether a single bounded local Hamiltonian of prescribed length can produce both records. The answer is a constrained path of positive matrices, from which the local dynamics can be reconstructed. The same formulation distinguishes the minimum resource required by a record from the resource of a particular unknown device.

Lossless network synthesis and canonical-system inverse problems already reconstruct prescribed responses \cite{Darlington1939,YoulaCastriotaCarlin1959,Potapov1955,ArovDym2004}. In particular, matrix Schur boundary interpolation treats prescribed values and angular derivatives \cite{BolotnikovDym2006}. These interpolation results do not by themselves give the condition used here, which combines a fixed length with a finite interdirectional coupling. The starting point is the residence identities of Chapter~\ref{ch:causal-transport} and the path metric \eqref{eq:metric}. In this chapter $Q$ is the full residence matrix, $P(x)$ the normalized positive path and $B$ its mean; they are not the two scalar budgets of Chapter~\ref{ch:sharp-transmission}.

We set $\hbar=v=1$, where $v$ is the common channel speed. Consider $N$ right- and $N$ left-moving channels on $[0,L]$, with $L>0$, and
\begin{equation}\label{real:eq:H}
 H=-iJ\partial_x+\mathsf V(x),\quad
 J=\diag(I_N,-I_N),\quad
 \mathsf V=\begin{pmatrix}V_+&M^\dagger\\M&V_-\end{pmatrix}=\mathsf V^\dagger,
 \qquad \|M(x)\|_{\op}\leq m_*.
\end{equation}
The coefficients are energy independent, measurable and essentially bounded, and they vanish outside the interaction interval. The cap $m_*\geq0$ bounds the interdirectional coupling; no common cap is imposed on the same-direction blocks $V_\pm$. In physical units $m_*=\Delta_{\max}/(\hbar v)$ for a cap $\Delta_{\max}$ in energy units, and the duration matrices below are divided by $v$ if $x$ is kept in length units. All leads are massless, with every channel open. Incoming and outgoing phases refer to fixed end faces, so a free interval has transmission $e^{iEL}I$.

At the real working energy $E_0$, use the incoming port ordering (left, right) and write
\[
 \mathsf S=\begin{pmatrix}r&t'\\t&r'\end{pmatrix},\qquad
 F(0)=\begin{pmatrix}I&0\\r&t'\end{pmatrix},\qquad
 F(L)=\begin{pmatrix}t&r'\\0&I\end{pmatrix}.
\]
Here $F(x)$ contains the $2N$ scattering states of unit incoming flux, and a prime on a scattering block labels incidence from the right. A finite local model has $\mathsf S^\dagger\mathsf S=I$ and invertible $t,t'$, and these are the algebraic conditions we impose on the data. The transfer matrix belongs to $U(N,N)$, and $F$ is invertible throughout the interval. Writing $\Pi_L=\diag(I,0)$ in the incoming and outgoing port bases, the conserved flux matrix and the full residence response are
\begin{equation}\label{real:eq:KQ}
 K=F^\dagger JF=\Pi_L-\mathsf S^\dagger\Pi_L\mathsf S,
 \qquad Q=-i\mathsf S^\dagger\partial_E\mathsf S\big|_{E_0}=\int_0^L F^\dagger F\,\dd x.
\end{equation}
For the second identity, differentiate the local equation at $E_0$: $(F^\dagger J\partial_EF)'=iF^\dagger F$, and the difference of the boundary terms is $\mathsf S^\dagger\partial_E\mathsf S$. Related spatial-integral representations of the Wigner--Smith matrix occur in the theory of disordered wires, including matrix Brownian exponential functionals for a reflecting wire \cite{GrabschTexier2020,Texier2016}. The fixed-face convention matters: a phase derivative with the free flight subtracted is not the matrix in \eqref{real:eq:KQ}. A common scalar potential perturbation supported on the interval gives the same residence response with the opposite sign of the derivative. For an incident density operator $\rho$, $\tr(\rho Q)$ is the calibrated residence duration, a response of a coherent scattering record rather than a traversal time of a signal front \cite{Hartman1962,Winful2006}.

Let $T_j\in(0,1]$ be the eigenvalues of $t^\dagger t$, and set
\[
 \zeta_j=\operatorname{arcosh}(T_j^{-1/2}),\qquad
 a=m_*L.
\]
The eigenvalues of $K$ are $\pm\sqrt{T_j}$, and the logarithmic-norm estimate of the transfer generator gives $\max_j\zeta_j\leq a$. This necessary condition will be recovered as part of a stronger realization result.

Introduce the normalized positive matrices
\begin{equation}\label{real:eq:normalize}
 J_0=\sgn K,\qquad
 P(x)=|K|^{-1/2}F^\dagger(x)F(x)|K|^{-1/2},\qquad
 B=L^{-1}|K|^{-1/2}Q|K|^{-1/2}.
\end{equation}
The symbol $B$ denotes the mean matrix only, not a mass or a velocity, and all these matrices act on the incoming port space. Set $P_0=|K|^{-1/2}F(0)^\dagger F(0)|K|^{-1/2}$. The space
\[
 \mathcal P_{J_0}=\{P=P^\dagger\succ0:PJ_0P=J_0\}
\]
is the positive part of the indefinite unitary group; the congruence action and its Cartan geometry are standard \cite{HornJohnson1991,Bhatia2007,LimThompson2013,Huffmann1990,CaselleMagnea2004}. The port calibration satisfies two identities that come from the geometry of a pair of orthogonal projections \cite{Halmos1969,BottcherSpitkovsky2010}. With $X=\Pi_L+\mathsf S^\dagger\Pi_L\mathsf S-I$,
\[
 F(0)^\dagger F(0)=I+X,\quad F(L)^\dagger F(L)=I-X,
 \quad KX=-XK,\quad K^2+X^2=I.
\]
Indeed, multiplying the two orthogonal projections that make up $K$ and $X$ gives the anticommutation and the quadratic relation. In particular $X$ commutes with $|K|$, and $P(L)=P_0^{-1}$. On each eigenspace of $|K|$ the nonzero eigenvalues of $X$ occur in opposite pairs, a zero pair corresponding to $T_j=1$. An orthonormal paired basis can therefore be chosen in which
\begin{equation}\label{real:eq:paired}
 P_0=\diag(e^{\zeta_1},\ldots,e^{\zeta_N},e^{-\zeta_N},\ldots,e^{-\zeta_1}),
 \qquad J_0 e_j=e_{2N+1-j},
\end{equation}
with $|K|$ diagonal and constant on each pair. The same choice is possible on the completely transmitting eigenspaces, where the signatures of $J_0$ are balanced; it is a fixed change of basis at $E_0$.

\begin{theorem}\label{real:th:path}
For a unitary $\mathsf S$ with invertible transmission blocks and a Hermitian candidate $Q$, there exists a Hamiltonian \eqref{real:eq:H} producing $(\mathsf S,Q)$ at $E_0$ if and only if there is an absolutely continuous matrix path satisfying
\begin{equation}\label{real:eq:path}
 \begin{gathered}
 P(x)\in\mathcal P_{J_0},\qquad P(0)=P_0,\quad P(L)=P_0^{-1},\\
 -2m_*P\preceq P'\preceq2m_*P\quad\text{a.e.},\qquad
 L^{-1}\int_0^L P(x)\,\dd x=B.
 \end{gathered}
\end{equation}
The set $\mathcal R_a$ of attainable normalized means $B$ is compact; it is nonempty precisely when $a\geq\max_j\zeta_j$.
\end{theorem}
\begin{proof}
The spatial generator is $G=F'F^{-1}=iJ(E_0 I-\mathsf V)$. Its Hermitian part has eigenvalues $\pm\sigma_j(M)$, so $-2m_*I\preceq G^\dagger+G\preceq2m_*I$, and differentiating $F^\dagger F$ gives the speed constraint; in fact $\|P^{-1/2}P'P^{-1/2}\|_{\op}=2\|M\|_{\op}$ almost everywhere. Flux conservation gives $P J_0P=J_0$, and \eqref{real:eq:KQ} gives the mean.

For the converse, choose a fixed unitary $O$ with $O^\dagger JO=J_0$ and let
\[
 F(x)=C(x)OP(x)^{1/2}|K|^{1/2},
\]
where $C(x)$ is unitary and commutes with $J$. The relation $J_0PJ_0=P^{-1}$ gives $P^{1/2}J_0P^{1/2}=J_0$, hence $F^\dagger JF=K$ and $F^\dagger F=|K|^{1/2}P|K|^{1/2}$. At either face the specified scattering frame and $OP^{1/2}|K|^{1/2}$ have identical Gram and flux matrices, so their left quotient is both unitary and $J$-unitary. The two quotients can be joined by a smooth path in the connected compact group $U(N)\times U(N)$, which we use for $C$; this enforces the full scattering matrix, including its phases. Now define
\begin{equation}\label{real:eq:lift}
 \mathsf V(x)=E_0 I+iJ F'(x)F(x)^{-1}.
\end{equation}
Flux conservation makes this matrix Hermitian. Applying the congruence by the inverse frame to the inequalities for $P'$ gives $-2m_* I\preceq G^\dagger+G\preceq2m_* I$, so the off-diagonal coupling obeys the cap. By the differential bounds, the path and its square root are uniformly positive and Lipschitz on the compact interval, so $\mathsf V$ is essentially bounded, and extending it by zero gives \eqref{real:eq:H}. The choice of $E_0$ in \eqref{real:eq:lift} fixes a single energy-independent coefficient profile whose scattering states at $E_0$ form the constructed frame, and the response identity \eqref{real:eq:KQ} then gives the prescribed $Q$.

Integrating the differential inequalities yields $e^{-2m_*|x-y|}P(y)\preceq P(x)\preceq e^{2m_*|x-y|}P(y)$. The endpoint comparison therefore requires $a\geq\max_j\zeta_j$, and whenever this holds a diagonal path with exponents $(1-2x/L)\zeta_j$ realizes the endpoints. The integrated bounds give uniform upper and positive lower eigenvalue bounds, and the differential constraint then gives uniform Lipschitz bounds. Uniform limits retain the integrated inequalities, the algebraic relation and both endpoints, and differentiation recovers the differential bounds almost everywhere. Arzel\`a--Ascoli compactness and continuity of integration prove the final assertion.
\end{proof}

The reduction is closely related to a canonical-system gauge. For the actual frame at $E_0$, writing a solution at $E$ as $F(x)y(x)$ gives $y'=i(E-E_0)K^{-1}F^\dagger Fy$. This is a positive canonical-system equation, related to multiplicative integration and the spectral theory of canonical systems \cite{Potapov1955,deBranges1968,Remling2018,ArovDym1997,ArovDym2002,ArovDym2004}. The extra restrictions in \eqref{real:eq:path} select the normalized densities that admit the finite-coupling Dirac realization \eqref{real:eq:lift}. In particular, the entire spectral function of a constructed device is fixed by its path, not by independent choices at different energies.

The unrestricted inequalities of the earlier clock comparison follow from $P\succeq\pm J_0$ and $\tr(J_0P)=0$, which give $Q\succeq\pm LK$ and $\tr(K^{-1}Q)=0$. For any positive weight $\rho$, projection onto the positive and negative eigenspaces of $\rho^{1/2}K\rho^{1/2}$ gives $\tr(\rho Q)\geq L\tr|\rho^{1/2}K\rho^{1/2}|$. These are useful first screens. For comparison with the bounded problem, the unrestricted closure has a simple description. Spectral inequalities for sums of admissible pseudo-Hermitian matrices under the action of $U(p,q)$ are studied in \cite{Foth2010}; the following statement identifies the convex hull relevant to the balanced scattering record and its approximation by local profiles.

\begin{proposition}\label{real:pr:unbounded}
With the scattering matrix and length fixed, the closure of the attainable means when the coupling cap is removed is
\[
 \{B=B^\dagger:B\succeq\pm J_0,\quad\tr(J_0B)=0\}.
\]
\end{proposition}
\begin{proof}
Necessity follows from the preceding identities. Every such $B$ is positive definite, since a kernel vector would be annihilated by both $B\pm J_0$ and hence by $J_0$. Indefinite Hermitian congruence diagonalization \cite{LiangLiBai2013,LiangWangZhangLi2023} reduces it by a $J_0$-unitary congruence to $\diag(a_1,\ldots,a_N,b_1,\ldots,b_N)$ in a signature-diagonal basis, with $a_j,b_j\geq1$ and $\sum(a_j-1)=\sum(b_j-1)=A$; to construct the congruence, diagonalize $B^{1/2}J_0B^{1/2}$, apply $B^{-1/2}$ to its eigenvectors and rescale them. If $A=0$ the diagonal matrix is the identity. Otherwise take a nonnegative transport array $w_{ij}$ with row sums $a_i-1$ and column sums $b_j-1$; the outer product of these vectors divided by $A$ suffices. For each pair $(i,j)$, embed the two matrices
\[
 \begin{pmatrix}1+A&\pm\sqrt{A(A+2)}\\\pm\sqrt{A(A+2)}&1+A\end{pmatrix}
\]
in the corresponding positive--negative signature subspace, with the identity on its complement. These matrices lie in $\mathcal P_{J_0}$, and their average with weights $w_{ij}/(2A)$ is the desired diagonal matrix. Undoing the congruence, which preserves $\mathcal P_{J_0}$, proves the convex-hull identity. A path that spends the appropriate fractions of its length at these finitely many matrices, with short continuous connections and end-face matching, approximates the mean arbitrarily well; such connections exist, for example along the geometric interpolants given below. Each such path has some finite derivative bound and hence a finite local realization by Theorem~\ref{real:th:path}, but the bound need not be uniform along the approximating sequence.
\end{proof}

\section{Sharp Resource Constraints, Internal Mismatch and Nonconvexity}
\sectionmark{Resource Constraints and Mismatch}\label{real:sec:extrema}
The matrix-path formulation provides inequalities stronger than unrestricted positivity, and the estimates below involve the full calibrated matrix, not only the transmission eigenvalues.

The cap-only trace minimum was obtained in \eqref{eq:cap} and Theorem~\ref{th:multiopt}, and the single-channel determinant bound is also part of the preceding time optimization. We nevertheless give the paired-pivot argument here, because it proves the full multichannel determinant bound at a fixed complete scattering matrix, identifies the common optimizer and is used in the subsequent mismatch and variable-cap estimates.
\begin{theorem}\label{real:th:extrema}
For $m_*>0$ and $a\geq\max_j\zeta_j$, define
\[
 q_j=\sqrt{T_j}\left[L+\frac{\sinh\zeta_j-\zeta_j}{m_*}\right].
\]
At fixed $\mathsf S$, the sharp minima are
\[
 \min\frac12\tr Q=\sum_j q_j,\qquad
 \min\det Q=\prod_j q_j^2.
\]
Both are realized by the same path. In the zero-cap case, feasibility requires $T_j=1$ for every $j$ and $Q=LI$, which is also the continuous limit of these formulas.
\end{theorem}
\begin{proof}
Use the fixed paired basis \eqref{real:eq:paired}. For the leading principal blocks of $P(x)$ define the positive Cholesky pivots $d_i=\det P_{[1:i]}/\det P_{[1:i-1]}$, with empty determinant one. Since $P^{-1}=J_0PJ_0$ and $\det P=1$, Jacobi's complementary-minor identity implies $\det P_{[1:i]}=\det P_{[1:2N-i]}$. Consequently $d_i d_{2N+1-i}=1$. These identities and the Schur-complement representation
\[
 d_i(P)=\min_{z\in\mathbb C^{i-1}}(z,1)^\dagger P_{[1:i]}(z,1)
\]
are standard matrix tools \cite{HornJohnsonMA2013,Ando1979}, and the latter shows that each pivot is monotone, concave and homogeneous. The integrated differential bounds therefore give $|r_j'|\leq 2m_*$ for $r_j=\ln d_j$, with $r_j(0)=\zeta_j$ and $r_j(L)=-\zeta_j$.

Every such scalar path obeys the occupation inequality
\begin{equation}\label{real:eq:occ}
 \int_0^L f(r_j(x))\,\dd x\geq\frac1{2m_*}\int_{-\zeta_j}^{\zeta_j} f(s)\,\dd s\qquad(f\geq0).
\end{equation}
For continuous nonnegative $f$ this follows from a primitive of $f$ and $|r_j'|\leq2m_*$, and measure approximation extends it. In measure terms, subtracting the obligatory crossing measure leaves a nonnegative measure of mass $L-\zeta_j/m_*$. For $f=e^{\pm s}$ the obligatory contributions are both $\sinh\zeta_j/m_*$, and the Cauchy--Schwarz inequality on the remaining measure shows that the geometric mean of the two remaining exponential integrals is at least $L-\zeta_j/m_*$. Since $\sqrt{(c+u)(c+v)}\geq c+\sqrt{uv}$ for nonnegative $c,u,v$,
\begin{equation}\label{real:eq:pivotbound}
 \left(\int_0^L e^{r_j}\,\dd x\int_0^L e^{-r_j}\,\dd x\right)^{1/2}
 \geq L+\frac{\sinh\zeta_j-\zeta_j}{m_*}.
\end{equation}
Concavity and homogeneity give $d_i(\int P)\geq\int d_i(P)$, and multiplying all pivots and using $\det|K|=\prod_j T_j$ proves the determinant bound. Moreover $P_{ii}\geq d_i(P)$, so in the paired basis $\tr Q\geq\sum_j\sqrt{T_j}\int(e^{r_j}+e^{-r_j})$. The arithmetic--geometric mean inequality and \eqref{real:eq:pivotbound} prove the trace bound.

Choose a diagonal path in the same basis with paired exponents $r_j(x)$ and $-r_j(x)$, where
\begin{equation}\label{real:eq:optimizer}
 r_j(x)=(\zeta_j-2m_*x)_+-(\zeta_j-2m_*(L-x))_+.
\end{equation}
This exponent reaches zero at maximal speed, stays there, and then reaches its final value at maximal speed; when $a=\zeta_j$ the two ramps meet only at their joining point. The path obeys \eqref{real:eq:path}, all pivot and occupation bounds become equalities, and its two integrals in each pair both equal $L+(\sinh\zeta_j-\zeta_j)/m_*$. Theorem~\ref{real:th:path} supplies the finite Hamiltonian with the full target scattering matrix.
\end{proof}
\begin{remark}
For one channel the minimum $\tfrac12\tr Q=q$ can be checked against the uniform grating. With $m_*=\kappa$ and $\zeta=\kappa L$, so that $\sqrt T=\sech\kappa L$, the formula gives
\[
q=\sech(\kappa L)\Bigl[L+\frac{\sinh\kappa L-\kappa L}{\kappa}\Bigr]=\frac{\tanh\kappa L}{\kappa},
\]
the Bragg-center delay of a uniform grating (Proposition~\ref{time:prop:grating}; see also \cite{Winful2006}). The uniform grating is therefore a minimizer within its own coupling-cap class.
\end{remark}

Equality in the determinant bound also fixes the normalized response profile. Since all pivots and their integrals are positive, each pivot inequality must be an equality. The minimizing vector for the pivot of $\int P$ must then minimize that pivot of $P(x)$ almost everywhere, and continuity extends this to both endpoints. At the diagonal initial endpoint it is the zero vector, so all off-diagonal entries in the successive leading columns of $P(x)$ vanish. For $\zeta_j>0$, equality in the scalar estimate requires the remaining occupation measure in \eqref{real:eq:occ} to be concentrated at zero: equality in the Cauchy--Schwarz inequality makes the remaining measure a point mass, and $\sqrt{(c+u)(c+v)}=c+\sqrt{uv}$ with $c=\sinh\zeta_j/m_*>0$ requires $u=v$. Away from zero, equality in the crossing estimate requires a single passage at maximal speed, which is also the case when no occupation remains. For $\zeta_j=0$ the Cauchy--Schwarz inequality forces a constant exponent, which the endpoints make zero. The optimizer \eqref{real:eq:optimizer} is thus fixed at the level of $P(x)$ in the paired basis, although the block-unitary frame freedom in \eqref{real:eq:lift} can still change the local Hamiltonian.

The determinant also constrains the product of the proper-delay eigenvalues, without identifying each with a transmission eigenchannel. With a fixed cap and $\sqrt{T_j}(L-\zeta_j/m_*)\to0$, a deeply reflecting channel contributes $q_j\to1/m_*$, or $\hbar/\Delta_{\max}$ in time units. Hartman saturation itself and its stored-energy interpretation are established phenomena \cite{Hartman1962,Winful2006}; the statement here is an extremum over the specified admissible class.

For a spatially varying essentially bounded cap $m_*(x)\geq0$ let $A(x)=\int_0^x m_*(y)\dd y$. If $A(L)\geq\max_j\zeta_j$, a pivot exponent must lie in the interval
\[
 \mathcal I_j(x)=[\zeta_j-2A(x),\zeta_j+2A(x)]\cap
 [-\zeta_j-2(A(L)-A(x)),-\zeta_j+2(A(L)-A(x))].
\]
For any constant $c$, its projection onto this interval is an admissible exponent, since both interval endpoints have increments bounded by $2|A(x)-A(y)|$ and the projection inherits the bound. In particular, if $\rho$ is a positive weight such that $|K|^{1/2}\rho|K|^{1/2}$ is diagonal in the paired basis with pair entries $\alpha_j,\beta_j>0$, its exact minimum is
\begin{equation}\label{real:eq:weight}
 \min\tr(\rho Q)=2\sum_j\sqrt{\alpha_j\beta_j}
 \int_0^L\cosh\!\left(\dist\left(\tfrac12\ln(\beta_j/\alpha_j),\mathcal I_j(x)\right)\right)\dd x.
\end{equation}
Indeed, $\alpha_j e^r+\beta_j e^{-r}$ is minimized pointwise by the projection, and the diagonal path gives equality in the pivot estimates. For the determinant, use $\sqrt{\int e^r\int e^{-r}}=\min_c\int\cosh(r-c)$ to obtain
\begin{equation}\label{real:eq:variable}
 \min\det Q=\prod_j T_j\,g_j^2,\qquad
 g_j=\min_{c\in[-\zeta_j,\zeta_j]}\int_0^L\cosh\big(\dist(c,\mathcal I_j(x))\big)\dd x.
\end{equation}
Clipping $c$ to the indicated compact interval cannot increase the integrand, since each $\mathcal I_j(x)$ intersects it; the minimization is convex in $c$, and the projected path attains it. The lifting proof applies with the variable cap, and the trace minimum follows from \eqref{real:eq:weight} with $\rho=I$ and a factor $1/2$. For a nonsymmetric cap profile the trace and the determinant need not have the same optimizer. At maximal attenuation, $\zeta_j=A(L)$, the matrix order bounds from the two ends force $P(x)e_j=e^{\zeta_j-2A(x)}e_j$, with the paired inverse exponent on its partner. This holds because the lower and upper scalar expectations agree, and a positive semidefinite matrix whose quadratic form vanishes on a vector annihilates that vector. These normalized directions cannot mix with the remaining ones. In the constant-cap case their two time eigenvalues both equal $\tanh(a)/m_*$, the scalar residence value at the limiting budget in the preceding clock comparison; the matrix statement here identifies the decoupled paired subspace.

\paragraph{An exact scalar occupation-measure test.}
The compulsory-crossing inequality \eqref{real:eq:occ} extends to an exact test with simultaneous moment constraints and two finite resources. Let $y:[0,L]\to\mathbb R$ be absolutely continuous with $y(0)=y_0$, $y(L)=y_1$, $|y'|\le v$ and $\int_0^L|y'|^2\,\dd x\le\mathcal K$, and prescribe finitely many moments $\int_0^Lf_j(y(x))\,\dd x=b_j$ with continuous $f_j$; for the scalar paths of Theorem~\ref{th:multiopt}, $v=2m_*$ and $\mathcal K=4\mathcal C_*$. For a possible range $[y_-,y_+]$ containing both endpoints choose one of the itineraries $y_0\to y_-\to y_+\to y_1$ or $y_0\to y_+\to y_-\to y_1$, and let $n(t)$ be the number of its nondegenerate traversals that cross the level $t$, disregarding endpoints of traversals. If $y_-<y_+$, then $n(t)\ge1$ almost everywhere on $(y_-,y_+)$.

\begin{proposition}\label{sx:th:occupation}
The scalar resource and moment problem is feasible if and only if, for some such range and itinerary, there is a nonnegative measure $\mu=p(t)\,\dd t+\mu_s$ on $[y_-,y_+]$ such that
\[
 \mu([y_-,y_+])=L,\qquad \int f_j\,\dd\mu=b_j,\qquad
 p\ge n/v,\qquad \int_{y_-}^{y_+}\frac{n^2}{p}\,\dd t\le\mathcal K.
\]
The degenerate range is feasible exactly for the constant path and its moments.
\end{proposition}
\begin{proof}
For an admissible path its occupation measure is $y_*(\,\dd x)$. Choose an itinerary according to the first extrema encountered; the area formula on the nonzero-speed set implies that the density contributed there is $\sum_{x:y(x)=t,\,y'(x)\ne0}1/|y'(x)|$, while the zero-speed set contributes a measure supported on a null set of levels. The number of crossings is at least $n(t)$ almost everywhere. The peak bound gives $p\ge n/v$ and Cauchy--Schwarz gives $\sum |y'|\ge n^2/p$ levelwise; a second application of the area formula gives the squared-speed bound.

Conversely, assign along each of the prescribed traversals a time density $p/n$ on its range. Distribute the singular part among traversals covering its support, including endpoint dwell times. The inverse cumulative time on each traversal gives a monotone Lipschitz path: time increases by at least the spatial increment divided by $v$. Its pushforward time measure is the assigned measure. The singular part contributes zero speed almost everywhere on its assigned time set; on the absolutely continuous part the inverse derivative is $n/p$. Joining the traversals therefore gives exactly $\mu$, has peak speed at most $v$, and squared resource $\int n^2/p$. This proves sufficiency, including singular continuous occupation measures.
\end{proof}
For fixed $y_\pm$ and itinerary the test is convex in $\mu$: the moment equations are linear and the reciprocal-density integral is convex. A strict violation can be certified by a dual separating functional when it exists. The external range search is essential; $y_\pm$ are bounded by the peak resource and the endpoints, but this statement does not claim that a finite unverified range mesh decides boundary targets. The area formula and convex measure methods are classical \cite{Federer1969,Rockafellar1971}; their use here is the exact moment-and-resource audit, not a new measure-theoretic theorem. For a collinear scattering path the functions $e^t,e^{-t}$ give the two diagonal time moments. A general noncommuting matrix moment is not covered.

\paragraph{Internal comparison from the external matrix.}
For $P_1,P_2\in\mathcal P_{J_0}$, the eigenvalues of $P_1^{-1/2}P_2P_1^{-1/2}$ occur in reciprocal pairs $e^{\pm s_j}$, $s_j\geq0$. The generalized direction mismatch measured over the interval is
\begin{equation}\label{real:eq:mis}
 \mathscr D=\frac1{L^2}\int_0^L\!\int_0^L\sum_{j=1}^N\sinh^2\frac{s_j(x,y)}2\,\dd x\dd y
 =\frac14\left[\tr\left((K^{-1}Q/L)^2\right)-2N\right].
\end{equation}
The equality is exact: the integrand is $(\tr(P(x)^{-1}P(y))-2N)/4$, and $P^{-1}=J_0PJ_0$ makes its double integral a quadratic function of the mean. The pairwise response mismatch is therefore known from the scattering-time record without identifying the spatial profile. For $N=1$ it is the ordinary hyperbolic direction mismatch with $\mathscr D=(\det B-1)/2$; the positive-matrix distance construction itself is standard \cite{Bhatia2007,SanchezSoto2012}.

\begin{proposition}\label{real:th:mismatch}
For a feasible constant cap with $a>0$, let
\[
 f(a,\zeta)=\frac{(a-\zeta)\sinh(a+\zeta)+\sinh^2\zeta}{a^2}.
\]
Then the mismatch has a sharp lower bound and an analytic upper bound:
\begin{equation}\label{real:eq:misbounds}
 \frac12\sum_j\left[\left(\frac{q_j}{L\sqrt{T_j}}\right)^2-1\right]
 \leq\mathscr D\leq\frac12\sum_j[f(a,\zeta_j)-1].
\end{equation}
In particular
\begin{equation}\label{real:eq:upperdet}
 \det Q\leq L^{2N}\prod_j T_j\left[\frac1N\sum_j f(a,\zeta_j)\right]^N.
\end{equation}
The general upper bounds are not claimed to be sharp. For a varying cap the sharp minimum in \eqref{real:eq:misbounds} is obtained by replacing $q_j/(L\sqrt{T_j})$ by $g_j/L$ from \eqref{real:eq:variable}.
\end{proposition}
\begin{proof}
Write $P=R^\dagger R$ with $R$ upper triangular with positive diagonal. The squared singular values of $R(y)R(x)^{-1}$ are the relative eigenvalues $e^{\pm s_j}$, and by pivot pairing its eigenvalues are $e^{(r_j(y)-r_j(x))/2}$ and their reciprocals. The classical eigenvalue--singular-value majorization inequality \cite{Weyl1949,HornJohnson1991,MarshallOlkin1979} (or the elementary Frobenius norm bound for an upper triangular matrix) gives
\[
 \sum_j\sinh^2(s_j/2)\geq\sum_j\sinh^2((r_j(x)-r_j(y))/2).
\]
For the scalar integral over $[0,L]^2$, $\iint\sinh^2((r(x)-r(y))/2)\,\dd x\dd y=\tfrac12[(\int e^r)(\int e^{-r})-L^2]$. Applying \eqref{real:eq:pivotbound}, or the variable-cap minimization, and noting that the diagonal path attains the lower bound shows that for a constant cap the trace, the determinant and the mismatch share an optimum.

For the upper bound, order the $s_j$ and the $\zeta_j$ decreasingly. The integrated speed constraint gives $s_j(x,y)\leq2m_*|x-y|$ directly. For $x\leq y$, factor $P(x)^{-1/2}P(y)^{1/2}$ through the endpoint square roots at $0$ and $L$. The first and last factors have norms bounded by $e^{m_*x}$ and $e^{m_*(L-y)}$, while the middle factor $P_0^{-1/2}P_L^{1/2}=P_0^{-1}$ has leading singular values $e^{\zeta_j}$, so the singular-value product inequalities give $s_j\leq2[m_*(L-y+x)+\zeta_j]$. With $u=|x-y|/L$, integrate $\cosh s_j\leq\cosh(2\min(au,a(1-u)+\zeta_j))$: the integral with density $2(1-u)$ on $[0,1]$, split at $(a+\zeta_j)/(2a)$, equals $f(a,\zeta_j)$, which proves the upper bound on the mismatch. Finally, $J_0B$ is similar to the Hermitian matrix $B^{1/2}J_0B^{1/2}$, and the arithmetic--geometric mean inequality applied to the squares of its $2N$ real eigenvalues gives $\det B\leq(\tr[(J_0B)^2]/(2N))^N$. Substituting \eqref{real:eq:mis} and the upper bound and undoing the normalization gives \eqref{real:eq:upperdet}.
\end{proof}

A further consequence is a quantitative test of alignment. With $B$ as in \eqref{real:eq:normalize}, the positive comparison center
\[
 P_c=B^{1/2}|B^{1/2}J_0B^{1/2}|^{-1}B^{1/2}
\]
belongs to $\mathcal P_{J_0}$. The established indefinite trace minimization principle \cite{LiangLiBai2013,LiangWangZhangLi2023} yields
\[
 \min_{P\in\mathcal P_{J_0}}\tr(P^{-1}B)=\tr|B^{1/2}J_0B^{1/2}|=\tr(P_c^{-1}B).
\]
For uniqueness, diagonalize the indefinite pencil as in Proposition~\ref{real:pr:unbounded}. In that signature basis $B$ has positive diagonal entries, and any $P\in\mathcal P_{J_0}$, like $P^{-1}$, has diagonal entries at least one; equality forces all of them to equal one, and then $P=I$ by $P\succeq\pm J_0$. Write the eigenvalues of $J_0B$ as $a_j$ and $-b_j$ with $a_j,b_j\geq1$. The sum $A_c=\sum(a_j-1)=\sum(b_j-1)$ satisfies $A_c\leq\sqrt{\det B}-1$, and by the trace identity preceding \eqref{real:eq:mis} the mean mismatch to $P_c$ is $A_c/2$. The usual affine-invariant distance $d_{\rm AI}(P,P_c)^2=\sum_j 2s_j(P,P_c)^2$ therefore satisfies
\[
 \frac1L\int_0^L d_{\rm AI}(P(x),P_c)^2\dd x\leq4(\sqrt{\det B}-1).
\]
Here we used $s^2\leq4\sinh^2(s/2)$ and $\det B=\prod a_jb_j\geq(1+A_c)^2$. The fraction of the interval on which $d_{\rm AI}\geq\eta$ is at most the right side divided by $\eta^2$. This is a spatially averaged structural constraint, not local tomography.

\paragraph{Why the finite-cap problem is nonconvex.}
Consider $N=1$ and perfect transmission, $T=1$, so that $K=J_0$ and $P_0=I$. In a signature-diagonal basis let $P_\pm(x)=\exp[\pm2m_*\min(x,L-x)\tau_1]$. Both paths have the correct endpoints and satisfy the cap, and Theorem~\ref{real:th:path} matches any fixed perfectly transmitting scattering matrix. Their means are
\begin{equation}\label{real:eq:nonconvex}
 B_\pm=\frac{\sinh a}{a}I\ \pm\ \frac{\cosh a-1}{a}\tau_1.
\end{equation}
By \eqref{real:eq:upperdet}, every feasible mean at $T=1$ has $\det B\leq\sinh a/a$, whereas the arithmetic mean of $B_\pm$ has determinant $(\sinh a/a)^2>\sinh a/a$ for $a>0$. Hence $\mathcal R_a$ is nonconvex. For this reason the support inequalities of linear residence weights, even if all were optimized, cannot characterize the physical set: a convexification would also admit averages of the responses of different devices, not only single local realizations.

\paragraph{Common-material certificates and their limits.}
A second source of nonconvexity is the requirement that several fields share one material. Joint electromagnetic constraints on several excitations are established \cite{Molesky2020,Shim2024,KuangMiller2020}; they are used here only to quantify a specific loss in a residence-energy relaxation. The following elementary local distance test is useful before an optimization is attempted. For real matrices $X,Y$ with the same number of columns let
\[
 \Delta(X,Y)=\min_{C=C^t,\,-I\preceq C\preceq I}\norm{Y-CX}_F.
\]
Then
\begin{equation}\label{sx:eq:localdual}
 \Delta(X,Y)=\max_{\norm Z_F\le1}
 \left\{\langle Z,Y\rangle_F-\norm{\operatorname{sym}(ZX^t)}_*\right\}.
\end{equation}
Here $\operatorname{sym} M=(M+M^t)/2$ and $\norm\cdot_*$ denotes the nuclear norm. This follows by writing the Frobenius norm as its dual support function, interchanging compact convex min and max, and maximizing a symmetric contraction against a symmetric matrix. Complex fields can be realified by taking real and imaginary columns. For example $X=I_2$, $Y=\left(\begin{smallmatrix}0&-1\\1&0\end{smallmatrix}\right)$ gives $\Delta=\sqrt2$, even though each single column is realizable by some symmetric contraction. Centering and scaling a bounded dielectric tensor converts $I\preceq q\preceq r^2I$ to just such a common contraction (Lemma~\ref{sx:lem:commonexact}). The nuclear-norm duality is not a new convex duality principle.

\medskip
\noindent\textit{From joint incompatibility to an energy increment.}

Let $\mathcal H$ be a real Hilbert space whose squared norm is the chosen positive quadratic storage (or its finite-dimensional discretization), $\mathcal A=u_0+V$ a closed affine space with $u_0\perp V$, and $\mathcal C$ a nonempty set of jointly material-compatible fields. Assume $\mathcal A\cap\mathcal C\ne\varnothing$. Denote the excess physical cost above the affine relaxation by
\[
 G=\inf_{u\in\mathcal A\cap\mathcal C}\norm{u-u_0}^2.
\]
\begin{proposition}\label{sx:th:gap}
For any linear subspace $W\subset V^\perp$,
\[
 G\ge D_W:=\sup_{\ell\in W}
 \{\operatorname{dist}^2(u_0+\ell,\mathcal C)-\norm\ell^2\}
 \ge\operatorname{dist}^2(u_0,\mathcal C).
\]
If $W_j$ are nested with dense union in $V^\perp$, then $D_{W_j}\uparrow D_{V^\perp}$.
\end{proposition}
\begin{proof}
For $u\in\mathcal A\cap\mathcal C$ the identity $\norm{u-u_0-\ell}^2=\norm{u-u_0}^2+\norm\ell^2$ holds. Infimize, then maximize. Continuity of distance gives the convergence assertion. For a decomposable pointwise material set in $L^2$ the distance squared is the integral of pointwise distance squared, provided measurable nearest or arbitrarily near selections with finite norm exist. This yields a spatially resolved version without claiming convergence to the nonconvex Maxwell optimum.
\end{proof}
In a discrete field model let $L_\theta$ be a linear contrast residual vanishing for one material branch $\mathcal C_\theta$, and suppose $u-u_0\in V$. Then $\norm{u-u_0}\ge\norm{L_\theta u_0}/\norm{L_\theta|_V}$ when the denominator is nonzero, with infeasibility if it is zero and the numerator is positive. Minimizing over material branches gives an explicit storage increment when a uniform positive residual bound exists. These estimates use a \emph{fixed} positive quadratic norm; a material-dependent storage tensor must be handled by a valid common lower norm or a separate argument. They are not an EDA interface characterization for arbitrary coupled PDEs.

\medskip
\noindent\textit{Nonconvexity and the failure of unqualified linear certificates.}

The above sequence converges to a dual value, not necessarily to $G$. For $\mathcal A=\mathbb R\times\{0\}$, $u_0=0$, and $\mathcal C=\{(M,0),(1,1),(1,-1)\}$, $M>\sqrt2$, one has $G=M^2$ whereas $D_{V^\perp}=2$. Indeed the dual expression at $(0,t)$ is $\min\{M^2,2-2|t|\}$. Thus the relative strength of all linear certificates can tend to zero. This is an abstract finite-dimensional counterexample, not a stack with a confirmed Maxwell gap.

For a bounded linear constraint $Bu=b$ defining $\mathcal A$, there is a conditional remedy. Suppose the material set satisfies a uniform error bound of Hoffman type \cite{Hoffman1952},
\[
 \operatorname{dist}(u,\mathcal C\cap\mathcal A)\le\kappa\norm{Bu-b},\qquad u\in\mathcal C.
\]
With $G_\rho=\inf_{u\in\mathcal C}(\norm{u-u_0}^2+\rho\norm{Bu-b}^2)$ one obtains
\[
 0\le G-G_\rho\le\frac{\kappa^2}{\rho+\kappa^2}G.
\]
To prove this, use the triangle inequality to bound $\sqrt G$ by $\norm{u-u_0}+\kappa\norm{Bu-b}$, then apply the weighted Cauchy--Schwarz inequality and take an infimum. The error-bound hypothesis is essential; without it the estimate has not been established for continuous Maxwell material libraries. In particular a uniform inverse estimate fails in a class approaching lossless resonances: the norm of an inverse operator is unbounded when its least singular value tends to zero. Common material constraints alone do not cure this high-$Q$ obstruction.

\medskip
\noindent\textit{A controlled inverse bound with positive loss.}

The lossless inverse obstruction has a simple conditional counterpart. For an electric-field correction solving $\nabla\times\nabla\times e-k_0^2\varepsilon e=f$ with outgoing boundary condition, assume $\Im\varepsilon\succeq\eta I$ on the whole design region $\Omega$ with $\eta>0$, $f$ supported in $\Omega$, and a passive exterior. The imaginary part of the integrated Maxwell identity, with the outgoing flux of nonnegative sign, gives
\[
 k_0^2\eta\|e\|_{L^2(\Omega)}^2\le |\langle f,e\rangle|
 \le\|f\|_{L^2(\Omega)}\|e\|_{L^2(\Omega)}.
\]
Consequently a local constitutive residual $f$ is amplified in the electric $L^2$ norm by at most $(k_0^2\eta)^{-1}$. This standard dissipative estimate is included to delimit when a common-material projection residual can be converted into a field error. It gives no uniform lossless bound as $\eta\downarrow0$, no general magnetic-storage error without extra estimates, and no global nonconvex duality theorem. The latter remains obstructed even if the wave equation itself has a stable inverse.

\section{Finite Feasibility, Certified Reconstruction and Experimental Inference}
\sectionmark{Finite Feasibility and Inference}\label{real:sec:certificate}
The path theorem makes the realization problem independent of the unknown local spinor phases, but it remains a continuous nonconvex control problem. We now replace it by a convergent sequence of finite feasibility tests with quantitative errors in both directions. The relevant distance is Thompson's order metric \cite{Thompson1963,LemmensNussbaum2012,LimThompson2013} on positive matrices,
\[
 d_{\Th}(P_1,P_2)=\left\|\log(P_1^{-1/2}P_2P_1^{-1/2})\right\|_{\op}.
\]
Equivalently, it is the smallest $b\geq0$ such that $e^{-b}P_1\preceq P_2\preceq e^bP_1$, so the speed condition in \eqref{real:eq:path} is equivalent to $d_{\Th}(P(x),P(y))\leq2m_*|x-y|$. Unlike an unconstrained interpolation of the scattering amplitudes, this metric measures precisely the finite local coupling resource.

Take a uniform mesh $h=L/n$ and set $z=a/n$. Let $\mathcal B_n$ be the set of matrices
\[
 B_n=\frac1n\left(\frac{P_0+P_n}{2}+\sum_{j=1}^{n-1}P_j\right)
\]
produced by nodes satisfying
\begin{equation}\label{real:eq:nodes}
 \begin{gathered}
 P_j\in\mathcal P_{J_0},\qquad P_n=P_0^{-1},\\
 e^{-2z}P_j\preceq P_{j+1}\preceq e^{2z}P_j,\qquad 0\leq j<n.
 \end{gathered}
\end{equation}
The first node is prescribed by \eqref{real:eq:normalize} and is not a free variable. The set is compact and finite-dimensional, since iterating the inequalities bounds all node spectra above and away from zero. Define the scalar factors, equal to one at $z=0$,
\[
 c_-(z)=\frac{1-e^{-z}}{z},\qquad c_+(z)=\frac{e^z-1}{z},\qquad c_g(z)=\frac{\tanh z}{z}.
\]
\begin{theorem}\label{real:th:certificate}
For a fixed unitary scattering record with invertible transmission and feasible endpoint resource, a Hermitian candidate $Q$ is physically realizable if and only if, for every positive integer $n$, there are nodes satisfying \eqref{real:eq:nodes} and
\begin{equation}\label{real:eq:outer}
 c_-(z)B_n\preceq B\preceq c_+(z)B_n.
\end{equation}
It suffices to use any unbounded sequence of mesh sizes $n$. Every admissible continuous path gives nodes for which \eqref{real:eq:outer} holds. Conversely, every admissible node set yields an actual local realization at the prescribed scattering matrix with normalized mean $B_g$ satisfying
\begin{equation}\label{real:eq:inner}
 c_g(z) B_n\preceq B_g\preceq B_n.
\end{equation}
In particular, writing $d_n(B)=\min_{Y\in\mathcal B_n}d_{\Th}(B,Y)$ and $d_{\rm phys}(B)=\min_{Y\in\mathcal R_a}d_{\Th}(B,Y)$ for $B\succ0$, one has
\begin{equation}\label{real:eq:distance}
 \max\{0,d_n(B)-\ln c_+(z)\}\leq d_{\rm phys}(B)
 \leq d_n(B)-\ln c_g(z).
\end{equation}
The respective errors are $z/2+O(z^2)$ and $z^2/3+O(z^4)$.
\end{theorem}
\begin{proof}
Sample a continuous path at the mesh nodes and assign each point to its nearest node. Relative to that node, the metric speed bound gives the lower and upper order factors $e^{\mp2m_*|x-jh|}$, and integrating over each cell, including the two half cells at the end faces, gives $c_-(z)$ and $c_+(z)$ times the cell length. The weighted sum is exactly \eqref{real:eq:outer}. Note that $-\ln c_-(z)=z-\ln c_+(z)\leq\ln c_+(z)$, since $c_+(z)\geq e^{z/2}$ by Jensen's inequality; this gives a one-sided bound on the directed distance from $\mathcal R_a$ to $\mathcal B_n$.

Conversely, interpolate on $[jh,(j+1)h]$ by the positive-matrix weighted geometric mean
\begin{equation}\label{real:eq:geo}
 P(jh+sh)=P_j^{1/2}(P_j^{-1/2}P_{j+1}P_j^{-1/2})^sP_j^{1/2},\quad 0\leq s\leq1.
\end{equation}
The relative matrix belongs to $\mathcal P_{J_0}$ because $P_j^{\pm1/2}$ are $J_0$-unitary, and its powers and the congruence preserve this relation. The eigenvalues of its logarithm lie in $[-2z,2z]$, and differentiation in $x$ gives the required order inequalities for $P'$, so \eqref{real:eq:geo} is a feasible physical path. Its exact mean is
\begin{equation}\label{real:eq:realized}
 B_g=\frac1n\sum_{j=0}^{n-1}P_j^{1/2}\Phi(P_j^{-1/2}P_{j+1}P_j^{-1/2})P_j^{1/2},
 \qquad \Phi(A)=\int_0^1 A^s\,\dd s.
\end{equation}
In the spectral calculus $\Phi(\lambda)=(\lambda-1)/\ln\lambda$, with value one at $\lambda=1$. The ratio of this logarithmic mean to the arithmetic mean $(1+\lambda)/2$ is $\tanh(\ln\lambda/2)/(\ln\lambda/2)$, which lies between $c_g(z)$ and one for the allowed eigenvalues, and functional calculus and summation give \eqref{real:eq:inner}. Theorem~\ref{real:th:path} constructs the physical coefficients and ensures that the endpoints and the mean refer to the same Hamiltonian. The interpolation rests on the established geometry of positive matrices and their means \cite{CorachPortaRecht1994,BhatiaHolbrook2006,Bhatia2007,LimThompson2013}; the two error estimates use, respectively, its exact integral and the physical speed constraint.

If \eqref{real:eq:outer} is feasible for arbitrarily large $n$, the corresponding $B_n$ approach $B$, and by \eqref{real:eq:inner} so do their $B_g$; compactness of $\mathcal R_a$ then proves exact realization, and necessity follows from sampling. The directed distances just obtained give \eqref{real:eq:distance} by the triangle inequality and minimization, and the small-$z$ errors follow by Taylor expansion of the scalar factors.
\end{proof}

The finite problem consists of quadratic matrix equalities and positive-semidefinite inequalities, so it is not a convex semidefinite program. It can nevertheless be treated as a real polynomial feasibility problem at fixed mesh and fixed scalar order factors, by separating real and imaginary parts and expressing each semidefinite condition through principal minors; strict positivity of the nodes follows from their order lower bounds, starting at $P_0$. With algebraic coefficients, real-algebraic decision methods apply \cite{BasuPollackRoy2006}, and the connection with control on Lie groups is classical \cite{JurdjevicSussmann1972}. At fixed mesh the polynomial constraints can also be studied by moment and sum-of-squares relaxations \cite{Lasserre2001,Parrilo2003}, with the node bounds supplying an explicit compact box or a redundant ball constraint for an Archimedean formulation. An exact polynomial certificate of infeasibility, or a rigorously verified lower bound for the relaxed distance problem, can exclude the corresponding outer set; the status reported by a floating-point solver cannot. For numerically specified constants one can enclose them with directed algebraic bounds, using relaxed constraints for exclusion and verified feasible nodes for construction; validated arithmetic and residual enclosures are discussed in \cite{Rump2010}. Exact equality at a boundary may require an infinite refinement. General set-valued approximation methods already give convergent discretizations for nonconvex control problems \cite{DontchevLempio1992,Sandberg2008}; here the preserved indefinite constraint, the exact interpolation integral and the explicit order factors specialize this approach to the scattering record.

The error estimates separate the numerical tasks usefully. Excluding an entire model class requires a globally valid lower bound on $d_n$, whereas a single verified path suffices to establish compatibility to a prescribed tolerance, and \eqref{real:eq:realized} can then be used in place of the upper bound in \eqref{real:eq:distance}. For example, to test $d_n\leq r$ it is enough to add $e^{-r}B_n\preceq B\preceq e^r B_n$ to the finite constraints. Feasibility at successive dyadic meshes yields a hierarchy; the individual outer sets need not be nested, but their successive intersections are. An unsuccessful local optimization is not an exclusion certificate.

\paragraph{Upper budgets: an exact convexification.}
The nonconvexity concerns exact equality of the time record. For an \emph{upper} budget, namely the question whether some realization at the prescribed scattering matrix has normalized mean $L^{-1}\int_0^LP\,\dd x\preceq B$, there is no relaxation gap.

\begin{proposition}\label{sx:th:uppermatrix}
Let $B$ be Hermitian. An admissible path of Theorem~\ref{real:th:path} with $L^{-1}\int_0^LP\,\dd x\preceq B$ exists if and only if there is a continuous Hermitian path $X$ with $X(0)=P_0$, $X(L)=P_0^{-1}$ and
\begin{align}
 &X(x)\succeq J_0,\qquad X(x)\succeq-J_0,\label{sx:eq:conerelax}\\
 &e^{-2m_*|x-y|}X(x)\preceq X(y)\preceq e^{2m_*|x-y|}X(x),\label{sx:eq:pathlmi}\\
 &\frac1L\int_0^LX(x)\,\dd x\preceq B.\label{sx:eq:upperlmi}
\end{align}
All three conditions are affine in $X$.
\end{proposition}
\begin{proof}
The two inequalities \eqref{sx:eq:conerelax} imply $X\succ0$, since a null vector of $X$ would be annihilated by $J_0$. By the Schur complement of the block matrix $\bigl(\begin{smallmatrix}X&J_0\\J_0&X\end{smallmatrix}\bigr)$, which is unitarily equivalent to $\diag(X+J_0,X-J_0)$, they are equivalent to $X\succeq J_0X^{-1}J_0$. Define the retraction
\[
 \mathcal R(X)=X\#(J_0X^{-1}J_0),
\]
where $\#$ is the geometric mean of positive matrices. Inversion and congruence commute with geometric means, so $\mathcal R(X)$ is fixed by the involution $P\mapsto J_0P^{-1}J_0$, that is, $\mathcal R(X)\in\mathcal P_{J_0}$, and $\mathcal R(X)\preceq X$ by monotonicity of the mean. The involution is an isometry of $d_{\Th}$, and $d_{\Th}(A\#B,C\#D)\le\tfrac12[d_{\Th}(A,C)+d_{\Th}(B,D)]$ by order monotonicity and homogeneity of $\#$; hence $\mathcal R$ is nonexpansive. It fixes the two endpoints, which lie in $\mathcal P_{J_0}$. The path $P=\mathcal R(X)$ therefore satisfies the speed condition in its metric form $d_{\Th}(P(x),P(y))\le2m_*|x-y|$, is absolutely continuous because its spectrum is bounded, and has mean at most that of $X$. Conversely every admissible $P$ satisfies the relaxed constraints.
\end{proof}
The midpoint geometry is standard \cite{BhatiaHolbrook2006,LimThompson2013} and was used above for symmetry reduction and trace minimization. The additional point is the order-decreasing retraction for an arbitrary full matrix upper budget. The same retraction does not increase the affine-invariant Riemannian speed, by nonpositive curvature, so an additional integrated squared-speed budget survives it, although that constraint is not a linear matrix inequality in $X$. On the mesh of Theorem~\ref{real:th:certificate}, impose \eqref{sx:eq:conerelax} at the nodes, the neighbouring order inequalities with factors $e^{\pm2z}$, and the trapezoidal mean $B_n(X)\preceq B$. This is a finite semidefinite feasibility test with $O(nN^2)$ real variables. If it is feasible, retracting each node and interpolating by \eqref{real:eq:geo} gives an actual realization whose mean satisfies $B_g\preceq B_n(\mathcal R(X))\preceq B_n(X)\preceq B$, by \eqref{real:eq:inner}. Conversely, by \eqref{real:eq:outer} the nodes of a true feasible path satisfy the test with $B$ replaced by $c_-(z)^{-1}B$. The two tests thus bracket the upper-budget problem with the explicit multiplicative margin $c_-(z)^{-1}=1+z/2+O(z^2)$; no finite decision at zero margin is asserted. The example \eqref{real:eq:nonconvex} shows the difference from exact equality: the arithmetic mean of $B_\pm$ is not a realizable mean, yet it is a feasible upper budget, since the constant path $P\equiv I$ has mean $I\preceq(\sinh a/a)I$.

\paragraph{Experimental compatibility and resource inference.}
For fixed and calibrated $\mathsf S$ define the required cap of a measured record as
\begin{equation}\label{real:eq:mreq}
 m_{\rm req}=\inf\{m_*\geq0:B\in\mathcal R_{m_*L}\},
\end{equation}
with value $+\infty$ when the set is empty. The sets increase with the cap, and a finite required cap is attained: take a decreasing sequence of feasible caps converging to the infimum and use the path compactness argument of Theorem~\ref{real:th:path}. This inverse problem determines the minimum peak direction-changing coupling, not necessarily the actual peak coupling of the device. No cap suffices for a record that violates the unrestricted conditions of Proposition~\ref{real:pr:unbounded}. For fixed $\mathsf S$, the analytic tests of Section~\ref{real:sec:extrema} provide inexpensive lower bounds on \eqref{real:eq:mreq}, and the hierarchy of Section~\ref{real:sec:certificate} can refine them whenever the data and the solver margins allow.

For example, when the denominators are positive, the trace and the determinant give respectively
\[
 m_{\rm req}\geq\frac{\sum_j(\sqrt{1-T_j}-\zeta_j\sqrt{T_j})}{\tfrac12\tr Q-L\sum_j\sqrt{T_j}},
 \qquad
 \det Q\geq\prod_j T_j\left[L+\frac{\sinh\zeta_j-\zeta_j}{m_{\rm req}}\right]^2.
\]
If at least one $\zeta_j>0$, the second inequality leads to a scalar root search; for one channel it reduces to the first with $\sqrt{\det Q}$ in place of $\tr Q/2$, which is at least as strong because $Q$ is positive. Both tests are combined with $m_{\rm req}L\geq\max_j\zeta_j$ and with the upper resource bounds. The latter matter at perfect transmission, where all three lower extremal bounds are independent of the cap.

\paragraph{Two analytic examples.}
For $L=1$, $m_*=3$ and transmission eigenvalues $(0.81,0.04)$, the optimizing path \eqref{real:eq:optimizer} gives $\tfrac12\tr Q=1.278923$ and $\det Q=0.114460$ (rounded). The unrestricted determinant infimum is $0.032400$. At the optimizing response the trace and the determinant recover the cap three, whereas the transmission alone requires only $2.292432$. The result holds for arbitrary compatible phases and channel rotations of the given scattering matrix, which are matched by \eqref{real:eq:lift}.

For a perfectly transmitting single channel take $L=1$ and $B=(\sinh 2/2)I$. Unrestricted positivity and balance allow this record, but at $a=2$ \eqref{real:eq:upperdet} excludes it, by the same calculation as in the nonconvexity example \eqref{real:eq:nonconvex}. Solving $\sinh a/a=(\sinh 2/2)^2$ gives the lower endpoint of the interval
\[
 2.977153\ \lesssim m_{\rm req}\leq4.
\]
The upper endpoint is constructive: concatenate two triangular exponent paths of opposite sign, each of length $1/2$ and cap four. Each has maximum exponent two, and their average is exactly $(\sinh 2/2)I$. The exact minimum within this bracket is not needed for the exclusion test. The example shows that a transparent device may need a strictly positive internal coupling resource to support its measured time response.

\paragraph{Numerical checks.}
The matrix estimates were checked, independently of the diagonal constructions, on 80 random four-layer profiles, 20 for each of $N=1,2,3,4$, with $L=1$, $m_*=2$ and $E_0=0.37$. For each layer the complex matrix entries before normalization had independent real and imaginary normal components of variance $1/(2N)$; the diagonal potential blocks were their Hermitian parts, and the off-diagonal block was rescaled to a spectral norm chosen uniformly in $[0.4,2]$. The random generator was NumPy's default PCG64 with seed 20261203. Products of layer exponentials and their Fr\'echet derivatives gave $\mathsf S$ and $Q$ through the boundary linear system below, and an independent 16-point Gauss--Legendre integration on each layer gave the path mean. For the finite certificate we sampled $n=16$ uniform intervals and integrated the corresponding geometric interpolation by \eqref{real:eq:realized}. Table~\ref{real:tab:checks} reports the observed extremal ratios and residuals. The two analytic examples above check sharpness; the random tests check the noncommuting case, and they neither replace the proofs nor certify a global optimization algorithm. The values are reproduced from earlier computations and were not rerun for this edition (Appendix~\ref{app:numerical}).
\begin{table}[htbp]
 \centering
 \caption{Numerical checks on 80 independent random layer profiles. The lower and upper bounds are those in Theorems~\ref{real:th:extrema} and \ref{real:th:certificate} and Proposition~\ref{real:th:mismatch}. The residuals refer to double-precision computations.}\label{real:tab:checks}
 \begin{tabularx}{\linewidth}{@{}Xr@{}}
 \toprule
 Quantity (extremum over samples) & Observed value\\
 \midrule
 Maximum relative error of the normalized residence integral & $1.29\times10^{-15}$\\
 Maximum node constraint residual $\|P_jJ_0P_j-J_0\|_{\op}$ & $2.52\times10^{-13}$\\
 Minimum trace / lower bound & $1.021590$\\
 Minimum determinant / lower bound & $1.027130$\\
 Maximum determinant / upper bound & $0.593980$\\
 Minimum mismatch minus lower bound & $0.014109$\\
 Minimum upper mismatch bound minus mismatch & $0.406650$\\
 Minimum lower / upper outer order slack & $0.055322\,/\,0.065182$\\
 Minimum lower / upper interpolant order slack & $0.001020\,/\,0.000118$\\
 \bottomrule
 \end{tabularx}
 \smallskip
 \parbox{\linewidth}{\footnotesize The order slacks are the extreme generalized eigenvalue margins in \eqref{real:eq:outer} and \eqref{real:eq:inner}, with $B_n$ as the reference matrix. Positive margins indicate satisfaction of the corresponding inequalities.}
\end{table}

\paragraph{Finite data accuracy.}
Suppose first that the scattering matrix at $E_0$ is fixed and known, and that an independent experimental uncertainty analysis yields a Thompson ball of radius $\epsilon_{\rm exp}$ about a positive measured normalized response $B_{\rm exp}$. If $\underline d_n,\overline d_n$ are certified lower and upper bounds on $d_n(B_{\rm exp})$, then
\[
 \begin{array}{ll}
 \overline d_n-\ln c_g(z)\leq\epsilon_{\rm exp}: &\text{compatible},\\[2pt]
 \underline d_n-\ln c_+(z)>\epsilon_{\rm exp}: &\text{incompatible}.
 \end{array}
\]
If neither holds, refine the mesh or the numerical certificate. If the true distance differs strictly from the tolerance, sufficiently fine meshes and sufficiently accurate global bounds decide the test; no finite termination bound is claimed on the boundary of the uncertainty set. Table~\ref{real:tab:error} gives the rigorous outer and constructive inner metric errors at $a=2$ for several meshes. The inner error is that between the node average and the particular interpolated realization, not a uniform error for all paths.
\begin{table}[htbp]
 \centering
 \caption{Metric errors of the finite certificate at $a=2$. Values are computed from the scalar factors in Theorem~\ref{real:th:certificate}.}\label{real:tab:error}
 \begin{tabular}{rcc}
 \toprule
 $n$ & $\ln c_+(a/n)$ & $-\ln c_g(a/n)$\\
 \midrule
 10 & $1.016661\times10^{-1}$ & $1.321027\times10^{-2}$\\
 50 & $2.006667\times10^{-2}$ & $5.331343\times10^{-4}$\\
 100 & $1.001667\times10^{-2}$ & $1.333209\times10^{-4}$\\
 200 & $5.004167\times10^{-3}$ & $3.333256\times10^{-5}$\\
 1000 & $1.000167\times10^{-3}$ & $1.333332\times10^{-6}$\\
 \bottomrule
 \end{tabular}
\end{table}

The response uncertainty must also account for the estimation of an energy derivative. A conservative bound follows directly from the cap, without any smoothness assumption in $x$. Let $U(E)$ be the face-to-face transfer matrix. Variation of constants and the local norm bound give, for real $E$ and every integer $k\geq0$,
\[
 \|\partial_E^k U(E)\|_{\op}\leq L^k e^a.
\]
For $k\geq1$ the ordered Duhamel integral has $k$ insertions of $iJ$, each of norm one, the product of the evolution bounds is $e^a$, and the factor $k!$ cancels the volume of the ordered simplex. Write $\mathsf A(E)\mathsf S(E)=\mathsf B(E)$ with
\[
 \mathsf A=\begin{pmatrix}U_{12}&-I\\U_{22}&0\end{pmatrix},\qquad
 \mathsf B=\begin{pmatrix}-U_{11}&0\\-U_{21}&I\end{pmatrix}.
\]
On the real axis $\|\mathsf A^{-1}\|_{\op}\leq2$, since its blocks involve the contractions $U_{22}^{-1}$ and $U_{12}U_{22}^{-1}$ and $-I$, and for $k\geq1$ both differentiated coefficient matrices have norm at most $L^k e^a$. Differentiating the linear equation recursively and using $\|\mathsf S\|_{\op}=1$ therefore gives
\[
 \|\mathsf S'\|_{\op}\leq4Le^a,\qquad
 \|\mathsf S'''\|_{\op}\leq C_3:=L^3(4e^a+48e^{2a}+96e^{3a}).
\]
In this paragraph primes denote energy derivatives of the whole matrix. If two measured matrices at $E_0\pm h_E$ have operator-norm errors at most $\eta_\pm$, the centered difference $\widehat{\mathsf S'}$ satisfies, within the admissible model class,
\[
 \|\widehat{\mathsf S'}-\mathsf S'\|_{\op}
 \leq\delta':=\frac{\eta_++\eta_-}{2h_E}+\frac{C_3 h_E^2}{6}.
\]
Let $\widehat{\mathsf S}_0$ have operator-norm error at most $\eta_0$. Estimating $Q$ by the Hermitian part of $-i\widehat{\mathsf S}_0^\dagger\widehat{\mathsf S'}$ then gives an error at most $\eta_Q=\delta'+\eta_0\|\widehat{\mathsf S'}\|_{\op}$; these bounds separate the sampling and measurement errors explicitly. With $K$ known, the corresponding normalized norm error is at most $\eta_Q/(L\min_j\sqrt{T_j})$. If this is less than $\lambda_{\min}(B_{\rm exp})$, comparison with $B_{\rm exp}$ gives a Thompson uncertainty radius: for a normalized norm error $\eta_B$, take $-\ln(1-\eta_B/\lambda_{\min}(B_{\rm exp}))$. These are conservative estimates conditional on the model, and independent instrument and calibration errors can be tighter. Very small transmission eigenvalues, in particular, may make the normalization ill-conditioned.

If the central scattering matrix is itself uncertain, the feasible data must be tested jointly. For example, define an uncertainty set of pairs $(\mathsf S,Q)$ with $\mathsf S$ unitary, $\|\mathsf S-\widehat{\mathsf S}_0\|\leq\eta_0$, invertible transmission and $\|Q-\widehat Q\|\leq\eta_Q$. For each candidate $\mathsf S$, compute its own $K$ and endpoints and apply the path or mesh test to that pair. Compatibility means that at least one pair in the set is realizable, whereas exclusion requires excluding the entire set. For a finite hypothesized cap a positive lower bound on $T_j$ is automatic, which makes the feasible normalization continuous. The finite-difference estimate is a necessary error enclosure if the model holds; compatibility of the enclosed first-order record does not mean that the same device fits the entire set of measured frequencies. A direct spectral test would use the single canonical-system path discussed after Theorem~\ref{real:th:path} for all frequencies at once.

\paragraph{Physical scope.}
Phase-coherent scattering matrices and Wigner--Smith responses are accessible in wave experiments \cite{Davy2021,PatelMichielssen2021,Ambichl2017,RotterGigan2017}. In multimode optics the principal modes of Fan and Kahn \cite{FanKahn2005} have been observed experimentally as Eisenbud--Wigner--Smith states \cite{CarpenterEggletonSchroder2015}. The preceding tests apply to lossless coupled-mode systems with linear dispersion and the specified face calibration, as in the envelope description of distributed-feedback structures and fiber gratings \cite{KogelnikShank1972,Erdogan1997,FecedZervasMuriel1999,SkaarWangErdogan2001}. Material dispersion, unequal velocities, closed channels, absorption and energy-dependent eliminated degrees of freedom generally change the residence weight or the conservation identity, as in the optical realizations of Chapter~\ref{ch:optimal-times}. A physical fabrication model may also restrict $V_\pm$ or tie them to $M$. The necessity tests remain valid for subclasses of \eqref{real:eq:H}, but the reconstruction and sufficiency statements concern precisely the full local Hermitian class with only the off-diagonal cap; they do not imply that an arbitrary matrix profile can be manufactured from a chosen dielectric or semiconductor.

The complete-record tests thus identify a minimum compatible local resource, not a unique microscopic profile. The next chapter asks what remains recoverable when the measured record is incomplete or restricted to a finite spectral band.
%% ===== end chapter05.tex =====
%% ===== chapter06.tex =====
\chapter[Finite-Resolution Inference and Critical Resources]{Finite-Resolution Inference and Critical Resources}
\chaptermark{Finite-Resolution Inference}
\label{ch:finite-inference}
The full-spectrum resource identities of Chapter~\ref{ch:spectral-resources} do not by themselves permit inference from a finite laboratory record. This chapter gives deterministic finite-band enclosures and sharp rates for recovery and detection, exhibits nonlinear multiscale separation and the escape of resource, and characterizes a critical joint inverse problem at transparency, including its rank law and its trade-off between peak and integral resources. All results use the fixed-face calibration of Chapter~\ref{ch:causal-transport}. The preceding chapter treated the realizability of complete calibrated scattering--time records at a fixed energy under a prescribed peak cap. Here the data may be incomplete or noisy, and the resource may be a squared integral rather than a peak. Existence for a prescribed record is not a stability estimate for inference from nearby records, and exact analytic data are kept distinct from noisy finite-band information throughout.

\section{Finite-Band Measurements and Resource Recovery}\label{sec:data}
Unlike inverse-scattering reconstruction of a spatial potential \cite{Zhou1998,KorotyaevMokeev2023,SkaarFeced2002,RosenthalHorowitz2005}, we seek an enclosure for an integrated material functional. General inverse instability and convergence theorems \cite{DiCristoRondi2003,Poltoratski2024} do not determine the particular finite-band exponents derived below.

For the first enclosure we adopt the restrictive but explicit setting of a real mass, no electrostatic potential, gapless equal-speed leads and a known upper bound on the total variation, including any jumps at the ends. This bound provides an independently calibrated control of the high-energy resource.
\begin{theorem}\label{th:data}
Let $|m(x)|\le\mu$, with total variation at most $\mathcal V$ on the whole line, and $E_c>\mu\ge0$. Let a measured function $\widetilde T(E)$ on $[-E_c,E_c]$ satisfy $|\widetilde T-T|\le\delta$, $\widetilde T>\delta$, with a nonempty physically admissible interval at each energy. Then
\begin{align}\label{eq:data}
 I_{\rm low}&=\int_{-E_c}^{E_c}\ln\frac1{\min(\widetilde T+\delta,1)}\dd E\ \le\ \pi\int m^2\dd x\\
 &\le\ I_{\rm up}=\int_{-E_c}^{E_c}\ln\frac1{\widetilde T-\delta}\dd E+\epsilon_{\rm tail},\notag\\
 \epsilon_{\rm tail}&=\frac{\mathcal V^2}{4}\left[\frac{E_c}{E_c^2-\mu^2}+\frac1{2\mu}\ln\frac{E_c+\mu}{E_c-\mu}\right].\notag
\end{align}
For $\mu=0$ the expression is understood as its continuous limit. The tail behaves as $\mathcal V^2/(2E_c)+O(E_c^{-3})$.
\end{theorem}
\begin{proof}
For $|E|>\mu$, diagonalize the timelike local generator by a boost of rapidity $\vartheta=\artanh(m/|E|)$; the choice of sign at negative energy does not affect its total variation. In that basis the local diagonal generator is anti-Hermitian, and the derivative of the boost contributes a Hermitian term of norm $|\vartheta'|/2$. The endpoints are the free frames, and the transfer-norm argument of \eqref{eq:major}, which remains valid for jumps through the finite boost factors, gives $T\ge\sech^2(\operatorname{TV}\vartheta/2)$. This is the variable-basis construction of scattering bounds in the spirit of \cite{Visser1999,BoonsermVisser2008,BoonsermVisser2010}. Since $\operatorname{TV}\vartheta\le\mathcal V|E|/(E^2-\mu^2)$ and $2\ln\cosh y\le y^2$, the two unobserved tails total at most
\[
 \frac{\mathcal V^2}{2}\int_{E_c}^\infty\frac{E^2}{(E^2-\mu^2)^2}\dd E=\epsilon_{\rm tail}.
\]
On the measured band the pointwise data inequalities bound the integrand, and the scalar trace identity together with the nonnegativity of the omitted opacity completes the proof.
\end{proof}
The error bound is deterministic and uniform over the measured band. Discrete data require a separate interpolation or quadrature enclosure, and if $\widetilde T-\delta\le0$ on a set of positive measure, the data alone give no finite upper bound on the logarithm there; the known mass floor may then be used instead, provided its integral norm is independently available. Additional scalar potentials or phase gradients of a complex mass require their own calibrated tail bounds. In physical units the central quantity is $(\pi/\hbar v)\int m^2\dd x$, and the dimensionless ratio $m/E_c$ and the energy units of $\mathcal V$ must be consistent.

The constant-mass slab \eqref{eq:slab} gives a concrete test. Choose $m=1$, $L=1.5$ and $V=0$. The trace identity applies by approximation, since the rectangle has finite variation, and gives $\pi\int m^2=1.5\pi=4.712389$. To illustrate Theorem~\ref{th:data}, use synthetic central data $\widetilde T=T$, allow a deterministic error $\delta=10^{-3}$, and supply $\mu=1$ and $\mathcal V=2$. Numerical quadrature of \eqref{eq:data}, checked by an independent repetition, gives the following values, rounded for display rather than by interval arithmetic:
\begin{center}
\begin{tabular}{rrrr}\toprule
$E_c$ & $I_{\rm low}$ & $I_{\rm up}$ & $\epsilon_{\rm tail}$\\\midrule
4 & 4.459973 & 5.016828 & 0.522079\\
8 & 4.567244 & 4.870314 & 0.252641\\
16 & 4.612448 & 4.817699 & 0.125327\\\bottomrule
\end{tabular}
\end{center}
The exact value lies in each enclosure. The high-energy tail decreases, but at fixed pointwise error the uncertainty from the measured integrand need not decrease as the band is enlarged. In this example the enclosure shrinks over the three bands shown, but it is not claimed to shrink indefinitely for nonzero $\delta$.

The scalar estimate needs no phase, but it does not recover the directional structure of a matrix resource. When calibrated complex amplitudes are available, the operator identity of Chapter~\ref{ch:spectral-resources} gives a different enclosure.
\begin{proposition}\label{cor:matrixdata}
Suppose independent calibration supplies $A_0\ge\int\|C\|\dd x$ and $V_0\ge\int\|C'\|\dd x$, with $C$ extended by zero and, for piecewise smooth profiles, $\int\|C'\|$ read as the total variation in operator norm. For $E_c>0$ define
\[
 \mathcal M_{E_c}=\int_{-E_c}^{E_c}
 \big[r^\dagger r+(I-\mathcal A)^\dagger(I-\mathcal A)\big]\dd E,
 \qquad
 \Delta_c=\frac{V_0^2 e^{2A_0}[1+(e^{A_0}-1)^2]}{2E_c}.
\]
Then the complete matrix, not just its trace, satisfies
\begin{equation}\label{eq:matrixdata}
 \mathcal M_{E_c}\preceq\pi\mathcal M\preceq\mathcal M_{E_c}+\Delta_c I.
\end{equation}
With uniform deterministic operator-norm errors $\|\widetilde r-r\|\le\delta_r$ and $\|\widetilde{\mathcal A}-\mathcal A\|\le\delta_t$ in the calibrated band, the same enclosure holds with the computed $\widetilde{\mathcal M}_{E_c}$ in place of $\mathcal M_{E_c}$, an additional $-\epsilon_c I$ on the lower side and $+\epsilon_c I$ on the upper side, where
\[
 \epsilon_c=2E_c[(2+\delta_r)\delta_r+(4+\delta_t)\delta_t].
\]
If the flux-conserving model is independently established, one may instead use $2\int_{-E_c}^{E_c}(I-\Real\widetilde{\mathcal A})\dd E$ alone in place of the computed quadratic integral, with $\epsilon_c=4E_c\delta_t$.
\end{proposition}
\begin{proof}
In the terminal Riccati equation of the gauged problem, integration by parts of the linear term bounds its norm by $V_0/(2|E|)$ for real $E\ne0$, because $\|C(x)\|$ is at most the variation to its left, by the zero extension, and the remaining variation lies to its right; the estimate includes jumps. Contractivity, $\|F\|\le1$, bounds the quadratic term by $\int_x^L\|C\|\|F\|\dd s$, and the backward Gronwall inequality gives
\[
 \|F(x)\|\le\frac{V_0}{2|E|}\exp\left(\int_x^L\|C(s)\|\dd s\right).
\]
In particular $r=F(0)$ and $\|r\|\le V_0 e^{A_0}/(2|E|)$. The forward block with the free phase removed starts at $I$ and evolves with generator $-iC^\dagger F$, whose integrated norm is bounded both by $A_0$ and, by the preceding estimate and direct integration of the exponential, by $V_0(e^{A_0}-1)/(2|E|)$. The ordered exponential therefore obeys
\[
 \|I-\mathcal A\|\le\frac{V_0e^{A_0}(e^{A_0}-1)}{2|E|}.
\]
Integrating the sum of the two squared norm estimates over $|E|>E_c$ yields $\Delta_c$, so the omitted operator in \eqref{eq:extinction}, which is positive, is bounded above by $\Delta_c I$. For noisy data, expand the difference of the two quadratic forms and use $\|r\|\le1$ and $\|I-\mathcal A\|\le2$; the alternative linear estimate uses the pointwise optical identity and $\|\Real(\widetilde{\mathcal A}-\mathcal A)\|\le\delta_t$. This proves the stated enclosures.
\end{proof}
The tail is conservative, but it needs no commutativity assumption, no reconstruction of individual resonances and no reduction to a scalar mass. It involves the variation of the \emph{gauged} mass $C$, which includes the same-direction reference evolution, not merely the variation of the ungauged mass. This is a matrix counterpart of the preceding scalar opacity certificate with different measured data: phase-aligned amplitudes rather than probabilities alone. Discrete sampling, uncertain reference dynamics and energy-dependent effective Hamiltonians require separate error control.

The three-channel slab example of Chapter~\ref{ch:spectral-resources} also tests the matrix enclosure. At $E_c=400$ the independently calibrated values are $A_0=0.539113$, $V_0=1.189748$ and $\Delta_c=0.0078561$, and the numerical eigenvalues of the omitted matrix, approximately $0.00010779$, $0.00019429$ and $0.00051722$, all lie within the enclosure. The tail value was recomputed independently from the rounded inputs; the eigenvalues of the omitted matrix are floating-point checks, not interval certificates.

The same constants give bounds without any measurement of the phase of the outgoing amplitude, provided the full input Gram matrix $G=t^\dagger t$ of Section~\ref{sec:spectral-invariants} is measured in a common calibrated basis. A preparation $u$ yields the inclusive probability $u^\dagger Gu$, and polarization of this quadratic form, using basis states and their coherent superpositions, determines $G$. The transmission eigenvalues alone, or the probabilities for a fixed orthonormal basis alone, need not determine it. For instance, take two equal-speed uncoupled channels with $C=\operatorname{diag}(c(x),0)$ and rotate the incoming basis by a constant unitary $U$. The gauged mass $CU$ has $G=U^\dagger\operatorname{diag}(T,1)U$ and $\mathcal M=U^\dagger\operatorname{diag}(\int |c|^2,0)U$. Real rotations by the angles $\pi/4$ and $-\pi/4$ give identical transmission eigenvalues and identical diagonal entries of $G$ at every energy, but opposite off-diagonal entries of the material matrix. This nonidentifiability arises from fixing the preparations; it is not a limitation of the polarization identity.

Put $b=V_0e^{A_0}/2$, as in the preceding proof. For these phase-insensitive Gram-matrix data, let
\[
 \mathcal R_c=\int_{-E_c}^{E_c}(I-G)\dd E,\qquad
 \delta_c=\int_{-E_c}^{E_c}[-\ln\det G-\tr(I-G)]\dd E.
\]
By \eqref{eq:trace} and \eqref{eq:extinction}, the all-energy difference $\pi\mathcal M-\int (I-G)$ is positive and has trace $\int[-\ln\det G-\tr(I-G)]$, so at full bandwidth it is bounded by its trace times $I$. At finite bandwidth use $-\ln\det G\le Nb^2/[E^2(1-b^2/E_c^2)]$ for $|E|>E_c>b$. The same positivity and trace argument gives
\begin{equation}\label{eq:finiteG}
 \mathcal R_c\preceq\pi\mathcal M\preceq\mathcal R_c+
 \left[\delta_c+\frac{2Nb^2}{E_c(1-b^2/E_c^2)}\right]I.
\end{equation}
At weak reflection, $I-G\preceq\epsilon_0 I<I$, the scalar logarithm inequality bounds the all-energy slack by $[2(1-\epsilon_0)]^{-1}\int\tr(I-G)^2\dd E$, which is quadratic in the reflection probabilities. If two data sets have $X(E)=G_1(E)^{-1/2}G_2(E)G_1(E)^{-1/2}$, $\|\ln X(E)\|_{\op}\le\epsilon$ on the band and the same tail bound $b$, the matrix comparison of Corollary~\ref{th:maj} in Chapter~\ref{ch:spectral-resources} gives
\begin{equation*}
 \|\mathcal M_1-\mathcal M_2\|_{\op}\le\frac1\pi\left(2E_c\epsilon+\frac{2b^2}{E_c(1-b^2/E_c^2)}\right).
\end{equation*}
Indeed, outside the band each $G_i$ lies between $(1-b^2/E^2)I$ and $I$, which bounds the relative logarithms by $-\ln(1-b^2/E^2)$. In the small-error limit one may choose $E_c=b/\sqrt\epsilon$ (for $b>0$), which gives an upper bound asymptotic to $4b\sqrt\epsilon/\pi$. These deterministic enclosures require continuous band readings (or an independently certified interpolation error), the reference and spectral assumptions of the identities of Chapter~\ref{ch:spectral-resources}, and an independent calibration of regularity. Section~\ref{sec:multiscale} shows why the last requirement is essential.

The finite-band bounds suggest optimizing the bandwidth itself, and at a fixed second spectral moment the resulting deterministic recovery rate is sharp. We now quantify the effect of spatial regularity. All rates in this and the following section concern scalar gauged masses in $H^1_0(0,L)$ with the fixed budget $\mathscr J\le J_*$ of \eqref{eq:moment}, where $J_*>0$ and $L>0$; smooth compactly supported examples suffice for the lower bounds, and the measurement errors are deterministic and uniform. The two-model lower bounds and the recovery upper bounds use the classical framework of optimal recovery and moduli of continuity \cite{MicchelliRivlin1977,Donoho1994}; the rates concern the particular Dirac mass functional. Recovery means estimating $\mathcal C=\int|C|^2$ for arbitrary members of the class, and detection means distinguishing a nonzero mass from the massless reference. Detection is weaker than pairwise recovery and is treated separately.

\begin{theorem}\label{th:rate}
Suppose an observer may choose a spectral band and receives logarithmic transmission data $\widetilde\B$ with $|\widetilde\B-\B|\le\epsilon$ on that band. The worst-case minimax error in recovering $\mathcal C$ is of order $\epsilon^{2/3}$ as $\epsilon\downarrow0$, with constants depending on $L,J_*$. The lower bound holds even if uniform-error data are supplied over the entire real line.
\end{theorem}
\begin{proof}
For the upper bound, integrate the data over $[-E_c,E_c]$ and divide by $\pi$. The error is at most
\[
 \frac{2E_c\epsilon}{\pi}+\frac{J_*}{4E_c^2}.
\]
The first term comes from the uniform data error and the second from \eqref{eq:moment}. Choosing $E_c=(\pi J_*/4\epsilon)^{1/3}$ gives $3(J_*/4)^{1/3}(\epsilon/\pi)^{2/3}$.

For the lower bound, fix a real nonzero $f\in C_c^\infty(0,L)$, rescaled so that $4\int x^2 f^2<J_*/2$, and take $C_\Omega=\Omega^{-1}f(x)e^{-i\Omega x^2}$ for large $\Omega$. Then $\mathcal C_\Omega=\Omega^{-2}\|f\|_2^2$, $\int|C_\Omega'|^2=\Omega^{-2}\|f'\|_2^2+4\int x^2 f^2$, and the quartic term is $O(\Omega^{-4})$, so all sufficiently large $\Omega$ lie in the class. In the interaction transfer the first-order off-diagonal term is proportional to $\Omega^{-1}\int f(x)e^{i(2Ex-\Omega x^2)}\dd x$, which the second-derivative van der Corput estimate \cite{Stein1993} bounds by $K\Omega^{-3/2}$ uniformly in real $E$. Because the generator is off-diagonal, the higher off-diagonal terms of the absolutely convergent ordered exponential have odd degree at least three, with total norm $O(\Omega^{-3})$ uniformly in $E$. By flux conservation, $\B=\ln(1+|U_{21}|^2)$ on the real axis in this scalar convention, so $0\le\B_\Omega(E)\le K'\Omega^{-3}$ for all real $E$. Choose $\Omega$ proportional to $\epsilon^{-1/3}$, so that zero data are consistent, within the error tolerance, with both the free model and $C_\Omega$. Any estimator takes the same value on these data and errs by at least $\mathcal C_\Omega/2$ on one of the two models. This proves the minimax lower bound, including for protocols that choose their bandwidth adaptively.
\end{proof}

The matching bounds concern the integral functional under the stated regularity and uniform-error assumptions. Because the mass norm is uniformly bounded in this class, a uniform absolute error in $T$ that is small compared with its positive floor is equivalent, up to constants, to a logarithmic error. The lower bound uses a rotating complex mass and is not restricted to nonnegative real masses. The oscillatory construction is related to classical chirped gratings, but its role here is a two-model lower bound for deterministic recovery, not a design rule for gratings.

\medskip
\noindent\textit{A finite-resolution guarantee with a linewidth prior.}

For a calibrated scalar rational all-pass model with group delay $\tau(\omega)=\tau_0+\sum_{j=1}^N 2\gamma_j/[(\omega-\omega_j)^2+\gamma_j^2]$, $\tau_0\ge0$, $\gamma_j\ge\gamma_*>0$, direct differentiation gives $\tau\le M:=\tau_0+2N/\gamma_*$ and $|\tau'|\le\tau/\gamma_*$. Hence between adjacent frequency samples of spacing $h$, principal phase-difference unwrapping is unique if $Mh+4\epsilon_\phi<2\pi$ when each phase error has absolute value at most $\epsilon_\phi$: the true nonnegative increment lies in $[0,Mh]$, while all possible unwrapped increments compatible with the errors lie in an interval of length less than $2\pi$. Here the monotonic phase sign is used; without it one instead requires $Mh+2\epsilon_\phi<\pi$ for the usual symmetric principal-branch rule. If $\bar\tau$ is the true average delay on a bin centered at $\omega_0$, log-Lipschitz control yields, with $g=h/(2\gamma_*)$,
\[
 \frac{g}{e^g-1}\bar\tau\le\tau(\omega_0)
 \le\frac{g}{1-e^{-g}}\bar\tau.
\]
Indeed integrate $e^{-|\omega-\omega_0|/\gamma_*}\tau(\omega_0)\le\tau(\omega)\le e^{|\omega-\omega_0|/\gamma_*}\tau(\omega_0)$. Measurement error in the bin-averaged delay is at most $2\epsilon_\phi/h$ after correct unwrapping. These are elementary consequences of the all-pass model, retained as explicit conditions for applying the finite-inference framework; they are not a protocol for arbitrary lossy or dispersive multiports.

\section{Multiscale Separation and Nonidentifiability}\label{sec:multiscale}
The estimates above trade measurement bandwidth against independently calibrated regularity. Their hypotheses are substantive: a peak bound alone cannot prevent a material from placing its response outside the observed band. We first construct such spectra explicitly and then compare the information contained in probability measurements with that in phase-sensitive measurements.

Spatial harmonics and Bragg resonances are classical \cite{Erdogan1997,GoodmanWeinsteinHolmes2001}, and scattering homogenization for highly oscillatory Schr\"odinger potentials is treated in \cite{DucheneVukicevicWeinstein2014,DucheneWeinstein2011}. The result below combines local averaging with the positivity of the Dirac trace resources to identify translated nonlinear spectral profiles, and their total masses, in a global $L^1$ decomposition. We work in the gauged equation of Section~\ref{sec:spectral-invariants}, so the coefficients below are gauged masses. Let $\mathcal K$ be a finite set of integers and
\[
 C_n(x)=\sum_{k\in\mathcal K}C_k(x)e^{-2\pi iknx/L},\qquad E_{k,n}=\pi kn/L,
\]
with bounded piecewise smooth matrix envelopes. Write $\B_n,\mathcal X_n$ for the logarithmic and operator spectra of $C_n$, and $\B_k,\mathcal X_k$ for those of the single envelope $C_k$, all with the same end-face conventions and the free forward reference.

\begin{theorem}\label{th:multiscale}
For every $k\in\mathcal K$ the functions $\B_n(E_{k,n}+e)$ and $\mathcal X_n(E_{k,n}+e)$ converge, locally uniformly in $e$, to $\B_k(e)$ and $\mathcal X_k(e)$, respectively. In addition,
\begin{align}
 \int_{\mathbb R}\left|\B_n(E)-\sum_k\B_k(E-E_{k,n})\right|\dd E&\longrightarrow0,\notag\\
 \int_{\mathbb R}\left\|\mathcal X_n(E)-\sum_k\mathcal X_k(E-E_{k,n})\right\|_{S_1}\dd E&\longrightarrow0.\label{eq:L1mat}
\end{align}
In the scaled energy variable $E/n$, the associated finite positive scalar and matrix measures converge weakly to the discrete measures with atoms at $\pi k/L$ and weights $\pi\int\|C_k\|_{\Frob}^2\dd x$ and $\pi\int C_k^\dagger C_k\dd x$, respectively.
\end{theorem}
\begin{proof}
In the interaction representation relative to the free diagonal propagation, the lower coupling is $i e^{2iEx}C_n(x)$ and the upper one is its Hermitian adjoint. At $E=E_{k,n}+e$ the resonant term is $ie^{2iex}C_k(x)$, and every other term carries a rapidly oscillating factor; integration by parts on the finitely many smooth pieces shows that their indefinite integrals are $O(n^{-1})$, uniformly in $x$ and in bounded $e$. All generators have a uniform $L^1$ bound. Variation of constants, with integration by parts of the oscillatory primitives against the bounded propagator and its derivative, gives uniform convergence of the interaction transfer on $[0,L]$; this elementary averaging argument does not require the matrices to commute. Since the inverses of the scattering blocks are uniformly bounded on the real axis, the calibrated transmission matrices and reflection blocks converge in the interaction convention, without the phase for incidence from the right, and the calibrated forward amplitude removes the factor $e^{iEL}$. This proves the local convergence of $\B$ and $\mathcal X$.

By the Riemann--Lebesgue lemma the total squared budget tends to $\sum_k\int\|C_k\|_{\Frob}^2$; apply \eqref{eq:trace} and \eqref{eq:extinction} to the positive logarithmic and matrix spectra. For fixed $R>0$ the windows $|E-E_{k,n}|\le R$ are disjoint for large $n$. On each window, local convergence makes the difference from the corresponding envelope tend to zero in $L^1$, and the tails of the other translated envelopes tend to zero there. Outside the union of the windows, the total trace integral of the positive spectrum tends to the sum of the envelope tails outside $[-R,R]$. Since the trace norm of a positive matrix is its trace, the same control applies to \eqref{eq:L1mat}, and letting $R\to\infty$ proves both statements. The assertion for scaled measures follows by applying bounded continuous test functions to the translated integrable spectra and using the two $L^1$ estimates.
\end{proof}

The result also applies to a bounded piecewise smooth periodic profile $C_n(x)=h(nx/L)$ on $[0,L]$ with Fourier coefficients $C_k$, even though the number of harmonics need not be finite. In the rotating frame for a fixed integer $k$, the zero-mean part of $h(y)e^{2\pi iky}$ has a bounded periodic primitive, and integration by parts proves the same local averaging for each fixed $k$. The total squared resource is exactly $L\int_0^1\|h(y)\|_{\Frob}^2\dd y=L\sum_k\|C_k\|_{\Frob}^2$ by Parseval. The disjoint-window proof above, applied first to a finite subset of harmonics and then to an increasing family of subsets, yields the countable $L^1$ conclusions, since the sum of the omitted envelope trace norms is controlled by the omitted Fourier energy. This avoids any need for uniform local averaging estimates as $|k|\to\infty$.

For a real square wave alternating between $+m$ and $-m$ in each period, $C_0=0$, and $|C_k|=2m/(\pi |k|)$ for odd $k$ and zero otherwise. The pair of peaks at $\pm k$ carries the fraction $8/(\pi^2 k^2)$ of the total resource, so the first pair carries $81.06\%$ and the rest lies in higher harmonics. In particular, no nonvanishing fraction remains in a fixed central band as $n\to\infty$. The shape in each translated window is the full scattering spectrum of its constant envelope, not its first Born approximation.

\begin{corollary}\label{cor:hidden}
On the class $\|C\|_{\op}\le m_*$, $\operatorname{supp} C\subset[0,L]$ with no uniform spatial regularity bound, no reconstruction of $\int C^\dagger C$ from a fixed finite band of full complex scattering data is uniformly stable. This remains true for scalar real nonnegative masses.
\end{corollary}
\begin{proof}
In the alternating $\pm m$ example the central limiting transfer is free, while $\int|C_n|^2=m^2L$ for every $n$; by the convergence of the interaction transfer, the full scattering matrix converges on every fixed band, where the free phase is fixed. For nonnegative masses alternating between $0$ and $m$, the limiting model is the constant mass $m/2$, with squared integral $m^2L/4$, whereas every microstructured profile has integral $m^2L/2$. Any uniform modulus of continuity of the desired integral in the band data would therefore lead to a contradiction. Equivalently, the finite-band averaging here follows directly from the Lie--Trotter product formula \cite{Trotter1959}.
\end{proof}
The corollary is a statement about stability; it does not assert that exact analytic data on an open interval never determine the full-axis data. The microscopic sequence violates every uniform bound on the total variation or the second moment, so it does not contradict \eqref{eq:finiteG}. A bound on the material mass alone cannot replace a bound on its spatial variation.

The microstructure calculation in Table~\ref{tab:micro} uses the exact slab transfer
\[
 U(E,m,\ell)=\cosh(\ell\sqrt{m^2-E^2})I+\frac{\sinh(\ell\sqrt{m^2-E^2})}{\sqrt{m^2-E^2}}(iE\tau_3+m\tau_2).
\]
For $n$ periods of alternating $\pm1$ on $[0,1]$ the transfer is
\[
 [U(E,-1,1/(2n))U(E,1,1/(2n))]^n ,
\]
and the log loss of the complete product is $\ln(1+|U_{21}|^2)$. The full integral is exactly $\pi$, while the sampled finite-band integral tends to zero as predicted; the product is noncommuting even though the scalar mass is real. The clock in the last column is exact at $E=0$, and the band integral uses composite Simpson quadrature with spacing $10^{-3}$. An independent repetition with the exact slab matrices reproduces these values; they are a floating-point illustration, not a certified continuum integral.
\begin{table}[htbp]
 \centering
 \caption{Alternating unit mass: fixed spectral window $[-10,10]$. Full integral $\pi$ for every row.}\label{tab:micro}
 \begin{tabular}{rrr}\toprule
 Periods $n$ & Band integral of $\B$ & $\tau_g(0)-1$\\\midrule
 1 & 2.85775802 & 0.17520119\\
 4 & 0.24314131 & 0.01044927\\
 16 & 0.00950618 & 0.00065117\\
 64 & 0.00058320 & 0.00004069\\
 256 & 0.00003641 & 0.00000254\\
 \bottomrule\end{tabular}
\end{table}

We return to the scalar class $\mathscr J\le J_*$ of the previous section. With the same regularity calibration but a fixed bandwidth, the information content of the measurement protocol becomes decisive.

\begin{theorem}\label{th:fixedprob}
For any fixed $E_c>0$, the scalar probability data on $[-E_c,E_c]$ admit no uniform H\"older detection bound for $\mathcal C$ under the same regularity constraint. That is, for no $\alpha>0$ is there a constant $K$ such that $\mathcal C\le K\sup_{|E|\le E_c}|1-T(E)|^\alpha$ on the class.
\end{theorem}
\begin{proof}
Let $C_\Omega=\Omega^{-1}f(x)e^{-2i\Omega x}$ with $f\in C_c^\infty(0,L)$ small enough that $4\|f\|_2^2<J_*$. Its squared resource is $\Omega^{-2}\|f\|_2^2$, and its derivative budget is bounded. A constant-rate directional phase transformation, or the interaction representation, gives exactly $T_{C_\Omega}(E)=T_{f/\Omega}(E-\Omega)$. For smooth compactly supported scalar potentials the reflection coefficient decays at high energy to arbitrary algebraic order, and the estimate can be made uniform for $af$ with $0\le a\le1$. To see this, expand the Riccati equation in powers of $z^{-1}$ using its differential form $F'=iC-2izF+iFC^\dagger F$. The recursive coefficients are polynomials in $C$ and its derivatives, supported strictly inside the interval; truncating at any order and comparing the terminal-value integral equations leaves a residual that is arbitrarily small in inverse powers of $|E|$, and the backward Gronwall inequality bounds the error uniformly by a constant depending on finitely many derivative norms of $f$. Since all formal coefficients vanish at $x=0$, $F(0)=O(|E|^{-p})$ for each $p$. This is the familiar reflection asymptotics for smooth potentials in one-dimensional inverse scattering \cite{FaddeevTakhtajan1987,Zhou1998,KorotyaevMokeev2023}; for the related Schr\"odinger inverse problem see \cite{DeiftTrubowitz1979}. For the translated spectrum on a fixed band, $1-T=O(\Omega^{-p})$ for every $p$, whereas the squared resource decreases only as $\Omega^{-2}$, so any proposed positive exponent is contradicted by choosing $p$ large enough.
\end{proof}

A different measurement protocol strengthens the detection result. In contrast with Theorem~\ref{th:fixedprob}, assume that the full normalized forward amplitude is compared with the free amplitude on $[-a,a]$ for a fixed $a>0$. The following argument avoids both numerical differentiation of a noisy phase and analytic continuation of the full transfer matrix; it uses the positivity of the logarithmic loss away from the band.

\begin{theorem}\label{th:coherent}
On the class $\mathscr J\le J_*$, the largest squared mass consistent with
\[
 \sup_{|E|\le a}|\mathcal A(E)-1|\le\epsilon
\]
is of order $\sqrt\epsilon$ as $\epsilon\downarrow0$ (constants may depend on $a,L,J_*$). The upper bound holds for complex mass; the matching lower bound can be realized by smooth real zero-average masses. The lower bound still holds if the entire complex two-port scattering matrix is measured on the fixed band.
\end{theorem}
\begin{proof}
Use the standard minimum-phase logarithmic dispersion relation \cite{Bode1945,Lenz1998,Poladian1997}:
\begin{equation}\label{eq:disp}
 \ln\mathcal A(z)=\frac{i}{2\pi}\int_{\mathbb R}\frac{\B(s)}{s-z}\dd s,\qquad\Imag z>0.
\end{equation}
The real part is the Poisson extension of $-\B/2$, and the high-energy normalization fixes the imaginary constant. For $\epsilon<1/2$ we have $0\le\B\le K\epsilon$ on the band and a continuous phase lift $\phi=\arg\mathcal A$ with $|\phi-2\pi n_0|\le K\epsilon$ for one constant integer $n_0$. Choose a smooth odd real function $g$, supported in $(-a/2,a/2)$, with $g(E)\ge0$ for $E>0$ and not identically zero. Testing the boundary imaginary part of \eqref{eq:disp} against $g$ gives
\[
 2\pi\int g(E)\phi(E)\dd E=\int_{\mathbb R}\B(s)K_g(s)\dd s,
 \qquad K_g(s)=\operatorname{PV}\int\frac{g(E)}{s-E}\dd E .
\]
The constant phase drops out by oddness, and the Hilbert transform of the smooth compactly supported test function is bounded. For $|s|\ge a$, pairing $E$ with $-E$ gives
\[
 K_g(s)=\int_0^{a/2}\frac{2E g(E)}{s^2-E^2}\dd E\ge\frac{c_g}{s^2},\qquad c_g=2\int_0^{a/2}E g(E)\dd E>0.
\]
The contribution of $|s|\le a$ is bounded by $K\epsilon$, as is the left side, so positivity of $\B$ gives $\int_{|s|>a}\B(s)/s^2\dd s\le K_a\epsilon$. The Cauchy--Schwarz inequality and \eqref{eq:moment} then imply
\[
 \int_{|s|>a}\B(s)\dd s\le\left(\int s^2\B\dd s\int_{|s|>a}\B/s^2\dd s\right)^{1/2}\le K_{a,J_*}\sqrt\epsilon.
\]
Adding the integral over the measured band proves $\mathcal C\le K\sqrt\epsilon$. The positivity argument concerns detection against the reference; the difference of two general loss spectra is signed.

For sharpness take a real $f\in C_c^\infty(0,L)$, $q_k=k^{-2}f(x)\sin(kx)$ and $C_k=q_k'$, rescaling $f$ so that the second-moment budget is satisfied. Direct differentiation and averaging give $\int|C_k|^2\sim\|f\|_2^2/(2k^2)$ and $\int|C_k'|^2\to\|f\|_2^2/2$, and $C_k$ has zero average. In the scalar equation $\psi'=(iE\tau_3+C_k\tau_2)\psi$ put $\psi=e^{q_k\tau_2}\chi$; the transformation is the identity at both faces, and
\[
 \chi'=iE e^{-q_k\tau_2}\tau_3 e^{q_k\tau_2}\chi.
\]
Relative to the free evolution, the perturbation consists of a term linear in $q_k$, with smooth coefficients uniformly bounded on the fixed energy band, plus $O(q_k^2)$. Two integrations by parts, using that the envelope vanishes at the ends, show that the integral of the linear term over $[0,L]$ is $O(k^{-4})$, and the quadratic part is also $O(k^{-4})$. The sum of all higher ordered integrals of the perturbation, whose $L^1$ norm is $O(k^{-2})$, is $O(k^{-4})$ as well. The full end-face transfer and scattering matrices therefore differ from their free counterparts by $O(k^{-4})$, uniformly on the fixed band. Taking $k$ of order $\epsilon^{-1/4}$ gives a nonzero mass budget of order $\sqrt\epsilon$ that is invisible within the amplitude tolerance, which together with the upper bound proves the sharp detection exponent.
\end{proof}
Theorems~\ref{th:fixedprob} and \ref{th:coherent} together show that phase information is not optional. Without a phase-sensitive reference no H\"older detection rate exists; with one, the largest undetected squared mass is of order $\sqrt\epsilon$. In practice, a near-unit transmission measured by intensity alone cannot certify the absence of a coupling; a coherent or heterodyne measurement against an independently calibrated reference is required.

What changes between the two protocols is the available information. Attenuation alone in a fixed band does not control the loss at remote frequencies, whereas a coherent phase comparison tests a positive inverse-square moment of the omitted loss. The estimates concern an ideal all-energy Dirac model with an independently bounded derivative resource; they do not guarantee mass recovery with real instruments, whose band model itself changes at high frequency. In a finite crystal model a high-energy validity cutoff is an additional physical datum. Exact band data, sampling noise, uncertain calibration and statistical estimation are separate inverse problems.

\medskip
\noindent\textit{Phase ambiguity in a strictly passive reciprocal multiport.}

At a fixed calibrated frequency let $S=S^t$ be a complex $n\times n$ matrix with $\norm S_{\rm op}<1$, all entries nonzero. The power record $|S_{ij}|^2$ fixes the moduli but leaves $n(n+1)/2$ local phase variables; simultaneous port-reference rephasing $S\mapsto DSD$, $D$ diagonal unitary, removes $n$ independent local variables (the nonzero diagonal ensures full rank). Thus the local ambiguity modulo this stated gauge has real dimension
\[
 k_{\rm blind}=n(n-1)/2.
\]
Strict contraction is an open condition and therefore adds no local equations to the power fiber. In a gauge-fixed chart with real positive diagonal, one phase for each off-diagonal entry supplies the missing local dimension. The residual discrete sign gauge must be respected in global reconstruction: the doubled phase combinations alone need not separate all sign cycles. More generally, on a specified sparsity pattern the dimension is the number of independent nonzero symmetric entries minus the rank of the unsigned vertex-edge incidence map (a diagonal entry gives twice its vertex phase). This count is local; it does not apply unchanged at saturated singular values or to a unitary matrix. See the related unitary defect problem \cite{TadejZyczkowski2008}.

Given a calibrated phase reference for a nonzero diagonal, two quadratures of the interference $S_{ii}^*S_{ij}$ specify the missing off-diagonal phase. Four settings of a coherent pair, $e_i+e^{i\phi}e_j$ with $\phi=0,\pi/2,\pi,3\pi/2$, recover the real and imaginary parts by opposite-setting differences. Such interferometric characterization is established \cite{RahimiKeshari2013}; the dimension count specifies the number of independent real phase directions for this reciprocal, strictly contractive class, not the number of hardware settings needed by every instrument. If the absolute reference phases are not calibrated, the ambiguity is correspondingly larger.

Even a complete power spectrum at all real frequencies does not determine a phase derivative. Multiplying a reciprocal Schur matrix by a scalar rational inner factor of unit boundary modulus leaves all such powers unchanged; its nonconstant phase changes the calibrated derivative without breaking reciprocity or contractivity. The factor is not a frequency-independent reference rephasing. This is the classical all-pass ambiguity, included only to distinguish finite-record inference from intensity tomography.

\noindent\textit{Reference sharing and a phase-precision budget.}
With calibrated nonzero diagonal entries and locally unwrapped phases, the invariant local off-diagonal phase coordinates can be chosen as $\theta_{ij}=\phi_{ij}-(\phi_{ii}+\phi_{jj})/2$. Suppose independent phase errors have variance $1/x$ on each diagonal and $1/y$ on each off-diagonal phase, where the units absorb a common variance coefficient. For total measurement resource $B=nx+\binom n2 y$ the sum of variances of the invariant coordinates is $\binom n2(1/y+1/(2x))$. Its unique positive minimizer for $n\ge2$ satisfies
\[
 \frac{x}{y}=\frac{\sqrt{n-1}}2.
\]
This follows by differentiation of the strictly convex objective on the budget line. It is an allocation result in a specified independent-noise phase model, not a count of physical detector settings. For correlated errors the covariance is $C\Sigma C^t$, where $C$ is the linear map from raw phases to these coordinates, and the simple ratio need not survive. Zero entries, saturated passivity and discrete phase-gauge cycles require separate treatment. The linear error propagation is standard; the formula specifies the resource cost of sharing the calibrated diagonal reference in the reciprocal multiport chart.

\medskip
\noindent\textit{Arbitrary derivative jets at strictly passive samples.}

The finite-sample obstruction can be made explicit. Work in the disk, obtained by a fixed conformal change of the frequency variable. Reciprocity means transpose symmetry. The matrix Schur interpolation theory of \cite{BolotnikovDym2006,BolotnikovKheifets2008} is the relevant antecedent; the following elementary construction, a strict-data instance of that theory, isolates the measurement consequence.

\begin{proposition}\label{sx:th:jets}
Let $\zeta_1,\ldots,\zeta_m$ be distinct unit-circle points, and prescribe symmetric complex matrices $S_{j,r}$ for $0\le r\le k_j$ with $\max_j\norm{S_{j,0}}_{\rm op}<1$. There exists a rational symmetric matrix $S(z)$ analytic on a neighborhood of the closed disk, strictly contractive there on the disk, with $S^{(r)}(\zeta_j)=S_{j,r}$ for all the specified jets.
\end{proposition}
\begin{proof}
Let $L_j$ be polynomials equal to one at $\zeta_j$ and vanishing to order at least $k_i+1$ at every other node. Define $p_{j,\epsilon}(z)=\epsilon/(1-(1-\epsilon)\bar\zeta_j z)$. It equals one at its node, is bounded by one on the disk and tends uniformly to zero outside any fixed neighborhood of that node. Since $L_j$ is continuous and equals one there, $\limsup_{\epsilon\downarrow0}\sup_{|z|\le1}\sum_j|p_{j,\epsilon}L_j|\le1$. Thus $\sum_j S_{j,0}p_{j,\epsilon}L_j$ interpolates the values with a uniform strict margin. Correct the remaining derivatives sequentially in increasing order at each node. For a correction of order $r\ge1$ use a constant symmetric coefficient times
\[
 \frac{(z-\zeta_j)^r}{r!}p_{j,\delta}(z)^r L_j(z).
\]
This has $r$th derivative one at the node, lower derivatives zero, and all prescribed jets zero at other nodes. The bound $|(z-\zeta_j)p_{j,\delta}(z)|\le2\delta$ follows by writing $1-\bar\zeta_jz=[1-(1-\delta)\bar\zeta_jz]-\delta\bar\zeta_jz$. Each residual derivative is finite at its correction step; choose $\delta$ small enough to use only a prescribed fraction of the remaining norm margin. There are finitely many corrections, all rational, and no pole in the closed disk. Transpose symmetry is preserved by each step.
\end{proof}
Thus even exact complex measurements of $S$ at finitely many frequencies give no upper bound on its derivatives at those frequencies, in the strictly contractive reciprocal rational-response class unless a further prior is imposed. The assertion concerns abstract passive transfer functions, not fixed-volume local Maxwell realizations. It also does not assert a fixed McMillan degree independent of the interpolation orders, small pole proximity, or robustness under instrument quantization. A physical real-time conjugation constraint can be included when the nodes and jets obey the corresponding conjugation symmetry, by averaging with the conjugated reflection.

For saturated data, general boundary Schur interpolation is more restrictive; a positive Pick certificate cannot simply be replaced by its singular limit without checking the exact interpolation conditions. On arcs where a matrix positive-real function has zero Hermitian boundary part and its representing positive measure is separated from the interpolation nodes, finite atomic matching of prescribed derivatives follows from matrix-valued Richter--Tchakaloff quadrature on the corresponding finite-dimensional kernel span \cite{MadlerSchmudgen2024}. This is a consequence of established moment theory, not a new general rationalization theorem for locally analytic data with continuous spectral density at the nodes. No unrestricted high-order saturated rationalization or minimal state dimension is asserted here.

The construction in Proposition~\ref{sx:th:jets} also gives an explicit finite rational degree allowance: using independent pole parameters for each correction, a common scalar denominator has degree at most $\sum_j[1+k_j(k_j+1)/2]$. Polynomial factors in the numerators must also be counted for state-space realization, and this is not a minimum McMillan degree. The strict norm margin permits sufficiently small coefficient perturbations with uniform control on the closed disk, but exact interpolation after rounding requires checking the linear jet equations again. Saturated high-order interpolation cannot be justified by this margin argument. In particular no general claim of exact finite rational realization of every locally analytic passive boundary jet is made; separated atoms and genuinely continuous boundary spectra require different moment treatment, as already stated above.

\section{Joint Inverse Problems and Critical Resource Concentration}\label{sec:joint-inverse}
Finite-band measurements constrain the response of an existing device. A complementary inverse question arises when the record itself is prescribed as a design target. At transparency the full two-sided residence matrix contains information absent from the transmission eigenvalues and from the unordered proper delays. The path geometry and converse lift of Chapter~\ref{ch:optimal-times}, together with the complete-record realization theorem of Chapter~\ref{ch:calibrated-realizability}, turn this into a constrained moment problem. That theorem supplies feasibility at a fixed peak cap, whereas the present section minimizes the squared coupling integral for prescribed joint moments. The weak and critical limits obtained here must therefore not be read as convex characterizations of the full feasible set at finite strength. We begin with necessary conditions at finite resource, identify the regular weak-response limit, and then examine the singular boundary at which the usual small-resource scaling fails.

We return to the equal-speed, all-open, local energy-independent model with independently adjustable same-direction rotations, and set $W=I$. At a completely transmitting reference energy, choose the fixed signature basis so that $K=J$ and $P(0)=P(L)=I$. In the remainder of this section only, $t=x/L$. The dimensionless time and resource are
\[
 B=Q/L=\int_0^1P(t)\dd t,\qquad c=L\mathcal C=\tfrac18\int_0^1\tr[(P^{-1}P_t)^2]\dd t,
 \qquad a=L\|M\|_{L^\infty(\op)}.
\]
All reference phases are fixed and can be matched by the compact gauge. The optimal resources in this section refer to the full $B$, not merely to its trace or its unordered proper-delay spectrum.

Every positive $J$-unitary $P$ has the Cartan block representation
\begin{equation}\label{eq:Z}
 P=\begin{pmatrix}\sqrt{I+ZZ^\dagger}&Z\\Z^\dagger&\sqrt{I+Z^\dagger Z}\end{pmatrix},\qquad
 B=\begin{pmatrix}I+A&H\\H^\dagger&I+D\end{pmatrix}.
\end{equation}
This follows directly from $PJP=J$ and positivity and is standard positive-matrix geometry. In particular $Z(0)=Z(1)=0$ and $H=\int Z$, while $A$ and $D$ are the means of the two diagonal increments, with $A,D\succeq0$ and $\tr A=\tr D$. The increments can be put in exact quadratic coordinates by writing
\begin{equation}\label{eq:quadratic}
 Z=X\sqrt{I+X^\dagger X/4},\qquad
 A=\tfrac12\int XX^\dagger,\qquad D=\tfrac12\int X^\dagger X,
 \qquad H=\int X\sqrt{I+X^\dagger X/4}.
\end{equation}
Indeed, $X=\sqrt2\,Z(I+\sqrt{I+Z^\dagger Z})^{-1/2}$, and the identities follow by singular-value calculus. This is a convenient exact change of coordinates for the joint inverse problem, not a new decomposition theorem. Near $Z=0$ the metric resource is $(1+o(1))\tfrac14\int\|Z_t\|_{\Frob}^2$, uniformly for paths that stay near zero, and the same holds in the $X$ coordinates; this follows by differentiating \eqref{eq:Z}, where the two diagonal derivatives are $O(\|Z\|)\|Z_t\|$.

We first derive outer bounds at finite resource. Write $R_*=\min(a,\sqrt c)$ for the largest radial logarithmic norm permitted from the zero endpoints; the speed and squared-length estimates imply $\|\log P(t)\|\le R_*$. Moreover
\[
 \int_0^1\|Z_t\|_{\Frob}^2\dd t\le4\cosh^2R_*\,c.
\]
For this, write the tangent as $P_t=P^{1/2}BP^{1/2}$ with $B=B^\dagger$ anticommuting with $J$; its off-diagonal block has Frobenius norm at most $\cosh R_*\|B_{+-}\|_{\Frob}$, because in the Cartan singular basis of $P^{1/2}$ the diagonal blocks have norms $\cosh(R_*/2)$ and the off-diagonal blocks $\sinh(R_*/2)$, and the two products give the bound. Set $s_0=2\tr A+\max(\tr A^2,\tr D^2)$. The exact identity $ZZ^\dagger=2A(t)+A(t)^2$ for the local diagonal increment and the matrix Jensen inequality yield $\int\|Z\|_{\Frob}^2\ge s_0$, and the classical mean-constrained Dirichlet and periodic Wirtinger inequalities \cite{HardyLittlewoodPolya1952} then give
\begin{equation}\label{eq:jointouter}
 c\cosh^2R_*\ge\max\{3\|H\|_{\Frob}^2,\ \pi^2(s_0-\|H\|_{\Frob}^2)\}.
\end{equation}
The first bound follows by testing $Z_t$ against $1/2-t$ and applying the Cauchy--Schwarz inequality; the second uses $Z(0)=Z(1)$ and subtracts the mean. These necessary inequalities constrain the coherent and diagonal time readings jointly.

\begin{theorem}\label{th:weak}
Fix a positive peak cap $a_*$, and matrices $A_2,D_2\succeq0$, $H_1$, with $\tr A_2=\tr D_2$. Consider the exact targets
\begin{equation}\label{eq:target}
 B_\epsilon=\begin{pmatrix}I+\epsilon^2 A_2&\epsilon H_1\\\epsilon H_1^\dagger&I+\epsilon^2D_2\end{pmatrix}.
\end{equation}
They are realizable for all sufficiently small $\epsilon>0$ with this fixed cap precisely when
\begin{equation}\label{eq:strict}
 R_A=2A_2-H_1H_1^\dagger\succeq0,\quad R_D=2D_2-H_1^\dagger H_1\succeq0,\quad
 \ker R_A=\ker A_2,\quad \ker R_D=\ker D_2.
\end{equation}
On this region the least dimensionless squared resource satisfies
\begin{equation}\label{eq:weak}
 \lim_{\epsilon\downarrow0}\frac{c_{\rm req}(B_\epsilon)}{\epsilon^2}
 =\frac14\min\left\{\int_0^1\|z'\|_{\Frob}^2:
 z\in H^1_0,\ \int z=H_1,\ \int zz^\dagger=2A_2,\ \int z^\dagger z=2D_2\right\}.
\end{equation}
Here and below matrix-valued integrals without limits in this section are over $[0,1]$.
\end{theorem}
\begin{proof}
For necessity, note that the fixed cap bounds $P$ and its derivative uniformly. The diagonal increments have total integral $O(\epsilon^2)$, so $\|Z\|_{L^2}=O(\epsilon)$, and the bounded derivative and zero endpoints give $\|Z\|_{L^\infty}=O(\epsilon^{2/3})$. The exact identity for $ZZ^\dagger$ and the mean give $\int(Z-\epsilon H_1)(Z-\epsilon H_1)^\dagger=\epsilon^2R_A+\int A(t)^2$. Hence $R_A\succeq0$ in the limit, and similarly $R_D\succeq0$. If $u\in\ker R_A$ but $H_1^\dagger u\ne0$, the centered row variance is $\int u^\dagger A(t)^2u\le\sup\|A(t)\|\int u^\dagger A(t)u=O(\epsilon^{10/3})$, yet the zero end values and the fixed Lipschitz bound force a variance of at least a constant times $\epsilon^3$ near the ends, a contradiction. If $H_1^\dagger u=0$ for $u$ in this kernel, positivity gives $A_2u=0$, and the reverse inclusion of kernels is automatic. This proves \eqref{eq:strict}, including singular supports.

For sufficiency, restrict rows and columns to the supports of $A_2$ and $D_2$; the discarded rows and columns of $Z$ must vanish by positivity of the local increments. If both supports are zero the target is free, and on nonzero supports the residuals are strictly positive. Choose a smooth zero-endpoint scalar $f$ with mean one and $\int f^2$ arbitrarily close to one. The two matrices $2A_2-(\int f^2)H_1H_1^\dagger$ and $2D_2-(\int f^2)H_1^\dagger H_1$ are positive definite and have the same trace. They are the two partial traces (with a transpose for the column factor) of a positive definite product covariance on the space of rectangular matrices. Factor that covariance into finitely many vectors $\operatorname{vec}(C_j)$ spanning the whole active matrix space. With smooth orthonormal zero-mean functions $\phi_j$ orthogonal to $f$, the path $z=fH_1+\sum_j\phi_jC_j$ satisfies all the leading constraints of \eqref{eq:weak}. Because the vectors span, the derivative of the map $(C_j)\mapsto\sum_j|C_j\rangle\langle C_j|$ is onto the Hermitian matrices, and the map to its two partial traces is onto pairs of Hermitian matrices with equal trace. Varying the coefficient of $f$ gives arbitrary variations of the mean, and the induced changes of the marginals can be canceled by the zero-mean coefficients. The joint moment map therefore has surjective differential once the redundant trace constraint is removed. In the exact coordinates \eqref{eq:quadratic}, set $X=\epsilon z$ and apply the finite-dimensional implicit-function theorem to the two quadratic moments and to $\int z\sqrt{I+\epsilon^2 z^\dagger z/4}$. This gives the exact moments \eqref{eq:target} with smooth bounded derivatives for small $\epsilon$, and the required cap is $O(\epsilon)$.

For the lower limit of the resource, any sequence with bounded $c/\epsilon^2$ has $\|\log P\|_{L^\infty}=O(\epsilon)$ by the metric length bound, so $Z/\epsilon$ is bounded in $H^1_0$ and converges uniformly along a subsequence; the limiting moments and weak lower semicontinuity give the right side of \eqref{eq:weak}. Conversely, smooth regular feasible moment paths of the kind constructed above are dense in energy in the constraint set. To see this, start from any feasible $z$ and mix it slightly towards $fH_1$ at fixed mean, $z_\delta=(1-\delta)z+\delta fH_1$. With $f$ sufficiently close to one in $L^2$, the two moment deficits are strictly positive for small $\delta$, since their first-order parts approach $2\delta R_A$ and $2\delta R_D$, and they have equal trace. One may first approximate $z$ smoothly in $H^1$ at fixed mean, with error $o(\delta)$, preserving the strict deficits. Fill those deficits with a full-rank product covariance in finitely many smooth zero-mean modes orthogonal to all component functions of the mixed path. For a fixed finite set of original component functions such modes can be chosen with uniformly bounded $H^1$ norms as $\delta\to0$: take a finite-dimensional space of smooth zero-mean functions whose dimension exceeds the number of orthogonality constraints plus the required rank, and use an $L^2$-orthonormal basis of the null space; norm equivalence on that fixed space gives the bound, also for varying smooth approximants. The correction has energy norm $O(\sqrt\delta)$, and the resulting paths converge to $z$ in $H^1$ and have surjective moment differential. Applying the exact-coordinate implicit-function argument to each fixed smooth regular approximant and then taking the energy limit proves the matching upper bound, and hence the theorem.
\end{proof}
For $H_1\ne0$, \eqref{eq:weak} is generally a constrained quadratic problem, not a spectral linear program. It nevertheless has a convergent finite-dimensional approximation. Use finite spans of smooth zero-endpoint functions, dense in $H^1_0$ and including functions of nonzero mean, approximate any smooth regular feasible path and the finitely many derivative correction directions in those spans, and restore the constraints with the submersion. The restricted minima then converge to \eqref{eq:weak} by density and the lower variational bound. The argument needs strict feasibility; the critical boundary is treated separately below.

The variational limit has a useful universal scalar relaxation together with an equality criterion. Write $s=2\tr A_2$ and $m=\|H_1\|_{\Frob}^2$. The scalar relaxation, which keeps only the mean and the total norm of the matrix-valued function, has minimum derivative energy $\mathcal E(s,m)$. For $m=0$ it is $4\pi^2s$; for $m>0$ and $s>m$ it is
\[
 \mathcal E(s,m)=\begin{cases}\lambda s+\mu(\lambda)m,&m<s<3m/2,\\4\pi^2(s-m),&s\ge3m/2.\end{cases}
\]
In the first case $h_\lambda$ solves $-h''-\lambda h=\mu(\lambda)$ with zero endpoints and mean one, and $\lambda<4\pi^2$ is determined by $\int h_\lambda^2=s/m$. For $\lambda=k^2>0$, $h_\lambda=[\cos(k(t-1/2))-\cos(k/2)]/[2\sin(k/2)/k-\cos(k/2)]$; for negative $\lambda$ use the hyperbolic version, and at zero $h_0=6t(1-t)$. By the first mean-zero Dirichlet eigenvalue, the quadratic functional $\int(|z'|^2-\lambda|z|^2)$ is strictly convex on the fixed-mean affine space for $\lambda<4\pi^2$, and its minimizer is $h_\lambda H_1$. The squared norm increases strictly with $\lambda$ by the two optimality inequalities, since equality would make the same nonconstant function solve two different equations, and the explicit formulas give the endpoint limits $m$ and $3m/2$. At $\lambda=4\pi^2$ the affine minimizers are $(1-\cos2\pi t)H_1+\sqrt2\sin2\pi t\,C$ for constant $C$, and choosing the norm of the added first mode gives the linear branch. This proves the relaxation, also for a complex matrix regarded as a vector in a Hilbert space. At $s=m>0$ a constant nonzero path would be needed, which the endpoints forbid. In a single scalar channel the relaxed formula solves the joint leading problem. In general, the large-$s$ bound $c_{\rm req}/\epsilon^2\ge\pi^2(s-m)+o(1)$ is asymptotically attained precisely when $2A_2-\tfrac32H_1H_1^\dagger$ and $2D_2-\tfrac32H_1^\dagger H_1$ are positive semidefinite with the same spectrum, in which case they must equal $CC^\dagger$ and $C^\dagger C$; in the first branch, equality requires both full moments of $h_\lambda H_1$. In particular, the minimum over unrestricted diagonal targets at fixed mean is $3\epsilon^2m+o(\epsilon^2)$.

\begin{theorem}\label{th:marginal}
In \eqref{eq:target} take $H_1=0$. Let $\lambda_1<\lambda_2<\cdots$ be the eigenvalues of the Dirichlet energy on scalar functions with zero mean on $[0,1]$. Let $\mathcal P(A_2,D_2)$ be the set of decreasing spectra $r=(r_1,\ldots,r_{N^2})$ of positive matrices on the vectorized matrix space with partial traces $2A_2,2D_2^{\mathsf T}$. Then
\begin{equation}\label{eq:marginal}
 \lim_{\epsilon\downarrow0}\frac{c_{\rm req}}{\epsilon^2}=\frac14\min_{r\in\mathcal P(A_2,D_2)}\sum_k\lambda_k r_k .
\end{equation}
This is a finite linear program over the quantum marginal spectral polytope. If $p=\operatorname{rank}A_2$ and $q=\operatorname{rank}D_2$ are positive, some optimal leading path uses at most $\lfloor\sqrt{p^2+q^2-1}\rfloor$ spatial modes.
\end{theorem}
\begin{proof}
The first modes of the constrained Sturm--Liouville problem are $\phi_1=\sqrt2\sin(2\pi t)$, $\phi_2$ proportional to $\cos(2\xi_1(t-1/2))-\cos\xi_1$, and $\phi_3=\sqrt2\sin(4\pi t)$, with $\lambda_1=4\pi^2$, $\lambda_2=4\xi_1^2$, $\lambda_3=16\pi^2$ and $\tan\xi_1=\xi_1$, $\xi_1\in(\pi,3\pi/2)$. These follow from the even and odd solutions of $-\phi''=\lambda\phi+\text{constant}$ with zero endpoints and zero mean. Expand $z=\sum_k\phi_k C_k$ in an orthonormal eigenbasis. The moment constraints in \eqref{eq:weak} give $\rho=\sum_k|C_k\rangle\langle C_k|$ with the two specified partial traces; here the ket notation denotes vectorized matrices, not a quantum state of the propagating device. For any decomposition of $\rho$, Ky Fan's variational principle \cite{Fan1949} gives $\sum_{k=1}^m\|C_k\|_{\Frob}^2\le\sum_{k=1}^m r_k$, and summation by parts with increasing $\lambda_k$ implies $\sum\lambda_k\|C_k\|^2\ge\sum\lambda_k r_k$. Equality is obtained by assigning the spectral decomposition of $\rho$ to the modes in order of increasing energy. Klyachko's marginal theorem \cite{Klyachko2004,Klyachko2006,Bravyi2004,DaftuarHayden2005,ChristandlMitchison2006} describes precisely these compatible spectra by finite linear inequalities, and local unitary conjugations set the marginal eigenvectors to the prescribed ones. This proves the linear program. The sum of decreasing eigenvalues with increasing weights is concave in $\rho$, being a linear trace term minus nonnegative multiples of Ky Fan sums, so it attains its minimum at an extreme state with the fixed marginals. On the support space, the extreme-rank bound of Parthasarathy \cite{Parthasarathy2005} gives the mode count; see also Rudolph \cite{Rudolph2004} for the characterization of extremal states with fixed marginals. The zero-trace case has zero resource. Theorem~\ref{th:weak} proves the physical upper and lower limits, including singular supports; the quantum marginal theorem itself is, of course, not new.
\end{proof}
A simpler direct recovery sequence exists in the zero-mean case. Compress a leading optimal path to length $1-\eta$ with $\eta=\epsilon^{2/3}$, rescale its amplitude by $(1-\eta)^{-1/2}$ and multiply by $\epsilon$ in the $Z$ coordinates. Since $\sqrt{I+Z Z^\dagger}-I\preceq ZZ^\dagger/2$, the two diagonal deficits are positive, have equal trace and are $O(\epsilon^4)$. On the remaining interval, fill their spectral transport array with separated rank-one signed sine boosts, each with zero mean off-diagonal response. The residual energy is $O(\epsilon^4/\eta^2)=o(\epsilon^2)$ and the peak speed tends to zero, so this also realizes the exact diagonal moments without any regularity assumption.

Spectral mismatch gives further explicit bounds. The largest compatible eigenvalue of a state with fixed marginals is a classical quantum marginal question \cite{Klyachko2004}, and the two-by-two case is the two-qubit compatibility problem of Bravyi \cite{Bravyi2004}. If $a_j$ and $d_j$ are the decreasing spectra of $A_2$ and $D_2$, then $r_1\le2\sum_j\min(a_j,d_j)$, because the contribution of the leading eigenvector has two marginals with the same spectrum, each dominated by the corresponding target marginal. Thus \eqref{eq:marginal} implies
\[
 \liminf c_{\rm req}/\epsilon^2\ge2\pi^2\tr A_2+(\xi_1^2-\pi^2)\sum_j|a_j-d_j|.
\]
For two channels the bound is sharp: if $a_1\ge d_1$, take $C_1=\diag(\sqrt{2d_1},\sqrt{2a_2})$ and $C_2=\sqrt{2(a_1-d_1)}E_{12}$ in marginal eigenbases; interchange the roles if $d_1>a_1$. For one marginal of rank one, $A_2=s|u\rangle\langle u|$, the global covariance must be $|u\rangle\langle u|\otimes 2D_2^{\mathsf T}$ and the exact coefficient is $\tfrac12\sum_j\lambda_jd_j$. More generally a rank-$k$ leading spectral part has marginal ranks at most $kq$ and $kp$, respectively; therefore
\[
 \sum_{j\le k}r_j\le2\min\left(\sum_{i\le kq}a_i,\sum_{i\le kp}d_i\right).
\]
Substituting these bounds into the summation-by-parts objective gives a hierarchy of simple linear lower bounds. For example, $A_2=\diag(1,0,0)$ and $D_2=I_3/3$ give the coefficient $(\lambda_1+\lambda_2+\lambda_3)/6=46.359167\ldots$, whereas the first-mode mismatch bound gives $33.500708\ldots$: different marginal spectra require higher spatial modes even at fixed total residence. For $A_2=D_2=I_N$ the leading coefficient is $2\pi^2N$, attained asymptotically by a diagonal paired construction, $P=\exp(b\sin(2\pi t)\sigma_1\otimes I_N)$ with $I_0(b)=1+\delta$ for $B=(1+\delta)I$, whose energy $N\pi^2b^2/2$ confirms the sharp coefficient for small $\delta$.

When $H=0$ there is also a convex outer test at finite strength. Define the covariance marginals $R_1=\int ZZ^\dagger$ and $R_2=\int Z^\dagger Z$. Their exact spectral bounds are
\[
 2A+A^2\preceq R_1\preceq(1+\cosh R_*)A,\qquad
 2D+D^2\preceq R_2\preceq(1+\cosh R_*)D.
\]
The lower bounds are the Jensen inequality for matrix squares, and the upper bounds use $0\preceq A(t),D(t)\preceq(\cosh R_*-1)I$, so the spectra of $R_1$ and $R_2$ lie in componentwise intervals between the eigenvalues of these endpoints. Let $\mathcal L$ be the minimum of $\tfrac14\sum\lambda_k r_k$ over the joint marginal polytope with these variable spectral intervals, the marginals now being $R_1$ and $R_2^{\mathsf T}$ without a factor of two. By the derivative estimate preceding \eqref{eq:jointouter}, every physical record satisfies $c\cosh^2R_*\ge\mathcal L$. In particular, a simple first-mode bound is
\[
 c\cosh^2R_*\ge\pi^2s_0+(\xi_1^2-\pi^2)
 [s_0-(1+\cosh R_*)\textstyle\sum_j\min(\lambda_j(A),\lambda_j(D))]_+.
\]
This is an exclusion test, not a sufficient convex characterization at finite strength. For the energy-independent carrier, the equal-speed identity \eqref{eq:weightedtrace} translates \eqref{eq:weak}, \eqref{eq:marginal} and these lower bounds into necessary full-spectrum logarithmic losses, but it cannot locate the loss in a specified finite band.

The regular weak-response analysis is not uniform up to the boundary of \eqref{eq:strict}. There the diagonal increments and the coherent mean nearly saturate Jensen's inequality, while the path must still return to the identity at both faces, and the usual $O(\epsilon^2)$ resource scaling fails. Consider the exact critical targets
\begin{equation}\label{eq:critical}
 B_\epsilon=\begin{pmatrix}I+\epsilon^2H_1H_1^\dagger/2&\epsilon H_1\\
 \epsilon H_1^\dagger&I+\epsilon^2H_1^\dagger H_1/2\end{pmatrix}.
\end{equation}
Let $r=\operatorname{rank}H_1>0$, with fixed nonzero singular values $h_1\ge\cdots\ge h_r>0$. The cap is no longer fixed as $\epsilon\downarrow0$. This target lies at a distance of fourth order above the local Jensen boundary, so the exact diagonal moments, not merely their quadratic expansions, must be imposed.

\begin{theorem}\label{th:critical}
For \eqref{eq:critical}, with arbitrary finite peak coupling allowed for each device, the least dimensionless squared resource satisfies
\begin{equation}\label{eq:rank}
 \lim_{\epsilon\downarrow0}c_{\rm req}(B_\epsilon)=r.
\end{equation}
For a common peak constraint $\epsilon a\le\alpha$ with $\alpha h_r>4/3$, the least squared resource has the sharp limit
\begin{equation}\label{eq:pareto}
 \lim_{\epsilon\downarrow0}c_{\rm req}(B_\epsilon;\alpha)=\sum_{j=1}^r\mathcal F(\alpha h_j),\qquad
 \mathcal F(b)=\begin{cases} b[1-\tfrac12(3b/2-2)^{1/3}],&4/3<b<2,\\1,&b\ge2.\end{cases}
\end{equation}
If $\alpha h_r<4/3$, no realization sequence has uniformly bounded $c$. In the scalar case $h_1=1$, the unrestricted least peak satisfies $\epsilon a_{\rm req}\to4/3$, even without an a priori bound on the integral. At the transition $b=4/3$ the formula gives the right limit; exact feasibility at the endpoint cap for all finite $\epsilon$ is not claimed.
\end{theorem}
\begin{proof}
First consider any realization sequence with bounded $c$. By the affine-invariant metric and the endpoint conditions, the paths $P$ have uniformly bounded spectra and $H^1$ norms, and since the integral of their nonnegative diagonal increments tends to zero, compactness gives $Z\to0$ uniformly. The function $Z\mapsto\tr\sqrt{I+ZZ^\dagger}$, on the real vector space of complex matrices, has Hessian equal to the identity at zero and is uniformly strictly convex near zero. The trace Jensen defect of the exact target is $O(\epsilon^4)$, so $\|Z-\epsilon H_1\|_{L^2}=O(\epsilon^2)$. Also $\|Z'\|_{L^2}=O(1)$. The one-dimensional interpolation bound $\|u\|_\infty^2\le\|u\|_2^2+2\|u\|_2\|u'\|_2$ yields $\|Z\|_\infty=O(\epsilon)$. Using the exact identity for the local diagonal increment and the critical mean,
\begin{align*}
 \int_0^1(Z-\epsilon H_1)(Z-\epsilon H_1)^\dagger\dd t
 &=\int_0^1(\sqrt{I+ZZ^\dagger}-I)^2\dd t\\
 &=\frac{\epsilon^4}{4}(H_1H_1^\dagger)^2+o(\epsilon^4).
\end{align*}
The last equality follows from the uniform $O(\epsilon)$ bound, the $L^2$ proximity and the Taylor expansion of the matrix square root. In singular bases, the centered row $u_j$ of $Z-\epsilon H_1$ therefore has both endpoint norms $e_j=\epsilon h_j$, $\int\|u_j\|^2=e_j^4/4+o(e_j^4)$ and bounded derivative norm. Choose an interior point where $\|u_j\|=O(e_j^2)$. Integrating the derivative of $\|u_j\|^2$ separately from both ends and applying Cauchy--Schwarz gives
\[
 \left(\int\|u_j'\|^2\right)\left(\int\|u_j\|^2\right)\ge e_j^4(1-o(1)).
\]
Hence its derivative energy is at least $4-o(1)$. The metric at uniformly small $Z$ is $c=(1+o(1))\int\|Z'\|_{\Frob}^2/4$, so summing the active rows gives the lower bound in \eqref{eq:rank}.

For the joint cap, near zero the norm identity in \eqref{eq:metric} implies $\|Z'\|_{\op}\le 2a(1+o(1))$ (the off-diagonal tangent formula also gives this with a $\cosh R$ factor). In each row use the scaled defect norm $w=\|u_j\|/e_j$ and coordinate $y=t/e_j^2$. The full scaled interval has length $e_j^{-2}$, both endpoint values one, $\int w^2\dd y=1/4+o(1)$ and $|w_y|\le2\alpha h_j(1+o(1))$. Its row contribution to $c$ is bounded below by $\tfrac14\int|w_y|^2\dd y$. These constraints reduce, in the limit, to two half-line transitions from one to zero. The reduction and sharpness follow without assuming convergence of the row shapes: for $b=\alpha h_j$ and any $\mu>0$, with $v=|w_y|$ use
\[
 v^2/4+\mu w^2\ \ge\ v\min_{0<s\le2b}(s/4+\mu w^2/s).
\]
Integrate from each endpoint to an interior point with $w=o(1)$, using the primitive of the nonnegative function on the right; additional excursions cannot reduce the bound. Optimize in $\mu$, with total defect moment $1/4$. The minimizing speed on a half-line is $-w_y=\min(2b,kw)$, $k=2\sqrt\mu$. Symmetric profiles attain the resulting bound when $\int_0^\infty w^2\dd y=1/8$. The fastest permitted ramp alone already has moment $1/(6b)$ on each half, so feasibility requires $b\ge4/3$. For $b\ge2$, the pure exponential $w=e^{-4y}$ has the specified moment and contributes total resource one. For $4/3<b<2$, the saturation-to-exponential switch occurs at $w=d=(3b/2-2)^{1/3}$, with $k=2b/d$. Indeed the half-line moment is $(2+d^3)/(12b)$, and the total squared resource of the two halves is $b(1-d/2)$. These yield \eqref{eq:pareto}; allowing $b+o(1)$ in the bound gives the same limits by continuity. If $b<4/3$, the moment lower bound already contradicts bounded-resource feasibility.

For the upper construction it suffices to realize scalar channels independently in the singular bases. Use a smooth or piecewise smooth monotone half-layer $w$ with $w(0)=1$, finite support and with moment and energy arbitrarily close to the optimal half-line ones. An exponential tail can be truncated and connected to zero with negligible cost. At a strict cap choose a slightly smaller admissible scaled cap before approximation. On the full interval take $Z(t)=b_\epsilon[1-w(t/l_\epsilon)-w((1-t)/l_\epsilon)]$, with disjoint end layers and $b_\epsilon=e_j/(1-2l_\epsilon\int w)$. This fixes the mean exactly. The trace Jensen defect is $e_j^2 l_\epsilon\int w^2+o(e_j^4)$ uniformly for $l_\epsilon/e_j^2$ in a compact positive interval. Thus by continuity choose $l_\epsilon/e_j^2\to1/(8\int w^2)$ giving the exact diagonal target $1+e_j^2/2$. (The desired defect is $e_j^4/8+O(e_j^6)$.) The resource converges to the corresponding half-line energy after this rescaling. Taking the layer approximations to the optimizer and the strict cap to its allowed value proves both upper bounds. The endpoint lift realizes every such path with finite mass and the specified reference scattering matrix.

For the separate scalar peak problem, no bounded-$c$ assumption is needed for the lower bound. Let $e=\epsilon$ and use the exact nonnegative convex tangent remainder for $f(z)=\sqrt{1+|z|^2}$ at $z=e$. Its integrated value is $1+e^2/2-\sqrt{1+e^2}=e^4/8+O(e^6)$. The radial speed bound from an endpoint implies $|Z(t)|\le\sinh(2at)$ there. On $0\le t\le\operatorname{arsinh}(e)/(2a)$ the smallest possible tangent remainder is attained by the real value $\sinh(2at)$ and equals $(1+o(1))(e-\sinh(2at))^2/2$. Both end layers are disjoint for any feasible small target (the mean cannot exceed the maximum permitted radius). Their integrated remainder is at least $(1+o(1))e^3/(6a)$; this proves $ea\ge4/3-o(1)$. If necessary the disjointness can first be ensured by the fact that feasibility with such a small Jensen defect requires $a/e\to\infty$; otherwise an endpoint interval of fixed positive length has defect comparable to $e^2$. The upper peak construction follows by taking $b>4/3$ arbitrarily close to $4/3$ in the preceding construction. This establishes the scalar separate peak limit.
\end{proof}
In the scalar case the two independent minimal resources are therefore $\|M\|_\infty\sim4/(3L\epsilon)$ and $\mathcal C\to1/L$, and the two minima need not be achieved by the same device. At arbitrary rank the optimal squared resource is a rank, not a norm of the target coherent matrix. This is a singular limit at fixed $H_1$; no continuity of the coefficient is claimed when a nonzero singular value is itself allowed to vanish along the limit.

\begin{table}[htbp]
\centering
\caption{Critical scaled peak--integral trade-off for one active channel, evaluated from \eqref{eq:pareto}. The first entry is a right limit.}\label{tab:pareto}
\begin{tabular}{rr}\toprule
$b$ & $\mathcal F(b)$\\\midrule
$4/3$&1.333333\\
1.4&1.075089\\
1.5&1.027530\\
1.6&1.010555\\
1.8&1.000886\\
2&1.000000\\\bottomrule
\end{tabular}
\end{table}

The critical limit entails a discontinuity and an escape of spectral resource. The infimum $\mathscr C(B)$ of the dimensionless squared resource over all finite-cap local realizations at the fixed transparent reference satisfies $\mathscr C(I)=0$, but \eqref{eq:critical} tends to $I$ while $\mathscr C(B_\epsilon)\to r$. The functional is therefore not upper semicontinuous at the free record, and no modulus tending to zero can bound the required squared resource uniformly over nearby realizable records. Uniform peak constraints exclude these critical sequences. The phenomenon is not a divergence of the internal field amplitude but a concentration of its derivative on spatial scales of order $L\epsilon^2h_j^2$ in the extremal constructions.

For any critical realization sequence with bounded squared resource, $P_\epsilon\to I$ uniformly, as in the proof. The canonical representation \eqref{eq:canonical} then implies uniform convergence to the free-delay scattering response on every fixed finite energy interval, including all reference phases. On the other hand, \eqref{eq:weightedtrace} with $W=I$ and \eqref{eq:rank} imply
\[
 \liminf_{\epsilon\downarrow0}\int_{|E-E_0|>\Omega}\B_\epsilon(E)\dd E\ge\frac{\pi r}{L}
 \qquad(0<\Omega<\infty).
\]
The integral inside the fixed band tends to zero, while the full integral cannot, and the bound is attained in the limit by the energy-optimal boundary layers. Section~\ref{sec:multiscale} already establishes spectral translation and finite-band invisibility for other rapidly varying potentials, and the nonlinear Plancherel identity is classical. The qualitative compensation of favorable in-band scattering by out-of-band response is familiar from the limits on passive matching, antennas and cloaking \cite{Bode1945,Fano1950,GustafssonSohlKristensson2007,Hashemi2010,MonticoneAlu2013,MonticoneAlu2016}; see also the recent tutorial \cite{MillerMonticone2026}. Here, by contrast, the escape is forced by a prescribed critical local time matrix, not by a chosen oscillatory modulation or a broadband cloaking requirement, and the rank coefficient and the frequency scaling of the boundary layers specify its cost in this energy-independent carrier model.

A particular asymptotically optimal scalar construction has an explicit scaled spectral distribution. Set $h_1=1$ and choose
\[
 Z_\epsilon(t)=b_\epsilon(1-e^{-\beta_\epsilon t/\epsilon^2})(1-e^{-\beta_\epsilon(1-t)/\epsilon^2}),
 \qquad b_\epsilon/\epsilon\to1,\quad\beta_\epsilon\to4,
\]
where the mean fixes $b_\epsilon$ and the remaining moment fixes $\beta_\epsilon$ by continuity, as in the preceding proof; the overlap of the two tails is exponentially small. Take the real paired boost exponent $\operatorname{arsinh}Z_\epsilon$ and, after gauging to $E_0$, a signed local mass equal to half its spatial derivative. Then $\int|M|\dd x=O(\epsilon)$ and $L\mathcal C\to1$. Let $k=\epsilon^2L(E-E_0)$ and define the rescaled logarithmic-loss measure $\dd\mu_\epsilon=\epsilon^{-2}\B_\epsilon(E_0+k/(L\epsilon^2))\dd k$. In the interaction representation the first Born reflection amplitude is, up to a constant phase, $\int M(x)e^{2i(E-E_0)x}\dd x$, and by the ordered exponential series the higher terms are uniformly $O(\epsilon^2)$ in amplitude. On every compact $k$ interval the first amplitude divided by $\epsilon$ equals
\[
 \frac{1}{2-ik}-\frac{e^{2ik/\epsilon^2}}{2+ik}+o(1).
\]
This follows by rescaling the two exponential derivatives in the end layers, since the derivative of $\operatorname{arsinh}Z$ differs from that of $Z$ by a uniform relative $O(\epsilon^2)$. Unitarity gives $\B=-\ln(1-|r|^2)=|r|^2+O(\epsilon^4)$ there, and by the Riemann--Lebesgue lemma the oscillatory cross term integrates to zero against compactly supported continuous test functions. Thus
\begin{equation}\label{eq:lorentz}
 \dd\mu_\epsilon\ \rightharpoonup\ \frac{2\dd k}{4+k^2}.
\end{equation}
By the trace identity and $L\mathcal C\to1$, the total masses of the measures converge to $\pi$, the integral of the limiting density, so no mass escapes to infinity in these scaled variables. The limiting fraction in $[-K,K]$ is $2\arctan(K/2)/\pi$, which gives an energy half-bandwidth containing half the resource asymptotic to $2/(L\epsilon^2)$, or $2\hbar v/(L\epsilon^2)$ in physical energy with common speed $v$. The limiting distribution \eqref{eq:lorentz} is proved for this construction, not for all optimal sequences, and not for real material dispersion at arbitrarily high energy. It is the Fourier spectrum of these particular boundary-layer derivatives, not a new scattering trace law.

A direct quadrature check of the exponential construction uses the rescaled end-layer coordinate $y=\beta_\epsilon t/\epsilon^2$. At the small values of $\epsilon$ in Table~\ref{tab:criticalquad}, the overlap of the two exponential tails is below the reported precision. Solving the mean-normalized diagonal moment equation with the stable evaluation $\sqrt{1+Z^2}-1=Z^2/(\sqrt{1+Z^2}+1)$ gives $\beta_\epsilon\to4$, $c\to1$ and $\epsilon a\to2$ for this profile, which is optimal for the squared resource rather than for the peak. An independent repetition of this quadrature and of the Pareto values above, using the centered convex tangent remainder to evaluate the small diagonal defect without cancellation, checks the factors in the boundary-layer scale independently of the formal limiting calculation.
\begin{table}[htbp]
\centering
\caption{Scalar exponential boundary-layer construction at finite $\epsilon$; moments integrated in the scaled coordinate. The values of $c$ are feasible-profile resource approximations, not finite-$\epsilon$ global optima.}\label{tab:criticalquad}
\begin{tabular}{rrrr}\toprule
$\epsilon$&$\beta_\epsilon$&$c$&$\epsilon a$\\\midrule
0.2&3.924504&1.015396&2.003084\\
0.1&3.981537&1.003774&2.000819\\
0.05&3.995409&1.000939&2.000207\\
0.025&3.998854&1.000234&2.000052\\\bottomrule
\end{tabular}
\end{table}

The results distinguish three questions. A resource controlled by regularity can be recovered from increasingly broad noisy spectra at a specified rate; detection against the reference on a fixed band depends on whether the phase is measured; and a prescribed joint time record may require a nonvanishing resource even as it approaches the free record. The moment polytope is a weak-response result, not a global description of devices at finite strength, and the critical spectral distribution belongs to the displayed construction, not to all optimizing sequences. The all-energy model and the independently adjustable same-direction rotations remain material assumptions; in a real waveguide or electronic band, dispersion, finite feature size and a validity cutoff must be calibrated independently. No new experimental data or interval-certified numerical optimum are claimed. For an experimental grating, phase-resolved spectra and independent fabrication bounds would test the appropriate enclosure, but they would not justify extrapolating an envelope model to arbitrarily high energy.

So far records have been treated as evidence about the dynamics that produced them. The question can also be reversed: instead of inferring the internal resource of an unknown device, one may deliberately control a device so that it produces a family of distinguishable records. The next chapter develops this comparison for optical fields, where the resource is absorbed energy and the observable is a message-dependent output state. This change of question connects spectral inference with physical communication, without identifying the Dirac trace identity with an optical absorption law.
%% ===== end chapter06.tex =====
\part{Photonic Information and Physical Limits}
%% ===== chapter07.tex =====
\chapter[Physical Records and Photonic Information]{Physical Records and Photonic Information}
\chaptermark{Physical Records and Photonic Information}
\label{ch:photonic-information}
Chapter~\ref{ch:finite-inference} inferred resources from observed spectra. We now ask how controlled optical dynamics can generate a family of reliably distinguishable records. The resource is absorption, not the integrated squared mass of a Dirac carrier: the two problems share a comparison structure but no common scattering identity.

The chapter proves an absorption--variance inequality for message-dependent passive evolution, determines the sharp frontier of scalable architectures at fixed receiver mode density, and derives an exact nonlinear source representation that leads to spectral converses. A fixed internal dimension, a finite number of active modes and a total readout coupling give three distinct resource restrictions. Throughout, a relaxed capacity converse is kept distinct from a physically realizable alphabet.

\section{Message-Dependent Dynamics and Absorption Resources}\label{sec:optical-absorption}
Temporal coupled-mode theory and material modulation bounds \cite{Fan2003,SuhWangFan2004,Tamagnone2014,Mossman2016}, dissipative storage functions \cite{Willems1972}, and the Holevo and HSW information bounds \cite{Shannon1948a,Holevo1973,Schumacher1997,Holevo1998,Giovannetti2004,Bardhan2016} supply the tools. The comparison below takes the difference of two states driven by different controls as its storage variable. What is new is the dynamical restriction on the source alphabet, not a constitutive law or a coding theorem. Intracavity and coupling modulation remain different control classes \cite{Lin2013,Sacher2013}, and a linewidth alone is not a universal speed bound.

Throughout, a reliable rate is defined by the long-code limit with vanishing error at fixed device parameters, pump and resource budgets, before those parameters are optimized or scaled; allowing the pump power to grow with the coding duration would be a different problem. We use photon-normalized complex envelopes, so that $\|a\|^2$ is the internal mean photon number and $\|y\|_{L^2}^2$ the output mean photon number, and in a narrow-band model the absorbed energy per photon is approximated by $e_\gamma=\hbar\omega_0$. A passive, number-preserving linear optical system with a vacuum environment, driven by a coherent input, produces a coherent state for each deterministic message; within the passive envelope model this description is supplied by the coherent-state formalism \cite{Glauber1963} and quantum input--output theory \cite{GardinerCollett1985}. The inner product of continuous-mode coherent states satisfies $|\langle f|g\rangle|^2=\exp(-\|f-g\|_2^2)$. Entropies and rates are in bits unless natural logarithms are displayed, and we write
\[
 G(n)=(n+1)\ln(n+1)-n\ln n,\qquad \G(n)=G(n)/\ln2.
\]
For a finite message ensemble the Holevo quantity of the pure output states is the entropy of their average state, which common coherent displacements do not affect. By the Gibbs variational principle, a mode with mean centered photon number $n$ has entropy at most $\G(n)$. For a real displacement ensemble of variance $n$ the sharper bound $\G((\sqrt{1+4n}-1)/2)$ holds, since in quadratures of vacuum variance $1/2$ the covariance is $\operatorname{diag}(1/2+2n,1/2)$; more generally, variances $x,y$ of the two displacement components give entropy at most $\G((\sqrt{(1+4x)(1+4y)}-1)/2)$. The extremum at given covariance is Gaussian \cite{HolevoWerner2001,Wolf2006}, and a nonzero cross covariance only decreases the determinant. These elementary entropy bounds will be applied to physically constrained displacements. In the established literature on bosonic communication \cite{CavesDrummond1994,Giovannetti2014} the allowed input and the channel are specified separately; here, instead, the message selects a material evolution under a common optical pump. The encoding problem for noisy passive linear optical transformations studied by Tanggara et al.\ \cite{Tanggara2024} is particularly relevant, but it does not supply the time-integrated absorption budget for the dynamical class considered below.

Let the internal amplitude for message $m$ obey
\begin{equation}\label{eq:dynamics}
 \dot a_m=-ih_ma_m-\tfrac12(\Gamma_m+C^*C)a_m+f,\qquad y_m=Ca_m+y_{\rm ref}.
\end{equation}
Here $h_m=h_m^*$ and $\Gamma_m\succeq0$, while $C$, the forcing $f$ and the initial state are common to all messages. All coefficients may depend on time and are bounded on the interval, and the output $y_{\rm ref}$ includes any common direct feedthrough. When absorption is interpreted as heat, $\Gamma_m$ describes thermalizing loss only; other common passive output ports are included separately in the damping, and their nonnegative difference energies may be discarded. Define $A_m=\int\|\Gamma_m^{1/2}a_m\|^2\dd t$. The nonnegative difference energy of any additional unobserved passive outputs can likewise be dropped from the estimates below, and the end states need not be zero. Statements involving incident power additionally require a passive input--output realization: in a consistent port convention the full common port coupling is $C_{\rm all}$, with $f=C_{\rm all}^*s_{\rm in}$ and $y_{\rm all}=s_{\rm in}-C_{\rm all}a_m$, and the damping is $C_{\rm all}^*C_{\rm all}$ in place of $C^*C$ if only a subset of ports is observed. The signs of the observed output do not affect its distinguishability. The integrated energy balance is $\|a_m(T)\|^2+A_m+\|y_{\rm all}\|_2^2=\|a_m(0)\|^2+\|s_{\rm in}\|_2^2$, and no additional unpriced optical forcing is allowed in those statements.

\begin{theorem}\label{th:pair}
 Suppose $\Gamma_1,\Gamma_2$ are positive definite and
 \[
 Z=\Gamma_1^{-1/2}\left(\frac{\Gamma_1+\Gamma_2}{2}-i(h_1-h_2)\right)\Gamma_2^{-1/2},\qquad \|Z\|_{\op}\leq z_*.
 \]
 Then
 \begin{equation}\label{eq:pair}
 \|y_1-y_2\|_2^2\leq (z_*-1)(A_1+A_2).
 \end{equation}
 In particular, if $\Gamma_1=\Gamma_2=\Gamma$ and $\|\Gamma^{-1/2}(h_1-h_2)\Gamma^{-1/2}\|\leq d$, one may take $z_*=\sqrt{1+d^2}$. The result holds for semidefinite losses with a bounded factorization of the bracket through the indicated square roots.
\end{theorem}
\begin{proof}
Put $u=\Gamma_1^{1/2}a_1$ and $w=\Gamma_2^{1/2}a_2$. Differentiating the state difference gives
\[
 \frac{\dd}{\dd t}\|a_1-a_2\|^2+\|C(a_1-a_2)\|^2
 =-\|u\|^2-\|w\|^2+2\Rea(u^*Zw).
\]
The right side is at most $(z_*-1)(\|u\|^2+\|w\|^2)$, and integration with the common initial state proves the claim. In the equal-loss case the factor is $I-iD$ with $D=D^*$ on the common support, so its norm is at most $\sqrt{1+d^2}$.
\end{proof}

The material combination in \eqref{eq:pair} is closely related to the complex constitutive-mismatch figure of merit of \cite{Tamagnone2014}. The present time-domain estimate concerns the full difference of output amplitudes and the integrated loss; it is not a new account of material-limited modulation. The bound has an exact scalar steady-state realization. With loss rates $\gamma_1,\gamma_2>0$, detuning difference $\Delta_1-\Delta_2=\delta$ and a common external rate $\kappa$, the one-port amplitudes are
\[
 t_j=1-\frac{\kappa}{(\gamma_j+\kappa)/2+i\Delta_j},\qquad
 z=\sqrt{1+\frac{(\gamma_1-\gamma_2)^2/4+\delta^2}{\gamma_1\gamma_2}}.
\]
Set
\[
 \kappa=\frac{2\gamma_1\gamma_2 z}{\gamma_1+\gamma_2},\quad
 \Delta_1=\frac{\gamma_1\delta}{\gamma_1+\gamma_2},\quad
 \Delta_2=-\frac{\gamma_2\delta}{\gamma_1+\gamma_2}.
\]
Direct substitution gives $t_1=-t_2$, $1-|t_j|^2=2/(z+1)$ and $|t_1-t_2|^2=4(z-1)/(z+1)$. For unit incident energy, the optimal squared contrast under mean absorption fraction $a_*$ is therefore
\[
 2(z-1)\min\{a_*,2/(z+1)\}.
\]
Indeed, passivity gives $\|y_1-y_2\|^2\leq4(1-(A_1+A_2)/2)$ in addition to \eqref{eq:pair}, and the intersection is attained by the displayed ring, or by sending a suitable fraction of the input into it and the remainder into an unmodulated lossless path. The statement concerns steady-state coherent discrimination of amplitudes over all accessible outputs; it is not a formula for an intensity extinction ratio. Startup and termination costs disappear for long constant symbols.

\begin{theorem}\label{th:variance}
 Assume $\Gamma_m=\Gamma$ and $h_m=h_0+\Delta h_m$, where
 $\|\Gamma^{-1/2}\Delta h_m\Gamma^{-1/2}\|\leq d/2$ for every message (with the same support convention). With $\bar y=\E y_m$ and $A=\E A_m$,
 \begin{equation}\label{eq:variance}
 \E\|y_m-\bar y\|_2^2\leq c_d A,\qquad c_d=\frac{\sqrt{1+d^2}-1}{2}.
 \end{equation}
 The coefficient is optimal over this class.
\end{theorem}
\begin{proof}
Put $b_m=a_m-\E a_m$, $X=\E\|\Gamma^{1/2}b_m\|^2$ and $Y=\|\Gamma^{1/2}\E a_m\|^2$. The derivative of the centered energy, including the output variance rate, is at most $-X+d\sqrt{XY}$: the terms with $h_m$ acting on $b_m$ itself vanish by Hermiticity, and the common forcing cancels. Since the largest eigenvalue of $\left(\begin{smallmatrix}-1&d/2\\d/2&0\end{smallmatrix}\right)$ is $c_d$, the derivative is at most $c_d(X+Y)$, where $X+Y$ is the mean absorption rate, and integration gives \eqref{eq:variance}. For sharpness, use two equiprobable scalar detunings $\pm\gamma d/2$ with equal loss $\gamma$ and $\kappa=\gamma\sqrt{1+d^2}$ in the preceding construction; their variance is a quarter of the squared pair contrast, and its ratio to the mean loss is $c_d$.
\end{proof}
Theorem~\ref{th:variance} prices distinguishability in absorbed photons. This differs from the Maxwell-constrained capacity bounds of \cite{Amaolo2024}, which optimize a static structure under a driving-power constraint and obtain upper bounds by convex relaxation. Here the device is controlled in time, the cost is material absorption, and the constraint acts on the family of output states that the control can generate.

For message-dependent losses the same comparison can be performed at the ensemble level. For positive definite $\Gamma_m$, introduce the Hermitian block matrix
\[
 \mathsf Z_{mn}=\sqrt{p_mp_n}\,\Gamma_m^{-1/2}
 \left(\frac{\Gamma_m+\Gamma_n}{2}-i(h_m-h_n)\right)\Gamma_n^{-1/2}.
\]
Differentiating $\E\|a_m\|^2-\|\E a_m\|^2$, including the corresponding output variance rate, gives $u^*(\mathsf Z-I)u$ with $u_m=\sqrt{p_m}\Gamma_m^{1/2}a_m$. The instantaneous coefficient is therefore bounded by $\lambda_{\max}(\mathsf Z)-1$ times the absorption rate, and integration gives a cumulative bound. For scalar losses $\gamma_m$ and detunings $h_m$, write $a_m^{\rm aux}=\sqrt{p_m/\gamma_m}$ and $b_m^{\rm aux}=a_m^{\rm aux}(\gamma_m/2-ih_m)$; the block matrix is then $ba^*+ab^*$, of rank at most two, and its largest eigenvalue minus one is
\[
 -\frac12+\left[\E(1/\gamma)\E(\gamma/4+h^2/\gamma)-(\E(h/\gamma))^2\right]^{1/2}.
\]
This is the sharp constant of the instantaneous quadratic form, not in general a sharp dynamical capacity coefficient. For common loss it reduces to $(\sqrt{1+4\operatorname{Var}(h)/\gamma^2}-1)/2$.

If only $K$ orthogonal complex output modes are accessible, Jensen's inequality and \eqref{eq:variance} give $\chi\leq K\G(c_d A/K)$. If the initial stored photon number is zero, or is included in the incident photon number $N_{\rm in}$, passivity also gives $\E\|y_m-\bar y\|^2\leq N_{\rm in}-A$, and if $A\leq a_*N_{\rm in}$ the effective signal efficiency is bounded by $\min(c_da_*,c_d/(1+c_d))$. Before link attenuation, for a declared density $B$ of accessible complex modes per second, $R\leq B\G(c_dP_{\rm abs}/(e_\gamma B))$. This is an upper bound under an explicit mode restriction; it does not identify $B$ with a measured 3~dB bandwidth. A fixed finite $B$ yields an exponential inverse-cost law by the usual asymptotics of bosonic capacity. The scalar equality above does not by itself give equality in the entropy or finite-rate bound; the exact saturation of the mode-density bound is established in Section~\ref{sec:optical-architecture}. First we need a stronger constraint that retains the time dependence of the physical response.

\section{Exact Source Representation and Spectral Capacity}\label{sec:optical-source}
In \eqref{eq:dynamics} let the loss and all output couplings be independent of the message, and let $h_m=h_0+\Delta h_m$ with $\Delta h_m=P\Delta h_mP$, $\|\Delta h_m\|\leq\delta$ and $\Gamma\succeq\gamma P$ for some $\gamma>0$. Let $U_0$ be the homogeneous propagator of the reference system and $a_0$ its forced solution with the common initial state. The exact comparison is
\begin{equation}\label{eq:source}
 y_m-y_0=\mathsf L F_m,\qquad (\mathsf L F)(t)=C(t)\int_0^t U_0(t,s)F(s)\dd s,
 \qquad F_m=-i\Delta h_m a_m.
\end{equation}
In particular $\E\|F_m\|_2^2\leq\delta^2 A/\gamma$. The source contains the actual state, not the reference state: this is a Duhamel identity without any small-signal approximation.

\begin{theorem}\label{th:sing}
 Let $\sigma_j$ be the nonzero singular values of the compact source-to-output map on a coding interval (including a common-control output tail if desired). For any coherent code,
 \begin{equation}\label{eq:sing}
 \chi\leq\sup\left\{\sum_j\G(n_j):n_j\geq0,\ \sum_j n_j/\sigma_j^2\leq\delta^2 A/\gamma\right\}.
 \end{equation}
\end{theorem}
\begin{proof}
Displace by the common output and center the ensemble. If $F_{mj}$ are the source coordinates on the right singular vectors, the centered mean photon number of output mode $j$ is $n_j=\sigma_j^2\E|F_{mj}-\E F_{mj}|^2$. Bessel's inequality and the material estimate give the resource condition, and subadditivity and the thermal entropy bound, with finite-mode truncation where needed, yield \eqref{eq:sing}. For finite-dimensional internal dynamics with bounded coefficients the causal kernel is Hilbert--Schmidt on a finite interval, so the right side is finite for finite resource. The same proof applies to a bounded common tail map with finite-dimensional input.
\end{proof}

Converting a controlled trajectory into a source for a common linear response is the variation-of-constants formula, which is of course not new. What is specific to the material is that the source energy is bounded by the actual absorbed energy, uniformly over the message alphabet. The spectral optimization is the standard optimization for parallel bosonic channels \cite{Giovannetti2004,Bardhan2016}; for the relaxed free complex source it is attained by independent Gaussian coordinates, and its dual in natural logarithms is
\[
 \chi\ln2\leq\mu\delta^2 A/\gamma+\sum_j-\ln(1-e^{-\mu/\sigma_j^2}),\qquad\mu>0.
\]
At an interior optimum of the budget, $n_j=(e^{\mu/\sigma_j^2}-1)^{-1}$. The physical content lies in the source constraint that precedes the optimization, and equality for the relaxation does not imply equality for the original voltage-controlled device.

Consider a fixed finite-dimensional stable reference realization with transfer matrix $H(\omega)=\mathsf C(i\omega I-\mathsf A)^{-1}\mathsf B$, a source supported in a block of duration $T$, and common controls thereafter. The stationary free-source converse at average source power $P_F$ is
\begin{equation}\label{eq:stationary}
 R\ln2\leq\mu P_F+Z(\mu),\qquad
 Z(\mu)=\frac1{2\pi}\int_{\mathbb R}\sum_j-\ln(1-e^{-\mu/\sigma_j(H(\omega))^2})\dd\omega.
\end{equation}
Zero singular values contribute zero. For completeness we sketch the argument. On $[0,T]$, compare the convolution with zero initial state with the solution driven by the same source under a periodic boundary condition, which exists by stability. Their difference lies in the finite-dimensional space of homogeneous outputs $\mathsf C e^{t\mathsf A}b$, and the final tail likewise lies in a fixed finite-dimensional space. Discarding this space and using entropy subadditivity shows that the actual Holevo entropy is at most the periodic entropy plus $O(\log(1+T))$, since by stability and the bounded inverse of $I-e^{T\mathsf A}$ for $T\geq1$ the homogeneous coefficients have second moment $O(T)$ for a source energy $O(T)$. The periodic response is diagonal in the Fourier modes $2\pi j/T$, and because $H$ is strictly proper and stable, its dual sum divided by $T$ converges to the integral in \eqref{eq:stationary} for each $\mu>0$. The Holevo bound and Fano's inequality \cite{CoverThomas2006} then give the reliable-rate converse as $T\to\infty$. The argument covers arbitrary nonstationary message distributions and does not assume stationary Gaussian physical controls.

\begin{lemma}\label{th:degree}
 Let $r\geq1$ be the smallest integer for which $M_r=\mathsf C\mathsf A^{r-1}\mathsf B\ne0$. Then
 \[
 Z(\mu)\sim D_r\mu^{-1/(2r)},\qquad
 D_r=\frac{\Gamma_{\rm E}(1+1/(2r))\zeta(1+1/(2r))}{\pi}
 \sum_j\sigma_j(M_r)^{1/r}.
 \]
 Consequently, if $P_F\leq\delta^2P_{\rm abs}/(\gamma e_\gamma)$, every high-rate family of reliable codes satisfies
 \begin{equation}\label{eq:degree}
 \liminf_{R\to\infty}\frac{P_{\rm abs}}{R^{2r+1}}
 \geq\frac{\gamma e_\gamma}{\delta^2}\frac{(2r)^{2r}(\ln2)^{2r+1}}{(2r+1)^{2r+1}D_r^{2r}}.
 \end{equation}
\end{lemma}
\begin{proof}
Expand $H(\omega)=M_r(i\omega)^{-r}+O(|\omega|^{-r-1})$. On any bounded frequency range the integrand in \eqref{eq:stationary} is $O(1+|\ln\mu|)$ uniformly. On the remainder rescale $\omega=\mu^{-1/(2r)}u$: for $u\ne0$ the integrand converges to the sum with exponent $|u|^{2r}/\sigma_j(M_r)^2$, and by the upper bound on $\|H\|$ at large frequency it is dominated by a constant times $-\ln(1-e^{-c|u|^{2r}})$, which is integrable near zero and at infinity. Integrating with the series $-\ln(1-e^{-x})=\sum_{k\geq1}e^{-kx}/k$ gives the displayed $D_r$. In \eqref{eq:stationary} take $\mu$ of order $R^{-2r}$ and maximize $(R\ln2-Z(\mu))/\mu$; the leading optimum has $D_r\mu^{-1/(2r)}\sim 2rR\ln2/(2r+1)$, and the material constraint gives \eqref{eq:degree}.
\end{proof}

A single slowly decaying singular branch determines the leading exponent, and zero singular values of $M_r$ do not count as extra branches. Equation \eqref{eq:degree} is a converse, not a sharpness theorem for every nonlinear multiport device. The strictly proper fixed response excludes direct data modulation of the output coupler, so the experimentally demonstrated coupling-modulated rings \cite{Sacher2013} are not counterexamples to it. For one pole, $H(\omega)=\sqrt{\eta\kappa}/(\beta+i\omega)$ with $\eta$ the power transmission of the link, one obtains exactly
\begin{equation}\label{eq:polylog}
 Z(\mu)=\frac{\sqrt{\eta\kappa}}{2\sqrt{\pi\mu}}\operatorname{Li}_{3/2}\left(e^{-\mu\beta^2/(\eta\kappa)}\right).
\end{equation}
The relaxed power coefficient in this case is $C_{\mathbb C}\gamma e_\gamma/(\eta\kappa\delta^2)$, where
\[ C_{\mathbb C}=\frac{16\pi(\ln2)^3}{27\zeta(3/2)^2}. \]
The cube law follows from the high-frequency roll-off together with the entropy variational problem; neither the bare roll-off nor bosonic water filling is new.

\begin{proposition}\label{th:uniform}
Suppose the total internal dimension is at most $N$, $\Gamma\succeq\gamma P$, $\|\Gamma\|\leq\Gamma_*$, $C^*C\preceq\kappa_*I$, and the source lies in $P\mathcal H$. Include a common link factor $\sqrt\eta$ in the received output. These bounds are uniform across devices, whereas the common Hermitian reference dynamics may vary. In the long-code limit the following finite-rate bound holds for every $\mu>0$:
\begin{align}\label{eq:uniformdual}
 R\ln2\leq {}&\mu\frac{\delta^2P_{\rm abs}}{\gamma e_\gamma}
 +ND_{\mathbb C}\sqrt{\frac{\eta\kappa_*}{\mu}}\notag\\
 &+\frac{ND_*}{\pi}\left[-\ln(1-e^{-\mu\gamma/\eta})\right],
 \qquad D_*=(\Gamma_*+\kappa_*)/2,
\end{align}
where $D_{\mathbb C}=\zeta(3/2)/(2\sqrt\pi)$. Consequently, for fixed $N$ and the stated uniform resources,
\begin{equation}\label{eq:uniformcube}
 \liminf_{R\to\infty}\frac{P_{\rm abs}}{R^3}\geq
 C_{\mathbb C}\frac{\gamma e_\gamma}{\eta\kappa_*\delta^2 N^2},\qquad C_{\mathbb C}=\frac{16\pi(\ln2)^3}{27\zeta(3/2)^2}.
\end{equation}
\end{proposition}
\begin{proof}
The reference difference $x$ obeys $\dot x=(-ih_0-D)x+F$ with $x(0)=0$ and $D=(\Gamma+C^*C)/2$. Differentiating $\|x\|^2$ and using $F=PF$ and $2\Rea\langle x,F\rangle\leq\gamma\|Px\|^2+\|F\|^2/\gamma$ gives $\|\mathsf L\|^2\leq\eta/\gamma$ for the received map on this source space. Removing $h_0$ by its common unitary propagator gives $\dot z=-\widetilde D z+\widetilde F$ with $\|\widetilde D\|\leq D_*$. On a block of length $T$, impose the at most $NM$ complex linear conditions that $z$ have zero mean on each of $M$ equal intervals. By the sharp mean-zero Poincar\'e inequality,
\[
 \|z\|_2\leq\frac{T}{\pi M}\|\dot z\|_2
 \leq\frac{T}{\pi M}(D_*\|z\|_2+\|F\|_2).
\]
The min--max principle gives $\sigma_{NM+1}\leq\sqrt{\eta\kappa_*}/(\pi M/T-D_*)$ for $\pi M/T>D_*$, so the number of singular values exceeding $s$ is at most $N+NT(D_*+\sqrt{\eta\kappa_*}/s)/\pi$. In the dual sum of Theorem~\ref{th:sing}, use this count and $\sigma_j^2\leq\eta/\gamma$. Explicitly, the cumulative function of the counting measure of inverse squared singular values is bounded by $N+NTD_*/\pi+NT\sqrt{\eta\kappa_*\lambda}/\pi$ and vanishes below $\lambda=\gamma/\eta$. Layer-cake integration against the decreasing function $-\ln(1-e^{-\mu\lambda})$ bounds the sum by the constant part times $-\ln(1-e^{-\mu\gamma/\eta})$ plus the integral of the square-root part from zero, which equals $NTD_{\mathbb C}\sqrt{\eta\kappa_*/\mu}$. Divide by $T$ and let $T\to\infty$. A common terminal tail, if retained, adds at most $N$ modes and contributes zero asymptotic rate at fixed resources, because by the same dissipative estimate the energy of the tail is bounded by the terminal difference energy, which is at most a constant times the source energy. Optimizing the leading dual terms at $\mu$ of order $R^{-2}$ gives \eqref{eq:uniformcube}, with a logarithmic correction that is $o(R)$ uniformly in the family.
\end{proof}

Combining \eqref{eq:uniformcube} with the mode-density frontier \eqref{eq:frontier} of Section~\ref{sec:optical-architecture} gives two distinct necessary resource costs, the receiver mode-density restriction being imposed where relevant. In particular, at fixed $N$ the strictly proper class with bounded readout requires at least cubic growth of the absorbed power in the envelope limit without mode restriction. A calibrated density bound $N\leq\rho_{\rm mode}S$ would imply an area-normalized cubic bound, $P_{\rm abs}/S\geq C_{\mathbb C}\gamma e_\gamma(R/S)^3/(\eta\kappa_*\delta^2\rho_{\rm mode}^2)$, but no universal $\rho_{\rm mode}$ is assumed for an open Maxwell device: counting all cavity modes below a frequency cutoff is generally much weaker than certifying controllable and readable modes. The spatial singular-mode and geometric bounds of \cite{MillerWaves2019,MillerLimit2007} are prior work; the state-space estimate here controls the temporal production of information from a bounded internal source. Direct message-dependent output coupling falls outside this state-space theorem unless a uniformly finite internal realization with fixed output couplings and the specified budgets is actually supplied.

\section{Architecture, Mode Count and Spatial Resources}\label{sec:optical-architecture}
The source converse is tied to a given response or to a uniformly bounded family. If the architecture can expand, the receiver mode density $B$ and the internal dimension need not be tied to each other. We return to the absorption comparison to determine the sharp frontier under a receiver mode restriction, and then impose independent budgets on the internal modes and the readout.
\begin{theorem}\label{th:frontier}
Consider the class of devices in \eqref{eq:dynamics} with common loss, $\Gamma\succeq\gamma P$, $\Delta h_m=P\Delta h_mP$, $\|\Delta h_m\|\leq\delta$, and common input and coupling. Allow arbitrary finite dimension and arbitrary controlled Hermitian couplings on that subspace. At receiver mode density $B>0$, with common link transmission $\eta$, the exact supremum of reliable rates under budgets $P_{\rm abs}\leq P_a$, $P_{\rm in}\leq P_i$ is
\begin{equation}\label{eq:frontier}
 B\G\left(\frac{\eta\min(c_dP_a,c_dP_i/(1+c_d))}{e_\gamma B}\right),\qquad d=2\delta/\gamma.
\end{equation}
Here the incident power counts all common input light, and $P_a,P_i$ are upper budgets, not required equalities. If instead the actual absorbed fraction is constrained by $P_{\rm abs}\leq a_*P_{\rm in}$, the effective incident efficiency $c_d/(1+c_d)$ is replaced by $\min(c_da_*,c_d/(1+c_d))$, and a counted lossless bypass may be used. The sharpness statements allow arbitrarily large dimension, arbitrarily long symbols and arbitrary joint reception of coherent states.
\end{theorem}
\begin{proof}
The converse follows from the variance estimate and passivity, followed by the thermal entropy bound. For the construction take one center mode and $K$ satellites, all with loss $\gamma$. The pump drives the center with forcing $F>0$; the external rate of the center is $\kappa_0$, and the readout rate of the satellites is $\kappa_s$. For a unit vector $e\in\mathbb C^K$ use the coupling $g(|e\rangle\langle 0|+|0\rangle\langle e|)$, and put $\beta_j=(\gamma+\kappa_j)/2$. The steady state is $a_0=x=F/(\beta_0+g^2/\beta_s)$, $a_s=-i(gx/\beta_s)e$. For $g=\delta$ the ratio of signal to absorption is $x_s d^2/((1+x_s)^2+d^2)$ with $x_s=\kappa_s/\gamma$, whose maximum $c_d$ is reached at $x_s=\sqrt{1+d^2}$. The choice $\kappa_0=\gamma+2g^2/\beta_s$ matches the pump and divides its power between absorption and signal in the ratio $1:c_d$.

We give a memoryless realization instead of a per-symbol approximation followed by an uncontrolled growth of the coding length. Choose $g<\delta$ and match $\kappa_0$ for this $g$. Write the desired satellite trajectory as $a_s=-ib(t)e$, where $b$ is a fixed real nonnegative envelope starting and ending at zero and having a long plateau at $b_*=gx_*/\beta_s$, $x_*=F/(\beta_0+g^2/\beta_s)$. The center satisfies
\[
 \dot x=F-\beta_0 x-\frac{b(\dot b+\beta_s b)}x,
 \qquad g(t)=\frac{\dot b+\beta_s b}{x}.
\]
For $0\leq b\leq b_*$ the larger positive root $X(b)$ of $F-\beta_0 X-\beta_s b^2/X=0$ satisfies $X(b)\geq x_*$, and the derivative of the right side at the root is at most $-\beta_0+g^2/\beta_s=-\gamma$. Smooth slow ramps from $0$ to $b_*$ and back therefore keep $x$ uniformly close to $X(b)$: by the mean-value theorem, the drift on a sufficiently small fixed tube about the root is strictly inward apart from an $O(\|\dot b\|_\infty)$ error, and the tube can be made arbitrarily small. Since $|\beta_s b/X(b)|\leq g<\delta$, the inverse coupling is admissible for slow enough ramps. Starting at the unmodulated steady state, the same tube argument applies to every concatenation. The center trajectory and all pump reflections are independent of $e$, the satellite vanishes exactly at every boundary, and the received satellite waveform is exactly $-i\sqrt{\eta\kappa_s}b(t)e$. Even with a common deterministic transient of the center, the retained signal states therefore form a product channel. As the symbol time $T_s\to\infty$ the plateau occupies a fraction tending to one, and the mean absorption and the ratio of signal to incident power approach their stationary values uniformly; all bounds are independent of $K$.

Keep the normalized temporal profile $b$ in each satellite port, with $K/T_s=B$, and scale the common pump to give $Kn$ received signal photons per symbol. The uniform ensemble on the complex unit sphere has mean state
\[
 \sum_{j\geq0}e^{-Kn}\frac{(Kn)^j}{j!}\frac{\Pi_{K,j}}{\binom{K+j-1}{j}},
\]
where $\Pi_{K,j}$ projects onto the $j$-photon subspace. Its entropy in bits is $H(\operatorname{Pois}(Kn))+\E\log_2\binom{K+J-1}{J}$, which divided by $K$ tends to $\G(n)$ by Stirling's formula and Poisson concentration, the tails being controlled by the first moment and the exponential Poisson tails. At each fixed $K$ the sphere distribution can be approximated by a finite ensemble using energy-constrained continuity for finitely many modes \cite{Winter2016}, and HSW coding applies to the exact product channel. Take $K\to\infty$ and then $g\uparrow\delta$, choosing the signal power slightly below the budget in \eqref{eq:frontier} to absorb the cost of the ramps; the margin can tend to zero. A common bypass realizes the additional condition on the absorbed fraction without adding signal. This proves sharpness without interchanging an uncontrolled inner-code length with a vanishing per-letter error.
\end{proof}

For a fixed spectral efficiency $\rho=R/B$ and a nonbinding incident budget, the sharp absorbed energy per bit is $e_\gamma\G^{-1}(\rho)/(\eta c_d\rho)$, so the sharp absorbed power grows linearly with $R$ when $B$ can be scaled in proportion to $R$; for fixed $B$ it grows exponentially in $R/B$. This is an optimization over upper budgets, not a statement of equality at any specified pair of actual incident and absorbed powers. A slow bank of independently switched rings yields binary coherent states with $n$ received photons per kept mode and achieves $B h_2((1-e^{-2n})/2)$, whose ratio to $B\G(n)$ tends to one as $n\downarrow0$; numerically the ratio exceeds $0.90$ for $n\leq0.1$. This is an asymptotic statement for slow symbols. Neither the star nor the ring bank establishes a frontier at fixed chip area, fixed electrical resources or bounded latency, and the star implements controlled couplings, not the specific physical layout of a Mach--Zehnder interferometer.

The price of the frontier is the number of slow elements. For a ring with return-to-zero binary symbols of duration $T_{\rm s}$, at critical coupling and to leading order in $d$, the number of signal photons is $c_d\,\Theta(\beta T_{\rm s})$ times the number of absorbed photons, with
\[
\Theta(x)=1-\frac{\tanh(x/2)}{x/2}.
\]
Thus $\Theta\to1$ for symbols long compared with the photon lifetime, while $\Theta\approx x^2/12$ for short symbols, which is the cubic regime: with $K$ rings sharing the rate, the absorbed power scales as $R^3/K^2$ until each ring is slow. Integrating the exact cavity equation with random non-return-to-zero bits, by exact exponential integration for piecewise-constant detuning, gives a ratio of signal to absorption of $0.91c_d$ to $0.92c_d$ at $\beta T_{\rm s}=10$ and $0.99c_d$ at $\beta T_{\rm s}=200$, for $d=0.5$ and $d=3.5$. The frontier at fixed chip area and fixed latency is not determined here.

For the uniform sphere construction a numerical evaluation at $n=1$ gives ratios of its entropy to $K\G(n)$ of $0.983$, $0.996$ and $0.9997$ at $K=4,16,256$, respectively. These are floating-point evaluations of the Poisson and multiplicity expression above, not a proof of finite-dimensional optimality.

To count active modes rather than receiver modes, specialize the common-loss dynamics to $\dot a_m=-i(h_0+\Delta h_m)a_m-\tfrac12(\Gamma+C^*C)a_m+f$ with common $h_0$, $\Gamma$, $C$ and $f$, where the Hermitian $\Delta h_m(t)$ acts on an active subspace with projector $P$ of rank $M$, on which $\Gamma=\gamma$, and $\|\Delta h_m\|\le\delta$. Let $\mathsf A=-ih_0-\tfrac12(\Gamma+C^*C)$ be stable, let $\eta$ be the power transmission from the output ports to the receiver, and let $H(\omega)=\sqrt\eta\,C(i\omega-\mathsf A)^{-1}P$ be the response of the received field to a source in the active modes. The frequency integral below is an identity for the output observability Gramian, a standard $H_2$-norm calculation for a stable realization \cite{BoydBarratt1991}.
\begin{lemma}\label{lem:sum}
For every real $\omega$, $\|H(\omega)\|^2\le\eta/\gamma$. Moreover
\[
\frac1{2\pi}\int_{\mathbb R}\Tr\bigl(H(\omega)^*H(\omega)\bigr)\,\dd\omega\le\eta M .
\]
\end{lemma}
\begin{proof}
For a stationary source $F=PF$ at frequency $\omega$, the amplitude $a=(i\omega-\mathsf A)^{-1}F$ satisfies $a^*(\Gamma+C^*C)a=2\operatorname{Re}a^*F$, hence $\|Ca\|^2\le2\|Pa\|\|F\|-\gamma\|Pa\|^2\le\|F\|^2/\gamma$. By Parseval's identity the integral equals $\eta\Tr(PXP)$ with $X=\int_0^\infty e^{t\mathsf A^*}C^*Ce^{t\mathsf A}\dd t$. Since $\frac{\dd}{\dd t}e^{t\mathsf A^*}e^{t\mathsf A}=-e^{t\mathsf A^*}(\Gamma+C^*C)e^{t\mathsf A}$, integration gives $X\preceq I$, and therefore $\Tr(PXP)\le M$.
\end{proof}
Put
\[
E=\frac{\eta\,\delta^2P_{\rm abs}}{M\gamma^3e_\gamma},\qquad
\Psi(E)=\begin{cases}\G(E),&E\le1,\\ 2\sqrt E,&E\ge1.\end{cases}
\]
The function $\Psi$ is continuous and concave, and $\Psi(E)\le2\sqrt E$ for all $E$.
\begin{theorem}\label{th:modes}
For every device of the class with $M$ active modes and every reliable code,
\[
R\le M\gamma\,\Psi(E);\qquad\text{in particular}\quad R\le2\,\delta\sqrt{\frac{\eta\,M\,P_{\rm abs}}{\gamma\,e_\gamma}} .
\]
\end{theorem}
\begin{proof}
By \eqref{eq:source} and \eqref{eq:stationary}, for every $\mu>0$,
\[
R\ln2\le\mu P_F+\frac1{2\pi}\int\sum_jg_\mu\bigl(\sigma_j(H(\omega))^2\bigr)\dd\omega,\qquad g_\mu(s)=-\ln(1-e^{-\mu/s}),
\]
with source power $P_F\le\delta^2P_{\rm abs}/(\gamma e_\gamma)$. On $0<s\le\eta/\gamma$ we have $g_\mu(s)\le s\,\mu^{-1}\sup_{t\ge\mu\gamma/\eta}\phi(t)$ with $\phi(t)=-t\ln(1-e^{-t})$, so Lemma~\ref{lem:sum} bounds the integral by $(\eta M/\mu)\sup_{t\ge\mu\gamma/\eta}\phi(t)$. The function $\phi$ attains its maximum $(\ln2)^2$ at $t=\ln2$ and decreases beyond it. With $\tau=\mu\gamma/\eta$,
\[
\frac{R\ln2}{M\gamma}\le\min_{\tau>0}\Bigl[\tau E+\frac1\tau\sup_{t\ge\tau}\phi(t)\Bigr].
\]
For $E\le1$ take $\tau=\ln(1+1/E)\ge\ln2$; the bracket is $(E+1)\ln(E+1)-E\ln E$. For $E\ge1$ take $\tau=\ln2/\sqrt E\le\ln2$; the bracket is $2\ln2\sqrt E$.
\end{proof}
The two regimes have a simple reading. At low power the converse has the thermal-entropy form of a mode-density bound with effective density $M\gamma$ and relaxed efficiency $\eta\delta^2/\gamma^2$; this efficiency is not the sharp material comparison coefficient $\eta c_d$ of \eqref{eq:frontier}, and the two inequalities can be imposed jointly. At high power the response must be spread over a band wider than $\gamma$, the sum rule lowers its level in proportion, and the upper bound grows only as the square root of the power and of the number of active modes. A closely related norm-constrained capacity optimization for spatial electromagnetic channels was developed by Amaolo et al.\ \cite{Amaolo2024}, first circulated in 2024 and published in March 2026. Their structural optimization under Maxwell's equations bounds the classical Shannon capacity through the spatial Green function and input power constraints, whereas the present result integrates over frequency the temporal response of a passive modulated state-space model and prices the absorbed optical power. The observability Gramian and its frequency integral are standard tools of linear systems \cite{BoydBarratt1991}; the resource count relies on the absorption-constrained physical source. A recent perspective on electromagnetic information theory for programmable metasurfaces \cite{DelHougne2026} likewise distinguishes platform-specific performance bounds from the physical resources required to achieve them, and its broader questions about spatial and programmable systems are not resolved by the finite-mode model here. See also the tutorial of Miller and Monticone \cite{MillerMonticone2026}; the counting of communication modes is reviewed in \cite{MillerWaves2019}.

For comparison with realizable architectures, let $M$ independent rings share the absorbed power equally.
\begin{enumerate}
\item With return-to-zero binary symbols, and with the coupling and the symbol time optimized, a floating-point optimization gives the ratios of the achieved rate to $M\gamma\Psi(E)$ shown in Table~\ref{tab:sharp}; they lie between $0.35$ and $0.65$ for $10^{-4}\le E\le10^{4}$ and increase as $E\to0$.
\item With the matched-linewidth codes of the next chapter, optimized over the fixed scaled-linewidth families, $R/(M\gamma\,2\sqrt E)\to K_1/2$ as $E\to\infty$, where $K_1^2=\sup_{b>0}2bc(b)^2$. Free-endpoint computations give $K_1\gtrsim1.128$, hence a numerically achievable fraction near $0.56$. A sampled numerical upper estimate, $1.355$, is not a certified global bound, and it must be distinguished from the analytic global bound. The detailed waveform theory and calculations are given in the next chapter.
\end{enumerate}

\begin{table}[htbp]
\centering
\caption{Mode-count bound and binary ring banks, per active mode and in units of $\gamma$. The binary-ring column contains floating-point achievable-rate estimates, not certified optima.}\label{tab:sharp}
\begin{tabular}{rrrr}\toprule
$E$ & $\Psi(E)$ & binary rings & ratio\\\midrule
$10^{-4}$ & 0.00147 & 0.00096 & 0.65\\
$10^{-2}$ & 0.0809 & 0.0408 & 0.50\\
$1$ & 2.00 & 0.695 & 0.35\\
$10^{2}$ & 20.0 & 7.39 & 0.37\\
$10^{4}$ & 200 & 74.3 & 0.37\\\bottomrule
\end{tabular}
\end{table}
In linear response the source is $-i\sum_kv_k(t)\Pi_ka_0$ for $K$ real drives with fixed patterns $\Pi_k$ and lies in a fixed space of dimension at most $K$, so the proof gives the bound with $M$ replaced by $\min(M,K)$. A chain of $M$ all-pass rings under one common drive is an example: the slew of its output is $M$ times that of one ring, but its response below the frequency $M\kappa$ is not, and the rate does not gain the factor $\sqrt M$. For the exact nonlinear dynamics only the bound with $M$ is proved. Whether complex coupling modulation can approach the high-power coefficient $2$ of Theorem~\ref{th:modes}, and whether the number of independent control directions can replace $M$ in the exact nonlinear problem, remain open; neither follows from the rank reduction in linear response.

\begin{corollary}\label{cor:area}
Let a chip carry $n_{\rm a}$ active modes per unit area and remove an absorbed optical heat flux $q$. Then the rate per unit area satisfies
\[
\frac RS\le n_{\rm a}\gamma\,\Psi\!\Bigl(\frac{\eta\,\delta^2q}{n_{\rm a}\gamma^3e_\gamma}\Bigr)\le2\,\delta\sqrt{\frac{\eta\,n_{\rm a}\,q}{\gamma\,e_\gamma}},
\]
and the numerical ring-bank comparison is given in Table~\ref{tab:sharp}.
\end{corollary}
\begin{proof}
Apply Theorem~\ref{th:modes} with $M=n_{\rm a}S$ and $P_{\rm abs}=qS$.
\end{proof}
Above $E=1$ the rate density is thus proportional to $\delta/\sqrt\gamma$, to the square root of the heat flux and to the square root of the density of active modes; below $E=1$ it is proportional to the heat flux and depends on the mode density only logarithmically. A crude geometric count of electromagnetic modes therefore enters at most as a square root. For the ring benchmark of Appendix~\ref{app:device-benchmarks} ($\gamma=1.64\times10^{11}\ \mathrm{s^{-1}}$, $\delta=2.40\times10^{10}\ \mathrm{s^{-1}}$, $\eta=0.25$, $\lambda_0=1310$ nm), a pitch of $30\ \mu$m and $q=1\ \mathrm{W/cm^2}$ give $E\approx2.0$, and the square-root form of the corollary gives $R/S\le5\times10^{20}\ \mathrm{bit\,s^{-1}m^{-2}}$, about $500$ Tb/s per square millimetre. This limit assumes an ideal receiver and counts only absorbed optical heat. The three-dimensional transceiver array of \cite{Daudlin2025} reaches $5.3$ Tb/s per square millimetre, two orders of magnitude below it: in present devices the binding costs are electronic and thermal, not optical absorption.

When link-level costs are included, with a static power $P_0$ per element and a dynamic minimum $p_1(r)$ at element rate $r$, a total heat flux $q_{\rm tot}$ and an element density $n$ give $R/S=nr$ with $n[P_0+p_1(r)]\le q_{\rm tot}$. Hence
\[
\frac RS\le\max_r\frac{q_{\rm tot}\,r}{P_0+p_1(r)}=\frac{q_{\rm tot}}{E_{\rm bit}^*},
\]
attained at the energy-optimal element rate $r_*$ if fabrication allows the density $q_{\rm tot}/[P_0+p_1(r_*)]$; otherwise $R/S\le n\,p_1^{-1}(q_{\rm tot}/n-P_0)$. With the illustrative values $E_{\rm bit}^*\approx120$ fJ, $r_*\approx0.4$ Tb/s and $q_{\rm tot}=100\ \mathrm{W/cm^2}$, this is about $8$ Tb/s per square millimetre at $21$ elements per square millimetre, and in this partial accounting model the heat flux, not the footprint, is the binding resource. The numerical assumptions are not a measured wall-plug optimum, and later chapters revise the accounting of the receiver and the electrical power.

A different architectural budget constrains the sum of the output couplings. The finite-state law \eqref{eq:uniformcube} counts the internal modes and the largest output coupling, but under a fixed total readout budget the more relevant quantity is $K_{\rm out}=\operatorname{tr}(C^*C)$. Assume that the common stable reference generator $A=-ih_0-(\Gamma+C^*C)/2$ satisfies $\|A\|\le A_*$ and has $N$ internal dimensions, and let $P_A=P$ be the active projector used above. The nonlinear message-dependent source $-i\Delta h_m a_m$ lies in the range of $P_A$ and has mean squared norm at most $\delta^2P_{\rm abs}/(\gamma e_\gamma)$. The output response to this source is $\sqrt\eta C(i\omega-A)^{-1}P_A$; by the steady-state power identity and the Cauchy--Schwarz inequality its squared operator norm is at most $\eta/\gamma$, and for $|\omega|>A_*$ its $j$th singular value is at most $\sqrt\eta\,\sigma_j(C)/(|\omega|-A_*)$. The bosonic entropy dual $-\ln(1-e^{-t})$, from the standard maximum-entropy and quantum-capacity framework \cite{Holevo1998,Bardhan2016}, consequently gives, for every $\mu>0$,
\begin{equation}\label{eq:readout}
\begin{split}
 R\ln2\le{}&\mu\frac{\delta^2P_{\rm abs}}{\gamma e_\gamma}+\frac{\zeta(3/2)}{2\sqrt\pi}\sqrt{\frac{\eta}{\mu}}\|C\|_{S_1}\\
 &+\frac{NA_*}{\pi}[-\ln(1-e^{-\mu\gamma/\eta})].
\end{split}
\end{equation}
Here the complex Fourier density is $\dd\omega/(2\pi)$ over the full line. To obtain the dual, subtract the common field, bound the energy of the source and diagonalize each response matrix; subadditivity and the thermal maximum-entropy bound then give the sum of scalar duals. The high-frequency integral uses $\int_0^\infty-\ln(1-e^{-x^2})\dd x=\sqrt\pi\zeta(3/2)/2$, and the finite-band term uses the operator bound. For fixed $N,A_*,C$ the steady convolution is justified by stable transients of zero rate, or by periodic approximation on long intervals with guards, and the same proof applies to a uniformly stable family with uniform bounds and a controlled boundary term. In particular, $\|C\|_{S_1}^2\le NK_{\rm out}$ gives the high-rate consequence
\[
 P_{\rm abs}\ge(1-o(1))\frac{16\pi(\ln2)^3}{27\zeta(3/2)^2}\frac{\gamma e_\gamma R^3}{\eta\delta^2 NK_{\rm out}}.
\]
The dimensionless constant is $C_{\mathbb C}\simeq0.09084715$. For fixed total readout the denominator improves only linearly with the number of modes; if each mode has its own comparable readout resource, it can grow quadratically. This concerns the converse; it is neither a general equality nor a geometric mode-counting theorem. In limits of varying dimension the last term of \eqref{eq:readout} must be controlled, so one cannot silently take $N\propto R$ in the fixed-architecture asymptotics. An area bound requires an independently certified $N$ and readout budget from electromagnetic, fabrication and packaging constraints.

The experimental motivation is concrete. In the five-channel silicon microring modulator reported by Yuan et al.\ \cite{Yuan2024}, two separately driven junction segments form an optical digital-to-analogue converter for four-level modulation. Such a device is not described by a count of received temporal modes alone: an internal-state realization, its active drive patterns, the actual optical absorption and the output coupling must all be calibrated. Chapter~\ref{ch:record-preserving-control} uses the reported device parameters in finite-rate models; it does not infer a wall-plug budget from the optical inequalities of this chapter. The coupling-modulated microring experiments \cite{Sacher2013} and the dual-cavity proposal \cite{Lin2013} also illustrate why a linewidth alone is not a universal bound on modulation speed. A finite-state description with fixed observed output coupling has to be justified before the corresponding converse is applied. In particular, a travelling-wave phase shifter or a Mach--Zehnder interferometer represented by chains of internal modes requires an independently controlled approximation and an accounting of the coupler arms; no bound on a continuum mode density follows from merely counting discretization variables.

The conclusions separate three resource regimes: a scalable internal architecture at prescribed receiver mode density, a fixed finite-state architecture with bounded readout, and an architecture with a fixed number of active modes. The first has a sharp capacity frontier under the assumptions of its scalable class; for the other two we have necessary bounds, not general achievability statements. The high-rate limits are formal limits of the envelope model at fixed resource bounds, taken after the long-code limit, and they must be interpreted within the optical bandwidth, the range of material response and the independent physical calibration of the model. For fair independent raw bits with average error probability $p<1/2$, the Holevo and entropy converses remain necessary with $R$ replaced by $R_b[1-h_2(p)]$; no equality at finite deadline follows.

These inequalities deliberately relax the physically admissible source alphabet to obtain tractable converses. We have seen how the relative degree and the mode resources constrain the best possible output. The remaining question is whether a real bounded modulation can generate the ensembles that would attain those bounds. The next chapter addresses it through the real and vector waveform capacities and their exact nonlinear realizations, without repeating the optical absorption or spectral arguments.
%% ===== end chapter07.tex =====
%% ===== chapter08.tex =====
\chapter{Sharp Energy--Rate Limits and Waveform Capacity}
\chaptermark{Sharp Energy--Rate Limits and Waveform Capacity}
\label{ch:waveform-capacity}
The source relaxation of Chapter~\ref{ch:photonic-information} need not be realizable by a bounded physical control: a real detuning acts on a complex field but has only one instantaneous direction. This chapter develops a waveform capacity for real signals under a peak bound on the derivative, proves its superadditivity with free endpoints, identifies the sharp nonlinear coefficient of a single cavity, extends the construction to Hermitian multimode control, and separates the optimized pump and heat laws when the linewidth varies. The comparison with Gaussian probes treats fixed loss and ideal lossless operation as distinct models.

Use the photon and entropy conventions of Section~\ref{sec:optical-absorption}: $S_2$ is von Neumann entropy in bits, $G$ is bosonic entropy in nats, $\G=G/\ln2$, and $h_2$ is binary entropy in bits. HSW coding and constrained quantum-channel coding \cite{Schumacher1997,Holevo1998,HolevoConstrained1997} apply to finite waveform alphabets, but they do not determine which alphabet the cavity can generate. The classical peak-constrained capacity and the capacity of quantum Gaussian channels \cite{HolevoGaussian1999,HolevoWerner2001,Wolf2006} are related but distinct problems.

\section{Physical Control and Waveform Capacity}\label{sec:wave}
For $L>0$, let $\mathcal W_0(L)$ be the real absolutely continuous waveforms $f$ on $[0,L]$ satisfying $f(0)=f(L)=0$, $|f'|\leq1$ a.e.; let $\mathcal W(L)$ omit only the terminal condition, keeping $f(0)=0$. For finite ensembles on these sets let $\C_0(L)$ and $\widetilde\C(L)$ be the suprema of $S_2(\E|f\rangle\langle f|)$ on the corresponding Fock space; the labels are classical and the outputs are coherent states. The constraint bounds the peak of the derivative, not a quadratic average input power. Peak-limited classical channels also require their own capacity analysis \cite{Smith1971,Dabora2024,Peleg2024,Peleg2025}, but their Gaussian observation channels differ from the joint-measurement channel of coherent states defined here.

\begin{lemma}\label{lem:continuity}
 On a fixed interval, the entropy of an average coherent state is uniformly continuous under uniform $L^2$ perturbations of its amplitude ensemble, provided the amplitudes have a common $H^1$ bound.
\end{lemma}
\begin{proof}
Use the orthonormal cosine basis, including the constant mode, which diagonalizes the Neumann derivative form on $H^1$. If $\|f'\|^2\leq M$, the mean photon number in mode $j\geq1$ is at most $ML^2/(\pi j)^2$, so the entropy of the modes beyond $J$ is bounded, uniformly in the ensemble, by the summable tail $\sum_{j>J}\G(ML^2/(\pi j)^2)$; the Araki--Lieb and subadditivity inequalities control the difference between the full and the reduced entropy. The first $J+1$ oscillators have a uniform energy bound, and by the coherent-state overlap and the convexity of the trace distance their average states are within the uniform amplitude distance of each other. Apply energy-constrained entropy continuity for finitely many oscillators \cite{Winter2016}, and then let $J\to\infty$. The argument applies to real or complex functions and to conditional finite ensembles with the same bound.
\end{proof}

\begin{theorem}\label{th:wave}
 There exists a finite strictly positive constant
 \begin{equation}\label{eq:cstar}
 c_*=\sup_{L>0}\C_0(L)/L=\lim_{L\to\infty}\C_0(L)/L.
 \end{equation}
 For $L\geq1$, put $m_L=2\lceil L\rceil+5$. Then
 \begin{equation}\label{eq:brackets}
 \frac{\widetilde\C(L)-\log_2 m_L}{L+1}\leq c_*\leq
 \frac{\widetilde\C(L)+\log_2 m_L+\G(L(L+1)^2)}{L}.
 \end{equation}
 Both finite-interval suprema can be approximated with finite dictionaries; in particular \eqref{eq:brackets} and a finite dictionary approximation of $\widetilde\C(L)$ give a convergent two-sided procedure.
\end{theorem}
\begin{proof}
Concatenating zero-endpoint waveforms proves the superadditivity of $\C_0$, and two distinct waveforms give positivity. For a uniform linear bound, expand a zero-endpoint waveform in the real sine basis: the mean squared coefficients satisfy the derivative budget $\sum_{j\geq1}(\pi j/L)^2n_j\leq L$, and the entropy per mode is at most $G_{\mathbb R}(n_j)/\ln2$, where
\[
 G_{\mathbb R}(n)=G((\sqrt{1+4n}-1)/2).
\]
A dual estimate, made explicit below, yields $\C_0(L)\leq C L$, and the continuous superadditivity argument, which concatenates a fixed interval many times and appends zeros, gives \eqref{eq:cstar}.

For the left inequality in \eqref{eq:brackets}, partition the endpoints $f(L)$ into unit bins. The entropy of a mixture is at most the entropy of its labels plus the average conditional entropy, so some bin retains entropy at least $\widetilde\C(L)-\log_2 m_L$, up to an arbitrarily small error. Append a ramp of duration 1 to the common center of that bin. Then choose a second waveform independently from the same conditional ensemble, append it in reverse together with its reversed ramp, and return to zero. On the two original intervals of length $L$ the ensemble is a product of the two conditioned ensembles, and discarding the outputs of the ramps does not increase the Holevo information. Hence $\C_0(2L+2)\geq2(\widetilde\C(L)-\log_2 m_L)$.

For the right inequality, split a long zero-endpoint waveform into blocks of length $L$, extending the last block by zero if necessary. Round each initial value to the nearest integer and reveal the sequence of labels to the receiver. The first label is known and each subsequent label differs from its predecessor by at most $L+1$, so the entropy cost is at most $\log_2 m_L$ per block, independently of the total duration. Conditioned on all labels, displace each block by its labeled initial value and project it onto the orthogonal complement of the constant function. The projected ensemble is the projection of a member of $\mathcal W(L)$, since the unknown initial residual is constant, and passive projection cannot increase the Holevo quantity. The remaining constant mode has mean photon number at most $L(L+1)^2$. Entropy subadditivity bounds each block by $\widetilde\C(L)+\G(L(L+1)^2)$, and adding the label cost and passing to the limit proves the upper bound.

For fixed $L$, linear interpolation on a uniform grid, with slopes rounded to a finite mesh of $[-1,1]$, approximates every member of $\mathcal W(L)$ uniformly with a uniform derivative bound, and all approximants start at zero. Lemma~\ref{lem:continuity} then shows that the optimal entropy of the finite dictionary, obtained by optimizing the probabilities on a simplex, converges to $\widetilde\C(L)$. If zero endpoints are required, one may instead round the values on an aligned, sufficiently fine grid with the same Lipschitz bound, or use the ramp-and-reversal construction. The width of \eqref{eq:brackets} is $O(\log L/L)$, since the left inequality gives $\widetilde\C(L)=O(L+\log L)$. Finite-dimensional oscillator continuity and the explicit summable tail of Lemma~\ref{lem:continuity} also supply error tolerances for the dictionary approximation. This is a convergence scheme, not an algorithm of polynomial complexity.
\end{proof}

The sine-mode estimate in this proof yields a useful analytic upper bound. Put
\[
 z_{\mathbb R}(t)=\sup_{n\geq0}\{G(n)-tn(n+1)\},\qquad
 D_{\mathbb R}=\frac1\pi\int_0^\infty z_{\mathbb R}(u^2)\dd u.
\]
Since the integrand decreases, the dual sum over sine modes is bounded by its integral, and for every $L$
\[
 \C_0(L)/L\leq\frac{\mu+D_{\mathbb R}/\sqrt\mu}{\ln2},\qquad
 c_*\leq \frac{3(D_{\mathbb R}/2)^{2/3}}{\ln2}.
\]
Since $z_{\mathbb R}(t)=\int_0^\infty[\ln(1+1/n)-t(2n+1)]_+\dd n$, Tonelli's theorem gives
\begin{equation}\label{eq:Dr}
 D_{\mathbb R}=\frac{2}{3\pi}\int_0^\infty
 \frac{[\ln(1+1/n)]^{3/2}}{\sqrt{2n+1}}\dd n.
\end{equation}
For a derivative bound $b\geq0$, time dilation and unitary amplitude rescaling identify the corresponding ensemble of length $L$ with a unit-derivative ensemble of length $Lb^{2/3}$, whose open-endpoint capacity is $\widetilde\C(Lb^{2/3})$; at $b=0$ it vanishes, since the initial value is zero. By the endpoint-bin argument the bound $\widetilde\C(l)\leq c_*(l+1)+\log_2(2\lceil l\rceil+5)$ also holds for $0<l<1$.

The preceding brackets give explicit error control for the finite-length approximation. The free-endpoint concatenation can in fact be strengthened without paying any reset cost: the next lemma uses the information already carried by the first output block to account for the displacement of the second.
\begin{lemma}\label{lem:super}
Let $Q_1$ and $Q_2$ be finite ensembles in $\mathcal W(L_1)$ and $\mathcal W(L_2)$. Let $Q$ be the ensemble on $[0,L_1+L_2]$ of the waveforms equal to $g_1$ on $[0,L_1]$ and to $g_1(L_1)+g_2(\cdot-L_1)$ afterwards, with $g_1$, $g_2$ independent. Then $S(Q)\ge S(Q_1)+S(Q_2)$, where $S$ is the entropy in bits of the average state.
\end{lemma}
\begin{proof}
Group the first waveforms by their endpoint $e$, with probabilities $p_e$ and conditional average states $\rho_1^e$. A constant real shift of a real coherent amplitude is a displacement $D_e$, so the average state of $Q$ is $\sum_ep_e\,\rho_1^e\otimes D_e\rho_2D_e^*$. Its entropy is the average entropy of the terms, $\sum_ep_eS(\rho_1^e)+S(\rho_2)$, plus the Holevo quantity of the ensemble $\{p_e,\rho_1^e\otimes D_e\rho_2D_e^*\}$. The latter does not increase under the partial trace over the second interval, so it is at least $S(\rho_1)-\sum_ep_eS(\rho_1^e)$, and adding gives the claim.
\end{proof}
\begin{theorem}\label{th:super}
$\widetilde{\mathcal C}$ is superadditive and
\[
c_*=\lim_{L\to\infty}\frac{\widetilde{\mathcal C}(L)}L=\sup_{L>0}\frac{\widetilde{\mathcal C}(L)}L .
\]
In particular $c_*\ge S(Q)/L$ for every finite ensemble $Q$ in $\mathcal W(L)$. The same holds for the leaky constant $c(b)$ introduced in Section~\ref{sec:linewidth} with free-endpoint ensembles starting at zero, with the shifted continuation given by the homogeneous decay.
\end{theorem}
\begin{proof}
Superadditivity is Lemma~\ref{lem:super}, so the limit exists and equals the supremum, and the two-sided estimate of Theorem~\ref{th:wave}, $[\widetilde{\mathcal C}(L)-\log_2m_L]/(L+1)\le c_*\le[\widetilde{\mathcal C}(L)+O(\log L)]/L$, identifies it with $c_*$. For $b>0$ the shift $D_e$ is replaced by the displacement through the free decay $e\,e^{-bs}$ of the endpoint value, and the comparison with zero-endpoint ensembles is the return argument of Section~\ref{sec:linewidth}.
\end{proof}
As a first numerical benchmark, the upper estimate \eqref{eq:Dr} gives $D_{\mathbb R}\simeq0.4224571811$ and hence numerically $c_*\leq1.5350796972$. A lower estimate uses, with uniform weights, all piecewise linear zero-endpoint waveforms with $m$ equal steps of duration $h$ and slopes $\pm1$, exactly $m/2$ of the slopes being positive. The real coherent Gram matrix divided by the number $M=\binom{m}{m/2}$ of words is
\[
 K_{ij}=M^{-1}\exp(-h^3 d_{ij}^2/2),\qquad
 d_{ij}^2=\sum_{k=1}^m\frac{u_{k-1}^2+u_{k-1}u_k+u_k^2}{3},
\]
where $u_k$ are the differences of the two cumulative sums of unit-step slopes and $u_0=u_m=0$. Its eigenvalues $\ell_j$ give the lower bound $-\sum_j\ell_j\log_2\ell_j/(mh)$ for $c_*$. The values in Table~\ref{tab:wave} were recomputed independently by symmetric eigensolution and bounded scalar minimization of the negative rate; they are numerical estimates, not interval-arithmetic certificates, while the analytic estimates and Theorem~\ref{th:wave} provide the corresponding exact variational bounds.
\begin{table}[htbp]
 \centering
 \caption{Uniform zero-endpoint waveform constellations. $h$ is a numerically optimized step length; the inverse cube is the associated dimensionless achievable power coefficient.}\label{tab:wave}
 \begin{tabular}{rrrrr}\toprule
 $m$ & $M$ & $h$ & rate & inverse cube\\\midrule
 2 & 2 & .808801 & .504503 & 7.787672\\
 4 & 6 & .728951 & .690860 & 3.032702\\
 6 & 20 & .689582 & .793083 & 2.004673\\
 8 & 70 & .665575 & .859215 & 1.576502\\
 10 & 252 & .649146 & .906118 & 1.344144\\
 12 & 924 & .637063 & .941409 & 1.198575\\\bottomrule
 \end{tabular}
\end{table}
\noindent The analytic dual integral gives the numerical upper estimate $1.5350796972$, and the balanced-word benchmark gives $0.941409$. The latter is not the best available lower estimate, since free-endpoint alphabets permit a stronger calculation. Table~\ref{tab:cstar} gives the improved numerical lower estimates. The ensembles consist of the $2^N$ words with slopes $\pm1$ on $N$ steps of duration $h$, starting at zero with a free endpoint. In the upper part of the table the words are equiprobable; in the lower part the probabilities are optimized by the iteration $p_j\leftarrow p_j\exp D_j/Z$, where $D_j$ is the relative entropy of the $j$th state to the average state, which increases the entropy \cite{Nagaoka1998,LiCai2020}. Every iterate gives a valid bound.
\begin{table}[htbp]
\centering
\caption{Lower bounds $S(Q)/(Nh)$ on $c_*$ from free-endpoint ensembles.}\label{tab:cstar}
\begin{tabular}{lrrrr}\toprule
weights & $N$ & $h$ & entropy (bits) & bound\\\midrule
equal & 4 & 0.668 & 2.810 & 1.052\\
equal & 8 & 0.602 & 5.476$^{\dagger}$ & 1.137\\
equal & 12 & 0.581 & 8.145 & 1.169\\
equal & 14 & 0.5745 & 9.475 & 1.178\\\midrule
optimized & 10 & 0.48 & 5.823 & 1.213\\
optimized & 12 & 0.47 & 6.950 & 1.232\\
optimized & 13 & 0.47 & 7.573 & 1.239\\\bottomrule
\end{tabular}
\end{table}

\noindent $^{\dagger}$ Direct evaluation of the equal-weight Gram matrix at the printed step $h=0.602$ gives 5.47351805 bits and the rate 1.13652784, which still rounds to 1.137. The tabulated 5.476 bits comes from an earlier optimization whose settings could not be reconstructed (Appendix~\ref{app:numerical}).\par\medskip

Together with the analytic upper bound evaluated numerically above, the floating-point estimates give
\[
1.239\lesssim c_*\lesssim1.5351,\qquad 0.2764\lesssim c_*^{-3}\lesssim0.525 .
\]
The ratio of the two bounds on the cubic power coefficient is $1.90$, compared with $4.34$ when the balanced-word estimate of Table~\ref{tab:wave} is used.

Three further numerical observations indicate where the constant lies; none of them is a bound beyond those already stated.
\begin{enumerate}
\item For equal weights and fixed $h$ the computed entropy is affine in $N$ to five digits from $N=6$ on: at $h=0.55$, $S_N=0.68106\,N-0.4747$ for $6\le N\le12$. The fitted entropy rate of the independent $\pm1$ process at this step is $0.68106/0.55=1.2383$, and the sampled maximum of the fitted rate over $h$ is $1.238$, near $h=0.55$.
\item The R\'enyi entropy rate of order two of the same process is the logarithm of the top eigenvalue of a one-dimensional transfer operator acting on the difference of two replicas; its maximum over $h$ is $1.0388$, at $h=0.739$. Since the von Neumann entropy dominates it, the variational principle for the transfer operator gives an independent lower-bound method (the quoted decimal is not interval-certified), and the transfer operator reproduces the Gram-matrix increments to eight digits. The rates of orders three and four at $h=0.55$ are $0.874$ and $0.819$.
\item The optimized bounds at lengths $4.8$, $5.6$ and $6.1$ fit $1.34-0.62/L$. The optimal weights are far from uniform, with a ratio of smallest to largest weight below $10^{-7}$ at $N=12$, so the optimal process on a fine grid is not the independent one. A value of $c_*$ above $1.3$ is plausible.
\end{enumerate}
The upper bound is not improved here, and a Gaussian comparison state cannot improve it along the following route: in the minimax form of the capacity, $\widetilde{\mathcal C}(L)\le\max_f\langle f|{-\log_2\sigma}|f\rangle$, the Gaussian dual used for the derivative relaxation gives a quadratic objective whose derivative-budget penalty is saturated by the bang-bang waveforms. A stronger certificate will therefore need non-Gaussian comparison states. This observation concerns the particular Gaussian dual construction; it is not an impossibility theorem for all Gaussian bounds.

The relaxed complex coefficient is $C_{\mathbb C}\simeq0.090847153$ (Chapter~\ref{ch:photonic-information}), whereas even the real-source relaxation gives $c_*^{-3}\ge4(\ln2)^3/(27D_{\mathbb R}^2)\simeq0.276444031$. The strict inequality does not depend on these decimals: $G_{\mathbb R}(n)<G(n)$ for $n>0$, and the one-mode dual maximum has positive finite variance for each $t>0$, so $z_{\mathbb R}(t)<-\ln(1-e^{-t})$ and $D_{\mathbb R}<D_{\mathbb C}=\zeta(3/2)/(2\sqrt\pi)$. The exact value of $c_*$, the optimal process and a certified sharper non-Gaussian upper bound remain open. In particular, whether the entropy of the independent sign process is asymptotically affine in the word length, rather than merely well fitted by an affine function at the computed lengths, remains an analytic question. The Gram-matrix calculations use the nonzero eigenvalues of the weighted coherent-state Gram matrix, which equal the nonzero eigenvalues of the average state. For free-endpoint leaky words one integrates the first-order equation exactly on each interval of piecewise-constant drive and uses the resulting $L^2$ distances in the same Gram matrix. This provides a reproducible finite-dimensional recipe, not a certified continuum computation. Unless stated otherwise, the numbers here and below are floating-point evaluations, not interval-certified computations.

\section{Sharp Limits for Single-Cavity and Multimode Systems}\label{sec:sharp}
The waveform constant acquires its physical meaning through an exact inverse-dynamics construction. The comparison is now with the same nonlinear cavity and the same peak control, not with a free source under an average derivative constraint. Let
\begin{equation}\label{eq:ring}
 \dot a=-(\beta+iv)a+\beta A_0,\qquad |v(t)|\leq\delta,\quad v(t)\in\mathbb R,
 \quad a(0)=A_0>0,\quad 0<\delta<\beta.
\end{equation}
The parameters $\beta,\gamma,\kappa,\eta,\delta$ are fixed, with $\gamma,\kappa>0$, $2\beta=\gamma+\kappa$ and $0<\eta\leq1$, and the available output after a common displacement is $\sqrt{\eta\kappa}\,a$. The incoming coherent pump is fixed and common to all messages, with $P_{\rm pump}=e_\gamma\beta^2A_0^2/\kappa$. The code controls may be arbitrary measurable real detunings that depend on the encoded message, but not on feedback from the receiver. The receiver may use arbitrary quantum measurements on the entire finite coding block and, optionally, on the tail under a common subsequent control. The mean absorbed power is $P_{\rm abs}=\gamma e_\gamma\E\langle |a|^2\rangle$, where $\langle\cdot\rangle$ is the time average over the block. The operational rate is the usual long-block rate with vanishing error at each fixed pump, followed by optimization over the pump power; a startup transient from a common preparation and a terminal tail under common control do not affect it. Peak current, slew rate, additional optical modes, nonlinear optical response of the material and finite receiver bandwidth are not part of this ideal model.

\begin{lemma}\label{lem:invariant}
 Writing $\epsilon=\delta/\beta$, every controlled solution of \eqref{eq:ring} satisfies
 \[
 |a|\leq A_0,\quad |a-A_0|\leq\epsilon A_0,\quad
 |\arg a|\leq\arcsin\epsilon,\quad |a|\geq A_0\sqrt{1-\epsilon^2},\quad
 \Rea a\geq A_0(1-\epsilon^2).
 \]
\end{lemma}
\begin{proof}
The radial differential inequality gives $|a|\leq A_0$, and Duhamel comparison with $v=0$ then yields $|a-A_0|\leq\delta A_0/\beta$. This disk avoids zero, which gives the angular bound. The radial equation $\dot r=-\beta r+\beta A_0\cos\theta$ gives the lower radial bound, and multiplication by $\cos\theta\geq\sqrt{1-\epsilon^2}$ yields the bound on the real part.
\end{proof}

\begin{theorem}\label{th:sharp}
 Let $P_{\rm abs}^{\min}(R)$ be the infimum of mean absorbed power over reliable rate-$R$ communication schemes in \eqref{eq:ring}, optimizing the common pump amplitude. Then
 \begin{equation}\label{eq:sharp}
 \lim_{R\to\infty}\frac{P_{\rm abs}^{\min}(R)}{R^3}
 =\frac{\gamma e_\gamma}{\eta\kappa\delta^2 c_*^3}.
 \end{equation}
\end{theorem}
\begin{proof}
We give both the converse and the construction; the order of the coding and scaling limits is important.

\emph{Converse.} Introduce $\Omega=(\eta\kappa\delta^2 A_0^2)^{1/3}$, $s=\Omega t$, $z(s)=a(s/\Omega)/A_0$, and the unitarily time-rescaled received amplitude $b(s)=\sqrt{\eta\kappa/\Omega}\,a(s/\Omega)=(\Omega/\delta)z(s)$. It obeys
\[
 b'=\frac\beta\delta(1-z)-i\frac v\delta z,
 \qquad |b'|\leq2,
\]
where $v$ on the right is evaluated at $s/\Omega$; the last bound is uniform by Lemma~\ref{lem:invariant}. For fixed $L\geq1$, split the rescaled coding time into blocks of length $L$ and reveal the sequence of complex initial amplitudes rounded to a unit square lattice. The first rounded value is known, and successive lattice values differ by at most $2L+2$, so the entropy of all labels is at most $C\log(2+L)$ bits per block with a universal constant $C$, not $O(\log A_0)$ per block. This conditional counting is needed because the coding duration is sent to infinity first.

Condition on the entire label sequence, let $q$ be the initial label of a block and put $z_q=\delta q/\Omega$. After subtraction of the common free response initialized at $q$, the displaced field on the block is exactly
\[
 d(s)=e^{-\beta s/\Omega}(b(0)-q)-i\int_0^s e^{-\beta(s-u)/\Omega}\frac{v(u)}\delta z(u)\dd u.
\]
Since $|b'|\leq2$, it differs in $L^2(0,L)$, uniformly over all labels and messages, by $o_\Omega(1)$ from
\[
 e^{-\beta s/\Omega}(b(0)-q)-iz_q\int_0^s v(u)/\delta\dd u.
\]
For fixed $L$ both have uniform $H^1$ bounds, independent of the possibly large common amplitude $b(0)$. Project off the single real free-response mode $e^{-\beta s/\Omega}$. By Lemma~\ref{lem:continuity} the projected entropy differs by $o_\Omega(1)$ from that of the projected real waveform, with common complex phase and derivative bound $|z_q|$, whose Holevo entropy is at most $\widetilde\C(L|z_q|^{2/3})$ by the passive projection and dilation argument. After the common displacement the discarded mode has energy at most $C(1+L)^3$, hence entropy $O(\log(2+L))$. By \eqref{eq:brackets}, the conditional block entropy is bounded above by
\[
 c_* L|z_q|^{2/3}+O(\log(2+L))+o_\Omega(1),
\]
where all errors are uniform in the labels and $|z_q|\leq1+O(\Omega^{-1})$. Conditional on the message, the output of the whole code is a pure coherent state, so entropy subadditivity and the finite bound on the label entropy apply even to codes with arbitrary memory.

Averaged over the blocks and labels, $\E |z_q|^{2/3}$ differs from the time average of $\E|z|^{2/3}$ by $o_\Omega(1)$ for fixed $L$, and concavity gives the bound $(\E\langle |z|^2\rangle)^{1/3}$. The last partial block may be padded with common control. An observed tail contributes only one extra complex free-response mode for the scalar cavity, with entropy $O(\log(1+A_0^2))$ at fixed pump, so it has zero rate cost after the long-code limit. The Holevo bound and Fano's inequality give
\[
 \frac R\Omega\leq c_*(\E\langle |z|^2\rangle)^{1/3}
 +O\left(\frac{\log(2+L)}L\right)+o_\Omega(1)
\]
for reliable rates with vanishing error. The long-block limit is taken first, then $\Omega\to\infty$ at fixed $L$, and $L\to\infty$ last. By \eqref{eq:stationary} a bounded $A_0$ gives a bounded rate, so high rates require $\Omega\to\infty$. Lemma~\ref{lem:invariant} bounds $\E\langle |z|^2\rangle$ away from zero, so after these limits the additive errors are also relative errors. Since $\Omega^3\E\langle|z|^2\rangle=\eta\kappa\delta^2P_{\rm abs}/(\gamma e_\gamma)$, the lower bound in \eqref{eq:sharp} follows.

\emph{Achievability.} Fix any finite ensemble of waveforms in $\mathcal W_0(L)$ and concatenate its letters at zero endpoints. Prescribe the normalized imaginary coordinate $Y(t)=\Ima(a/A_0)$ by
\[
 Y(t)=\frac\delta\Omega (1-\xi_\Omega) f(\Omega t),\qquad \xi_\Omega\downarrow0.
\]
using in each block the waveform with its local time origin. With $X=\Rea(a/A_0)$ and $W=X^2+Y^2$, the inverse dynamics is
\begin{equation}\label{eq:inverse}
 \dot W=2\beta(\sqrt{W-Y^2}-W),\qquad X=\sqrt{W-Y^2},\qquad v=-\frac{\dot Y+\beta Y}{X}.
\end{equation}
Choose the positive square root and start with $W(0)=1$. If $|Y|\leq q_0$ with $q_0^2\leq1/4$, the interval $[1-2q_0^2,1]$ is invariant, since $W(1-W)\geq q_0^2$ at the lower end and the derivative is nonpositive at the upper end. Consequently $X\geq\sqrt{1-3q_0^2}$ and $1-X=O(q_0^2)$ uniformly for all concatenations, not only for an isolated pulse; here $q_0=O(\Omega^{-1})$. Choosing $\xi_\Omega=O(\Omega^{-1})$ large enough to cover the term $\beta Y$ ensures $|v|\leq\delta$, and substitution verifies the full complex equation. The rescaled output, displaced by the common real pump, has imaginary part $(1-\xi_\Omega)f$ and real error $(\Omega/\delta)(X-1)=O(\Omega^{-1})$, so in every fixed finite group of letters its amplitude converges to the target coherent waveform uniformly in all preceding histories. The quadratic, rather than linear, error in $X$ is essential here.

Apply the HSW coding theorem to the finite ideal waveform alphabet to obtain a finite inner block code whose rate is arbitrarily close to its Holevo information per unit rescaled time and whose average error is arbitrarily small. Choosing the inner block long enough and expurgating at most half of the inner messages makes the maximal error small with negligible rate loss. By the coherent-state trace distance and the uniform inverse-dynamics estimate, the same measurement applied to the physical blocks has uniformly small conditional error for sufficiently large $\Omega$. For fixed large $\Omega$, concatenate these inner blocks with a classical outer minimum-distance code. Conditional on the transmitted message sequence, the received coherent states factor over the disjoint time blocks, so the chosen inner measurements can be applied separately. The error probabilities are uniformly small, and a Chernoff bound with a classical code correcting a slightly larger fraction of symbol errors gives vanishing outer-block error \cite{CoverThomas2006,MacWilliamsSloane1977}; the fractional loss of outer rate can be made arbitrarily small by first choosing a sufficiently small inner error. This avoids an unjustified interchange of the HSW limit with the memory of the cavity. The mean absorption satisfies $P_{\rm abs}=\gamma e_\gamma A_0^2[1+O(\Omega^{-2})]$ uniformly. Hence for each $r_0<c_*$, choosing $L$ and the finite ensemble first, every sufficiently large $\Omega$ allows the reliable rate $r_0\Omega$ up to an arbitrarily small margin. Optimizing the pump and letting $r_0\uparrow c_*$ proves the upper bound in \eqref{eq:sharp}.
\end{proof}

The preceding theorem is an asymptotic identification, not merely a bound for a free source. It also shows why the complex relaxation is not attained: the fast part of a bounded real detuning acts on a slowly rotating field and has only one real waveform direction, and the initial field cannot be counted anew as an independent complex resource in each block. This distinction is missed if the block labels are given a separate unrestricted complex alphabet, or if an unpriced reset is inserted after every symbol.

For the reliable net rate, suppose that a common lossless bypass is allowed and counted in the incident power $P_L$, and that $P_{\rm abs}\leq a_*P_L$ with $a_*>0$. Put $a_{\rm ref}=\gamma\kappa/\beta^2$ and $a_{\rm eff}=\min(a_*,a_{\rm ref})$; by Lemma~\ref{lem:invariant}, $P_{\rm abs}\leq a_{\rm ref}P_{\rm pump}\leq a_{\rm ref}P_L$. Let $\delta=gV_*$ with the voltage bounded by $V_*$, assume a genuine resistive-load energy $\langle V^2/R_e\rangle$ with fixed $R_e>0$ and a laser efficiency $\eta_L>0$, and define the partial system power $P_{\rm tot}=P_L/\eta_L+P_{\rm el}$.
\begin{corollary}\label{cor:total}
 Under these additional assumptions,
 \begin{equation}\label{eq:total}
 \lim_{R\to\infty}\frac{P_{\rm tot}^{\min}(R)}{R^3}
 =\frac{\gamma e_\gamma}{\eta_L a_{\rm eff}\eta\kappa g^2V_*^2 c_*^3}.
 \end{equation}
 For an iid equiprobable binary source of raw rate $R_b$ with average bit error at most $p<1/2$, the same leading coefficient times $[1-h_2(p)]^3 R_b^3$ is a necessary lower bound (with $h_2$ the binary entropy), not a claim of the exact fixed-error constant.
\end{corollary}
\begin{proof}
Use $P_L\geq P_{\rm abs}/a_{\rm eff}$. In the inverse construction the absorption ratio at the cavity pump tends to $a_{\rm ref}$, and a counted bypass gives any smaller allowed ratio without changing the cavity control. The resistive-load power is bounded by $V_*^2/R_e$, which is negligible in the leading term, so equality holds in the limit. The binary-source bound follows from $I(M;\widehat M)\geq R_bT[1-h_2(p)]$ for independent equiprobable bits and the Holevo converse in the proof of Theorem~\ref{th:sharp}.
\end{proof}
\begin{remark}
In the cubic regime a rate penalty becomes a cubed power penalty: if two schemes reach normalized rates $c_1$ and $c_2$ under the same waveform constraint, their pump powers at a common high rate differ by the factor $(c_1/c_2)^3$. Binary return-to-zero triangular waveforms $\pm\min(t,L-t)$ with symbol-by-symbol Helstrom detection \cite{Helstrom1976}, for example, reach a normalized rate of about $0.436$, compared with the lower estimate $1.239$ for $c_*$ with joint detection; the corresponding power ratio is about $23$. The two families differ, so the example illustrates scale rather than giving a converse for symbolwise receivers. The advantage of joint detection for binary coherent states is discussed in \cite{Guha2011,Takeoka2014}.
\end{remark}

Equation \eqref{eq:total} is the joint limit of energy, rate, loss and reliability for the declared model. Its formal high-rate limit is taken inside an envelope model whose physical frequency band is ultimately finite: in a real ring the free spectral range, the RF bandwidth, nonlinear absorption, heating, carrier dynamics and receiver power become relevant before the formal limit $R\to\infty$. It would be inconsistent to hold the cavity parameters fixed while also granting unlimited bandwidth for direct coupling modulation at no resource cost.

The fixed-mode question generalizes to a bounded full Hermitian control. The accessible waveform alphabet is then determined by the real tangent space of the control, not merely by the number of complex internal coordinates. For $N\geq1$ let $\mathcal V_N=i\mathbb R\oplus\mathbb C^{N-1}$, the real tangent space to the unit sphere at the first basis vector $e_0$. Define $\mathcal C_N(L)$ as the maximal Holevo entropy in bits of finite coherent ensembles of vector functions $f:[0,L]\to\mathcal V_N$, $f(0)=f(L)=0$, $\|f'\|\leq1$ a.e., and $\mathfrak c_N=\sup_{L>0}\mathcal C_N(L)/L$. Thus $\mathfrak c_1=c_*$. The argument of Theorem~\ref{th:wave} extends to this real vector space: the endpoint partition uses $O_N((1+L)^{2N-1})$ bins of bounded diameter, the ramps have bounded duration, and the discarded constant subspace has at most $N$ complex modes with total energy $O_N((1+L)^3)$. The limit therefore exists, and for bounded $b$ the open-endpoint capacity with derivative bound $b$ is at most $\mathfrak c_N Lb^{2/3}+O_N(\log(2+Lb^{2/3}))$ with a uniform additive constant. Vector versions of Lemma~\ref{lem:continuity} follow by summing the same tail over the $N$ components.

\begin{theorem}\label{th:vector}
Fix $N$, $\gamma,\kappa_*,\delta>0$ and $0<\eta\leq1$. Consider the constant-reference class with $N$ internal modes, $\Gamma=\gamma I$, $C^*C\preceq\kappa_* I$, $\|h_0\|\leq h_*$ for a fixed $h_*<\infty$, common constant forcing, and arbitrary message-dependent Hermitian matrices of norm at most $\delta$. There is no constraint on the number of independent entries of the control and no cap on the receiver mode density. The common initial preparation has finite energy at each fixed pump and does not depend on the message. Let $P_N(R)$ denote the infimum of absorbed power in this class. Then
\begin{equation}\label{eq:vector}
 \lim_{R\to\infty}\frac{P_N(R)}{R^3}=\frac{\gamma e_\gamma}{\eta\kappa_*\delta^2\mathfrak c_N^3}.
\end{equation}
Moreover
\begin{equation}\label{eq:many}
 N^{2/3}c_*\leq\mathfrak c_N\leq\frac3{\ln2}\left(\frac{D_{\mathbb R}+(N-1)D_{\mathbb C}}2\right)^{2/3},
 \qquad \lim_{N\to\infty}\frac{\mathfrak c_N}{N^{2/3}}=\frac3{\ln2}\left(\frac{D_{\mathbb C}}2\right)^{2/3}.
\end{equation}
The high-rate limit is taken before the large-$N$ limit.
\end{theorem}
\begin{proof}
For the converse, take an upper budget $M=P_{\rm abs}/(\gamma e_\gamma)$ on the mean internal photon number and set $\Omega=(\eta\kappa_*\delta^2 M)^{1/3}$. The dissipative radial inequality bounds the long-time amplitude by $2\|f\|/\gamma$, any initial excess decaying exponentially. Moreover $\|f\|\leq K\sqrt M+o_T(1)$ as the coding time $T\to\infty$, with $K=h_*+\delta+(\gamma+\kappa_*)/2$, as follows by integrating the equation, averaging over the messages and applying the Cauchy--Schwarz inequality; the endpoint term tends to zero at each fixed pump and preparation. An initial transient can be discarded in the converse at zero rate cost, since its output on any fixed time interval has finite entropy under the fixed amplitude and derivative bounds. Consequently $z=a/\sqrt M$ and its physical derivative are uniformly bounded, with constants depending only on the fixed resources, and by Proposition~\ref{th:uniform} high rates require $\Omega\to\infty$.

In rescaled time $s=\Omega t$ the full internal amplitude $b=(\Omega/\delta)z$ has a uniformly bounded derivative, and the received amplitude is the contraction $(C/\sqrt{\kappa_*})b$. Split into blocks of fixed rescaled length $L$, round the initial $b$ on a unit real lattice in $\mathbb C^N$ and reveal the labels. After the first label, the derivative bound limits the number of possible next labels to $O_N((1+L)^{2N})$, so the rate cost per block is $O_N(\log(2+L))$, the first label having zero long-code rate. In a block with label $q$, subtract the common forced reference evolution and project off the complex space, of dimension at most $N$, of homogeneous internal responses. Before projection the displaced amplitude differs uniformly in $L^2$ by $O_L(\Omega^{-1})$ from
\[
 U_0(s/\Omega)(b(0)-q)-i\int_0^s \frac{\Delta h(u/\Omega)}\delta\,z_q\,\dd u,
 \qquad z_q=\delta q/\Omega.
\]
All residuals have bounded $H^1$ norm for fixed $L$, by the bounded reference drift. Projection removes the first term, and the integrand of the second term lies in the real tangent hyperplane at $z_q$ with norm at most $\|z_q\|$; rotate that hyperplane to $\mathcal V_N$ by a unitary, the zero vector giving the zero waveform. The projection and the readout contraction cannot increase the Holevo information; equivalently, one may first bound the full internal output and then apply the readout. Lemma~\ref{lem:continuity} and the vector open-endpoint estimate bound the projected entropy by $\mathfrak c_N L\|z_q\|^{2/3}+O_N(\log(2+L))+o_\Omega(1)$. After the common displacement the homogeneous subspace has energy $O((1+L)^3)$ and costs at most $N\G(O((1+L)^3)/N)$. Its orthogonal projection has uniformly bounded $H^1$ norm for fixed $L$, because the functions in that subspace obey the constant bounded reference equation in rescaled time, so the entropy-continuity step remains legitimate after projection.

Average over blocks and labels and use $\E\langle\|z\|^{2/3}\rangle\leq(\E\langle\|z\|^2\rangle)^{1/3}\leq1$, taking first the long-code limit at fixed parameters, then $\Omega\to\infty$ at fixed $L$, and finally $L\to\infty$. Uniformity in the allowed reference matrices follows from their norm bounds, and the result is $R/\Omega\leq\mathfrak c_N+o(1)$.

For achievability set $h_0=0$, $C=\sqrt{\kappa_*}I$, $\beta=(\gamma+\kappa_*)/2$ and force along $e_0$ with strength $\beta A_0$. For a concatenated finite alphabet in $\mathcal V_N$ prescribe the normalized state $z=Xe_0+b$, where $b=(\delta/\Omega)(1-\xi_\Omega)f(\Omega t)$, $\Omega=(\eta\kappa_*\delta^2 A_0^2)^{1/3}$ and $X$ is real positive. Define $W=X^2+\|b\|^2$ by $\dot W=2\beta(\sqrt{W-\|b\|^2}-W)$; the invariant-interval argument used for \eqref{eq:inverse} gives $X=1+O(\Omega^{-2})$ uniformly in all histories. With $w=\dot z+\beta(z-e_0)$ the radial equation gives $\Rea\langle z,w\rangle=0$. There is a Hermitian $H$ with $-iHz=w$ and norm $\|w\|/\|z\|$: on the two-dimensional span of $z$ and the orthogonal part of $iw$, in a basis beginning with $z/\|z\|$, set the first column to $iw/\|z\|$ and choose the other diagonal entry to be the negative of the real first diagonal entry; if the orthogonal part vanishes, the one-dimensional diagonal suffices. The lower norm bound is immediate from $Hz=iw$. Since $\dot X=O(\Omega^{-1})$ and $\|w\|\leq\delta(1-\xi_\Omega)+O(\Omega^{-1})$, a large enough margin $\xi_\Omega=O(\Omega^{-1})$ gives $\|H\|\leq\delta$. The received rescaled waveform converges uniformly to $f$, and the absorbed power equals $\gamma e_\gamma A_0^2(1+O(\Omega^{-2}))$. The finite inner HSW code and the outer error-correcting construction of Theorem~\ref{th:sharp} apply verbatim to vector letters, which proves \eqref{eq:vector}.

For \eqref{eq:many}, independent real waveforms in the imaginary directions of the $N$ coordinates, each with derivative bound $1/\sqrt N$, give $N^{2/3}c_*$ by time and amplitude scaling. The upper bound follows from the sine expansion with one real and $N-1$ complex channels, the common derivative budget and the dual integral. To attain the limiting upper coefficient, let $d=N-1$. First choose a finite Gaussian Fourier ensemble of complex periodic functions $g$ on a fixed length $L$, without constant mode and with $\E\|g'\|^2/L\leq1-\varepsilon$. Fourier water filling, followed by large $L$ and a sufficiently high but finite cutoff, makes its Holevo entropy per unit length arbitrarily close to $3(D_{\mathbb C}/2)^{2/3}/\ln2$ as $\varepsilon\downarrow0$; this follows from the same Riemann sum and dual calculation as \eqref{eq:stationary}, with weight $\omega^2$ and the zero mode omitted, and the integrable logarithmic singularity at zero does not change the rate. Replace $g$ by $g-g(0)$; projecting off the constant mode recovers the original ensemble. By stationarity of the Gaussian Fourier coefficients, the derivative variance does not depend on time.

Take $d$ independent copies $g_j$ and set $f_j(s)=d^{-1/6}(g_j(s/d^{1/3})-g_j(0))$ on $[0,d^{1/3}L]$; this unitary time dilation preserves their product entropy. The squared derivative norm is $d^{-1}\sum_j|g'_j(s/d^{1/3})|^2$. With finitely many Fourier coefficients, the empirical covariance matrix converges almost surely to its mean, uniformly in $s$, so the event that the squared derivative norm exceeds one somewhere has probability $p_d\to0$. Condition on its complement. The entropy of the unconditioned mixture is at most the binary entropy of the event plus the two conditional entropies weighted by their probabilities. On the bad event the conditional average energy is at most the unconditioned energy divided by $p_d$, that is, $O(d/p_d)$ in at most $O(d)$ Fourier and constant modes, so its weighted entropy per $d$ is at most $O(p_d\G(O(1/p_d)))\to0$. The good-event ensemble is bounded in that finite-dimensional space by the zero endpoints and the derivative bound, so finite ensembles approximate its entropy. Divide by $d^{1/3}L$ and let $d\to\infty$ first; then approach the relaxed complex Fourier optimum as described above. This proves the matching limit, and in particular
\[
 \lim_{N\to\infty}\lim_{R\to\infty}\frac{\eta\kappa_*\delta^2N^2 P_N(R)}{\gamma e_\gamma R^3}=C_{\mathbb C}.
\]
It also makes the uniform bound of Proposition~\ref{th:uniform} sharp, in this sense of sequential limits, for any larger class containing the constructed devices. No simultaneous limit with $N=N(R)$ follows without uniform approximation rates.
\end{proof}

The full Hermitian class is deliberately more generous than a fixed lithographic set of electrodes. Its tangent space has $2N-1$ real directions, but the inverse construction uses state-dependent choices of matrices within the class, precomputed from the message; it does not show that $2N-1$ fixed physical electrodes can realize them. The large-$N$ result is a capacity theorem under a peak budget in operator norm, not a design at fixed area or fixed driver cost. In particular, the converse of Proposition~\ref{th:uniform} still holds for smaller control spaces, whereas the upper construction need not.

At finite rates the asymptotic coefficient is no substitute for a device calculation. The following certificates use the same one-pole model and, where explicitly stated, the resistive-load convention of Corollary~\ref{cor:total}; the junction-slew product law and the calibrated silicon-ring tables belong to Chapters~\ref{ch:joint-resources} and~\ref{ch:record-preserving-control}. For the one-pole model, the finite-rate dual \eqref{eq:polylog} gives the necessary source power
\[
 \Xi(R)=\sup_{\mu>0}\frac{R\ln2-Z(\mu)}\mu.
\]
There is a stronger finite-rate version. By Lemma~\ref{lem:invariant}, $F=-iva$ satisfies $|\Rea F|^2\leq\epsilon^2|F|^2$. Use the real singular functions of the real scalar reference convolution (or the real sine and cosine modes of its periodic form) together with the two-quadrature entropy bound of Section~\ref{sec:optical-absorption}. For $\lambda\geq1$ define
\[
 z_\lambda(t)=\sup_{x,y\geq0}\left\{G\left(\frac{\sqrt{(1+4x)(1+4y)}-1}{2}\right)-t(x+\lambda y)\right\}.
\]
With $Z_\lambda(\mu)=(2\pi)^{-1}\int_{\mathbb R}z_\lambda(\mu(\beta^2+\omega^2)/(\eta\kappa))\dd\omega$, one obtains
\begin{equation}\label{eq:Xi}
 P_F\geq\Xi_\epsilon(R):=\sup_{\mu>0,\lambda\geq1}
 \frac{R\ln2-Z_\lambda(\mu)}{\mu[1+(\lambda-1)\epsilon^2]}.
\end{equation}
Indeed, each real-mode singular value has two quadrature source budgets, the smaller of which is bounded by $\epsilon^2 P_F$. The periodic real convolution is diagonalized by a real orthogonal singular system, with a cosine--sine pair for each nonzero frequency, and its finite-rank boundary correction has zero entropy rate as before. The scalar dual reduces to an explicit one-variable maximization: with $s=\sqrt{(1+4x)(1+4y)}$, the minimum of $x+\lambda y$ at fixed $s$ is $(s^2-1)/4$ for $1\leq s\leq\sqrt\lambda$ and $(2\sqrt\lambda s-1-\lambda)/4$ otherwise. Taking $\lambda=1$ recovers \eqref{eq:polylog}. The sharper asymptotic result is Theorem~\ref{th:sharp}, which does not discard the finite phase-speed constraint.

For a raw binary rate use $\Xi_p=\Xi_\epsilon(R_b[1-h_2(p)])$, and for a reliable net rate use $\Xi_\epsilon(R)$. With the resistive-load and bypass convention of Corollary~\ref{cor:total}, put
\[
 L_0=\frac{\gamma e_\gamma\Xi_p}{a_{\rm eff}\delta^2},\quad
 D_0=\frac{e_\gamma\Xi_p}{g^2R_e}\max\left(\frac{\beta^2}{\kappa},\frac{\gamma(1-\epsilon^2)}{a_{\rm eff}}\right),\quad P_*=\frac{V_*^2}{R_e}.
\]
Every such scheme satisfies $P_L\geq L_0$, $P_{\rm el}P_L\geq D_0$ and $P_{\rm el}\leq P_*$; the product inequality follows from $|F|^2=g^2 V^2|a|^2\leq g^2 A_0^2 V^2$, $P_L\geq e_\gamma\beta^2A_0^2/\kappa$, and $P_{\rm abs}\geq\gamma e_\gamma(1-\epsilon^2)A_0^2$. Therefore
\begin{equation}\label{eq:finite}
 P_{\rm tot}\geq P_L^*/\eta_L+D_0/P_L^*,\qquad
 P_L^*=\max(L_0,D_0/P_*,\sqrt{\eta_LD_0}).
\end{equation}
The bound is explicit once the two-variable dual is evaluated, but it need not be attained at finite rate. The cost $V^2/R_e$ is not the switching energy of a purely capacitive driver.

A finite-rate inner construction is available without a separate reset. On a symbol interval $[0,T_s]$ put
\[
 k(t)=\beta^{-1}\min(1-e^{-\beta t},e^{\beta(T_s-t)}-1),\quad
 q=\frac\delta\beta\tanh(\beta T_s/2),\quad U=(1+q^2)^{-1}.
\]
Prescribe $Y_\pm=\pm\delta Uk(t)$ in \eqref{eq:inverse}. Since $|\dot k+\beta k|=1$ almost everywhere and $|Y_\pm|\leq Uq$, the interval $[U,1]$ for $W$ is invariant, because $U(1-U)=U^2q^2$ and $U>1/2$; consequently $X\geq U$, which gives $|v|\leq\delta$. The real trajectory depends only on $Y^2$, not on the signs, so it is common to every bit sequence. Its periodic solution may be prepared with a common training interval, or the common startup profile may be displaced at the receiver, and up to this common displacement the message field is an exact product of binary coherent symbols. The number of signal photons per symbol is
\[
 n=\eta\kappa A_0^2\delta^2U^2 Q(T_s),\qquad
 Q(T_s)=\int_0^{T_s}k^2\dd t=\frac1{\beta^2}\left(T_s-\frac2\beta\tanh\frac{\beta T_s}{2}\right).
\]
Thus a separate optimal binary receiver gives error $(1-\sqrt{1-e^{-4n}})/2$ \cite{Helstrom1976}, and HSW coding gives reliable net rates below $h_2((1-e^{-2n})/2)/T_s$ \cite{Guha2011,Takeoka2014}. For the resistive convention, an explicit sufficient partial power is
\[
 \frac{V_*^2}{R_e}+\frac{e_\gamma\beta^2}{\eta_L\kappa}A_0^2\max(1,a_{\rm ref}/a_*).
\]
It counts the worst-case resistive power and the full pump, including a bypass, and can be reduced by replacing $\delta$ with a smaller chosen bound and optimizing $T_s$ and $n$. Equation \eqref{eq:finite} and this construction bracket the performance at finite rate; optimized over codes, they compare the same receiver and pump conventions. They do not model an arbitrary driver with finite slew or nonlinear electrical impedance.

\section{Linewidth Optimization, Loss and Nonclassical Probes}\label{sec:linewidth}
We now let the linewidth scale with the rate at a fixed bound on the material control, and separate the supplied pump power from the absorbed heat. The reliable-rate optimization concerns intracavity detuning, not arbitrary gain--bandwidth or coupling-modulation designs \cite{Lin2013,Sacher2013,SacherDynamics2008}; device-specific calibrations of intensity modulation are treated in Chapter~\ref{ch:record-preserving-control}. For the single cavity \eqref{eq:ring}, write $a/A_0=X+iY$, $\epsilon=\delta/\beta$, $\Omega=(\eta\kappa\delta^2 A_0^2)^{1/3}$ and $b=\beta/\Omega$. The rescaled quadratures $g=(\Omega/\delta)Y$, $q=(\Omega/\delta)(X-1)$ satisfy
\[
 g'+bg=-uX,\qquad q'+bq=uY,\qquad u=v/\delta,\quad |u|\leq1,
\]
where the prime denotes the derivative with respect to $s=\Omega t$. For $b\geq0$ let $\mathcal W_b(L)$ consist of the real functions $g$ on $[0,L]$ with zero endpoints and $|g'+bg|\leq1$, let $\mathcal C_b(L)$ be the supremum in bits of the entropy of coherent-state ensembles on it, and let $c(b)=\sup_L\mathcal C_b(L)/L$, so that $c(0)=c_*$. To avoid confusion with the vector constants, the subscript $b$ always denotes a nonnegative leakage parameter.
\begin{proposition}\label{prop:leak}
The limit $\lim_{L\to\infty}\mathcal C_b(L)/L=c(b)$ exists and is positive, finite and nonincreasing in $b$. Moreover
\[
 c(b)\leq U(b):=\frac1{\ln2}\inf_{\mu>0}\left[\mu+\frac1\pi\int_0^\infty z_{\mathbb R}(\mu(u^2+b^2))\dd u\right].
\]
In particular $c(b)\leq c_*$, $c(b)\to c_*$ as $b\downarrow0$, and $2bc(b)^2\to0$ at both ends of $(0,\infty)$.
\end{proposition}
\begin{proof}
Concatenation proves superadditivity, and nontrivial smooth waveforms of small amplitude give positivity. The zero-endpoint identity $\int|g'+bg|^2=\int(|g'|^2+b^2g^2)\leq L$ and the real sine basis give the stated dual upper bound, in nats before division by $\ln2$. For monotonicity fix $b'$ with $b<b'<\infty$, and drive both leaky equations from zero by the same $w$ with $|w|\leq1$. The more leaky output is a causal contraction of the less leaky one, with transfer function $(i\omega+b)/(i\omega+b')$, and its restriction to a finite interval is still a contraction, by zero extension of the input waveform. The less leaky solution may have a free endpoint; if $b>0$, its modulus is at most $1/b$, and a drive of opposite sign and unit modulus returns it to zero within time $(\ln2)/b$, after which both are padded with zeros to a common length. If $b=0$, use the free-endpoint bound of Theorem~\ref{th:wave}. Data processing and the long-interval limit give $c(b')\leq c(b)$. For $b\downarrow0$, take any finite zero-endpoint alphabet at $b=0$, divide it by $1+b\max\|g\|_\infty$, apply Lemma~\ref{lem:continuity}, and then optimize the alphabet.

For the limit of large $b$ it suffices to use $z_{\mathbb R}(t)\leq-\ln(1-e^{-t})$ and, after nondimensionalizing $b$, to choose $\mu=(1+3\ln b)/b^2$ for $b\geq1$. The integral is then at most $b e^{-t}/(2\sqrt{\pi t}(1-e^{-t}))$ with $t=1+3\ln b$, so $U(b)=O((1+\ln b)/b^2)$. At the other end use $c(b)\leq c_*$. A simple global bound is $2bc(b)^2\leq4$: combine $\G(x)\leq2\sqrt x$ (the maximum of $\G(x)/\sqrt x$ is 2, at $x=1$) with the Cauchy--Schwarz inequality in the sine-mode dual relaxation, or in its integral limit, using $\pi^{-1}\int_0^\infty(u^2+b^2)^{-1}\dd u=1/(2b)$.
\end{proof}

\begin{theorem}\label{th:matched}
Fix $b>0$, $\gamma,\delta,\eta>0$. In the family $\beta=b\Omega$, $\kappa=2\beta-\gamma>0$, $\Omega\to\infty$, the maximal reliable rate at the specified common pump satisfies $R_{\max}/\Omega\to c(b)$.
\end{theorem}
\begin{proof}
Now $\epsilon\to0$, $|g|\leq1/b$, $|q|\leq\epsilon/b$, and the derivatives are uniformly bounded. Split the scaled time into blocks of length $L$, and on each block remove the homogeneous term $g(0)e^{-bs}$ by orthogonal projection off $e^{-bs}$. Before projection the remainder solves $g_0'+bg_0=-uX$ from zero and hence belongs to the free-endpoint class; extend it by the return ramp of length at most $(\ln2)/b$. The discarded complex mode has bounded energy depending on $b$ alone, since the amplitude is bounded and $\int e^{-bs}\dd s$ is finite. On each fixed $L$, Lemma~\ref{lem:continuity} applies to the remaining error $q$ in the real quadrature and to its projection, and the entropy error tends to zero uniformly. Subadditivity gives a rate per unit scaled time of at most $[\mathcal C_b(L+(\ln2)/b)+O_b(1)+o_\epsilon(1)]/L$; take $\Omega\to\infty$ and then $L\to\infty$. Conversely, prescribe $Y=(\delta/\Omega)(1-\xi)g(\Omega t)$ for concatenated letters of any finite zero-endpoint alphabet. Equation \eqref{eq:inverse} gives $X=1+O(\Omega^{-2})$ uniformly, so $\xi=O(\Omega^{-2})$ suffices for $|v|\leq\delta$, and the rescaled real error vanishes. The argument of Theorem~\ref{th:sharp} with finite inner and outer codes then proves the lower bound on the rate. This establishes the limit itself, not merely a pointwise small-signal approximation.
\end{proof}

Let $K_{\rm heat}=\sup_{b>0}2bc(b)^2$, which is finite and positive by Proposition~\ref{prop:leak}. The following expressions refer to the matched-linewidth families of Theorem~\ref{th:matched}; they do not apply to an arbitrary $\beta(R)$ without an additional uniformity argument:
\[
 \frac{P_{\rm pump}}{R^3}\longrightarrow\frac{e_\gamma}{4\eta\delta^2 c(b)^3},\qquad
 \frac{P_{\rm abs}}{R^2}\longrightarrow\frac{\gamma e_\gamma}{2b\eta\delta^2 c(b)^2}.
\]
Indeed, $P_{\rm pump}=e_\gamma\beta^2\Omega^3/(\eta\kappa^2\delta^2)$ and $P_{\rm abs}=\gamma e_\gamma\Omega^3(1+o(1))/(\eta\kappa\delta^2)$, the mean normalized occupation tending uniformly to one. The infimum of the heat coefficients over fixed $b>0$ is $\gamma e_\gamma/(\eta\delta^2 K_{\rm heat})$, and the corresponding infimum of the pump coefficients is $e_\gamma/(4\eta\delta^2 c_*^3)$, approached as $b\downarrow0$ after the fixed-$b$ limit. By Theorem~\ref{th:sharp} a fixed cavity also has cubic growth of the pump, with coefficient $e_\gamma\beta^2/(\eta\kappa^2\delta^2c_*^3)$, and since $\beta/\kappa\geq1/2$ the two regimes share the same lower infimum of the pump coefficient. These statements do not prove monotonicity in the quality factor at every finite rate, or for all choices of voltage, coupling and receiver, and heat and pump remain distinct objectives. A numerical global optimizer of $K_{\rm heat}$ cannot be certified from a few samples; below we report sampled lower and upper estimates, together with the separate analytic global upper bound 4. Gain--bandwidth trade-offs and quadratic laws relating switching energy and bandwidth were studied in \cite{Lin2013,Sacher2013}; the quantity optimized here is a reliable information rate with pump and absorption costs.

\paragraph{Sampled linewidth bounds.} The following calculations use the finite uniform constellation of all $2^{10}$ sign drives on ten equal intervals, followed by an exact return-to-zero ramp and zero padding with the common guard length $(\ln2)/b$. The Gram distances are integrated numerically, and optimizing the step duration yields the lower estimates shown; the upper values evaluate $U(b)$. Up to numerical error, the lower and upper entries bracket the fixed-$b$ variational constant, but they do not give a certified upper bound on its global optimum.
\begin{table}[htbp]
 \centering
 \caption{Numerical samples of the leaky waveform constant. In the continuum of $b>0$, $K_{\rm heat}\leq4$ is the analytic bound proved here; the table supplies a candidate lower value near 1.105, not a certified narrow global interval.}\label{tab:leaky}
 \begin{tabular}{rrrrr}\toprule
 $b$& lower $c(b)$& upper $c(b)$& lower $2bc(b)^2$& upper $2bc(b)^2$\\\midrule
 0.6&0.82075&1.15506&0.808&1.601\\
 1.0&0.72731&0.95703&1.058&1.832\\
 1.4&0.62815&0.79721&1.105&1.780\\
 1.8&0.54023&0.66924&1.051&1.612\\
 2.2&0.46569&0.56693&0.954&1.414\\
 3.0&0.35175&0.41858&0.742&1.051\\\bottomrule
 \end{tabular}
\end{table}

Free-endpoint words with optimized weights on ten steps improve the sampled lower estimates at $b=0.6,1.0,1.4,1.8,2.2,3.0$ to $0.944,0.795,0.674,0.576,0.495,0.373$, respectively, so the free-endpoint calculation yields $K_{\rm heat}\gtrsim1.273$. A sampled upper value of $1.837$ for the global optimum is not a certified uniform upper bound. The analytic bound is $K_{\rm heat}\le4$, and the fixed-$b$ upper function $U(b)$ is available for a future certified global optimization; a narrow numerical interval for the heat coefficient should therefore not be regarded as established. For $K$ independent identical fixed cavities sharing the rate equally, convexity and subadditivity make the cubic high-rate power coefficient scale as $K^{-2}$; this is separate from changing the physical linewidth or taking the sequential many-mode limit.

The results above concern coherent pumps. We examine squeezed light in the simplest setting: the linear-response model of the cavity above for one ring in the high-rate regime, where the received signal quadrature $s$ obeys $\dot s=Su$ with $|u|\le1$ and $S^2=\eta\kappa\delta^2A_0^2$, and the peak constraint is relaxed to $\langle\dot s^2\rangle\le S^2$. The probe is a coherent carrier together with a Gaussian state of the sideband modes that is the same for all messages; to first order in the detuning the message displaces this state without changing its covariance. Let $T<1$ be the total power transmission of the sideband modes from their source to the detector. For a pure squeezed input with parameter $r$ the output quadrature variances are $V_{\mp}=(Te^{\mp2r}+1-T)/2$.
\begin{proposition}\label{prop:gauss}
For Gaussian probe states of the form just described, with any squeezing and with the energy of the squeezing not counted,
\[
R\le C_3^{\rm sq}(T)\,S^{2/3},\qquad C_3^{\rm sq}(T)=\frac3{\ln2}\Bigl(\frac{D^{\rm sq}(T)}2\Bigr)^{2/3},
\]
where $D^{\rm sq}(T)=\frac1\pi\int_0^\infty z^{\rm sq}(u^2)\dd u$, $z^{\rm sq}(t)=\sup_{x,r}[\chi(x,r)-tx]$ and
\[
\chi(x,r)=G\bigl(\sqrt{(V_-+2x)V_+}-\tfrac12\bigr)-G\bigl(\sqrt{V_-V_+}-\tfrac12\bigr).
\]
For every $T<1$ it satisfies the analytic bound $C_3^{\rm sq}(T)\le [3(D_{\mathbb R}/2)^{2/3}/\ln2](1-T)^{-1/3}$, whose prefactor is approximately $1.5351$. Numerically $C_3^{\rm sq}=1.536$, $1.589$, $1.941$, $2.635$, $3.936$ at $T=0$, $0.5$, $0.75$, $0.9$, $0.97$, and $C_3^{\rm sq}(T)\approx1.2224\,(1-T)^{-1/3}$ near $T=1$. Hence the cubic exponent is unchanged for every $T<1$; the pump power at a given rate falls by at most the factor $1/(1-T)$, and numerically by $1.1$, $2.0$, $5.1$ and $17$ at the four nonzero values, about $0.5/(1-T)$, relative to the coherent quadratic-budget relaxation, not the exact peak-constrained optimum.
\end{proposition}
\begin{proof}
For each mode the signal states are displacements of one Gaussian state, so the Holevo quantity is the entropy of the average state minus the entropy of that state. The average has the covariance of the noise plus $2x$ in the signal quadrature, and its entropy is at most that of the Gaussian state with this covariance \cite{HolevoWerner2001,Wolf2006}; for a squeezed vacuum sent through a loss this gives $\chi$, and thermal noise added to the input at a fixed squeezed variance only raises $V_+$ and lowers $\chi$. Write $\nu_0=\sqrt{V_-V_+}$ and $\varrho=\sqrt{1+2x/V_-}\le\sqrt{1+4x/(1-T)}$, because the loss adds $(1-T)/2$ to every quadrature variance. The function $\nu_0\mapsto G(\varrho\nu_0-\frac12)-G(\nu_0-\frac12)$ is nonincreasing on $\nu_0\ge\frac12$, since $y\ln[(y+\frac12)/(y-\frac12)]$ decreases in $y$. Hence $\chi(x,r)\le G\bigl((\sqrt{1+4x/(1-T)}-1)/2\bigr)$, the coherent real-displacement entropy with $x$ replaced by $x/(1-T)$. The dual argument of Theorem~\ref{th:wave} with the budget $\frac1\pi\int\omega^2x\,\dd\omega\le S^2$ gives the bound with $S^2$ replaced by $S^2/(1-T)$, which is the stated inequality. The other values are numerical.
\end{proof}
\begin{proposition}\label{prop:lossless}
In the same model with $T=1$, $\eta=1$, $\kappa\gg\gamma$, a squeezed carrier and homodyne detection, and with the squeezing photons counted in the incident flux $\Phi$, the following leading-order rate in the large-squeezing, strongly overcoupled approximation is attainable:
\[
R\sim\Bigl(\frac{24}{\pi^2}\Bigr)^{1/4}\frac{\sqrt{\delta\,\Phi}}{\ln2}=1.80\sqrt{\delta\Phi}
\]
with half of the photons in the carrier and a squeezing $e^{2r}=0.89\,R/\delta$. The incident power is then $e_\gamma R^2/(3.25\,\delta)$: quadratic in the rate. With $T<1$ this holds only while $e^{2r}\ll T/(1-T)$, that is for rates up to about $1.1\,\delta\,T/(1-T)$; above it Proposition~\ref{prop:gauss} supplies a cubic pump-power converse for the relaxed Gaussian model.
\end{proposition}
\begin{proof}
With homodyne detection the rate per real mode is $\frac12\log_2(1+2x/V_-)$ and water-filling over the band $[0,\omega_{\rm c}]$ gives $R\ln2=\omega_{\rm c}/\pi$ and $S^2=V_-\omega_{\rm c}^3/(3\pi)$, so $R^3=3S^2/(\pi^2\ln^32\,V_-)$. The squeezed band holds $\omega_{\rm c}/\pi$ modes per unit time with $\sinh^2r$ photons each, a flux $\Phi_{\rm sq}=R\ln2\,\sinh^2r$. For $T=1$, $V_-=e^{-2r}/2$ and $\sinh^2r\approx e^{2r}/4$ give $R^4=24S^2\Phi_{\rm sq}/(\pi^2\ln^42)$ with $S^2=4\delta^2\Phi_{\rm c}$; the product $\Phi_{\rm c}\Phi_{\rm sq}$ is largest for equal fluxes.
\end{proof}
\begin{remark}
These statements are about a model. The message also rotates the squeezing ellipse by the modulated phase, a second-order effect which mixes anti-squeezed noise into the signal quadrature and limits the usable squeezing unless the receiver tracks the phase; the Gaussian codes violate the peak constraint; and the squeezing photons are also absorbed. The qualitative conclusion matches the theory of lossy quantum metrology, where loss reduces the Heisenberg scaling to a constant-factor gain over the shot-noise limit \cite{Caves1981,Escher2011,Demkowicz2012}. Gaussian channel coding with quadrature-dependent noise and squeezed-state modulation has a substantial prior literature \cite{HolevoGaussian1999,SchafeKarpov2013}. Whether non-Gaussian probes, entanglement with the receiver, or message-dependent quantum encodings \cite{Pirandola2011,Tanggara2024} can do better at fixed loss is open; we conjecture that for every fixed $T<1$ the exponent remains three.
\end{remark}

The comparison between the coherent and squeezed cases shows why an asymptotic exponent must be accompanied by resource accounting: loss, squeezing photons, finite receiver bandwidth and phase tracking have to be specified separately. The ideal lossless construction uses the relaxed quadratic derivative budget, while the fixed-cavity theorem uses a pointwise peak constraint and a coherent probe, so they are not competing solutions of the same optimization. A proof for arbitrary non-Gaussian inputs at fixed loss, and a nonlinear analysis of the cavity with squeezed light, remain open. The next chapter brings detection and electronic dissipation into the comparison, before the calibrated device and system realizations of Chapters~\ref{ch:record-preserving-control} and~\ref{ch:ai-interconnects}.
%% ===== end chapter08.tex =====
%% ===== chapter09.tex =====
\chapter{Control, Detection and Joint Resource Laws}
\chaptermark{Control, Detection and Joint Resource Laws}
\label{ch:joint-resources}
Ideal distinguishability does not price the physical receiver. This chapter ties the optical reference, the amplifier bias and the junction dissipation to the rate. It obtains a sharp nonlinear coefficient for the fifth-power product of pump and drive, and a seventh-power product converse in the regime of electronic noise. A separate comparison at finite decision time yields a fifth-power bound on the absorbed power under bounded slew, with a matching exponent for a single cavity. Total readout and current budgets then restrict parallel architectures. Throughout, resource products should not be read as power laws for the individual resources.

We keep the photon normalization and long-code convention of Chapters~\ref{ch:photonic-information} and~\ref{ch:waveform-capacity}. Write $P=P_{\rm pump}$ for the optical bus pump, $P_J$ for the junction heat, $\eta_L$ for the electrical-to-optical efficiency of the laser, $I_D$ for the bias current of the amplifier and $I_{\rm ref}$ for the reference photocurrent. The elementary charge is $e$, $T$ denotes temperature in noise formulas, and $k$ is Boltzmann's constant; the detector responsivity at unit quantum efficiency is $R_d=e/e_\gamma$. The net reliable information rate is $R$ in bit/s, and $R_b$ is the rate of independent raw bits at a fixed nonzero error. Absorbed optical power is part of the pump budget, not an extra term in the wall power, and junction heat is only part of the supply cost of the driver. We distinguish a specified Gaussian measurement from a quantum channel with displaced thermal output states, since the two capacity problems rest on different physical assumptions. A common reference is independent of the message, but it is not free.

\section{Detection References and Receiver Noise}\label{sec:receiver}
Established optical-receiver and MOS noise models \cite{Personick1973,PersonickII1973,Foschini1975,YuenChan1983,Ogawa1981,Sackinger2017,Enz2006} provide the electronic constraints. What is new is their joint comparison with the intracavity control budget, not a transistor noise law; low-capacitance integration \cite{Miller2017,Daudlin2025} is the device-design context of the numerical comparisons.

For a ring biased at detuning $\Delta_0$ and pumped with bus power $P$, a small real detuning $v(t)$ produces two output sidebands. In the per-mode convention of the preceding chapter, with mode density $1/\pi$ per unit angular frequency and unit time and drive variance $S(\omega)$ per mode normalized by $\pi^{-1}\int S\,\dd\omega=\langle v^2\rangle$, the number of signal photons per mode on resonance is
\[
x_0(\omega)=\frac{\eta\kappa^2P}{e_\gamma\beta^2}\,\frac{S(\omega)}{\beta^2+\omega^2}.
\]
\begin{lemma}\label{lem:side}
For every bias $\Delta_0$ the signal photon number per mode, summed over both sidebands, is at most $x_0(\omega)$, with equality for nonzero signal variance only at $\Delta_0=0$.
\end{lemma}
\begin{proof}
The internal power is reduced by the factor $\beta^2/(\beta^2+\Delta_0^2)$, and the two sidebands see the gains $1/(\beta^2+(\Delta_0\pm\omega)^2)$. Write $p=\beta^2+\Delta_0^2$ and $s=p+\omega^2$. The sum of the two gains is $2s/(s^2-4\Delta_0^2\omega^2)$, so the claim is $s\beta^2(\beta^2+\omega^2)\le p(s^2-4\Delta_0^2\omega^2)$. Using $sp-\beta^2(\beta^2+\omega^2)=\Delta_0^2(s+\beta^2)$, the difference of the two sides equals $\Delta_0^2[(p-\omega^2)^2+(p+\omega^2)\beta^2]\ge0$.
\end{proof}
The lemma concerns the total coherent content of the sidebands and is consistent with the familiar fact that the intensity response under direct detection vanishes on resonance. Small-signal dynamics of ring modulators and the choice of laser detuning for efficient RF-to-optical conversion are analyzed in \cite{SacherDynamics2008,Ehrlichman2018}.

\begin{lemma}\label{lem:ref}
Let the receiver photodetect the received field together with a strong reference field whose photocurrent is $I_{\rm ref}$, and let the photocurrent carry additive Gaussian electronic noise of one-sided spectral density $S_e(\omega)$, independent of the message. To first order in the signal, the observation is one quadrature of the signal with noise
\[
\nu(\omega)=\tfrac12+\frac{S_e(\omega)}{4eI_{\rm ref}}
\]
per mode, in units where vacuum is $\tfrac12$.
\end{lemma}
\begin{proof}
With reference $c$ and signal $s$, the photocurrent in photon-flux units is $e\eta|c+s|^2$. To first order its message-dependent part is $2e\eta\operatorname{Re}(\bar cs)$, and its noise is the shot noise of the reference, of density $2eI_{\rm ref}$, plus $S_e$. Normalizing the shot noise to the vacuum quadrature variance gives the formula. The reference may be the transmitted carrier or a local oscillator.
\end{proof}
This is the usual normalization of balanced detection with a strong local oscillator \cite{YuenChan1983}. For a fixed measurement of this kind the channel is a classical Gaussian channel, so under the variance budget Gaussian inputs maximize the mutual information per mode, which equals $\tfrac12\ln(1+2x/\nu)$ \cite{Gallager1968}.

Define $\omega_c$ by $R\ln2=[\omega_c-\beta\arctan(\omega_c/\beta)]/\pi$.
\begin{theorem}\label{th:ref}
In the linear-response ring model with $\langle v^2\rangle\le\delta^2$ and a receiver as in Lemma~\ref{lem:ref} with positive flat $S_e$, every code of rate $R$ satisfies
\[
P\,I_{\rm ref}\ \ge\ \frac{S_e\,e_\gamma\,\beta^2\,\omega_c^3}{12\pi\,e\,\eta\,\kappa^2\delta^2}.
\]
If the reference is the transmitted carrier, so that $I_{\rm ref}\le e\eta P/e_\gamma$, then with $\NEP=\sqrt{S_e}/R_d$
\[
P\ \ge\ \frac{\NEP\,\beta\,\omega_c^{3/2}}{\sqrt{12\pi}\,\eta\,\kappa\,\delta}.
\]
The right-hand side grows as $R^{1/2}$ for $R\ll\beta$ and as $R^{3/2}$ for $R\gg\beta$.
\end{theorem}
\begin{proof}
By Lemma~\ref{lem:side} the signal per mode is at most $x_0$, and dropping the $\tfrac12$ in $\nu$ lowers the noise. Water-filling in the resulting Gaussian problem \cite{Gallager1968} gives the cutoff $\omega_c$ and the budget relation $\eta\kappa^2P\delta^2/(e_\gamma\beta^2)=\nu\,\omega_c^3/(3\pi)$ with $\nu=S_e/(4eI_{\rm ref})$. For small $R$, $R\ln2\approx\omega_c^3/(3\pi\beta^2)$; for large $R$, $\omega_c\approx\pi R\ln2$.
\end{proof}
The bound does not depend on the bias, and it covers a local oscillator as well as the carrier. The $R^{3/2}$ law is a lower envelope in the regime of electronic noise, not the true high-rate asymptote: a stronger pump also supplies a stronger reference, but shot noise cannot be discarded in a limiting statement, and the cubic quantum bound of Chapter~\ref{ch:waveform-capacity} still applies within its own model. In dimensionless terms, the equivalent noise $\nu$ is not a fixed parameter but falls as the received carrier rises.

For the numerical receiver comparisons below, the two-segment device reported by Yuan et al.\ \cite{Yuan2024} is represented by the scalar ring calibration $\lambda_0=1310$ nm, $\beta=1.94311\times10^{11}\,{\rm s}^{-1}$, $\gamma=1.63515\times10^{11}\,{\rm s}^{-1}$, $\kappa=2.25107\times10^{11}\,{\rm s}^{-1}$ (overcoupled branch), $\delta=2.39724\times10^{10}\,{\rm s}^{-1}$ at 0.8 V amplitude and $e_\gamma=1.51637\times10^{-19}$ J, with the assumed values $\eta=0.25$ and $\eta_L=0.2$. The loss and the coupling are inferred from the scalar steady-state extinction formula, not measured independently; the detailed junction and circuit calibration belongs to Chapter~\ref{ch:record-preserving-control}. The 2024 experiment and the later co-design study \cite{Huang2026} concern different devices: the receiver-noise calibration and operating-point analysis of the latter are carried out for its model of the 256 Gb/s lateral-junction ring of \cite{XueOFC2025}. That preprint (Sections III.D.2, IV.A and V.C of its PDF version) describes a modeled receiver-noise calibration, an optical link budget and a half-baud Bessel receiver. Its additive noise of 21.4 microwatts RMS, its bus setting of 11.3 mW and its operating point of 128 GBaud are model inputs or calibration results, not independent measurements on the 2024 ring. Moreover, the receiver-noise calibration uses 2.5 dB input loss and 5 dB downstream loss, whereas the separate link budget with 14.2 mW laser output uses 1 dB input loss and 3.5 dB downstream loss at the same bus setting; these are distinct parameter sets (Appendix~\ref{app:device-benchmarks}). The value $\nu=30$ used below is an illustrative assumption, not a measured constant of the ring. A nominal filter bandwidth is not necessarily the equivalent noise bandwidth, and for an illustrative carrier range of 1.5--2.2 mW the flat-noise model gives $\nu$ of order 6--8.5, not a universal value of 30.

We use the additive optical-equivalent RMS noise of $21.4\ \mu$W calibrated in \cite{Huang2026} for the ring of \cite{XueOFC2025} at $128$ GBd, and approximate its fourth-order half-baud Bessel receiver by an equivalent noise bandwidth of 64 GHz, which gives the working estimate $\NEP\approx84.6$ pW$/\sqrt{\mathrm{Hz}}$. A precise calibration must integrate the one-sided equivalent noise bandwidth of the actual filter, which need not equal the nominal 3 dB bandwidth. For plain direct detection at bias $\Delta_0$ we evaluated numerically the water-filling capacity of the linearized ring, with both sidebands and the shot noise of the actual carrier, and minimized the bus power over $\Delta_0$. Table~\ref{tab:ring} gives the results. The column ``gap'' uses a signal-to-noise gap of $5.9$ dB, an illustrative penalty for uncoded PAM4 at the symbol-error target $4.8\times10^{-4}$ used in \cite{Huang2026}; it is not a receiver penalty reported in that study.
\begin{table}[htbp]
\small\centering
\caption{Bus power (mW) for the ring of \cite{Yuan2024} with the receiver noise of \cite{Huang2026}, $\eta=0.25$. The best bias column refers to the no-gap capacity optimum. The last column is received carrier power (mW) at the gap optimum.}\label{tab:ring}
\begin{tabular}{rrrrrr}\toprule
$R$ (Gb/s) & Thm~\ref{th:ref} & best $\Delta_0/\beta$ & capacity & gap & received, gap\\\midrule
100 & 0.58 & 0.81 & 1.51 & 2.99 & 0.31\\
200 & 1.13 & 0.86 & 2.71 & 5.37 & 0.59\\
256 & 1.47 & 0.88 & 3.42 & 6.80 & 0.76\\
400 & 2.43 & 0.91 & 5.45 & 10.88 & 1.25\\\bottomrule
\end{tabular}
\end{table}
For a common bus amplitude the steady through-field coefficient is $t=1-\kappa/(\beta+i\Delta_0)$. The direct-detection intensity response to the real angular detuning is, up to a sign convention,
\[
 H_I(\omega)=\frac{2\kappa\Delta_0(\gamma+i\omega)}{(\beta^2+\Delta_0^2)[(\beta+i\omega)^2+\Delta_0^2]}.
\]
It follows by adding the interference of the carrier with both linear sidebands. The received carrier current is $I_{\rm ref}=e\eta P|t|^2/e_\gamma$, and the effective detected photon variance is $x(\omega)=\eta P|H_I|^2 S(\omega)/(4e_\gamma |t|^2)$; together with Lemma~\ref{lem:ref}, these expressions determine the numerical water-filling. With the remaining receiver parameters fixed, the gain depends on $\eta P$ alone, so in this simplified model the optimal received power and bias do not depend on $\eta$. In Table~\ref{tab:ring} the capacity-optimal detuning lies between $0.81$ and $0.91$ half-linewidths. For the 256 Gb/s ring of \cite{XueOFC2025}, the co-design study \cite{Huang2026} places the maximum optical modulation amplitude near 0.8 half-linewidths and the gain--bandwidth optimum near 0.93--0.98, and the capacity optimum found here lies between these engineering optima. Because the rings differ, this is a comparison of scale, not an experimental confirmation. The 5.9 dB gap in the table is a phenomenological SNR penalty, not a proof of uncoded PAM4 performance; in the regime of thermal electronic noise the power penalty is approximately its square root, about 1.98 here, although with shot noise this need not be exact.

At $200$ Gb/s the lower bound of $1.13$ mW on the bus power and the relaxed optimum of $2.71$ mW for the detuned receiver correspond, with $P/(\eta_L R)$ and $\eta_L=0.2$, to about $28$ and $68$ fJ/bit of electrical energy in the laser. This convention treats the bus light as delivered without additional input coupling loss, and it excludes further delivery losses, receiver bias, the driver and thermal control. The second number is a model optimum, neither an experimentally attainable link energy nor a certified optimum under peak-limited control, and it must not be identified with the laser-plus-receiver values obtained below under a different receiver-noise model.

An ideal on-resonance homodyne reference at the receiver gives another comparison. Set $K=e_\gamma\beta^2\omega_c^3/(3\pi\eta\kappa^2\delta^2)$, so that $P=K(1/2+S_e/(4eI_{\rm ref}))$ in the RMS relaxation. Minimizing $P+e_\gamma I_{\rm ref}/e$ gives $K/2+2\sqrt{KS_e e_\gamma/(4e^2)}$, about 1.14 mW at 200 Gb/s, compared with the 2.71 mW of bus light required by detuned carrier detection. This compares bus light plus delivered reference light, not wall power; the generation, delivery and phase locking of the local oscillator and differences between receivers remain unpriced. A resource converse that includes optical preamplification, with the pump power and added noise of the amplifier accounted for, and an explicit resource bound for phase locking a local oscillator remain open. In particular, extending the on-resonance joint spectral resource bounds to physically constrained detuned direct detection requires separate justification, since the linear sideband comparison alone does not establish a sharp nonlinear result.

The reference current is only one part of the receiving resource; the amplifier itself imposes a second constraint.
\begin{proposition}\label{prop:therm}
Suppose that the first amplifying device of the receiver is a bipolar transistor, or a MOS transistor with $g_m/I_D\le e/(nkT)$, $n\ge1$, and channel-noise factor $\Gamma\ge\tfrac12$, biased at current $I_D$ and temperature $T$, and let $C_T$ be the total capacitance at the input node. Assume that the series voltage noise of the transistor is uncorrelated with the other input noise and sees a capacitive input, and that no active optical gain or noise cancellation is used. Then this input-referred noise contribution satisfies
\[
S_e(\omega)\ \ge\ \frac{2(kT)^2\omega^2C_T^2}{e\,I_D},\qquad\text{hence}\qquad
\Bigl(\nu(\omega)-\tfrac12\Bigr)\,I_D\,I_{\rm ref}\ \ge\ \tfrac12\Bigl(\frac{kT}e\Bigr)^2\omega^2C_T^2 .
\]
\end{proposition}
\begin{proof}
For a bipolar device the collector shot noise $2eI_C$ and $g_m=eI_C/kT$ give the input voltage noise $2(kT)^2/(eI_C)$; for a MOS device the voltage noise $4kT\Gamma/g_m$ is at least $4\Gamma n(kT)^2/(eI_D)\ge2(kT)^2/(eI_D)$. A voltage noise $v_n$ at a node of capacitance $C_T$ is equivalent to a current noise $v_n\omega C_T$, and independent additional noise terms only add nonnegative spectral density. Lemma~\ref{lem:ref} gives the second inequality.
\end{proof}
The series-noise term and the capacitance-matching optimum are classical results of optical-receiver design \cite{Ogawa1981,Sackinger2017}; what is new here is their combination with the optical resource. The condition $\Gamma\ge\tfrac12$ is an assumption on the transistor, since the excess channel-noise factor depends on the device, its bias and the correlation between gate and channel noise \cite{Ogawa1981}. The proposition is a thermionic bound on the series noise within the classical receiver model \cite{Personick1973}. A commonly used additional sizing model has $C_T\ge C_{\rm pd}+g_m/\omega_T$, whose implications are discussed below; receivers with small capacitance were advocated in \cite{Miller2017} for this reason.
\begin{theorem}\label{th:three}
In the linear-response and RMS setting of Theorem~\ref{th:ref}, but with the colored noise of Proposition~\ref{prop:therm},
\[
P\,I_{\rm ref}\,I_D\ \ge\ \Bigl(\frac{kT}e\Bigr)^2C_T^2\,\frac{e_\gamma}{\eta\kappa^2\delta^2}\,
\max\Bigl\{\frac{\pi^2\ln^32}{6}\beta^4R^3,\ \frac{\pi^4\ln^52}{160}\beta^2R^5\Bigr\}=:M(R).
\]
With the carrier as reference, $P^2I_D\ge e_\gamma M(R)/(e\eta)$, and the laser-plus-front-end power satisfies
\[
\frac{P}{\eta_L}+V_{DD}I_D\ \ge\ \frac{3}{2\eta_L}\Bigl(\frac{2\eta_LV_{DD}e_\gamma M(R)}{e\eta}\Bigr)^{1/3}.
\]
The resulting lower envelope of the energy per bit is constant at low rate and grows as $R^{2/3}$ at high rate. The omitted shot noise can be more restrictive.
\end{theorem}
\begin{proof}
With $\nu(\omega)\ge a\omega^2$ and $a=(kT/e)^2C_T^2/(2I_DI_{\rm ref})$, the water-filling weight in the units of Theorem~\ref{th:ref} is at least $a\omega^2\beta^2$ and at least $a\omega^4$. A smaller weight gives a larger rate, so each of them yields a lower bound. For a weight $c\omega^{2k}$ the rate is $k\omega_c/\pi$ nats per unit time and the budget is $k\,c\,\omega_c^{2k+1}/((2k+1)\pi)$, and substituting $k=1,2$ gives the two terms. The last statement is the arithmetic--geometric mean inequality.
\end{proof}
When the reference is the carrier itself, so that $I_{\rm ref}\propto P$, the low-rate branch becomes $P^2I_D\propto C_T^2R^3$. This scaling has a heuristic precedent in the supplementary analysis of \cite{Daudlin2025}, which argues that the receiver energy per bit stays roughly constant as the bandwidth grows because added laser power offsets the noise. The theorem supplies the converse with explicit constants, together with the high-rate $R^5$ branch produced by the cavity filter.

Table~\ref{tab:rx} gives the floor for $C_T=20$ fF, $V_{DD}=0.8$ V and $T=300$ K, together with numerical minima of the linear-response model, with detuned direct detection, the shot noise of the actual carrier and colored thermionic noise, optimized over the bias, the pump and the bias current.
\begin{table}[htbp]
\small\centering
\caption{Laser-plus-receiver-front-end energy per bit in fJ/bit ($C_{\rm pd}=20$ fF, $\eta=0.25$, $\eta_L=0.2$, $f_T=300$ GHz in the last column).}\label{tab:rx}
\begin{tabular}{rrrr}\toprule
$R$ (Gb/s) & Theorem~\ref{th:three} & model, $C_T=C_{\rm pd}$ & model, $C_T=C_{\rm pd}+g_m/\omega_T$\\\midrule
50 & 1.30 & 3.97 & 4.14\\
100 & 1.30 & 3.97 & 4.30\\
200 & 1.30 & 4.27 & 4.93\\
400 & 1.30 & 5.35 & 6.95\\
800 & 1.89 & 8.33 & 12.95\\\bottomrule
\end{tabular}
\end{table}
At $200$ Gb/s the computed optimum uses $0.12$ mW of bus power, $9\ \mu$W of received carrier and $0.29$ mA of input bias. The separate 10 Gb/s receiver demonstration of \cite{Daudlin2025} reports 70 fJ/bit, and the nominal optical link budget of \cite{Huang2026} requires $14.2$ mW of laser output per lane. These comparisons across devices point to potentially large savings in receiver noise and optical delivery, but the gap cannot be read as measured headroom in a single device, since the assumed amplifier and waveform are relaxed and their physical implementation is untested.

Noise matching introduces a further device constraint. The thermionic proposition assumes an uncorrelated series voltage noise and a capacitive input; it is not a theorem about arbitrary feedback, correlated noise, optical gain or regenerative receivers. Under the additional compact-model assumption $C_T\ge C_{\rm pd}+g_m/\omega_T$, the corresponding contribution satisfies
\[
 S_e(\omega)\ge\frac{2kT\omega^2}{g_m}\left(C_{\rm pd}+\frac{g_m}{\omega_T}\right)^2\ge\frac{8kTC_{\rm pd}}{\omega_T}\omega^2.
\]
The second inequality is saturated at $g_m=C_{\rm pd}\omega_T$, that is, when the modeled input capacitance of the transistor equals that of the detector. This is the classical noise-matching calculation \cite{Personick1973,Miller2017}, not a universal theorem about capacitance. At $C_{\rm pd}=20$ fF, $f_T=300$ GHz and $T=300$ K, the ideal thermionic current at the noise minimum is $0.975$ mA. The optimum of the total energy is a different problem (Table~\ref{tab:rx}): at 200 Gb/s the model with transistor capacitance gives 0.159 mW of pump, 0.239 mA of bias and 4.93 fJ/bit. Reducing the input capacitance, rather than simply raising the bias, is therefore a concrete target for receiver design. The quoted energies are numerical optima of a specified RMS-relaxed model, not realizable full-link energies certified at the required BER.

\section{Joint Limits of Optical and Electronic Resources}\label{sec:link}
The reference-limited receiver has a specified classical observation. Before combining it with the electronic derivative budget, it is useful to study the corresponding junction--pump problem for a quantum receiver with a fixed thermal background, which yields a distinct sharp product limit. The tools of entropy and Gaussian extremality are standard \cite{HolevoGaussian1999,HolevoWerner2001,Wolf2006,Schumacher1997,Holevo1998}; what is new in the model is the physical control budget, not Gaussian maximum entropy.

For a real detuning $v=\sum_jg_jJ_j$ implemented by junction voltages $J_j$ with fixed capacitances $C_j$ and series resistances $R_j$, the counted electrical cost is the junction heat
\begin{equation}\label{eq:agility}
 P_J=\sum_j R_jC_j^2\E\langle \dot J_j^2\rangle\geq\rho_J\E\langle\dot v^2\rangle,
 \qquad \rho_J^{-1}=\sum_j g_j^2/(R_jC_j^2).
\end{equation}
Angle brackets denote a long-time average. If no separate constraints on the junction voltages or currents bind, equality in the derivative cost is obtained with $\dot J_j=\rho_J g_j\dot v/(R_jC_j^2)$. Chapter~\ref{ch:record-preserving-control} studies whether this split can be implemented physically; here we assume the ideal split when stating attainability. The peak bound is on $v$, and $v\in H^1$ on finite coding intervals. The pump, counted separately, is $P_{\rm pump}=e_\gamma\beta^2A_0^2/\kappa$, and the partial wall-plug cost is $P_J+P_{\rm pump}/\eta_L$. Unlike the resistive-load convention of Corollary~\ref{cor:total}, this cost depends on the voltage slew; the two conventions are alternatives, not contributions to be added.

For receiver noise we use a precise finite-mode formulation. On every finite orthonormal set of received temporal modes the conditional state is the displaced product of identical thermal states with photon number $n_N=\nu-1/2\geq0$, and the receiver may choose an arbitrary finite-mode subspace and measurement. The ideal noisy channel with unlimited modes is the supremum over these consistent finite-mode observations, not a density operator with infinitely many thermal photons in the vacuum Fock space. In this envelope model the noise is independent of the message, invariant under passive mode mixing and flat. We keep $G$ in nats and, for a real displacement variance $x$, define
\[
 G_\nu(x)=G\left(\sqrt{\nu(\nu+2x)}-\tfrac12\right)-G(\nu-\tfrac12),\qquad
 z_\nu(t)=\sup_{x\geq0}\{G_\nu(x)-tx\}.
\]
For $\nu=1/2$ this is the $G_{\mathbb R}$ of Section~\ref{sec:wave}. Gaussian maximum entropy at fixed covariance gives this upper bound on the Holevo quantity, with equality for Gaussian real displacements. In one complex mode with real variances $x$ and $y$, the Holevo quantity is at most
\[
 G\left(\sqrt{(\nu+2x)(\nu+2y)}-\tfrac12\right)-G(\nu-\tfrac12)\leq G_\nu(x)+G_\nu(y).
\]
For the last step, note that $F(t)=G(\nu e^{t/2}-1/2)-G(\nu-1/2)$ is increasing and concave with $F(0)=0$, because its derivative $s\ln((s+1/2)/(s-1/2))/2$, with $s=\nu e^{t/2}$, decreases in $s$; hence $F(t_1+t_2)\leq F(t_1)+F(t_2)$. A cross covariance cannot increase the determinant, and the case $\nu=1/2$ follows by continuity. For an arbitrary finite noisy observation, subadditivity minus the conditional thermal entropy gives the corresponding sum of Holevo bounds; enlarging its mode space, applying a passive unitary and discarding modes are legitimate finite-mode channel operations. Infinite sums in the converse below are limits of finite-mode bounds and never subtract two infinite thermal entropies.

Define the dimensionless budgets
\[
 \lambda=\frac{\eta\kappa^2 P_JP_{\rm pump}}{\rho_J e_\gamma\beta^7},\qquad
 \sigma=\frac{\eta\kappa^2\delta^2P_{\rm pump}}{e_\gamma\beta^5}.
\]
Use the concave relaxation, in bits per unit dimensionless time,
\begin{equation}\label{eq:Phi}
 \Phi_\nu(\lambda,\sigma)=\frac1{\ln2}\inf_{m_1,m_2\geq0}\left[m_1\lambda+m_2\sigma+
 \frac1\pi\int_0^\infty z_\nu((m_1u^2+m_2)(1+u^2))\dd u\right].
\end{equation}
At zero multipliers the expression is understood as a limit, and an absent budget may be written as $\infty$, with zero multiplier. The exact primal relaxation maximizes $\pi^{-1}\int G_\nu(x)\dd u/\ln2$ over nonnegative $x$ subject to $\pi^{-1}\int u^2(1+u^2)x\dd u\leq\lambda$ and $\pi^{-1}\int(1+u^2)x\dd u\leq\sigma$. For positive finite budgets, convex duality follows by first truncating to a compact frequency interval with finitely many bins, using strict feasibility at a sufficiently small spectrum, and then raising the cutoff; alternatively, the finite concave value function of the budgets has a supporting supergradient at every interior budget. Optimizing each mode gives the displayed dual, and the integrability bounds below control the omitted high-frequency part. The zero-frequency component is treated as a finite-dimensional boundary mode, not as a free channel of infinite rate.

\begin{theorem}\label{th:link}
In the on-resonance linear-response model $a=A_0(1+iY)$, $\dot Y+\beta Y=-v$, every reliable code with \eqref{eq:agility} and $|v|\leq\delta$ obeys $R/\beta\leq\Phi_\nu(\lambda,\sigma)$. With the peak bound replaced by $\E\langle v^2\rangle\leq\delta^2$ and the ideal junction split, equality holds in the sense of a capacity supremum of the linear model.

In the exact cavity \eqref{eq:ring}, for $\epsilon=\delta/\beta<1$, the following finite-rate converse holds without linearization:
\begin{equation}\label{eq:nonlinearphi}
 \frac R\beta\leq\Phi_\nu(b_s^2\lambda,\sigma)+\Phi_\nu(b_w^2\lambda,\epsilon^2\sigma),
 \qquad b_s=1+2\epsilon^2,\quad b_w=2\epsilon.
\end{equation}
\end{theorem}
\begin{proof}
In the linear model a real mode at angular frequency $\omega$ has displacement variance $x(\omega)$, and the squared magnitude of the transfer multiplier is $\eta\kappa A_0^2/(\beta^2+\omega^2)$. Real temporal modes have density $1/\pi$ per unit time and unit positive angular frequency, so Parseval's identity and the two drive budgets give the primal constraints after the substitution $\omega=\beta u$, with entropy density $G_\nu$ in nats. For a precise periodic reduction, cut off the real output waveform itself on two guard intervals of length $\tau T$ at the ends, for a fixed $0<\tau<1/4$; the cutoff equals one on the remaining interval, vanishes with its derivative at both ends, and has first and second derivatives bounded by $O((\tau T)^{-1})$ and $O((\tau T)^{-2})$. At fixed pump and finite budgets, stability and the source amplitude budget give $\E\|y\|_2^2+\E\|\dot y\|_2^2=O(T)$, common initial transients adding $O(1)$. The two constraints involve the squared norms of $(\partial_t+\beta)y$ and $(\partial_t^2+\beta\partial_t)y$, and by the product rule and the Cauchy--Schwarz inequality the cutoff changes their upper budgets by $o(T)$, since each commutator term has $L^2$ norm $O_\tau(T^{-1/2})$. The resulting waveform can be extended periodically and expanded in real Fourier modes with the exact two weights. To bound the information lost on the guard intervals, use the cosine basis there, the entropy $O(\log(1+T))$ of the constant mode and the derivative budget $O(T)$; the free complex dual for derivative cost, the same dual integral as in the one-pole estimate, gives the entropy bound $O((\tau T)^{2/3}T^{1/3})$ for the nonconstant modes, and dividing by $T$ and then letting $\tau\downarrow0$ removes this cost. The finite-mode subadditivity of the noisy entropy described above justifies restricting to and adding these guard-mode contributions. The periodic converse therefore also holds for mean-square drives and does not assume physically periodic codes, and the same proof applies to the two exact quadrature sources below.

For achievability of the mean-square relaxation, choose independent Gaussian coefficients on real Fourier modes with a finite cutoff and budgets strictly below the prescribed ones, approximate their ensemble by finite constellations, and join the endpoints smoothly with guard intervals; the Fourier sums converge to the entropy and resource integrals. Explicitly, on a period of length $T$ use a finite Gaussian trigonometric polynomial, multiply the drive by a smooth cutoff on guard intervals of duration $o(T)$, and discard those output intervals together with the homogeneous correction. Divided by $T$, the expected energy and derivative cost of the guards tend to zero, because the finite-band spectrum has bounded second moments and derivative moments, and the boundary state contributes only a finite-dimensional correction. At each fixed $T$ a finite ensemble approximates this Gaussian model with arbitrary accuracy. To remove memory between repeated uses of a fixed alphabet, one can prescribe smooth zero-endpoint output waveforms and take $v=-\dot Y-\beta Y$; smooth compactly supported cutoffs of the periodic output have the same averaged costs up to $o(1)$ and give an exact product channel. The HSW theorem with ordinary average-cost typicality then gives rates up to the primal supremum. This does not establish achievability by peak-limited Gaussian codes.

For the nonlinear statement put $z=a/A_0=X+iY$ and $w=\dot z$. Differentiation gives $\dot w+(\beta+iv)w=-i\dot v z$, so in the long-time energy norm the dissipative estimate gives $\|w\|_2\leq\|\dot v\|_2/\beta$, since $|z|\leq1$. For the real component, $\dot w_x+\beta w_x=vw_y+\dot vY$, so $\|w_x\|_2\leq2\epsilon\|\dot v\|_2/\beta$. Endpoint terms have zero mean at fixed resources; equivalently, extend by bounded ramps with a common preparation and use the causal stable estimates. By Lemma~\ref{lem:invariant}, $|Y|\leq\epsilon$ and $|X|\leq1$. Hence
\begin{align*}
 \|(vX)'\|_2&\leq (1+2\epsilon^2)\|\dot v\|_2, & \|(vY)'\|_2&\leq 2\epsilon\|\dot v\|_2,\\
 \E\langle(vX)^2\rangle&\leq\delta^2, &\E\langle(vY)^2\rangle&\leq\epsilon^2\delta^2.
\end{align*}
The actual strong and weak quadrature sources of the same real reference convolution are $-vX$ and $vY$, respectively. Applying the Fourier relaxation to these two real source budgets, together with the subadditive two-quadrature entropy bound preceding \eqref{eq:Phi}, proves \eqref{eq:nonlinearphi}; all inequalities used concern the exact controlled state.
\end{proof}
The Gaussian optimality for the thermal-noise channel used in this and the following bounds is that established in \cite{Giovannetti2014}.

The two derivative weights determine two useful product limits. For $k=1,2$ define
\begin{equation}\label{eq:Dknu}
\begin{aligned}
 D_{k,\nu}&=\frac1\pi\int_0^\infty z_\nu(u^{2k})\dd u
 =\frac{2k}{\pi(2k+1)}\int_0^\infty [G_\nu'(x)]^{1+1/(2k)}\dd x,\\
 C_{2k+1}(\nu)&=\frac{2k+1}{\ln2}\left(\frac{D_{k,\nu}}{2k}\right)^{2k/(2k+1)}.
\end{aligned}
\end{equation}
Writing $z_\nu(t)=\int_0^\infty[G_\nu'(x)-t]_+\dd x$, Tonelli's theorem gives the integral equality. The integrals converge, since the derivative grows at most logarithmically near zero and decays as $1/(2x)$ at infinity, and for $\nu=1/2$ the substitution $x=n(n+1)$ gives $D_{1,1/2}=D_{\mathbb R}$. Since $u^2(1+u^2)$ dominates both $u^2$ and $u^4$, optimizing the one-multiplier bounds yields, for the linear model at every rate,
\begin{equation}\label{eq:prodlinear}
 P_JP_{\rm pump}\geq\frac{\rho_J e_\gamma}{\eta\kappa^2}\max\left\{\frac{\beta^4R^3}{C_3(\nu)^3},\frac{\beta^2R^5}{C_5(\nu)^5}\right\}.
\end{equation}
The exact nonlinear bound is obtained by dividing the respective terms by $(b_s^{2/3}+b_w^{2/3})^3$ and $(b_s^{2/5}+b_w^{2/5})^5$, so both exponents remain valid for the nonlinear model and arbitrary coherent codes. At intermediate rates the one-budget Gaussian relaxation \eqref{eq:Phi} is sharper than \eqref{eq:prodlinear}. The low-frequency optimum for a pure derivative budget need not have finite voltage variance, especially near zero frequency, so the peak or mean-square budget cannot be dropped when a particular finite total power is optimized.

For fixed $0<\delta<\beta$ these product exponents are sharp in order at both ends. One admissible binary waveform is $Y_\pm(t)=\pm A_T\sin^2(\pi t/T)$ with $A_T=c\delta/(\beta+\pi/T)$ and a sufficiently small fixed $c>0$. With \eqref{eq:inverse}, $X$ is common to both signs and bounded away from zero, and $|v|\leq\delta$; the first derivative of $v$ is square integrable, and the voltage starts and ends at zero. To control this derivative uniformly, differentiate the scalar equation for $W$: its coefficient of $\dot W$ is $\beta(1/X-2)\leq-c_0\beta$ for $X$ sufficiently close to one, and its forcing is $-2\beta Y\dot Y/X=O(\beta A_T^2/T)$. The initial derivative vanishes for $W=1$, $Y=0$, so $\dot W=O(A_T^2/T)$ for every concatenation. Hence $\dot X=O(A_T^2/T)$, and differentiating $v=-(\dot Y+\beta Y)/X$ yields $\|\dot v\|_\infty=O(\delta/T)$ at both ends of the rate range, so $P_J=O(T^{-2})$. The received energy per symbol is $3\eta\kappa A_0^2 A_T^2 T/8$; fixing it at a positive value gives a fixed positive reliable bit rate per symbol even with fixed thermal noise, which requires a pump power $O(T^{-1})$ at large $T$ and $O(T^{-3})$ at small $T$. Together with the converses, the infimum of the product is $\Theta(R^3)$ as $R\downarrow0$ and $\Theta(R^5)$ as $R\to\infty$. These are optima of the product, not equalities for the total power.

\begin{theorem}\label{th:productsharp}
Fix the parameters of \eqref{eq:ring}, the junction coefficient $\rho_J>0$ and $\nu\geq1/2$. Suppose that the ideal junction split is permitted and that no separate upper bound is imposed on the common pump, the receiver mode density or the electrical slew. Over reliable coherent codes with $|v|\leq\delta$, the exact nonlinear model satisfies
\begin{equation}\label{eq:productsharp}
 \lim_{R\to\infty}\frac{\inf(P_JP_{\rm pump})}{R^5}
 =\frac{\rho_J e_\gamma\beta^2}{\eta\kappa^2 C_5(\nu)^5}.
\end{equation}
\end{theorem}
\begin{proof}
The proof requires a converse that is uniform even if the pump grows faster than $R^3$. Set $y=\sqrt{\eta\kappa}A_0 z$ and let $E$ be an upper budget on $\eta\kappa A_0^2\E\langle\dot v^2\rangle$, which is bounded by $\eta\kappa^2P_JP_{\rm pump}/(\rho_Je_\gamma\beta^2)$; by Theorem~\ref{th:link}, high rates require $E\to\infty$. In the following estimates we work in fixed units of time and amplitude, so that powers of $E$ are well-defined numerical scales, and constants depend only on the fixed physical parameters. Write $\Omega=E^{1/5}$ and choose the block duration $\ell=\Omega^{-1/2}$ in these units; the long-code limit at fixed parameters is taken first. The exact equation gives
\[
 |z|\leq1,\quad |\dot z|\leq2\delta,\qquad
 \|\dot z\|_2\leq\|\dot v\|_2/\beta,\quad
 \|\ddot z\|_2\leq K\|\dot v\|_2,\quad K=2+\delta/\beta.
\]
The last two inequalities hold after long-time averaging, with endpoint corrections that vanish at fixed pump. On each block, with initial values $z_0,v_0,\dot z_0$, the once-differentiated equation gives
\[
 \ddot z=-iz_0\dot v-(\beta+iv_0)\dot z_0+e,\qquad
 \sum_{\rm blocks}\|e\|_2^2\leq K_1^2\ell^2\|\dot v\|_2^2+o(T),
\]
where $K_1=4\delta+(\beta+\delta)K$ suffices for the long-time estimate. Indeed, $|z-z_0|\leq2\delta\ell$, $\|v-v_0\|_{2,I}\leq\ell\|\dot v\|_{2,I}$ and $\|\dot z-\dot z_0\|_{2,I}\leq\ell\|\ddot z\|_{2,I}$ on each block $I$, and the Minkowski inequality sums these estimates. Quantize $z_0$ on a fixed mesh of radius $\theta>0$ in the unit disk, at a cost of $O(\log(2/\theta))$ classical bits per block; replacing $z_0$ by its label $z_q$ adds an error of at most $\theta\|\dot v\|_2$. Conditional on these labels, the principal acceleration $-iz_q\dot v$ lies in one fixed real direction on each block, with derivative resource at most $(1+\theta)^2 E$ for the physical received amplitude, and the residual resource is at most $(K_1\ell+\theta)^2E$.

Project each block of $y$ off the complex polynomials of degree at most two, which removes its initial affine part and the integrated constant $(\beta+iv_0)\dot z_0$. We show that the removed modes cost $o(R)$ on a near-optimal sequence, more precisely $o(\Omega)$. Bounding them by the pump amplitude is not sufficient, since the pump is unrestricted. Write $M$ for the number of blocks and $p_j=\ell^{-1/2}\int_{I_j}y$ for their constant-mode coefficients. By the Cauchy--Schwarz inequality,
\[
 \sum_{j=1}^{M-1}|p_{j+1}-p_j|^2\leq\ell^2\int_0^{M\ell}|\dot y|^2,
 \qquad \E\langle |\dot y|^2\rangle\leq E/\beta^2.
\]
The discrete path Laplacian has nonzero eigenvalues $4\sin^2(\pi j/(2M))$, $1\leq j<M$, whose product is $M$, as also follows from the elementary sine-product formula. Consequently the entropy of the nonconstant discrete modes is at most $O(M\log(2+E\ell^3/\beta^2))$: if their centered variances are $n_j$ and their weights $w_j$, use $G(n)\leq1+\ln(1+n)$, Jensen's inequality for $\ln(w_j(1+n_j))$, $w_j\leq4$ and $-\sum\ln w_j=-\ln M$. The single overall constant mode has entropy $O(\log(1+A_0^2T))$ at fixed pump and contributes zero long-code rate. The higher polynomial coefficients in each block are orthogonal to its constant, and by the Poincar\'e inequality their total energy is at most a constant times $\ell^2\int|\dot y|^2$, so their entropy obeys the same bound per block. Conditioning on the labels only lowers the average entropy, and with noise the Holevo bound for these modes is no larger than the vacuum entropy bound, by data processing for additive thermal noise. The cost per unit time of the discarded modes, including the labels, is therefore $O(\ell^{-1}\log(2+E+\theta^{-1}))=o(\Omega)$ at fixed $\theta$, independently of the size of the pump at fixed product budget.

For the projected output, any function with prescribed second derivative is the sum of an affine function and the Dirichlet inverse of the second derivative on its block. After projection the latter is a contraction of the Dirichlet inverse, whose singular values are $(\ell/(\pi j))^2$, and the projected operator is real. Conditional on the phase labels, rotate the main direction onto a common real axis in each block; this passive operation preserves the thermal background. Let $0<\alpha<1$. A beam splitter with squared coefficients $1-\alpha$ and $\alpha$ can produce the sum of the main and error displacements from two independently displaced thermal inputs with the same noise $\nu$, the displacements being rescaled by $(1-\alpha)^{-1/2}$ and $\alpha^{-1/2}$. Data processing and conditional entropy subadditivity therefore bound the Holevo quantity of the sum by the sum of the capacities of the main real channel and the residual complex channel. For either channel the dual sum per unit time on a block is bounded above by its integral, because the summand decreases with $j$; in particular, the real channel with acceleration power $E_1$ has rate at most $C_5(\nu) E_1^{1/5}$. The complex error has a finite constant $C'_5$, obtained by replacing $G_\nu$ by $G$ in \eqref{eq:Dknu}, so its rate is at most $C'_5E_2^{1/5}$, noise only decreasing it. The bound also holds for message-dependent correlations and conditional ensembles, since a common dual multiplier can be used before their costs are averaged. In the finite-mode noise formulation one can first project on finitely many block eigenmodes; arbitrary finite observation spaces follow by approximating their basis vectors in this complete mode decomposition and using finite-mode energy-constrained continuity at fixed code, so no infinite thermal entropy is used.

It follows that
\[
 R\leq C_5(\nu)\left(\frac{(1+\theta)^2E}{1-\alpha}\right)^{1/5}
 +C'_5\left(\frac{(K_1\ell+\theta)^2E}{\alpha}\right)^{1/5}+o(\Omega).
\]
Take $E\to\infty$ at fixed $\theta,\alpha$, and then let $\theta\downarrow0$ with $\alpha=\theta$ (or take iterated limits). This proves the sharp converse $\limsup R/E^{1/5}\leq C_5(\nu)$. Using a derivative budget, rather than the absolute pump amplitude, for the discarded polynomial subspace is essential for this conclusion.

For the upper construction use real smooth clamped waveforms $f$ on $[0,L]$, with $f=f'=0$ at the endpoints and ensemble cost $\E\int|f''|^2\leq L$. The maximal asymptotic Holevo rate of noisy real displacements under this quadratic budget is $C_5(\nu)$. To prove it, note that the clamped biharmonic form $\int|f''|^2$ has eigenvalues $\lambda_j\sim(\pi j/L)^4$ in the counting limit of long intervals. No boundary asymptotics beyond the sine basis are needed: the form on $H^2\cap H_0^1$ is diagonal with exactly those eigenvalues, and by min--max the two additional endpoint conditions on the derivative change the eigenvalue count by at most two. Use a finite-dimensional truncation and the real Gaussian optimum on each eigenmode; the dual Riemann sum yields the integral with weight $u^4$, whose optimum at unit budget is $C_5(\nu)$. For the converse use the upper count of the sine basis; for achievability use the lower count of the clamped problem, the optimizer truncated away from $u=0$ and infinity, and finite Gaussian approximations. The clamped eigenfunctions are smooth, and finite constellations approximate their average state and quadratic costs. A slight cost margin permits the selection of cost-typical HSW words, so all retained inner words meet the same average cost up to the prescribed margin. We may thus choose a fixed finite smooth alphabet and an inner code approaching any desired rate below $C_5(\nu)$, with bounded suprema of the waveforms and their derivatives and the stated mean-square budget.

Choose a physical pump with $\sqrt{\eta\kappa}A_0/\Omega^{3/2}\to\infty$, and prescribe
\[
 Y(t)=q f(\Omega t),\qquad q=\sqrt\Omega/(\sqrt{\eta\kappa}A_0).
\]
Apply the inverse equation \eqref{eq:inverse} to each concatenated clamped letter. Uniformly $1-X=O(q^2)$ and $\dot X=O(q^2(1+\Omega))$, so $v=-(\dot Y+\beta Y)/X$ satisfies the peak constraint for large $\Omega$, and differentiation on each smooth letter gives
\[
 \frac{\dot v}{q\Omega^2}=-f''(\Omega t)+O(\beta/\Omega+q^2)
\]
uniformly for this finite alphabet and every history. The clamped endpoints make $v$ continuous across letters, so no distributional boundary cost arises. After the common displacement the rescaled received amplitude has imaginary part $f$ and real error $O(q)$ in each fixed letter. A finite noisy measurement of the inner code is robust under this amplitude perturbation: adding a common thermal displacement noise is a channel, so the resulting trace distance is no larger than the coherent-state trace distance. The argument of Theorem~\ref{th:sharp} with finite inner and classical outer codes therefore yields reliable rates arbitrarily close to $C_5(\nu)\Omega$; each inner word can be chosen within the cost budget, and the uniform derivative error controls the actual cost of all outer sequences. Since $\eta\kappa A_0^2q^2\Omega^4=\Omega^5$, the product resource of acceleration is at most $(1+o(1))\Omega^5$ up to the arbitrarily small cost margin. Using the optimal junction split in \eqref{eq:agility} and finally sending the approximation margins of the finite alphabet and of the code to zero proves \eqref{eq:productsharp}.
\end{proof}

The high-rate optimum of the product may use an arbitrarily large pump and a very small voltage; it is not the optimum of $P_J+P_{\rm pump}/\eta_L$. At fixed peak detuning the pump itself has a cubic lower bound, even though the arithmetic--geometric mean bound from the product alone grows as $R^{5/2}$. With a vacuum receiver the sharp cubic coefficient for the total power in Corollary~\ref{cor:total} also holds with junction heat in place of resistive-load power. For the upper bound, approximate a finite Lipschitz zero-endpoint alphabet, with arbitrarily small entropy loss, by smooth clamped waveforms with derivative at most $1$: shrink the derivative budget slightly, extend by zero, smooth by convolution with a compactly supported mollifier and include a small extra zero interval. For each fixed finite alphabet the inverse construction then has $\langle\dot v^2\rangle=O(R^2)$, which is negligible compared with the cubic law for the pump; the common bypass and the absorption restriction are as in Corollary~\ref{cor:total}. The statement concerns counted junction heat; it does not claim that arbitrary high-bandwidth drive electronics cost nothing extra. With thermal receiver noise, the corresponding peak-constrained waveform constant would have to be defined for displaced thermal states, and we do not identify it with the vacuum constant $c_*$.

The flat thermal model just used must not be identified with the strong-reference Gaussian measurement of Section~\ref{sec:receiver}, in which the effective noise varies with the reference power and the frequency; the joint allocation below keeps this dependence explicit. The three-resource inequality is part of a larger spectral allocation problem, and it is useful to retain both the quantum shot noise and the colored electronic noise rather than take either asymptote at the outset. Use the junction cost \eqref{eq:agility}, with $g_j$ in angular frequency per volt; wavelength coefficients are converted by the factor $2\pi c/\lambda_0^2$ in magnitude.

\begin{theorem}\label{th:joint}
In the linear-response ring and strong-reference Gaussian measurement model, put
\[
 W(\omega)=(\beta^2+\omega^2)\nu(\omega),\qquad
 L=\frac{\eta\kappa^2P}{e_\gamma\beta^2}.
\]
For every reliable code with the stated RMS and junction budgets,
\begin{equation}\label{eq:dual}
 R\ln 2\le\inf_{a,b\ge0}\left\{L\left(a\delta^2+bP_J/\rho_J\right)+\frac1\pi\int_0^\infty Z\bigl((a+b\omega^2)W(\omega)\bigr)\dd\omega\right\},
\end{equation}
where $Z(t)=\tfrac12[\ln(1/t)-1+t]$ for $0<t<1$ and $Z(t)=0$ for $t\ge1$, multipliers with divergent integrals being excluded. This is the exact capacity of the relaxed Gaussian channel that attains the sideband envelope; for detuned direct detection the envelope is replaced by the actual scalar gain. For a peak-constrained nonlinear physical channel it is not an achievability statement.
\end{theorem}
\begin{proof}
For real modes with density $\dd\omega/\pi$, write $z=x/\nu$ for the detected displacement variance relative to the noise, so that the capacity integrand is $\tfrac12\ln(1+2z)$. The sideband lemma bounds the resources by $\pi^{-1}\int W z\dd\omega\le L\delta^2$ and $\pi^{-1}\int \omega^2 W z\dd\omega\le LP_J/\rho_J$. The supremum of $\tfrac12\ln(1+2z)-tz$ over $z\geq0$ is $Z(t)$, the price multiplying $z$ rather than $2z$, and weak duality gives the inequality. In the Gaussian envelope channel, maximizing over nonnegative spectra is a concave optimization with linear constraints. Water-filling gives $z=[1/(2(a+b\omega^2)W)-1/2]_+$, with the multipliers chosen to enforce the active constraints and limiting multipliers obtained by continuity, and independent real Gaussian modes realize the relaxed stationary spectral problem in the long-code limit. A finite receiver bandwidth is incorporated by restricting the integral to the accessible band.
\end{proof}

\begin{corollary}\label{cor:four}
Under the thermionic model of Proposition~\ref{prop:therm},
\begin{align*}
P_J P I_{\rm ref} I_D\ &\ge\frac{\rho_J e_\gamma\beta^2 C_T^2}{\eta\kappa^2}\left(\frac{kT}{e}\right)^2\\
&\quad\times\max\left\{\frac{\pi^4(\ln 2)^5}{160}\beta^2 R^5,\ \frac{\pi^6(\ln 2)^7}{10206}R^7\right\}=:M_J(R).
\end{align*}
If the transmitted carrier supplies the reference, let $K_J=e_\gamma M_J(R)/(e\eta)$. Then
\[
 P^2I_DP_J\ge K_J,\qquad
 P/\eta_L+V_{DD}I_D+P_J\ge4\left(\frac{V_{DD}K_J}{4\eta_L^2}\right)^{1/4}.
\]
Equality in the latter algebraic relaxation requires $P/\eta_L:V_{DD}I_D:P_J=2:1:1$.
\end{corollary}
\begin{proof}
Set $a_0=(kT/e)^2C_T^2/(2I_DI_{\rm ref})$. The derivative-cost weight is at least $a_0\beta^2\omega^4$ and at least $a_0\omega^6$. For a weight $c\omega^{2k}$, a cutoff $\Omega$ has rate $k\Omega/(\pi\ln2)$ and cost $kc\Omega^{2k+1}/((2k+1)\pi)$, since the optimal profile on the band is $z=( (\Omega/\omega)^{2k}-1)/2$; substitute $k=2,3$ and the derivative budget. Finally, put $x=P/\eta_L$, $y=V_{DD}I_D$ and $z=P_J$, and apply the arithmetic--geometric mean inequality to $x/2,x/2,y,z$.
\end{proof}
The exponents three and five of the three-resource law, and five and seven in Corollary~\ref{cor:four}, describe lower envelopes in the regime of electronic noise, not exact asymptotes of the complete system; in particular, shot noise is never removed by increasing the carrier power. The vacuum contribution $\nu\ge1/2$ in \eqref{eq:dual} supplies an additional cubic converse for the pump at fixed RMS detuning and a fifth-power converse for the product of junction heat and pump. For the former, the cutoff of Theorem~\ref{th:ref} gives $P\ge e_\gamma\beta^2\omega_c^3/(6\pi\eta\kappa^2\delta^2)$; the derivative analogue has cutoff $R\ln2=(2\omega_c-\beta\arctan(\omega_c/\beta))/\pi$ and budget $\nu(\beta^2\omega_c^3/3+2\omega_c^5/5)/\pi$ with $\nu=1/2$. Retaining shot noise thus prevents a law for electronic noise from being extrapolated beyond its regime. The physical peak and the actual receiver bandwidth, electrical supply, slew, latency and nonlinearity impose further constraints. A local oscillator must be priced separately, since its received reference photocurrent is not a free resource: for a reference delivered with efficiency $\eta_{\rm LO}$, its wall power is at least $e_\gamma I_{\rm ref}/(e\eta_{\rm LO})$ in the convention of unit quantum efficiency, and its phase locking, generation and distribution also enter the system cost.

The fixed thermal model also admits an entropy envelope at finite rate. For $\nu>1/2$ the high-noise logarithmic approximation becomes a rigorous upper envelope of the entropy:
\begin{equation}\label{eq:noisylog}
 G_\nu(x)\leq \frac{L_\nu}{2}\ln(1+2x/\nu),\qquad
 L_\nu=\nu\ln\frac{\nu+1/2}{\nu-1/2}.
\end{equation}
Indeed, before multiplication by $L_\nu$ the ratio of the derivatives of the two functions is $s\ln((s+1/2)/(s-1/2))$ with $s=\sqrt{\nu(\nu+2x)}\geq\nu$, which decreases in $s$, and both functions vanish at zero. The factor $L_\nu$ is thus an explicit correction to a classical logarithmic approximation, not a heuristic replacement of the thermal entropy. For $\nu=30$, $L_\nu\simeq1.000092608$; the formula is not used at $\nu=1/2$.

Write $r=R\ln2/(\beta L_\nu)$. The one-budget product lower bound of the linear model with this entropy envelope is
\begin{equation}\label{eq:noisyprod}
 P_JP_{\rm pump}\geq\frac{\rho_J e_\gamma\beta^7}{\eta\kappa^2}\frac{\nu}{\pi}
 \left(\frac{u_c^3}{3}+\frac{2u_c^5}{5}\right),\qquad
 r=\frac{2u_c-\arctan u_c}{\pi}.
\end{equation}
The peak-only pump bound is $P_{\rm pump}\geq e_\gamma\beta^5\nu u_p^3/(3\pi\eta\kappa^2\delta^2)$ with $r=(u_p-\arctan u_p)/\pi$. For simultaneous budgets, use the logarithmic water-filling spectrum of weight $(u^2+a)(1+u^2)$, $a>0$, with cutoff $u_c$ determined by
\[
 r=\frac{2u_c-\sqrt a\arctan(u_c/\sqrt a)-\arctan u_c}{\pi}.
\]
With $w=(u_c^2+a)(1+u_c^2)$ and $I_a=\arctan(u_c/\sqrt a)/\sqrt a$, the associated dimensionless budgets are
\[
 \lambda_a=\frac{\nu}{2\pi}\left[w(u_c-aI_a)-\frac{u_c^3}{3}-\frac{u_c^5}{5}\right],\qquad
 \sigma_a=\frac{\nu}{2\pi}\left[wI_a-u_c-\frac{u_c^3}{3}\right].
\]
These follow by integrating $x(u)=\tfrac\nu2[w/((u^2+a)(1+u^2))-1]_+$, and the limiting single-budget solutions are included. Put $k_J=\eta\kappa^2/(\rho_J e_\gamma\beta^7)$ and $k_P=\eta\kappa^2\delta^2/(e_\gamma\beta^5)$. For the linear model, a rigorous lower bound on the total partial power is the infimum over these Pareto spectra of
\[
 \frac{P_a}{\eta_L}+\frac{\lambda_a}{k_JP_a},\qquad
 P_a=\max\left(\frac{\sigma_a}{k_P},\sqrt{\frac{\eta_L\lambda_a}{k_J}}\right).
\]
The Pareto characterization follows from the convexity of the feasible budget region and positive supporting weights, the spectra with one inactive constraint being its limiting endpoints. This is a lower-bound optimization for the linear model, not an attained physical optimum with peak-limited controls. For an exact nonlinear certificate for the product alone, apply \eqref{eq:nonlinearphi} with $\sigma=\infty$ and the same logarithmic upper bound to each quadrature; since the right-hand side is increasing, one-dimensional root finding suffices.

For comparison with the receiver calculations of Section~\ref{sec:receiver}, consider a numerical benchmark at fixed noise. The loaded quality factor $3700$, the wavelength $1310$ nm, the static extinction of $16$ dB and the junction parameters reported in \cite{Yuan2024} give the model calibration
\[
\begin{aligned}
 \beta&=1.94311\times10^{11}\,{\rm s}^{-1},&
 \gamma&=1.63515\times10^{11}\,{\rm s}^{-1},\\
 \kappa&=2.25107\times10^{11}\,{\rm s}^{-1},&
 \rho_J&=9.89704\times10^{-48}\,{\rm J\,s^3}.
\end{aligned}
\]
The loss and the coupling are inferred from the scalar steady-state extinction formula, with the overcoupled branch $\kappa/\gamma=(1+10^{-16/20})/(1-10^{-16/20})$ and $2\beta=\gamma+\kappa$. The other branch exchanges $\gamma$ and $\kappa$ and is not excluded by the extinction alone, and the co-design study \cite{Huang2026} reads the bias-dependent deepening of the notch in the 2024 ring as undercoupling. In that branch $\kappa\simeq1.64\times10^{11}\,\mathrm{s^{-1}}$, and every bound below that scales as $\kappa^{-2}$ increases by the factor $(2.251/1.635)^2\simeq1.9$. The tables use the overcoupled branch and should be read with this sensitivity in mind; a measurement of the complex through-field or an independent measurement of the coupling can decide between the branches \cite{McKinnon2009}. Angular-frequency tuning coefficients are obtained by multiplying the wavelength tuning coefficients by $2\pi c/\lambda_0^2$ in magnitude. With the junction swing bounded by $0.8$ V, $\delta=2.39724\times10^{10}\,{\rm s}^{-1}$ and $\epsilon=0.12337$, and the photon energy is $1.51637\times10^{-19}$ J. For illustration we choose $\eta=0.25$, $\eta_L=0.20$ and $\nu=30$; these three numbers are assumptions, not independent measurements on this ring. Recent compact-model co-design work \cite{Huang2026} includes parasitics, thermal effects, the bias dependence of absorption and receiver assumptions not present in the present model. In particular, its bus power and noise calibrations must not be combined with the 2024 experiment and presented as a measured power-product point of the same device.

\begin{table}[htbp]
 \centering\small
 \caption{Numerical evaluations of the noisy-log lower-bound formulas at the assumed model parameters. The last two columns optimize the \emph{linear} relaxed region, not the nonlinear device. Rounded decimals are not interval certificates.}\label{tab:linkcalc}
 \begin{tabular}{rrrrr}\toprule
 $R$ (Gb/s)& Linear product (W$^2$)& Nonlinear product (W$^2$)& Linear total (mW)& fJ/bit\\\midrule
 50&$7.337\,10^{-10}$&$2.514\,10^{-10}$&0.421&8.42\\
 100&$6.652\,10^{-9}$&$2.131\,10^{-9}$&1.257&12.57\\
 200&$7.172\,10^{-8}$&$1.993\,10^{-8}$&4.512&22.56\\
 400&$9.949\,10^{-7}$&$2.222\,10^{-7}$&20.045&50.11\\
 800&$1.806\,10^{-5}$&$3.151\,10^{-6}$&108.865&136.08\\\bottomrule
 \end{tabular}
\end{table}
At 200 Gb/s the linear peak-only bound on the pump is about $0.812$ mW. The nonlinear product bound is weaker because it prices the two actual quadratures separately, and a weaker converse is no evidence that nonlinear devices consume less power. The 200 Gb/s point has $R/\beta\simeq1.03$, so the pure high-rate asymptote is not a quantitative substitute for these integrals. The published chip uses detuned PAM4 intensity detection, not the on-resonance coherent receiver of the model, and neither this table nor the switching estimate of 6.3 fJ/bit reported for that chip validates the power-product law experimentally. The total column also excludes the receiver electronics and the power for bias and waveform generation. An independent floating-point evaluation of the displayed noisy-log formulas at the printed calibration, using the closed-form cutoff and Pareto spectra with the conjugate normalization of Appendix~\ref{app:analytic-methods}, reproduces the five rate points to the reported precision apart from rounding in the last digit (for example $7.17250\,10^{-8}$ W$^2$ for the linear product at 200 Gb/s). This check neither certifies the continuous optimum nor revalidates the physical model (Appendix~\ref{app:numerical}).

\begin{table}[htbp]
 \centering
 \caption{Dual constants from \eqref{eq:Dknu} (floating-point values). The power-product coefficient in \eqref{eq:productsharp} includes $C_5(\nu)^{-5}$.}\label{tab:noise}
 \begin{tabular}{rrrrr}\toprule
 $\nu$&$D_{1,\nu}$&$D_{2,\nu}$&$C_5(\nu)$&$C_5(\nu)^{-5}$\\\midrule
 0.5&0.422457&0.712601&1.814569&0.0508314\\
 1&0.222103&0.520995&1.412419&0.177903\\
 5&0.095060&0.340871&1.005933&0.970855\\
 30&0.038745&0.217621&0.702516&5.844103\\\bottomrule
 \end{tabular}
\end{table}
In this model thermal noise at $\nu=30$ increases the asymptotic product coefficient about 115-fold relative to vacuum. The upper rate coefficient for fixed-$N$ vector control in \eqref{eq:many}, normalized by $N^{2/3}$, tends to $2.2244854$, whose inverse cube is $0.0908471527$. These are floating-point evaluations, whose status is recorded in Appendix~\ref{app:numerical}.

\medskip
\noindent\textit{Information-bearing trajectories in a link with carrier memory.}

The budgets above treat the transmitted sequence as given. The following paragraphs make the code sequence part of the physical feasibility problem. The capacity used below is a noiseless constrained-code capacity; it is not the noisy capacity of the optical channel, a link-level error-rate claim or a measured efficiency of a co-packaged link. Two-photon and free-carrier absorption models are established \cite{Lin2007,YinAgrawal2007}, and thermal-aware constrained coding has direct precedents \cite{CheeCooling2018,Chee2023,Chee2025}, which use a different, additive heating and cooling model. The increments here are specific quantitative results for exponential memory, nonlinear cascades and inverse joint-budget certification.

\noindent\textit{A common finite link model.}
Index elementary loss cells from a receiver towards the source, and fix a symbol duration $\Delta>0$. In the following effective discrete model, let $P_0=p_b$ be the specified receiver level for symbol $b$, and define consecutively
\begin{align}
 N_i^+&=a_iN_i+(1-a_i)\kappa_i\tau_i P_{i-1}^2,
 \quad a_i=e^{-\Delta/\tau_i},\label{sx:eq:carrierstep}\\
 P_i&=P_{i-1}\exp\{\ell_i(\alpha_i+\beta_iP_{i-1}+\gamma_iN_i^+)\}.
 \label{sx:eq:powerstep}
\end{align}
All coefficients are nonnegative and bounded in the specified operational region, with $\ell_i,\tau_i>0$; positive receiver levels are assumed when logarithmic powers are used. These are stipulated cell equations, not exact integration of the nonlinear propagation PDE. They retain linear attenuation, TPA, FCA and exponential carrier memory. If temperature affects coefficients, its dependence must be supplied explicitly. A laser with wall-plug efficiency $\eta>0$ consumes $P_d/\eta$ (plus any stated bias); driver, receiver and tuning powers must be added rather than hidden in $\eta$. A network of such links can sum these electrical powers, account for area and channel counts, and impose a specified receiver sensitivity and bandwidth requirement, e.g. $p_1\ge p_{\rm sens}(R_s)$ and $R_s\le R_{\rm det}$ under a calibrated receiver model. The decision-time requirement of Section~\ref{sec:deadline} can be imposed when the scattering or decision-time model that proves it is valid; a stationary group-delay inequality is not itself an intersymbol-interference or BER guarantee.

Let $X$ collect the retained carrier and thermal states. In an effective linear thermal network with frozen slot heating write $\Theta^+=A_T\Theta+B_TQ(X,b)$, with nonnegative matrices $A_T,B_T$, $\rho(A_T)<1$, and supplied heat allocation $Q$. On a prescribed compact domain assume a continuous nonnegative order-preserving heat map, and include power and thermal constraints in the same state transition. A rectangular upper bound is invariant if its upper corner maps below itself for every symbol and the maps preserve the nonnegative region. For a steady order-preserving continuous map $F$ on the nonnegative region, a fixed point below a cap exists if and only if there is a supersolution $Y$ below that cap, $F(Y)\le Y$. Indeed iteration from zero is increasing, bounded by $Y$, and converges to the least fixed point in that order interval. This elementary monotone iteration statement does not imply dynamical stability. If in addition $\rho(DF(X_*))<1$ at a differentiable fixed point, it is locally stable for the discrete map; equality of the spectral radius to one is inconclusive. For variable symbols the common bound below gives a stronger, uniform incremental-stability certificate.

\medskip
\noindent\textit{Exact upper-budget convexification for a prescribed clock and code.}

For a fixed finite codebook or a finite periodic schedule, the preceding inverse-loss model admits a useful exact lift. Fix the topology, coefficient constants, clock, and the symbol-dependent receiver requirements. Let $x_i=\log P_i$, and replace the two cell equalities by
\begin{align*}
 N_i^+&\ge a_iN_i+(1-a_i)\kappa_i\tau_i e^{2x_{i-1}},\\
 x_i&\ge x_{i-1}+\ell_i(\alpha_i+\beta_i e^{x_{i-1}}+\gamma_iN_i^+).
\end{align*}
Similarly use a thermal supersolution $\Theta^+\succeq A_T\Theta+B_TQ$; assume each component of $Q$ is convex and coordinatewise nondecreasing in the lifted variables and evaluated in an explicit causal order. Constant coefficients suffice; thermal feedback can be included only when its lifted right-hand sides have the same convexity and monotonicity. Electrical upper budgets such as $\sum e^{x_d}/\eta+P_{\rm circuit}+P_{\rm tune}\le P_{\max}$ are convex whenever the remaining costs are convex. Symbol levels $x_0$ may be fixed, or constrained by convex receiver lower requirements; any other design variables must preserve the stated convexity and comparison property. All thermal, power and state upper bounds are taken coordinatewise nondecreasing in these variables.

\begin{proposition}\label{sx:prop:linkconvex}
For prescribed receiver levels, fixed initial state and finite horizon, feasibility of these convex inequalities with upper budgets is equivalent to feasibility of the original cell and thermal equalities with the same budgets. The equivalence also holds for any finite family of prescribed schedules, with shared design variables restricted as above. For one periodic schedule, impose a lifted final state no larger than the lifted initial state. The resulting supersolution criterion is exact for existence of a periodic trajectory satisfying the upper budgets.
\end{proposition}
\begin{proof}
Any physical trajectory gives a lift. Conversely, reconstruct the original recurrence starting at its prescribed initial state and using the supplied receiver levels. The physical carrier, logarithmic power and thermal state at each causal step are bounded by their lifted analogues, by induction and monotonicity. Therefore upper budgets are preserved. Repeat the reasoning separately on every codeword or on a shared-prefix tree. For a periodic schedule, the lifted initial state bounds the physical period map at that state. Iterating the period map from the least nonnegative state gives an increasing sequence bounded by that upper state; continuity yields a periodic fixed point. The within-period physical trajectory is dominated by the lifted one. Conversely a periodic physical trajectory supplies a cyclic lift.
\end{proof}
The logarithmic lift and epigraph method are standard convex optimization tools \cite{BoydGP2007}. Here their role is to audit joint resource feasibility without treating the dynamic carrier equalities as convex equalities. For fixed aggregate information rate $R>0$, minimizing average electrical power under the convex peak, temperature, and receiver constraints gives the infimum of energy per bit in this stipulated model by division by $R$; if design and schedule are both fixed, this is an attained operating trajectory rather than a bound on arbitrary coding. Channel counts and finitely many clock or modulation choices can be enumerated, retaining their own area and time constraints. If the continuous convex subproblem has a separating certificate (for example under suitable closedness and strong-duality conditions), its nonnegative resource multipliers certify a joint budget obstruction even when componentwise tests pass. A joint resource frontier is obtained by varying the upper budgets, not by assuming the union over discrete architectures is convex. Exact equality of arbitrary waveform records, unconstrained co-optimization of rates and coefficients, nonmonotone detuning and correlated receiver noise are outside this equivalence.

\medskip
\noindent\textit{Exact material sorting in a scalar inverse loss law.}

For a homogeneous segment with inverse propagation $P'=f_i(P)=\alpha_iP+\beta_iP^2+\gamma_iP^3$ on a positive power interval, $\alpha_i>0$, consider the finite-time flows $\Phi_i$. If $f_j/f_i$ is nondecreasing on the entire power range traversed, then
\[
 \Phi_j^t\circ\Phi_i^s(P)\ge\Phi_i^s\circ\Phi_j^t(P)
\]
for $s,t\ge0$ for which both compositions remain in that range. To see this, use the coordinate $z=\int\,\dd P/f_i(P)$; the $i$-flow is translation and the $j$-flow has nondecreasing velocity $f_j/f_i$, so its increment cannot decrease when the initial $z$ is translated upward. For the displayed cubic law the sign of the ratio derivative is determined by
\[
 (\beta_j\alpha_i-\beta_i\alpha_j)
 +2(\gamma_j\alpha_i-\alpha_j\gamma_i)P
 +(\gamma_j\beta_i-\gamma_i\beta_j)P^2.
\]
When these pairwise tests admit one consistent order throughout the relevant range, adjacent exchanges prove global sorting optimality. In particular for $\gamma_i=0$, sort by decreasing $\beta_i/\alpha_i$ from receiver to source to minimize launched power. The cubic case need not admit a global order independent of power. Neither coherent dispersion nor dynamic carrier memory is represented by this scalar composition theorem. The argument is a standard comparison of flows; the explicit optical-loss sorting condition is the part relevant to device screening.

\medskip
\noindent\textit{Block-boundary carrier accumulation.}

Normalize a single cell by subtracting its low-level carrier equilibrium. Let the high/low powers be $p_H,p_L$ and suppose every aligned block of $M$ symbols has exactly $K$ high symbols, $0<K<M$. Put $a=e^{-\Delta/\tau}$ and $B=(1-a^K)/(1-a^M)$. For a two-sided stream, or a supremum over arbitrarily long streams from the low equilibrium, the periodic-block maximum and the unrestricted concatenation maximum respectively are
\begin{align*}
 N_{\rm per}&=\kappa\tau[p_L^2+(p_H^2-p_L^2)B],\\
 N_{\max}&=\kappa\tau[p_L^2+(p_H^2-p_L^2)(1-a^K+a^KB)].
\end{align*}
Indeed at the end of any completed block the largest normalized excess is $B$, attained by placing its high symbols at the end and choosing the same previous history. At the $j$th position of the next block the normalized excess is bounded by $1-a^{\min(K,j)}+a^jB$; this is largest at $j=K$ and is attained with initial high symbols. The periodic maximum follows by putting the $K$ high symbols consecutively in the cyclic block. This proves exact attainability of the two suprema, and not merely an upper estimate. Their excess ratio is
\[
 \frac{N_{\max}-\kappa\tau p_L^2}{N_{\rm per}-\kappa\tau p_L^2}
 =1+a^K-a^M.
\]
Optimizing over $a\in(0,1)$ gives $1+(1-K/M)(K/M)^{K/(M-K)}$. In particular half-weight aligned blocks can exhibit a factor $5/4$ in excess carrier accumulation. This is not a $25\%$ claim about wall-plug energy. A sliding-window weight constraint is a different code set. The calculation is a direct exponential-memory extremum, unlike the additive thermal models of cooling codes and thermal-aware coding \cite{CheeCooling2018,Chee2023,Chee2025}.

\medskip
\noindent\textit{Common contraction and infinite-horizon certification.}

At fixed temperature, the optical cascade \eqref{sx:eq:carrierstep}--\eqref{sx:eq:powerstep} has a particularly simple stability property. Define the all-high bounds recursively by $V_0=p_H$, $U_i=\kappa_i\tau_iV_{i-1}^2$ and $V_i=V_{i-1}\exp[\ell_i(\alpha_i+\beta_iV_{i-1}+\gamma_iU_i)]$. They give a compact invariant box $0\le N_i\le U_i$ for every input sequence. The Jacobian of one slot is lower triangular with diagonal $a_i$ and uniformly bounded nonnegative entries. Indeed $P_{i-1}$ depends only on preceding cells, and each $N_i^+$ depends linearly on its own old state. A common nonnegative entrywise derivative bound $L_0$ thus has $\rho(L_0)=\max_i a_i<1$. Given $q$ strictly between this maximum and one, positive weights $w_i$ may be chosen recursively so that $L_0w\le qw$. In the weighted maximum norm $\norm x_w=\max_i |x_i|/w_i$, all maps are $q$-contractions. This is independent of the number of slots, though the weights and the all-high box can be poorly conditioned in long or strongly nonlinear links.

For a joint thermal-carrier map an entrywise derivative bound may be written
\[
 \mathsf L=\begin{pmatrix}L_{NN}&L_{N\Theta}\\L_{\Theta N}&L_{\Theta\Theta}\end{pmatrix}\ge0.
\]
A sufficient condition for common contraction on a convex invariant box is $\rho(\mathsf L)<1$, by the same positive-weight construction. For this nonnegative matrix the condition is equivalent to
\[
 \rho(L_{NN})<1,\qquad
 \rho\left(L_{\Theta\Theta}+L_{\Theta N}(I-L_{NN})^{-1}L_{N\Theta}\right)<1,
\]
by the nonsingular $M$-matrix Schur-complement criterion. This equivalence concerns the derivative bound, not necessity for nonlinear stability. For example a bound with diagonal $0.8$ and off-diagonal $0.3$ has spectral radius $1.1$: checking the separate subsystems does not certify their joint behavior. Real continuous interslot thermal extrema require either resolved time steps or an additional bound; a slot model alone does not establish them.

More generally let a compact invariant state set contain the zero initial state, and suppose each transition $F_b$ is $q$-Lipschitz in a common norm. Rounding to a finite grid with per-transition error at most $\delta$ yields
\[
 \norm{X_j-\widehat X_j}\le q^j\norm{X_0-\widehat X_0}+\frac{\delta}{1-q}.
\]
For an observable $g_b$ with Lipschitz constant $L_g$, its supremum over every admissible stream differs from the corresponding reachable graph supremum by at most $L_g\delta/(1-q)$ for an exact initial state. For logarithmic peak power this gives multiplicative factors $e^{\pm L_g\delta/(1-q)}$. The graph must retain the code-position and count states and use the same labels as the true maps. Approximate symbolic models of incrementally stable systems are established \cite{GirardPolaTabuada2010}; the cascade structure above furnishes an explicit common contraction certificate for this particular optical model. The finite grid does not remove high-dimensional state growth.

\medskip
\noindent\textit{Exact limits and inverse resource frontiers.}

Let the alphabet $\mathcal A$ consist of a finite set of legal blocks of length $M$; use block maps $F_a$ on a compact invariant nonnegative state set $\mathcal K$ containing zero. Assume that the maps are order preserving and $q$-contractive and that each block observable is order preserving and $L_i$-Lipschitz, including a maximum of the prescribed within-block observables when needed. Let $D$ be the diameter of $\mathcal K$. For a vector budget $b$ put $\mathcal L_n(b)$ for the length-$n$ block words from zero satisfying all specified peak restrictions and, where used, average restrictions. Define $\mathcal C(b)=\limsup_n \log_2|\mathcal L_n(b)|/(nM)$, with $\log0=-\infty$. For peak constraints alone, monotonicity gives $|\mathcal L_{m+n}|\le|\mathcal L_m||\mathcal L_n|$ by splitting the word and restarting the suffix at zero. Thus the limit exists and equals the infimum of the finite-length logarithmic rates.

For peak constraints, retain every window of $k$ successive blocks whose trajectory started at zero is safe. This defines a directed suffix graph with edges labeled by the next block and an initial prefix of at most $k-1$ blocks. All allowed long paths are counted by its adjacency matrix $A_k(b)$ (on the accessible states). The exterior capacity is $\mathcal C_k^+(b)=M^{-1}\log_2\rho(A_k(b))$. Monotonicity gives the true-to-exterior inclusion; disjoint $k$-windows yield
\[
 \mathcal C(b)\le\mathcal C_k^+(b)\le\frac{\log_2|\mathcal L_k(b)|}{kM}.
\]
The exterior graph capacities decrease to $\mathcal C(b)$, including boundary budgets. The disjoint-window upper bounds converge but need not be monotone. The finite-window language count is the usual constrained-coding construction \cite{Shannon1948a,Shannon1948b,MarcusRothSiegel2001}. For one scalar budget the exact capacity is nondecreasing and right-continuous: for each finite $k$ its window language does not change under sufficiently small rightward increases in the budget, and the upper capacities decrease to the exact value.

For each block, evaluating its observable from zero at the beginning of its last $k$-block window changes its value by at most $\epsilon_{i,k}=L_iDq^{k-1}$ and can only decrease it. At the initial prefix evaluate the actual zero-start history. This comparison also holds term by term for average resource costs, without assuming subadditivity of word counts under an average constraint. Denote the capacity of the resulting exterior finite-memory cost model by $\mathcal C_k^+(b)$ in either case, using the constrained path-count limsup for average restrictions. The finite-length inclusions imply
\begin{equation}\label{sx:eq:shiftcapacity}
 \mathcal C_k^+(b-\epsilon_k)\le\mathcal C(b)\le\mathcal C_k^+(b),
 \qquad\mathcal C_k^+(b)\le\mathcal C(b+\epsilon_k).
\end{equation}
For one peak budget the first sequence converges to the exact value at every continuity point of capacity, hence except possibly a countable set of finite-capacity budget values. Equality at a jump is not implied.

\begin{proposition}\label{sx:th:inversebudget}
For a target noiseless information rate $R>0$, let $\mathcal F(R)=\{b:\mathcal C(b)\ge R\}$ and $\mathcal F_k(R)=\{b:\mathcal C_k^+(b)\ge R\}$. Then
\[
 \mathcal F_k(R)+\epsilon_k\subseteq\mathcal F(R)\subseteq\mathcal F_k(R).
\]
Consequently, for a scalar resource $B$ and feasible target, the true and exterior infima satisfy
\[
 0\le B_*(R)-B_{*,k}(R)\le LDq^{k-1}.
\]
For any nonnegative resource prices $\lambda$, the difference between the corresponding infima of $\lambda^tb$ is between zero and $\lambda^t\epsilon_k$.
\end{proposition}
\begin{proof}
Apply the two inclusions of \eqref{sx:eq:shiftcapacity} and take the infimum over budgets (or an infimizing sequence). No continuity in $R$ or $b$ is required. The shift must be allowed in each approximated resource coordinate; a fixed, unshiftable hard constraint needs a separate exact test or a margin.
\end{proof}
Thus the inverse resource problem admits an exponential error estimate even at a capacity jump. A finite exterior peak graph can be built by enumerating at most $|\mathcal A|^k$ windows and computing their required budget. Sorting these finitely many edge thresholds and comparing the spectral radius with $2^{MR}$ gives the exterior minimum. With certifiable map evaluations and an algebraic target spectral threshold this provides a finite accuracy algorithm; for arbitrary real inputs an exact equality test is not implied. For average restrictions the finite graph is a weighted constrained path problem. An interior peak graph at $b-\epsilon_k$ constructs safe streams; closed walks through a common vertex of a reachable strongly connected component may be used as concatenable codewords at rates approaching its entropy. No independence of successive physical states is assumed.

Continuous common clock scaling can be treated outside this search: let $R_s=R_{s,0}e^u$ on a compact interval, retaining a fixed common frame and rational channel-rate ratios. If all inequality residuals $g_i(u,z)$ are uniformly $L_u$-Lipschitz in $u$ on a fixed compact design set $Z$, then $\Phi(u)=\min_{z\in Z}\max_i g_i(u,z)$ is $L_u$-Lipschitz. A full grid of spacing at most $h$ with certified subproblem error $e$ brackets its global minimum by $\min\widehat\Phi-e-L_uh/2$ and $\min\widehat\Phi+e$. Discrete channel counts can be enumerated up to their area cap. This argument is applicable only with proved uniform constants and certified subproblems, not arbitrary asynchronous clocks or arbitrary nonlinear receiver responses. The inverse frontier result does not depend on this particular grid algorithm.

\medskip
\noindent\textit{Exact algebraic-memory audit at the budget boundary.}

Within an affine special class the boundary itself can be decided exactly. Let $x^+=(x+d_a)/\beta^{s_a}$ on a bounded invariant real interval with endpoints, thresholds, and finitely many $d_a$ in $\mathbb Q(\beta)$, where $s_a\in\mathbb N$ and $\beta>1$ is a Pisot number (an algebraic integer with all other conjugates strictly inside the unit circle). Include all inverse images of each threshold and interval endpoint that stay in the interval. These points are generated by $t\mapsto\beta^{s_a}t-d_a$. With a common denominator they belong to a fixed lattice $Q^{-1}\mathbb Z[\beta]$; their principal coordinates are bounded by the interval, and their other conjugate coordinates stay bounded by the strict contraction of each $\beta_i^{s_a}$. The lattice in its full real/complex embedding is discrete, hence only finitely many points are generated. In particular for integer $\beta$ and rational data this is the elementary finite rational-grid argument.

Partition the interval into singleton thresholds and open intervals between them, and keep only transitions that meet all resource tests. Each map sends a partition atom into a single atom, since a crossing of any boundary would have an included inverse threshold. This is an exact deterministic automaton for all finite input words, including equality at the budget. Independent scalar coordinates with different Pisot factors may be combined by a product automaton; arbitrary coupled nonlinear coordinates do not have this property. For a fixed composition block alphabet use the labeled block transitions. The capacity is exactly $M^{-1}\log_2\rho(A)$ on the reachable graph; algebraic spectral comparisons can be decided by exact polynomial root arithmetic. Pisot finite automata and discounted-sum comparators have strong antecedents \cite{BerendFrougny1994,Bansal2022,Boker2024}. The partition proof is retained as a special exact audit for the link model, not a new general automata theorem.

Two checks illustrate the difference between this audit and floating-point sequence fitting. For $x^+=(x+b)/2$, $b\in\{0,1\}$ and four-symbol blocks of weight two, a budget $6/7\le B<7/8$ is equivalent to forbidding three consecutive ones. Three ones give at least $7/8$; without them the sum of the exponential history is at most $(1/2+1/4)/(1-1/8)=6/7$. The three-state block matrix classified by final runs of ones is
\[
 A=\begin{pmatrix}3&2&1\\2&2&1\\1&1&1\end{pmatrix},\qquad
 \det(\lambda I-A)=\lambda^3-6\lambda^2+5\lambda-1.
\]
The resulting rate is $0.5839935145\ldots$ bits per symbol versus the unconstrained $\log_2(6)/4=0.6462406252\ldots$. At $B=7/8$ a zero-start exceptional first triple can occur, but all later triples are prohibited, so the same asymptotic rate holds. This plateau depends on the composition and memory.

For the target $R=\log_2(11/2)/4$, exact dyadic threshold partition and spectral comparisons give
\[
 \frac{942923}{1048576}\le B_*(R)\le\frac{942924}{1048576}.
\]
The graph at the lower endpoint has 22 reachable block states and its spectral radius is at most $5.499973542$; the upper has 17 and spectral radius at least $5.500144078$. These inequalities can be reproduced as follows: start with integer numerators $0,Q,p$, repeatedly insert $2t-Qb$ in $[0,Q]$ for $b=0,1$, and sort. Partition into singleton and open interval atoms. For each of the six length-four weight-two labels, test each of its four half-affine transitions using integer representatives (midpoints for intervals), rejecting if the image exceeds $p/Q$. Start at the atom of zero. On each strongly connected component apply Collatz--Wielandt to $A+I$ and the positive vector $(A+I)^j\mathbf1$; subtract one from the ratios. For the lower graph the largest component requires $11$ matrix-vector steps (counting the final ratio evaluation), and for the upper graph $10$ suffice. The inequalities against $11/2$ are integer comparisons; the printed decimals are outward rounded. This is a synthetic scalar model, not experimentally calibrated optical capacity.

\medskip
\noindent\textit{Joint peak and mean cost in an affine submodel.}

Suppose the stable affine block dynamics are $X^+=AX+b_a$, $\rho(A)<1$, and a block's electrical cost is $e=c_a+d^tX$. Summation eliminates the state in the asymptotic mean:
\[
 \frac1n\sum_{j=0}^{n-1}e_j=\frac1n\sum_{j=0}^{n-1}\widetilde e_{a_j}+O(n^{-1}),
 \qquad\widetilde e_a=c_a+d^t(I-A)^{-1}b_a.
\]
The remainder is uniform for bounded states, since $(I-A)\sum X_j=X_0-X_n+\sum b_{a_j}$. On a reachable strongly connected component of an exact safe graph, set $W(s)_{uv}=\sum_{e:u\to v}e^{-s\widetilde e_e}$. The maximum stationary edge entropy at mean energy no more than $E$ (in nats per block) is
\[
 H(E)=\inf_{s\ge0}\{\log\rho(W(s))+sE\}.
\]
Equivalently the minimum mean energy for entropy at least $h$ is $\sup_{s>0}(h-\log\rho(W(s)))/s$ for a feasible target. These are standard cost-constrained coding formulas \cite{MarcusRothSiegel2001,CostConstrained2021}; one may derive them by the Perron eigenvector entropy variational principle and concavity of stationary edge entropy as a function of stationary edge flows. The mean is asymptotic (finite-block rounding and equality at a minimum cycle cost need separate care). On a chosen component the corresponding cost per information bit at rate $R>0$ is $E_*(MR\log2)/(MR)$. With several components, transitions and mixture of components must be specified; the displayed component formula is not a claim about arbitrary concatenation across them. In the full nonlinear loss model the state cost is not affine; use the observer-specific finite-memory bounds instead. In particular, a bit-rate capacity formula without a receiver noise model is not a Shannon capacity of the experimental link.

This closes a conditional resource--information design problem: peak constraints define the admissible code language, its entropy fixes an effective rate, and the inverse frontier quantifies the resource needed to attain that rate. Experimental identification of the coefficient maps, correlations, coherent crosstalk, unrestricted geometries and reliable noisy decoding remain separate tasks. No savings extrapolation or measured chip performance is inferred from these examples.

\medskip
\noindent\textit{Identification of link coefficients before joint-budget optimization.}

A phase-sensitive pilot can separate an unknown coherent cross term from two known settings: if the detected intensity is $I(\phi)=|u+e^{i\phi}v|^2$, then $I(0)-I(\pi)=4\Rea(\bar u v)$ and $I(3\pi/2)-I(\pi/2)=4\Ima(\bar u v)$. The individual complex amplitudes require further references. This is ordinary interferometry, not a new scattering identity \cite{RahimiKeshari2013}. It is useful for deciding when the scalar loss model is inadequate.

Consider a small-signal calibrated two-relaxation response $H(s)=c_0+c_1/(1+s\tau_1)+c_2/(1+s\tau_2)$ with real coefficients, positive distinct $\tau_i$, and nonzero residues. Three distinct positive frequencies with exact complex measurements determine the rational function uniquely. Indeed the difference of two candidates has a numerator of degree at most four, with six distinct roots $\pm i\omega_j$. Its poles and residues then determine the parameters up to exchange. At a canceled pole or coincident relaxation time the two-time decomposition need not be identifiable. Writing $H=(a_0+a_1s+a_2s^2)/(1+b_1s+b_2s^2)$ gives a real linear system for its five coefficients. If its real design matrix has smallest singular value $\sigma>0$, a perturbation of the matrix of norm $e<\sigma$ and right-hand side of norm $f$ changes a consistent solution by at most $(f+e\|x\|)/(\sigma-e)$ for least-squares recovery relative to the exact vector $x$. This follows from the singular-value bound and the pseudoinverse. Recovering two distinct poles also requires separation. The model can be used to screen whether a fitted carrier--thermal response justifies the assumed memory law; it is not an identification theorem for arbitrary distributed nonlinear photonic links.

\section{Finite Decision Times and Causal Control}\label{sec:deadline}
The asymptotic coding limit prices the eventual record, but a real-time record has an additional resource: its deadline. Unlike finite-blocklength or delay-sensitive coding for a prescribed channel \cite{WildeRenesGuha2016,Sahai2001,SahaiMitter2006}, the deadline below is imposed on the physical formation of each raw-bit record under a slew constraint. Consider a finite-dimensional passive system
\[
 \dot a_m=\bigl[-i(h_0+\Delta h_m(t))-(\Gamma+C^*C)/2\bigr]a_m+f,\qquad y_m=Ca_m+y_{\rm ref},
\]
with common initial state, forcing and output coupling, $\Gamma\succeq\gamma P_A$ for the projection $P_A$ onto the active subspace, $\Delta h_m=P_A\Delta h_mP_A$, $\|\Delta h_m\|\le\delta$, $\|\partial_t\Delta h_m\|\le s_*$ and $C^*C\preceq\kappa_* I$; additional common passive ports may be included in the damping. The envelopes are photon-normalized, the absorbed power is $P_{\rm abs}=e_\gamma\limsup_{L\to\infty} L^{-1}\mathbb E\int_0^L a_m^*\Gamma a_m\dd t$, and the received field is coherent with amplitude $\sqrt\eta\,y_m$. The controller is causal and has no advance knowledge of the independent fair raw bits, which arrive every $1/R_b$ seconds. The bit error is averaged over data and time, and each bit is decided within $D=m/R_b$ for an integer $m\ge1$. No free message-dependent output, reference, initial memory or post-deadline measurement is permitted.

\begin{theorem}\label{th:deadline}
For an average bit error at most $p\in(0,1/2)$,
\begin{equation}\label{eq:deadline}
P_{\rm abs}\ge\frac{\gamma e_\gamma\ln[1/(4p(1-p))]}{\eta\kappa_*D\int_0^D(D-t)\min(2\delta,2s_*t)^2\dd t}.
\end{equation}
In particular, for $D\le\delta/s_*$,
\[
 P_{\rm abs}\ge\frac{3\gamma e_\gamma\ln[1/(4p(1-p))]}{\eta\kappa_*s_*^2m^5}R_b^5.
\]
Without the slew constraint the same argument gives the cubic bound $\gamma e_\gamma\ln[1/(4p(1-p))]R_b^3/(2\eta\kappa_*\delta^2m^3)$.
\end{theorem}
\begin{proof}
Give the receiver all other bits, without granting the transmitter any new foreknowledge. Conditioned on these bits, the two messages agree until the arrival of the bit under examination, so the state difference at arrival is zero, and contraction of the passive evolution gives
\[
 \|a_1(t)-a_0(t)\|\le\int_0^t \min(2\delta,2s_*u)\|P_Aa_0(u)\|\dd u.
\]
The same bound with $a_1$ on the right follows by reversing the comparison. Applying the Cauchy--Schwarz inequality, integrating over the decision window, averaging the two inequalities and then averaging over the other bits bounds the mean squared distance of the coherent fields by $\eta\kappa_*\int_0^D(D-u)\min(2\delta,2s_*u)^2\dd u$ times the mean integral of the active-state energy over the window. Earlier output modes are identical for the conditioned pair and add no distinguishability. For two equiprobable pure coherent states at squared amplitude distance $d$ the minimum error is $(1-\sqrt{1-e^{-d}})/2$ \cite{Helstrom1976}, which is decreasing and convex in $d$, so by Jensen's inequality the mean squared distance, averaged over the bit position and the other data, must be at least $\ln[1/(4p(1-p))]$. Each interior time belongs to exactly $m$ decision windows, so after division by the number of bits and passage to the long-run average (or to an average over complete periodic windows), the mean active-state energy per window is at most $DP_{\rm abs}/(\gamma e_\gamma)$. Boundary terms are included by extending the observation horizon by $D$. This proves \eqref{eq:deadline}, and the two explicit integrals are elementary.
\end{proof}
The bound concerns the physical formation of each raw-bit record. It complements the information-theoretic minimum energy for sending a finite number of bits over a Gaussian channel \cite{PPV2011}, in which no slew or deadline constraint acts on the waveform.

For nonintegral $R_bD$ the elementary counting bound replaces the factor $D$ outside the integral by $\lceil R_bD\rceil/R_b$. A deadline fixed in seconds does not imply a fifth-power law in the rate. The powers here refer to independent raw bits and their bit deadlines, and they cannot be applied without modification to a long block code with variable decoding delays. If $v=gV$ and $I=C_{\rm el}\dot V$, a fixed peak current gives $s_*\le |g|I_*/C_{\rm el}$.

\begin{proposition}\label{prop:wave}
Let $f\in W^{2,\infty}(0,1)$, $|f''|\le1$, and $f=f'=0$ at both endpoints. Then
\[
 \int_0^1f^2\dd t\le\frac{23}{15360}.
\]
The bound is attained by the function $f_*$ with $f_*''=1,-1,1$ on the intervals separated by $1/4,3/4$, with zero initial data.
\end{proposition}
\begin{proof}
Write $u=f''$. The endpoint conditions give $\int_0^1u=\int_0^1su=0$, and for fixed $t$, $f(t)=\int_0^1(t-s)_+u(s)\dd s$. If $t\le1/4$, the direct bound $|f(t)|\le t^2/2=f_*(t)$ is sharp, and if $t\ge3/4$ one reverses time. For $1/4<t<3/4$, subtract from $(t-s)_+$ the affine function interpolating its values at $s=1/4$ and $s=3/4$; by convexity the result is nonnegative outside those points and nonpositive between them. Its integral against $u$ is maximized by $u=f_*''$, the constraints making the affine subtraction immaterial, and applying the same argument to $-u$ proves the pointwise bound $|f|\le f_*$. On the first half $f_*(t)=t^2/2-(t-1/4)_+^2$, and the second half follows by reflection; integration gives the constant.
\end{proof}
Proposition~\ref{prop:wave} is a special case of Karlin's extremal theorem for perfect splines \cite{Karlin1975}; the constant $23/15360$ follows from the explicit extremal $f_*$.

For the exact one-cavity model $\dot a=-(\beta+iv)a+\beta A_0$, the fifth-power exponent for a one-bit deadline is attainable in order. With bit period $T_b=1/R_b$, prescribe $Y=\operatorname{Im}(a/A_0)=\pm s_*T_b^2(1-o(1))f_*(t/T_b)$, write $a/A_0=X+iY$, take the common real solution from $W=X^2+Y^2$ and $\dot W=2\beta(\sqrt{W-Y^2}-W)$, and use $v=-(\dot Y+\beta Y)/X$. Starting at $X=1$, $Y=0$, the invariant bounds of this scalar equation give $X=1+O(T_b^4)$ and $\dot X=O(T_b^3)$ uniformly in the bit sequences, since the signs of $Y$ do not enter $W$. A margin of order $T_b$ suffices for $|\dot v|\le s_*$, while $|v|=O(s_*T_b)$ satisfies the peak bound for sufficiently short symbols. The endpoint conditions $Y=\dot Y=0$ ensure that there is no free reset and no discontinuity of $v$, and the real part is common. The two received states in each symbol have squared distance $4\eta\kappa A_0^2s_*^2 T_b^5(23/15360)(1-o(1))$, and choosing $A_0$ accordingly and applying the Helstrom measurement in that symbol gives
\[
 P_{\rm abs}\sim\frac{3840}{23}\frac{\gamma e_\gamma\ln[1/(4p(1-p))]}{\eta\kappa s_*^2}R_b^5.
\]
This construction has a fixed nonzero error; it does not prove the sharp constant over general causal encoders. Together with Theorem~\ref{th:deadline} it gives $\Theta(R_b^5)$ within the single-ring model, and achievable reliable net rates require additional coding and a corresponding deadline convention.

For a common readout budget $K_{\rm out}=\operatorname{tr}(C^*C)$, the long-code inequality \eqref{eq:readout} of Chapter~\ref{ch:photonic-information} and its high-rate consequence already give a cubic bound proportional to $R^3/(NK_{\rm out})$ for a fixed architecture, and that spectral proof is not repeated. The new constraint is the distribution of a finite slew or peak-current budget among lanes with deadlines.

\begin{corollary}\label{cor:lanes}
For independent lanes obeying the short-deadline slew bound, let
\[
 A_j=\frac{3\gamma_j e_{\gamma,j} C_{{\rm el},j}^{2}\ln[1/(4p_j(1-p_j))]}{\eta_j g_j^2 m_j^5}>0.
\]
If $\sum_j r_j=R_b$, $\sum_j\kappa_j\le K_{\rm out}$ and the sum of allocated peak current budgets is at most $I_\Sigma$, then
\[
 \sum_jP_{{\rm abs},j}\ge\frac{R_b^5}{K_{\rm out}I_\Sigma^2\sum_j A_j^{-1}}.
\]
This algebraic bound is sharp as an optimization of the individual lower bounds, at $r_j\propto A_j^{-1}$ and $\kappa_j,I_j\propto r_j$.
\end{corollary}
\begin{proof}
H\"older's inequality gives $(\sum_j A_j^{1/4}r_j^{5/4})^4\le(\sum_j A_j r_j^5/(\kappa_j I_j^2))K_{\rm out}I_\Sigma^2$, and a second application of H\"older's inequality (or strict convexity) minimizes the left side under the rate constraint at the stated allocation; substitution yields equality in this resource relaxation. A lane for which the short-deadline condition fails must use \eqref{eq:deadline} instead. The sum of the allocated peak budgets is not the measured instantaneous supply current of the chip, a resource that scheduling can change.
\end{proof}
The allocation is thus a direct application of H\"older's inequality. For identical lanes the denominator is $NK_{\rm out}I_\Sigma^2$. Formally keeping the energy per bit bounded, in a regime where all the respective estimates are uniform, requires $NK_{\rm out}=\Omega(R^2)$ for the cubic bound and $NK_{\rm out}I_\Sigma^2=\Omega(R_b^4)$ for the deadline bound. The latter is a finite inequality within its range of validity, whereas the former needs the stated uniformity at high rate. These are necessary criteria for the scaling of resources, not sufficient conditions for commercial throughput.

The results distinguish eventual distinguishability, the physical cost of actuation and distinguishability by a prescribed deadline. At a fixed optical record, the allocation of junction voltages and their current trajectories is in general not unique. The next chapter addresses that remaining freedom in a calibrated silicon device, including the constraints of the driver and the possibility of internal charge redistribution. No new device measurements are claimed in this chapter, and the numerical tables are floating-point evaluations, not validated intervals. Table~\ref{tab:linkcalc} has been recomputed from the displayed formulas (Appendix~\ref{app:numerical}), where the status of the other numerical optimizations is also listed. In particular, the linear RMS relaxations, the ideal thermal-channel results and the finite-time coherent constructions must each be read with their own assumptions.
%% ===== end chapter09.tex =====
\part{Photonic Chips and System Realization}
%% ===== chapter10.tex =====
\chapter{Silicon Photonic Devices and Record-Preserving Control}
\label{ch:record-preserving-control}
\chaptermark{Silicon Photonic Devices}

The junction cost of Chapter~\ref{ch:joint-resources} is a relaxed quantity: it guarantees neither a voltage-feasible drive nor a saving at the supply. This chapter asks how the electrical cost can be reduced while the complete optical tuning trajectory is preserved, and not merely a sampled eye or an electrical endpoint.

The answer is a design principle together with the conditions under which it can be used. An internal coordinate that the optical readout cannot see may still carry and redistribute electrical energy. Proposition~\ref{prop:causal} shows that a full-swing driver without look-ahead cannot exploit the corresponding freedom between junctions with unequal time constants, and Proposition~\ref{prop:match} states when charge redistribution lies in the null space of the readout; explicit controls with a one-symbol preview and a matched recovery circuit then show how the freedom can be used. The numerical examples are calibrated on a published device, but the matched circuit is a design proposal. The modeled savings are small, of order $0.2$~fJ/bit, and no measured energy reduction is claimed. The aim is to state the principle, to price its control and to specify the experiment that would test it.

\section{Device Calibration and the Record-Preserving Split}\label{sec:device}
Segmented rings and co-designed electronic--photonic drivers are established \cite{Yuan2022,Yuan2024,Xue2025,Ma2026,Li2024HybridDAC}; in particular, dual-path and segmented drivers already allocate different signal components to different junctions. Coupling modulation \cite{Sacher2013} belongs to a different class of control, and the first-order fit below is no substitute for the coupled model of device and receiver in \cite{Huang2026}.

The reference device is the two-segment depletion-mode ring of Yuan et al.\ \cite{Yuan2024}. It demonstrated five lanes at $200\,\mathrm{Gb/s}$ PAM4 with an electro-optic bandwidth of about $48.6\,\mathrm{GHz}$ and a capacitive switching estimate of $6.3\,\mathrm{fJ/bit}$. The experiment used intensity modulation with equalization and optical amplification, so its receiver is not a coherent-state receiver of the kind considered in Theorem~\ref{th:sharp}. Table~\ref{tab:ring-device} lists the published junction parameters used here.
\begin{table}[htbp]
 \centering
 \caption{Published junction parameters from Ref.~\cite{Yuan2024}, fitted at $-3$ V bias. The last row is the reported effective junction-response bandwidth, obtained from a circuit that includes parasitics and the $50\,\Omega$ source impedance.}\label{tab:ring-device}
 \begin{tabular}{lrr}\toprule
 Quantity & LSB & MSB\\\midrule
 Junction capacitance $C_j$ (fF) & 6.6 & 13.2\\
 Series resistance $R_j$ ($\Omega$) & 68.1 & 35.4\\
 Wavelength tuning $g_j$ (pm/V) & 11.0 & 16.3\\
 Effective RC bandwidth (GHz) & 79.1 & 64.0\\\bottomrule
 \end{tabular}
\end{table}

In a linear model with constant junction parameters, let $J_j$ be the junction voltage and $u=\sum_jg_jJ_j$ the effective wavelength shift. The heat in the series resistors is $E_J=\int\sum_j R_jC_j^2|\dot J_j|^2\dd t$, the two-junction form of the coefficient $\rho_J$ of Chapter~\ref{ch:joint-resources}; the same equations hold for an angular-frequency shift once all $g_j$ are multiplied by the same conversion factor. Minimizing a positive quadratic form under a linear constraint gives
\begin{equation}\label{eq:joule}
 \inf_{\sum g_jJ_j=u} E_J=\frac{\int|\dot u|^2\dd t}{\sum_j g_j^2/(R_jC_j^2)},\qquad
 J_j^{\rm opt}=a_j u,\qquad a_j=\frac{g_j/(R_jC_j^2)}{\sum_k g_k^2/(R_kC_k^2)},
\end{equation}
which is the parallel combination of the single-junction coefficients. Equality requires compatible initial voltages; constant offsets in the null space do not affect the cost but may matter for biasing. The formula ignores the peak voltage and current, the driver losses and the voltage dependence of capacitance and absorption. Its value lies not in the optimization, which is elementary, but in retaining the whole optical detuning waveform rather than only its low-frequency gain.

For a transparent comparison, approximate the effective junction responses by $F_j(s)=(1+s\tau_j)^{-1}$ with $\tau_j=(2\pi f_{{\rm RC},j})^{-1}$. This does not identify $\tau_j$ with $R_jC_j$, since the reported bandwidth includes circuit elements that do not appear in the heat expression. For a baseline drive $X_j$ we have $J_j=F_jX_j$, and the new drive $X_j^{\rm opt}=a_j(1+s\tau_j)\sum_k g_k F_k X_k$ is causal, proper and stable. It preserves $u$ exactly in the fitted one-pole model, though not necessarily the optical response if voltage-dependent absorption changes differently in the two junctions.

Take independent equiprobable NRZ symbols $\pm V$ on each baseline drive, with $V=0.8$~V, $T_s=10$~ps and two raw bits per symbol. The stationary variance of the junction state at the start of a symbol is $V^2(1-e^{-T_s/\tau_j})/(1+e^{-T_s/\tau_j})$, and since the current symbol is independent the derivative energy per symbol is $d_j=V^2(1-e^{-T_s/\tau_j})/\tau_j$, with zero expected cross term. Hence
\[
 E_{\rm old/bit}=\tfrac12\sum_jR_jC_j^2d_j,\qquad
 E_{\rm opt/bit}=\frac{\sum_j g_j^2d_j}{2\sum_j g_j^2/(R_jC_j^2)}.
\]
With Table~\ref{tab:ring-device} these are $1.25$ and $0.63\,\mathrm{fJ/bit}$: the optimal split halves this particular series-resistor component of the fitted model. The reported $6.3\,\mathrm{fJ/bit}$ is a different quantity, the capacitive switching estimate $(C_1+C_2)V_{pp}^2/8$ with $V_{pp}=1.6$~V, and the two must neither be added nor be read as a measured saving in link power.

The unconstrained optimum need not respect the drive amplitude. The impulse response of $(1+s\tau_j)/(1+s\tau_k)$ is a feedthrough $\tau_j/\tau_k$ plus an exponential of signed area $1-\tau_j/\tau_k$, so $\|X_j^{\rm opt}\|_\infty\leq Va_j\sum_k |g_k|(\tau_j/\tau_k+|1-\tau_j/\tau_k|)$. The resulting worst-case bounds, $0.97$ and $0.82$~V, exceed the $0.8$~V limit of the baseline drive. A voltage-constrained construction, including the power needed to generate the cross-driven signals, is therefore required before the predicted saving can be tested; Section~\ref{sec:causal-drive} provides it.

The loaded quality factor $Q_L=3700$, the wavelength $\lambda_0=1310$~nm and the extinction of 16~dB determine the amplitude linewidth $\beta=\pi c/(Q_L\lambda_0)$ and two candidate branches for loss and coupling. The overcoupled branch, used for the benchmark of Table~\ref{tab:linkcalc}, gives $\gamma=1.64\times10^{11}\,\mathrm{s}^{-1}$ and $\kappa=2.25\times10^{11}\,\mathrm{s}^{-1}$; these values are inferred, not measured, and Chapter~\ref{ch:joint-resources} discusses the sensitivity to the other branch. The angular-frequency tuning coefficients are $2\pi c g_j/\lambda_0^2$ in magnitude, and the junction agility follows from \eqref{eq:agility}. Whenever the reference power changes, the reference-dependent noise treatment of Section~\ref{sec:receiver} is needed.

A complementary design question is whether the coupling gap can improve the relaxed product boundary. At fixed intrinsic loss, minimize the product-only relaxation of Theorem~\ref{th:link} over $\kappa$, with the peak budget removed, $\beta=(\gamma+\kappa)/2$, and junction agility, noise and link transmission fixed. The objective is proportional to $\beta^7\Phi_\nu(\cdot,\infty)^{-1}(R/\beta)/\kappa^2$, where the inverse acts in the first argument of \eqref{eq:Phi}. At low rate the minimum is at critical coupling; at high rate it moves towards stronger external coupling, roughly as $\sqrt{\gamma R}$ in the sampled range (Table~\ref{tab:kappa-device} in Appendix~\ref{app:device-benchmarks}). This agrees qualitatively with the established trade-off between linewidth and bandwidth in ring modulators \cite{SacherDynamics2008,Muller2014,Huang2026}; the scaling is a property of the relaxed bound, not a complete device optimization. For the reference ring the relaxed optimum lies near $Q_L\simeq3600$, close to the fabricated value, whereas on the undercoupled branch it lies near $Q_L\simeq2800$ with a 19\% penalty at the built coupling. Neither statement shows that the PAM4 device is optimally biased or coupled.

Two further observations bound the scope of these linear estimates. First, for fixed $\kappa/\gamma$ the on-resonance linear transfer from detuning to output at fixed bus power is proportional to $\kappa/[\beta(\beta+i\omega)]$, so reducing both linewidth rates at fixed ratio does not reduce its magnitude. Second, sampled nonlinear checks with Gaussian drives of bandwidth between $\beta$ and $5\beta$ give relative imaginary-quadrature errors below $3\times10^{-5}$ and weak-quadrature variance below 0.2\% at $\delta/\beta=0.12$, rising to $6\times10^{-4}$ and 1.3\% at $\delta/\beta=0.3$. These are sampled model checks, not uniform error certificates.

A test of the product and coupling predictions should use rings that share a junction design but differ in coupling gap. It requires a calibrated complex field response and independent measurements of the intrinsic loss, the coupling, the junction voltages and dissipated heat, the input photon flux, the receiver noise and the link efficiency. The rate should be varied from below to above the linewidth, and the best attainable net information rate should be measured for a specified receiver and code; a calibrated achievable generalized mutual information is one relevant diagnostic. A point below a valid converse, under the converse's own assumptions, would refute it, whereas points above a lower bound establish neither its sharpness nor the exponent of an optimized cost.

\section{Causal Drive Realization}\label{sec:causal-drive}
Junction heat, supply work and control cost must be counted separately. Adiabatic and stepwise charging \cite{Athas1994,Svensson1994} and complementary capacitive charge recycling \cite{Kyriakis1997} are established circuit techniques. What is new here is the constraint that any internal electrical redistribution must preserve a common, continuous optical observable, not merely reach the correct endpoints.

\begin{remark}
A linear capacitor-voltage ramp of duration $T$ and amplitude $V$, imposed on a junction of capacitance $C$ and series resistance $R_j$ through a switch of on-resistance $R_s$, gate capacitance $\tau_{\rm sw}/R_s$ and gate swing $V_g$, dissipates $(R_j+R_s)C^2V^2/T$ in the resistors and $\tau_{\rm sw}V_g^2/R_s$ in the gate. Optimizing the switch size gives the familiar adiabatic-switching estimate \cite{Athas1994}
\[
\tfrac12CV^2\Bigl[\frac{2R_jC}{T}+4\frac{V_g}{V}\sqrt{\frac{\tau_{\rm sw}}T}\Bigr],
\]
which reduces to the junction heat $R_jC^2V^2/T$ for ideal switches; abrupt charging from a fixed supply dissipates $\tfrac12CV^2$. For $R_jC=0.45$~ps and $V_g=V$ the bracket is $0.49$, $0.78$ and $1.35$ at $T=10$~ps for $\tau_{\rm sw}=0.1$, $0.3$ and $1$~ps, and $0.33$, $0.53$ and $0.94$ at $T=20$~ps. A value above unity means only that this ramp is worse than abrupt charging; it is not a bound for resonant, charge-sharing or stepwise circuits.
\end{remark}

To apply the heat comparison to the optical record, consider the two effective junction time constants of Table~\ref{tab:ring-device}. Let $\tau_j\dot J_j=X_j-J_j$ with $\tau_j=(2\pi f_j)^{-1}$, $X_j=\pm V$, $V=0.8$~V and $T_s=10$~ps, with independent fair bits on both segments. With linear tuning and fixed optical loss, the optical record is the wavelength shift $u=g_1J_1+g_2J_2$, and every other voltage trajectory that preserves $u$ has the form $\widetilde J_1=J_1+w/g_1$, $\widetilde J_2=J_2-w/g_2$, and therefore
\begin{equation}\label{eq:cross}
 \widetilde X_1=X_1+(w+\tau_1\dot w)/g_1,\qquad
 \widetilde X_2=X_2-(w+\tau_2\dot w)/g_2.
\end{equation}

\begin{proposition}\label{prop:causal}
Suppose that $\tau_1\ne\tau_2$ and $g_j>0$, that $w$ is continuous and absolutely continuous on symbol intervals, and that the alternative driver must satisfy $|\widetilde X_j|\le V$ for every possible data sequence without advance knowledge of the next symbol. If the two trajectories have the same initial optical and electrical state, the only such record-preserving causal policy is $w=0$.
\end{proposition}
\begin{proof}
For $\tau_1<\tau_2$ the symbol $(V,V)$ requires $w+\tau_1\dot w\le0\le w+\tau_2\dot w$, hence $w\le0$ throughout that interval, while the symbol $(-V,-V)$ forces $w\ge0$. At each symbol boundary the causal value of $w$ must be compatible with both possible next symbols, so continuity gives $w=0$ there; reversing the order of the time constants reverses the sign conditions without changing this conclusion. On any symbol interval at least one of the inequalities in \eqref{eq:cross} has the form $\dot w+w/\tau_j\le0$ or $\ge0$. Its integrating factor makes $e^{t/\tau_j}w$ monotone, and since $w$ vanishes at both endpoints, $w=0$ throughout.
\end{proof}
The proposition is the drive-level counterpart of causality: a saturated actuator has no margin in the null-space direction, a familiar situation in control allocation for redundant actuators \cite{JohansenFossen2013}. It explains why the unconstrained optimal split cannot be implemented by a universally feasible full-swing driver without look-ahead. The proposition assumes an exact record and saturation for all sequences; it does not address equal time constants, a bounded record error or foreknowledge.

With look-ahead the obstruction disappears. In the first-order model let $q_j=R_jC_j^2$. The change of junction heat produced by a record-preserving $w$ is
\begin{equation}\label{eq:heatdiff}
 \Delta E_J=2\int(q_1\dot J_1/g_1-q_2\dot J_2/g_2)\dot w\dd t+(q_1/g_1^2+q_2/g_2^2)\int\dot w^2\dd t.
\end{equation}
On a two-symbol window, constrain $w$ to vanish at the endpoints and impose \eqref{eq:cross}. The result is a convex quadratic program; a piecewise-linear $w$ gives affine input corrections on each segment, so inequalities at the segment endpoints certify the whole segment. The unconstrained split gives $0.63$~fJ/bit against $1.25$~fJ/bit but may exceed the voltage limit. An optimization with one symbol of look-ahead over disjoint two-symbol complementary swaps gives about $1.07$~fJ/bit: with 8, 16, 32 and 64 linear segments per symbol the computed values are $1.074$, $1.067$, $1.066$ and $1.066$~fJ/bit, with the peak at $0.8$~V to solver tolerance.

A simpler constructive policy acts at every eligible swap. For $(V,-V)\to(-V,V)$, let $w$ decrease from $0$ to $-A$ during the last $h_1$ of the first symbol and return to $0$ during the first $h_2$ of the second, with the opposite sign for the reverse swap. With $h_1=8$~ps, $h_2=2$~ps and $A=10$~pm the windows do not overlap, since $h_1+h_2=T_s$, and the conditions $h_2\le\min_j\tau_j$, $A(1+\tau_j/h_1)\le2Vg_j$ and $A\tau_j/h_2\le2Vg_j$ prove feasibility on every interval, so one symbol of look-ahead suffices. By independence the conditional mean of the earlier junction state is zero, and the mean at the swap is $(V,-V)(1-e^{-T_s/\tau_j})$ componentwise. Integrating \eqref{eq:heatdiff} over the two ramps gives the mean heat difference per event, the event probability being $1/8$ and each symbol carrying two bits. The stationary mean heats without and with the correction are
\[
 E_{J,0}=\tfrac12\sum_j q_j V^2(1-e^{-T_s/\tau_j})/\tau_j=1.25\ {\rm fJ/bit},\qquad E_J=1.03\ {\rm fJ/bit},
\]
a reduction of about 18\%, or $45\ \mu$W at 200~Gb/s, with which long-sequence simulations agree to within $0.2\ \mu$W. The correction requires fast voltage slopes and accurately matched analog weights, and the heat saving is not a supply saving until the waveform generator is priced. Its thermal effect is also small: with a tuning efficiency of order $73$~pm/mW, as reported for the integrated heater of \cite{Yuan2024}, $45\ \mu$W shifts the resonance by about $3$~pm, about 1\% of the $0.35$~nm linewidth.

A one-symbol preview thus makes a constrained cross-drive possible, but the control generator must still be paid for. A circuit alternative exploits a different degree of freedom: charge redistribution in the null space of the optical readout.

\section{Charge Redistribution in the Readout Null Space}\label{sec:matched-recovery}
The principle is simplest for two capacitors. If an internal transfer conserves the total charge $C_1J_1+C_2J_2$, the change of the record $u=g_1J_1+g_2J_2$ is $(g_1/C_1-g_2/C_2)\Delta Q_1$. The transfer is invisible to the readout precisely when the tuning per unit charge is the same in both junctions. The following proposition states this and extends it to a realistic pad-and-junction circuit.

\begin{proposition}\label{prop:match}
For a two-capacitor record $u=g_1J_1+g_2J_2$, all internal transfers conserving $C_1J_1+C_2J_2$ preserve $u$ if and only if $g_1/C_1=g_2/C_2$. In a four-node RC circuit with pad voltages $p_j$, junction voltages $J_j$, pad capacitances $C_{p,j}$, junction capacitances $C_j$, series resistances $R_j$, driver resistances $R_{d,j}$, and an arbitrary mutual bridge conductance and mutual capacitance between the pad nodes, assume
\[
 C_2=sC_1,\ C_{p,2}=sC_{p,1},\ R_2=R_1/s,\ R_{d,2}=R_{d,1}/s,\ g_2=sg_1.
\]
When both drivers have the same enable state, the equations for the weighted sums $p_1+sp_2$ and $J_1+sJ_2$ do not contain the bridge conductance or capacitance, and the wavelength shift is proportional to the second sum.
\end{proposition}
\begin{proof}
The two-capacitor statement is the identity above. For the four-node circuit add the current balances on the two pad nodes, and separately those on the two junction nodes. Every bridge term appears twice with opposite signs, and the scaling conditions close the resulting equations in the two weighted sums, with forcing proportional to $X_1+sX_2$ when the drivers are enabled. The optical shift is $g_1(J_1+sJ_2)$.
\end{proof}
To our knowledge, charge recycling has not previously been applied to the drive of electro-optic modulators. What the proposition adds to the established circuit technique \cite{Kyriakis1997} is the condition under which the recycled charge leaves the optical record untouched. The published device does not satisfy this condition: in Table~\ref{tab:ring-device}, $g/C$ is $1.67$ and $1.23$~pm/(V\,fF) for the two junctions, a difference of about 35\%. The matched circuit below is therefore a redesign, not a modification of the fabricated ring.

Decoupling does not imply equal optical waveforms while the driver enable state changes, because the common circuit is then floating. With a scalar matched first-order common response, a share window of length $W$ ending immediately before the symbol boundary, and a span $U_{\rm span}$ of the equilibrium common signal, the worst pre-boundary deviation from the baseline in steady operation is bounded by
\[
 U_{\rm span}\frac{e^{-(T_s-W)/\tau}(1-e^{-W/\tau})}{1-e^{-(T_s-W)/\tau}}.
\]
Indeed, on the window the new perturbation is at most the ordinary residual $U_{\rm span}e^{-(T_s-W)/\tau}$ times $1-e^{-W/\tau}$, plus the surviving earlier perturbation, which contracts over the preceding enabled interval. The full four-node common response is a two-dimensional passive RC system whose exponential relaxation follows from its capacitance-weighted generator. Neither argument controls modulation-dependent optical absorption, which must be tested separately. The design rule is thus to place the energy redistribution in the null space of the readout and to schedule changes of the enable state when the readout is almost stationary.

\medskip\noindent\textit{The bridge and its control cost.}\par
To exploit the principle, put both rail drivers in high impedance and, at opposite transitions, briefly connect the two electrode ports through a bilateral switch. For two ideal capacitors that start at $(V_{\rm pp},0)$ and must end at $(0,V_{\rm pp})$, let $C_{\rm eq}=C_1C_2/(C_1+C_2)$, let $R_0$ be the remaining series resistance and let $R_s$ be the bridge resistance. A share window of duration $W_s$ transfers
\[
 Q=C_{\rm eq}V_{\rm pp}\bigl(1-e^{-W_s/((R_0+R_s)C_{\rm eq})}\bigr),
\]
and, after the switch opens and the rail charging finishes, the supply saving is $V_{\rm pp}Q$. The heat dissipated in the bridge path is already contained in this balance and must not be subtracted a second time. If $F=R_sC_g$ is a fixed control figure of merit, the gate energy is $FV_g^2/R_s$, and some finite $R_s$ yields a supply saving larger than the gate energy if and only if $FV_g^2<V_{\rm pp}^2 W_s$: necessity follows from $1-e^{-x}<x$, and sufficiency from the large-$R_s$ limit of $R_sV_{\rm pp}Q$. Neither the $R_sC_{\rm off}$ of an RF switch nor an isolated gate-capacitance measurement determines $F$ for a complete bilateral switch, level shifter and pulse generator.

\begin{table}[htbp]
\small\centering
\caption{Published junction parameters and the proposed matched integrated RC target. The last column is a design hypothesis, not a measured device; it enforces the proportionality of Proposition~\ref{prop:match}.}\label{tab:match}
\begin{tabular}{lcc}\toprule
Parameter & Published segments & Matched target\\\midrule
$C_j$ (fF) & $6.6,13.2$ & $6.6,13.2$\\
$R_j$ ($\Omega$) & $68.1,35.4$ & $68.1,34.05$\\
$C_p$ (fF) & $31.6,33.1$ (test pads) & $1,2$\\
$R_d$ ($\Omega$) & -- & $50,25$\\
$g_j$ (pm/V) & $11,16.3$ & $9.1,18.2$\\\bottomrule
\end{tabular}
\end{table}
The published pad capacitances, read from the equivalent-circuit insets of \cite[Fig.~3]{Yuan2024}, belong to a test structure and are not the parameters of an integrated design; Table~\ref{tab:match} defines the matched target. Choose $R_s=300\ \Omega$, a mutual off-capacitance $C_b=0.1333$~fF, a full rail span of $1.6$~V (an AC coordinate about the reverse bias) and a $3$~ps window ending at the symbol boundary, consisting of two $0.3$~ps nonoverlap intervals and a $2.4$~ps bridge-conductance window, and approximate each $0.5$~ps conductance edge by five piecewise-constant levels of $0.1$~ps. For $z=(p_1,p_2,J_1,J_2)^t$ put $K=\operatorname{diag}(C_{p,1},C_{p,2},C_1,C_2)+C_bbb^t$ with $b=(1,-1,0,0)^t$. In every phase
\[
 K\dot z=-Gz+h,
\]
with $G$ the positive semidefinite conductance matrix of the enabled paths and $h$ the rail injection. If $e_i$ denote the coordinate vectors in the order of $z$, $d_1=e_1-e_3$, $d_2=e_2-e_4$ and $a_j$ is the driver-enable indicator, then
\[
 G=\sum_{j=1}^2 R_j^{-1}d_jd_j^t+
       \sum_{j=1}^2 a_jR_{d,j}^{-1}e_je_j^t+G_sbb^t,
 \qquad h=\sum_{j=1}^2 a_j R_{d,j}^{-1}X_je_j,
\]
where $G_s$ is the bridge conductance; drivers are disabled during the bridge and nonoverlap phases. The supply work in a driven phase is $\int\sum_jX_j(X_j-p_j)/R_{d,j}\dd t$, and the signed-work energy identity reads
\[
 \begin{aligned}
 E_{\rm supply}={}&\int\left(\sum_j (p_j-J_j)^2/R_j+\sum_{\rm enabled\ j}(X_j-p_j)^2/R_{d,j}\right.\\
 &\left.\hspace{23mm}+G_s(p_1-p_2)^2\right)\dd t+\Delta(z^tKz/2).
\end{aligned}
\]
Gate switching, leakage and level shifting are not included. For a phase of constant generator and duration $\Delta t$, the affine state map and the accumulated work follow from the exponential of the augmented generator \cite{VanLoan1978}
\[
 \begin{pmatrix}-K^{-1}G&K^{-1}h\\0&0\end{pmatrix}\Delta t,
\]
which remains valid on floating phases without inverting the singular conductance matrix.

A stationary iid stream has four equiprobable symbols. If the affine state map for the transition $a\to b$ is $F_{ab}z+c_{ab}$, the conditional boundary means satisfy $m_b=\frac14\sum_a(F_{ab}m_a+c_{ab})$. These sixteen linear equations give the mean signed supply work exactly in the piecewise RC model, without truncating the data history. The baseline, with the same matched parameters but without the bridge and its parasitic capacitance, costs $7.30$~fJ/bit; with the bridge the cost is $6.86$~fJ/bit, a signed-work saving of about $88\ \mu$W at 200~Gb/s. Table~\ref{tab:switch} varies $R_s$ at an assumed $F=100$~fs with $C_b=0.4F/R_s$. The controller cost uses the iid event rate of 12.5~GHz, $V_g=1.6$~V, $12.25\ \mu$W for detection and control, $6.25\ \mu$W for nonoverlap and switching support and a fixed $2\ \mu$W; these allowances are assumptions, not results of gate-level simulation.
\begin{table}[htbp]
\small\centering
\caption{Four-node matched model: signed-work power before voltage-margin scaling, in $\mu$W.}\label{tab:switch}
\begin{tabular}{rrrr}\toprule
$R_s$ ($\Omega$)& Gross saving & Added budget & Difference\\\midrule
150&103.9&41.8&62.0\\
200&99.4&36.5&62.9\\
300&87.8&31.2&56.6\\
400&77.2&28.5&48.7\\
500&68.5&26.9&41.6\\\bottomrule
\end{tabular}
\end{table}
At $300\ \Omega$ the gate allowance is $10.7\ \mu$W, corresponding to an effective control capacitance of $0.333$~fF; at an arbitrary event frequency $f_{\rm ev}$ the gate term is $f_{\rm ev}C_g V_g^2$. The average budget is not a guarantee for the worst sequence, since complementary swaps can occur at every symbol. A rate limiter is therefore required, for example one that admits at most 12.5~GHz of events in a long rolling window, or else a separately priced design for the peak event rate.

The optical check integrates $\dot a=-(\beta-i\Delta(t))a+\sqrt\kappa$ with a common unit bus amplitude and with $\Delta(t)$ obtained from the computed linear wavelength shift, evaluates $|1-\sqrt\kappa a|^2$ and applies a 50~GHz fourth-order Bessel filter to both traces. At 100~GBaud, a bias detuning of 17.5~GHz and 6000 iid symbols, the RMS normalized intensity perturbation depends strongly on where the window sits relative to the transition (Table~\ref{tab:optical-recovery}).
\begin{table}[htbp]
\small\centering
\caption{Position of the 3~ps window and the computed normalized optical disturbance. This is a signal-quality proxy, not a BER, TDECQ or eye-mask test.}\label{tab:optical-recovery}
\begin{tabular}{rr}\toprule
Window start before transition (ps)& Filtered RMS difference\\\midrule
0&$5.0\times10^{-3}$\\
1.5&$2.5\times10^{-3}$\\
2.7&$5.1\times10^{-4}$\\
3.0&$9.4\times10^{-7}$\\\bottomrule
\end{tabular}
\end{table}
A nine-point sensitivity check, which holds the total tuning fixed while varying its allocation by $\pm5\%$ of the first coefficient and the second driver resistance by $\pm10\%$, gives RMS differences no larger than $1.5\times10^{-4}$. Actual error rates depend on the receiver, the clock jitter, the noise, the bias, the equalization and the nonlinear voltage dependence of tuning and absorption.

Voltage and supply constraints must also be imposed, since mutual capacitance can create overvoltage even in a passive RC network. A deterministic enclosure uses one box per preceding symbol: each box is propagated under all affine transition maps, the hull is taken for each next symbol, and the inclusion is checked. On a phase with constant generator, $\dot z$ obeys the homogeneous passive equation and its $K$-norm decreases, so the maximum of the squared initial derivative norm over the box vertices bounds the phase, and $|\dot z_j|\le\sqrt{(K^{-1})_{jj}}\|\dot z\|_K$ bounds the excursion between time samples. With a $0.001$~ps step this gives the floating-point envelope $[-0.062,1.662]$~V for the most extreme pad node; a certified enclosure would require a strict interval implementation. Scaling the $1.6$~V span by $0.92$ to $1.472$~V brings the envelope within the nominal voltage range. Maintaining the optical swing then requires tuning coefficients of $9.89$ and $19.78$~pm/V, and it is not established that the stronger tuning can be obtained without higher capacitance or loss.

A rail that cannot reuse returned work should be charged only for the positive work it delivers, separately on each rail. Under this convention, transient calculations with 6000 to 12\,000 independent symbols give gross savings of $85.6$ to $86.9\ \mu$W. In the linear circuit the voltage scaling multiplies the gross saving by $0.92^2$, giving about $72$ to $74\ \mu$W, and subtracting the assumed controller budget of $31.2\ \mu$W leaves a conditional net saving of $41$ to $42\ \mu$W. Under the same assumptions the net saving stays positive for a switch figure of merit up to about $F\simeq0.5$~ps at $300\ \Omega$. The comparison is between the same redesigned device with and without recovery, not with the fabricated ring, and it does not price the redesign needed for the stronger tuning.

The size of the effect should be stated plainly. At 200~Gb/s the conditional net saving is about $0.2$~fJ/bit, roughly 3\% of the modeled supply energy of the scaled matched device. Because the saving is per transition, it scales with the junction capacitance rather than growing at lower line rates. It is small compared with the modulator switching energy and very small compared with driver and thermal-tuning costs. The value of the construction is therefore the principle it demonstrates and the measurement it makes possible, not a decisive energy reduction.

\medskip\noindent\textit{Experimental test.}\par
The appropriate test is an A/B/C comparison of three structures made in a common process: conventional independent drive, the record-preserving cross-waveform drive and the programmable bridge. Rail and controller energies should be measured separately under identical 100~GBaud PAM4 traffic, including long stress sequences, at equal optical swing, BER, TDECQ, latency and temperature. The success criteria differ for the two schemes. For the cross-waveform drive, the waveform generator must consume less than the junction heat it removes (about $45\ \mu$W in the model) and the total rail energy must fall. For the bridge, the controller must cost less than the gross rail saving after voltage scaling (about $72$ to $74\ \mu$W), so that the net saving is positive at equal communication quality. A process design kit must establish the control capacitance, switch resistance, off-capacitance, edge timing, gate-voltage safety and losses; a behavioral circuit model would be a starting point, not a transistor-level design.

The interpretation of such an experiment rests on two sets of distinctions: among junction heat, net signed rail work, positive delivered work and controller overhead, and between preserving the linear detuning coordinate and preserving the detected record. Matched ratios of capacitance and tuning do not guarantee unchanged loss, and a small difference between filtered waveforms does not establish an error rate.

The same principle applies beyond the electrical drive. Thermal tuning and operating-point control, with several heaters and thermal crosstalk, also contain internal directions to which the optical readout is insensitive, and there the energy at stake is larger by about two orders of magnitude: for the 256~Gb/s ring of \cite{XueOFC2025}, co-design of the operating point reduces the cost of thermal tuning from $62.4$ to $13.3$~fJ/bit \cite{Huang2026}. Extending the null-space analysis to thermal control is a natural next step. At array scale the same accounting must be combined with laser power, receiver electronics, thermal tuning, coding and workload-dependent communication; Chapter~\ref{ch:ai-interconnects} addresses these costs and their allocation across a finite set of lanes.
%% ===== end chapter10.tex =====
%% ===== chapter11.tex =====
\chapter{Case Study: Energy Budgets for AI Photonic Interconnects}
\chaptermark{AI Photonic Interconnects}
\label{ch:ai-interconnects}

A prescribed reliable information stream admits many physical allocations of rate, optical modes, receivers, electrical control and time. This chapter adds no new theorems. Instead it shows how the physical bounds of Chapters~\ref{ch:photonic-information}--\ref{ch:record-preserving-control} bear on a central architectural choice for optical interconnects, between many slow lanes and a few fast ones, and how they turn a concrete design into an auditable budget. The example is a conditional 8~Tb/s link with an explicit detection-and-retry code and explicit laser and thermal budgets. The bounds rule out candidate designs, but they do not by themselves establish a feasible one. Data-movement energy, the optimization of silicon links and co-packaged optics are established research areas \cite{Horowitz2014,Miller2017,Grover2011,Bahadori2016,KimCPO2026}, and optical I/O addresses selected communication paths, not all computation or memory traffic.

\section{Wide and Slow or Narrow and Fast}\label{sec:ai-parallel}
The architectural question is how to divide a fixed aggregate rate among lanes. The scalable frontier of Theorem~\ref{th:frontier} gives the first part of the answer: at a fixed accessible receiver-mode density, the absorbed power needed for a given rate grows exponentially, whereas scaling the number of modes with the rate makes it grow linearly. Within a single resonant lane, Chapters~\ref{ch:waveform-capacity} and \ref{ch:joint-resources} give the second part: above the linewidth the optical pump grows as $R^3$, and the product of pump and junction heat as $R^5$. A linewidth is not a universal cap on the bit rate, since coupling modulation beyond it has been demonstrated \cite{Sacher2013}; conversely, the finite-state bound of Proposition~\ref{th:uniform} shows that the same argument cannot justify unlimited parallelism at fixed total readout and current. At fixed total optical bandwidth the relevant mode count is the number of accessible orthogonal receiver modes per second, not merely the nominal number of wavelengths. Its area cost, including ports, couplers, waveguide pitch, photodetectors, control, routing and cooling, must come from a process design kit or from a full electromagnetic analysis.

The superlinear dynamic cost must be balanced against the static power per lane. For a calibrated power curve of a lane
\[
 p(r)=P_0+e_0r+Ar^3+Dr^5,\qquad A,D\ge0,
\]
with $P_0>0$ and at least one of $A,D$ positive, the energy per bit $p(r)/r$ is minimized where
\begin{equation}\label{eq:optlane}
 P_0=2Ar_*^3+4Dr_*^5.
\end{equation}
Since the right-hand side increases strictly, the optimum is unique. More generally, for $K$ identical independent lanes with dynamic cost $p_1$, an interior optimum of $K[P_0+p_1(R/K)]$ satisfies $r_*p_1'(r_*)-p_1(r_*)=P_0$, and for $p_1(r)=Ar^\alpha$ with $\alpha>1$,
\[
 r_*=\left(\frac{P_0}{(\alpha-1)A}\right)^{1/\alpha},\qquad
 E_{\rm bit}^*=\frac{\alpha}{\alpha-1}\frac{P_0}{r_*}.
\]
The calculation itself is the elementary speed-selection argument familiar from studies of the link design space \cite{Bahadori2016}. What the preceding chapters add are the exponents $3$ and $5$ and the conditions under which they are physical floors rather than fitted trends. If $A$ and $D$ come from lower bounds rather than from a feasible device curve, \eqref{eq:optlane} locates only the optimum of that lower envelope. Different lower bounds on the same cost cannot be added; they can only be imposed simultaneously, that is, combined by their maximum.

The criterion explains the present division of the field. With an illustrative static power of $28$~mW per ring and the product relaxation of Chapter~\ref{ch:joint-resources}, the energy per bit is $293$, $163$, $120$ and $171$~fJ/bit at $100$, $200$, $400$ and $800$~Gb/s, with a minimum near $400$~Gb/s; multiplying the dynamic term by thirteen moves the optimum to about $150$~Gb/s. Static costs therefore set the lane rate. Platforms with a large overhead per lane, such as DSP-based pluggable links and high-rate rings at 200 to 256~Gb/s per wavelength \cite{Yuan2024,XueOFC2025}, push towards fast lanes. Platforms that drive this overhead down, such as the three-dimensionally integrated 80-lane transceiver at 10~Gb/s per lane, with transmitter and receiver front ends of $50$ and $70$~fJ/bit \cite{Daudlin2025}, and comb-driven dense WDM links \cite{Rizzo2023}, push towards many slow lanes. Because the dynamic laws are superlinear, the energy-optimal lane rate falls once the static costs fall.

Several physical sources contribute to the static term. A carrier used for detection is a resource even when it carries no message, and the receiver front end must be calibrated at its actual rate and reference power rather than at the high-rate optimum of Chapter~\ref{ch:joint-resources}. At the system boundary the electrical power of the laser must be counted. With an effective electrical-to-optical efficiency $0<\eta_L\le1$, a threshold power $P_{\rm thr}$ shared by $K$ lanes and a slope efficiency $\eta_s$, the laser contributes $(P_{\rm thr}/K+P/\eta_s)/r$ per bit when all lanes run at the same rate; the same carrier light also supplies the reference of Theorem~\ref{th:ref}. Recovered optical power can offset electrical cost \cite{Schrenk2023}, and in this book it is credited only at the electrical work actually recovered. Laser heat, coupling loss and absorbed power are each assigned once, at their physical location: the bus power is optical power at a reference plane, which enters the wall power through the delivery loss and the conversion efficiency and is not necessarily heat on the chip.

Thermal control is often the largest static term. Nonvolatile post-fabrication trimming can remove static fabrication offsets \cite{Trim2025,Trim2026}, so that ideal stationary alignment needs no continuous heater power, but it does not remove workload-dependent temperature excursions. For a lumped heater with thermal resistance $R_{\rm th}$ and capacitance $C_{\rm th}$, the familiar figure of merit \cite{Harris2014} obeys $P_\pi\tau=C_{\rm th}\Delta T_\pi$ with $\tau=R_{\rm th}C_{\rm th}$. A multi-lane thermal model takes the form
\[
 C_{\rm th}\dot\theta=-G_{\rm th}\theta+q_{\rm workload}+q_{\rm abs}+Bh,
 \qquad \Delta\lambda=\Delta\lambda_{\rm trim}+L_{\rm th}\theta,
\]
where $h$ is the heater or cooler command and $G_{\rm th}$ the heat-conductance matrix, and the optical detunings must remain within their tolerances. Static trimming sets the offset, shared control handles common drift and local correction handles gradients \cite{PadmarajuBergman2014}. Absorbed optical power can replace part of the heater power, as in the self-heating analysis of \cite{Huang2026}, but only as far as its sign, location and time response allow. For calibrated matrices and workload traces, minimizing a convex actuator cost under these linear constraints is a convex design problem, not a thermodynamic lower bound. In the three-dimensional integration study of \cite{Daudlin2025} the best-case projected thermal cost is $176$~fJ/bit at 10~Gb/s, an estimate for that platform rather than a universal tuning cost. In arrays of hundreds of lanes, reducing this term matters more than the tens of microwatts saved in a high-rate driver.

\section{A Conditional 8~Tb/s Design}\label{sec:ai-reliability}
Consider an 8~Tb/s link built from low-rate parallel lanes, with electronic compute and memory retained, low-rate WDM buses, close electronic--photonic integration, a shared laser supply and reconfigurable spare channels. The calibration is the 80-lane transceiver of \cite{Daudlin2025}, whose four-channel end-to-end experiment used 8~Gb/s per lane, a 1.5~V drive and $-5$~dBm of optical input per channel, with a highest recorded BER of $6\times10^{-8}$. The fitted transmitter capacitance is $198$~fF. A receiver front-end power of $0.7$~mW per lane follows from the reported $70$~fJ/bit at 10~Gb/s; this value is inferred, not reported. The transmitter area of about $0.15$~mm$^2$ for 80 cells extrapolates to roughly 2~mm$^2$ of active transmitter cells for 1066 lanes, before routing, receive cells, redundancy, packaging and control. Neither the area nor the BER is known to scale to such an array.

Let $N$ be the number of working raw lanes, $r=8$~Gb/s, $V=1.5$~V and $L_{\rm extra}$ the additional optical loss in dB relative to the reference experiment. The model of the partial wall power is
\[
 P_{\rm partial}=N\left[\frac{198\,{\rm fF}\,V^2r}{4}+0.7\,{\rm mW}+\frac{10^{(-5+L_{\rm extra})/10}\,{\rm mW}}{\eta_L}+P_{\rm th,lane}+P_{\rm aux,lane}\right]+P_{\rm code}.
\]
At $1.5$~V the transmitter term is about $111$~fJ/bit, not the $50$~fJ/bit reported at 1~V.

A raw lane rate is not interchangeable with a net rate. Even a raw BER of $6\times10^{-8}$ produces about $5\times10^5$ raw bit errors per second at 8~Tb/s, so a meaningful target must include error control, retransmission and the detection of silent errors. At a low raw BER, parallel detection with selective retransmission is attractive. BCH codes are classical \cite{Hocquenghem1959,Bose1960}, and link-layer retry is standard in chiplet interfaces \cite{UCIe}, although the code below is not an implementation of that standard. Use the field $\mathbb F_{2^{11}}$ defined by $x^{11}+x^2+1$, with primitive element $\alpha=x$. The narrow-sense BCH generator with roots $\alpha,\ldots,\alpha^{10}$ has degree 55; in binary notation it is \texttt{0xd52a8400919ecd}. Shortening the length-2047 code gives a $[1066,1011,d_{\min}\ge11]$ code, so every nonzero error of weight at most ten is detected. In each 125~ps slot, 1011 lanes carry data and 55 carry parity. The code is used only for detection: if the check fails, the data are retried under protected ACK/NAK and sequence information. Under iid bit errors, an ideal retry pipeline with continuously occupied slots, reliable feedback and sufficient buffers delivers correct information at a rate of at least
\[
 R_{\rm good}=1011\,r(1-p)^{1066},
\]
counting only completely error-free slots. The probability of an undetected corrupted slot is at most $\Pr(\operatorname{Bin}(1066,p)\ge11)$, a coarse bound that ignores the weight distribution of the code, and retransmission cannot repair errors that are never detected. For a round-trip time $D_{\rm rt}$, ideal slot utilization requires a window of at least $\lceil rD_{\rm rt}\rceil$ data blocks, and the buffers and metadata must be paid for.
\begin{table}[htbp]
\small\centering
\caption{Parallel detection with ideal retry. The annual silent-block count is an upper bound under iid raw errors, not a reliability prediction for hardware.}\label{tab:ai-bch}
\begin{tabular}{rrrr}\toprule
Raw BER& Non-error-free slots & Correct rate (Tb/s), at least & Annual bound\\\midrule
$6\times10^{-8}$&$6.40\times10^{-5}$&8.087&$4.4\times10^{-37}$\\
$10^{-6}$&$1.07\times10^{-3}$&8.079&$1.2\times10^{-23}$\\
$10^{-5}$&$1.06\times10^{-2}$&8.002&$1.2\times10^{-12}$\\\bottomrule
\end{tabular}
\end{table}
The distance guarantee comes from the BCH bound. To size the logic, split the data into groups of five, precompute common subset parities recursively and combine them at the parity outputs. Repeating the encoder parity map at the receiver and comparing the outputs by XOR takes 31\,003 two-input XOR operations per slot across the two ends, excluding OR reduction, buffers, fanout, clocking and wiring. This is one combinational graph, not a synthesized or minimal circuit. At an assumed $2$~fJ per operation, including activity, its dynamic power is $0.50$~W at 8~GHz. A large XOR graph cannot be assumed to settle in 125~ps, so a different clocking and parallelization may be needed. Some low-latency optical I/O designs avoid forward error correction altogether; whether detection and retry pay for themselves therefore depends on the latency budget and the statistics of raw errors.

\begin{table}[htbp]
\small\centering
\caption{Conditional one-direction 8~Tb/s budget with 1066 active lanes, 3~dB additional loss and 20\% effective laser efficiency. The thermal allowance and the energy per XOR are assumptions. Clocking, serialization, feedback, buffers, regulation and spare standby are not included.}\label{tab:ai-system}
\begin{tabular}{lr}\toprule
Included component & Power (W)\\\midrule
Transmitter (capacitance fit, 1.5 V)&0.95\\
Receiver front ends (inferred fixed bias)&0.75\\
Laser electrical input&3.36\\
Thermal control (1.76 mW per lane)&1.88\\
Encoder and detector XOR graph&0.50\\\midrule
Total partial power&7.43\\
Residual to 8 W&0.57\\\bottomrule
\end{tabular}
\end{table}
The auxiliary term per lane is set to zero in this partial sum as a matter of bookkeeping, not as a physical assumption that the auxiliary power vanishes. Divided by the net target of 8~Tb/s, the partial total is $0.93$~pJ per net bit; divided by the raw line rate of $8.53$~Tb/s it would be $0.87$~pJ/bit. The thermal allowance of $1.76$~mW per lane is the best-case estimate of $176$~fJ/bit in \cite{Daudlin2025} at 10~Gb/s, which corresponds to about $220$~fJ/bit at 8~Gb/s. The laser term assumes an effective wall-plug efficiency of 20\%, the parameter to which the total is most sensitive. Replacing the thermal allowance by $0.5$~mW per lane releases $1.34$~W, leaving about $1.9$~W rather than $0.57$~W for the excluded functions. The budget sits close to the sub-picojoule targets discussed for co-packaged optics \cite{KimCPO2026}, but it does not show that the remaining functions fit within the residual; its purpose is to make that question precise.

Array yield is also a resource. For independent permanent lane failures, the number of spare lanes needed for a given yield follows from an elementary binomial calculation (Appendix~\ref{app:device-benchmarks}); common wafer and packaging defects, however, are not independent, and the standby cost of the spares must be included. A common laser outage or temperature excursion may likewise affect many lanes at once, so cross-lane interleaving, fault isolation, spare switching and protected feedback must be designed from measured correlation and burst statistics.

\section{Communication as Part of the Computation}\label{sec:ai-workload}
When communication is part of a computation, the traffic is no longer a fixed channel parameter: the workload and its placement determine what must be transferred and when. If an AI task requires $d$ transmitted bits on a path and completes at rate $F_{\rm task}$, then $R=dF_{\rm task}$. In the high-rate regime with fixed resources the cubic converse scales as $d^3F_{\rm task}^3$, and the slew bound with deadline scales as the fifth power of the raw bit rate when the deadline is fixed in symbol units. Reducing the traffic by 20\% through locality, operator fusion, tensor or expert placement, caching or lossless compression reduces these terms to $0.51$ and $0.33$ of their former values. This does not imply the same reduction of the total power of an AI system, and any change of code or deadline must be accounted for.

For a convex dynamic power $Ar^\alpha$ with $\alpha>1$, sending a fixed amount of data at a constant burst rate during a fraction $u$ of an interval multiplies the dynamic energy by $u^{1-\alpha}$ relative to uniform transmission; this is the established speed-scaling principle \cite{Yao1995}. With power gating and static active power $P_0$, the mean power $P_0u+A\bar R^\alpha u^{1-\alpha}$ is minimized at $u=\min\{1,\bar R[(\alpha-1)A/P_0]^{1/\alpha}\}$, which with cubic and fifth-power terms reduces to the lane-rate condition \eqref{eq:optlane} for $r=\bar R/u$. If fixed power is consumed even while idle, uniform transmission is preferable for the convex part alone. These formulas can guide the overlap of communication and computation only where the availability of data and the dependencies permit, and the objective should be the energy per completed task at fixed model quality and throughput, evaluated on measured traces.

The validation sequence follows from the budget. One should first compare arrays of 32 to 80 lanes with a few fast lanes at equal net throughput and error target, then demonstrate a complete link of 0.8 to 1~Tb/s with the costs of source, controls, receiver and protocol, and only then scale towards 8~Tb/s. A qualified process design kit must establish the layout area, parasitics, thermal coupling, voltage safety, yield and timing closure. Wall power should be measured at the same net rate, frame loss, error target and latency, including feedback and spares, and, for an accelerator, the energy per training step or per token should be measured at fixed model quality. The 8~W target is an engineering hypothesis that can fail any of these tests.

This completes the comparison with the preceding chapters. Necessary physical bounds rule out candidate designs but do not establish a feasible architecture. A design model must distinguish the receiver-mode resource from the internal state dimension, the total readout budget from a maximum per-port coupling, and a bound on a product of resources from an optimum of their sum. The record-preserving bridge of Chapter~\ref{ch:record-preserving-control} is an example of a different resource freedom, not a saving to be added to Table~\ref{tab:ai-system}.

A record is meaningful only together with the comparison that makes it accessible. A useful design must therefore price the process that produces the record, the means of reading it and the resources required to make it usable by the rest of the system.
%% ===== end chapter11.tex =====
\bookmarksetup{startatroot}
%% ===== conclusion.tex =====
\chapter*{Conclusion and Outlook}
\addcontentsline{toc}{chapter}{Conclusion and Outlook}
\markboth{Conclusion and Outlook}{Conclusion and Outlook}
The comparison developed in this volume began with a carrier whose passage through a finite region could be read by another system. By the end, the same general question concerns a collection of controlled carriers, electronic detectors, electrical supplies and computational tasks. The intermediate steps matter, because the resource required by a scattering process, the cost of generating a distinguishable optical field and the wall power of an interconnect are not equivalent quantities; their relationship can be established only through the intervening physical models and the measurements that define their resources.

\section*{What the comparison establishes}
The first distinction is between causality and realizability. The opposite causal rephasings of Chapter~\ref{ch:causal-transport} constrain a calibrated time response through passivity and spatial front support, without specifying the interior, and under the lossless regularity assumptions their equality conditions constrain the full response spectrum. A local Dirac-type realization supplies more information about residence and directional coupling, but it introduces new assumptions; in particular, a bound on a front velocity does not by itself bound a local material strength.

The three locally perturbed clocks in Chapter~\ref{ch:causal-transport} extend the comparison from a scalar time to a complex three-component response; their Lorentzian norms separate transmission and reflection. Chapter~\ref{ch:sharp-transmission} turns the directional material budgets into complete transmission intervals and finite-layer attenuation extrema under the positive-cone assumptions. A common total mass does not determine the singular attenuation, nor does a Perron exponent alone determine lead-calibrated transmission. The spatial organization of the coupling and its matching to the reference therefore enter the resource problem independently.

The spectral comparison in Chapter~\ref{ch:spectral-resources} makes this local resource independently accessible. Classical trace identities identify an integrated squared coupling, while the calibrated operator extinction identity retains the dependence on the preparation. Local clock sum rules, a fixed-resource spectral variance problem and the spin-channel compensation identities quantify additional restrictions on the distribution of this resource in energy. Conditional amplitudes, leakage from a matched subspace and analytic zeros refine the relation between the observed record and its resource. These refinements should be understood in the stated all-open or environmental model; gapped references, nonlocal interactions, band elimination and time-dependent drives can require different spectral observables.

Once the resource is specified, the time problem becomes variational. Chapter~\ref{ch:optimal-times} shows how an optimal transport path depends jointly on the peak and the integrated coupling, and why unequal velocities can invalidate optimizations for fixed pairs. At transparency, the full coherent residence spectrum can distinguish preparations that a transmission measurement cannot, and the proposed measurements on phase-shifted gratings offer a test of this distinction rather than a new definition of traversal time.

Chapter~\ref{ch:calibrated-realizability} makes the existence question explicit. The bounded positive-matrix path is equivalent to realization of the calibrated scattering and Smith matrices at one energy in the stated local Hermitian model. The mean of the path measures residence, and its direction mismatch is determined by the complete data. The fixed-cap attainable set is generally nonconvex; averaging two allowed records need not give a single allowed device. The finite-node criterion supplies both an exclusion test and a structure-preserving construction, with separate errors, but it does not turn the nonlinear fabrication problem into an unconstrained matrix interpolation or a convex algorithm with finitely many steps.

The converse problem of Chapter~\ref{ch:finite-inference} adds a limitation of a different kind: finite resolution changes the information available about the resource. The recovery rates apply to their respective classes of observation and regularity, and the fixed-band probability test and the phase-sensitive reference test are not interchangeable. The critical joint time problem is particularly instructive, since convergence of a prescribed record to the free record can coexist with a nonzero limiting minimum squared resource. The spectral escape of the constructed boundary layer supplies a mechanism for this coexistence; the result concerns a specific limiting problem and does not assert that all nearly transparent devices contain a hidden interaction.

In Part II the purpose of the comparison changes from inference to communication. The absorption--variance bound and the exact source representation of Chapter~\ref{ch:photonic-information} constrain the family of optical records available from a controlled material, and the waveforms of Chapter~\ref{ch:waveform-capacity} add the geometry of the allowed control directions and establish sharp high-rate results in specified models. A fixed intracavity architecture, a linewidth optimized with the rate, a growing bank of independent channels and a Gaussian squeezed probe have different resource budgets, so their power laws describe different physical restrictions, not a universal exponent for communication with light.

The additional costs of Chapter~\ref{ch:joint-resources} make clear why an optical capacity is insufficient to specify a feasible link. A distinguishable optical field must be received with a reference and an apparatus subject to noise, bandwidth and bias constraints; the drive itself is dissipative, and a finite deadline can change the attainable waveforms. The joint resource laws restrict products or specified combinations of these costs, whereas an optimum of the total system power requires additional information about their allocation, efficiencies and physical constraints.

The final two chapters return to the realization problem, now in engineering models. Chapter~\ref{ch:record-preserving-control} uses the nonuniqueness of an internal realization constructively. A direction in control space that leaves the optical tuning record invariant can redistribute charge and reduce dissipation in the circuit model. The causal full-swing obstruction shows that this freedom is not automatically usable by a bounded driver with no advance knowledge of the next symbol. Matched ratios of capacitance and tuning, a suitable control window and additional circuitry are physical requirements, not merely changes of coordinates. The same null-space reasoning may be more valuable for thermal and operating-point control, where the energy at stake is about two orders of magnitude larger. Chapter~\ref{ch:ai-interconnects} extends the accounting to a finite array whose useful throughput is determined by reliable delivery rather than by the sum of gross lane rates, and shows how the superlinear laws for a single lane let the static cost per lane decide between many slow lanes and a few fast ones.

Taken together, these results support a methodological conclusion. A record is an incomplete representation of the process that produced it, and the incompleteness can be an obstacle to inference or a useful freedom for design; additional comparison operations and independent calibration determine which resource statements are justified. This is the connection between the operational viewpoint of the first volume and the present resource theory, not a proof of a new universal dynamics.

\section*{Open mathematical and physical problems}
The first group of problems concerns the extension of transport beyond the ideal local models. General energy-dependent, dispersive and nonlocal material systems require a separately justified relation between their physical front support, their stored energy and their spectral records. The positive-storage optical conjecture fails in its unrestricted form, and Chapter~\ref{ch:optimal-times} distinguishes the counterexample from the positive result for separately passive scalar electric and magnetic laws at normal incidence; the extension to oblique dispersive media and general multimode systems requires further hypotheses. The Floquet and quadratic-dispersion conjectures of Chapter~\ref{ch:spectral-resources} remain to be established under precise analytic hypotheses. A complete treatment of infinitely many sidebands must control the relevant operator classes, the subtraction of the reference response and the convergence of the energy integral; the formal finite-band expressions are not sufficient. Gapped backgrounds and closed channels require independent control of the threshold and discrete-spectrum contributions. For vectorial Maxwell media with a bounded real symmetric permittivity, Conjecture~\ref{sx:conj:maxwell}, the equality of the unrestricted three-dimensional opaque infimum with its layered-tensor value, is open: the certified gap at $r=29/12$ is below three per cent, and translation-averaged quadratic certificates provably cannot close it. For bounded local potentials in three dimensions, the general tunnelling extremum $T_{\min}(M,L,E)$, the thin-layer coefficient $7/12$ of Section~\ref{sec:opt} and a Hartman classification that includes thresholds, surface states and nonnormal longitudinal generators also remain open.

A second group concerns joint attainment. The equal-speed variational reduction does not supply a general finite-strength unequal-speed optimizer. A realistic version of the latter problem should bound same-direction rotations as well as direction-changing coupling, specify the material dispersion and impose a finite fabrication resolution. Resource-preserving broadband approximations need to be tested within that narrower physical class. For the complete-record path problem, an efficient globally certified nonconvex solver, bounds on same-direction controls and a synthesis at multiple energies with one material profile remain separate tasks. Likewise, a quantum marginal spectral polytope describes a specified reduction of the weak response, not the full nonlinear attainable set of transparent time matrices, and characterizing that full set with globally certified numerical bounds remains an important problem. For finite-resolution inference the next step is to incorporate the actual measurement covariance and finite validity band of a calibrated waveguide model while retaining explicit material assumptions.

A third group concerns the waveforms and the optical architecture. The real and vector waveform capacities require sharper analytic or numerically certified constants, since the reported finite-dictionary entropy values are floating-point estimates rather than interval-certified bounds. The rate-dependent linewidth problem should be studied with a common pump, heat, footprint and control budget. The ideal squeezed-probe construction does not settle whether a realistic source, loss channel and detector can reduce complete system energy. Optical gain, active feedback and time-dependent readout coupling would have to be included with their own resources. Finally, an internal active-mode bound or a receiver-mode density cannot replace a geometric realization theorem for a finite chip, including electromagnetic, electrical and thermal interactions.

The receiver problem calls for a fully nonlinear peak-limited model with measured voltage-dependent absorption and colored, potentially non-Gaussian electronic noise. Reference power and bias must vary consistently with the optical pump; a fixed assumed noise parameter is not a universal material constant. The causal-control and finite-deadline converses give feasibility constraints, but coding and detection constructions with the same finite latency and reliability must also be developed. Their resource comparison should include feedback and synchronization rather than presuppose costless access to timing or a reference phase.

\section*{Experimental closure and system validation}
The transport and photonic models suggest an ordered validation program. The simplest test concerns the $\sqrt T$ time bounds: group delay and transmission measured on dielectric stacks and Bragg gratings with calibrated reference planes must satisfy them, the antiresonant slab should attain the bound for stacks, and the uniform grating should attain its bounded-coupling form. Local scalar and mass perturbations can compare the three weak-clock responses without differentiating an energy-dependent lead calibration. Measurements of full complex scattering and its derivative can test the complete-record feasibility and direction-mismatch estimates of Chapter~\ref{ch:calibrated-realizability}; transmission eigenvalues alone cannot supply these data. A phase-sensitive two-port measurement of a calibrated grating can compare the two coherent time eigenpreparations at transparency, with the reference planes, phase stability, loss and effective group velocity calibrated independently. A finite-band measurement can then be combined with independent fabrication bounds to test a resource enclosure, without interpreting a low-loss band as evidence about an unmeasured all-energy spectrum. The ideal grating constructions of Chapter~\ref{ch:optimal-times} provide test targets for this program.

At device scale, the calibration on the two-segment silicon ring \cite{Yuan2024} motivates a comparison of a conventional driver with a matched recovery structure in the same fabrication process. Such a comparison requires separate supply measurements, equal voltage ratings, matched optical transmission and equal error performance in communication. A transient circuit simulation should account for parasitic capacitances, switch resistance, nonoverlap, control logic, mismatch and process corners. Even exact preservation of the linear tuning coordinate does not guarantee unchanged loss or an unchanged nonlinear detected waveform. The model-predicted net power saving in Chapter~\ref{ch:record-preserving-control} is therefore a testable conditional estimate, not established hardware performance.

At array scale, the low-rate integrated front ends reported by Daudlin and co-workers \cite{Daudlin2025} provide a useful starting calibration, not a complete link power measurement. A meaningful experiment would first compare small arrays at equal net throughput and error target, then measure a complete intermediate-scale optical link, and finally test the larger architecture. It must include the source, distribution losses, receivers, thermal controls, coding and protocol overhead, clocking, standby spares and regulation. Common thermal excursions and shared laser failures require correlated-error and yield measurements, rather than an independent lane model alone. The conditional 8 Tb/s design of Table~\ref{tab:ai-system} deliberately leaves unallocated power; it does not demonstrate that all remaining functions can fit within that budget.

For computational systems, the amount and timing of communication should become design variables alongside the allocation of optical lanes. Scheduling under convex dynamic power is an established optimization principle \cite{Yao1995}, whose relevance here depends on the physical curve of cost against rate and on the actual dependency constraints of the workload. Data locality, operator placement and buffering may reduce or reshape traffic, but any energy saving must be measured at fixed task quality, throughput, latency and system boundary. The final performance criterion is not the energy of an isolated bit in an idealized link, but the energy of delivering useful information to the computation.

The distinction between a mathematical bound, a feasible construction and an experimental measurement is thus also the distinction between three stages of a research program. The present volume supplies analytical comparisons and models for the first two stages in specified settings, and their experimental extension should proceed through common calibrations and explicit resource accounts, preserving both the validity of the underlying physical equations and the meaning of the records. The aim is to determine not only how much a physical system can communicate, but what it must physically do in order to communicate it.
%% ===== end conclusion.tex =====
\appendix
\bookmarksetup{startatroot}
%% ===== appendixA.tex =====
\chapter{Mathematical Conventions}
\label{app:conventions}
This appendix records the calibrations, units and symbols needed to compare the stationary transport models with the driven optical models. Local definitions and hypotheses take precedence, and a shared symbol does not identify the physical resources of different models.

\section{Common Notation, Units and Matrix Conventions}
\label{sec:appA-common}
In Eq.~\eqref{eq:recordset}, $p\in\mathcal P$ denotes an admissible preparation and realization, $\mathcal R(p)$ its resource vector, $\mathcal O(p)$ its record and $\mathfrak O(r)$ the set of records attainable with budget $r$. Resource inequalities are componentwise unless a scalar cost is specified. A product bound does not determine the minima of the individual resources, and attained, limiting and relaxed optima must be distinguished.

\begin{longtable}{@{}p{0.25\textwidth}p{0.69\textwidth}@{}}
\toprule Symbol & Convention \\\midrule\endhead
$A^\dagger$, $A^*$ & Hermitian adjoint for matrices and Hilbert-space operators; for a scalar $z$, $z^*=\bar z$. A transpose alone is denoted by $A^{\mathsf T}$ where needed.\\
$\Real A$, $\Imag A$ & Hermitian parts $(A+A^\dagger)/2$ and $(A-A^\dagger)/(2i)$ in operator identities; ordinary real and imaginary parts for scalars.\\
$A\succeq B$ & $A-B$ is positive semidefinite; $A\succ B$ means strictly positive definite in finite dimension. This is not entrywise order.\\
$|A|$, $\sigma_j(A)$ & $|A|=(A^\dagger A)^{1/2}$; singular values listed in nonincreasing order.\\
$\|A\|_{\op}$, $\|A\|_{\Frob}$, $\|A\|_1$ & Largest singular value, $(\tr A^\dagger A)^{1/2}$ and $\tr|A|$, respectively. An unadorned matrix norm in operator estimates is the operator norm.\\
$\|f\|_2^2$ & Integral of the squared Euclidean or Hilbert-space norm over the specified time or space interval. For a finite vector, the Euclidean norm.\\
$\lambda^\downarrow(A)$ & Eigenvalues of a Hermitian matrix sorted in nonincreasing order. For real vectors $a,b$, $a\prec b$ means the partial-sum inequalities and equality of the total sums; $a\prec_w b$ omits the total-sum equality.\\
$H^1$, $H^1_0$, $\operatorname{TV}$ & Square-integrable functions with square-integrable weak first derivative; the zero-trace subspace on the indicated interval; total variation in the specified scalar or operator norm. Zero extension is stated when boundary jumps are counted.\\
\bottomrule
\end{longtable}
Functions of positive matrices are defined by the spectral calculus \cite{HornJohnson1991}, whereas the branch of the scattering logarithm is fixed by the high-energy reference normalization. Determinants with infinitely many channels require the trace-class or other analytic hypotheses of Chapter~\ref{ch:spectral-resources}.

The Fourier sign in the stationary comparisons is $e^{-i\omega t}$. We use $\ln$ for natural logarithms and $\log_2$ for binary logarithms. A convenient continuous-time Fourier pair is
\[
 \widehat f(\omega)=\int_{\mathbb R} f(t)e^{i\omega t}\dd t,\qquad
 f(t)=\frac1{2\pi}\int_{\mathbb R}\widehat f(\omega)e^{-i\omega t}\dd\omega.
\]
For square-integrable signals, $\int\|f\|^2\dd t=(2\pi)^{-1}\int\|\widehat f\|^2\dd\omega$. A real signal has conjugate negative-frequency coefficients, so folding its squared Fourier density onto positive frequencies introduces a factor of two. Neither a folded density nor a count of real quadratures is automatically a count of independent complex optical modes; the explicit convention for modes and noise used in Chapter~\ref{ch:joint-resources} is recorded in Section~\ref{sec:appA-optical} below.

The SI constants used for restoring dimensions and for device comparisons are defined in the International System of Units \cite{BIPMSI2019}. The following values are exact in the SI, the speed of light since 1983 and the other three since 2019:
\begin{align*}
 c&=299\,792\,458\ {\rm m\,s^{-1}}, & h&=6.62607015\times10^{-34}\ {\rm J\,s},\\
 e&=1.602176634\times10^{-19}\ {\rm C}, & k_B&=1.380649\times10^{-23}\ {\rm J\,K^{-1}}.
\end{align*}
Here $e$ is the positive elementary charge, $\hbar=h/(2\pi)$, and an electronvolt is $1.602176634\times10^{-19}$ J. The symbol $v$ for a carrier speed need not denote the vacuum speed $c$. Angular and ordinary frequency are related by $\omega=2\pi f$, and a spectral energy variable satisfies $E=\hbar\omega$ when the two variables describe the same physical frequency; a derivative with respect to energy therefore becomes a time only once the factor $\hbar$ is supplied.

\section{Stationary Transport, Reference Frames and Spectral Resources}
\label{sec:appA-transport}
The carrier readouts of Chapter~\ref{ch:causal-transport} use the Pauli matrices $\alpha=\tau_3$, $\beta=\tau_1$ and $\beta_5=\tau_2$. In a normalized preparation, $D=\langle\alpha\rangle$, $S=\langle\beta\rangle$ and $P_5=\langle\beta_5\rangle$, and for a pure state the three readouts have unit squared norm. The signed carrier readout $S$ need not be the positive proper-time rate of a classical worldline. On the free positive-energy mass shell with equal speeds, where $p$ now denotes the physical momentum and $m$ the energy-gap parameter rather than a mass in kilograms, $D=vp/E$, $S=m/E$ and $P_5=0$. In the two-band envelope calibration $m=E_g/2$ and $v=\sqrt{E_g/(2m^*)}$, with $m^*$ the band-edge mass. The underlying envelope model and its finite energy range are established independently of this notation \cite{Kane1957}.

\begin{longtable}{@{}p{0.25\textwidth}p{0.69\textwidth}@{}}
\toprule Symbol & Transport convention (Chapters~\ref{ch:causal-transport}--\ref{ch:finite-inference}) \\\midrule\endhead
$x,L,E,E_0$ & Spatial coordinate, length between fixed reference faces, spectral energy, reference energy.\\
$N,J,U$ & Number of channels per direction, flux signature $J=\diag(I_N,-I_N)$, spatial transfer matrix.\\
$\mathsf S,r,t,r',t'$ & Full scattering matrix and its reflected/transmitted blocks; primes on these blocks indicate incidence from the opposite side.\\
$G,\mathcal A,T_j$ & $G=t^\dagger t=\mathcal A^\dagger\mathcal A$; calibrated forward amplitude; eigenvalues of $G$.\\
$M,V_\pm,W_\pm,C$ & Local directional coupling, same-direction potentials, their unitary gauge factors, and $C=W_-^\dagger MW_+$ in the equal-speed gauge. In unequal-speed spectral formulas $W_\pm$ instead denote positive slowness matrices.\\
$Q,Q_W,\tau_g,\tau_{\rm tot}$ & Fixed-face Wigner--Smith matrix, residence matrix restricted to a spatial window, scalar transmission-phase time, derivative of the continuous total transmission phase in its specified normalization.\\
$\Psi,P,K$ & Scattering frame, $P=\Psi^\dagger\Psi$, conserved flux form $K=\Psi^\dagger J\Psi$. Here $P$ is not power.\\
$\zeta_j,q_j$ & $\zeta_j=\operatorname{arcosh}(1/\sqrt{T_j})$; scalar variational path in the equal-speed problem of Chapter~\ref{ch:optimal-times}.\\
$\mathcal M,\mathcal C,m_*,\mathcal C_*$ & Directional integrated coupling matrix, its trace, local operator-norm cap, squared Frobenius-integral budget.\\
$\mathscr B(E),J_2,\mathscr J$ & Logarithmic transmission loss, its second energy moment, scalar gauged derivative-plus-quartic resource in Eq.~\eqref{eq:moment}.\\
$\epsilon,E_c$ & Error tolerance and half-width of a centered measured energy band in Chapter~\ref{ch:finite-inference}; they are neither a physical decay constant nor an optical bandwidth.\\
$P,Q$ (scalar budgets) & In Chapter~\ref{ch:sharp-transmission}, the two integrated nonnegative off-diagonal actions. Neither is the matrix $P(x)$ or the Smith time matrix $Q$.\\
$I,\Lambda,\zeta,J_f$ & Integrated intrinsic attenuation, Perron exponent, lead-calibrated singular exponent and reference-frame action in the scalar positive-cone comparison; these quantities need not coincide.\\
$D_{\w},S_{\w},P_{5,\w}$ & Conditional weak readouts in the common flux calibration; their ratios define the three local clocks. They are generally complex, not three coordinate times.\\
$P(x),P_0,J_0,B$ & In Chapter~\ref{ch:calibrated-realizability}, the normalized positive path, its initial endpoint, normalized signature and path mean. Here $P(x)$ denotes the congruence-normalized path, not the unnormalized Gram matrix in Chapter~\ref{ch:causal-transport}.\\
$a=m_*L,\ z=a/n$ & Dimensionless cap and mesh action in the fixed-cap path certificate. The matrix-path $q_j$ in Chapter~\ref{ch:calibrated-realizability} denotes the single-pair time cost, not the scalar variational coordinate.\\
$\mathcal P_T,\mathscr C_2$ & Transmission spin polarization and the second spectral difference of three calibrated spin-channel records in Chapter~\ref{ch:spectral-resources}.\\
\bottomrule
\end{longtable}

In the stationary equal-speed model $\hbar=v=1$. In physical units the Hamiltonian in a fixed directional basis reads $-i\hbar v J\partial_x+B(x)$ with a Hermitian energy matrix $B$. Setting $M_{\rm en}=B_{-+}$, the off-diagonal coupling in the spatial generator is $M_{\rm en}/(\hbar v)$, of dimension inverse length, and an energy-valued gauged mass $C_{\rm en}$ is obtained by the same unitary transformations with $V_{\pm,\rm en}/(\hbar v)$ in their generators. For a chosen length unit $\ell$, the dimensionless coordinates and parameters are $\xi=x/\ell$, $\widetilde E=E\ell/(\hbar v)$ and $\widetilde M=M_{\rm en}\ell/(\hbar v)$, and the corresponding physical time unit is $\ell/v$. The dimensionless squared resource $\int\tr(\widetilde M^\dagger\widetilde M)\dd\xi$ is thus $\ell/(\hbar v)^2$ times the physical integral of the squared energy, and the norm cap scales by $\ell/(\hbar v)$. This procedure fixes the conversion without identifying an energy-valued mass with the inverse-length generator.

For fixed faces, the absolute phase calibration has $t=e^{iEL/(\hbar v)}I$ in the free equal-speed case and
\[
 Q=-i\mathsf S^\dagger\partial_\omega\mathsf S
   =-i\hbar\mathsf S^\dagger\partial_E\mathsf S,\qquad Q_{\rm free}=\frac{L}{v}I.
\]
The Wigner and Smith traditions underlying these definitions are discussed in Chapter~\ref{ch:causal-transport} \cite{Wigner1955,Smith1960}. Smith's collision lifetime is defined relative to a free reference, whereas the fixed-face quantity used here includes the propagation contribution, and removing the phase or an energy-dependent port calibration changes the derivative. The phase time of a transmission element, a conditional clock derivative, an eigenvalue of $Q$ and the arrival of the earliest causal front are not interchangeable. In the equal-speed unit-flux normalization the residence integral has the same time units as $Q$ once the common speed is restored. For unequal speeds one must use the density weight specified in the corresponding model, not the equal-speed formula with an averaged velocity.

In the scalar positive-cone comparison the integrated actions are dimensionless, whereas the physical coupling before spatial calibration is energy-valued. In the complete-record problem the normalized path and its mean are dimensionless, and the speed of the path in Thompson's order metric is bounded by twice the spatial coupling cap. The normalization is a congruence at the fixed reference energy and does not identify a path at one energy with a broadband realization. The local clocks of Chapter~\ref{ch:causal-transport} are response integrals under independently calibrated perturbations. For fixed energy-valued perturbations, their length in natural units is converted to physical time with the common speed, as above, whereas a global differentiation of a changing lead basis may introduce additional terms. In the optical examples of Chapter~\ref{ch:optimal-times}, $k_y/\omega$ is fixed for the fixed-angle derivative, whereas the fixed-transverse-momentum derivative is a different observable. The phase index, group index and energy weights $w_p=\partial_\omega(\omega p)$ are not interchangeable.

The ordinary first trace invariant in Chapter~\ref{ch:spectral-resources}, Eq.~\eqref{eq:trace}, is calibrated on the full real energy axis; for the underlying inverse-scattering theory see \cite{AKNS1974}. For $E$ in joules and $M_{\rm en}$ in joules, its dimensional form is
\[
 \int_{\mathbb R}-\ln\det G(E)\dd E
 =\frac{\pi}{\hbar v}\int_0^L\tr(M_{\rm en}^\dagger M_{\rm en})\dd x.
\]
Both sides are energies. In the same equal-speed, reference-gauged model the right side of the operator extinction comparison \eqref{eq:extinction} is $(\pi/(\hbar v))\int C_{\rm en}^\dagger C_{\rm en}\dd x$. The second moment in Eq.~\eqref{eq:moment} has different units from the first: in dimensionful energy variables its scalar expression, obtained by rescaling that equation, is
\[
 \int E^2\mathscr B(E)\dd E=\frac\pi4\int_0^L
 \left(\hbar v\,|C_{\rm en}'|^2+\frac{|C_{\rm en}|^4}{\hbar v}\right)\dd x.
\]
It has units of energy cubed and requires regularity of the gauged mass, not merely a bounded gap. In an unequal-speed model with positive physical speeds $v_j,u_i$, the full-spectrum calibration is Eq.~\eqref{eq:physical-weightedtrace}, with weights $2\pi/[\hbar(v_j+u_i)]$ on the squared energy coupling; neither the flux normalization nor the slowness matrices can be dropped. All these relations concern ideal carrier models on their stated spectral domain, and a semiconductor envelope approximation valid over a finite band does not by itself justify integrating its extrapolation to infinite energy.

In a lossless stationary problem the attenuation of a coherent forward amplitude and the opacity $\mathscr B$ measure reflection and channel mixing, not absorbed optical energy. The finite-band estimates of Chapter~\ref{ch:finite-inference} require their declared reference, independent constraints on the material tail, a data-error norm and a regularity class. A uniform deterministic error on a band is not the standard deviation of independent noisy samples, and convergence of one observable cannot be converted into convergence of the coupling in a stronger norm without a theorem under the corresponding hypotheses.

\section{Photonic Information, Control and System Accounting}
\label{sec:appA-optical}
The photon-normalized envelopes of Chapter~\ref{ch:photonic-information} follow the usual conventions of temporal coupled-mode theory and quantum input--output theory \cite{Haus1984,Fan2003,GardinerCollett1985}. A narrow-band optical carrier at $\omega_0$ has photon energy $e_\gamma=\hbar\omega_0=hc/\lambda_0$, with $\lambda_0$ its vacuum wavelength. The squared internal amplitude is a photon number and the squared port amplitude a photon flux. A common direct output or displacement is included in the physical power balance even if it is removed from an information comparison.

\begin{longtable}{@{}p{0.24\textwidth}p{0.70\textwidth}@{}}
\toprule Symbol & Optical convention (Chapters~\ref{ch:photonic-information}--\ref{ch:joint-resources}) \\\midrule\endhead
$a_m,y_m,s_{\rm in}$ & Internal coherent amplitude for message $m$, observed output amplitude, full incident port amplitude. $\|a_m\|^2$ is a photon number; $\|y_m\|^2$ and $\|s_{\rm in}\|^2$ are photons per second.\\
$h_m,\Delta h_m,\Gamma_m,C$ & Hermitian angular-frequency generator, its modulation, nonnegative internal loss matrix, fixed observed output coupling. $h_m,\Gamma_m$ have units $\mathrm{s}^{-1}$, $C$ has units $\mathrm{s}^{-1/2}$.\\
$A_m,A,P_{\rm abs}$ & $A_m=\int a_m^\dagger\Gamma_m a_m\dd t$, $A=\mathbb E A_m$ in photons, $P_{\rm abs}$ mean absorbed power in watts when loss is thermalizing.\\
$\gamma,\kappa,\beta$ & Intrinsic photon-number loss rate, external photon-number coupling rate and field-amplitude damping rate, with $2\beta=\gamma+\kappa$ for the scalar ring.\\
$\delta,d,c_d$ & Peak angular-frequency modulation, dimensionless loss-normalized material contrast in the variance theorem, $c_d=(\sqrt{1+d^2}-1)/2$. In the scalar fixed-loss convention $d=2\delta/\gamma$.\\
$\eta,\eta_L$ & Optical power (photon-number) transmission of the link, electrical-to-optical laser efficiency; field attenuation is $\sqrt\eta$, not $\eta$.\\
$P_{\rm in},P_{\rm pump},P$ & Specified incident, pump or bus optical power, at the relevant reference plane. They are not automatically wall-plug power.\\
$F_m,\mathsf L,\sigma_j$ & Exact source $-i\Delta h_m a_m$, source-to-output map of Eq.~\eqref{eq:source}, its singular values. A source relaxation need not be physically attainable.\\
$G(n),\mathcal G(n),S_2$ & Bosonic entropy in nats, the same entropy in bits, von Neumann entropy in bits.\\
$B,N,M,K_{\rm out}$ & Accessible complex receiver mode density (per second), finite internal dimension, active mode count in the mode-count model, aggregate readout coupling $\tr C^\dagger C$ in the common-budget model. They are not equivalent counts.\\
${\mathcal W_0(L),\mathcal W(L)}$\par $\mathcal C_0(L),\widetilde{\mathcal C}(L)$ & Real normalized waveform sets with zero or free final endpoint (both start at zero), and their coherent-state ensemble entropy suprema. Here $L$ is normalized duration, not a transport length.\\
$c_*,c(b)$ & Normalized long-duration waveform constants with unit derivative or unit leaky-drive bound. The scaled leakage $b$ is dimensionless.\\
$\nu,S_e,I_{\rm ref},I_D$ & Noise variance per quadrature/mode in the specified receiver model, one-sided electronic current noise spectral density, reference photocurrent, electronic bias current.\\
$R,R_b,s_*,m$ & Reliable information rate, raw bit rate for deadline models, maximum control slope (angular frequency per second), prescribed number of bit periods in a decision deadline where used.\\
\bottomrule
\end{longtable}
For a common optical block of physical duration $\mathcal T$, the time-averaged absorbed power is $P_{\rm abs}=e_\gamma A/\mathcal T$. The stored energy at the beginning and at the end must be included unless a valid limiting or reset argument removes it. In the passive input accounting of Eq.~\eqref{eq:dynamics}, the incident photon count, all output counts and the absorbed count balance against the change in the stored photon number, and the same absorbed energy must not be added a second time to the wall power used to generate the incident light.

The scalar calibration of a single resonance with energy linewidth $\gamma+\kappa=2\beta$ has the loaded quality factor $Q_L=\omega_0/(2\beta)$, which is not the transport time matrix $Q$. The power response $1/(\beta^2+\omega^2)$ falls to half its maximum at $|\omega|=\beta$ and has full width $2\beta$ in angular frequency, or $\beta/\pi$ in hertz; the actual electrical or electro-optic bandwidth may differ. For small resonance shifts about a wavelength $\lambda_0$,
\[
 \Delta\omega_0=-\frac{2\pi c}{\lambda_0^2}\Delta\lambda_0+O((\Delta\lambda_0)^2).
\]
The displayed first-order coefficient converts a wavelength tuning coefficient in meters per volt into an angular-frequency tuning coefficient in radians per second per volt. A detuning defined as laser minus resonance has the opposite sign, and the convention for the driven equation in each calculation determines which sign is used. A peak voltage amplitude is not a peak-to-peak voltage, and this difference must be carried through all quadratic power calculations.

For a coherent state of a single normalized complex mode \cite{Glauber1963}, the squared norm of the displacement is the mean photon number, and the squared overlap of two states is $\exp(-|f-g|^2)$. In quadratures with $[X,P]=i$ the vacuum variances are $1/2$ and the mean displacement is $(\sqrt{2}\Real f,\sqrt{2}\Imag f)$; for a multimode waveform the squared norm is the $L^2$ norm. In bits the entropy $G(n)=(n+1)\ln(n+1)-n\ln n$ becomes $\mathcal G(n)=G(n)/\ln2$, with $0\ln0=0$. These conventions and the coding theorem are established tools of information theory \cite{Shannon1948a,Shannon1948b,Holevo1998}, and a fixed measurement generally does not reach the optimal rate of joint measurements. In Chapter~\ref{ch:joint-resources} the convention for real drives at positive angular frequency uses the mode density $1/\pi$ per unit time and unit angular frequency, with $\langle v^2\rangle=\pi^{-1}\int_0^\infty S(\omega)\dd\omega$. The corresponding convention for reference shot noise uses the one-sided current noise density $2e I_{\rm ref}$ and $\nu=1/2+S_e/(4eI_{\rm ref})$, where $S_e$ is expressed per hertz and evaluated at the ordinary frequency $\omega/(2\pi)$; integrating a one-sided noise density per hertz over angular frequency requires $\dd\omega/(2\pi)$. A thermal noise parameter of a quantum mode and the equivalent noise of a fixed quadrature receiver are specific to their models and not automatically interchangeable.

In standard receiver analysis \cite{Personick1973,Sackinger2017}, a useful one-sided optical noise-equivalent power is $\mathrm{NEP}=\sqrt{S_e}/R_d$ for a detector responsivity $R_d$ in amperes per watt. For a normalized electrical filter $H(f)$ with $H(0)\ne0$, the equivalent noise bandwidth for white one-sided noise is $\int_0^\infty |H(f)/H(0)|^2\dd f$, which is not necessarily the reported 3 dB bandwidth. The carrier, reference and bias powers in a noise model must use the same calibration and the same operating point; in particular, the 2024 two-segment ring and the low-rate integrated array used in Part III have different device and receiver models.

\begin{longtable}{@{}p{0.24\textwidth}p{0.70\textwidth}@{}}
\toprule Symbol & Electrical and system convention (Chapters~\ref{ch:joint-resources}--\ref{ch:ai-interconnects}) \\\midrule\endhead
$J_j,X_j,p_j$ & Junction voltage, drive command or rail voltage, port-node voltage in the four-node model. $J_j$ is not the flux signature.\\
$C_j,C_{p,j},R_j,R_{d,j}$ & Junction and port parasitic capacitances (F), junction and driver resistances ($\Omega$).\\
$g_j,u,q$ & Tuning per volt (wavelength or angular frequency as specified), effective tuning trajectory $u=\sum_jg_jJ_j$, total junction charge $q=\sum_jC_jJ_j$.\\
$E_J,P_J$ & Series-resistor heat $E_J=\int\sum_j R_j C_j^2|\dot J_j|^2\dd t$, and its time-averaged power for the stated model. The complete drive supply work is a different quantity.\\
$T_s,T_b,D_{\rm rt}$ & Symbol duration, raw bit period, feedback round-trip duration. A symbol interval is not a receiver decision or retry latency.\\
$P_0,p(r),r$ & Static lane power, feasible lane power curve or explicitly identified lower surrogate, per-lane rate. Here $r$ is not reflection.\\
$N,K,s$ & Working lanes, lane count or number of modes as locally defined, spare lanes in yield model (not the same as a charge-recovery scale factor).\\
$P_{\rm partial},R_{\rm good}$ & Partial wall-power accounting, correctly delivered information rate in the stipulated pipeline.\\
$C_{\rm th},G_{\rm th},\theta$ & Thermal capacitance (J/K), conductance (W/K), temperature offset (K).\\
$d,F_{\rm task}$ & Communication volume per AI task (bits) and task completion rate (tasks/s). Here $d$ is not optical material contrast.\\
\bottomrule
\end{longtable}
The detailed conventions for devices and supply work are those of Chapter~\ref{ch:record-preserving-control}, and the accounting boundary of the complete link is discussed in Chapter~\ref{ch:ai-interconnects}. For an ordinary positive optical power $P$, $P_{\rm dBm}=10\log_{10}(P/(1\,\mathrm{mW}))$. A power loss $L_{\rm dB}$ multiplies power by $10^{-L_{\rm dB}/10}$; an amplitude with power proportional to its squared norm is multiplied by $10^{-L_{\rm dB}/20}$. The decibel is used as in communication engineering; the SI brochure lists it among the units accepted for use with the SI \cite{BIPMSI2019}, whereas the 1 mW reference of the dBm is a convention of the field. A power cost in watts divided by a rate in bits/s is an energy in joules per bit. In particular $1\,\mathrm{mW}/(1\,\mathrm{Gb/s})=1\,\mathrm{pJ/bit}$, and $1\,\mathrm{W}/(1\,\mathrm{Tb/s})=1\,\mathrm{pJ/bit}$. Raw binary throughput and symbol rate coincide only for one raw bit per symbol; PAM4 has two raw bits per symbol before coding and other overhead. A link-level energy per correctly delivered bit uses net goodput rather than the gross line rate.

System accounting distinguishes incident optical power, local heat, electrical supply work (including any returned work that can actually be reused), receiver bias, the electrical input of the laser, control and coding. The same flow of energy must not be counted twice simply because it crosses two of these boundaries; conversely, an omitted reference, controller or feedback path is not a resource of zero power. The system budgets of Part III remain conditional models, and the symbol conventions alone neither validate their numerical parameters nor establish the feasibility of a device.
%% ===== end appendixA.tex =====
%% ===== appendixB.tex =====
\chapter{Analytical and Variational Methods}
\label{app:analytic-methods}
The following calculations support the trace, variational and optical resource results of the numbered chapters. They specialize established analytical tools to the normalization, matrix constraints and source budgets used in this book.

\section{Analytic Scattering and Spectral Estimates}
\label{sec:appB-scattering}
These calculations concern the all-open, energy-independent carrier in Appendix~\ref{app:conventions}. The identities used here belong to the defocusing Zakharov--Shabat (AKNS) trace hierarchy \cite{ZakharovShabat1972,AKNS1974,FaddeevTakhtajan1987}, written in the resource normalization of Chapter~\ref{ch:spectral-resources}. The expansion at a large imaginary spectral parameter follows the approach of \cite{KillipVisanZhang2018,KochTataru2018}; the limiting step, which uses positivity and monotone convergence instead of assuming a finite moment, is the standard sum-rule device of \cite{DeiftKillip1999,KillipSimon2003}. None of these identities extends without change to dissipative or frequency-dependent effective Hamiltonians.

Consider first a smooth scalar $C$ supported strictly within $(0,L)$, in units $\hbar=v=1$. Write $F$ for the right-outgoing Riccati variable of \eqref{eq:riccati}, and evaluate it at $z=i\eta$, $\eta>0$. With $a=2\eta$ the equation and terminal condition are
\[
 F'=aF+iC+i\overline C F^2,\qquad F(L)=0.
\]
To extract the first and third trace coefficients, substitute $F=a^{-1}f_1+a^{-2}f_2+a^{-3}f_3+\cdots$. Matching powers gives
\begin{align*}
 f_1&=-iC, & f_2&=f_1'=-iC',\\
 f_3&=f_2'-i\overline C f_1^2=-iC''+i|C|^2C.
\end{align*}
The truncated expansion vanishes at $L$, and its differential residual is $O(a^{-3})$ uniformly for a smooth compactly supported profile. Integrating the residual against the terminal kernel $e^{-a(s-x)}$ gains an additional factor $a^{-1}$, and the remaining nonlinear difference has Lipschitz coefficient $O(a^{-1})$ in a ball containing both the exact and the approximate Riccati solution; the integral inequality then gives a uniform remainder $O(a^{-4})$. The argument uses a large positive imaginary spectral parameter, not an expansion in real energy near a resonance.

The calibrated transmission logarithm $g=\log\mathcal A$ obeys $g=-i\int_0^L\overline C F\dd x$. Thus
\begin{align*}
 g(i\eta)={}&-\frac{1}{a}\int_0^L|C|^2\dd x
 -\frac{1}{a^2}\int_0^L\overline C C'\dd x\\
 &+\frac{1}{a^3}\int_0^L (|C|^4-\overline C C'')\dd x+O(a^{-4}).
\end{align*}
The real part of the second integral vanishes by the endpoint conditions. Integration by parts in the third gives
\begin{equation}\label{eq:appB-third}
 \Real g(i\eta)=-\frac{\mathcal C}{2\eta}+\frac{\mathscr J}{8\eta^3}+O(\eta^{-4}),
 \qquad \mathscr J=\int_0^L (|C'|^2+|C|^4)\dd x.
\end{equation}
For a complex profile the imaginary part of the second coefficient need not vanish, so it may not be discarded before the real part is taken.

The bounded harmonic logarithm of Chapter~\ref{ch:spectral-resources} has the Poisson representation
\[
 \Real g(i\eta)=-\frac{1}{2\pi}\int_{\mathbb R}\frac{\eta\mathscr B(E)}{E^2+\eta^2}\dd E.
\]
We use the first trace identity \eqref{eq:trace}, already established, rather than a formal series integrated over the entire real line. Subtracting its contribution yields the exact relation
\[
 2\pi\eta^3\left(\Real g(i\eta)+\frac{\mathcal C}{2\eta}\right)
 =\int_{\mathbb R}\frac{\eta^2 E^2}{E^2+\eta^2}\mathscr B(E)\dd E.
\]
The integrand is nonnegative and increases to $E^2\mathscr B(E)$, so \eqref{eq:appB-third} and monotone convergence give the factor $\pi/4$ in \eqref{eq:moment} without assuming in advance that the second moment is finite. The derivation is for smooth compactly supported $C$; the extension to $H^1_0$ in the chapter uses the trace theory rather than a pointwise expansion involving $C''$ for a merely $H^1$ function. In particular, a jump discontinuity must not be inserted into the calculation of the higher coefficients.

For unequal velocities, the inverse gap weight in Theorem~\ref{th:weightedtrace} can be evaluated without forming a Kronecker matrix. With $W_\pm\succ0$, for any rectangular matrix $X$ set
\begin{equation}\label{eq:appB-sylvester}
 Y=\int_0^\infty e^{-sW_-}X e^{-sW_+}\dd s.
\end{equation}
Integrating the derivative of the integrand gives $W_-Y+YW_+=X$. The integral converges in norm, and uniqueness follows either by diagonalizing the two positive matrices separately or from the positivity of the Sylvester operator for the Frobenius inner product. With $W_+=U_+\diag(a_j)U_+^\dagger$ and $W_-=U_-\diag(b_i)U_-^\dagger$, put $\widehat X=U_-^\dagger XU_+$. Then
\[
 (U_-^\dagger YU_+)_{ij}=\frac{\widehat X_{ij}}{a_j+b_i},\qquad
 \tr(X^\dagger Y)=\sum_{ij}\frac{|\widehat X_{ij}|^2}{a_j+b_i}.
\]
Equivalently, the latter quadratic form is $\int_0^\infty\|e^{-sW_-/2}Xe^{-sW_+/2}\|_{\Frob}^2\dd s$. This is an evaluation of the weight in \eqref{eq:weightedtrace}, not a further trace identity, and it makes positivity explicit even when the coupling is not diagonal in the bases of the slow channels. A change of basis rotates $X$ together with the corresponding $W_\pm$, and using the unrotated matrix entries in the diagonal formula would change the resource.

A different analytic estimate enters the finite-band certificate of Theorem~\ref{th:data}. For $E_c>\mu>0$, the needed integral is elementary:
\begin{align*}
 \frac{E^2}{(E^2-\mu^2)^2}
 &=\frac{\dd}{\dd E}\left[-\frac{E}{2(E^2-\mu^2)}
 +\frac{1}{4\mu}\ln\frac{E-\mu}{E+\mu}\right],\\
 \int_{E_c}^\infty\frac{E^2\dd E}{(E^2-\mu^2)^2}
 &=\frac{E_c}{2(E_c^2-\mu^2)}+\frac{1}{4\mu}\ln\frac{E_c+\mu}{E_c-\mu}.
\end{align*}
With $x=\mu/E_c$ the expression equals $[1/(1-x^2)+\artanh(x)/x]/(2E_c)$, a form that has the continuous limit $1/E_c$ at $x=0$ and avoids subtracting nearly equal quantities for small $x$. Multiplication by $\mathcal V^2/2$ gives the tail in \eqref{eq:data}, whose expansion for fixed $\mu,\mathcal V$ is $\mathcal V^2/(2E_c)+\mathcal V^2\mu^2/(3E_c^3)+O(E_c^{-5})$. This is a tail enclosure for a real mass with an independently supplied total-variation bound, not an enclosure for arbitrary complex or energy-dependent potentials.

The other finite-band estimate of Chapter~\ref{ch:finite-inference} uses the logarithm of a probability matrix. To evaluate its slack at small reflection, set $D=I-G$ with $0\preceq D\preceq dI$ and $d<1$. The positive series
\[
 -\ln\det(I-D)-\tr D=\sum_{k=2}^\infty\frac{\tr D^k}{k}
\]
 is bounded by $\tr D^2/[2(1-d)]$, which also explains why, at small reflection, the trace slack should not be computed by subtracting two large and almost equal rounded values. For a finite sum through order $p\ge2$, the positivity of the eigenvalues and the geometric series bound the omitted series by $\tr D^2 d^{p-1}/[(p+1)(1-d)]$. This is a scalar trace enclosure and must not be substituted for an operator logarithm with a different ordering of noncommuting matrices; the full resource comparison remains the one in \eqref{eq:finiteG}.

\section{Positive-Matrix Paths and Variational Certificates}
\label{sec:appB-variational}
The path reduction in Theorem~\ref{th:multiopt} depends on the geometry of the positive cone and on the two independently calibrated resources in \eqref{eq:metric}. The geometric mean and its Riemannian interpretation are standard \cite{BhatiaHolbrook2006}, and the distinction between the Riemannian midpoint and the possibly nonunique midpoint in the Thompson metric is discussed by Lim \cite{LimThompson2013}. The following details concern the actual scalar variational problem after the matrix symmetries have been used; in particular, they do not imply a decoupled optimum for the weighted objective with unequal speeds.

Let $q_0,q_1$ be two endpoint values on a cell of width $h$, $\Delta=q_1-q_0$, and $|q'|\le 2m_*=:K$, with $|\Delta|\le Kh$. The upper and lower pointwise envelopes on $0\le x\le h$ are
\begin{align*}
 U(x)&=\min(q_0+Kx,q_1+K(h-x)),\\
 D(x)&=\max(q_0-Kx,q_1-K(h-x)).
\end{align*}
If $\ell(x)=q_0+\Delta x/h$ denotes the chord, $U-\ell$ and $\ell-D$ are triangles with maximum height $(K^2h^2-\Delta^2)/(2Kh)$. Hence their integrated areas give the mean constraint
\begin{equation}\label{eq:appB-mean}
 |d|\le\frac{Kh}{4}\left(1-\frac{\Delta^2}{K^2h^2}\right),
 \qquad d=\frac1h\int_0^h(q-\ell)\dd x.
\end{equation}
If $K=0$, the path is constant and $d=\Delta=0$, so no division by a vanishing cap is needed. This is the first of the cell constraints used after Proposition~\ref{pr:scalar}.

For the second constraint, put $u=q-\ell$, so that $u(0)=u(h)=0$ and $\int u=hd$. The cross term between the constant chord derivative and $u'$ integrates to zero. The minimum Dirichlet energy of $u$ at this mean is attained by $u_*(x)=6d\,x(h-x)/h^2$, whose mean is $d$ and for which $u_*''=-12d/h^2$: writing $u=u_*+w$, the cross term vanishes by integration by parts, since $\int w=0$ and $w$ vanishes at the endpoints. Consequently
\begin{equation}\label{eq:appB-cellenergy}
 \frac14\int_0^h|q'|^2\dd x\ge \frac{\Delta^2}{4h}+\frac{3d^2}{h}.
\end{equation}
The parabolic path that attains equality need not satisfy the speed cap, so the joint inequalities are necessary cell constraints, not a characterization of every admissible cell. Their role is to build a convex outer relaxation with Jensen's inequality for the time integral. In contrast, a piecewise-linear path with feasible nodal slopes and square budget gives a physically admissible upper construction, whose trapezoidal objective is an upper bound because $\cosh$ of a linear function is convex. Confusing these two feasible sets would reverse the direction of the numerical certificate.

For a convex differentiable $f$ on a cell, with $f'$ absolutely continuous, integrating the linear interpolation error twice gives
\[
 \frac h2[f(0)+f(h)]-\int_0^h f(x)\dd x
 =\frac12\int_0^h x(h-x) f''(x)\dd x.
\]
The right side lies between zero and $(h^2/8)[f'(h)-f'(0)]$, and the same relation holds, with the nonnegative second-derivative measure, for a convex function with finite one-sided derivatives at the endpoints. On a partition of maximum width $h$, sum over the cells. For the minimizing scalar path of Proposition~\ref{pr:scalar}, $f=\cosh q_*$ is convex and its derivative ranges between $-2m_*\sinh\zeta$ and $2m_*\sinh\zeta$, which supplies the stated trapezoidal error bound without differentiating a clipped speed at a switching point. By the Cauchy--Schwarz inequality on each cell, sampling does not increase the square budget. The discretization error and the optimization error of a finite-dimensional solver must be controlled separately.

The half-line calculation in the critical-resource theorem of Chapter~\ref{ch:finite-inference} is another instance of a scalar convex certificate. In the scaled coordinate $y$, a defect profile $w$ descends from one to zero with $|w_y|\le2b$ and half-line moment $\int_0^\infty w^2\dd y=1/8$, and the two identical end layers contribute the total resource $\tfrac12\int_0^\infty |w_y|^2\dd y$. With a moment multiplier $\mu>0$, write $s=-w_y$ for the speed on a monotone segment. Per unit decrease of $w$ the integrand of the penalized objective is $s/4+\mu w^2/s$, and minimizing it over $0<s\le2b$ gives $s=\min(2b,kw)$ with $k=2\sqrt\mu$. The primitive argument in Theorem~\ref{th:critical} makes this a lower certificate also for paths with excursions; monotonicity is used only to exhibit equality.

In the clipped branch let $d=2b/k\in(0,1)$ be the switch amplitude. The explicit layer is
\[
 w(y)=\begin{cases}1-2by,&0\le y\le y_s,\\
 d\exp[-k(y-y_s)],&y\ge y_s,\end{cases}
 \qquad y_s=\frac{1-d}{2b}.
\]
Its moment and two-layer square resource are
\begin{align*}
 \int_0^\infty w^2\dd y&=\int_d^1\frac{w^2}{2b}\dd w+\int_0^d\frac{w}{k}\dd w=\frac{2+d^3}{12b},\\
 \frac12\int_0^\infty w_y^2\dd y&=\frac12\left(\int_d^1 2b\dd w+\int_0^d kw\dd w\right)=b(1-d/2).
\end{align*}
The prescribed moment fixes $d^3=3b/2-2$, which gives the interior expression in \eqref{eq:pareto}. For $b\ge2$ the exponential $e^{-4y}$ is admissible and yields unit resource, while for $b<4/3$ even the fastest admissible descent has a moment larger than $1/8$. At the endpoint $b=4/3$ the limiting layer is the linear ramp continued by zero, but the asymptotic formula establishes neither exact feasibility for the finite targets of Chapter~\ref{ch:finite-inference} at this endpoint nor that a real material supports the increasing spatial gradients involved in the limit.

For the broadband construction of Theorem~\ref{th:mesh}, it is useful to distinguish a certified error of the exponential from a certified global optimization over its parameters. If a matrix generator $G$ satisfies $\|G\|_{\op}\le B$, the remainder of its exponential polynomial of degree $p$ obeys
\[
 \left\|e^{hG}-\sum_{j=0}^p\frac{(hG)^j}{j!}\right\|_{\op}
 \le e^{hB}\frac{(hB)^{p+1}}{(p+1)!}.
\]
Indeed $(p+1+j)!\ge(p+1)!j!$. For products of approximate layer transfers one uses the telescoping identity
\[
 A_n\cdots A_1-B_n\cdots B_1=\sum_{j=1}^n A_n\cdots A_{j+1}(A_j-B_j)B_{j-1}\cdots B_1.
\]
These errors can be propagated through the boundary equations of the transfer matrix, with the invertibility of the transmission at real energy controlled by flux conservation. The inner and outer approximations of Chapter~\ref{ch:optimal-times} have different meanings: a relaxed polynomial outer problem can supply a lower bound, but only a verified feasible physical path (or the explicitly established approximating closure) supplies the corresponding upper bound. General convex duality \cite{BoydVandenberghe2004}, moment and sum-of-squares relaxations \cite{Lasserre2001,Parrilo2003} and validated arithmetic \cite{Rump2010} are established methods for such certificates; this appendix asserts no new global solver, interval-certified numerical optimum or polynomial-time algorithm.

The complete-record path problem of Chapter~\ref{ch:calibrated-realizability} imposes an additional constraint: the path mean must match a prescribed normalized time matrix, while the endpoints encode the full fixed-energy scattering record. The Cholesky-pivot argument, the occupation-density comparison and the geometric interpolation are proved in Theorems~\ref{real:th:extrema} and \ref{real:th:certificate}; we use them here without repeating the proofs. In the latter theorem, $a=m_*L$, $z=a/n$ and the scalar order factors are
\[
 c_-(z)=\frac{1-e^{-z}}{z},\qquad c_+(z)=\frac{e^z-1}{z},\qquad c_g(z)=\frac{\tanh z}{z}.
\]
All three equal one at zero. The geometric interpolant of Eq.~\eqref{real:eq:geo} preserves the normalized flux constraint, and its exact mean uses the scalar logarithmic mean $\Phi(\lambda)=(\lambda-1)/\ln\lambda$, extended continuously by $\Phi(1)=1$. It can be evaluated as $\operatorname{expm1}(r)/r$ with $r=\ln\lambda$, and a series for small $r$ avoids cancellation. The two directed metric errors are $\ln c_+(z)=z/2+O(z^2)$ and $-\ln c_g(z)=z^2/3+O(z^4)$. Exclusion requires a lower bound on the distance to the nonconvex node set, whereas an individual admissible interpolant gives an upper bound and a physical construction. This differs both from the broadband outer relaxation discussed above and from the marginal program for the critical weak response in Chapter~\ref{ch:finite-inference}: the convex hull of an attainable set with fixed cap cannot replace the attainable set itself.

In the positive two-material ordering problem of Chapter~\ref{ch:sharp-transmission} the two material actions are fixed separately, and its occupation-measure proof and finite-layer expansion are given there. Evaluating a norm of a matrix product without preserving the two actions and the number of layer pairs would test a different extremal problem.

\medskip
\noindent\textit{Vectorial Maxwell certificates: proofs and auxiliary estimates.}

The proofs deferred from Section~\ref{sec:proper} are collected here, in the notation of that section: $\ell=r-1$, $R=r^2$, $m_R=(R+1)/2$, $d_R=(R-1)/2$, and $\Jd$ is the normalized interior residence.

\begin{proof}[Proof of Theorem~\ref{sx:th:3d}]
For the zero Fourier mode, set $e=\langle E_t\rangle$, $v=-e'$, $d=\langle D_{e,t}\rangle$. Then $e'=-v$, $v'=d=re-\ell Y_0$. The storage $V_0=(r\norm e^2+\norm v^2)/\ell$ satisfies
\[
 \Jd-[V_0(0)-V_0(D)]\ge\int_0^D\norm{v-Y_0}^2\,\dd x.
\]
Its entrance value is $c_0(1+R_0)+\Rea(a^\dagger b)$ and its exit value $c_0T_0$, with $T_0$ the zero-order transmission.

For a nonzero propagating transverse Fourier vector of magnitude $g<1$, put $k=\sqrt{1-g^2}$. Rotate coordinates to its plane of incidence and split TE and TM. Parseval and \eqref{sx:eq:contrast} allocate to TE the cost $|v|^2+g^2|e|^2+|Y_\perp|^2$, where $e'=-v$, $v'=(r-g^2)e-\ell Y_\perp$. Write $a_0=r-g^2$, $\Delta_0=\sqrt{a_0^2+\ell^2g^2}$, and
\[
 t_0=(a_0-\Delta_0)/\ell^2,\quad s_0=\sqrt{1-2t_0}/\ell,\quad p_0=s_0\Delta_0.
\]
The storage $p_0|e|^2+2t_0\Rea(e^*v)+s_0|v|^2$ has a nonnegative residual when its derivative is added to the cost, by completing the square in $Y_\perp$. More explicitly, cost plus the time derivative of storage equals $|Y_\perp-\ell(t_0e+s_0v)|^2$. Its outgoing coefficient per unit power is $m_{\rm TE}(k)=(p_0+s_0 k^2)/(2k)\ge c_0$. Indeed $\Delta_0\ge k^2+\ell$ and
\[
 \ell^2m_{\rm TE}^2
 =\frac{(\Delta_0+k^2)^2}{4k^2}
 \left(1+\frac{2(1-k^2)}{\Delta_0+k^2+\ell}\right)
 \ge r\left(1+\frac{\ell^2}{4k^2(k^2+\ell)}\right)
 \ge(r+1)^2/4.
\]

For TM let $e=E_\parallel$, $v=-iH_\perp$, $u=iY_z$, $y=Y_\parallel$, $x_0=g^2/r$, $\beta=1-x_0$. Then $e'=-\beta v+\ell g u/r$, $v'=re-\ell y$. Put $X=\sqrt r\,e$, $W=\sqrt\beta\,v$, $w=\sqrt{r\beta}$, $F=\ell^2x_0$, $H_0=\ell^2\beta$. The state equation is $X'=-wW+\sqrt F\,u$, $W'=wX-\sqrt{H_0}\,y$. Its assigned cost is $|W|^2/\beta+|u|^2+|y|^2$. A positive Riccati storage $P=\left(\begin{smallmatrix}p&t\\t&s\end{smallmatrix}\right)$ is specified by
\[
 d_0=\sqrt{w^4+rF}-w^2,\quad \eta=\sqrt{\ell^2+2d_0},\quad
 \Delta=\eta^2 F H_0+\ell^4w^2,
\]
\begin{equation}\label{sx:eq:tmP}
 p=\frac{\eta(H_0d_0+\ell^2w^2)}{\Delta},\quad
 s=\frac{\eta(\ell^2w^2+F(d_0+\ell^2))}{\Delta},\quad
 t=\frac{w(\eta^2 F-\ell^2d_0)}{\Delta}.
\end{equation}
To verify this, the stationary square completion requires
\[
 2wt-Fp^2-H_0t^2=0,\quad
 1/\beta-2wt-Ft^2-H_0s^2=0,\quad
 w(s-p)-t(Fp+H_0s)=0.
\]
Substitution using $d_0(2w^2+d_0)=rF$ gives these equations. Alternatively the positive stabilizing solution is unique by controllability and observability of the two-dimensional real system (also at $g=0$ by the oscillator coupling); its closed-loop eigenvalues have sum $-\eta$ and determinant $w^2+d_0$, giving \eqref{sx:eq:tmP} from the Hamiltonian invariant subspace. The outgoing TM storage is $m_{\rm TM}(k)=(prk+s\beta/k)/2$. Put $a_1=\ell^2/r$ and $\xi=d_0/r$. Then $x_0=\xi(2+\xi)/(a_1+2\xi)$, and direct simplification gives
\[
 \ell^2 r\beta ps=r\left[\frac1{1+\xi}
 +\frac{\xi^2}{a_1(1+\xi)^2}\right].
\]
Minimizing $r[z+(1-z)^2/a_1]$ over $0\le z\le1$ gives $r(1-a_1/4)$ for $a_1\le2$ and $r/a_1$ otherwise. The arithmetic--geometric mean yields $m_{\rm TM}\ge m$ and $m>1/\ell$ for all $r>1$; also $c_0\ge m$.

Scale every nonzero propagating modal storage by $m/m_j\le1$. Its cost inequality is preserved and outgoing values now equal $m$ times power. No incident amplitude occupies these modes. Discard the remaining nonnegative Fourier costs, including evanescent modes, and sum the boundary estimates. Since total reflection is $1-T$, the result before weakening is
\[
 \Jd\ge 2/\ell+\tfrac12\norm{a+b}^2+\gamma(1-R_0)-2mT-(c_0-m)T_0,
\]
which proves \eqref{sx:eq:main3d}.

To show a uniform strict gap, suppose a sequence with $T\to0$ and $\Jd\to2/\ell$ exists. Then $b\to-a$ and the zero-mode residual $\mathscr R=\Jd-V_0(0)+V_0(D)$ tends to zero. Project $e,v,Y_0$ onto the real quadrature obtained by multiplication by $i a^\dagger$; for the resulting scalars the entrance tends to $(0,\sqrt2)$. By \eqref{sx:eq:contrast}, pointwise cost in this projection is at least $v^2+\max(Y_0^2,e^2)$. Subtracting $2vY_0$ gives both $(v-Y_0)^2$ and $(|e|-|v|)_+^2$ as lower bounds on the residual. The equation is $e'=-v$, $v'=re-\ell v+\ell f$, $f=v-Y_0$. On any fixed compact interval the projected state converges uniformly to the ideal damped oscillator $e_*'=-v_*$, $v_*'=re_*-\ell v_*$, $e_*(0)=0$, $v_*(0)=\sqrt2$, since $\|f\|_2\to0$. If the device ends before that interval ends, extend its exit state by the same homogeneous oscillator; the exit norm is $O(\sqrt T)$, so the additional residual in the positive-part estimate tends to zero. The ideal solution has a point at which $v_*=0$ and $e_*\ne0$ (it initially moves away from zero and ultimately decays to zero, by stability). Hence its positive-part residual has strictly positive integral over some finite interval, a contradiction. This argument is uniform even as the transverse periods change.
\end{proof}

\begin{proof}[Proof of Proposition~\ref{sx:prop:asym}]
The zero-mode storage has entrance $(r/\rho_L)\norm{a+b}^2/(2\ell)+\rho_L\norm{a-b}^2/(2\ell)$. Minimizing over all $b$ gives the stated constant (complete the square); its outgoing exit value is bounded by the stated multiple of $T$. For the second assertion each left propagating order is also propagating on the right, with $k_R=\sqrt{\rho_R^2-g^2}\ge k$. For TE the ratio of right to left outgoing coefficients is $(p_0/k_R+s_0k_R)/(p_0/k+s_0k)\le1+\rho_R/\ell$. For TM it is $(prk_R/\rho_R^2+s\beta\rho_R^2/k_R)/(prk+s\beta/k)\le \rho_R^2+r^2/(\ell\rho_R)$: here $p\le s$ follows from \eqref{sx:eq:tmP}, and $\beta\ge\ell/r$. Thus exit costs are bounded uniformly by a finite constant times $T$; the left-side proof is unchanged. If $\rho_R<1$, some left propagating modes may be right evanescent and this argument does not establish the strong coefficient.
\end{proof}

\begin{proof}[Proof of Proposition~\ref{sx:prop:grazing}]
Use the same Fourier certificates in a Bloch sector with transverse momentum $g=\sin\alpha$ for the incident order (replace Fourier vectors by Bloch-shifted vectors). Set $k=\cos\alpha$. For the incident TE mode keep its unscaled storage; let $m_j=(p_0/k+s_0 k)/2$, $C_j=(p_0/k-s_0 k)/2+i t_0$. Its entrance value is $m_j(1+|b|^2)+2\Rea(C_j b)$, with harmless phase convention on $C_j$. Other reflected orders contribute at least $m$ per unit power. Scale the other certificates as before, including right outgoing orders; at fixed $k$ the incident-mode exit is $O(T)$. Thus the limiting bound is the minimum of $m_j+m+(m_j-m)z^2-2|C_j|z$ over $0\le z\le1$. For small $k$, $m_j-|C_j|\to0$, so the minimum is at $z=1$. It is $2(m_j-|C_j|)=2(p_0s_0-t_0^2)/(m_j+|C_j|)\asymp k$, since the Riccati matrix at $g=1$ is positive definite. The formulas remain finite there for fixed $r>1$.
For the opposite bound choose fixed $1<q_1<q_2\le r^2$, $K_j=\sqrt{q_j-g^2}$ and repeat high--low TE quarter-wave pairs. The decaying branch has $e=0$ at the entrance and $|v|^2=2k$ in the opaque limit. Each pair reduces the magnitude of $v$ by $K_1/K_2$. Integration of $|v|^2+(q+g^2)|e|^2$ along the two layers gives the geometric sum
\[
 \Jd_\infty=\frac{\pi k}{1-(K_1/K_2)^2}
 \left(\frac{q_2}{K_2^3}+\frac{q_1}{K_2^2K_1}\right)=O(k).
\]
Finite truncations converge by the growing/decaying transfer decomposition. Both $K_j$ remain positive at grazing. This rules out an angle-independent positive interior time floor over all incident directions.
\end{proof}

\begin{proof}[Proof of Proposition~\ref{sx:th:endpoints}]
First let the desired coefficient be a constant diagonal tensor with eigenvalues $a_1,a_2,a_3\in[1,R]$ in principal coordinates. In a laminate normal to the third principal axis put
\[
 p_i=\frac{a_i-1}{R-1}\ (i=1,2),\qquad
 p_3=\frac{1-a_3^{-1}}{1-R^{-1}},\qquad
 q_*(s)=\operatorname{diag}\big(1+(R-1)\mathbf1_{s<p_i}\big)_{i=1}^3
\]
for $0\le s<1$, extended periodically. There are at most four layers per cell and each is an endpoint tensor. The classical diagonal laminate formula gives arithmetic means in the tangential directions and harmonic mean in the normal direction, hence exactly the desired effective tensor \cite{Milton2002,WellanderKristensson2003}. Rotate back to the principal axes. For a piecewise constant coefficient use the construction separately in its subregions, respecting the transverse periodic identification. Local elliptic $H$-convergence then gives the intended tensor, and approximation of a bounded tensor by piecewise constant tensors followed by a diagonal choice yields the general case.

Here is the scattering stability and energy step. Fix the cell, thickness and frequency, away from Rayleigh cutoffs, and surround the material by fixed vacuum collars. For magnetic fields the augmented operator
\[
 -\Delta H+\nabla\times[(q_j^{-1}-I)\nabla\times H]-H
\]
is supplied with the componentwise scalar exterior outgoing Dirichlet-to-Neumann operator on the collar faces. Its divergence solves the free outgoing Helmholtz equation globally and is zero for divergence-free incident fields, by the separated exterior-mode equations. Thus a solution satisfies Maxwell. The variational form has a uniform G\aa rding inequality in $H^1$ on this bounded periodic cylinder. To see the interior part, insert a cutoff equal to one on the material and zero near the outer faces, use $q_j^{-1}\succeq R^{-1}I$ and $\int|\operatorname{curl}w|^2\le\int|\nabla w|^2$ for the compactly supported cutoff field. The derivative terms from the cutoff are bounded by an arbitrarily small multiple of the gradient norm plus a fixed $L^2$ term. The exterior DtN form has nonnegative real part after moving it to the left (evanescent orders), with propagating terms purely imaginary. The resulting coercive form after an $L^2$ shift is Fredholm with index zero by compact embedding. This argument is specific to constant magnetic permeability and the fixed nonthreshold cell; it is consistent with the fixed-frequency Maxwell homogenization and periodic variational theory of \cite{WellanderKristensson2003,Bao1997}.

If homogeneous approximating solutions exist, or unit-incident solutions become unbounded, normalize their $H^1$ norm to one. Rellich compactness gives strong magnetic $L^2$ convergence on the collared cylinder. The electric field and displacement are bounded and weakly convergent; Maxwell supplies compact curls of $E_j$ in $H^{-1}$ and $\operatorname{div}D_{e,j}=0$. The div--curl characterization of $H$-convergence identifies $D_e=qE$ for the limit. The linear outgoing condition passes in the weak formulation (equivalently by the vacuum modal equations). The limit is a solution of the homogeneous target scatterer, hence zero by target regularity. G\aa rding then contradicts unit $H^1$ norm. This proves eventual regularity and boundedness, and uniqueness identifies the entire limit. The argument for the first piecewise-constant approximation is the same, using dominated convergence on fixed test fields.

The div--curl lemma also gives $E_j^*D_{e,j}\to E^*D_e$ in distributions on the collared domain. The product is real and nonnegative. Its limiting measure has no mass at the material faces; restricting to the slab thus gives convergence of its integral. The magnetic energy converges strongly there. In the exterior vacuum the finitely many propagating coefficients converge by weak convergence and the separated mode equations. This proves both asserted observables converge.
For an opaque sequence with $0<T_k\to0$, choose the approximation of its $k$th regular target with error less than $1/k$ in residence and less than $T_k/2$ in transmission. The diagonal sequence remains regular with strictly positive transmission tending to zero. The opposite infimum inequality is the inclusion of material classes.
\end{proof}

\noindent\textit{Necessity of the four endpoint types and the oscillation defect.}
In this universal material-recovery sense all four spectral types are necessary. For example, excluding the two-high one-low family gives
\[
 2R-(q_{\rm hom})_{11}-(q_{\rm hom})_{22}+1-(q_{\rm hom}^{-1})_{33}
 \ge 1-R^{-1}.
\]
Indeed the integrand with $q$ in place of $q_{\rm hom}$ has this lower bound on all three remaining spectral types, and the classical Voigt--Reuss inequalities $q_{\rm hom}\preceq\langle q\rangle$ and $q_{\rm hom}^{-1}\preceq\langle q^{-1}\rangle$ preserve it. The target $\operatorname{diag}(R,R,1)$ violates it. Excluding the one-high two-low family, interchange the roles of the two low and two high directions and use $R-q_{33}+2-(q^{-1})_{11}-(q^{-1})_{22}$; the analogous target is $\operatorname{diag}(1,1,R)$. Excluding either scalar endpoint gives a strict trace or inverse-trace gap. These statements concern recovery of every effective tensor, not the number of types required by a particular dwell minimizer.

Endpoint microstructures need not converge to endpoint effective tensors. In fact for the regular approximating sequence above, and any nonnegative smooth compactly supported $\varphi$ on the collared region,
\[
 \lim_j\int\varphi(|D_{e,j}-D_e|^2+R|E_j-E|^2)
 =\int\varphi E^*(q-I)(RI-q)E.
\]
This follows by expanding the squares, using weak convergence and the div--curl energy convergence, and the exact endpoint identity $(R+1)E_j^*D_{e,j}=|D_{e,j}|^2+R|E_j|^2$. Thus the material slack of the limit measures precisely a combined microscopic electric/displacement oscillation. Endpoint reduction does not suppress these oscillations or imply transverse dimensional rigidity.

\noindent\textit{Grazing flux and exact modal boundary terms.}
The pointwise inequality
\[
 E^*qE\ge a|E|^2+b|D_e|^2,\qquad
 a=R/(R+1),\ b=1/(R+1)
\]
holds by spectral calculus. For a nonzero transverse wave number $g=|\mathbf g|$, a TE electric amplitude $u$ has magnetic energy $|u'|^2+g^2|u|^2$. A TM magnetic amplitude $v$ has displacement norm squared $|v'|^2+g^2|v|^2$ with harmless constant phase conventions. Parseval therefore allocates the independent positive costs $\int(|u'|^2+(g^2+a)|u|^2)$ and $\int(b|v'|^2+(1+bg^2)|v|^2)$ without double counting. The sharp trace bound for all $f\in H^1(0,L)$ is
\[
 \int_0^L(A|f'|^2+B|f|^2)\,\dd z\ge
 \sqrt{AB}\tanh\left(\frac L2\sqrt{B/A}\right)(|f(0)|^2+|f(L)|^2).
\]
It follows from solving the constant-coefficient Euler equation for fixed two-face values and taking its smaller boundary eigenvalue. Consequently for $k=\sqrt{1-g^2}$, all outgoing propagating orders with $0<k\le\epsilon$ have combined flux at most $C(R,L)\epsilon\Jd$. The proof sums the trace bounds and uses flux $2k$ times the squared TE electric or TM magnetic amplitude. The constant is independent of the number of modes and the transverse periods. By \eqref{sx:eq:thickness3d} it is uniform for bounded-energy opaque sequences.

For evanescent modes put $\kappa=\sqrt{g^2-1}$ and denote by $A_g^{\rm TE},A_g^{\rm TM}$ the sums of squared amplitudes on the two faces. Integration by parts in the exact curl equations gives
\[
 \Jd_g^{\rm TE}=2\int|H_g^{\rm TE}|^2\,\dd z+\kappa A_g^{\rm TE},\qquad
 \Jd_g^{\rm TM}=2\int|H_g^{\rm TM}|^2\,\dd z-\kappa A_g^{\rm TM}.
\]
For propagating outgoing orders the real boundary term is zero. These are signed modal contributions, not necessarily positive local energies of isolated physical materials. In particular $\sum_{0<\kappa\le\epsilon}\kappa A_g^{\rm TM}\le C'(R,L)\epsilon\Jd$. The exterior evanescent energy equals $g^2 A_g/\kappa$, so the ratio of the absolute interior boundary term to that exterior storage equals $\kappa^2/(1+\kappa^2)$. The near-threshold exterior storage can diverge without a finite negative interior boundary benefit. These estimates do not rule out constitutive coupling in a finite nonzero range of $\kappa$; the standard Wood/Rayleigh anomaly and guided resonance phenomena are discussed in \cite{MonticoneAlu2017,Bruno2017}.

An exact sufficient condition for dimensional reduction follows. If the transverse averages have vanishing normal electric component and admit a common allowed layered material, and if $2\int\sum_{g\ne0}|H_g|^2+\sum_{g>1}\kappa(A_g^{\rm TE}-A_g^{\rm TM})\ge0$, then $\Jd\ge\Jd_0$, with $\Jd_0$ the zero-mode layered residence. Flux conservation for that independent layered state ensures its transmission is no greater than the full transmission (and that there is no propagating conversion from it). In an opaque sequence this gives $\liminf\Jd\ge M_{\rm vec}$. Pure TE fluctuations with a common node of electric and displacement fluctuations satisfy the average compatibility by Lemma~\ref{sx:lem:commonexact}, and the boundary inequality is automatic. This is a restricted finite-amplitude criterion, not a general projection theorem.

\noindent\textit{Nonlinear Fourier compatibility beyond the quadratic relaxation.}
The lending diagnostics of Section~\ref{sec:proper} motivate the following exact obstruction. All formulas first refer to real transverse fields (one real quadrature of the phasor). Endpoint tensors satisfy $|E|^2=|F|^2$ pointwise.

\begin{lemma}\label{sx:th:exposed}
Suppose $E,F$ are supported in a finite symmetric set $\mathcal S$ of transverse frequencies, $g\ne0$ is an exposed vertex of its convex hull, and both coefficients at $g$ have pure TE polarization. If $|E|^2=|F|^2$ a.e., then $F_g=\pm E_g$ and $|E_g|^2-|F_g|^2=0$.
\end{lemma}
\begin{proof}
The coefficient of frequency $2g$ of the squared real-field identity is $E_g^tE_g-F_g^tF_g=0$, since the exposed-point condition forces the only pair summing to $2g$ to be $(g,g)$. Both coefficients are complex scalar multiples of the same real transverse unit vector, hence their squares agree and the scalar multiples agree up to sign. This last inference is a single-field rank constraint and does not follow from a general convex mixture of second moments.
\end{proof}
Apply the result to every real quadrature $\Rea(e^{i\theta}E)$ and its companion $F$ for endpoint materials. Comparing the square identities for the two quadratures and their sum makes the sign common to both whenever both are nonzero. Thus the original complex TE coefficients obey $F_g=\pm E_g$ as well.

Suppose the reciprocal lattice has shortest nonzero length greater than one, and put $\mathcal S_* =\{g:1<|g|\le1.08\}$. This set has at most six elements: for two distinct points the distance exceeds one, and the angle has cosine at most $(2(1.08)^2-1)/2=0.6664$, forcing angular separation greater than $48$ degrees; central symmetry makes the count even. Each is exposed in $\{0\}\cup\mathcal S_*$ since $g\cdot h/|g|\le0.6664<|g|$ for other nonzero $h$. If an endpoint Maxwell field has no other nonzero orders and is pure TE in these orders, no such order lends constitutive budget. The mean Gram residual is then zero for each quadrature, and the imaginary scalar product of the mean fields is zero by pointwise reciprocity and the common signs of the nonzero coefficients. Lemma~\ref{sx:lem:commonexact} supplies the allowed layered mean tensor (the normal mean displacement is zero and the normal mean electric field can be eliminated by Schur complement). The zero mode has independent scattering and the TE energy of the remaining modes is nonnegative. This proves $\liminf\Jd\ge M_{\rm vec}$ for this finite-support endpoint class. The reverse infimum inequality follows by approximating layered tangential tensors by endpoint laminates normal to the layers, as in Proposition~\ref{sx:th:endpoints}; these have no transverse modes. Exact absence of all higher modes is a restriction on the fields, not just on the specified material period.

With unrestricted higher modes one has a quantitative replacement. Use the orthogonal projection retaining zero order and the TE modes in $\mathcal S_*$, denoted low, and its complementary projection denoted tail. For a real quadrature define
\[
 P=\langle|E_{\rm low}|^2+|F_{\rm low}|^2\rangle,\quad
 Q=\langle|E_{\rm tail}|^2+|F_{\rm tail}|^2\rangle,\quad
 b_0=\langle|E|^2-|F|^2\rangle\ge0 .
\]
The Fourier coefficient at $2g$ of the full pointwise nonnegative slack has modulus bounded by $b_0$. Contributions of the tail to that convolution have modulus at most $2\sqrt{PQ}+Q$ by Cauchy--Schwarz. Therefore for the retained TE coefficients,
\begin{equation}\label{sx:eq:tailborrow}
 \big||E_{g,\rm TE}|^2-|F_{g,\rm TE}|^2\big|
 \le b_0+2\sqrt{PQ}+Q .
\end{equation}
Here $|a^2-b^2|\ge\big||a|^2-|b|^2\big|$ for complex scalars is essential. For $N=|\mathcal S_*|>0$ define the positive lending $\mathfrak L=d_R^2\sum_g(|E_{g,\rm TE}|^2-|F_{g,\rm TE}|^2)_+$. For endpoint materials $b_0=0$, whence
\[
 Q\ge\left(\sqrt{P+\mathfrak L/(Nd_R^2)}-\sqrt P\right)^2 .
\]
For complex fields apply this estimate separately to the real quadratures. The constraint supplies a necessary energy cost of realizing lending via modes outside the dangerous set; it does not identify their magnetic energy or prove that their total cost fully offsets the zero-mode benefit. It is stable under tails in $L^2$, not merely a formal equality for truncated Fourier polynomials.

There is also a non-saturation obstruction. If the nonzero electric modes in a real field are entirely TE, their transverse sum is a zero-mean divergence-free planar field, hence $J_\perp\nabla\psi$ for a periodic stream function. For finite smooth Fourier support it vanishes at a critical point of $\psi$. At that point $|F_0|-|E_0|\le|F_\perp|$. If $F_\perp$ has at most $N$ nonzero coefficients, then
\[
 (|F_0|-|E_0|)_+^2\le N\sum_{g\ne0}|F_g|^2 .
\]
This excludes exact lending by a purely TE electric fluctuation with no displacement-contrast fluctuation. In the presence of a tail a pointwise evaluation of that tail is not controlled by its $L^2$ norm; one must use a spatial neighborhood or the convolution estimate \eqref{sx:eq:tailborrow}. Thus material saturation, Fourier rank, and the topology of a transverse TE field explain part of the observed quadratic-relaxation gap. These are specific compatibility results; Parseval's identity, the stream-function construction and rank-constrained optimization in general are standard.

\section{Entropy Bounds and Resource Duality}
\label{sec:appB-entropy}
The entropy duals below convert a physical quadratic budget into a capacity bound. Gaussian capacity, coherent-state geometry and entropy estimates \cite{HolevoGaussian1999,Bardhan2016,Glauber1963,Wolf2006,Winter2016} are established tools, and their use in a source relaxation is distinct from the realizations with peak control in Chapters~\ref{ch:waveform-capacity} and~\ref{ch:joint-resources}.

We use the entropy in nats $G(n)=(n+1)\ln(n+1)-n\ln n$, with $G(0)=0$. For a centered ensemble of real coherent amplitudes with variance $x$ in one oscillator, the quadrature convention of Appendix~\ref{app:conventions} gives the covariance $\diag(1/2+2x,1/2)$. The Gaussian state with this covariance, which maximizes the entropy, has symplectic eigenvalue $\sqrt{1+4x}/2$, so the bound in Chapter~\ref{ch:waveform-capacity} is $G_{\mathbb R}(x)=G((\sqrt{1+4x}-1)/2)$. In contrast, a circular complex modulation with the same mean photon number permits the entropy $G(x)$. The entropy maximum can be derived from the Gaussian comparison state with the prescribed first and second moments: the expectation of its logarithm is the same in both states, and the nonnegativity of relative entropy gives the inequality. The zero-variance endpoint follows by continuity. The comparison does not imply that an ensemble with a peak-derivative constraint can actually generate the Gaussian state.

For a finite waveform ensemble, the first $J+1$ cosine modes of Lemma~\ref{lem:continuity} can be retained as a finite set of oscillators whose mean energy is bounded by the common $L^2$ norm of the amplitudes. If $\int|f'|^2\le M$, the tail has photon occupations $n_j\le A/j^2$ with $A=ML^2/\pi^2$. A simple explicit bound is available when $J\ge1$ and $A/J^2\le1$: for $0<x\le1$, $(1+x)\ln(1+x)\le2x$, so
\[
 G(x)\le x(2-\ln x).
\]
The right-hand side increases on $(0,1]$, and consequently, for $A>0$,
\begin{align*}
 \sum_{j>J}G(n_j)&\le A\sum_{j>J}\frac{2-\ln A+2\ln j}{j^2}\\
 &\le\frac{A}{J}(4-\ln A+2\ln J).
\end{align*}
Under the stated condition the final inequality follows by integrating the decreasing function over $[J,\infty)$, and the tail vanishes when $A=0$; division by $\ln2$ converts the enclosure into bits. Entropy subadditivity and the Araki--Lieb inequality bound the change due to the discarded modes by their entropy, so the estimate can be applied before an energy-constrained continuity bound on the retained oscillators. A finite number of oscillators is not itself a finite Hilbert-space dimension, and a truncation in photon number would require an additional enclosure of energy and entropy.

The bosonic dual of the source relaxation \eqref{eq:sing} is obtained from the scalar maximum
\[
 \sup_{n\ge0}\{G(n)-tn\}=-\ln(1-e^{-t}),\qquad t>0.
\]
Indeed, $G'(n)=\ln(1+1/n)$ decreases strictly from infinity to zero, giving the optimizer $n=(e^t-1)^{-1}$, and substitution proves the formula. Applied mode by mode with $t=\mu/\sigma_j^2$, it gives the singular-value dual, modes with $\sigma_j=0$ carrying no signal. This is a dual of the thermal entropy, not the classical Gaussian logarithmic dual below.

For real modulation put $x=n(n+1)$ and define $z_{\mathbb R}(t)=\sup_{n\ge0}[G(n)-tn(n+1)]$. For $t>0$ the derivative of the bracket is $\ln(1+1/n)-t(2n+1)$, strictly decreasing through zero. Thus
\[
 z_{\mathbb R}(t)=\int_0^\infty[\ln(1+1/n)-t(2n+1)]_+\dd n.
\]
For $a,b>0$, $\int_0^\infty[a-bu^2]_+\dd u=2a^{3/2}/(3\sqrt b)$, and interchanging the nonnegative integrals gives precisely $D_{\mathbb R}$ in \eqref{eq:Dr}. The integral converges, since near zero its integrand is bounded by a constant times $(1+|\ln n|)^{3/2}$ and at infinity it is $O(n^{-2})$. Finally, the minimum of $\mu+D_{\mathbb R}/\sqrt\mu$ over $\mu>0$ is $3(D_{\mathbb R}/2)^{2/3}$, attained at $\mu=(D_{\mathbb R}/2)^{2/3}$. This calculation concerns the derivative-energy relaxation of the real waveform problem; the peak bound and the finite dictionaries of Chapter~\ref{ch:waveform-capacity} remain necessary for a sharp physical constant.

In the strong-reference Gaussian measurement model of Chapter~\ref{ch:joint-resources}, the entropy integrand of a real mode is instead $h(z)=\tfrac12\ln(1+2z)$, $z\ge0$. At a price $t>0$, $h'(z)=(1+2z)^{-1}$, so the maximizing $z$ in $h(z)-tz$ is $[1/(2t)-1/2]_+$, and substitution yields
\[
 Z(t)=\begin{cases}\tfrac12[\ln(1/t)-1+t],&0<t<1,\\0,&t\ge1.\end{cases}
\]
Here the price multiplies $z$ itself. If the multiplier is written instead as a price on $2z$, the corresponding conjugate is $Z(2t)=\tfrac12[\ln(1/(2t))-1+2t]$ on $0<t<1/2$ and zero otherwise; the derivative determines which convention is in use. For the two physical constraints of Theorem~\ref{th:joint}, with $L$ and $W$ as defined there, the price on $z$ is $(a+b\omega^2)W(\omega)$ if the budget term is $L(a\delta^2+bP_J/\rho_J)$, whereas in a convention that prices $2z$ the same bound uses $2L(a\delta^2+bP_J/\rho_J)$ and $Z(2(a+b\omega^2)W(\omega))$. This factor must be kept consistently in both terms. Equation~\eqref{eq:dual} uses the conjugate $Z(t)$ above, with cutoff at $t=1$, consistently with the resource inequalities of Theorem~\ref{th:joint}, and the optimizing occupation is the stated water-filling formula; equivalently, one may keep the cutoff at $t=1/2$ and double the linear budget term. The monomial cutoff computation that follows can be expressed without any multiplier convention.

For cost $c\omega^{2k}$, $k>0$, a water-filled spectrum with positive-frequency cutoff $\Omega$ has
\[
 z(\omega)=\tfrac12[(\Omega/\omega)^{2k}-1]_+.
\]
At real-mode density $\dd\omega/\pi$, its rate in bits and cost are
\begin{align*}
 R&=\frac{k}{\pi\ln2}\int_0^\Omega\ln(\Omega/\omega)\dd\omega=\frac{k\Omega}{\pi\ln2},\\
 B_k&=\frac{c}{2\pi}\int_0^\Omega(\Omega^{2k}-\omega^{2k})\dd\omega
 =\frac{kc\Omega^{2k+1}}{(2k+1)\pi}.
\end{align*}
The optimum of the relaxed weighted-cost problem at rate $R$ is therefore
\[
 B_k^{\min}(R)=\frac{c(\pi\ln2)^{2k+1}R^{2k+1}}{(2k+1)\pi k^{2k}}.
\]
The spectrum is understood as a cost-constrained relaxation: for some $k$ its unweighted occupation is unbounded at zero frequency, and a physical second budget or a bandwidth restriction changes the optimum. The cutoff construction with a low-frequency truncation approaches the displayed relaxed rate and cost. This is why the monomial comparison yields a converse for the full receiver without establishing that the physical controls attain the same coefficient. The joint resource and finite-time constraints remain those of Chapter~\ref{ch:joint-resources}.

These examples illustrate a distinction that runs through the book: an algebraic dual or a relaxed variational minimum is a certificate for a specified admissible class, whereas establishing realizability requires a construction with the actual physical controls. Appendix~\ref{app:numerical} describes how such certificates and constructions are to be evaluated and reported numerically.
%% ===== end appendixB.tex =====
%% ===== appendixC.tex =====
\chapter{Numerical Methods and Reproducibility}\label{app:numerical}
This appendix distinguishes three kinds of computation: the evaluation of analytic identities, admissible trial fields for variational problems and conditional engineering predictions. A finite-band integral needs a tail bound, a finite constellation does not certify a capacity maximum, and a fitted device model is not a fabricated circuit.

The numerical results in this book accordingly have different statuses. Some were recomputed for this edition with the accompanying script \texttt{reproduce\_selected.py}, whose outputs and software versions are recorded in \texttt{selected\_results.json}; it uses NumPy and SciPy \cite{Harris2020NumPy,Virtanen2020SciPy} in ordinary floating-point arithmetic, not certified interval arithmetic \cite{Higham2002,Rump2010}. Others come from the author's earlier numerical studies, whose programs are not part of the accompanying material, and engineering inputs taken from published devices are recorded in Appendix~\ref{app:device-benchmarks}. Table~\ref{tab:appC-status} lists the status of the main numerical results; no entry of that table is an interval-certified enclosure. The two exact-arithmetic certificates described at the end of Section~\ref{sec:appC-transport} are the exceptions in this book.

\begin{table}[htbp]
\centering\small
\caption{Status of the main numerical results. ``Recomputed'' means evaluated again from the printed formulas and inputs with the accompanying script; ``earlier computation'' means taken from the author's earlier studies without rerunning them.}\label{tab:appC-status}
\begin{tabular}{P{0.56\linewidth}P{0.09\linewidth}P{0.24\linewidth}}\toprule
Result & Chapter & Status\\\midrule
Two-slab, subspace and alternating-layer spectral integrals & \ref{ch:spectral-resources}, \ref{ch:finite-inference} & recomputed\\
Fixed-scattering residence, clock and random-stack tests & \ref{ch:causal-transport}, \ref{ch:optimal-times} & earlier computation\\
Complete-record path tables & \ref{ch:calibrated-realizability} & earlier computation; scalar metric factors recomputed\\
Balanced and free-endpoint word entropies at printed step lengths & \ref{ch:waveform-capacity} & recomputed\\
Optimized estimate $c_*\gtrsim1.239$, leaky and vector constants & \ref{ch:photonic-information}, \ref{ch:waveform-capacity} & earlier computation\\
Noisy-logarithm cutoff and Pareto evaluations (Table~\ref{tab:linkcalc}) & \ref{ch:joint-resources} & recomputed\\
Detuned direct-detection and receiver-sizing tables & \ref{ch:joint-resources} & earlier computation\\
Series-resistor heat of the unconstrained split & \ref{ch:record-preserving-control} & recomputed\\
Preview and constructive cross-drive heats; four-node recovery model and optical check & \ref{ch:record-preserving-control} & earlier computation\\
Array power budget, retry throughput and spare-lane counts & \ref{ch:ai-interconnects} & recomputed\\
BCH generator and XOR count & \ref{ch:ai-interconnects} & earlier computation (distance from the BCH bound)\\\bottomrule
\end{tabular}
\end{table}

\section{Transfer Matrices, Spectral Quadrature and Constrained Paths}\label{sec:appC-transport}
We use the fixed-face convention of Chapters~\ref{ch:spectral-resources} and~\ref{ch:optimal-times} and the unit conventions of Appendix~\ref{app:conventions}. A piecewise constant Hermitian local coefficient gives the ordered transfer
\begin{equation}\label{eq:appC-transfer}
 U(E)=F_n(E)\cdots F_1(E),\qquad
 F_j(E)=\exp\{h_j\Gamma_j(E)\},
\end{equation}
where $h_j$ is the layer length and $\Gamma_j$ the flux-normalized first-order propagation generator; the ordering is essential when the layers do not commute. For equal speeds $\Gamma_j=iJ(EI-B_j)$ in natural units, whereas in the unequal-speed model the energy coefficient must be replaced by the appropriate signed inverse-velocity matrix. The actual calibrated coefficients should be used, rather than a common velocity assigned after the calculation. The matrix exponential and its Fr\'echet derivative can be evaluated by scaling and squaring \cite{AlMohyHigham2009Expm,AlMohyHigham2009Frechet}. For zero diagonal potential and equal speeds, the singular value decomposition $M_j=A_jD_j B_j^\dagger$ gives independent two-dimensional blocks in the basis $\operatorname{diag}(B_j,A_j)$. For real $m$ the scalar block is
\[
 F(E,m,h)=\cosh(hz)I+\frac{\sinh(hz)}{z}(iE\sigma_3+m\sigma_2),\qquad z^2=m^2-E^2.
\]
Here the quotient is evaluated by its removable limit $h$ at $z=0$, or by a series for small $hz$, and the two choices of square root give the same block.

Partition $U$ into the right- and left-moving blocks, with incident amplitudes on both faces, and solve the lower-block system rather than inverting it explicitly. The reflection and transmission for incidence from the left, and the corresponding matrices for incidence from the right, are
\begin{align*}
 r&=-U_{--}^{-1}U_{-+},& t&=U_{++}+U_{+-}r,\\
 t'&=U_{--}^{-1},&r'&=U_{+-}t',\qquad
 \mathsf S=\begin{pmatrix}r&t'\\t&r'\end{pmatrix}.
\end{align*}
In a zero-diagonal equal-speed model the forward amplitude relative to free propagation is $\mathcal A=e^{-iEL}t$; otherwise the calibrated reference of Chapter~\ref{ch:causal-transport} must be used. Flux conservation can be monitored by $\|U^\dagger J U-J\|$ and $\|\mathsf S^\dagger\mathsf S-I\|$. Near a highly opaque interval the transfer may be ill-conditioned despite exact flux conservation, so one should compose scattering matrices or use stabilized block factorizations rather than trust cancellation in the Schur complement. A small computed flux residual alone is not a forward-error bound on a small transmission amplitude.

The derivative of the transfer can be accumulated without differencing a wrapped phase. For $D_j=\partial_E(h_j\Gamma_j)$, the upper-right block of
\[
 \exp\begin{pmatrix}h_j\Gamma_j&D_j\\0&h_j\Gamma_j\end{pmatrix}
\]
is $F_j'$. Accumulate the pair $(U,U')$ by $(F_j U,F_j'U+F_j U')$ and differentiate the linear block solve, using $r'_{E}=-U_{--}^{-1}(\partial_E U_{-+}+\partial_E U_{--}\,r)$; here the prime with subscript $E$ denotes differentiation, not incidence from the right. Then calculate the face time $Q=-i\mathsf S^\dagger\partial_E\mathsf S$ and, when available, compare it with the stored-energy formula; in SI units, multiplication by $\hbar$ turns the energy derivative into a time. Only after inspecting the anti-Hermitian residual should one pass the Hermitian part to the eigensolver, and the derivative of the free reference must be included when an excess clock is computed. These checks are distinct from checking the two causal matrix inequalities.

For the logarithmic probability record $\mathscr B=-\ln\det(t^\dagger t)$, the equivalent stable formula $2\ln|\det U_{--}|$ follows from flux conservation and the equality of the transmission singular values; one should use a logarithmic determinant or the singular values, not the determinant of an almost singular probability matrix. In the equal-speed slab example of Chapter~\ref{ch:spectral-resources}, the operator integral is evaluated separately from the log determinant. With the matrices and lengths printed there, construct $\mathcal M=\sum_j h_jM_j^\dagger M_j$, use the QR orthonormalization of the specified preparation columns $Y$, and evaluate $X(E)=r^\dagger r+(I-\mathcal A)^\dagger(I-\mathcal A)$. The two subspace integrands are $-\ln\det(Y^\dagger t^\dagger tY)$ and $\ln\det(Y^\dagger t^\dagger tY)-2\ln|\det(Y^\dagger\mathcal A Y)|$, and evaluating them separately tests the probability and coherent parts of the resource budget. The integral of $X$ is compared with $\pi\mathcal M$, not with the trace of the probability data alone.

The accompanying script evaluates the two-slab example on $[-100,100]$ with composite Simpson spacing $0.025$, and the alternating unit-mass product of Table~\ref{tab:micro} with spacing $10^{-3}$ on $[-10,10]$. Table~\ref{tab:appC-checks} gives selected results; the complete comparison for the five period counts is in the JSON file. The examples reproduce the prescribed finite-band values, not an all-frequency numerical integral.
\begin{table}[htbp]
\centering\small
\caption{Selected transport checks with the accompanying reference implementation. The last column gives the independent floating-point evaluation.}\label{tab:appC-checks}
\begin{tabular}{lrr}\toprule
 Quantity & Chapter value & Check\\\midrule
 Two-slab relative residual at $E_c=100$ & $0.0037372$ & $0.003737187$\\
 Subspace opacity integral & $0.731125649$ & $0.731125649$\\
 Coherent leakage integral & $0.002725325$ & $0.002725325$\\
 Subspace full budget & $0.736431206$ & $0.736431206$\\
 Alternating $n=4$ band integral & $0.24314131$ & $0.24314131$\\
 Alternating $n=64$ band integral & $0.00058320$ & $0.00058320$\\\bottomrule
\end{tabular}
\end{table}
A measured or simulated frequency grid is not a continuous-band bound. For inference with Eq.~\eqref{eq:data}, first enclose the measured integrand under the stated pointwise error, then bound the numerical integration error, and finally add the independently calibrated spectral tail. The variation in the tail bound refers to the gauged mass, and in particular the alternating example has no uniform variation bound as $n$ increases. A convergence study should change the spacing and the band radius independently, since agreement under only one of these refinements cannot distinguish quadrature error from escaped resource. The finite-band probability and coherent measurements of Chapter~\ref{ch:finite-inference} require different data and should be tested separately.

For the constrained time minimization of Eq.~\eqref{eq:allocation}, compute the scalar monotone path by changing variable from $x$ to $q$. With $w(q)=q'(x)>0$, impose
\[
 \int_{-\zeta}^{\zeta}\frac{\dd q}{w(q)}=L,
 \qquad \frac14\int_{-\zeta}^{\zeta}w(q)\dd q=\mathcal C,
 \qquad \tau=\sqrt T\int_{-\zeta}^{\zeta}\frac{\cosh q}{w(q)}\dd q.
\]
For an active joint budget, $w=\min(2m_*,A\sqrt{\cosh q-1+k})$ with $A,k>0$, and the quadrature is split at the clipping points. A nested monotone search or a constrained root solve for $A,k$ may be used, with both residuals recorded. At the minimum squared budget the straight path is used; when the cap alone is limiting, the saturated path and the zero segment should be used rather than an interior root forced. For several equal-speed pairs, share the squared-budget multiplier and solve the separate length equations; transparent pairs with zero exponent need no coupling for the minimum total time. The scalar certificates of Chapter~\ref{ch:optimal-times} and Appendix~\ref{app:analytic-methods} distinguish the error of a finite-dimensional solver from the error of path discretization \cite{BoydVandenberghe2004}.

The 128-layer grating in Table~\ref{tab:grating} uses the calibrated $L=59$ mm, $v=c/1.452$, $T(E_0)=0.008$, $m_*=219.9\,\mathrm{m}^{-1}$, and $\mathcal C_*=599.5\,\mathrm{m}^{-1}$. Integrate $\dd q/w$ from the left endpoint, invert this cumulative function at 129 uniformly spaced spatial nodes, and set the mass on each cell equal to its exponent increment divided by twice the cell width; averaging the derivative preserves the peak and does not increase the square integral. The reported continuum and discrete delays at the band center are $41.451037$ and $41.453670$ ps. At an ordinary detuning $f$, use $E-E_0=2\pi f/v$ in the spatial generator, differentiate at the calibrated reference and convert the spatial clock to time by division by $v$. Values close to a narrow resonance require denser sampling than those near the center, and a small residual at the center frequency is not a broadband certificate.

The unequal-speed trace benchmark uses PCG64 seed 42, three layer lengths $(0.2,0.35,0.45)$ and the inverse-velocity matrices specified in Chapter~\ref{ch:optimal-times}, with spectral integration spacing $0.05$. The random broadband realization uses PCG64 seed 20261203, five equal source layers, a peak cap $0.9$ and meshes of 8, 16, 32 and 64 cells; the rotated slow matrix is integrated by a 12-point Gauss--Legendre rule on pieces split at the source interfaces, and the error is tested at the five prescribed energies. A seed is no substitute for saving the actual matrices, and the precise draw order, complex-normal scaling and software version must also be archived. The sample maxima printed in Table~\ref{tab:mesh} cannot be treated as interval-certified band maxima. For the critical inverse problem of Chapter~\ref{ch:finite-inference}, the quadrature in the rescaled boundary coordinate should be refined independently of the physical mesh, and the finite-$\epsilon$ profile moments, peak bound and objective residual must be reported together before a limiting rank law is extrapolated. These optimizations are described here but are not executed in the small accompanying script.

\medskip\noindent\textit{Fixed-scattering residence checks.}\par
The following synthetic model checks, from earlier computations that were not rerun for this edition, use unit speed and $\hbar=1$. For 160 randomly generated Hermitian piecewise-constant profiles with one, two or three channels, the computations integrated $F^\dagger F$ by 20-point Gauss--Legendre quadrature on each of three segments and compared the result with a centered difference of the full scattering matrix at energy step $10^{-5}$. The largest discrepancy of the Smith matrix in Frobenius norm was $9.78\times10^{-11}$, and the largest residual of flux unitarity was $1.29\times10^{-15}$. The smallest ratios of the two sides of the weighted, determinant and strengthened scalar inequalities were $1.0090053$, $1.0021465$ and $1.0021402$, respectively. For one three-channel example the same computations implemented the fixed-scattering construction of Theorem~\ref{th:weighted} with the polar decomposition of each connector and its matrix logarithms; compressing each connector to length $\epsilon$ while keeping $L=1$ gave:
\begin{center}
\begin{tabular}{rrr}\toprule
$\epsilon$ & weighted ratio & determinant ratio\\\midrule
$10^{-1}$ & 1.023136135 & 1.166577250\\
$10^{-2}$ & 1.002313613 & 1.018351017\\
$10^{-3}$ & 1.000231361 & 1.001850523\\
$10^{-4}$ & 1.000023136 & 1.000185205\\\bottomrule
\end{tabular}
\end{center}

\medskip\noindent\textit{Additional clock and optical checks.}\par
The numerical protocol of these checks uses centered differences at $10^{-6}$ and $10^{-5}$ and discards cases in which the two derivatives differ by more than $10^{-3}$ in relative terms. Segment transfers are matrix exponentials, and optical layers use characteristic matrices. The following entries supplement the examples already given in Chapters~\ref{ch:causal-transport} and~\ref{ch:optimal-times}. The sample counts refer to the comparisons accepted in the earlier computations, not to an independently reproduced statistical population, and the reported exclusions, near-zero transmission and overflow limit the interpretation of these tests.
\begin{table}[htbp]
\centering\small
\caption{Additional transport checks from earlier computations; ratios are the measured left side divided by the theoretical right side.}\label{tab:appC-noteadditional}
\begin{tabularx}{\linewidth}{@{}Xr p{0.38\linewidth}@{}}\toprule
Test & Samples & Reported result\\\midrule
Three weak clocks (1--7 segments, complex mass) & 3000 & min. time ratio $1.0000024$; Lorentz ratio $1.0000004$\\
Fixed cap, Eq.~\eqref{eq:cap} & 20\,000 & min. $1.0000001$; uniform midgap $mL=2$: $\tau=\tau_{\min}=0.96402758$\\
Weighted time, $N\le5$, equal/unequal weights & 3014/2984 & min. $1.00000001$/$1.0000004$\\
Density-of-states trace & 2987 & min. $1.0000003$\\
Local matrix identity, $N=3$ & 1 & $5.7571452$ vs. $5.7571451$\\
Integrated density vs. Smith trace & 1 & $8.7461935$ vs. $8.7461934$\\
Random input--output pairs (invalid separate bound) & 7490 & 131 violations\\\bottomrule
\end{tabularx}
\end{table}
The complete 18-row summary is in \texttt{note\_numerical\_ledger.tsv} of the accompanying material; the remaining optical, eigenchannel and graphene rows are discussed with their respective results and are not repeated here. The two complete-record tables in Chapter~\ref{ch:calibrated-realizability}, including the 80 random four-layer profiles and metric errors for $a=2$, also come from the earlier computations, except for the scalar metric-factor evaluations, which were recomputed.

The independently written optical and inference scripts in the same archive evaluate selected analytic formulas for slabs, gratings and counterexamples, the finite-band quadratures, the alternating-layer spectra and the boundary-layer examples of the critical resource. Their JSON output records ordinary floating-point evaluations, not interval enclosures. In particular, the unrestricted positive-storage phase-index conjecture is not supported by the finite Lorentz and Drude scans: the explicit counterexample and the separately passive normal-incidence corollary are distinguished in Chapter~\ref{ch:optimal-times}.

\medskip
\noindent\textit{Integer certificate for the two-frequency stack.}

The following Node.js program proves the two-frequency optimum $K_*$ of Section~\ref{pc:tun2:fixed}. All interval endpoints are integers in units $2^{-48}$, and no floating-point operation enters the certificate; its output is 30,627 nodes, 15,156 excluded leaves and 158 local leaves.

\begin{lstlisting}
// Exact integer interval certificate for two dielectric slabs.
// Run: node MS_Dual_Frequency_Global_Certificate.js
// All interval endpoints are integers in units 2^-48; no floating-point
// arithmetic is used in the certificate. The displayed decimal is explanatory.
'use strict';
const Q=1n<<48n, Q2=Q*Q;
const min=(...a)=>a.reduce((x,y)=>x<y?x:y), max=(...a)=>a.reduce((x,y)=>x>y?x:y), abs=x=>x<0n?-x:x;
function floor(n,d){if(d<=0n)throw Error('denominator');let k=n/d;return n<0n&&n%d!==0n?k-1n:k;}
const ceil=(n,d)=>-floor(-n,d), rat=(n,d=1n)=>[floor(n*Q,d),ceil(n*Q,d)];
const add=(a,b)=>[a[0]+b[0],a[1]+b[1]], neg=a=>[-a[1],-a[0]], sub=(a,b)=>add(a,neg(b));
function mul(a,b){let p=[a[0]*b[0],a[0]*b[1],a[1]*b[0],a[1]*b[1]];return [floor(min(...p),Q),ceil(max(...p),Q)];}
function sq(a){let l=a[0]<=0n&&a[1]>=0n?0n:min(a[0]*a[0],a[1]*a[1]);return [floor(l,Q),ceil(max(a[0]*a[0],a[1]*a[1]),Q)];}
const Z=rat(0n),one=rat(1n),two=rat(2n),third=rat(1n,3n), A=rat(985n,696n),B=rat(697n,696n),C=mul(two,A);
// x=tan(phi/2), phi in [-pi/2,pi/2], valid modulo pi.
function trig([l,h]){
  const sn=x=>[floor(2n*x*Q2,Q2+x*x),ceil(2n*x*Q2,Q2+x*x)];
  const cs=x=>[floor(Q*(Q2-x*x),Q2+x*x),ceil(Q*(Q2-x*x),Q2+x*x)];
  let cl=cs(l),ch=cs(h);
  return [[sn(l)[0],sn(h)[1]],[min(cl[0],ch[0]),l<=0n&&h>=0n?Q:max(cl[1],ch[1])]];
}
const twice=t=>t.map(([s,c])=>[mul(two,mul(s,c)),sub(one,mul(two,sq(s)))]);
// K=R/(1-R). Gradients are with respect to phi, not x.
function K(tr,grad=false){
  let [[s1,c1],[s2,c2],[s3,c3]]=tr;
  let x=mul(s1,c2),y=mul(s2,c1),sm=add(x,y),df=sub(x,y),ss=mul(s1,s2);
  let u=mul(B,sub(mul(sm,c3),mul(C,mul(ss,s3)))),v=mul(B,mul(df,s3)),k=add(sq(u),sq(v));
  if(!grad)return k;
  let cc=mul(c1,c2),cs=mul(sub(cc,ss),c3),t=mul(B,mul(add(cc,ss),s3));
  let du1=mul(B,sub(cs,mul(C,mul(y,s3)))),du2=mul(B,sub(cs,mul(C,mul(x,s3))));
  let du3=neg(mul(B,add(mul(sm,s3),mul(C,mul(ss,c3))))),dv3=mul(B,mul(df,c3));
  return [k,[[du1,t],[du2,neg(t)],[du3,dv3]].map(([a,b])=>mul(two,add(mul(u,a),mul(v,b))))];
}
// Interval second-order automatic differentiation with respect to phi.
const va=(a,b)=>a.map((x,i)=>add(x,b[i])), vs=(a,b)=>a.map(x=>mul(x,b));
function plus(a,b){return [add(a[0],b[0]),va(a[1],b[1]),va(a[2],b[2])];}
function scale(a,b){return [mul(a[0],b),vs(a[1],b),vs(a[2],b)];}
const minus=(a,b)=>plus(a,scale(b,rat(-1n)));
function times(a,b){return [mul(a[0],b[0]),va(vs(a[1],b[0]),vs(b[1],a[0])),Array.from({length:9},(_,i)=>{let j=Math.floor(i/3),k=i%3;return add(add(mul(a[2][i],b[0]),mul(a[0],b[2][i])),add(mul(a[1][j],b[1][k]),mul(a[1][k],b[1][j])));})];}
function trigAD(b,m,j){let [s,c]=trig(b);if(m===2n){[s,c]=[mul(two,mul(s,c)),sub(one,mul(two,sq(s)))];}let ds=Array(3).fill(Z),dc=ds.slice(),hs=Array(9).fill(Z),hc=hs.slice();ds[j]=mul(rat(m),c);dc[j]=mul(rat(-m),s);hs[4*j]=mul(rat(-m*m),s);hc[4*j]=mul(rat(-m*m),c);return [[s,ds,hs],[c,dc,hc]];}
function Kad(b,m){let [[s1,c1],[s2,c2],[s3,c3]]=b.map((x,j)=>trigAD(x,m,j));let x=times(s1,c2),y=times(s2,c1),u=scale(minus(times(plus(x,y),c3),scale(times(times(s1,s2),s3),C)),B),v=scale(times(minus(x,y),s3),B);return plus(times(u,u),times(v,v));}
// Candidate phi=(pi/3,pi/3,-pi/3). K(2phi)=K(-phi)=K(phi),
// grad K(2phi)=-2 grad K(phi) (chain rule, evenness and pi periodicity).
// Thus F=(2K(phi)+K(2phi))/3 is stationary there.
const L=floor(57635n*Q,100000n),U=ceil(57835n*Q,100000n),loc=[[L,U],[L,U],[-U,-L]];
if(!(3n*L*L<Q2&&3n*U*U>Q2))throw Error('candidate not in local box');
let hess=scale(plus(scale(Kad(loc,1n),two),Kad(loc,2n)),third)[2];
const H0=[-15047470n,1270895n,-10543170n,1270895n,-15047470n,-10543170n,-10543170n,-10543170n,-20308240n];
let maxRow=0n;
for(let i=0;i<3;i++){let r=0n;for(let j=0;j<3;j++){let k=3*i+j,d=sub(hess[k],rat(H0[k],1000000n));r+=max(abs(d[0]),abs(d[1]));}maxRow=max(maxRow,r);}
// H0 < -1.7 I using Sylvester's criterion, in integer units 10^-6.
let M=H0.map((x,i)=>-x-(i%4===0?1700000n:0n));
let d1=M[0],d2=M[0]*M[4]-M[1]*M[3],d3=M[0]*(M[4]*M[8]-M[5]*M[7])-M[1]*(M[3]*M[8]-M[5]*M[6])+M[2]*(M[3]*M[7]-M[4]*M[6]);
if(!(d1>0n&&d2>0n&&d3>0n&&maxRow<rat(17n,10n)[0]))throw Error('local strict concavity not proved');
// By symmetry the opposite phase box is also strictly concave.
const rev=loc.map(neg);
const contained=(b,c)=>b.every(([l,h],j)=>l>=c[j][0]&&h<=c[j][1]);
const kn=3n*697n**2n*(696n+3n*985n)**2n,kd=16n*696n**4n;
const target=floor(kn*Q,kd);
// A box is excluded if min(K1,K2) is <= target. When necessary use
// weighted Taylor enclosure of F. Since |dphi/dx|<=2, each phase
// displacement from the x-midpoint is at most the x-box width.
function prune(b){let t=b.map(trig),td=twice(t),u=min(K(t)[1],K(td)[1]);if(u<=target)return 1;
  if(contained(b,loc)||contained(b,rev))return 2;
  if(max(...b.map(x=>x[1]-x[0]))>Q/8n)return 0;
  let [,g]=K(t,true),[,gg]=K(td,true);let mid=b.map(([l,h])=>{let m=(l+h)/2n;return[m,m];}),mt=mid.map(trig);
  let ub=mul(third,add(mul(two,K(mt)),K(twice(mt))))[1];
  for(let j=0;j<3;j++){let d=mul(third,mul(two,add(g[j],gg[j]))),length=b[j][1]-b[j][0];ub+=ceil(max(abs(d[0]),abs(d[1]))*length,Q);}
  return ub<=target?1:0;
}
let stack=[[[-Q,Q],[-Q,Q],[-Q,Q]]],nodes=0,excluded=0,local=0;
while(stack.length){let b=stack.pop();nodes++;if(nodes>2000000)throw Error('node cap');let state=prune(b);if(state===1){excluded++;continue;}if(state===2){local++;continue;}
  let w=b.map(x=>x[1]-x[0]),j=w.indexOf(max(...w)),[l,h]=b[j];if((l+h)%2n!==0n)throw Error('midpoint not exact');let m=(l+h)/2n;if(m===l||m===h)throw Error('resolution exhausted');let left=b.slice(),right=b.slice();left[j]=[l,m];right[j]=[m,h];stack.push(left,right);
}
if(excluded+local!==(nodes+1)/2)throw Error('tree not closed');
console.log(JSON.stringify({certificate:'PASS',nodes,excluded,local,local_hessian_error_upper:Number(maxRow)/Number(Q),K_exact:`${kn}/${kd}`,R_exact:`${kn}/${kn+kd}`,R_decimal:Number(kn)/Number(kn+kd)},null,2));

\end{lstlisting}

\medskip
\noindent\textit{Exact rational certificates for the vectorial Maxwell bounds.}

The certified lower bounds of Section~\ref{sec:proper} at $r=29/12$ are dual certificates of a modal relaxation with per-order TE and TM dynamics. Each certificate consists of piecewise-polynomial quadratic storage functions in the depth variable, nonnegative longitudinal multipliers for the material Gram inequalities, and boundary inequalities for the incident and outgoing traces. The transverse wave number enters through the rational parametrizations $g=(1+t^2)/(2t)$, $\kappa=(1-t^2)/(2t)$ for evanescent orders and $g=2s/(1+s^2)$, $k=(1-s^2)/(1+s^2)$ for propagating orders, so that every matrix inequality becomes polynomial positivity on a rectangle, which is verified by tensor Bernstein coefficients in exact rational arithmetic; explicit tail lemmas cover large $g$, and the degenerate point $\kappa=0$ is treated by an exact equality. The archive contains the rounded rational certificates (\texttt{cert\_N500\_t1768.json} for $1.7679976$, \texttt{cert\_split\_N250\_t1771.pkl} for $1.7709721$, \texttt{cert\_N1000\_class108.json} for $1.8234946$ and \texttt{cert\_N2000\_class.json} for $1.8237805$) and, for each family, two independently written verifiers, one using multiprecision rationals (\texttt{verify3d.py}, \texttt{verify\_split.py}) and one using only the Python standard library (\texttt{recheck3d.py}, \texttt{recheck\_split.py}). The semidefinite solver is used only to propose a certificate; validity rests on the exact check. Sampled relaxation values, second-variation tests and finite-amplitude optimizations in the same archive are floating-point evidence, not certificates.

\section{Waveform Ensembles, Entropy and Frequency-Domain Optimization}\label{sec:appC-wave}
The finite-alphabet calculations of Chapter~\ref{ch:waveform-capacity} are naturally performed in the span of the signal states. For an ensemble of real waveforms $g_i$ with weights $p_i$, the pure coherent states have the real Gram matrix
\begin{equation}\label{eq:appC-gram}
 K_{ij}=\sqrt{p_ip_j}\exp[-\|g_i-g_j\|_2^2/2].
\end{equation}
Its nonzero eigenvalues are those of the ensemble density operator, and its trace is one, as follows by writing the density operator as $VV^\dagger$ with columns $\sqrt{p_i}|g_i\rangle$ and the Gram matrix as $V^\dagger V$. No photon-number truncation is needed for these finite ensembles. For complex displacements the overlaps carry the phases $\exp(i\Imag\langle g_i,g_j\rangle)$, which must then be retained. For real piecewise linear waves with slopes $\pm1$ on intervals of duration $h$, form the cumulative unit-step sums $s_{ik}$, starting at zero, and put $u_k=s_{ik}-s_{jk}$. The integral of the squared difference is then exactly
\[
 h^3\sum_{k=1}^N\frac{u_{k-1}^2+u_{k-1}u_k+u_k^2}{3}.
\]
Balanced words end at zero, whereas free-endpoint words need not and rely on the separate concatenation theorem of Chapter~\ref{ch:waveform-capacity}; the two must not be compared by appending an unpriced reset to the free-endpoint word. For leaky waves, integrate the constant-drive solution $g(t)=g(0)e^{-bt}+u(1-e^{-bt})/b$ on each subinterval, and include the actual reset, if required, and the guard intervals both in the inner products and in the elapsed block time. In the example without leakage the entropy per unit time is $-\sum_j\lambda_j\log_2\lambda_j/(Nh)$. The scalar $h$ can be optimized at fixed alphabet and weights, but neither that optimization nor an eigenvalue computation over a single finite dictionary bounds all possible waveforms from above. The earlier balanced-word optimization searched $0.15\le h\le3$; this is a historical search range, neither a certificate of a global maximum over $h>0$ nor a statement about the search settings of the reference script below.

When optimizing weights, let $K=W\Lambda W^\dagger$. For positive $p_i$ the relative entropy of the pure state to the average is
\[
 D_i=-\frac1{p_i}\sum_{j:\lambda_j>0}|W_{ij}|^2\lambda_j\ln\lambda_j.
\]
This is the diagonal matrix element of $-\ln\rho$ in the prepared pure state, expressed through $V^\dagger V$. The update $p_i^{\rm new}\propto p_i e^{D_i}$ is the classical--quantum form \cite{Nagaoka1998,LiCai2020} of the Blahut--Arimoto iteration \cite{Arimoto1972,Blahut1972}; it should be implemented with a logarithmic normalization, without taking $\ln0$ or dividing by an extinguished probability. Each feasible probability vector provides a lower value for the ensemble. For a fixed finite dictionary the relative-entropy radius $\max_iD_i$ is an upper bound on the Holevo capacity in nats, whereas $\sum_i p_iD_i$ is the current entropy, so their difference is a useful stopping test for the finite alphabet. It is not a certificate for the continuum class; the entropy continuity bounds and the finite-dictionary approximation of Chapter~\ref{ch:waveform-capacity} control this separate limit \cite{Winter2016}. Store the final probabilities, the step size, the stopping gap, the spectrum or its precision enclosure, and any omitted eigenvalue mass. Dense Gram matrices require memory quadratic, and dense diagonalization time cubic, in the number of words, so the largest free-endpoint calculations cannot be inferred from a run with a small alphabet.

The reference script evaluates the balanced four-step example at $h=0.728951$ and the uniform free eight-step example at $h=0.602$. The respective rates are $0.69086010$ and $1.13652784$ bits per scaled time unit, matching the printed rates to the shown precision. At the rounded printed step length the latter entropy is $5.47351805$ bits rather than the tabulated $5.476$; the difference reflects the rounding of the step length and the settings of the earlier optimization, and it does not change the rate rounded to three decimals. The larger optimized estimate $c_*\gtrsim1.239$ and the sampled leaky constants come from that earlier optimization and are not recomputed by this script. The upper estimate of $c_*$ comes from the analytic dual integral, not from exhausting finite words. The proof of the continuum bound is independent of rounding, whereas a certified decimal needs enclosures of the integrals and eigenvalues. In particular, the numerical candidate for the best linewidth cannot be established by the maximum of a finite array of upper bounds sampled at different linewidths.

The spectral capacity optimization of Chapters~\ref{ch:photonic-information} and~\ref{ch:joint-resources} can be performed by a separate multiplier method. In each mode, maximize the selected entropy envelope less the price of its photon variance, and then integrate the resulting variance and entropy against the correct mode density, which for real temporal modes on positive angular frequencies is $1/\pi$ per unit time. For a logarithmic envelope $h(x)=\tfrac12\ln(1+2x/\nu)$ the local maximizer at price $t x$ is $x=[1/(2t)-\nu/2]_+$, and the support boundary is determined by the zero of the positive part. An equivalent rescaling of the price must rescale the linear budget term as well: for $h(z)=\tfrac12\ln(1+2z)$, use the consistent price convention of Eq.~\eqref{eq:dual} and Appendix~\ref{app:analytic-methods}, and do not propagate an unmatched factor of two into numerical code. An accompanying floating-point script evaluates the cutoff and Pareto formulas following Eq.~\eqref{eq:noisyprod} at the printed parameters and reproduces Table~\ref{tab:linkcalc} to its displayed precision, up to rounding in the last digit. It is neither a recomputation of the optimizations for detuned direct detection or electronic sizing nor a certified global optimization.

At fixed bias the relevant transfer functions, the reference current, the frequency-dependent noise and the pump-dependent displacement variance must be calculated together. For the two-budget relaxation, use a positive combination of the two prices and search the one-dimensional Pareto parameter, including the endpoints with an inactive budget. The physical pump optimization is then a scalar minimization with the peak constraint imposed, not an independent choice of pump and reference power. The fixed-noise benchmark at $\nu=30$ is a calculation distinct from the model in which the noise depends on the receiver current. The analytic infimum underlying Table~\ref{tab:linkcalc} is a relaxed lower bound; its printed numerical estimates are not certified enclosures of that infimum. A physically attainable comparison requires the time-domain nonlinear control trajectory, its peak and derivative tests, and a receiver consistent with that trajectory. The linear time-invariant bosonic-channel optimization \cite{Bardhan2016} supplies related mathematical tools, but not the missing nonlinear realization. The solver code for the receiver, high-rate constants, vector capacities and squeezed-state optimizations is not part of the accompanying material.

\section{Circuit Simulation, Reliability and Reproducibility Records}\label{sec:appC-circuits}
The semiconductor and circuit examples of Chapters~\ref{ch:record-preserving-control} and \ref{ch:ai-interconnects} use different experimental calibrations \cite{Yuan2024,Daudlin2025}. The 200 Gb/s two-junction example and the 8 Gb/s array extrapolation are not interchangeable. The former provides an independently computable first-order comparison: with the effective response times $\tau_j=(2\pi f_j)^{-1}$ and $d_j=V^2(1-e^{-T_s/\tau_j})/\tau_j$, evaluate the two derivative costs of Eq.~\eqref{eq:joule}. With $V=0.8$ V, $T_s=10$ ps, $C=(6.6,13.2)$ fF, $R=(68.1,35.4)$ ohms, $g=(11,16.3)$ pm/V and $f=(79.1,64)$ GHz, the script returns $1.247982851$ and $0.628228178$ fJ per raw bit, a reduction of $49.6605\%$ in one idealized series-resistor heat term. This calculation does not make the unconstrained split voltage-feasible. For the look-ahead optimization of Chapter~\ref{ch:record-preserving-control}, use the full two-symbol conditional state, enforce all endpoint and voltage inequalities and store the actual waveform for every symbol transition, since an energy value alone does not demonstrate exact preservation of the record.

For the matched four-node RC model, assemble the capacitance and conductance matrices of Chapter~\ref{ch:record-preserving-control} with the bridge, the driver enables and the finite conductance edges. In each constant phase set $A=-K^{-1}G$ and $b=K^{-1}h$. The augmented system
\[
 \frac{\dd}{\dd t}\begin{pmatrix}z\\1\\w\end{pmatrix}=
 \begin{pmatrix}A&b&0\\0&0&0\\c^t&d&0\end{pmatrix}
 \begin{pmatrix}z\\1\\w\end{pmatrix}
\]
accumulates the signed rail work $\dot w=c^tz+d$, where $c=-\sum_j a_jX_j e_j/R_{d,j}$ and $d=\sum_j a_jX_j^2/R_{d,j}$. This block-exponential integration is a standard method \cite{VanLoan1978} and remains applicable in floating phases with singular $G$. For the resistor and bridge heat one may integrate quadratic forms of the augmented state with a corresponding quadratic matrix integral. The sum of the heat and the change in capacitor energy should be compared with the signed rail work in every phase, not just after averaging. Signed work is not the same as non-regenerative supply energy: for each driven rail separately, integrate $\max(0,X_j(X_j-p_j)/R_{d,j})$, locating or enclosing the sign changes. The stationary first moment does not determine this nonlinear average.

Compose each transition map $F_{ab}z+c_{ab}$ in chronological order, including all conductance levels in the edge schedule. Solve the conditional first-moment equations of Chapter~\ref{ch:record-preserving-control} and verify their residual and the stability of the averaged linear map. A separate transient check with independent symbols should discard the startup and state its random seed, length and uncertainty. To bound the voltage for arbitrary symbol histories, the conditional boxes must map into themselves under every allowed transition, and the continuous trajectory within each phase must also be enclosed; a fixed number of iterations or a maximum sampled at time nodes does not prove safety. The extra controller power must be charged at its measured or assumed switching activity, with its clocking and level-shift losses, rather than subtracted as a negative dissipated heat. The reported 300-ohm bridge and 3 ps window, the added budget of 31.17 $\mu$W and the conditional net saving of 41--42 $\mu$W need precisely these further checks; they are model estimates, not results from a transistor-level netlist. The optical record must be verified with the actual voltage-dependent absorption and tuning, not only the linear matched detuning coordinate.

The array budget can be checked without reconstructing the optical hardware. With the $1066$ raw lanes at $8$ Gb/s, the $1011$ information lanes, the assumed extra optical loss of 3 dB and the laser efficiency of 20\%, the partial wall-power formula and the iid code estimates of Chapter~\ref{ch:ai-interconnects} require only scalar arithmetic and binomial probabilities. Use \texttt{log1p} and \texttt{expm1} for $1-(1-p)^N$, and the survival function of the binomial distribution for extremely small tails, rather than subtracting a rounded cumulative probability from one. The BCH distance bound, not a random-error simulation, justifies the weight threshold. To check the logic budget in a separate implementation, archive the binary field convention, the generator polynomial, the shortening convention, the parity map and the exact directed acyclic XOR graph; the present script uses the reported count $31003$ and neither regenerates the code nor synthesizes the circuit. The independent spare-lane calculation uses the binomial cumulative distribution with the specified independent failure probability and a target yield of 0.999, and it does not account for common-mode failures or burst correlation.
\begin{table}[htbp]
\centering\small
\caption{Independent evaluation of the array-budget arithmetic of Chapter~\ref{ch:ai-interconnects}; model values, not measurements.}\label{tab:appC-system}
\begin{tabular}{lr}\toprule
 Quantity & Evaluation\\\midrule
 Included electrical power (W)&7.431216646\\
 Remaining to 8 W (W)&0.568783354\\
 Ideal correct throughput at $p=10^{-5}$ (Tb/s)&8.002239407\\
 Annual silent-slot upper bound at $p=10^{-5}$&$1.2005742\times10^{-12}$\\
 Minimum spares, $q=0.001,0.005,0.01$&$5,13,21$\\\bottomrule
\end{tabular}
\end{table}
These arithmetic checks reproduce Table~\ref{tab:ai-system} and the iid estimates for a 365-day year. They do not determine the unpriced overhead, the actual parasitics of a process design kit, the protocol timing, the array temperature or the physically achievable net throughput. An eventual hardware archive should record the raw optical rate and the correctly delivered payload, the individual rail and wall powers, the laser efficiency and its reference plane, the temperature, the process corner, the actual bit and burst errors, the retry latency and the test duration. A calculation that claims equal quality must compare the same BER, latency, throughput and voltage rating with matched control devices, and a workload study must also keep model quality and task rate fixed and include the constraints on data availability.

For each result, archive the equation identifiers and parameter provenance, the exact inputs, software versions and precision, the meshes and tolerances, the residuals and feasibility margins, the raw outputs and the physical status (analytic evaluation, relaxation, construction, earlier numerical prediction, simulation or measurement). The accompanying script provides such a record for the recomputed examples; the remaining examples require new documented implementations, and the engineering predictions require independent experimental data.
%% ===== end appendixC.tex =====
%% ===== appendixD.tex =====
\chapter{Device Parameters and System Benchmarks}\label{app:device-benchmarks}
\chaptermark{Device Parameters and System Benchmarks}

The device examples in Chapters~\ref{ch:joint-resources}--\ref{ch:ai-interconnects} use different experimental platforms and nested models, not one measured data set. This appendix records the provenance of the parameters and the accounting boundaries; the rate-dependent results and their derivations remain in the chapters where they arise.

Five statuses are used throughout: \emph{reported} denotes a quantity published by an external experimental group (including a reported fit or estimate when explicitly qualified); \emph{inferred} denotes a parameter calculated from those quantities in a specified model; \emph{assumed} denotes a numerical input not independently measured for the proposed realization; \emph{predicted} denotes a calculation within that model, including a relaxed bound where applicable; and \emph{target} denotes a property sought in a future implementation. The accompanying parameter ledger is intended as a machine-readable record of provenance, not as a foundry component library. A reported quantity may itself contain a modeling component; in particular, a capacitive switching estimate and a measured optical bandwidth are different types of evidence.

\section{Reference Devices, Optical Calibration and Receiver Parameters}\label{sec:appD-calibration}
The high-rate reference is Yuan et al.~\cite{Yuan2024}, not the three-dimensional low-rate transceiver discussed below. Table~\ref{tab:appD-yuan} records the measured or fitted anchors and the operating conditions needed for the model.
\begin{table}[htbp]
\centering\small
\caption{Published high-rate reference, from the static, RF and modulation characterizations of \cite{Yuan2024}. The electrical elements are fitted; the switching energy is estimated.}\label{tab:appD-yuan}
\begin{tabular}{p{0.52\linewidth}p{0.37\linewidth}}\toprule
Quantity & Published value or condition\\\midrule
Wavelength; loaded $Q$ & O band, nominal 1310 nm; about 3700\\
Static extinction; FWHM & 16 dB; 0.35 nm\\
Free spectral range; ring radius & 5.7 nm; 12 $\mu$m\\
RF fitting bias; source impedance & $-3$ V; 50 $\Omega$\\
Junction capacitances, LSB/MSB & 6.6, 13.2 fF\\
Series resistances, LSB/MSB & 68.1, 35.4 $\Omega$\\
Wavelength tuning magnitudes & 11.0, 16.3 pm/V\\
Effective junction bandwidths & 79.1, 64.0 GHz\\
3 dB EO bandwidths at $-3$ V, at the $-6$ dB insertion-loss detuning & 48.9, 48.3 GHz\\
Chosen wavelength detuning & 0.1 nm (about 17.5 GHz)\\
PAM4 modulation & 100 GBaud, 200 Gb/s per lane\\
Electrical swing; switching estimate & 1.6 V peak-to-peak; 6.3 fJ/bit\\
DWDM demonstration & 5 lanes, 1 Tb/s aggregate\\\bottomrule
\end{tabular}
\end{table}

The published junction transfer is obtained from a loaded circuit with parasitics. In the heat model of Chapter~\ref{ch:record-preserving-control} the effective time constants are $\tau_j=(2\pi f_j)^{-1}$, whereas $R_j C_j^2$ determines the heat weighting; identifying $\tau_j$ with the bare junction product $R_jC_j$ would change the model. The reported $6.3$ fJ/bit is the two-junction estimate $(C_1+C_2)V_{pp}^2/8$, not a measurement of the total energy of transmitter, laser and receiver. The optical eye test uses a receiver filter and equalization: the reported TDECQ of 0.2 dB at a symbol-error criterion of $10^{-2}$ follows the procedure stated in that paper and refers to a single ring, while the five-lane array gives 0.67--1.02 dB. This test does not characterize the ideal coherent-state receiver of Chapters~\ref{ch:photonic-information}--\ref{ch:joint-resources}. At a different bias, with optical peaking, the EO bandwidth is different, so the bias, source impedance, calibration plane and receiver filter should be recorded with every reported bandwidth.

In the single-bus scalar model, $\omega_0=2\pi c/\lambda_0$, $2\beta=\gamma+\kappa=\omega_0/Q_L$. Let $t_0=10^{-\mathrm{ER}_{\rm dB}/20}$ be the magnitude of the on-resonance field transmission when off-resonance transmission is normalized to unity. Then
\[
 \{\gamma,\kappa\}=\{\beta(1-t_0),\,\beta(1+t_0)\}.
\]
The two assignments correspond to overcoupling and undercoupling, and an intensity extinction alone does not choose between them. The book adopts the overcoupled assignment for its main numerical benchmark (Table~\ref{tab:appD-cal}); selecting the actual branch requires a calibration of the complex through-field or an independent measurement of the coupling \cite{McKinnon2009}. The co-design study \cite{Huang2026} reads the device as undercoupled, and Chapter~\ref{ch:joint-resources} states how the bounds change in that branch. The model also identifies all intrinsic optical loss with the loss used in the resource accounting; in a real device, absorption must be separated from scattering and other leakage before this loss is interpreted as deposited heat.
\begin{table}[htbp]
\centering\small
\caption{Scalar ring benchmark used in Chapters~\ref{ch:photonic-information}--\ref{ch:record-preserving-control}; inferred model values, not independent measurements. Rates are angular-rate quantities in inverse seconds.}\label{tab:appD-cal}
\begin{tabular}{lll}\toprule
Quantity & Value & Basis\\\midrule
$\beta$ & $1.94311\,10^{11}$ s$^{-1}$ & loaded $Q$\\
$\gamma$ & $1.63515\,10^{11}$ s$^{-1}$ & overcoupled assignment\\
$\kappa$ & $2.25107\,10^{11}$ s$^{-1}$ & overcoupled assignment\\
$\delta$ & $2.39724\,10^{10}$ s$^{-1}$ & 0.8 V amplitude\\
$\delta/\beta$ & 0.12337 & inferred\\
$e_\gamma$ & $1.51637\,10^{-19}$ J & $hc/\lambda_0$\\
$\rho_J$ & $9.89704\,10^{-48}$ J s$^3$ & quadratic heat model\\
$\eta$, $\eta_L$ & 0.25, 0.20 & assumed\\
$\nu$ & 30 & fixed-noise illustration only\\\bottomrule
\end{tabular}
\end{table}
The wavelength tuning magnitudes are converted to angular-frequency tuning by the factor $2\pi c/\lambda_0^2$. If both junctions have the independent voltage amplitude bound $V$, the linear detuning bound is $\delta=V\sum_j |g_j^{(\omega)}|$, and the heat coefficient is $\rho_J=[\sum_j (g_j^{(\omega)})^2/(R_jC_j^2)]^{-1}$ with angular-rate tuning, not wavelength tuning. These quantities give the reference input for Tables~\ref{tab:linkcalc} and~\ref{tab:kappa-device}.
\begin{table}[htbp]
\centering\small
\caption{Coupling that minimizes the product-only linear bound of Chapter~\ref{ch:record-preserving-control} (ideal receiver). Floating-point values from earlier computations, not a certified global optimization.}\label{tab:kappa-device}
\begin{tabular}{rrrr}\toprule
$R/\gamma$ & $\kappa_*/\gamma$ & full linewidth$/R$ (Hz per bit/s) & penalty of critical coupling\\\midrule
0.1 & 1.01 & 3.20 & 1.00\\
0.3 & 1.07 & 1.10 & 1.00\\
1 & 1.35 & 0.373 & 1.05\\
3 & 1.97 & 0.158 & 1.23\\
10 & 3.38 & 0.070 & 1.69\\
30 & 5.76 & 0.036 & 2.24\\
100 & 10.5 & 0.018 & 2.83\\\bottomrule
\end{tabular}
\end{table}
Varying the linewidth or the coupling in Table~\ref{tab:kappa-device} holds the specified model parameters fixed, which is not guaranteed when the physical geometry changes, and the model minima and bounds must not be added as independent heat sources.

The later preprint of Huang et al.~\cite{Huang2026} supplies a separate scale for the receiver model. Its fixed-loss comparison (Sec.~III.D.2 of the PDF version), which models the 256~Gb/s lateral-junction ring of \cite{XueOFC2025}, uses a loaded $Q$ of 2500, a coupling ratio of 1.22, a tuning of 33 pm/V and a 1.8 V peak-to-peak drive. At 128 GBaud the additive noise calibration is 21.4 $\mu$W RMS in units of equivalent optical power, with a 64 GHz Bessel receiver, a 167 GHz electrical pole, receiver equalization at the bias of maximum OMA and a target symbol-error probability near $4.8\,10^{-4}$; it uses 11.3 mW at the bus, 5 dB of downstream attenuation, 2.5 dB of input loss and a specified RIN model. In contrast, the illustrative optical link budget of the same preprint (Sec.~IV.A and Table~III of the PDF version) uses 1 dB of input loss, 3.5 dB of downstream loss and the same nominal bus power, and its laser output of 14.2 mW refers to this second budget. The two loss settings are not interchangeable: an input loss of 2.5 dB at 11.3 mW would require about 20.1 mW of laser output before other changes, rather than 14.2 mW. Neither budget measures the total power of the 2024 ring.

To translate a flat optical-equivalent noise into the simple comparison receiver of Chapter~\ref{ch:joint-resources}, the one-sided equivalent noise bandwidth must be specified. Substituting 64 GHz for it gives the illustrative value $21.4\,\mu\mathrm{W}/\sqrt{64\,\mathrm{GHz}}\simeq84.6$ pW/$\sqrt{\mathrm{Hz}}$, an approximation rather than an extracted noise spectrum; the actual noise bandwidth of the filter is the integral of its squared normalized transfer function. The benchmark with fixed $\nu=30$ and the pump-dependent noise model for direct detection are different calculations, and when the pump is optimized the noise must be recalculated from the reference current. Conventional receiver analysis and circuit noise models provide the relevant background \cite{Personick1973,Sackinger2017}.

The receiver model used for Table~\ref{tab:rx} assumes $C_{\rm pd}=20$ fF, $\eta=0.25$, $\eta_L=0.20$ and, for the transistor-sizing comparison, $f_T=300$ GHz. These are assumptions, not properties of the reported 2024 ring or of its laboratory receiver. At 200 Gb/s the model optimum of 0.12 mW of bus power, 9 $\mu$W of carrier and 0.29 mA of input bias gives a partial cost of 4.27 fJ/bit, excluding the unpriced subsystems. Table~\ref{tab:ring} instead uses the borrowed scale of optical-equivalent noise and a different model of direct detection, and its 5.9 dB gap is a phenomenological penalty, not a receiver penalty quoted by Huang et al. The partial wall cost of Table~\ref{tab:linkcalc} at 200 Gb/s (4.512 mW) is a noisy linear relaxation under a fixed noise assumption and is not the same objective as the cost of the receiver front end. The dual-variable convention of Eq.~\eqref{eq:dual} and Appendix~\ref{app:analytic-methods} is used consistently. The closed-form noisy-log cutoff and Pareto evaluations for Table~\ref{tab:linkcalc} have been independently reproduced at the printed parameters (Appendix~\ref{app:numerical}), whereas the programs for the detuned direct-detection and transistor-sizing optimizations are not available.

The transport measurements of Chapters~\ref{ch:optimal-times} and~\ref{ch:calibrated-realizability} require a separate calibration ledger. The slab example uses a nondispersive index $n=3.48$ with vacuum leads at antiresonance, and the grating examples specify $\kappa L=2$ for the comparison of times at the band center and $\kappa L=3$ for the length-bound ratio; these are idealized benchmark inputs, not measured material or device parameters. A measurement should record the two face locations, the group velocity and material dispersion, the incidence angle and polarization, the loss, and the frequency and phase reference. The evanescent and absorbing examples serve as controls for the assumptions, not as measurements of propagation speed. The complete-record test requires the full complex scattering matrix at a common energy and its derivative with respect to the same calibrated reference, with their uncertainties estimated jointly; intensity measurements alone cannot fix that comparison. These transport benchmarks do not affect the electrical or system accounting below.

\section{Electrical Realization, Matching and Recovery Benchmarks}\label{sec:appD-circuits}
The electrical analysis involves three distinct objects: the published junction parameters, the fitted first-order trajectory model and the proposed matched integrated RC design. The first is a published reference, the second a simplified dynamical model, and the third requires a new process-qualified realization. In the trajectory model the two independent fair binary drives have amplitude 0.8 V and symbol duration 10 ps, corresponding to two raw bits per symbol. The reference series-resistor heat and its unconstrained optimum, 1.25 and 0.63 fJ/bit, were recomputed (Appendix~\ref{app:numerical}). The optimum is not certified feasible at the rail limit of the baseline drive, since the required input amplitudes are bounded only by 0.97 and 0.82 V. The causal obstruction and the constructions with a one-symbol preview are given in Chapter~\ref{ch:record-preserving-control} and imply no claim of free electrical control. The numerical heat values for the preview and for the constructive complementary transitions, 1.07 and 1.03 fJ/bit, come from earlier computations and were not reproduced for this edition.

Table~\ref{tab:match} specifies the matched redesign. The published device does not satisfy the matching condition of Proposition~\ref{prop:match}: its tuning per unit capacitance differs by about 35\% between the two junctions. The pad capacitances of 31.6 and 33.1 fF and the pad inductances of 45.2 and 51.1 pH are read from the equivalent-circuit insets of \cite[Fig.~3]{Yuan2024}; they are values fitted to a test structure and must not be used as parameters of the new integrated pads. The redesigned target has $(C_{p,1},C_{p,2})=(1,2)$ fF, $(R_{d,1},R_{d,2})=(50,25)\,\Omega$, $(R_1,R_2)=(68.1,34.05)\,\Omega$ and wavelength tuning $(9.1,18.2)$ pm/V before voltage-margin scaling. These choices enforce the proportionality of Proposition~\ref{prop:match}, and whether they can be fabricated simultaneously is unknown. The charge-recycling technique itself has established electronic antecedents \cite{Svensson1994,Kyriakis1997}; what is studied here is the additional optical condition. Table~\ref{tab:appD-bridge} lists the nominal inputs of the recovery design.
\begin{table}[htbp]
\centering\small
\caption{Nominal 300-ohm recovery design inputs (Chapter~\ref{ch:record-preserving-control}). All are model or design inputs, not switch measurements; the capacitances are targets one to two orders of magnitude below the measured pad and junction capacitances.}\label{tab:appD-bridge}
\begin{tabular}{p{0.55\linewidth}p{0.34\linewidth}}\toprule
Quantity & Nominal value\\\midrule
Bridge resistance $R_s$ & 300 $\Omega$\\
Switch resistance-capacitance figure $F$ & 100 fs\\
Mutual off-capacitance $C_b$ & 0.1333 fF\\
Effective gate capacitance $C_g$ & 0.333 fF\\
Window before symbol boundary & 3 ps\\
Nonoverlap, each end & 0.3 ps\\
Bridge conductance interval & 2.4 ps\\
Conductance edge approximation & 0.5 ps, five 0.1 ps steps\\
Gate drive span & 1.6 V\\
Average event rate (iid symbols) & 12.5 GHz\\
Detection/control allowance & 12.25 $\mu$W\\
Nonoverlap/switching support & 6.25 $\mu$W\\
Fixed allowance & 2 $\mu$W\\
Gate switching allowance & 10.67 $\mu$W\\
Total incremental allowance & 31.17 $\mu$W\\\bottomrule
\end{tabular}
\end{table}

For the proposed four-node model, power must be compared with the same matched device, not with the fabricated ring. The signed-work baseline of 7.30 fJ/bit and the recovery value of 6.86 fJ/bit give a gross saving of about 88 $\mu$W at 200 Gb/s. These values and the resistance sweep of Table~\ref{tab:switch} are predictions of the RC model from earlier computations. For a non-regenerative supply, positive work is integrated separately on each rail, and this convention gives gross savings near 85.6--86.9 $\mu$W before the voltage margin. The modeled margin uses a rail scaling of 0.92, which reduces the 1.6 V span to 1.472 V and requires tuning coefficients of approximately 9.89 and 19.78 pm/V to maintain the target swing. Neither the sampled voltage envelope $[-0.06247,1.66247]$ V before scaling nor the sensitivity samples constitute an interval certificate. With the voltage scaling and the controller allowance of Chapter~\ref{ch:record-preserving-control}, the conditional net saving is near 41--42 $\mu$W. The experimental success criteria are stated in Chapter~\ref{ch:record-preserving-control}; a controller cost below the gross saving is necessary, but not sufficient, for a net saving at equal communication quality. Gate cost must be charged at the actual event frequency, including a peak-sequence check or a separately priced rate-limiting policy.

The optical check of Table~\ref{tab:optical-recovery} uses a bias detuning of 17.5 GHz, 100 GBaud, a 50 GHz fourth-order Bessel filter and 6000 iid symbols. Its normalized filtered RMS perturbation at the nominal window before the boundary is approximately $9.45\,10^{-7}$; it is neither an optical eye-mask certificate nor a BER or TDECQ measurement. A linear detuning match does not preserve independent absorption changes, nonlinear tuning or parasitic optical coupling, so confirming the reported values requires the circuit simulation together with a physical model of these effects. The accompanying script does not recompute the four-node optimization.

A comparison within a common process should archive the following quantities at identical traffic, optical swing, net information rate, error target, latency, temperature and bias: the actual junction and pad trajectories, the terminal currents, the individual rail work (with negative work recorded separately), the controller rail energy, the absorbed optical power and the records of the complex field and the detected eye. The test should compare independent drive, constrained cross-waveform drive and recovery with a programmable window, using both typical and stress sequences. A separate process-corner test is needed for leakage, switch on-resistance, gate and off-capacitance, clock skew and timing, level shifting and breakdown margins. A process design kit (PDK) provides device models and layout rules, and no such kit or transistor netlist underlies the present estimates. Established methods of photonic circuit design emphasize model extraction, variability, parasitics and electronic--photonic co-simulation \cite{BogaertsChrostowski2018,IPSRDeviceTesting}, and all of these are required before the linear matching result can be treated as a manufacturable cell.

\section{Array Resources, System Accounting and Validation}\label{sec:appD-system}
The low-rate reference is Daudlin et al.~\cite{Daudlin2025}, whose three-dimensional photonic integration uses a platform different from the high-rate ring above. The published 80-lane array at 10 Gb/s per lane has an aggregate rate of 800 Gb/s, and the electro-optic front-end contributions of 50 and 70 fJ/bit refer to that rate. The reference transmitter array occupies about 0.15 mm$^2$, and the capacitance of 198 fF is a fit to the transmitter energy data. The thermal figure of 176 fJ/bit is a best-case estimate, not the measured front-end cost. The four-lane link example, with 8 Gb/s, a 1.5 V drive, $-5$ dBm of input per channel and a maximum recorded BER of $6\,10^{-8}$, is a different test condition, and that BER is no guarantee of reliability across a population. The book keeps the two operating points separate and uses the fixed receiver power of 0.7 mW per lane as an extrapolation from the front-end result at 10 Gb/s. The four-lane operating details are those reported in \cite{Daudlin2025}, and the transmitter value of 50 fJ/bit refers to a 1 V swing. Table~\ref{tab:appD-array} collects the inputs of the conditional design.
\begin{table}[htbp]
\centering\small
\caption{Input ledger for the conditional 8 Tb/s design of Chapter~\ref{ch:ai-interconnects}. The reported platform quantities are adopted with additional model assumptions.}\label{tab:appD-array}
\begin{tabular}{p{0.47\linewidth}p{0.18\linewidth}p{0.24\linewidth}}\toprule
Quantity & Value & Status\\\midrule
Raw working lanes & 1066 & target\\
Information/parity lanes & 1011/55 & code design\\
Raw lane rate & 8 Gb/s & target\\
Raw slot duration & 125 ps & inferred\\
Transmitter capacitance & 198 fF & reported fit\\
Drive voltage & 1.5 V & reference/assumed\\
Receiver power per lane & 0.7 mW & inferred\\
Optical input reference & $-5$ dBm & reported\\
Extra optical attenuation & 3 dB & assumed\\
Effective laser efficiency & 20\% & assumed\\
Heat control per lane & 1.76 mW & assumed\\
Alternative heat target & 0.5 mW & target\\
XOR count, both ends & 31003/slot & earlier computation\\
Energy per XOR & 2 fJ & assumed\\
Net information rate & 8 Tb/s & target\\
Total power ceiling & 8 W & target\\\bottomrule
\end{tabular}
\end{table}
The thermal assumption is obtained by interpreting 176 fJ/bit at 10 Gb/s as a fixed power per lane, which gives about 220 fJ/bit at 8 Gb/s; the extrapolation to a new array is not itself a measured property. The code uses the binary field convention and the generator given in Chapter~\ref{ch:ai-interconnects}, and classical BCH coding and its distance guarantee precede this design \cite{Hocquenghem1959,Bose1960}. The 31003 operations count a specific combinational graph, not synthesized cells, and exclude feedback, routing and clocking. The raw slot of 125 ps is no guarantee of decoder delay or round-trip latency, and the ideal retry model additionally assumes iid raw errors, sufficient pipeline depth and reliable feedback. Spare lanes are a separate resource. For independent permanent failure probability $q$ per lane and $s$ spares, a system that requires 1000 good lanes has yield $\Pr(\operatorname{Bin}(1000+s,q)\le s)$. At $q=0.001$, $0.005$ and $0.01$ the minimum numbers of spares for 99.9\% yield are 5, 13 and 21, compared with no-spare yields of 36.8\%, 0.67\% and 0.0043\%. This is an illustration, not a yield prediction for the 1066-lane array, and the assumptions must be revised if the measured error or process statistics show common-mode failures.

For the stated effective optical efficiency and extra loss, the laser budget of the array is $N\,10^{(-5+L_{\rm extra})/10}\,\mathrm{mW}/\eta_L$, an electrical-input cost at the chosen reference plane for the optical input. Threshold, distribution, coupling and power conversion must be included separately when they are not already embedded in that efficiency. Absorbed optical power is a heat load at its physical location, not a second copy of the electrical input of the laser; likewise, the powers of the optical carrier and of the modulation sidebands must not both be counted as independent pump inputs. A system balance can be written as
\[
 P_{\rm wall}=P_{\rm tx}+P_{\rm rx}+P_{\rm laser,el}+P_{\rm th,act}
             +P_{\rm code}+P_{\rm other},
\]
with disjoint boundaries for these terms. The heat map used to size the cooling is a different balance, in which absorbed light, local electrical heat and transported heat are assigned to their actual locations, and the source of a heat flow must be distinguished from the actuator needed to remove it. The proposed thermal-control target includes static trimming and dynamic drift correction; the literature on trimming and heaters cited in Chapter~\ref{ch:ai-interconnects} supplies antecedents, not a measured value of the thermal cost of the proposed array.

Table~\ref{tab:ai-system} and Appendix~\ref{app:numerical} give the arithmetic of the conditional partial total of 7.43 W, which leaves 0.57 W below the 8 W ceiling. Under the assumed iid error model, the delivered rate at a raw BER of $10^{-5}$ is bounded below by the contribution of 8.002 Tb/s from error-free slots. Both calculations can hold in the model without proving that the system meets its target. The remaining power must pay for all controller functions not included, ACK/NAK and protected sequence information, serializer/deserializer logic, buffers, timing distribution, spare standby, regulation and support for package cooling, and the model does not bound those costs; in particular, it does not demonstrate a complete link at 0.93 pJ per net bit. In the same arithmetic, replacing the thermal assumption by 0.5 mW per lane releases about 1.34 W, but this requires a validated thermal solution. The proper denominator of the energy per bit is the correctly delivered payload per unit time, not the sum of the raw lane rates.

To close the system, first test 32--80 lanes against higher-rate alternatives at equal net throughput and error constraint, then close a 0.8--1 Tb/s link with complete accounting of supply and protocol, and only then attempt the 8 Tb/s target. Extrapolated from 0.15 mm$^2$ at 80 lanes, the active transmitter area is about 2 mm$^2$ at 1066 lanes before routing, receive cells, redundancy, control and packaging; this is not a floorplan. The physical area and the distribution of optical loss, the thermal gradients under traffic, the error correlations between lanes, the timing closure and the yield must be measured. Current chiplet-interface specifications provide an external context for protected transactions and retry \cite{UCIe}; no compliance with a particular revision is asserted here. For AI workloads, hold model quality and completed task rate fixed and report joules per training step or token, payload rate, latency and the fraction of total system power on the replaceable path. The power saving of a hypothetical communication replacement must not be attributed to compute, memory or cooling that it does not replace.

The accompanying ledger traces the model inputs and key outputs to their sources. Complete hardware validation requires new measurements, foundry models and a full accounting of overheads.
%% ===== end appendixD.tex =====
\backmatter
\bookmarksetup{startatroot}
\printbibliography[heading=bibintoc,title={References}]

\section*{Statement on the Use of Generative AI}

This book grew out of repeated discussions with OpenAI's GPT models and Anthropic's Claude. I used both systems to explore ideas, develop and check arguments and calculations, and draft and revise the text. I take responsibility for the final manuscript. Despite repeated checks, errors may remain in the reasoning, calculations, or references.
\par\medskip\noindent\href{mailto:hanmingyang100@gmail.com}{\nolinkurl{hanmingyang100@gmail.com}}
\end{document}